\documentclass[11pt]{article}
\usepackage[letterpaper,margin=1in]{geometry}
\usepackage{fontspec}
\defaultfontfeatures{Ligatures=TeX}
\usepackage{amsmath,amssymb}
\usepackage{xcolor}
\usepackage{longtable,booktabs,array}
\usepackage{calc}
\usepackage{graphicx}
\usepackage{wrapfig}
\usepackage{placeins}
\usepackage{hyperref}
\usepackage{needspace}
\usepackage{etoolbox}
\usepackage{csquotes}
\MakeOuterQuote{"}
\patchcmd{\thebibliography}{\section*{\refname}}
  {\section{\refname}\label{references}}{}
  {\PackageError{nanofactory}{Could not number the bibliography 
  heading}{Check the bibliography environment definition.}}
\usepackage{xurl}
\definecolor{HeaderBlue}{HTML}{D9E2F3}
\definecolor{PayoffGreen}{HTML}{00B050}
\definecolor{LossRed}{HTML}{FAE2D5}
\definecolor{StrongBlue}{HTML}{5B9BD5}
\definecolor{PaleYellow}{HTML}{FFF2CC}
\definecolor{LightGray}{HTML}{F5F5F5}
\definecolor{PaleGray}{HTML}{F2F4F7}
\hypersetup{
  colorlinks=true,
  linkcolor=blue,
  citecolor=blue,
  urlcolor=blue,
  pdftitle={A First Generation Nanofactory: An Architecture for Mechanosynthesis},
  pdfauthor={Ralph C. Merkle}
}
\renewcommand{\arraystretch}{1.08}
\providecommand{\tightlist}{\setlength{\itemsep}{0pt}\setlength{\parskip}{0pt}}

\newcommand{\shadecell}[3][2.4\baselineskip]{%
  \hspace*{-\tabcolsep}\begingroup\setlength{\fboxsep}{0pt}%
  \colorbox{#2}{\parbox[c][#1][c]{\dimexpr\linewidth+2\tabcolsep\relax}{#3}}%
  \endgroup\hspace*{-\tabcolsep}}
\newcommand{\cellimage}[2][]{%
  \par\vspace{3pt}{\centering\includegraphics[#1]{#2}\par}\vspace{3pt}}
\makeatletter
\newsavebox\pandoc@box
\newcommand*\pandocbounded[1]{%
  \sbox\pandoc@box{#1}%
  \Gscale@div\@tempa{\textheight}{\dimexpr\ht\pandoc@box+\dp\pandoc@box\relax}%
  \Gscale@div\@tempb{\linewidth}{\wd\pandoc@box}%
  \ifdim\@tempb\p@<\@tempa\p@\let\@tempa\@tempb\fi
  \ifdim\@tempa\p@<\p@\scalebox{\@tempa}{\usebox\pandoc@box}%
  \else\usebox{\pandoc@box}\fi}
\renewcommand\paragraph{\@startsection{paragraph}{4}{\z@}
  {1.5ex plus .2ex minus .2ex}{0.8ex}
  {\normalfont\normalsize\bfseries}}
\renewcommand\subparagraph{\@startsection{subparagraph}{5}{\z@}
  {1.2ex plus .2ex minus .2ex}{0.6ex}
  {\normalfont\normalsize\bfseries}}
\def\ps@nanofactory{%
  \def\@oddhead{}\def\@evenhead{}%
  \def\@oddfoot{\vbox{\hrule\vskip4pt
    \hbox to\textwidth{\small Version 3.5\hfil December 19, 2026\hfil\thepage}}}%
  \let\@evenfoot\@oddfoot}
\makeatother
\title{A First Generation Nanofactory:\\An Architecture for Mechanosynthesis}
\author{Ralph C. Merkle\\Senior Research Fellow\\Institute for Molecular 
  Manufacturing, \href{https://imm.org}{IMM.org}\\President, Nanofactory Corporation}
\date{}
\begin{document}
\maketitle
\thispagestyle{nanofactory}
\vfill
\begin{minipage}{\textwidth}
\small
\href{http://www.imm.org/Reports/rep065.pdf}{IMM Report No.~65 (2026)}
\end{minipage}
\clearpage
\section{Foreword}\label{foreword}

The architecture of a first generation \hyperref[glossary:glo-002]{nanofactory} is the focus of this
paper. Progress towards that objective can be accelerated by creating a
larger community to pursue it. The sections herein were written at
various times between 2008 and 2026 as part of a privately funded
internal research effort. They have been edited to unify the
presentation. The various sections of this paper cover disparate aspects
of a common theme: how to build a nanofactory starting from our existing
technology base.

The author would like to express his strongest possible gratitude to
Doug Arends, who had the vision and the courage to support this research
when that support was needed most. His support has accelerated the
development of the first nanofactory by at least a decade if not more.

The author owes particular thanks to his wife, Carol Shaw, for her
patient support during the time this work required.
He is also grateful to the many people who have commented on and
contributed to this work over the years, but remains solely responsible
for any flaws or errors. The greatest thanks are owed to Robert A. Freitas
Jr. Many others have contributed, including (alphabetically by first
name): Alex Vierich, Damian Allis, David Forrest, David Lister, Dusan
Vobornik, James Lewis, James MacArthur, James "Jim" Robinson, James Ryley,
Jeremy Barton, John Turriff, Khalil Sayed-Akhmad, Luis Sandoval Andrade,
Mark Jobes, Mathieu Durand, Matt Moses, Michael Meakin, Sheldon Haird,
Tad Hogg, Tait Takatani, Tom McKendree, Tom Moore, Vaibhav Thakore, and
Xuran Zhu.

\clearpage
\section{Abstract}\label{abstract}

Manufactured products are made from atoms. The properties of those
products depend on the arrangement of those atoms. The ideal
manufacturing system would inexpensively arrange atoms in most of the
ways permitted by physics and chemistry. Every atom and every bond
between atoms would be there by design. 
This should enable atomically precise computers, 
computer memories, and quantum computers with 
capabilities orders of magnitude beyond those 
projected for conventional approaches, as well 
as atomically precise medical nanorobots able 
to heal and cure in cases well beyond the projected 
reach of conventional medicine.

For a development program, we define a nanofactory as
a manufacturing system able to make most
well-defined atomically precise products subject to certain limitations,
including product size, rigidity, stability (both of the product 
and its
intermediate build states during the manufacturing process), 
elemental
composition, production rate (atoms per second or atoms per day), and
power consumption (watts). 

This paper proposes an architecture for such a first generation 
nanofactory and analyzes selected components.
Importantly, even a first generation nanofactory could
make more and better nanofactories. A critical question is: how do we
build a first generation nanofactory? What relatively 
simple and limited
nanofactory could serve as today's research goal 
yet also be sufficient
to start a virtuous cycle of exponentially increasing capability and
exponentially declining manufacturing cost in future generations of
nanofactories?

The \hyperref[glossary:baseline]{baseline} nanofactory proposed herein 
targets \(\mathord{\sim}5 \times 10^{21}\) atoms
of atomically precise product per day,
\(\sim\)100 milligrams of carbon equivalent product. It has an
estimated power requirement (including cooling) of 325 kW.
It would assemble products
from atomically precise blocks of up to 1,000 atoms made from H, B, C,
N, O, Si, Ge, and Pt.

\clearpage
\tableofcontents
\clearpage
\section{Introduction}\label{introduction}

\begin{quote}
``If not us, who? If not now, when?''\\
Variously attributed
\end{quote}

The concept of programmable \hyperref[glossary:glo-001]{atomically precise manufacturing} systems
able to make copies of themselves was first advanced by Drexler
\cite{REF005,REF145}, who combined the work of von Neumann \cite{REF004}
and Feynman \cite{REF003}. Von Neumann said self-replicating programmable
general purpose manufacturing systems were possible, and Feynman said it
was possible to arrange atoms in most of the ways permitted by physical
law.

Today, we call such systems ``nanofactories''. The design space of
possible nanofactories was reviewed by Freitas and Merkle \cite{REF006}.

Previous proposals for nanofactories focused on either (a) feasibility,
arguing that nanofactories were possible, or (b) relatively mature
designs, arguing that nanofactories would be valuable. This paper
proposes an architecture for a first-generation nanofactory and develops
selected portions of that architecture to the level of quantitative
engineering design. While still theoretical, it could serve as the
starting point for a research program to develop a first generation
nanofactory.

A research program to develop a nanofactory would ideally reach
one of two conclusions. The first would be to
demonstrate a nanofactory that could manufacture some very broad
class\footnote{We here introduce the concept that any given
  manufacturing system can manufacture a specific class of products.
  Just as a ribosome can manufacture any protein that satisfies certain
  constraints, such as its permitted amino-acid composition and maximum length
  before errors make manufacture prohibitive, any specific nanofactory might have
  limitations on the elements that it could incorporate, the size of
  object it could make, its minimum \hyperref[glossary:glo-037]{stiffness}, the types of bonds it
  could make, and perhaps other limitations.} of atomically precise
products. The second would be a proof that nanofactories are impossible.
Today we have neither.

There is evidence (both experimental and theoretical) supporting the
hypothesis that nanofactories are possible 
\cite{REF003,REF005,REF006,REF009,REF037,REF038,REF147}. Recent experimental work has
demonstrated mechanosynthetic reactions using inverted-mode \hyperref[glossary:stm]{STM}
(Scanning Tunneling Microscope)
\cite{REF059}, including atomically precise C\(_{2}\) donation on hydrogenated
Si\((100)\) \cite{REF072}, mechanosynthetic carbon donation and silicon abstraction on Si\((100)\) \cite{REF086}, and the
fabrication of non-planar \hyperref[glossary:glo-010]{molecular tools} \cite{REF057}.

Further, there is reason to believe some of the products a nanofactory
could make would be very valuable \cite{REF001,REF002,REF005,REF007,REF016,REF064}. 
For example, theoretical analyses of atomically precise molecular
mechanical switches suggest that their \hyperref[glossary:glo-046]{energy-delay
product} (EDP) might be eight orders of magnitude better than that of
existing field-effect transistors (FETs), such as those in NVIDIA H100-class
GPUs, and three orders of magnitude better than as-yet-theoretical
atomically precise FETs \cite{REF001,REF002,REF016}. Another attractive
application of a nanofactory would be the fabrication of atomically
precise quantum computers based on individually positioned atomically
precise quantum circuit elements. In these architectures, the placement
of each atom must be controlled with atomic precision because quantum
interactions depend sensitively on position. Atomically precise 
manufacturing could therefore substantially simplify the construction of
quantum computers \cite{REF125,REF126,REF127}. Atomically precise
medical nanorobots able to treat cases that would be considered hopeless
even by foreseeable extensions of conventional medicine
have been proposed and analyzed theoretically \cite{REF007}.

Moore's law began 60 years ago. Today it has slowed but remains
exponential. Unfortunately, Moore's second law, also called Rock's law, is alive and well:
semiconductor fab costs continue to rise \cite{Moore1997Update}. Individual fabs already cost
tens of billions of dollars. The number of semiconductor companies has
dropped sharply in recent decades. ``There are only three major
semiconductor manufacturers of logic chips: TSMC, Samsung and Intel''
\cite{REF082}. There is only one supplier in the world for extreme ultraviolet (EUV) lithography machines: ASML \cite{ASMLeuv}.

\begin{figure}[htbp]
  \centering
  \hypertarget{tab:001-a-molecular-field-effect-transistor-mfet-image-from-ref016-a-molecular-m}{}
  \hypertarget{img:001-3-4-view-of-a-gate-all-around-molecular-transistor-the-gate-is-graphene-}{}
  \includegraphics[width=1.8592in]{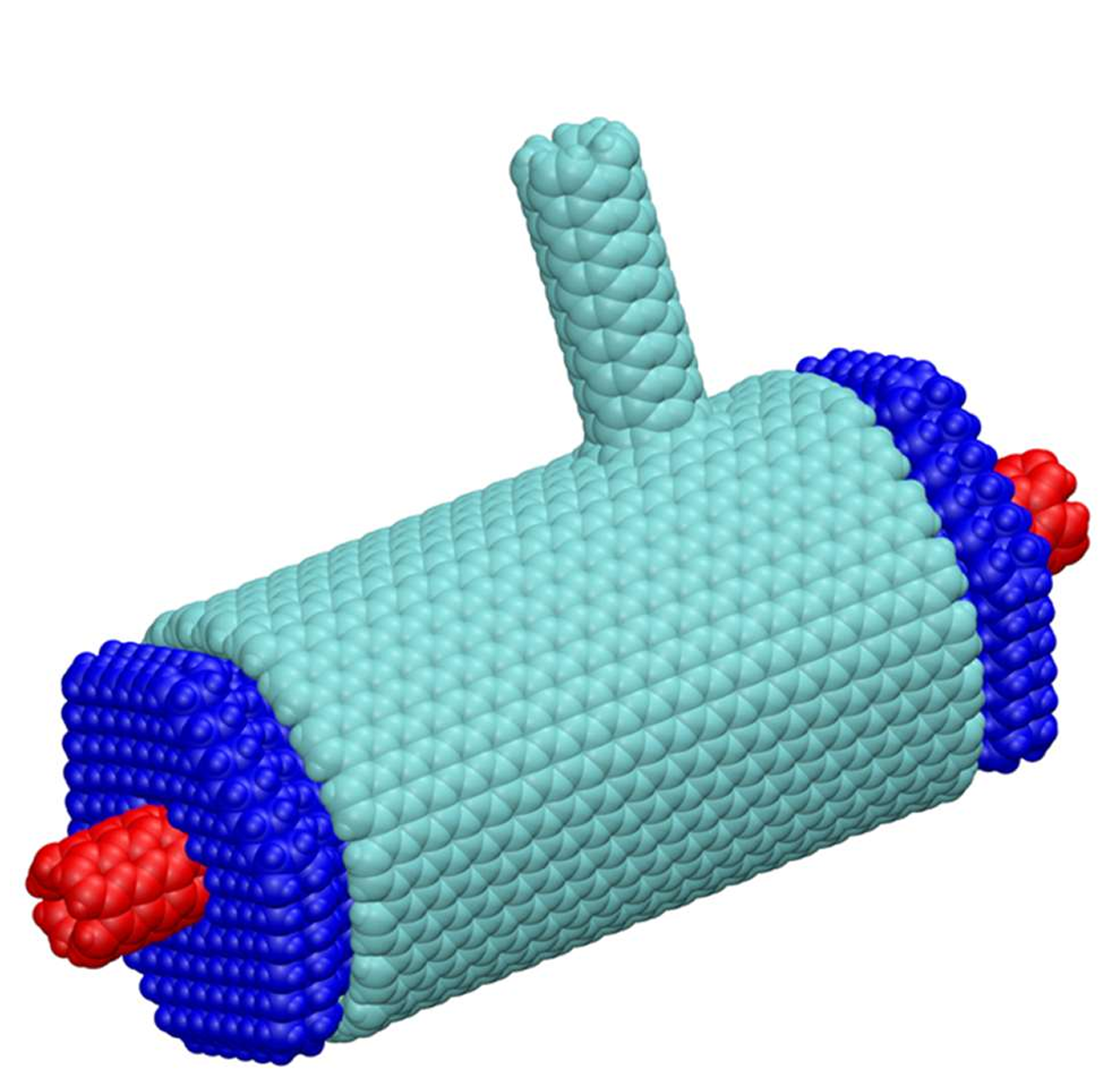}

  \smallskip
  (a) A \hyperref[glossary:mfet]{molecular field-effect transistor} (mFET)
  (image from \cite{REF016}).

  \bigskip
  \hypertarget{img:002-atomically-precise-model-of-a-lock-a-logic-element-used-in-mll}{}
  \includegraphics[width=5.0938in]{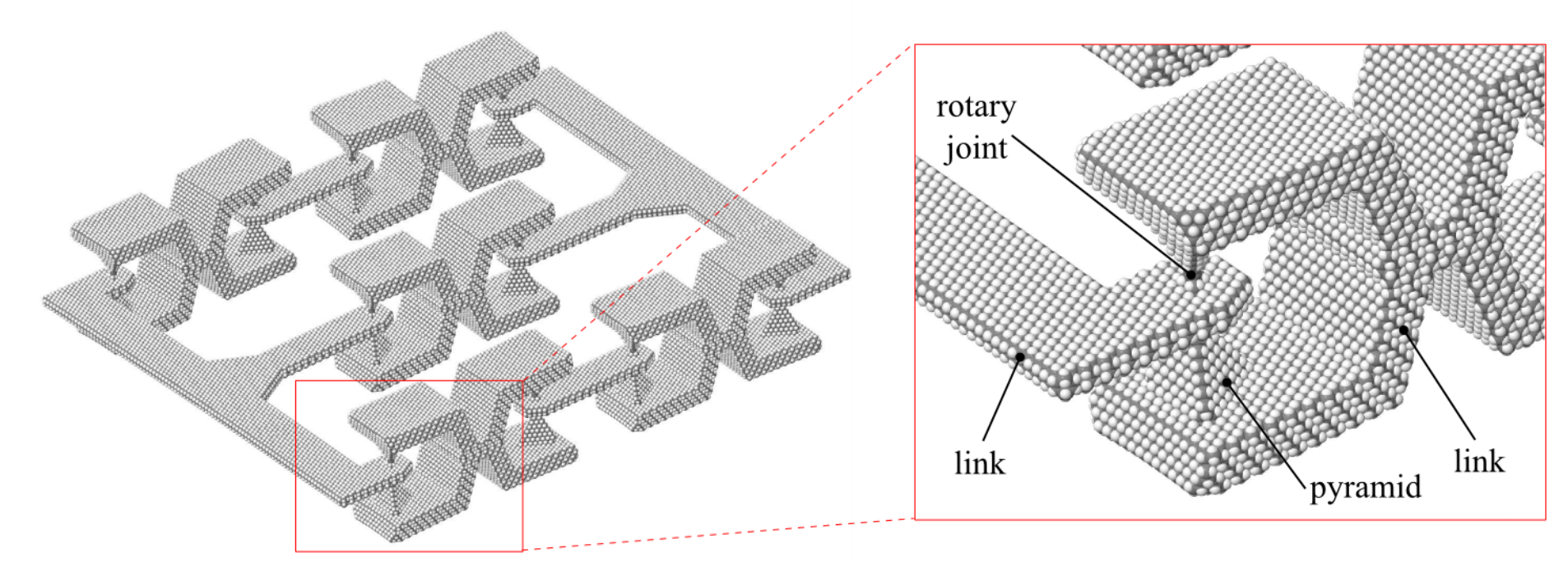}

  \smallskip
  (b) A molecular mechanical logic element (lock)
  (image from \cite{REF001}).

  \caption{Molecular models of logic elements that we cannot make today
    but that are predicted to offer performance orders of magnitude better than is currently achievable.}
  \label{fig:molecular-logic}
\end{figure}

The logic elements shown in Figure~\ref{fig:molecular-logic}
illustrate the potential of atomically precise manufacturing.

Self-replicating manufacturing systems based on Atomically Precise
Manufacturing (APM) 
have the potential to make computers with performance 
improved by multiple orders of magnitude relative to 
that projected for conventional computing technologies
\cite{REF001,REF002,REF016},
while simultaneously reducing both capital cost and 
cost per logic element by multiple orders of magnitude.

Negligible capital
cost is a consequence of a self-replicating manufacturing technology.
Once the entire nanofactory can be manufactured by an existing
nanofactory using only low cost (bulk chemical) inputs and energy, it
follows that, in sufficiently high volume, manufacturing costs of such a
nanofactory will decline until they approach the cost of the raw
materials and energy required in the manufacturing process. The present
baseline proposal does not meet this goal, as it has focused on being
manufacturable from existing technology. It uses expensive inputs (such
as semiconductors made with existing technology constrained by existing
economics and manufacturing costs) and has poor energy efficiency.
However, the baseline proposal would be sufficient to start the virtuous
cycle that leads to future nanofactories able to meet this requirement.
Moore's law would then be able to continue using new logic technologies
and new manufacturing technologies. These new self-replicating
manufacturing technologies should eliminate the tens of billions of
dollars in capital costs we now spend on fabs.

Many other applications could be improved by orders of magnitude
following the introduction of low-cost atomically precise products.
Improvements in medical capabilities following the introduction of
medical nanorobots would be a particularly impactful area \cite{REF007}.

If successful, the research program described here would result in
nanofactories able to continue Moore's law for additional decades. A
nanofactory could make very valuable products. Even a slow and expensive
nanofactory could make more and better nanofactories. Given the extreme
potential value of a nanofactory, such a research program would be
worthwhile given even a modest probability of success.

\begin{table}[htbp]
\centering
\setlength{\belowcaptionskip}{6pt}
\caption{Nanofactory payoff matrix.}
\label{tab:payoff-matrix}
\hypertarget{tab:002-nanofactory-payoff-matrixwe-trywe-don-t-trywe-succeedenormous-payoffnoth}{}
\begin{tabular}{@{}
  >{\centering\arraybackslash}p{(\linewidth - 4\tabcolsep - 2\arrayrulewidth) * \real{0.3336}}|
  >{\centering\arraybackslash}p{(\linewidth - 4\tabcolsep - 2\arrayrulewidth) * \real{0.2349}}|
  >{\centering\arraybackslash}p{(\linewidth - 4\tabcolsep - 2\arrayrulewidth) * \real{0.2024}}@{}}
\hline
 & \textbf{We try} & \textbf{We don't try} \\\hline
We can do it & \shadecell{PayoffGreen}{\centering{}\textcolor{white}{\textbf{Enormous payoff}}} & Nothing changes \\\hline
We can't do it & \shadecell{LossRed}{\centering{}Lose investment} & Nothing changes \\\hline
\end{tabular}
\end{table}

Correct use of the matrix in Table~\ref{tab:payoff-matrix} requires an evaluation of the risk of
failure. We make three claims about a funded program to develop a nanofactory:

\begin{enumerate}
\def\labelenumi{\arabic{enumi}.}
\item
  The program has a low enough risk to justify it, given the high payoff.
\item
  The prospective program certainly justifies a lower cost effort to evaluate the risk.
\item
  The program could ramp up as the evaluated risk declines.
\end{enumerate}

The reader is asked to make their own assessment of these claims.

There are already some high-level arguments that suggest the risk might
not be as high as some might fear. For example, birds demonstrated that
heavier-than-air flight was possible before we built airplanes. This
provided evidence that the risk involved in a program to build airplanes
was not sky high. Likewise, biology demonstrates that complex systems of
molecular machines can inexpensively make more such systems. Potatoes
are complex systems of biological molecular machines, yet they cost
\(\sim\)\$1/kg because a potato can make more potatoes. This is a
compact argument that at least some classes of complex atomically
precise replicating manufacturing systems are both feasible and
inexpensive.

Potatoes are based on ribosomes. A ribosome is a programmable molecular
machine able to directly make a wide class of proteins and indirectly
make complex biological systems such as cells and potatoes.

Similarly, the \hyperref[glossary:fabricator]{fabricator} is a proposed programmable molecular machine
which, if successfully developed, would be able to directly make a wide
class of AP (Atomically Precise) Blocks and indirectly make complex
molecular systems such as \hyperref[glossary:sru]{Simple Replicating Units} (SRUs), powerful
computers, and medical nanorobots. Biology has already demonstrated that a programmable capability able to directly make any selected member of a class of atomically precise objects can support a flexible, low-cost manufacturing system. We seek
to apply this concept to the class of \hyperref[glossary:diamondoid]{diamondoid} objects.
Table~\ref{tab:biology-nanofactory} compares the corresponding components.

\begin{table}[htbp]
\centering
\setlength{\belowcaptionskip}{6pt}
\caption{A comparison of the core components of biology with the proposed components of a nanofactory.}
\label{tab:biology-nanofactory}
\hypertarget{tab:003-biologynanofactorycore-synthetic-deviceribosomefabricatordirectly-manufa}{}
\begin{tabular}{@{}
  >{\raggedright\arraybackslash}p{(\linewidth - 4\tabcolsep - 2\arrayrulewidth) * \real{0.3853}}|
  >{\raggedright\arraybackslash}p{(\linewidth - 4\tabcolsep - 2\arrayrulewidth) * \real{0.2813}}|
  >{\raggedright\arraybackslash}p{(\linewidth - 4\tabcolsep - 2\arrayrulewidth) * \real{0.3333}}@{}}
\hline
 & \textbf{Biology} & \textbf{Nanofactory} \\\hline
Core synthetic device & Ribosome & Fabricator \\\hline
Directly manufactures & Proteins & \hyperref[glossary:ap-block]{AP Blocks} \\\hline
Replicating unit & Cell & Simple Replicating Unit (SRU) \\\hline
Indirectly manufactures & All living systems & Computers, medical
nanorobots, and more \\\hline
\end{tabular}
\end{table}

\subsection{The research program to make the baseline
nanofactory}\label{the-research-program-to-make-the-baseline-nanofactory}

The research program to make the baseline nanofactory proceeds in
stages. Stage One is to master \hyperref[glossary:mechanosynthesis]{mechanosynthesis}
\cite{REF057,REF059,REF072,REF086}. Once we can both (i) manufacture atomically precise
blocks (AP Blocks) with perhaps hundreds of atoms in them, and (ii) assemble them (conceptually, we might imagine that this \hyperref[glossary:glo-003]{assembly} process
is similar to assembling \hyperref[glossary:lego-bricks]{LEGO bricks}), we can proceed to Stage Two:
developing and assembling a fabricator from AP Blocks. Once we complete
Stage Two and have working fabricators, we can proceed to Stage Three:
manufacturing enough AP Blocks to make the first Simple Replicating Unit
(SRU). Once we complete Stage Three and have the first SRU, we can
proceed to Stage Four: scale up. In Stage Four, the first SRU is placed
on a site on a \hyperref[glossary:die]{die}, which provides power, instructions, and \hyperref[glossary:feedstock]{feedstock}.
That first SRU then replicates to occupy the billion or so pre-prepared
sites on the surface of the die. Populating more dies by repeating this
process completes the manufacture of the baseline nanofactory.

At the same time that we are developing our physical ability to make and
assemble AP Blocks, we must also develop our design capabilities so
that, once we have the physical ability, we will know which AP Blocks to make and have designs for the fabricator and the SRU based on
those AP Blocks. Both the fabricator and the SRU are made from AP Blocks
and are atomically precise. This should facilitate their design,
analysis, and modeling.

Table~\ref{tab:research-stages} summarizes the four stages the
research program might go through.

\begin{table}[htbp]
\centering
\setlength{\belowcaptionskip}{6pt}
\caption{Stages of the research program to develop the baseline nanofactory.}
\label{tab:research-stages}
\hypertarget{tab:004-experimental-workadvance-preparation-for-next-stagestage-onemaster-mecha}{}
\begin{tabular}{@{}
  >{\raggedright\arraybackslash}p{(\linewidth - 4\tabcolsep - 2\arrayrulewidth) * \real{0.1617}}|
  >{\raggedright\arraybackslash}p{(\linewidth - 4\tabcolsep - 2\arrayrulewidth) * \real{0.3759}}|
  >{\raggedright\arraybackslash}p{(\linewidth - 4\tabcolsep - 2\arrayrulewidth) * \real{0.4624}}@{}}
\hline
 & \textbf{Experimental work} & \textbf{Advance preparation for next stage} \\\hline
Stage One & Master Mechanosynthesis & Design the fabricator \\\hline
Stage Two & Build a fabricator & Design the SRU \\\hline
Stage Three & Build an SRU & Prepare SRU support environment \\\hline
Stage Four & Scale up & Design products \\\hline
\end{tabular}
\end{table}

Table~\ref{tab:build-rates} summarizes the atom count and build rate of the
various systems involved in the manufacture of the baseline nanofactory.
We start with the \hyperref[glossary:workstation]{workstation}, 
which builds the \hyperref[glossary:workstation-fabricator]{workstation fabricator},
which builds the first SRU, which then replicates to build more SRUs.
In an ideal scenario, after 46 generations the first SRU and its descendants can manufacture
the \(5.8 \times 10^{13}\) SRUs (mounted on 72,000 dies) in the baseline
nanofactory.

\begin{table}[htbp]
\centering
\setlength{\belowcaptionskip}{6pt}
\caption{Atom counts and build rates of systems used to manufacture the baseline nanofactory.}
\label{tab:build-rates}
\hypertarget{tab:005-workstationworkstation-fabricatorfirst-srumore-srusbaseline-nanofactorya}{}
\small
\begin{tabular}{@{}
  >{\centering\arraybackslash}p{(\linewidth - 10\tabcolsep - 5\arrayrulewidth) * \real{0.1515}}|
  >{\centering\arraybackslash}p{(\linewidth - 10\tabcolsep - 5\arrayrulewidth) * \real{0.1557}}|
  >{\centering\arraybackslash}p{(\linewidth - 10\tabcolsep - 5\arrayrulewidth) * \real{0.1758}}|
  >{\centering\arraybackslash}p{(\linewidth - 10\tabcolsep - 5\arrayrulewidth) * \real{0.1828}}|
  >{\centering\arraybackslash}p{(\linewidth - 10\tabcolsep - 5\arrayrulewidth) * \real{0.1732}}|
  >{\centering\arraybackslash}p{(\linewidth - 10\tabcolsep - 5\arrayrulewidth) * \real{0.1609}}@{}}
\hline
 & \textbf{Workstation} & \textbf{Workstation fabricator} & \textbf{First SRU} & \textbf{More SRUs} & \textbf{Baseline nanofactory} \\\hline
Atoms & Many & 10 million & 100 million & 100 million each & SRU atoms:
\(5.8 \times 10^{21}\) \\\hline
Makes & Workstation fabricator & First SRU & More SRUs & Baseline
nanofactory & Products \\\hline
Build rate & 1 atom per second & 10 to 100 atoms per second & 1,000
atoms per second & 1,000 atoms per 
second each & \(5.8 \times 10^{16}\) atoms per second \\\hline
Time to build target & 116 days & 12 to 116 days & 28-hour replication
time & 46 generations (a few months) & Target dependent \\\hline
\end{tabular}
\end{table}

This paper focuses primarily on the high level design of an early SRU.
It touches on other issues.

\subsection{How to build a
nanofactory}\label{how-to-build-a-nanofactory}

The general algorithm for designing and building a nanofactory is
remarkably simple.

\begin{enumerate}
\tightlist
\def\labelenumi{\arabic{enumi})}
\item
  Pick the most credible plan for building a nanofactory currently
  available.
\item
  Review the plan for risks.
\item
  Pick the risk you think is worst.
\item
  Resolve the risk. This resolution doesn't have to be perfect, but it
  should be good enough to make the selected risk of less concern than
  other risks in the plan.
\item
  Repeat.
\end{enumerate}

Step (4) might involve analyzing a previously unexplored risk in greater
detail to determine whether the existing plan works. If the existing plan assumes something that might not be
true, investigate the assumption in depth. If the assumption appears to
be true, explain that more clearly. If the assumption appears to be
false, modify the plan by altering or eliminating the false assumption.
If the assumption cannot be resolved to a satisfactory level of
confidence, modify the plan by altering or eliminating the unresolvable
assumption.

If you find the present plan to be of interest, start by looking for
problems. Pick the worst problem and work on it. This work can either be
experimental (if you've got access to the right equipment) or
theoretical. In either case, publish a paper that shows how to solve or
avoid the problem. If you can't solve or avoid the problem, seek help
from others. If it remains unsolvable and unavoidable, publish it.

Continued iteration of this algorithm will eventually (a) produce a
nanofactory, (b) show that a nanofactory is impossible, or (c) iterate
indefinitely. If you have concluded that (a) is the most likely outcome,
then the next question is: what course of action do you plan on taking?

\subsection{The baseline nanofactory: an
overview}\label{the-baseline-nanofactory-an-overview}

Any nanofactory can be divided into an atomically precise \hyperref[glossary:eutactic]{eutactic} core
and a non-atomically precise support environment. The eutactic core is
that part of the nanofactory which is ``eutactic'': i.e., each atom is
in a designed, intended position. In our baseline nanofactory the
atomically precise eutactic core consists of 58 trillion identical
atomically precise Simple Replicating Units, or SRUs. Each SRU has a
\hyperref[glossary:vacuum-tight]{vacuum tight} \hyperref[glossary:shell]{shell} separating the external non-eutactic environment from
the atomically precise eutactic interior. This shell is 500 nm by 100 nm
by 60 nm. Each SRU is composed of \(\sim\)100M atoms and can
manufacture and extrude atomically precise eutactic products similar in
size to itself. An SRU is itself one such product that an SRU can
manufacture and extrude.

The primary component of the non-atomically precise support environment
for the baseline nanofactory is 125 boards immersed in liquid feedstock. Each board carries 576 integrated-circuit (IC) packages. Each package holds one die, nominally 1 cm\(^{2}\), with approximately \(8.05\times10^8\) SRU sites. Each site provides electrical power and
instructions as well as mechanical support for one SRU. Both power and
instructions are \hyperref[glossary:broadcast]{broadcast} to the SRUs through \hyperref[glossary:glo-007]{contact pillars} on the
die surfaces. Identical instructions are broadcast to all SRUs.

SRUs are either ON or OFF. Those SRUs that are ON execute instructions
in lockstep with the broadcast. SRUs that are OFF do not carry out
manufacturing operations, but continue to respond to instructions that
turn them ON. This allows subsets of SRUs to
carry out simple conditional instructions, including error recovery
routines in response to common error conditions.

The SRUs can be redirected to manufacture different products by changing
the broadcast. The liquid feedstock provides the elements required by
the SRU to manufacture atomically precise products. These elements are
provided in the form of molecules in solution. \hyperref[glossary:glo-009]{Binding sites} embedded in
the shell of each SRU can bind to and transport individual feedstock
molecules from the external liquid environment into the internal
environment.

To manufacture the first baseline nanofactory we start with a single die
with no SRUs on it. We attach the first SRU to a site on this first die. This first SRU is manufactured by a ``molecular workstation'' (or simply ``workstation''), which, in concept, is an advanced variant of
existing \hyperref[glossary:spm]{Scanning Probe Microscopes} (SPMs)
\cite{REF038,REF039,REF057,REF059,REF060,REF061,REF062,REF063,REF072,REF086,REF090,REF147}.

That first SRU replicates and places its \hyperref[glossary:daughter]{daughter} on the die. Those two
SRUs replicate and place their two daughters on the die. Those four SRUs
replicate and place their four daughters on the die. At some point,
daughters have to be passed from parent SRU to parent SRU until they can be placed on the die. This exponential
growth in SRUs repeats until the first die is populated with SRUs.

In the next stage, all SRUs on the first die replicate. Each resulting
daughter SRU is held aloft by its \hyperref[glossary:parent]{parent} to allow it to be picked up
from the first die and moved to an empty die. That is, the daughters are
individually removed and placed individually on the 72,000 dies required
for the nanofactory. All 72,000 dies are then incubated until all of
them are fully populated. At some point during this process, these dies
are placed in 72,000 IC packages, and those packages are placed on 125
PC boards, 576 to a board. The boards are then inserted into their
support environment. This completes the manufacturing process.

Clearly, this plan is based on assumptions. There is a risk that one or
more of these assumptions will not support the program in the manner
expected. If this happens, we say that the risk has been realized. If a
risk is realized, we must adopt an alternative plan. Before committing a
large budget to the program, we should systematically review the program
risks and quantify them to the extent possible. For each significant
risk we should also have one or more mitigation strategies that would
allow the program to continue if the risk is realized. The actual risk
of programmatic failure should be reduced as much as possible before
major resources have been committed.

As we mitigate risks, so too we can exploit opportunities. For example,
if mechanosynthesis at room temperature proved feasible, we could
exploit this opportunity and simplify the system design by eliminating
the refrigeration system.

\subsubsection{Assumptions and the 2026
baseline}\label{assumptions-and-the-2026-baseline}

The formal name for the set of assumptions we make for this proposal is
``the 2026 baseline for the nanofactory''. We do not claim the 2026
baseline has a 100\% chance of being correct. We do claim that major
risks to the 2026 baseline have been considered and mitigation
strategies proposed for risks that have raised concern.

Further derisking is both possible and worthwhile. While the threshold
for starting a program to develop a nanofactory can reasonably be
discussed and debated, continued derisking should eventually meet or
exceed the threshold requirements. Research to derisk one or more first
generation nanofactory designs should be pursued.

If the reader identifies a significant risk that has not been
considered, please let us know. We are more than happy to add it to our
list.

The baseline design is the particular first-generation nanofactory
design analyzed in this paper. Alternative designs are introduced where
they reduce identified risks, offer major opportunities, or illuminate
important tradeoffs. In essence, the baseline is the author's best
tradeoff of risk versus reward. More capable and rewarding systems are
possible but would be riskier or more difficult to implement. Less
capable systems are less risky but would limit further development of
better nanofactories. It is unlikely that any given reader will agree
with all the tradeoffs made by the author, but this initial baseline
provides a framework for more extensive analysis and discussion.

The word ``should'', in context, usually indicates that the statement is
assumed to be true for purposes of the baseline design. Each such
statement corresponds to a risk. If something that ``should'' be true
proves to be untrue, the risk has been realized. In this case, the
baseline would need to be updated. We do not provide specific mitigation
strategies for every statement that ``should'' be true. At the time of
writing, we believe that statements that ``should'' be true likely are
true. Many such statements can be risk-reduced by computational
modeling. Some statements can be risk reduced by appropriate
experiments. Early efforts to risk-reduce key assumptions are
appropriate. It is expected that risks will continue to be realized and
updates to the baseline will continue to be made until a nanofactory is
actually built and demonstrated.

\subsubsection{Summary of Critical
Parameters}\label{summary-of-critical-parameters}

This section provides a concise summary of the parameters describing the
baseline architecture, along with a brief description. This allows the
reader to see the overall structure of the baseline nanofactory. A more
thorough discussion is given in the section on
\hyperref[critical-parameters]{Critical Parameters (Section~\ref*{critical-parameters})}.

These are nominal design estimates. Production assumes full occupancy
by functioning SRUs, without losses from product rejection or reduced
utilization. The build rate and replication time remain conditional on
the detailed manufacturing and error-recovery schedule. Power estimates
exclude buffer-network dissipation and other unbudgeted support loads.

{\noindent\hangindent=1.5em\hangafter=1 \textbf{Product atoms per nanofactory-day: \(5 \times 10^{21}\).}
Atoms per nanofactory-second \(\times\) 24 hours/day \(\times\) 60 minutes/hour \(\times\) 60
seconds/minute. Chosen to be profitable and achievable. Used as a guide
for other parameters.\par}

{\noindent\hangindent=1.5em\hangafter=1 \textbf{Carbon equivalent product mass per nanofactory-day: 100
milligrams.} Product atoms per nanofactory-day \(\times\) Mass of carbon atom.\par}

{\noindent\hangindent=1.5em\hangafter=1 \textbf{SRUs per die: 805,306,368 =} \textbf{2\(^{14}\) \(\times\)
2\(^{14}\) \(\times\) 3}. Three SRUs have a site size of 0.6 \(\times\) 0.6 \textmu{}m.
2\(^{14}\) \(\times\) 0.6 \textmu{}m \(\approx\) 1 cm. This number facilitates use of \hyperref[glossary:glo-017]{H
trees}.\par}

{\noindent\hangindent=1.5em\hangafter=1 \textbf{Atoms per die-second:} \textbf{805,306,368,000.} SRUs per die \(\times\)
Atoms per fabricator-second\par}

{\noindent\hangindent=1.5em\hangafter=1 \textbf{Atoms per nanofactory-second: \(5.798 \times 10^{16}\).}
Atoms per die-second \(\times\) dies per nanofactory.\par}

{\noindent\hangindent=1.5em\hangafter=1 \textbf{Atoms per fabricator-second: 1,000.} Chosen to be feasible with
early designs.\par}

{\noindent\hangindent=1.5em\hangafter=1 \textbf{Atoms per SRU-second: 1,000.} One fabricator per SRU, so the
same rate as a fabricator.\par}

{\noindent\hangindent=1.5em\hangafter=1 \textbf{SRUs per nanofactory: \(5.8 \times 10^{13}\).}~SRUs per
die \(\times\) dies per nanofactory.\par}

{\noindent\hangindent=1.5em\hangafter=1 \textbf{Actuation power budget per SRU: 1 nW.} See
\hyperref[sru-energy-usage]{Estimating SRU energy usage (Section~\ref*{sru-energy-usage})}.\par}

{\noindent\hangindent=1.5em\hangafter=1 \textbf{Actuation power budget per Nanofactory: 58 kW.} Actuation power
budget per SRU \(\times\) SRUs per nanofactory\par}

{\noindent\hangindent=1.5em\hangafter=1 \textbf{Footprint of an SRU: 500 nm \(\times\) 100 nm.} Driven by internal
design.\par}

{\noindent\hangindent=1.5em\hangafter=1 \textbf{SRU site dimensions: 600 nm \(\times\) 200 nm.} Chosen to hold an SRU
with adequate margin between adjacent SRUs.\par}

{\noindent\hangindent=1.5em\hangafter=1 \textbf{SRU die area: nominal 1 cm\(^{2}\).} A typical laptop
or desktop CPU die area. Actual area is likely to be larger because of
supporting structures on the die.\par}

{\noindent\hangindent=1.5em\hangafter=1 \textbf{SRUs per IC package: 805,306,368.} Same as SRUs per die.\par}

{\noindent\hangindent=1.5em\hangafter=1 \textbf{Board dimensions:} \textbf{450 mm \(\times\) 450 mm.} (18 inch \(\times\) 18 inch)
Common ``large board'' in industry.\par}

{\noindent\hangindent=1.5em\hangafter=1 \textbf{Packages per board: 576.} 24 \(\times\) 24 packages per board. Enough
board area per package.\par}

{\noindent\hangindent=1.5em\hangafter=1 \textbf{Dies per board: 576.} Same as packages per board.\par}

{\noindent\hangindent=1.5em\hangafter=1 \textbf{SRUs per board: \(\mathord{\sim}4.64 \times 10^{11}\).}
(SRUs per package) \(\times\) (packages per board).\par}

{\noindent\hangindent=1.5em\hangafter=1 \textbf{Boards per nanofactory: 125.} Chosen to manufacture
\(\mathord{\sim}5 \times 10^{21}\) product atoms per day,
\(\sim\)100 mg of carbon equivalent product. Number of boards can
be adjusted to produce desired product mass per day.\par}

{\noindent\hangindent=1.5em\hangafter=1 \textbf{Packages per nanofactory: 72,000.} Packages/board \(\times\)
Boards/nanofactory.\par}

{\noindent\hangindent=1.5em\hangafter=1 \textbf{Dies per nanofactory: 72,000.} Same as Packages per nanofactory.\par}

{\noindent\hangindent=1.5em\hangafter=1 \textbf{Actuation power budget per die: 0.805 W.} (Actuation power
budget per SRU) \(\times\) SRUs per die. The power required to move the molecular
machinery in the SRUs on the die.\par}

{\noindent\hangindent=1.5em\hangafter=1 \textbf{Actuation power budget per Board: 464 W.} (Actuation power
budget per die) \(\times\) dies per board\par}

{\noindent\hangindent=1.5em\hangafter=1 \textbf{Voltage on \hyperref[glossary:differential-comb-drive]{differential comb drive}:} 0.19 V. Larger comb drives require less voltage but occupy more space. Lower voltage reduces \hyperref[glossary:waste]{waste} heat. Comb-drive size was increased until the volume budget was exhausted.\par}

{\noindent\hangindent=1.5em\hangafter=1 \textbf{Clock speed: 100 MHz.}~Preliminary analysis supports
feasibility.\par}

{\noindent\hangindent=1.5em\hangafter=1 \textbf{First-order nominal heat per nanofactory: \(\sim\)157
kW.} Based on actuation power budget per nanofactory of 58 kW (2.5 aJ
mechanical work per SRU per \hyperref[glossary:glo-019]{throw}) plus non-recovering capacitive
switching losses; excludes buffer-network dissipation. See
\hyperref[power-required-to-run-the-nanofactory]{Power required to run
the nanofactory (Section~\ref*{power-required-to-run-the-nanofactory})}\par}

{\noindent\hangindent=1.5em\hangafter=1 \textbf{Heat per board: 1,256 W.} Heat per nanofactory / Boards per
nanofactory\par}

{\noindent\hangindent=1.5em\hangafter=1 \textbf{Heat per die:} \textbf{2.18 W.} Heat per nanofactory / Dies per
nanofactory\par}

{\noindent\hangindent=1.5em\hangafter=1 \textbf{Power to cool a nanofactory to 210 K:} \textbf{168 kW.} See
\hyperref[cooling-the-nanofactory]{Cooling the nanofactory (Section~\ref*{cooling-the-nanofactory})}\par}

{\noindent\hangindent=1.5em\hangafter=1 \textbf{Estimated heat + refrigeration electrical power:
\(\sim\)325 kW.} Heat per nanofactory + Power to cool a
nanofactory to 210 K.\par}

{\noindent\hangindent=1.5em\hangafter=1 \textbf{Actuation energy budget per SRU-cycle: 10 aJ.} Actuation power
budget per SRU / Clock speed.\par}

{\noindent\hangindent=1.5em\hangafter=1 \textbf{Differential comb drive throws per clock cycle:} 4\par}

{\noindent\hangindent=1.5em\hangafter=1 \textbf{Actuation energy budget per differential comb drive throw:}
\textbf{\(2.5 \times 10^{-18}\) J.} Actuation energy budget per
SRU-cycle / 4\par}

{\noindent\hangindent=1.5em\hangafter=1 \textbf{Actuation \(k_B T\) budget per differential comb drive
throw at 210 K: 862.} Actuation energy budget per differential comb
drive throw / \(k_B T\)\par}

{\noindent\hangindent=1.5em\hangafter=1 \textbf{Clock cycles per atom:} 10\(^{5}\)\textbf{.}~See
\hyperref[build-rate-and-replication-time-for-an-sru]{Build rate and replication time for an SRU (Section~\ref*{build-rate-and-replication-time-for-an-sru})}\par}

{\noindent\hangindent=1.5em\hangafter=1 \textbf{Atoms per SRU: 100 M.} An approximation derived from early
design work.\par}

{\noindent\hangindent=1.5em\hangafter=1 \textbf{SRU replication time: 10\(^{5}\)
seconds.}~\(\sim\)28 hours. (Atoms per SRU) / (Atoms per
SRU-sec).\par}

{\noindent\hangindent=1.5em\hangafter=1 \textbf{Radiation hit rate per SRU per replication cycle: \(3.0 \times 10^{-6}\).}\par}

{\noindent\hangindent=1.5em\hangafter=1 \textbf{Target failure rate per SRU per replication cycle:
\(10^{-3}\).} Or 0.1\%.\par}

\subsubsection{SRU Concept}\label{sru-concept}

\textbf{SRU}: \textbf{S}imple \textbf{R}eplicating \textbf{U}nit

An SRU sits on the silicon surface astride six contact pillars. The
proposed SRU is 500 nm \(\times\) 100 nm \(\times\) 60 nm. The footprint of the SRU on the
silicon surface is 500 nm \(\times\) 100 nm. The parent SRU extrudes a daughter
SRU upwards through a fluid-tight seal on the 500 nm \(\times\) 100 nm face. The
extrusion port on the parent is 100 nm \(\times\) 60 nm, allowing it to fit
easily on the 500 nm \(\times\) 100 nm face. The parent sits on three pairs of
contact pillars, six contact pillars in all. These contact pillars
provide power, \hyperref[glossary:ground]{ground}, and four 100 MHz broadcast instruction signals.
Beneath the contact pillars is the surface of the silicon die.

\begin{figure}[htbp]
  \centering
  \hypertarget{fig:003-cartoon-of-a-fabricator-showing-inputs-and-outputs}{}
  \includegraphics[width=0.8\linewidth]{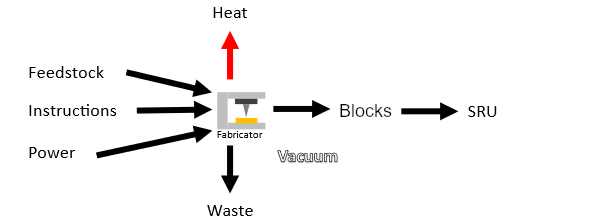}
  \caption{Conceptual fabricator inputs and outputs. Feedstock, instructions,
    and power support the manufacture of AP Blocks in vacuum, with heat
    and waste as outputs. The blocks are assembled into an SRU.}
  \label{fig:fabricator-inputs-outputs}
\end{figure}

Figure~\ref{fig:fabricator-inputs-outputs} shows an icon for a fabricator
with its inputs (feedstock,
instructions, power) and outputs (heat, waste, AP Blocks). The icon for
the fabricator is reminiscent of a macroscopic scanning probe microscope
shrunk to \(\sim\)100 nm. The SRU has an \hyperref[glossary:sru-fabricator]{SRU fabricator} as an
internal subsystem. The SRU fabricator wields four positionally
controlled molecular tools in vacuum, which it uses to mechanosynthesize atomically
precise blocks called (very creatively) Atomically Precise Blocks, or AP Blocks. The
SRU fabricator is both made from AP Blocks and manufactures AP Blocks.
The SRU as a whole is likewise assembled from AP Blocks. The SRU can
assemble the AP Blocks that the SRU fabricator makes. A simplified
mental model of an AP Block is a very small atomically precise LEGO
brick.

\subsubsection{SRUs on a die}\label{srus-on-a-die}

\begin{figure}[htbp]
  \centering
  \hypertarget{fig:004-a-silicon-surface-with-one-icon-for-an-sru-on-it}{}
  \includegraphics[width=\linewidth]{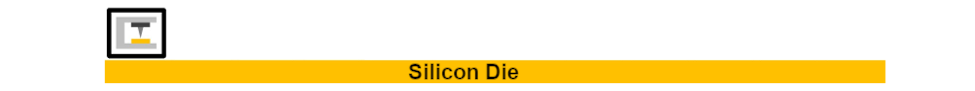}
  \caption{Initialization of a silicon die with a single SRU. The black
    rectangle represents the vacuum-tight shell surrounding its fabricator.
    The die provides the support environment for subsequent replication;
    the schematic is not to scale.}
  \label{fig:sru-on-die}
\end{figure}

Figure~\ref{fig:sru-on-die} shows one SRU on a silicon die immersed in
feedstock. The icon for an SRU is the icon for a fabricator inside a
black rectangle that symbolizes the vacuum tight shell.

The silicon die in the cartoon is shown following its initialization
with a single SRU.

Once the first SRU has been attached to the die surface, scale up
proceeds by self-replication of the population of SRUs on the die
surface. This population starts with one SRU and increases by doubling
the number of SRUs at each replication cycle.

The first replication cycle starts when broadcast instructions to the
first SRU instruct it to manufacture and extrude a daughter SRU, which
it attaches to a site on the die surface adjacent to itself. At the end
of the first replication cycle there are two SRUs attached to two sites
on the die surface. In the second replication cycle these two SRUs
produce two daughter SRUs that are then attached to sites on the die
surface, for a total population at the end of the cycle of four SRUs. In
the third replication cycle these four SRUs produce four daughters,
bringing the total population to eight SRUs. Subsequent cycles continue
this pattern, increasing the total population to 16, 32, 64, 128, and so
forth. When
necessary, daughter SRUs are passed \hyperref[glossary:glo-013]{hand-over-hand} from one parent SRU
to the next parent SRU on the die surface until the daughter SRUs can be
attached to unoccupied (open) sites on the die surface. With a
10\(^{5}\) second (\(\sim\)28 hour) SRU replication
period and allowing for transportation overhead of daughter SRUs to the
edge of the growth area, covering a die with SRUs might require a little
more than one month. When the die is full (all sites are occupied),
replication stops. Once the first die is full there will be more than
enough SRUs to seed additional dies, which could then be populated in
the same manner. Scale-up proceeds by populating the first die and then
using that first die to manufacture additional SRUs that can be used to
populate additional dies. Each die and its supporting environment are
manufactured by existing conventional technology, while SRUs manufacture
more SRUs using atomically precise mechanosynthesis.

\begin{figure}[htbp]
  \centering
  \hypertarget{fig:005-a-cartoon-of-a-series-of-silicon-surfaces-the-first-surface-with-one-sru}{}
  \includegraphics[width=0.9\linewidth]{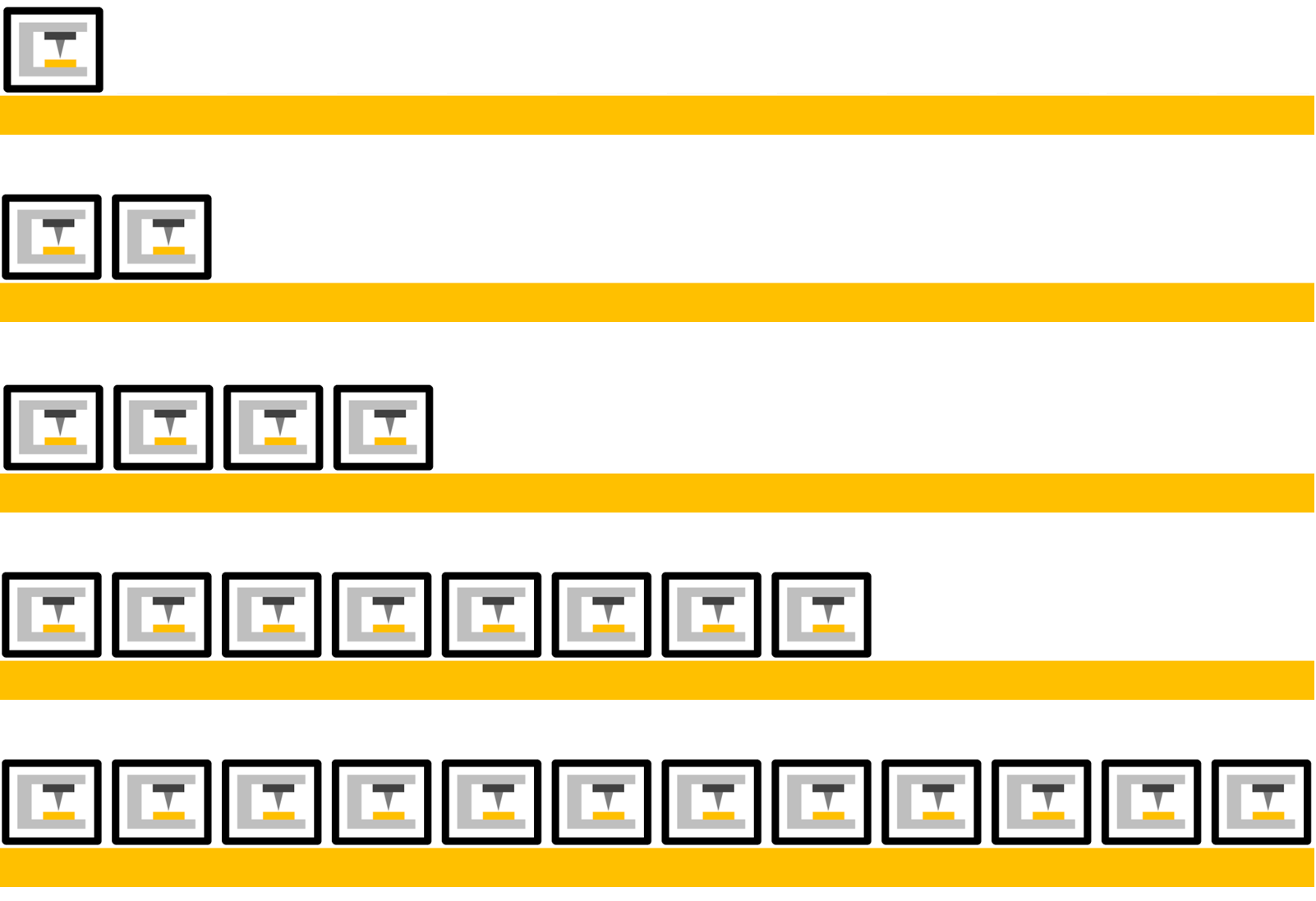}
  \caption{Schematic population growth of SRUs on a silicon die. Replication
    expands the population from one SRU toward full site occupancy.
    The final row illustrates occupancy of the depicted region rather
    than an additional exact population doubling. Not to scale.}
  \label{fig:sru-population-growth}
\end{figure}

Figure~\ref{fig:sru-population-growth} schematically shows the growth of
the SRU population on the silicon die toward full site occupancy.

The rest of this paper addresses the major issues raised by this brief description and explores risks, mitigation strategies, and opportunities.

\subsection{Internal conceptual
structure}\label{internal-conceptual-structure}

In this section we further define the internal conceptual structure of
the SRU.

\subsubsection{Mechanosynthesis}\label{mechanosynthesis}

We define \emph{mechanosynthesis}\footnote{Drexler's definition
  \cite{REF005} of mechanosynthesis was ``chemical synthesis controlled
  by mechanical systems operating with atomic-scale precision, enabling
  direct positional selection of reaction sites''.} as a method of
manufacturing atomically precise products that uses positionally
controlled molecular tools, particularly including \hyperref[glossary:glo-022]{radicals} and other
reactive species, in an inert environment. In this paper we use
mechanosynthesis exclusively for the manufacture of AP Blocks from the
elements H, B, C, N, O, Si, Ge and Pt. See
\hyperref[mechanosynthesis-can-make-ap-blocks]{Mechanosynthesis can make
AP Blocks (Section~\ref*{mechanosynthesis-can-make-ap-blocks})}.

AP Blocks and assemblies of AP Blocks are atomically precise products
that are within the scope of this paper. Other methods of making
atomically precise products are outside its scope, though obviously of
great importance.

\subsubsection{SRU fabricators}\label{sru-fabricators}

\hypertarget{fig:006-cartoon-of-a-fabricator}{}
The fabricator inputs and outputs are shown in
Figure~\ref{fig:fabricator-inputs-outputs}.

We then define the baseline SRU fabricator as a subsystem in the SRU
that is 100 nm \(\times\) 100 nm \(\times\) 60 nm in size, and which can carry out
mechanosynthesis when embedded in a support environment that can:

\begin{enumerate}
  \tightlist
\def\labelenumi{\roman{enumi})}
\item
  Provide vacuum
\item
  Provide instructions, primarily on how to position a set of molecular
  tools
\item
  Provide power
\item
  Provide feedstock
\item
  Remove waste materials
\item
  Remove and assemble AP Blocks
\end{enumerate}

The baseline SRU fabricator uses four \hyperref[glossary:stewart-platform]{Stewart platforms} to provide \hyperref[glossary:6dof]{six-degree-of-freedom} control for each of four independently controlled
molecular tools. The four Stewart platforms can pick up and put down
individual molecular tools as they are needed while they build an
atomically precise structure, much as two cooperating machinists might
pick up and put down tools with their four hands while building a
machine. These Stewart platforms also perform miscellaneous other
mechanical functions.

\subsubsection{AP Blocks}\label{ap-blocks}

\protect\phantomsection\label{_APM_Blocks_1}{}Fabricators make
Atomically Precise Blocks, also known as \textbf{AP Blocks} or just
``blocks'' when context makes it clear what we are referring to.

Baseline AP Blocks:

\begin{enumerate}
  \tightlist
\def\labelenumi{\alph{enumi})}
\item
  Are made from the elements H, B, C, N, O, Si, Ge, Pt.
\item
  Have 1,000 atoms or fewer
\item
  Are smaller than 15 nm in any dimension
\item
  Are rigid -- no gases or liquids
\end{enumerate}

The specific limits we have chosen are less significant than the fact
that AP Blocks \emph{\textbf{have}} limits. By imposing limits on the
element palette, atom count, linear size, and type of structures an SRU
fabricator can make, we can factor the problem of designing and building
the first SRU into two largely independent problems: (1) designing the
SRU from a specified class of AP Blocks and (2) physically \hyperref[glossary:glo-005]{bootstrapping}
the first SRU by building and assembling all the AP Blocks required for
that first SRU.

If an SRU is assembled from AP Blocks, and AP Blocks are a relatively
simple class of objects that can be manufactured by an SRU fabricator,
then the problem of \hyperref[glossary:glo-004]{parts closure} for an SRU has been converted into a
design problem: design an SRU from AP Blocks. If an SRU is designed from AP Blocks, any AP Block can be made by the
SRU, and the SRU can assemble AP Blocks, then an SRU can make another
SRU of the same design.

\subsubsection{Bootstrapping, workstations and
fabricators}\label{bootstrapping-workstations-and-fabricators}

Bootstrapping consists of making and assembling all the AP Blocks for
the first SRU. As the first SRU does not have the services of an
already-existing SRU to manufacture and assemble the AP Blocks, we must
have some other ``bootstrap'' method of making this first SRU. We do
this by making all the AP Blocks for an SRU using a ``workstation
fabricator'' and then assembling the resulting blocks with the
workstation probe. See also \hyperref[ap-blocks-and-fabricators]{AP
Blocks and Fabricators (Section~\ref*{ap-blocks-and-fabricators})}.

\paragraph{Definition of
``Workstation''}\label{definition-of-workstation}

\begin{figure}[htbp]
  \centering
  \hypertarget{fig:007-a-cartoon-of-a-workstation-on-the-left-making-simple-apm-blocks-an-arrow}{}
  \includegraphics[width=\linewidth]{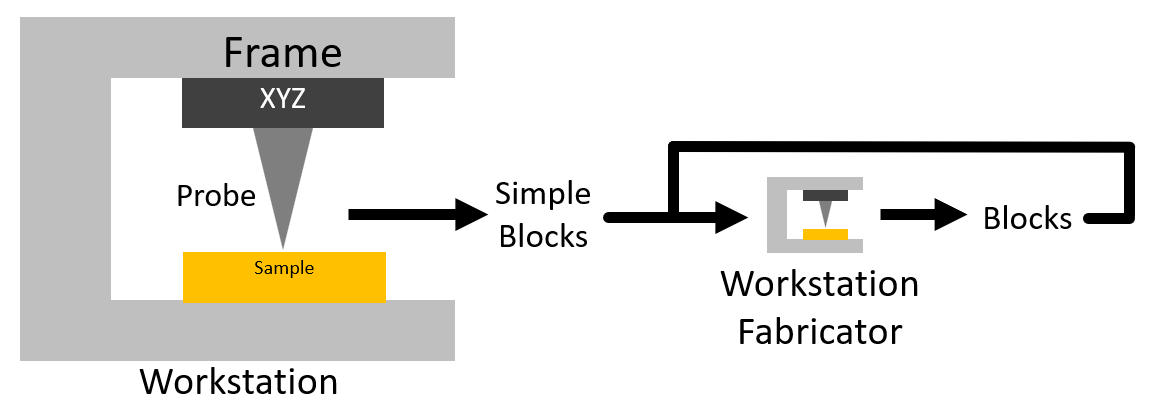}
  \caption{Bootstrapping a workstation fabricator from simple AP Blocks.
    The workstation makes and assembles the initial blocks into a
    workstation fabricator, which then manufactures further AP Blocks.}
  \label{fig:workstation-bootstrap}
\end{figure}

Figure~\ref{fig:workstation-bootstrap} illustrates the relationship
between a ``workstation'' and a ``workstation fabricator''.

A ``workstation'' is an advanced scanning probe microscope with
enhancements to facilitate mechanosynthesis \cite{REF038,REF039,REF057,REF147}.

A ``workstation fabricator'' is a fabricator that resides within the
workstation. The AP Blocks used for a workstation fabricator might be
simpler than those used in the SRU fabricator. The AP Blocks from which
the workstation fabricator is assembled must be made directly by the
workstation. Assembly of the workstation fabricator is also done
directly by the workstation.

The SRU fabricator, as a subsystem of the SRU, is made by assembling AP
Blocks. The workstation fabricator is not a subsystem of the SRU. The
workstation fabricator has different requirements than the SRU
fabricator. The SRU fabricator must make all the AP Blocks for an SRU
within the 10\(^{5}\) second (\(\sim\)28 hour)
replication cycle of an SRU. The workstation fabricator must make all
the AP Blocks for the first SRU within an ``acceptable'' bootstrap
period, likely measured in months, and preferably not many months. That
is, the workstation fabricator could be 100 times slower and could also
be less reliable, as rejecting a higher percentage of AP Blocks because
of imperfections during their mechanosynthesis is tolerable during the
bootstrap of the first SRU.

The baseline SRU fabricator wields four molecular tools with six degrees
of freedom each. This should be sufficient for the timely
mechanosynthesis of all the AP Blocks for the SRU. One line of argument
supporting this hypothesis is that wielding four tools with six degrees
of freedom each was sufficient for all the reactions in \emph{A Minimal
Toolset for Positional Diamond Mechanosynthesis} \cite{REF009}. By
contrast, the workstation fabricator can wield only one tool at a time.
While this should be sufficient, more time would be spent positioning
jigs, exchanging tools, and the like. It takes longer to build anything
if you only have one arm.

The workstation fabricator itself is assembled from \hyperref[glossary:bootstrap-ap-blocks]{bootstrap AP Blocks}
(or simple AP Blocks or simple blocks). Bootstrap AP Blocks might be a
subset of AP Blocks that are deliberately designed to be more limited in
size, element types, and design complexity. We might, for example,
limit bootstrap AP Blocks to 200 atoms, restrict them to a subset of our
\hyperref[glossary:baseline-palette]{baseline palette} (possibly just H, C and Ge) or impose design
restrictions because of the limited capabilities of the workstation and
the workstation fabricator. A future paper will focus on the design of
the workstation fabricator and the nature of bootstrap AP Blocks. In
this paper, we assume the workstation fabricator has been developed,
that it can make blocks as specified, and that the blocks it makes can
be assembled by the workstation.

The limitations on bootstrap AP Blocks arise because they must be
manufactured directly by the workstation, which can wield only one
molecular tool at a time in X, Y, and Z. While the workstation
fabricator can more rapidly manufacture bootstrap AP Blocks, we must
first bootstrap the workstation fabricator itself by building and
assembling bootstrap AP Blocks using only the workstation. Once we have
successfully bootstrapped the first workstation fabricator, we can use
it to more rapidly build bootstrap AP Blocks for the second and
succeeding workstation fabricators. However, all workstation fabricators
must still be assembled using the workstation probe. That is, the
workstation fabricator, while having achieved parts closure and many of
the benefits of replication by virtue of being able to make the
bootstrap AP Blocks from which it itself is made, is not yet able to
achieve all the benefits of a fully self-replicating manufacturing
system. For that, we must manufacture the first SRU and support its
successful replication.

Any reasonably well defined and limited class of AP Blocks which is in
fact compatible with the successful design of an SRU would (a) let us
address the parts closure problem and (b) let us deal with the bootstrap
problem for an SRU by making and assembling the AP Blocks for the first
SRU by special means, and then having the first SRU and succeeding SRUs
make and assemble the AP Blocks for all following SRUs.

The focus of this paper is on the SRU, its design and functioning. We
only briefly mention the bootstrapping process for manufacturing the
first SRU. For a 2008 perspective on what a molecular workstation or a
workstation fabricator might look like, the reader is referred to
\cite{REF011,REF038,REF039}.
More recent work is \cite{REF057,REF059,REF072,REF086}.

Most manufactured products would benefit from being assembled from AP
Blocks. A few that would be of immense value are: (a) computers, (b)
medical nanorobots, and (c) nanofactories.

See \hyperref[the-simple-replicating-unit-or-sru]{The Simple Replicating
Unit or SRU (Section~\ref*{the-simple-replicating-unit-or-sru})} for a more detailed discussion of the SRU.

In the following sections we examine the physical structure of the SRU
and its support environment and examine the logical assumptions which
result in that physical structure.

\subsection{Why diamondoid?}\label{why-diamondoid}

\subsubsection{Diamond is the best for making almost
anything}\label{diamond-is-the-best-for-making-almost-anything}

Of particular interest in the work of Drexler is the focus on diamond
and ``diamondoid'' materials.\footnote{As defined in Nanosystems
  \cite{REF005}, diamondoid structures are ``\ldots strong, stiff structures
  containing dense, three dimensional networks of \hyperref[glossary:glo-030]{covalent bonds}, formed
  chiefly from first and second row atoms with a valence of three or
  more. Many of the most useful diamondoid structures will in fact be
  rich in tetrahedrally coordinated carbon.'' Materials made from B, C and N have particularly high tensile strength;
  examples include diamond, \hyperref[glossary:lonsdaleite]{lonsdaleite}, \hyperref[glossary:glo-021]{graphene}, \hyperref[glossary:swnt]{SWNTs}, and boron
  nitride variants thereof.} Diamond is a materials scientist's dream
come true, with properties that are the best or close to the best in
many categories as shown in Table~\ref{tab:diamond-properties} \cite{REF029,REF030}.
Bending experiments on diamond nanoneedles, interpreted using finite-element modeling, indicate local tensile stresses at fracture up to 125 GPa \cite{REF081}.
The table lists a supplier-reported dielectric strength of 1 V/nm. The calculated intrinsic breakdown field of bulk diamond is approximately 2.4 V/nm \cite{REF074}. ``Diamondoid'' is a natural
extension of ``diamond'' that includes more elements.

\begin{table}[htbp]
\centering
\setlength{\belowcaptionskip}{6pt}
\caption{Selected properties of diamond \cite{REF029,REF030}.}
\label{tab:diamond-properties}
\small
\setlength{\tabcolsep}{4pt}
\renewcommand{\arraystretch}{1.15}
\begin{tabular}{@{}l|r|l@{}}
\hline
\textbf{Property} &
\textbf{Value} &
\textbf{Units} \\\hline
Hardness & 10,000 & kgf/mm$^{2}$ \\\hline
Strength, tensile & $>1.2$ & GPa \\\hline
Strength, compressive & $>110$ & GPa \\\hline
Sound velocity & 18,000 & m/s \\\hline
Density & 3.52 & g/cm$^{3}$ \\\hline
Young's modulus & 1220 & GPa \\\hline
Poisson's ratio & 0.2 & Dimensionless \\\hline
Thermal expansion coefficient & 0.0000011 & /K \\\hline
Thermal conductivity & 20.0 & W/(cm\(\cdot\)K) \\\hline
Thermal shock parameter & 30,000,000 & W/m \\\hline
Debye temperature & 2,200 & K \\\hline
\hyperref[glossary:glo-040]{Dielectric constant} & 5.7 & Dimensionless \\\hline
Dielectric strength & 10,000,000 & V/cm \\\hline
Electron mobility & 2,200 & cm\(^{2}\)/(V\(\cdot\)s) \\\hline
Hole mobility & 1,600 & cm\(^{2}\)/(V\(\cdot\)s) \\\hline
Electron saturated velocity & 27,000,000 & cm/s \\\hline
Hole saturated velocity & 10,000,000 & cm/s \\\hline
Electron affinity & small and negative on H-\((111)\) surface &  eV\\\hline
Bandgap & 5.45 & eV \\\hline
Resistivity & $10^{13}$ - $10^{16}$ & Ohm-cm \\\hline
\end{tabular}
\end{table}

The ability to manufacture diamondoid products, to shape them in
atomically precise detail, and to terminate their surfaces with the
desired elements would be enormously valuable. Immensely powerful
molecular computers \cite{REF001,REF002,REF005,REF016,REF052,REF064}
and medical nanorobots able to heal and cure in cases that would today
be considered hopeless \cite{REF007} would all become feasible.

\subsubsection{Diamondoid is more than
diamond}\label{diamondoid-is-more-than-diamond}

The term ``diamondoid'' includes a broader class of atomically precise
structures than just diamond. It includes ``strong, stiff structures
containing dense, three dimensional networks of covalent bonds, formed
chiefly from first and second row atoms with a valence of three or
more'' \cite{REF005}. In this paper, ``diamondoid'' includes strong,
stiff, atomically precise structures containing dense networks of
covalent bonds, including graphene structures and carbon nanotubes.
This usage includes AP Blocks
made from H, B, C, N, O, Si, Ge, and Pt. While Pt is not generally
considered ``diamondoid'', we include it for convenience in terminology
to avoid frequent references to ``diamondoid and Pt''. In the SRU, Pt is
primarily used for its catalytic properties, rather than being used for
structural purposes. In more general usage, ``diamondoid'' may also
include other elements. It is worth emphasizing that mechanosynthesis
is applicable to almost the entire periodic table,
including metals such
as Pt. 
Even noble-gas atoms can be positioned individually at cryogenic temperatures
\cite{EiglerSchweizer1990}.

\subsubsection{Mechanosynthesis can make AP
Blocks}\label{mechanosynthesis-can-make-ap-blocks}

\emph{Mechanosynthesis} is a method of manufacturing atomically precise
products that uses positionally controlled molecular tools, particularly
including radicals and other reactive species in an inert environment
(see \hyperref[mechanosynthesis]{Mechanosynthesis (Section~\ref*{mechanosynthesis})}). We focus on the
mechanosynthesis of atomically precise AP Blocks made from our baseline
palette. We start by focusing on that subset of diamondoid structures
known as diamond.

\hyperref[glossary:cvd]{Chemical vapor deposition} (CVD), which relies heavily on radical
chemistry within a reduced-pressure reaction chamber, shows experimentally that radical
chemistry can be used to synthesize diamond. In the CVD process,
hydrocarbons like methane are introduced into a reduced-pressure reaction chamber alongside
hydrogen gas. Energy is applied to this mix to form radicals, for example by creating
a plasma.

While CVD demonstrates the ability to synthesize diamond, it does not
demonstrate the atomically precise control required to assemble specific
desired structures. CVD has a large random component that makes the
synthesis of any particular specified diamond structure improbable.

Reactive molecular tools are at the heart of mechanosynthesis in a
manner analogous to the highly reactive species that drive CVD. For
example, methane dissociates into \(\bullet\)CH\(_{3}\) and other radical species, which
are the building blocks for diamond formation. These radicals facilitate
the attachment of carbon atoms to the diamond lattice \cite{REF008}. By
positionally controlling the highly reactive species, we can reduce and
possibly eliminate the randomness in the synthetic process.

Mechanosynthesis can in principle employ positionally controlled reactive
species beyond those used in diamond CVD. Here, we focus on
mechanosynthesis of a subset of the elements, and radicals thereof. Radicals of H, B, C, N, O, Si, Ge, and
Pt can all come into play in the mechanosynthesis of AP Blocks.

While any inert environment could in principle be used (such as He or
Ne), and possibly semi-inert environments (such as N\(_{2}\)), the baseline
fabricator uses vacuum, which simplifies the analysis and clarifies the
concepts. The baseline also uses only eight elements, rigid structures,
and limited size. The mechanosynthetic approach should be extensible
beyond the baseline palette and beyond diamond and diamondoid
structures. How far it might be extended we leave to the future.

The use of positionally controlled reactive molecular tools in vacuum to
synthesize diamond and its seemingly infinite and enormously valuable
variants would seem to be an attractive route to ``arrange the atoms one
by one the way we want them'' \cite{REF003}. Computational and
experimental work support the hypothesis that mechanosynthesis is
feasible and could be used to make a truly vast range of atomically
precise diamondoid products of our 
choosing \cite{REF005,REF009,REF038,REF039,REF059,REF060,REF062,REF063,REF072,REF090,REF146,REF147}.

\subsubsection{The 20 picometer
requirement}\label{the-20-picometer-requirement}

If positionally controlled molecular tools can be positioned to within
20 pm, it should be sufficient to reliably synthesize a very wide range
of stable diamondoid structures. While many mechanosynthetic reactions
could be reliably carried out by molecular tools positioned with accuracies of 50 or even 100 pm, it is expected that there will be reactions
of interest that might be unreliable when carried out with these reduced
accuracies. Reference~\cite{REF044} reports positional tolerances of approximately 65.87 pm and 53.77 pm for placing a dimer at the global-minimum two-dimer configuration (GM2) while avoiding the nearest
\hyperref[glossary:glo-033]{transition state}. Figure 8 of \cite{REF044} also shows a smaller distance of 20.24 pm
between \hyperref[glossary:lm2-2]{LM2-2} and that transition state. We therefore adopt 20 pm as a
conservative baseline intended to accommodate unusually demanding
structures, including purposeful construction near closely spaced
transition boundaries.

\subsubsection{The reason for screw
drives}\label{the-reason-for-screw-drives}

Having adopted mechanosynthesis, which fundamentally depends on positionally
controlled molecular tools, and a baseline positional accuracy for those
tools of 20 pm, we use \hyperref[glossary:glo-014]{screw drives} to achieve
that accuracy. While screw drives are only one of many methods of achieving
positional control, for purposes of simplicity and expositional clarity
we have adopted screw drives as sufficient, relatively simple to design,
and easy to explain. Other methods are left as either mitigations or
opportunities.

\subsubsection{Advantages of
mechanosynthesis}\label{advantages-of-mechanosynthesis}

Mechanosynthesis, the use of positionally controlled molecular tools
(including radicals) in an inert environment such as vacuum, is an
approach to synthesizing diamondoid products with the desired atomically
precise control over the synthesis process while also addressing several
system level issues. If we assume radicals are necessary to synthesize
diamondoid structures, then it would seem difficult to use \hyperref[glossary:glo-028]{self-assembly}
or solution-based methods without creating uncontrolled radical-radical
interactions. Radicals in solution would react with each other, with
other chemicals in solution and with the solvent in an uncontrolled
fashion.

There are alternatives to mechanosynthesis for the synthesis of diamond.
For example, it is possible to dissolve carbon at high temperatures and
pressures in metals or use detonation methods. If we use these methods,
the necessary control of the synthetic process becomes problematic. If
we do not use radicals, then the synthetic routes become more limited
and complex, and the range of products appears to fall far short of what
we desire. Diels--Alder and related reactions offer the possibility of
synthesizing at least some range of hydrocarbon structures in solution,
but the range of possible products appears to fall astronomically short
of the goal.

We also impose the system constraint that a small atomically precise
system be able to manufacture another small atomically precise system.
We are excluding from our solution space those system proposals that
require large and expensive systems to manufacture small and atomically
precise systems. That is, we wish to avoid the current situation in the
semiconductor industry where new fabs each cost tens of billions of
dollars.

Given our current state of knowledge, the open path towards the goal is
through positionally controlled molecular tools that use radicals: that
is, through mechanosynthesis.

\subsection{Requirements for
feedstock}\label{requirements-for-feedstock}

The system design proposed herein requires liquid feedstock, or at least
non-solid feedstock. Earlier proposals (unpublished) using solid
feedstock were both more complex and more difficult to bootstrap. Liquid
feedstock systems can be much simpler. Having once decided on liquid
feedstock, we are then left with the selection of specific feedstock
molecules. We want the lowest temperature consistent with other
requirements, as lower temperatures result in lower error rates from
\hyperref[glossary:glo-038]{thermal noise}. The melting points of individual candidate low
temperature feedstock molecules, such as methane, diborane, nitrogen,
oxygen, silane, and germane, are all at least 15 K below 125 K.
However, we also require that the feedstock mixture remain stable as a
mixture both at its operating temperature and during any earlier
processing, possibly at higher temperatures. The inclusion of oxygen is
problematic in this regard, as it reacts with most of the other
components. System designs that keep feedstock molecules separated from
each other are again more complex and difficult to bootstrap. It would
also be highly desirable if the feedstock did not impose significant
safety issues for handling. Diborane, for example, is one of the most
dangerous industrial gases. Exposure limits are measured in parts per
billion. Handling exposes personnel to undesirable risks. Severe injury
may not become apparent until hours after exposure.

It would also be desirable to avoid gases at the chosen operating
temperature, as we both wish to avoid elevated operating pressures and
also to maintain high volumetric concentrations to maintain intake rates
and simplify binding site design.

Although the baseline temperature of 210 K, rather than the approximately 125 K discussed above, significantly increases error rates, low temperatures limit the pool of possible
liquid feedstock molecules, while higher temperatures expand that pool,
simplifying resolution of the issues outlined above. These
considerations led to the current baseline feedstock (see
\hyperref[molecular-composition-of-the-feedstock]{Molecular composition
of the feedstock (Section~\ref*{molecular-composition-of-the-feedstock})}) and operating temperature. A final determination that
210 K allows an acceptable compromise between competing issues awaits a
more complete system design, including specification of all relevant
\hyperref[glossary:glo-011]{reaction sequences} and analysis of their error rates. The current
baseline allows further design and analysis to move forward.

\subsection{Molecular Tools}\label{molecular-tools}

Freitas and Merkle \cite{REF009} proposed a set of nine positionally
controlled radical molecular tools that could synthesize a subset of
diamondoid structures and the self-same set of radical molecular tools
from feedstock molecules in a vacuum environment, thus laying the
groundwork for the present proposal.

It is important to understand, first, that the reactions proposed in~\cite{REF009}
(see the example in Section~\ref{a-short-reaction-sequence}) do not take place in solution but instead take place
in \hyperref[glossary:glo-050]{Ultra High Vacuum} (UHV). Many of the highly reactive radicals used in
the reaction sequences could immediately react with solvent molecules if
these reactions took place in solution. Therefore, the proposal is to
\emph{not} use radicals in solution. If there is no solvent, the
radicals cannot react with the (non-existent) solvent.

Second, these reactions use positionally controlled molecular tools. At
a minimum, the molecular tools must always be controlled in their X, Y
and Z positions, and at least held rigidly in roll, pitch and yaw. The
highly reactive molecular tools cannot be allowed to contact each other
or any surface except when this is explicitly called for by the reaction
sequence. The \hyperref[glossary:habst]{HAbst} tool, for example, was deliberately chosen to be one
of the most highly reactive molecular species in existence. It must be
held and positioned carefully, just as a hot soldering iron must be held
and positioned carefully.

\Needspace{12\baselineskip}
\subsubsection{Terminology for molecular
tools}\label{terminology-for-molecular-tools}

\begin{figure}[htbp]
  \centering
  \hypertarget{fig:009-molecular-structure-of-a-eao-ge-c2-molecule}{}
  \includegraphics[width=1.2in]{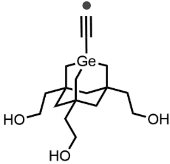}
  \caption{Molecular structure of EAOGe-C2\(\bullet\), with an
    \hyperref[glossary:adamantane]{adamantane} core, ethene legs, oxygen feet, and a germanium bridgehead
    bonded to a C2 radical \cite{REF059,REF072}.}
  \label{fig:eaoge-c2}
\end{figure}

Some clarifications in terminology are helpful. When names were
proposed, molecular tools had specific functions and were to be
``charged'' and ``discharged'' \cite{REF009}. \hyperref[glossary:hdon]{HDon} donated hydrogen and
was in either a charged state (with hydrogen) or discharged state
(without hydrogen). Experience has generated new uses for old tools.
Having a single name for two specific molecular tip structures and
distinguishing between them by calling them ``charged'' and
``discharged'' has proven less flexible and more cumbersome in cases
other than those for which they had originally been envisaged. This has
led to a preference for naming tools based on their structure, rather
than their function. For example, the term EAOGe-C2\(\bullet\) has been used
recently to refer to a specific molecule with \textbf{E}thene legs, an
\textbf{A}damantane core, \textbf{O}xygen feet, and a \textbf{Ge}rmanium
\hyperref[glossary:glo-031]{bridgehead}
bonded to a \textbf{C2} radical (Figure~\ref{fig:eaoge-c2}) \cite{REF059,REF072}. This
convention is appropriate for molecules with feet and legs but is less
applicable when referring to molecular tools that lack feet and legs, as
in both the SRU and the fabricator. It also sidesteps the fact that we
need a name that refers to the molecular tip structure even if the
supporting structure might change. That is, ``a'' molecular tool is
actually a class of structures all of which have the same structure for
the tip of the molecular tool, but need have little if anything in
common for parts of the molecular structure more than a few bond lengths
from the tip.

We update the earlier terminology by adopting the convention that the
name of a molecular tool specifies one and only one molecular structure
at the tooltip. One name, one tooltip structure. The charged and discharged states of a tool are subsumed under the more general concept of
a tool having a payload, as in \hyperref[glossary:gerad]{GeRad}, \hyperref[glossary:gerad-h]{GeRad-H}, \hyperref[glossary:gerad-ch2]{GeRad-CH2}, GeRad-CC, or
GeRad-CC-H. In this way, the state of a base tool plus payload (if any)
can be specified in a way which is both more flexible and more easily
understood. We define four base tools: AdamRad, SiRad, GeRad, and HAbst.
These names are chosen to create the minimal disruption to existing
naming conventions while still complying with the ``one name, one
tooltip structure'' requirement. A purist might argue that HAbst should
be named AdamRad-CC, but in deference to its widespread use we retain
this name to specify the same structure as AdamRad-CC. The
``discharged'' HAbst is called HAbst-H or AdamRad-CC-H. Referring to the
charged and discharged states is deprecated usage.

Even though each name refers to one tooltip structure, it's worth noting
that each name refers to a class of molecular structures. The base of
the tool is not specified by the name, only the tooltip. In the case of
EAOGe-C2\(\bullet\), the name refers to the entire molecule including the base.
EAOGe-C2\(\bullet\) is included in the class of molecular tools called GeRad-CC.
That is, the structure of the tool beyond the tip is not part of our
naming system; what is included is the tooltip, which is an adamantane
with a substitutional germanium at the bridgehead carbon and two carbons
bonded to that bridgehead germanium.

The resulting names and usage are tabulated in Table~\ref{tab:tool-nomenclature}. HDon
now refers specifically to GeRad-H, previously called the charged HDon
tool. What was previously called the discharged HDon tool is called
GeRad. HDon should not be used to refer to GeRad. HTrans refers
specifically to HAbst-H(GeRad), previously called the charged HTrans
tool, and not to anything else. What was previously called the
discharged HTrans tool is now called HAbst-GeRad, more clearly showing
its composition. The name HAbst now refers to exactly one tooltip
molecular structure: AdamRad-CC.

\hypertarget{tab:006-new-name-s-former-nametooltip-structuregerad-hgerad-hhdon-charged-deprec}{}
\begin{longtable}[]{@{}
  >{\raggedright\arraybackslash}p{(\linewidth - 4\tabcolsep - 2\arrayrulewidth) * \real{0.2350}}|
  >{\raggedright\arraybackslash}p{(\linewidth - 4\tabcolsep - 2\arrayrulewidth) * \real{0.2564}}|
  >{\raggedright\arraybackslash}p{(\linewidth - 4\tabcolsep - 2\arrayrulewidth) * \real{0.5085}}@{}}
\caption{Molecular tool nomenclature and corresponding tooltip structures.}
\label{tab:tool-nomenclature}\\\hline
\textbf{New name(s)} & \textbf{Former name} & \textbf{Tooltip structure} \\\hline
\endfirsthead
\multicolumn{3}{c}{Table \thetable\ (continued)}\\\hline
\textbf{New name(s)} & \textbf{Former name} & \textbf{Tooltip structure} \\\hline
\endhead
\multicolumn{3}{r}{\small\itshape Continued on next page}\\
\endfoot
\endlastfoot
\begin{minipage}[t]{\linewidth}\raggedright
\textbf{GeRad-H\\
}\strut
\end{minipage} & \begin{minipage}[t]{\linewidth}\raggedright
GeRad-H

HDon (charged)\\
(deprecated)\strut
\end{minipage} &
1-germaadamantane;
\hypertarget{img:010-1-germaadamantane}{}\cellimage[width=1.1259in]{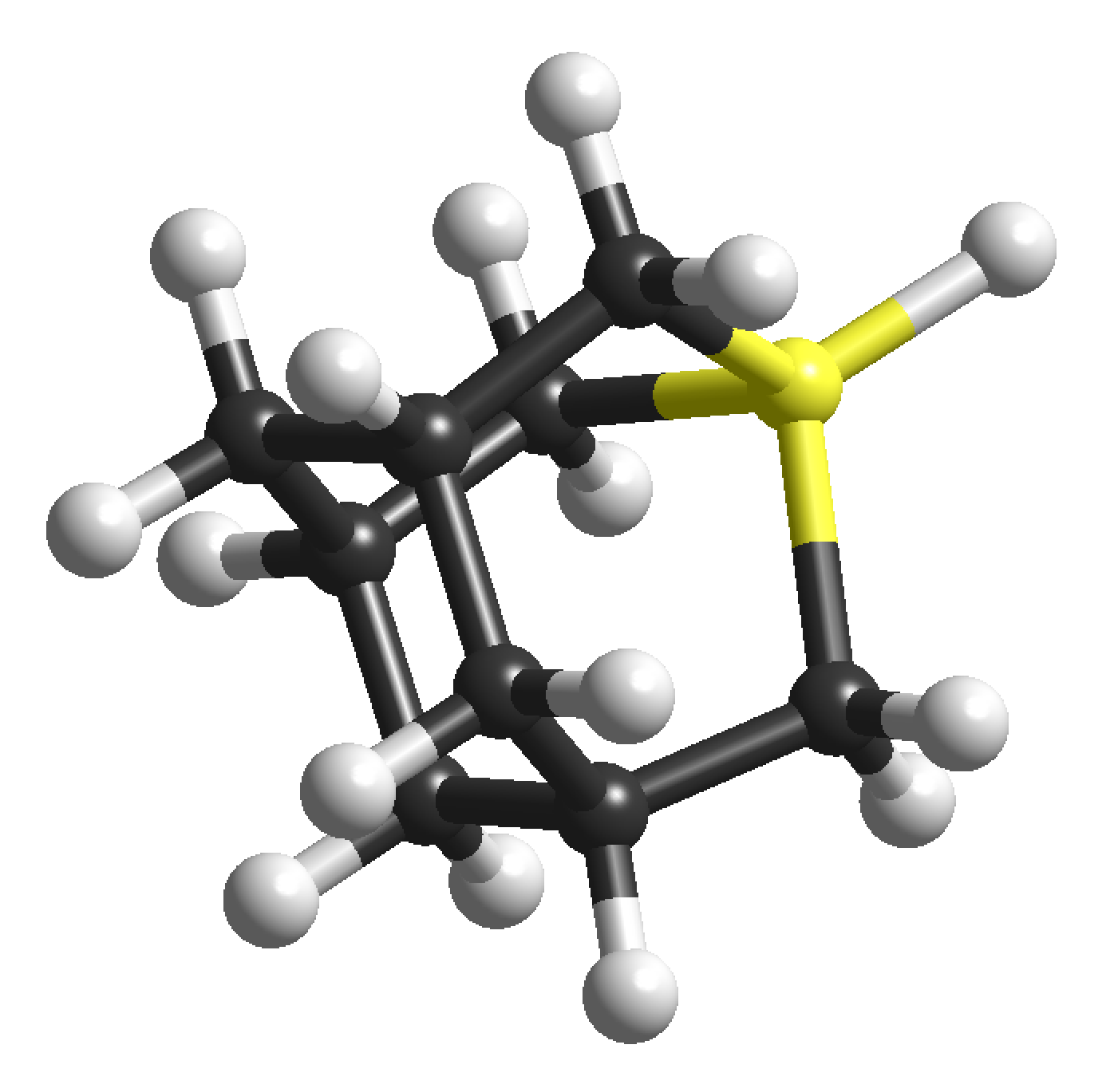} \\\hline
\textbf{GeRad} & \begin{minipage}[t]{\linewidth}\raggedright
HDon (discharged)\\
(deprecated)

HDon \hyperref[glossary:handle]{handle}\\
(deprecated)\strut
\end{minipage} &
1-germaadamantan-1-yl radical;
\hypertarget{img:011-1-germaadamantan-1-yl-radical}{}\cellimage[width=1.0625in]{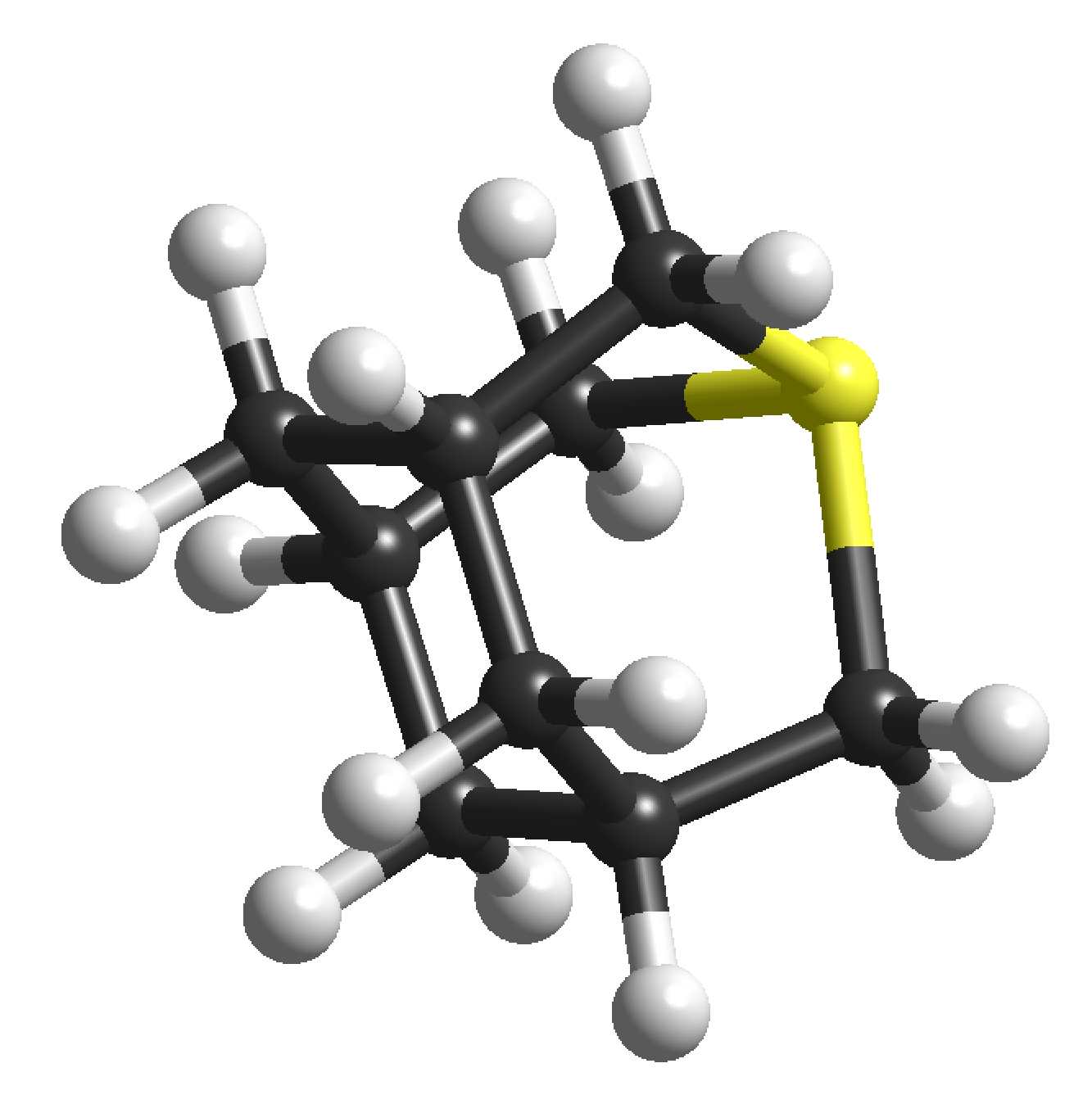} \\\hline
\begin{minipage}[t]{\linewidth}\raggedright
\textbf{HAbst\\
AdamRad-CC}\strut
\end{minipage} & HAbst & \begin{minipage}[t]{\linewidth}\raggedright
2-(adamantan-1-yl)ethyn-1-yl;\\
1-adamantylethynyl radical;
\hypertarget{img:012-2-adamantan-1-yl-ethyn-1-yl-1-adamantylethynyl-radical}{}\cellimage[width=1.1260in]{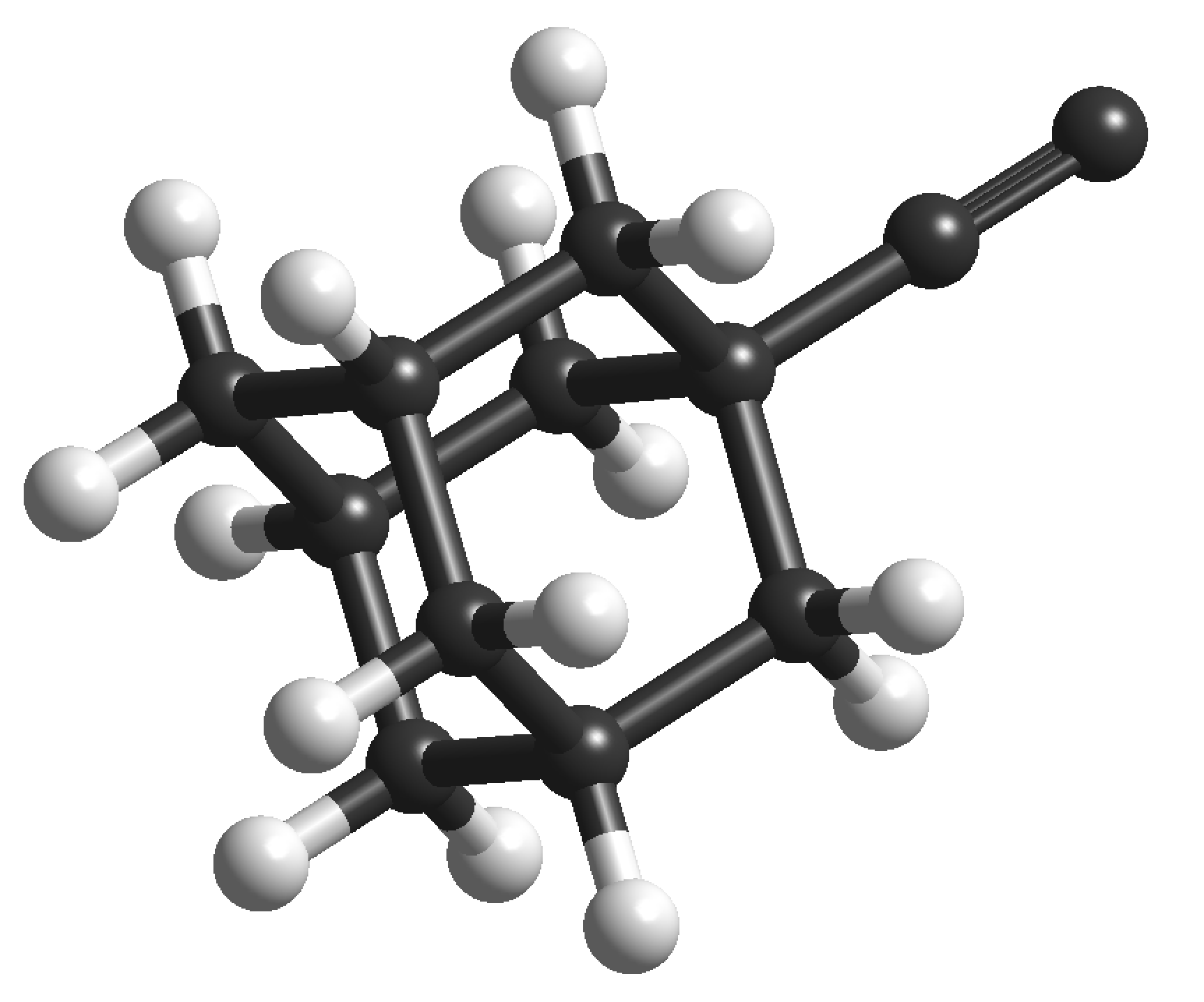}\strut
\end{minipage} \\\hline
\begin{minipage}[t]{\linewidth}\raggedright
\textbf{HAbst-H\\
AdamRad-CC-H}\strut
\end{minipage} & HAbst (discharged) (deprecated) &
1-ethynyladamantane;
\hypertarget{img:013-1-ethynyladamantane}{}\cellimage[width=1.4000in]{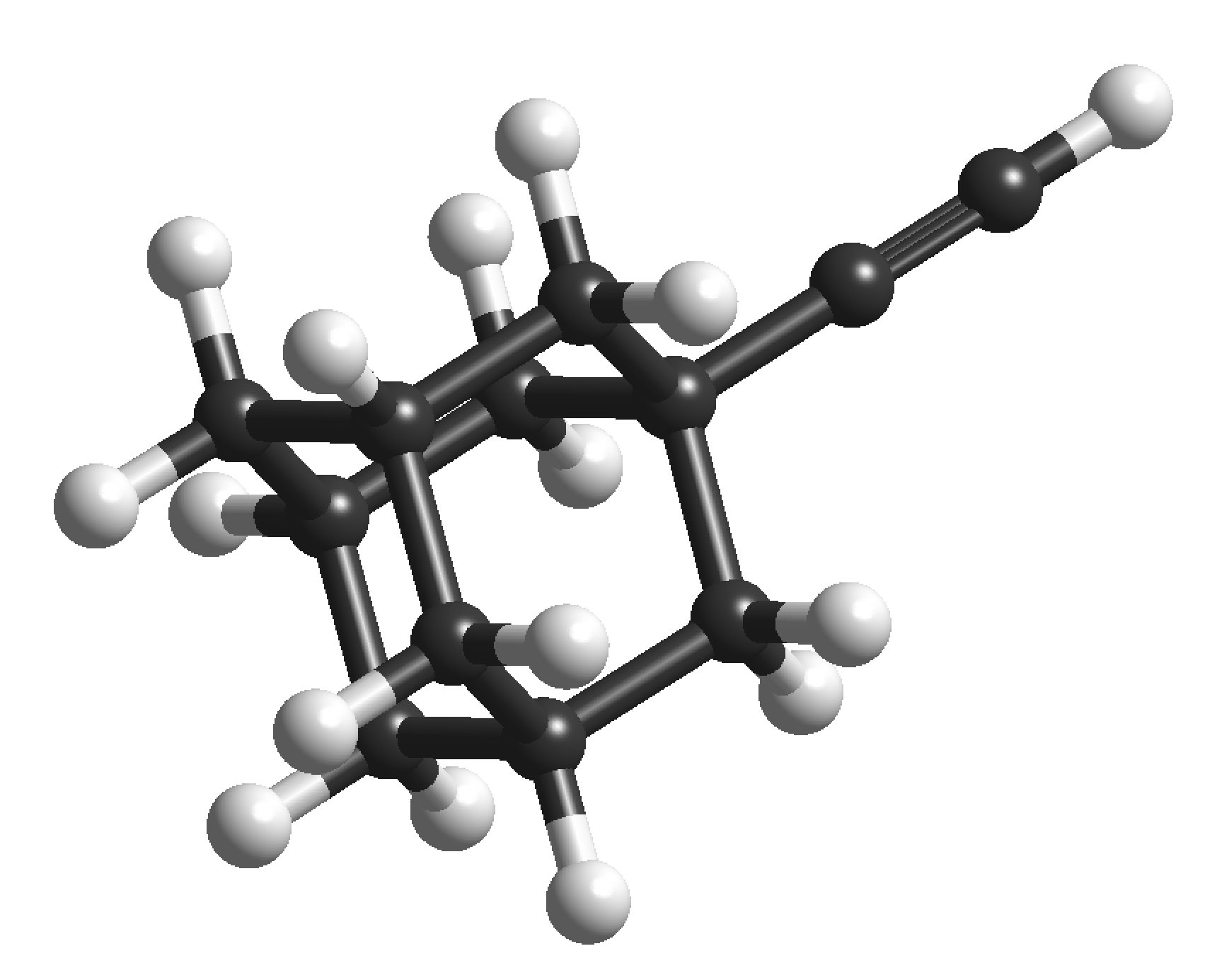} \\\hline
\textbf{AdamRad} & AdamRad &
adamantan-1-yl radical;
\hypertarget{img:014-1-adamantane-radical}{}\cellimage[width=1.0496in]{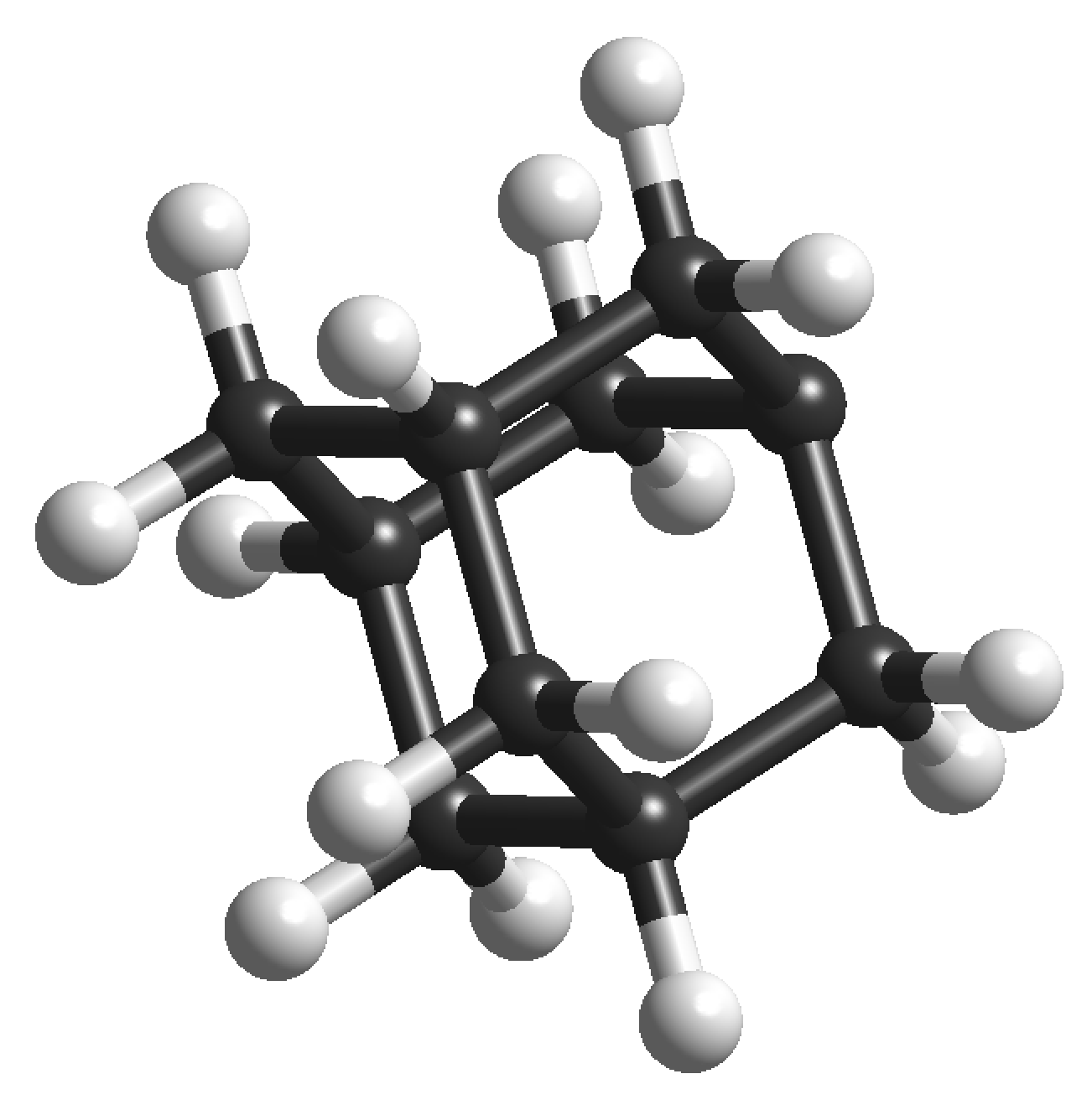} \\\hline
\textbf{AdamRad-H} & \begin{minipage}[t]{\linewidth}\raggedright
AdamRad (discharged)\\
(deprecated)

Adam\\
(deprecated)\strut
\end{minipage} &
adamantane;
\hypertarget{img:015-adamantane}{}\cellimage[width=1.0746in]{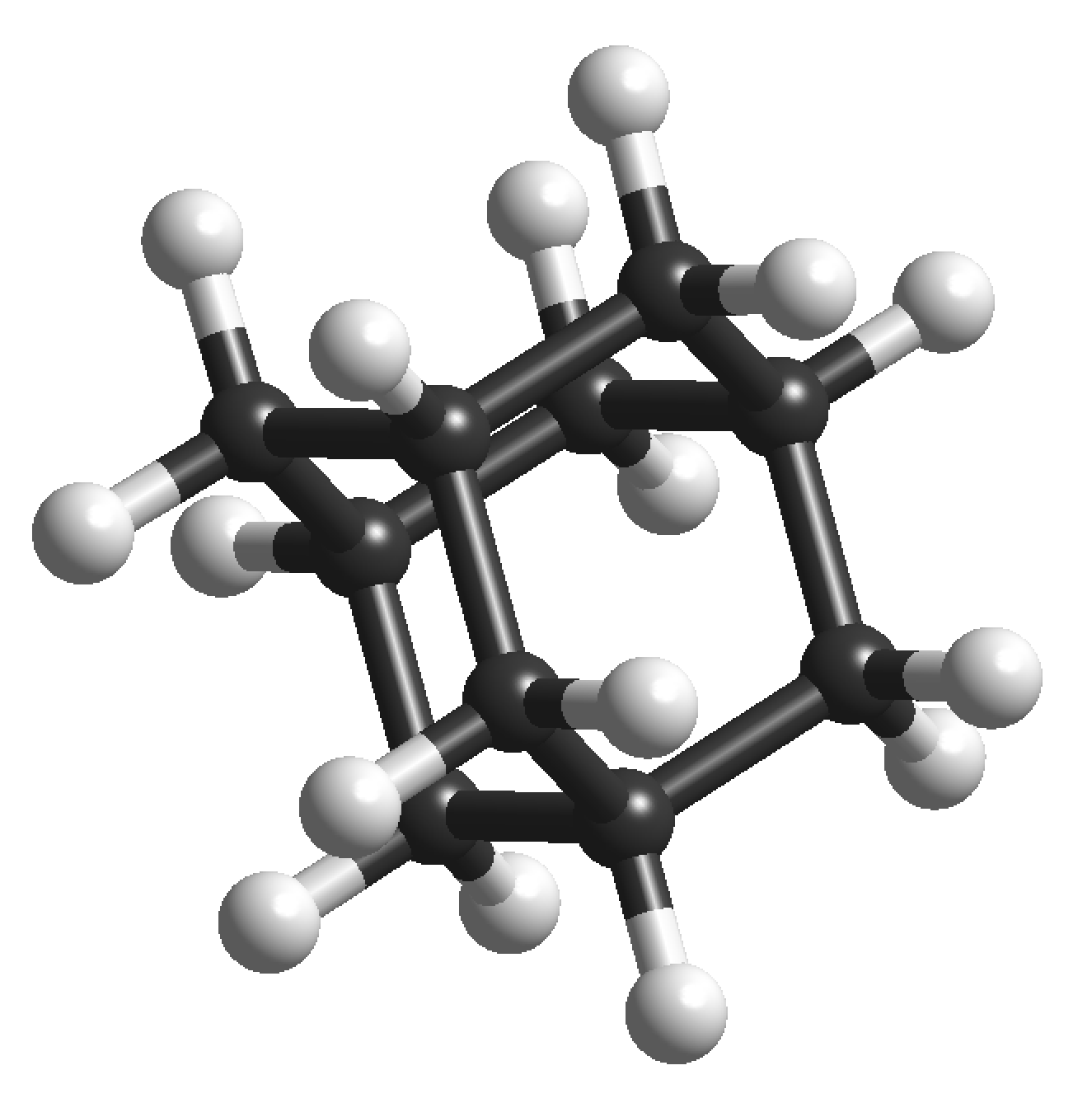} \\\hline
\textbf{GeRad-CH2} & \begin{minipage}[t]{\linewidth}\raggedright
Germylmethylene tool\\
(deprecated)\strut
\end{minipage} &
\hypertarget{img:016-gerad-ch2}{}\cellimage[width=1.5000in]{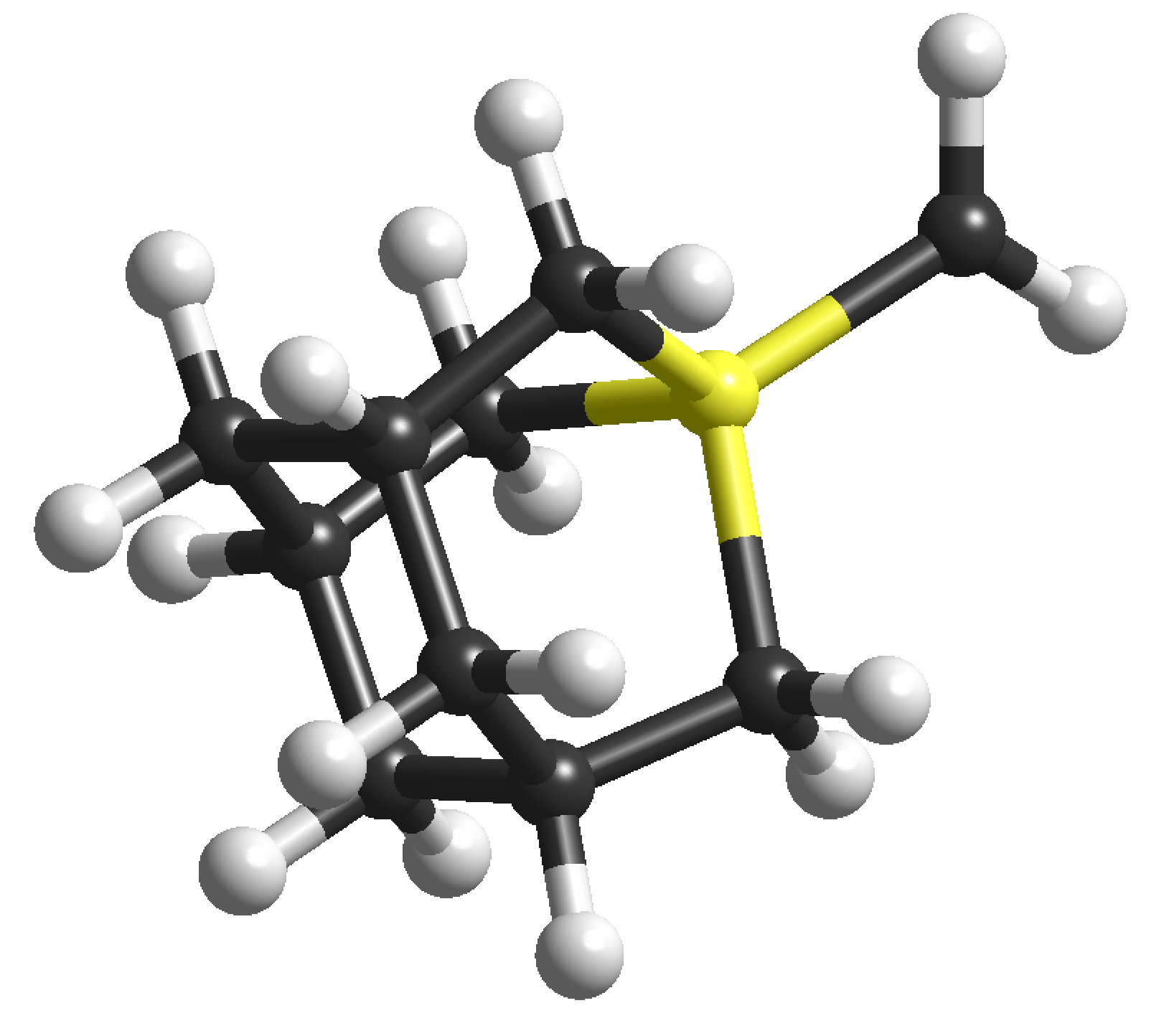} \\\hline
\textbf{AdamRad-GeH2} & \begin{minipage}[t]{\linewidth}\raggedright
Germylene tool\\
(deprecated)\strut
\end{minipage} &
\hypertarget{img:017-adamrad-geh2}{}\cellimage[width=1.7518in]{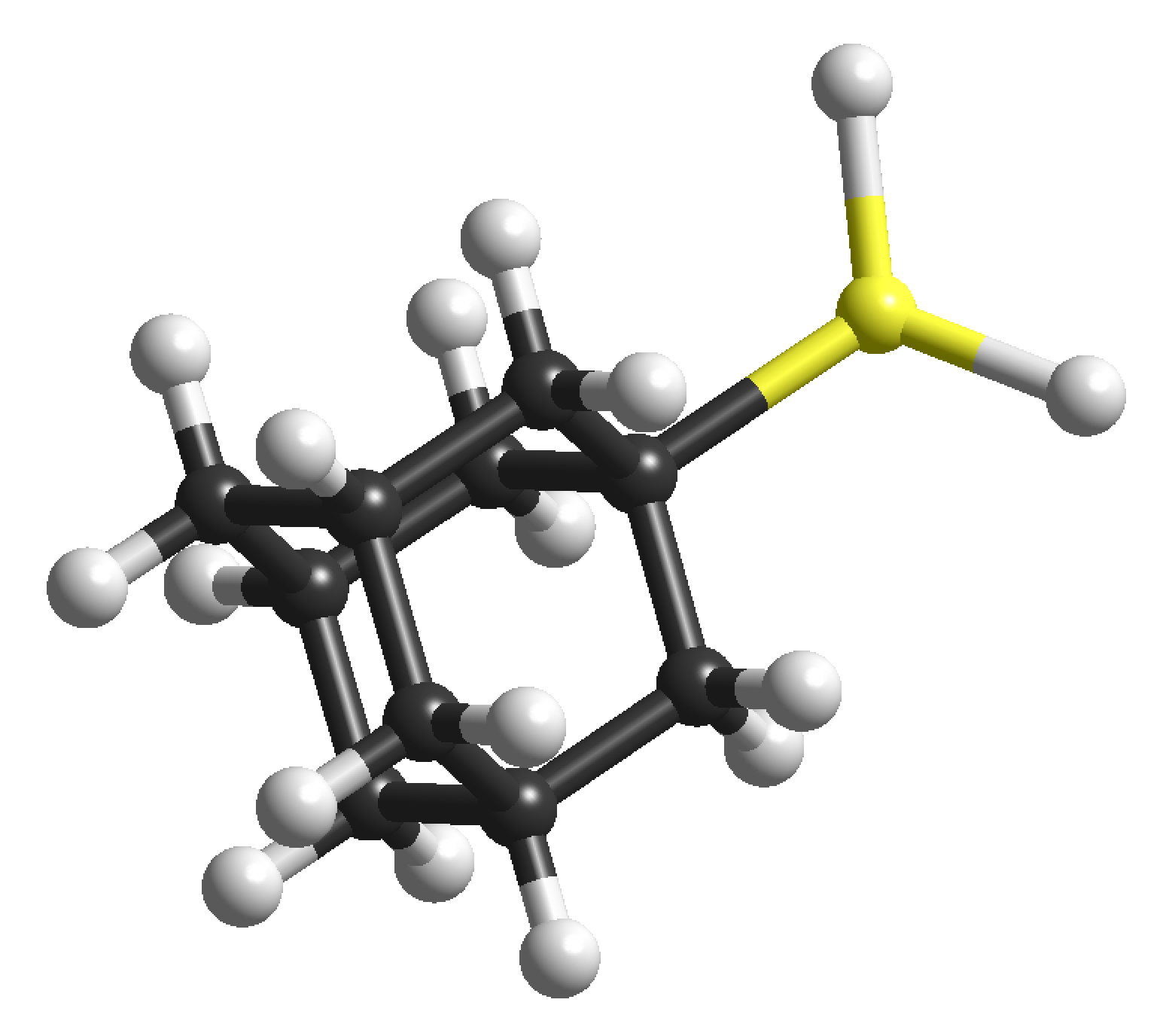} \\\hline
\textbf{SiRad} & SiRad &
1-silaadamantan-1-yl radical
\hypertarget{img:018-sirad}{}\cellimage[width=1.3970in]{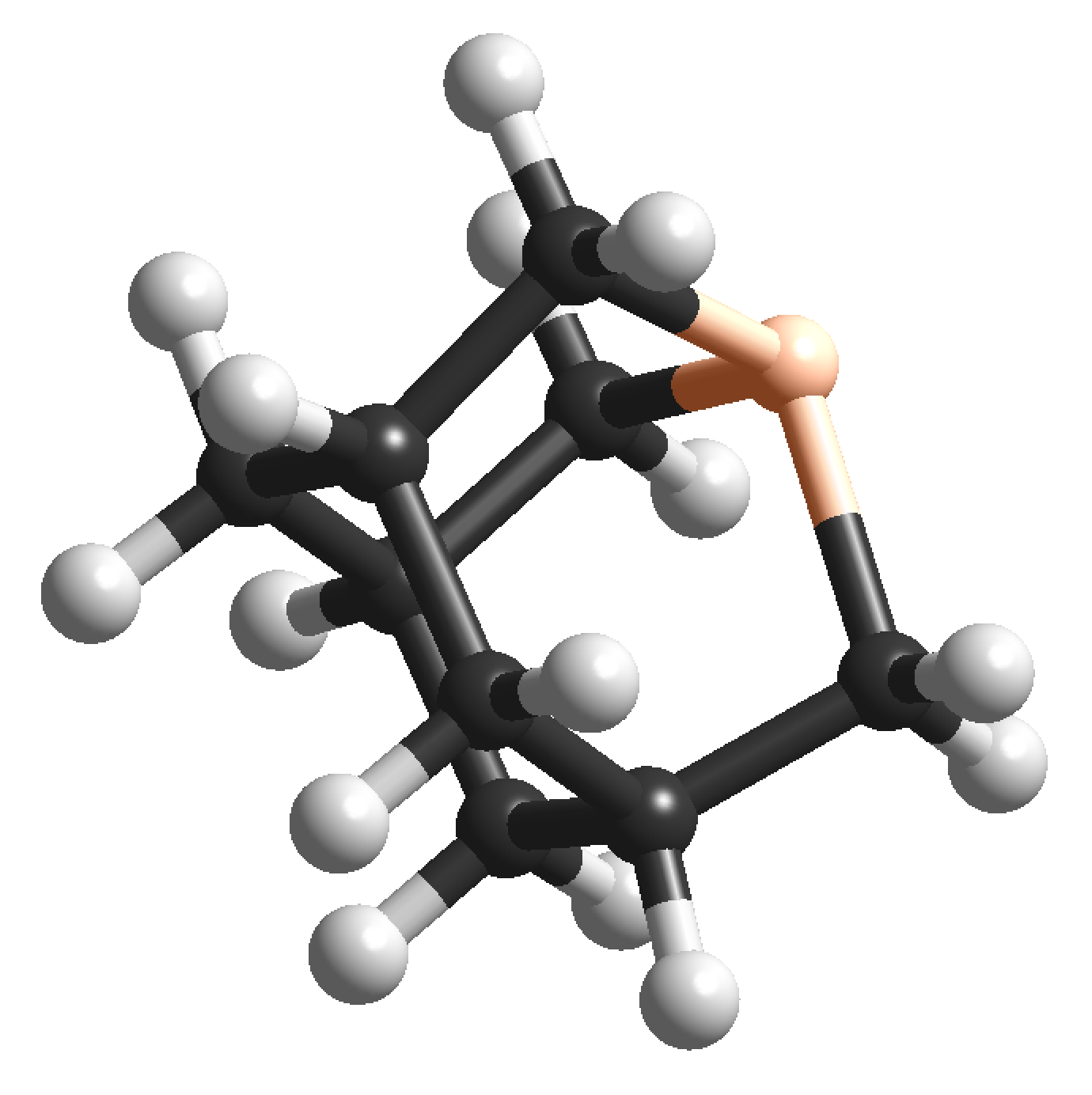} \\\hline
\textbf{\hyperref[glossary:glo-020]{AzAdam}} & &
1-azaadamantane
\cellimage[width=1.3986in]{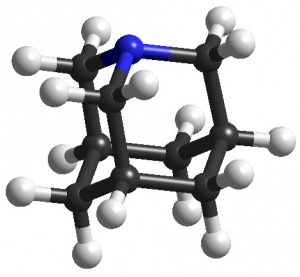} \\\hline
\textbf{GeRad-CC} & \begin{minipage}[t]{\linewidth}\raggedright
CC donation tool\\
(deprecated)\strut
\end{minipage} &
2-(1-germaadamantan-1-yl)ethyn-1-yl radical
\hypertarget{img:019-gerad-cc}{}\cellimage[width=1.7278in]{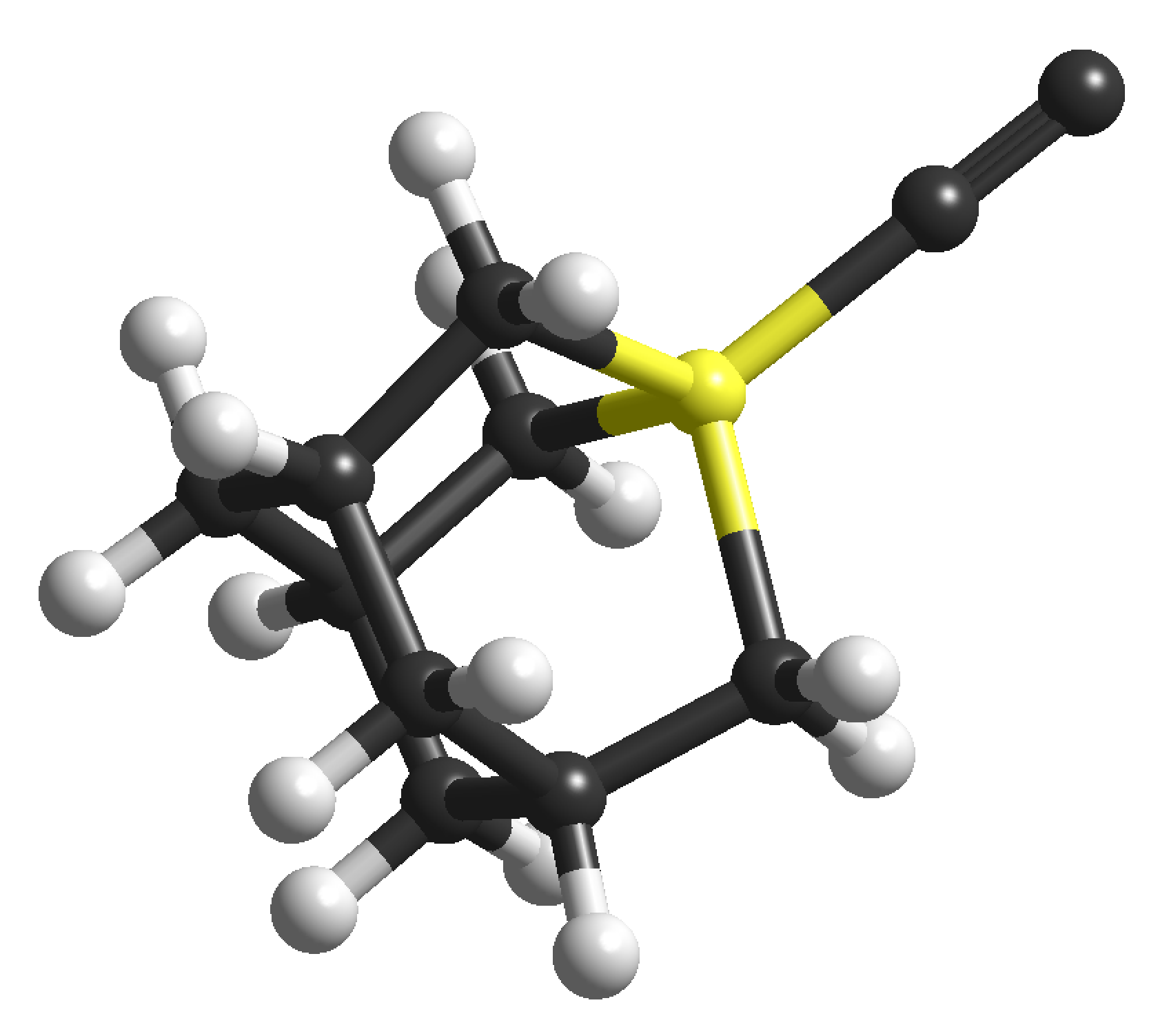} \\\hline
\begin{minipage}[t]{\linewidth}\raggedright
\textbf{HAbst-H(GeRad)\\
}\strut
\end{minipage} & \begin{minipage}[t]{\linewidth}\raggedright
HTrans (charged)\\
(deprecated)\strut
\end{minipage} &
\hypertarget{img:020-habst-h-gerad}{}\cellimage[width=2.7326in]{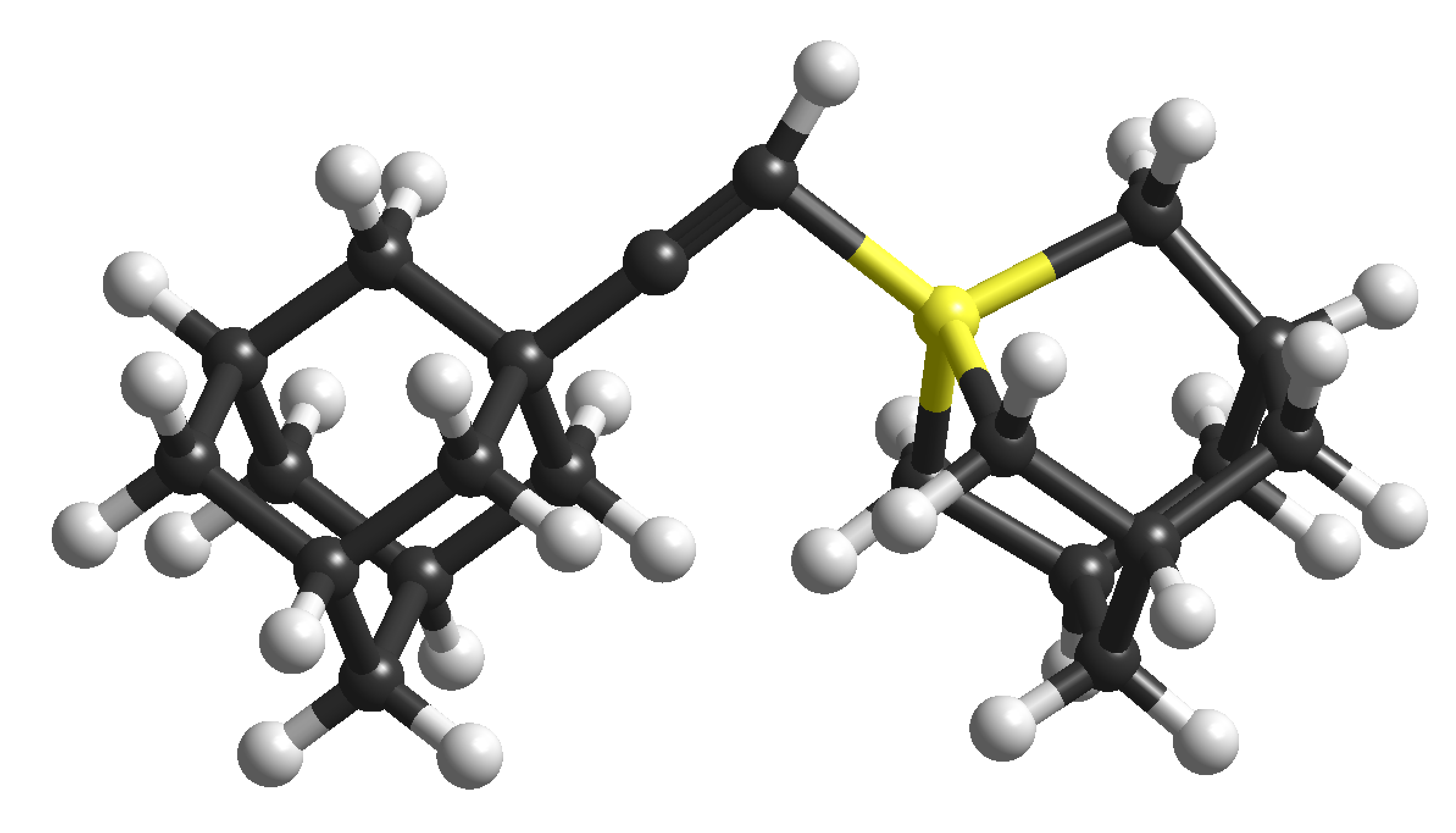} \\\hline
\textbf{HAbst-GeRad} & \begin{minipage}[t]{\linewidth}\raggedright
HTrans (discharged)\\
(deprecated)\strut
\end{minipage} &
\hypertarget{img:021-habst-gerad}{}\cellimage[width=2.7300in]{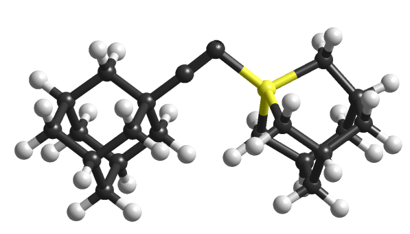} \\\hline
\end{longtable}

\subsubsection{A short reaction sequence}\label{a-short-reaction-sequence}

\begin{figure}[htbp]
  \centering
  \hypertarget{fig:022-public-illustration-from-over-a-decade-ago-of-habst-gerad-h-gerad-ch2-an}{}
  \includegraphics[width=\linewidth]{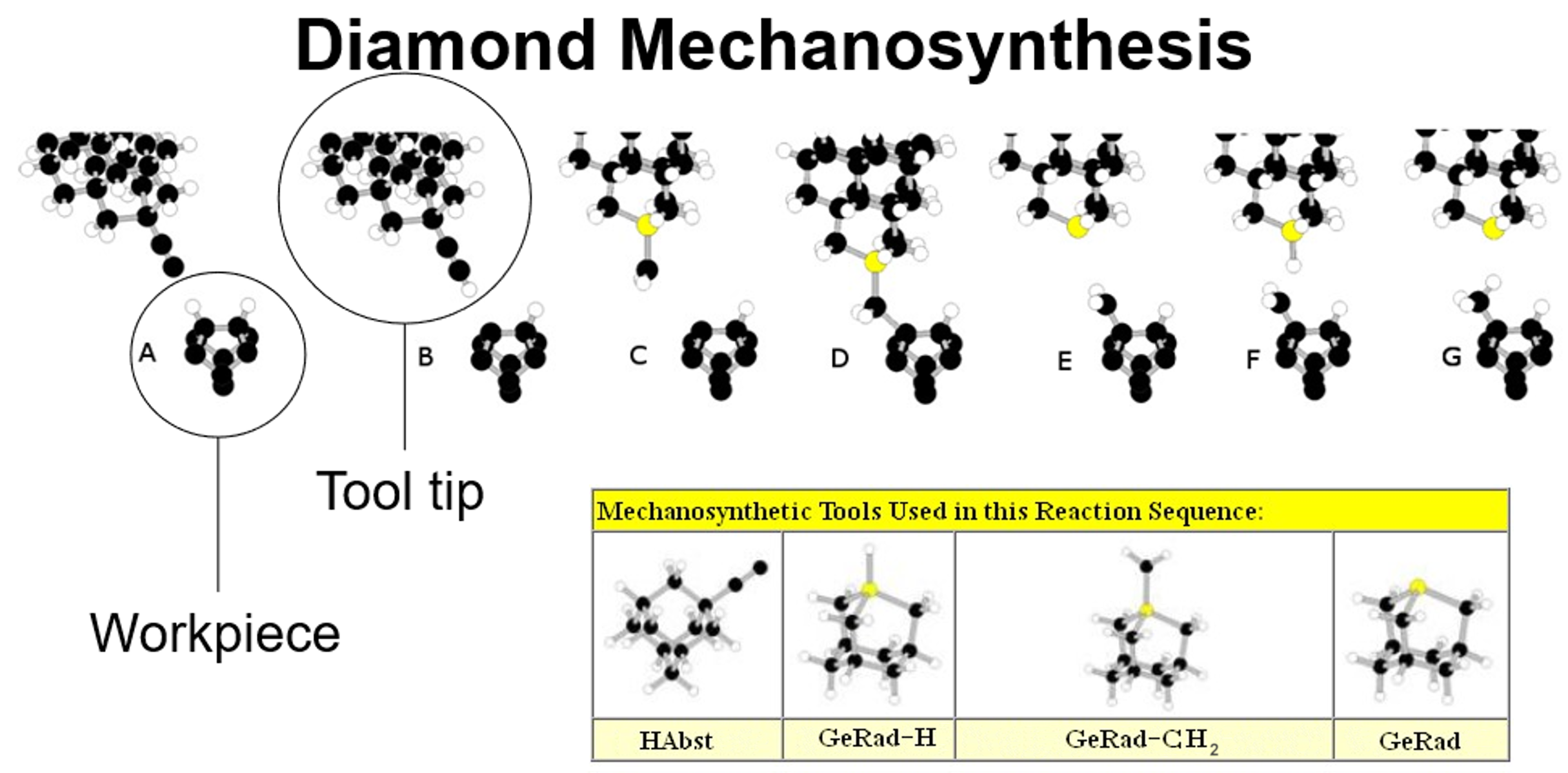}
  \caption{Example diamond mechanosynthesis sequence, with updated tool
    names \cite{REF009}. Panels A--G show the replacement of a surface
    hydrogen with a methyl group using HAbst, GeRad-CH2, and GeRad-H.
    GeRad is the tool remaining after payload transfer. The depicted
    workpiece represents part of a hydrogenated diamond \((100)\) surface.}
  \label{fig:methyl-addition-sequence}
\end{figure}

Mechanosynthesis of diamond consists of sequences of tool applications,
called reaction sequences. This example illustrates both a reaction
sequence useful in fabricating atomically precise diamond structures
and, by proxy, the concepts that can be used to mechanosynthetically
make the wider class of diamondoid structures. An example reaction
sequence (with updated names) dating from \cite{REF009} (or before) is
shown in Figure~\ref{fig:methyl-addition-sequence}.

Note that the "Workpiece" shown in Figure~\ref{fig:methyl-addition-sequence} should be
viewed as a small piece of the hydrogenated diamond \((100)\) surface, not as
an isolated (and quite reactive) molecular fragment. The different
tooltips would be brought up to the point on the surface in sequence to
bring about the desired change to the chosen site on the surface. By
successively applying a specific sequence of molecular tools to a
sequence of specific surface sites, the diamond surface can be modified
in a desired fashion to produce a desired atomically precise result.
This is mechanosynthesis, and the specific sequence of tool applications
is referred to as a "reaction sequence".

As can be seen in this example, replacing a single hydrogen on the
hydrogenated diamond \((100)\) surface with a CH\(_{3}\) (methyl) group requires a
reaction sequence that involves three tools and four reactions (counting
C \(\rightarrow\) D and D \(\rightarrow\) E as two reactions).

In the first step, we remove a single selected hydrogen atom from the
hydrogenated diamond surface. To do this, we position the distal carbon
of HAbst adjacent to the hydrogen we desire to remove. Hydrogen forms a
stronger bond to HAbst than it does to the surface of the diamond. To
quote Temelso et al.~\cite{REF035}: ``Modeling the diamond C\((111)\) surface
with isobutane and treating the ethynyl radical as a tooltip, hydrogen
abstraction in this reaction is predicted to be barrierless''.
Therefore, the selected hydrogen is readily abstracted from the surface
and bonds to the HAbst molecular tool, as shown in
Figure~\ref{fig:methyl-addition-sequence}, panels A--B.

Having abstracted the selected hydrogen atom, we remove the HAbst-H tool,
leaving a carbon radical (a dangling bond) on the diamond surface. This
dangling bond is highly reactive. As we carry out this reaction in UHV
(Ultra High Vacuum), there is nothing for the carbon radical to react
with, so it doesn't.

In the next step, we bring up the GeRad-CH2 tool, which has a \(\bullet\)CH\(_{2}\)
radical weakly bonded to germanium. The \(\bullet\)CH\(_{2}\) radical
will readily bond to
the carbon radical on the diamond surface. This reaction, a
radical-radical coupling, has zero barrier. This reaction takes place
between steps C and D.

In the next step, we pull back on the GeRad-CH2 tool, stretching the
Ge-C bond. As we pull the GeRad-CH2 tool away from the site, something
is going to break. As the Ge-C bond is weaker than the C-C bond, the
Ge-C bond breaks, leaving a \(\bullet\)CH\(_{2}\) radical bonded to
the diamond surface.
This reaction is shown between steps D and E. Once the Ge-C bond is
broken, the GeRad tool, with the \(\bullet\)CH\(_{2}\) radical gone, is removed.

In the next step, we bring up GeRad-H to donate a hydrogen. GeRad-H has
a hydrogen weakly bonded to a germanium. When the hydrogen is placed
adjacent to the \(\bullet\)CH\(_{2}\) radical bonded to the diamond surface,
the hydrogen
is bound less strongly to the germanium than it would be to the carbon. The
reaction barrier is \(\sim\)43 zJ (0.27 eV) \cite{REF036} when no
force is applied. The hydrogen should transfer from the germanium to the
carbon, as shown between steps F and G, if force is applied to lower the
reaction barrier.

Finally, in step G we have arrived at the desired end state: the
selective addition of a CH\(_{3}\) to a specific site on the hydrogenated
diamond surface.

Freitas and Merkle \cite{REF009} proposed 9 molecular tools using 65
reaction sequences and 328 reaction steps and analyzed 354 unique
pathological side reactions in their proposed \hyperref[glossary:glo-012]{metabolism} for H, C and
Ge. For a production metabolism of eight elements, additional molecular
tools, reaction steps and analysis will be required.

\subsubsection{Stability of molecular
tools}\label{stability-of-molecular-tools}

The molecular tools discussed in \cite{REF009} were analyzed for
stability at room temperature. Barrier heights to reconstruction were
all at or above (usually well above) 270 zJ (1.69 eV). By comparison,
thermal noise at room temperature is 4.14 zJ (0.0259 eV). For a barrier
of 270 zJ and assuming an attempt rate of 10\(^{13}\)/second,
the half life at room temperature (300 K) would be \(\sim\)40
million years. The risk that these specific molecular tools might
themselves be unstable is low.

\subsubsection{Some principles of
mechanosynthesis}\label{some-principles-of-mechanosynthesis}

\begin{enumerate}
\def\labelenumi{\arabic{enumi})}
\item
  If you pull on both ends of a bond hard enough, it will break, usually creating
  radicals.

  \begin{enumerate}
  \def\labelenumii{\alph{enumii}.}
  \item
    If you don't get what you want, pull on something different.
  \end{enumerate}
\item
  If two atoms are bonded, use two radicals to attack both atoms to
  break the bond.
\item
  When two radicals are brought together, they bond.
\item
  Hydrogen is a capping group.

  \begin{enumerate}
  \def\labelenumii{\alph{enumii}.}
  \item
    Add it using a weak radical.
  \item
    Remove it using a strong radical.
  \item
    Remove it from the strong radical by using two weak radicals (see
    Principle 2).
  \end{enumerate}
\item
  If two hydrogenated atoms are adjacent, you can bond them by removing
  the hydrogens.
\item
  If you want to use mechanosynthesis to make something:\footnote{This
    general approach is called retrosynthetic analysis \cite{REF097,REF098} 
    when used with conventional chemical synthesis. It is
    similar to Drexler's ``backward chaining'' \cite{REF005}, John
    Anderson's ``Horizon Mission Methodology'' \cite{REF143,REF144},
    ``meet in the middle'' attacks in cryptography, and the classic A*
    algorithm \cite{REF099,REF100} used in computer science for finding
    the shortest path between two nodes in a graph.}

  \begin{enumerate}
  \def\labelenumii{\alph{enumii}.}
  \item
    Use these principles to create many potential mechanosynthetic
    reaction sequences for your target.
  \item
    Throw out the ones that don't work.
  \end{enumerate}
\end{enumerate}

To expand on Principle 6 a bit, we might use the A* algorithm \cite{REF099,REF100}
over the space of stable AP Blocks to search through reaction
sequences starting from ``the fabricator with an empty work space'' and
ending in ``the fabricator with the desired AP Block in the work
space''. Transitions from state to state correspond to either (1)
application of a specific molecular tool to some specific position on
the workpiece to modify the workpiece or (2) spontaneous transitions in
the workpiece caused by thermal noise, vacuum contaminants or radiation
damage.

Application of a molecular tool ideally transitions to a single
resultant state with 100\% probability but might transition to two or
more resultant states each with less than 100\% probability. If a
transition caused by a molecular tool to an undesired state has an
unacceptably high probability, either (a) testing for the actual outcome
can be used as part of a conditional sequence to bring the system back
to an acceptable state with an acceptably high probability or (b) the
proposed application of the molecular tool in that reaction sequence
cannot be used.

Spontaneous transitions (caused by thermal noise, radiation, or
contaminants) must either be such that it is possible to test for them and
use a conditional reaction sequence to remediate them, or have a low
enough probability that the SRU replication cycle still has a high
enough probability of success that the system as a whole will continue
to function. See \hyperref[sru-failure-handling]{SRU Failure Handling (Section~\ref*{sru-failure-handling})}.

\paragraph{Hydrogen abstraction and
HAbst}\label{hydrogen-abstraction-and-habst}

The positionally controlled abstraction of a hydrogen atom from a
diamondoid structure is among the oldest and best-studied elementary
operations proposed for diamondoid mechanosynthesis (DMS). The canonical
tool for this operation is a single ethynyl (acetylenyl) 
radical, \(\boldsymbol{\cdot}\mathrm{C}\equiv\mathrm{CH}\),
mounted on a rigid molecular ``handle.'' Proposed by Drexler in
Nanosystems \cite{REF005}, it was rapidly followed\footnote{Although the
  publication of Nanosystems \cite{REF005} was nominally in 1992 and the
  publication by Musgrave et al. \cite{REF092} was in 1991, drafts of
  Nanosystems were circulating prior to Musgrave's work.} by the first
ab initio study by Musgrave et al.~\cite{REF092}. High-level
coupled-cluster benchmarks were carried out by Temelso et al.~\cite{REF035,REF036}.

Its use in a system context was part of the comprehensive
minimal-toolset analysis by Freitas and Merkle, who called it HAbst
\cite{REF009}. Tarasov et al. studied HAbst recharge in 2010 \cite{REF094}
and hydrogen donation in 2013 \cite{REF095}. An independent
high level kinetics determination was done by Bowman, Burke, Turney, and
Schaefer~\cite{REF096}. Finally, CBN Nano Technologies used
inverted-mode scanning tunneling microscopy for the first experimental
demonstrations \cite{REF057,REF059,REF072,REF086}.

HAbst satisfies a critical set of design requirements---very high
hydrogen affinity, steric accessibility, attachability to a positionable
handle, mechanical and chemical stability, selectivity, and ease of
regeneration (recharge). The choice of the ethynyl tip is a direct
consequence of the first requirement: the terminal C--H bond of
acetylene is among the strongest bonds to hydrogen known, so the radical
formed by its removal has an exceptional affinity for hydrogen.

The abstraction tool is the prototype of subtractive mechanosynthesis
generally. Recent experiments have not only removed hydrogen 
from a probe apex \cite{REF059} but also removed silicon 
from Si\((100)\) \cite{REF086}, using sub-angstrom positional 
control. HAbst can do more than just abstract hydrogen.

\paragraph{Hydrogen donation and
GeRad-H}\label{hydrogen-donation-and-gerad-h}

Hydrogen donation is the inverse of hydrogen abstraction, adding a
single hydrogen atom to a chosen radical on a diamondoid workpiece. Site
selective hydrogen donation was proposed abstractly by Drexler in
\emph{Nanosystems} \cite{REF005}. The use of germanium was validated
quantitatively as a group-IV hydride donor by Temelso, Sherrill, Merkle
and Freitas \cite{REF036}. The tool most commonly associated with
hydrogen donation is GeRad-H, proposed by Freitas and Merkle
\cite{REF009} within their proposed process-complete minimal toolset.
Tarasov et al. \cite{REF095} analyzed the operating envelopes and optimal
tool approach trajectories. This is a summary and tabulation of some
donation energetics and the relevant \hyperref[glossary:glo-044]{bond dissociation energies} (BDEs)
in zeptojoules, with the original source value in parentheses (1 eV \(\approx\)
160.22 zJ; 1 kcal mol\(^{-1}\) corresponds to approximately 6.948 zJ per molecule).

\subparagraph{Energetics of Hydrogen Donation}\label{energetics-of-hydrogen-donation}

Each donation is a radical H-transfer

\begin{equation}
\text{GeRad-H} + {}^{\bullet}\text{C (workpiece)} \rightarrow \text{GeRad} + \text{C--H(workpiece)}
\end{equation}

Because the C--H bond formed is stronger than the Ge--H bond broken,
every donation is exothermic. Table~\ref{tab:donation-energies} gives the reaction energies for
GeRad-H donating to representative \hyperref[glossary:glo-029]{depassivated} sites, computed at
\hyperref[glossary:glo-049]{B3LYP}/6-311+G(2d,p) \cite{REF009}.

\begin{table}[htbp]
\centering
\setlength{\belowcaptionskip}{6pt}
\caption{Donation reaction energies for GeRad-H \cite{REF009}. Negative values indicate exothermic reactions; zJ values are converted from the source eV.}
\label{tab:donation-energies}
\hypertarget{tab:007-donation-by-gerad-h-to-reaction-energydehydrogenated-c-111-bridgehead-98}{}
\begin{tabular}{@{}
  >{\raggedright\arraybackslash}p{(\linewidth - 2\tabcolsep - 1\arrayrulewidth) * \real{0.5647}}|
  >{\raggedright\arraybackslash}p{(\linewidth - 2\tabcolsep - 1\arrayrulewidth) * \real{0.4171}}@{}}
\hline
\textbf{Donation by GeRad-H to} & \textbf{Reaction energy} \\\hline
Dehydrogenated C\((111)\) bridgehead & \(-98\) zJ (\(-0.61\) eV) \\\hline
Adamantyl (AC) bridgehead radical & \(-96\) zJ (\(-0.60\) eV) \\\hline
C\((110)\) ridge site & \(-117\) zJ (\(-0.73\) eV) \\\hline
C\((100)\) dimer site & \(-130\) zJ (\(-0.81\) eV) \\\hline
Phenyl (C\(_{6}\)H\(_{5}\)) radical & \(-194\) zJ (\(-1.21\) eV) \\\hline
\end{tabular}
\end{table}

The underlying chemistry was benchmarked at CCSD(T) with
correlation-consistent basis sets by Temelso et al. \cite{REF036}. For
the small models of Ge--H donating to a carbon radical (best converged
basis): \emph{\(\bullet\)CH\(_{3}\) + GeH\(_{4}\) \(\rightarrow\) 
CH\(_{4}\) + \(\bullet\)GeH\(_{3}\)} has a reaction energy of \(-163\) zJ
(\(-23.5\) kcal mol\(^{-1}\)) over a barrier of 43 zJ (6.2 
kcal mol\(^{-1}\)); \emph{H\(\bullet\) +
GeH\(_{4}\) \(\rightarrow\) H\(_{2}\) + \(\bullet\)GeH\(_{3}\)} has a reaction energy of
\(-142\) zJ (\(-20.5\) kcal mol\(^{-1}\)) over 23 zJ (3.3 kcal
mol\(^{-1}\)). The closest small-molecule analogue of donation to a diamond
C\((111)\) site, \emph{\(\bullet\)C(CH\(_{3}\))\(_{3}\) +
HGe(CH\(_{3}\))\(_{3}\) \(\rightarrow\) HC(CH\(_{3}\))\(_{3}\) + \(\bullet\)Ge(CH\(_{3}\))\(_{3}\)}, has an
experimental enthalpy of \(-60\) zJ (\(-8.7\) kcal mol\(^{-1}\)), in general
agreement with the \(-98\) zJ B3LYP value for the full tool. Donation is
thus modestly exothermic with a low, mechanically surmountable barrier.

\subparagraph{Bond Dissociation Energies}\label{bond-dissociation-energies}

Donation favorability is set by the difference between the C--H bond
formed and the X--H bond broken; the relevant BDEs are collected in Table~\ref{tab:bond-energies}
(\(D_{298}\)). Values for the group-IV donors are anchored to the
tertiary/bridgehead C--H bond (670 zJ (96.5 kcal mol\(^{-1}\))) and the
reaction enthalpies of Temelso et al. \cite{REF036}.

\begin{table}[htbp]
\centering
\setlength{\belowcaptionskip}{6pt}
\caption{Representative bond dissociation energies. The high \(\equiv\)C--H BDE 
makes HAbst a strong abstractor; the weaker Ge--H bond makes GeRad-H an effective donor that remains rechargeable.}
\label{tab:bond-energies}
\hypertarget{tab:008-tool-hbond-model-compound-bde-d-habst-h-c-h-hc-c-h-924-zj-133-kcal-mol-a}{}
\begin{tabular}{@{}
  >{\raggedright\arraybackslash}p{(\linewidth - 4\tabcolsep - 2\arrayrulewidth) * \real{0.2355}}|
  >{\raggedright\arraybackslash}p{(\linewidth - 4\tabcolsep - 2\arrayrulewidth) * \real{0.3940}}|
  >{\raggedright\arraybackslash}p{(\linewidth - 4\tabcolsep - 2\arrayrulewidth) * \real{0.3533}}@{}}
\hline
\textbf{Tool-H} & \textbf{Bond (model compound)} & \textbf{BDE \(D_{298}\)} \\\hline
\textbf{HAbst-H} & \(\equiv\)C--H (HC\(\equiv\)C--H) & 924 zJ (133 kcal mol\(^{-1}\)) \\\hline
\textbf{AdamRad-H} & C--H (H--C(CH\(_{3}\))\(_{3}\)) & 670 zJ (96.5 kcal mol\(^{-1}\)) \\\hline
\textbf{SiRad-H} & Si--H (H--Si(CH\(_{3}\))\(_{3}\)) & 663 zJ (95.4 kcal mol\(^{-1}\)) \\\hline
\textbf{GeRad-H} & Ge--H (H--Ge(CH\(_{3}\))\(_{3}\)) & 610 zJ (87.8 kcal mol\(^{-1}\)) \\\hline
\textbf{H-H} & H-H & 724 zJ (436.0 kJ mol\(^{-1}\)) \cite{REF104} \\\hline
\textbf{HAbst-H(GeRad)} & C-H (HAbst-H(GeRad)) & 429 zJ (2.68 eV)
\cite{REF009} \\\hline
\end{tabular}
\end{table}

\subparagraph{Status}\label{status}

Within the minimal toolset, GeRad-H and HAbst together manage all
surface hydrogen, and the toolset achieves 100\% process closure for the
H, C, and Ge subset which it targets \cite{REF009}, including recharge of
GeRad back to GeRad-H (reaction sequence RS5, step 2) \cite{REF009}. GeRad-H also appears across the
patent record --- ``Positional diamondoid mechanosynthesis'' (US
8,171,568 B2; US 8,276,211 B1) and ``Build sequences for
mechanosynthesis'' (US 9,676,677 B2), Freitas and Merkle, assigned to
CBN Nano Technologies \cite{REF062,REF063,REF103}. The chemistry is
favorable and the reaction network is closeable.

\subsubsection{Error rates in
mechanosynthesis}\label{error-rates-in-mechanosynthesis}

To quote from \cite{REF009}:

\begin{quote}
Minimum acceptable reaction energies were guided by reaction reliability
requirements. If the absolute value of an energy barrier or reaction
\hyperref[glossary:glo-032]{exoergicity} is \(E_{\mathrm{react}}\), then the Boltzmann
population of the examined product structure may be approximated as
\(P_{\mathrm{react}} \sim \exp(-E_{\mathrm{react}}/(k_B T))\) with \(k_B = 1.381 \times 10^{-23}\) J/K and \(T\) =
temperature in K. At \(T\) = 300 K, a reaction exoergicity of
\(E_{\mathrm{react}}\) = 0.40 eV gives
\(P_{\mathrm{react}}\) = \(2 \times 10^{-7}\) for the failed
reaction, reliable enough for products requiring
\(\lesssim 10^{7}\) reaction steps for fabrication
(e.g., products containing \(\sim\)10\(^{6}\) heavy atoms, assuming
\(\sim\)10 steps are required per heavy atom), at room temperature. At \(T\)
= 80 K (LN\(_{2}\) temperature), \(E_{\mathrm{react}}\) = 0.20 eV
gives \(P_{\mathrm{react}}\) = \(3 \times 10^{-13}\)
(\(P_{\mathrm{react}}\) = \(5 \times 10^{-26}\) at 0.40
eV), indicating extreme reliability for fabricating products with very
high atom counts at low temperature. Likewise, a barrier of
\(E_{\mathrm{react}}\) = 0.40 eV that blocks formation of an
unwanted pathological structure along a second reaction pathway that
competes with the desired more exoergic main reaction pathway gives
\(P_{\mathrm{react}}\) = \(2 \times 10^{-7}\) at \(T\) =
300 K for the unwanted structure, yielding similar reliability estimates
as before. For these reasons, all proposed reactions have minimum energy
barriers (blocking an undesired outcome) or relative exoergicities
(favoring a desired outcome) of \(\sim\)0.40 eV for operation at 300 K and
\(\sim\)0.20 eV for 80 K operation.
\end{quote}

At our baseline temperature of 210 K, \(k_B T\) is 2.9
zJ. The mechanosynthetic reactions in \cite{REF009} have a computed
energy difference between the desired reaction and any erroneous
reaction of \(\geq\) 64 zJ (0.4 eV). This is 22 times thermal noise. Erroneous
reactions would be expected to occur with a probability of
\(\sim e^{-22} \approx 2.8 \times 10^{-10}\) per reaction.

A typical mechanosynthetic reaction does not have an attempt frequency.
Instead, it typically selects between competing potential reactions with
different barrier heights. Consider two competing reactions. The
probability of settling into the wrong minimum instead of the right minimum depends exponentially on the difference between the barrier
heights. For example, an error that might occur when abstracting a
particular hydrogen H\(_{A}\) would be to abstract the wrong hydrogen H\(_{B}\). Once
either hydrogen has been abstracted the tool + workpiece is in a
sufficiently deep minimum that no more reactions would be expected in any
relevant time frame.

Similarly, if we are attempting to bond a CH\(_{2}\) to a radical site on a
workpiece surface using the GeRad-CH2 tool, either the CH\(_{2}\) bonds to the
workpiece radical, or it reacts with something else, such as abstracting
a hydrogen. In either case, the tool + workpiece is again in a
sufficiently deep minimum that the possibility of further reactions can
be neglected.

These considerations motivate the exponential estimate above, but do not
establish a quantitative error probability for every mechanosynthetic
step. More detailed analysis of the competing pathways along the imposed
tool trajectory is needed to assess its accuracy.

For an SRU with \(\sim\)10\(^{8}\) atoms, and assuming
10 mechanosynthetic steps per atom, an error 
rate of \(2.8 \times 10^{-10}\) per reaction step implies we have a
\(\sim\)76\% chance of completing all blocks required for an SRU
without any mechanosynthetic errors.

This implies the probability of an error during the synthesis of any
given block is very low, while the probability of encountering a
mechanosynthetic error in fabricating some block at some point during a
replication cycle is significant. We need some mechanism to deal with
infrequent errors during block mechanosynthesis. It's also the case that
the estimated 76\% success probability is highly uncertain: it might be substantially smaller
or substantially larger. Our mechanism should be insensitive to even
significant changes in this percentage.

Two obvious strategies exist for coping with this uncertainty.

\begin{enumerate}
\def\labelenumi{(\arabic{enumi})}
\item
  We test for errors during or after each mechanosynthetic step,
  allowing us to catch mechanosynthetic errors shortly after they occur.
  We then abort fabrication of the block if an error is detected. We can
  also do block level testing upon completion of each block. Upon detecting an error, we remove the block from the fabricator and store it, with associated discarded tools, in unused daughter space, then reset the fabricator to a known good state. This requires a block of code following completion
  of every block to remove the waste block and reset the fabricator.
  This code is required and must be broadcast regardless of whether any
  individual SRU does or does not execute this code. It also requires a
  strategy for providing the missing block (see discussion below).
  However, in exchange for this overhead we gain a robust ability to
  deal with substantially higher error rates.
\item
  We (a) detect mechanosynthetic errors and block level errors and (b)
  provide enough error correction at the mechanosynthetic level so that
  the probability of an unrecoverable mechanosynthetic error is reduced
  to an acceptable level. An acceptable level is defined as a level
  which results in a failure rate per replication cycle of
  \textless0.1\% (see \hyperref[sru-failure-handling]{SRU Failure
  Handling (Section~\ref*{sru-failure-handling})}). If any block level error is detected or if any
  unrecoverable mechanosynthetic error is detected the SRU \hyperref[glossary:fail-stop]{fail-stops}.
  Block level errors should occur very infrequently if we are testing
  after every reaction, so fail-stop is an acceptable response to any
  remaining block level errors. This strategy entirely avoids the need
  for disposing of failed blocks and cleaning up the fabricator
  following a block abort but does force us to develop enough
  mechanosynthetic tests and sufficiently robust error recovery
  procedures to achieve the desired reduction in error rates.
\end{enumerate}

In strategy (1), we require a method for dealing with a block whose
fabrication was aborted. The simplest strategy is to reserve two fabrication attempts for every block. If fabrication succeeds on the first attempt, the second
attempt is not executed. If fabrication fails on the first attempt, the
second attempt is executed. Consider \(M=10^6\) blocks of 100 atoms each. Let \(p_{\mathrm{BL}}\) be the probability that one block-fabrication attempt fails. Assuming independent block-fabrication attempts, the per-replication-cycle success probability, \(P_{\mathrm{success}}\), must satisfy:

\begin{equation}
P_{\mathrm{success}} = (1-p_{\mathrm{BL}}^2)^M \geq 0.999.
\label{eq:block-replication-success}
\end{equation}

Solving the boundary case \(P_{\mathrm{success}}=0.999\) in Eq.~\eqref{eq:block-replication-success} for \(p_{\mathrm{BL}}\), this (remarkably simple) strategy requires a block level error rate of 1
in 31,600, or \(3.16 \times 10^{-5}\). The error rate for each
atom added to a block, from the previous error analysis, is \(2.8 \times 10^{-9}\). 
If a block has 100 atoms this is an error rate
per block of \(\mathord{\sim}2.8 \times 10^{-7}\). This is over
two orders of magnitude less than the required block-level error rate of
\(3.16 \times 10^{-5}\).

Our estimated block level error rate is better than our requirement by
somewhat over a factor of 100.

This simple ``Build every block twice'' strategy is robust against
the kind of error rates we anticipate might occur and is remarkably
simple. Because instructions are broadcast to all SRUs, time must be allocated for
the second fabrication attempt even where a successful SRU idles. This
doubles the time allocated to building blocks, effectively doubling the
replication time. This strategy is therefore not used in our baseline.

A somewhat more sophisticated strategy would be to notice that we need
many copies of most blocks -- the number of unique blocks is very small.
For most blocks we could build a few extra copies, keep a buffer of two
or three blocks, and achieve similar reliability with very little
increase in replication time. In somewhat greater detail, if our buffer
had \(S\) slots, every time we needed a block we would draw it from the
buffer and then manufacture a new block and place it into the buffer. We
would build an extra block after every \(K\)th block is withdrawn. If the
buffer was already full, this extra block would not be built. If the
buffer was not full, we would build the extra block. If we try to
withdraw a block and the buffer is empty, we fail-stop. We adjust the
parameters \(S\) and \(K\) to reduce the risk of fail-stop to less than 0.1\%
per replication cycle.

The baseline uses this spare-block buffer strategy; its buffer size
\(S\) and replenishment interval \(K\) remain to be determined.

The spare-block policy is closely related to finite-buffer queueing and
inventory-control models. The system can be modeled as a finite-state
birth-death Markov process in which withdrawals decrease inventory,
manufacturing replenishes inventory, and failure occurs only upon
attempted withdrawal from an empty buffer. Standard queueing-inventory
methods can be used to select buffer sizes that achieve an arbitrarily
small stockout probability \cite{REF120,REF121}.

Strategy (1) requires some method of cleaning up the fabricator on
block abort. Presumably, this involves removing the partially finished
block from the fabricator, along with all tools that might have been
involved in the first attempt. This aborted block, now called simply
waste, must be put somewhere. In the baseline, this solid waste is 
stored in unused space in the daughter. Notice that we don't 
want to store waste in the parent SRU
as it will accumulate over multiple generations until there is no space
left. If waste is stored in the daughter, it does not accumulate. 
The estimated waste rate is low enough for this baseline storage strategy.

If solid-waste accumulation proved too high for daughter storage, 
venting failed blocks and discarded tools would be a risk mitigation. 
This is distinct from the baseline venting of molecular waste gases.

Strategy (2) avoids the need to deal with waste. It handles errors immediately after the reaction that caused them, when only a small, specific set of errors is possible. The error detection and correction must be
sufficient to reduce the per generation error rate to 0.1\% or better.
We might be able to accomplish this by correcting the most likely one
or two errors and fail-stopping on all others. Should this strategy suffice,
the actual increase in replication time caused by adding
mechanosynthetic error correcting code might result in a factor of two
increase in replication time, which can be mitigated by
\hyperref[faster-methods-of-populating-dies]{Faster methods of
populating dies (Section~\ref*{faster-methods-of-populating-dies})}.

Error-rate estimates depend on the analysis of a specific set of molecular
tools fabricating specific blocks. It seems unlikely that an early
proposal would be optimal in terms of the mechanosynthetic error rate.
As a consequence, we baseline the more robust strategy: we allow the
fabrication of a block to be aborted, and the failed block to be removed
from the fabricator for disposal by placement in the daughter.
A mitigation strategy if the error rate is too high
would be to vent the
failed block from the SRU. Further
research and analysis of the error rate is needed.

\subsection{What we might
manufacture}\label{what-we-might-manufacture}

Once a silicon die has been populated, what might we manufacture? An
individual SRU can extrude products that are about the size of an SRU,
that is, rigid objects that are approximately 500 nm long (although
because this dimension is extruded it can be longer) and 60 nm by 100 nm
in cross section. So far, we have discussed only how to populate a die
with SRUs, to the exclusion of all other products.

We don't have to fully populate the die with SRUs. We might populate
every other site with an SRU in a checkerboard fashion. This would mean
SRUs would occupy half the sites on the die, leaving the other half of
the sites available for SRU-sized product objects. Of course, there's no
requirement that half the sites be occupied by SRUs. We could reduce the
percentage of sites occupied by SRUs by spacing them farther apart.
Using the baseline proposal, we could reduce SRU occupancy to 10\%,
leaving 90\% of the sites available for product objects that fit in the
500 nm \(\times\) 100 nm \(\times\) 60 nm form factor. 
This manufacturing process might
eventually have manufacturing costs approaching the cost of silicon dies
plus the materials and energy costs involved in processing. The products
produced would be silicon dies with surfaces populated mostly with
SRU-sized atomically precise products, and with some small percentage
occupied by SRUs.

The most obvious thing we might want to manufacture would be computers.
Each SRU-sized module could hold atomically precise logic elements,
effectively packing the die with 90\% SRU-sized logic modules. Direct
atomically precise connections between logic modules could be put in
place by the SRUs occupying the remaining 10\% of sites. Each logic module could be
placed on a customized site designed to support that particular module
in that particular location. The modules, whether they used molecular
mechanical logic \cite{REF001,REF002,REF005,REF064} or electronic
logic \cite{REF016}, could interface with the outside world
electronically through the \hyperref[glossary:wire]{wires} in the die. Faster methods of
populating a die might also be possible (see
\hyperref[faster-methods-of-populating-dies]{Faster methods of
populating dies (Section~\ref*{faster-methods-of-populating-dies})}).

A second class of products would be medical nanorobots, which might be
bounded in size by two \textmu{}m in all three dimensions. This would require
some additional manufacturing methods to increase the product size from
SRU-sized components to 2 \textmu{}m \(\times\) 2 \textmu{}m \(\times\) 
2 \textmu{}m. Various methods of
accomplishing this are discussed in
\hyperref[additional-concepts-for-building-2-uxb5m-products]{Additional
concepts for building 2 \textmu{}m products (Section~\ref*{additional-concepts-for-building-2-uxb5m-products})}.

Unlike populated dies, which would themselves be products and could be
handled as conventional macroscopic objects, medical nanorobots are
microscopic in size and would have to be exported from the manufacturing
system. As such bots would typically operate in a fluid environment, we
might export them into the feedstock solution and then filter them out.
We do not further address this issue in this paper.

An alternative manufacturing approach might be to build product objects
``above'' a fully populated die of SRUs. In this approach, each SRU on a
fully populated die assembles SRU-sized product objects together in the
liquid environment ``above'' the plane of the SRUs. Additional SRU-sized
product objects (``product modules'' or just ``modules'') could be added
to the assembly every time the SRUs manufactured an additional die-full
of modules. If additional modules were added ``beneath'' the growing
assembly of modules, there is no hard limit on the thickness of the
assembly of modules being pushed up from the die surface by the SRUs.
See \hyperref[bigger-than-an-sru]{Bigger than an SRU (Section~\ref*{bigger-than-an-sru})}.

\subsection{Summary}\label{summary}

Nanofactories use vacuum mechanosynthesis of a specified set of elements
to build products, including more nanofactories. Our baseline palette of
elements is H, B, C, N, O, Si, Ge, and Pt. Hydrogen and carbon provide
structural elements (diamond, lonsdaleite, nanotubes), wires in the form
of armchair \((n,n)\) nanotubes, and insulators in the form of defect-free diamond or
lonsdaleite, and possibly polyethylene. Germanium is included because it
forms weaker bonds than B, C, N, and O. For example, as Ge--C bonds are
weaker than C--C bonds, we can use germanium-tipped tools to deposit and
release carbon fragments in 
a controlled fashion \cite{REF009,REF036,REF072,REF086}.

We add nitrogen and boron because they can form dipolar bonds, which are
very useful in bonding AP Blocks together using bonds that are
reasonably strong but which allow disassembly (should that prove
necessary). Dipolar bonds are also convenient in generating blocks from
larger diamondoid structures (``\hyperref[glossary:blockify]{blockification}''). Starting with a solid
block of a diamondoid workpiece, we can carve it into blocks by
carefully replacing selected adjacent bonded atoms, such as C-C, Si-C,
or the like, with adjacent B-N atoms that form a (weaker but
structurally similar) dipolar bond. Boron and nitrogen also form boron nitride structures, including
\hyperref[glossary:h-bn]{hexagonal boron nitride (h-BN)}. These materials have useful structural,
physical, and electronic properties.

Si, along with C, forms silicon carbide. This material is strong, and
its geometry can be usefully modified by substituting Si for C or C for
Si. In addition, there is an entire industry based on silicon which we
can benefit from. Starting a build from a silicon surface is
particularly well studied and experimentally supported.

Oxygen is particularly useful in stabilizing certain diamond surfaces,
such as the \((100)\) surface. It can also form dipolar bonds with boron.
When combined with silicon (as in quartz) it makes an effective
insulator.

Platinum rounds out our list of eight elements. 
We use it for its catalytic abilities, 
particularly for the generation of H\(_{2}\) gas.
The inclusion of Pt emphasizes that mechanosynthesis is 
not restricted to \hyperref[glossary:diamondoid]{diamondoid} materials.

\textbf{We adopt these eight elements, H, B, C, N, O, Si, Ge, and Pt, as
our baseline}. While still limiting our palette to only eight of the
over 100 elements in the full periodic table, this still opens a very
large range of options, some of which will be discussed later. Using
these eight elements in the design of our baseline nanofactory makes the
design easier than it would be with a more limited subset, while still being a small
enough set to make experimental realization feasible.

\clearpage
\section{The Simple Replicating Unit or
SRU}\label{the-simple-replicating-unit-or-sru}

\subsection{Introduction}\label{introduction-1}

\begin{figure}[htbp]
  \centering
  \hypertarget{fig:023-cartoons-of-srus-on-a-surface-an-sru-with-a-daughter-emerging-and-a-fabr}{}%
  \includegraphics[width=6.25in,height=0.72\textheight,keepaspectratio]{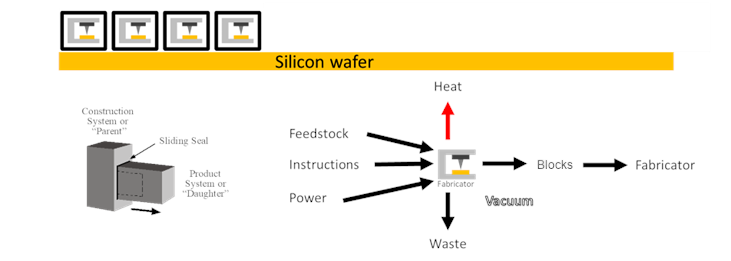}
  \caption{SRUs on a surface, daughter extrusion, and the fabricator.}
  \label{fig:srus-on-a-surface-daughter-extrusion-and-the-fabricator}
\end{figure}

In this section we walk through the physical layout of the baseline SRU
(Figure~\ref{fig:srus-on-a-surface-daughter-extrusion-and-the-fabricator}).

An \textbf{SRU}, or \textbf{S}imple \textbf{R}eplicating \textbf{U}nit,
is

\begin{enumerate}
\def\labelenumi{\arabic{enumi}.}
\item
  A \textbf{fabricator}
\item
  In a vacuum tight \textbf{shell}
\item
  On a silicon die that provides \textbf{power} and \textbf{control}
\item
  That can \textbf{assemble} a \textbf{daughter} SRU
\item
  Which is then \textbf{moved} to an open \textbf{site} on the \textbf{die}
\end{enumerate}

\subsubsection{SRU layout}\label{sru-layout}

\begin{figure}[htbp]
  \centering
  \hypertarget{fig:024-cutaway-side-and-top-view-of-an-sru-showing-major-components-and-dimensi}{}%
  \includegraphics[width=6.25in,height=0.72\textheight,keepaspectratio]{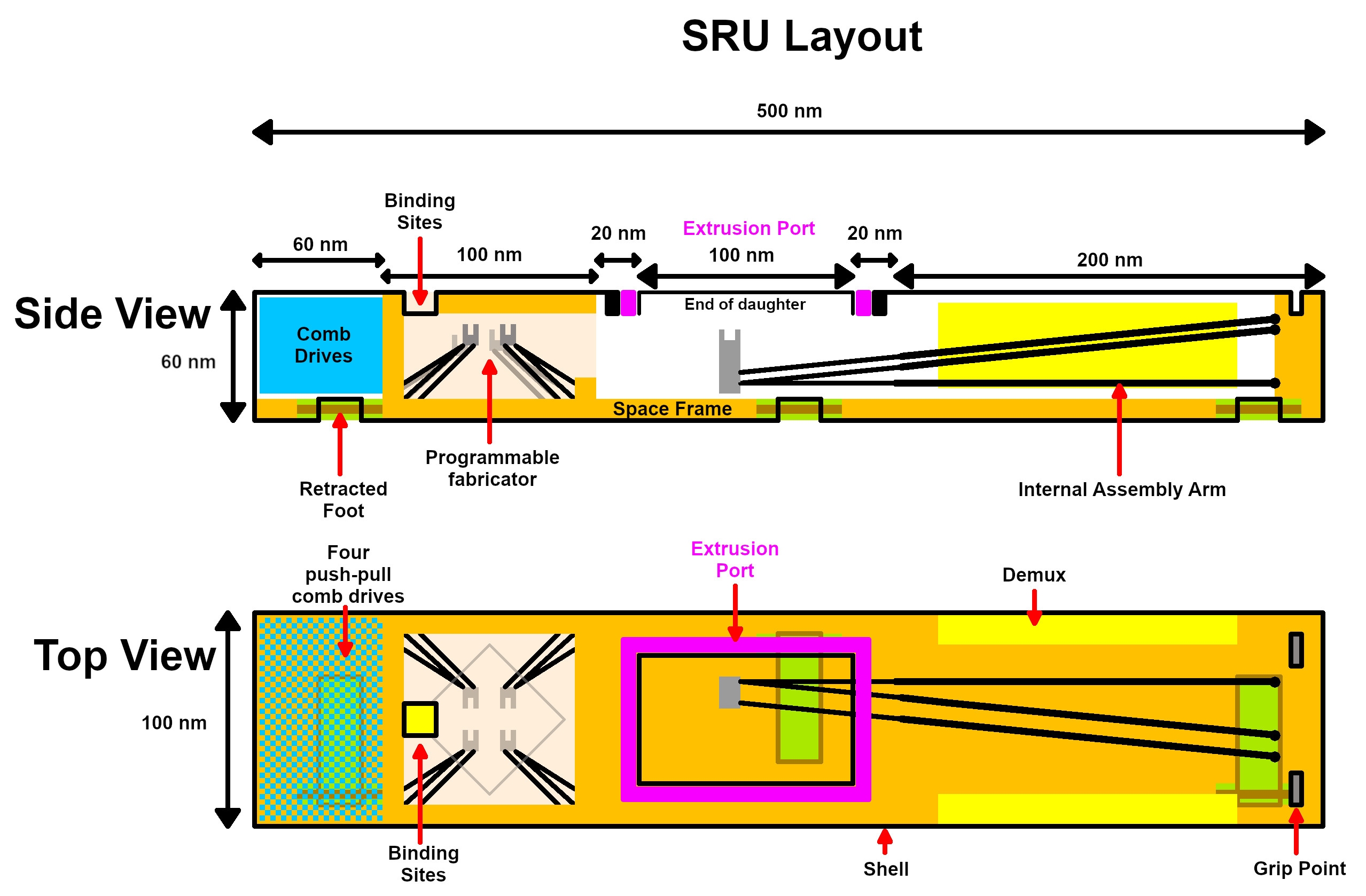}
  \caption{SRU layout, major components, and dimensions.}
  \label{fig:sru-layout-major-components-and-dimensions}
\end{figure}

The illustration in Figure~\ref{fig:sru-layout-major-components-and-dimensions} shows the SRU immediately after extrusion from its
parent. The SRU is 500 nm \(\times\) 100 nm \(\times\) 60 nm. During extrusion, nothing
extends beyond the 100 nm \(\times\) 60 nm cross section. The \hyperref[glossary:es]{Extrusion Sleeve}
(ES) of the SRU has not yet been extruded and the \hyperref[glossary:eaa]{External Assembly Arm}
has not yet been attached to the surface of the shell.

This cartoon omits many details, including control lines (\hyperref[glossary:binary-bowden-cable]{binary Bowden
cables} and wires), extrusion mechanisms, etc. The Stewart platforms are
indicated by three struts instead of six to avoid clutter. The cartoon
also omits the fact that a single SRU occupies an SRU site that is 600
nm \(\times\) 200 nm. The site is larger than the actual SRU to provide clearance
for operations involving the SRU, such as its initial placement on the
site.

\begin{figure}[htbp]
  \centering
  \hypertarget{fig:025-side-and-top-view-of-external-assembly-arm}{}%
  \includegraphics[width=3.9479in,height=0.72\textheight,keepaspectratio]{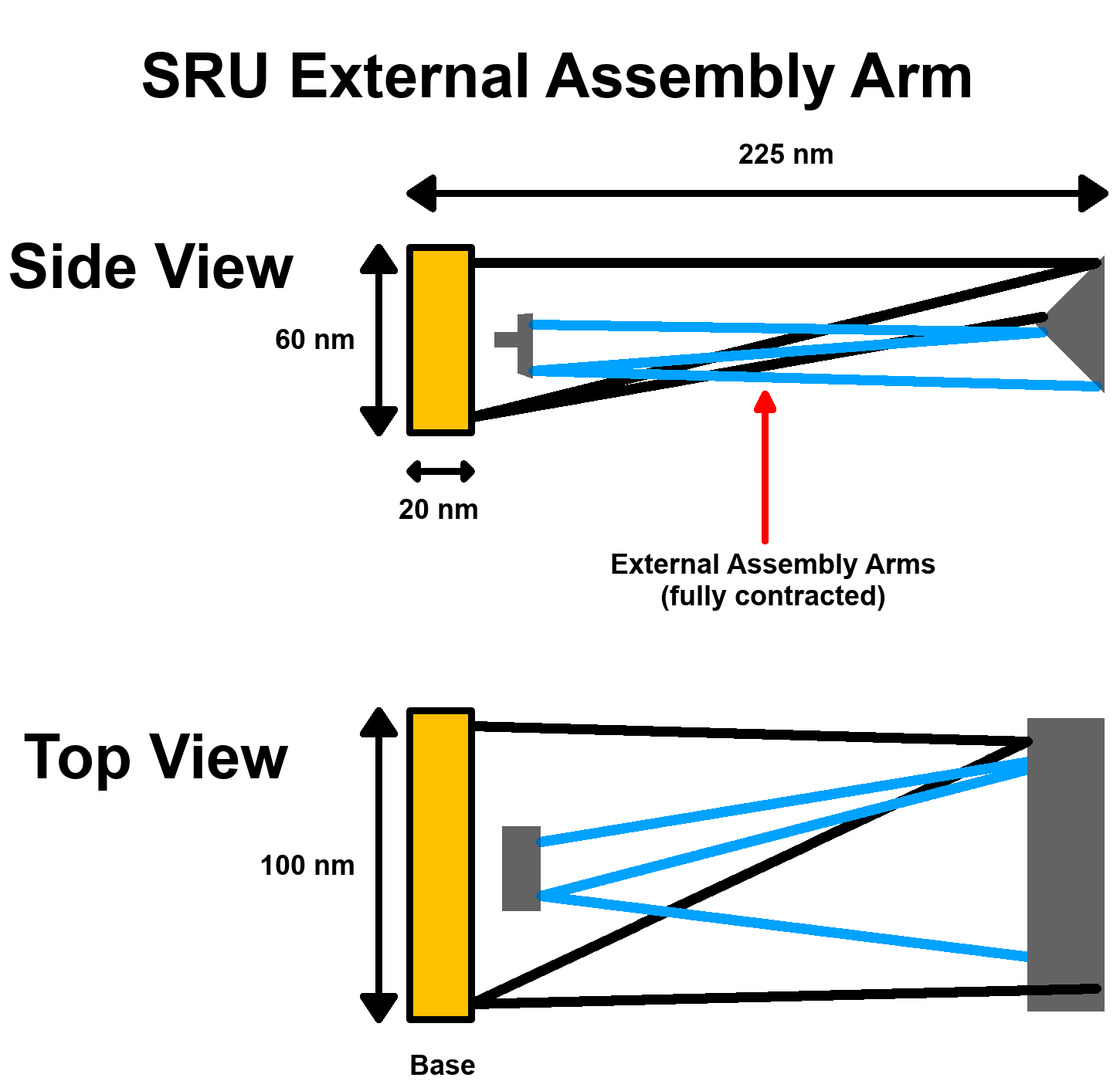}
  \caption{Side and top views of the External Assembly Arm.}
  \label{fig:side-and-top-views-of-the-external-assembly-arm}
\end{figure}

\begin{figure}[htbp]
  \centering
  \begin{minipage}[b]{3.0000in}
    \centering
    \hypertarget{fig:026-sru-extruding-a-daughter-through-the-eep-with-an-attached-eaa-on-its-hul}{}%
    \includegraphics[width=\linewidth,height=0.62\textheight,keepaspectratio]{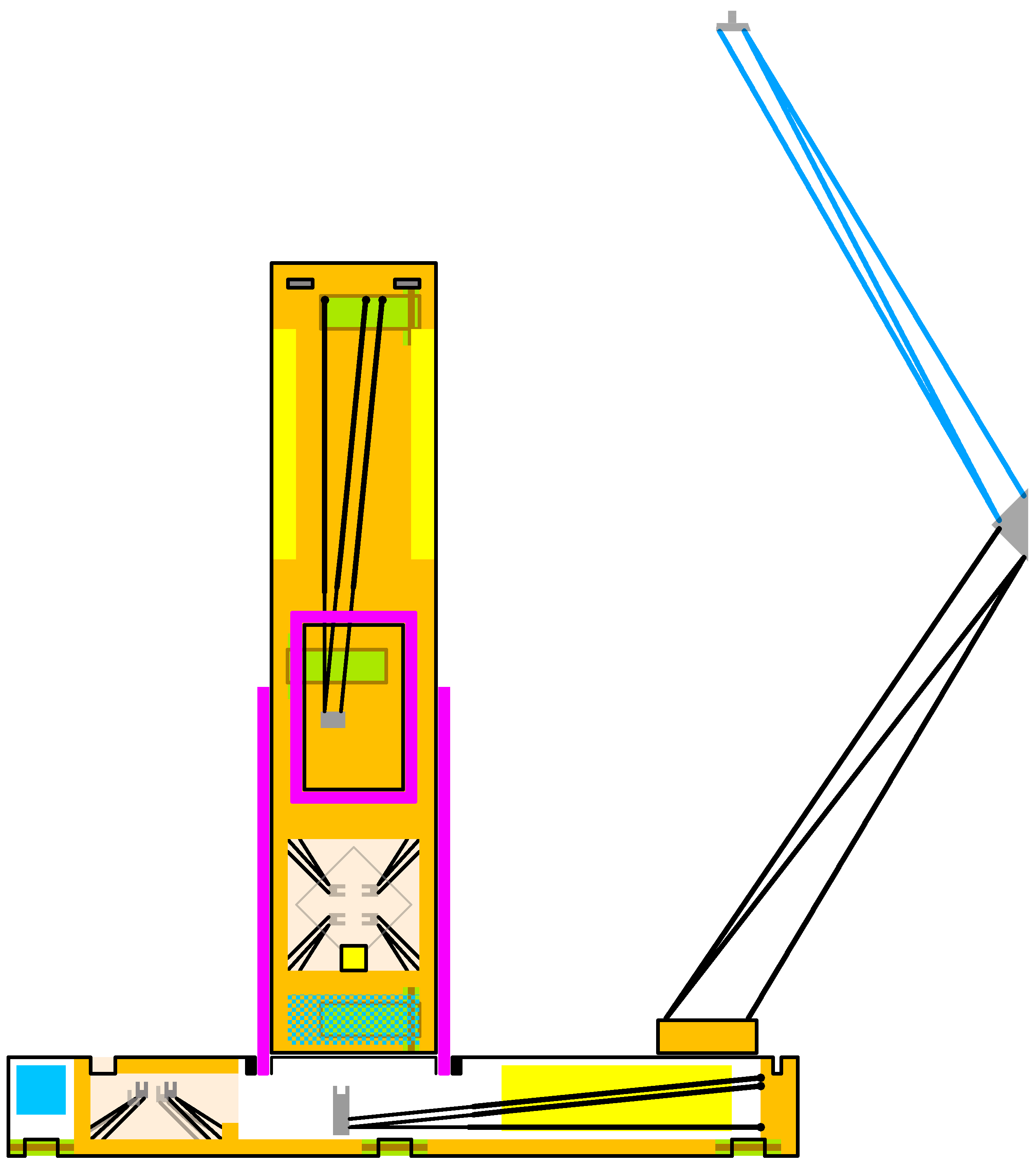}

    \smallskip (a)
  \end{minipage}%
  \hspace{0.015in}%
  \begin{minipage}[b]{3.0000in}
    \centering
    \hypertarget{fig:027-an-sru-extruding-a-folded-eaa-with-a-second-eaa-already-attached-to-its-}{}%
    \includegraphics[width=\linewidth,height=0.62\textheight,keepaspectratio]{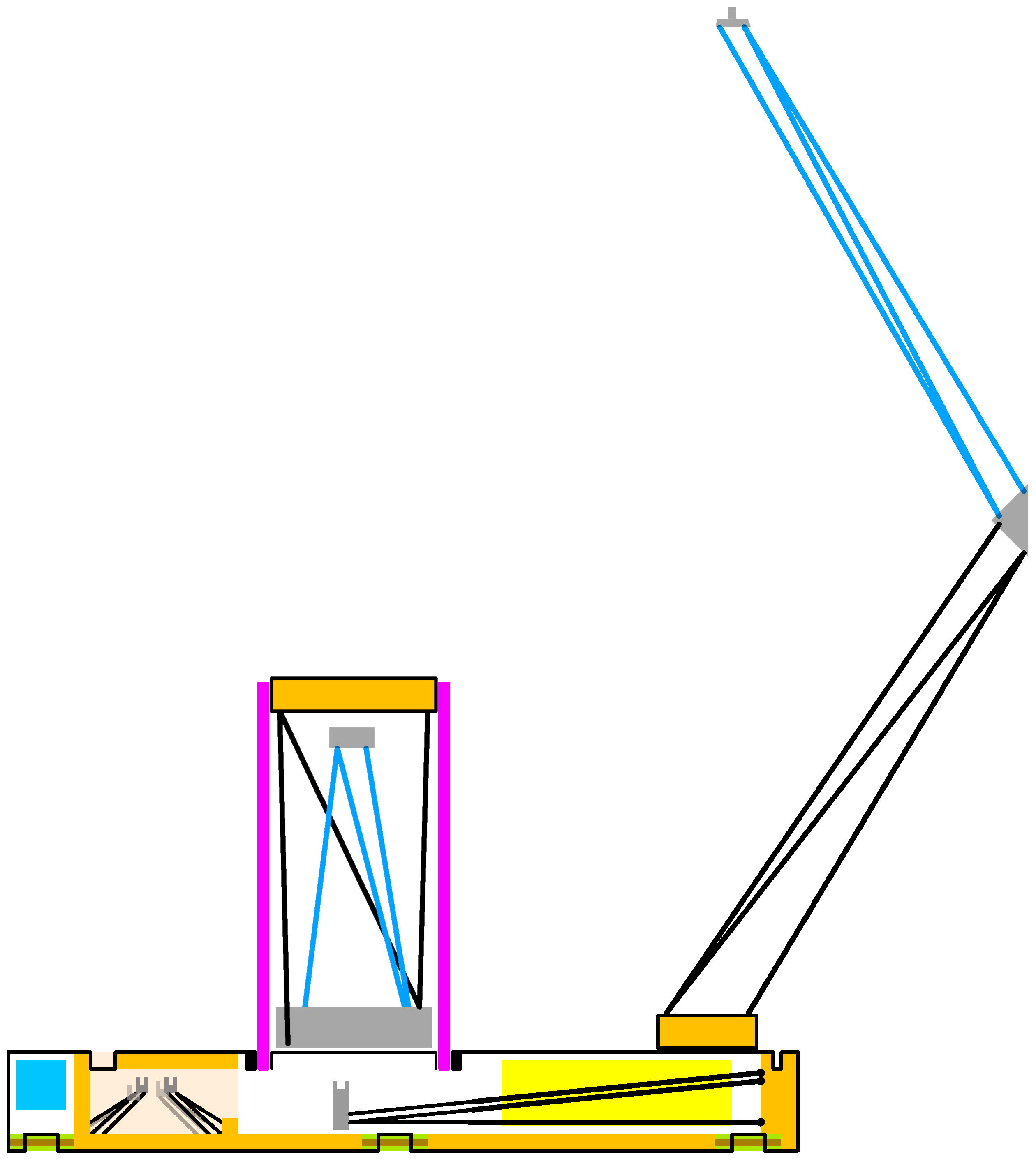}

    \smallskip (b)
  \end{minipage}%
  \caption{Daughter and External Assembly Arm extrusion: (a) daughter extrusion with
    the arm expanded; (b) extrusion of the folded arm.}
  \label{fig:daughter-and-external-assembly-arm-extrusion}
\end{figure}

The SRU External Assembly Arm (EAA) is shown in Figure~\ref{fig:side-and-top-views-of-the-external-assembly-arm}. It is a two-stage
Stewart platform that provides 12DOF for manipulating assemblies
external to the SRU. It is extruded as a separate product by the SRU.
When a parent SRU extrudes a daughter SRU, it then immediately extrudes
a daughter EAA, which it attaches to the daughter SRU (see
\hyperref[external-assembly-arm-eaa]{External Assembly Arm (EAA) (Section~\ref*{external-assembly-arm-eaa})}). The
60 nm by 100 nm base shown at the left end of the EAA creates a tight
seal with the ES while the EAA is being extruded, preventing flooding of
the SRU during this process, as shown in Figure~\ref{fig:daughter-and-external-assembly-arm-extrusion}(b).

The illustration in Figure~\ref{fig:daughter-and-external-assembly-arm-extrusion}(a) shows the SRU after it has extruded its ES (pink), which extends 225 nm above the shell of the parent SRU and surrounds
\(\sim\)half of the just manufactured daughter SRU. About 255 nm
of the daughter SRU extends above the ES, exposing the two \hyperref[glossary:grip-point]{grip points}
on the exterior of its shell at the top. The EAA is shown in its
expanded state mounted on the right of the SRU.

The illustration in Figure~\ref{fig:daughter-and-external-assembly-arm-extrusion}(b) shows the just extruded EAA in its contracted state with its
base just emerging from the ES. The parent's expanded EAA, if it has previously grasped and is holding the daughter SRU, can attach the daughter SRU to the base of the daughter's emerging EAA. The base, together with
the ES, prevents flooding of the parent SRU.

\subsection{Shell}\label{shell}

The shell is 500 nm long, 100 nm wide, 60 nm high, and \(\sim\)1
nm thick. The shell is made of AP Blocks. A large part of the atom count
(almost half) is in the shell.

The shell separates the inside of the SRU, which is vacuum, from the
outside, which is a mixture of feedstock molecules.

Everything inside the shell is eutactic (atomically precise, ``well
ordered''). The shell itself is also atomically precise and eutactic. In
a eutactic structure the position of every atom is the result of
deliberate design, other than positional variations caused by thermal
noise. In ``typical'' eutactic structures, every atom is in a single,
known position (other than thermal noise). There are a few
error-correction methods that allow for the eutactic system to be in one
of two or three possible states which will, after appropriate
conditional tests and conditional operations have been performed, be
merged back into a single corrected state (see
\hyperref[simple-closed-loop-mechanosynthesis]{Simple Closed Loop
Mechanosynthesis (Section~\ref*{simple-closed-loop-mechanosynthesis})}). Today, these multi-state configurations are expected
to be of short duration and to converge rapidly back into a single
corrected state. Complex multi-state configurations of long duration
would be possible but remain for future research to explore.

Everything outside the shell (other than the external assembly arm and
the extrusion sleeve) is non-eutactic (not atomically precise). It is
part of the support environment and is manufactured by conventional
methods.

Other inert environments inside the shell are possible. We might, for
example, use gaseous helium. While this might seem to violate our
definition of a eutactic environment, gaseous helium is inert and would
not alter any fundamental assumptions about the operation of the SRU.
The use of helium gas as an inert internal environment would result in a
system where the location of the helium atoms was largely unknown, but
the system could still be classed as ``eutactic'', giving some idea of
the issues involved in a precise definition of ``eutactic''. The design
of atomically precise hydraulic systems, where the working fluid is
counted in and out molecule by molecule but the precise locations of
individual molecules of working fluid are unknown, presents a similar
issue. Such a hydraulic piston could achieve positional accuracy better than 20 pm \cite{REF047}.

The shell might not be sufficiently rigid to support assembly operations
(among other structural concerns), so a rigid \hyperref[glossary:space-frame]{space frame} (see
\hyperref[introduction-to-space-frames]{introduction to space frames (Section~\ref*{introduction-to-space-frames})})
has been added inside the shell to provide a "shop floor" upon which
"equipment" can be mounted. The space frame is expected to have an atom
count that is less than the atom count of the shell but similar in
magnitude.

The space frame consists of struts and nodes. If a strut is 10 times as
long as it is wide, then a strut with a square cross section with sides of 1 nm (area 1 nm\(^{2}\))
would be 10 nm in length. This corresponds roughly to the pictured 10 nm
thick space frame shown at the bottom of the side view. Taking a space
frame with cubic unit cells, each unit cell being 10 nm on each edge, three axial struts per unit cell (one along each of X, Y, and Z), each 10 nm long, and three face-diagonal struts (in XY, YZ, and ZX), each \(\sqrt{2}\times10\,\mathrm{nm}\) long, gives a total
volume of \(\sim\)72 nm\(^{3}\) per unit cell for the
struts. This unit cell has a total volume of 1,000
nm\(^{3}\), giving a density of \(\sim\)7\% for such a
space frame. As the space frame is 10 nm thick, while the shell is
\(\sim\)1 nm thick, the atom count for a similar length of space
frame should be \(\sim\)70\% of the atom count of the shell.

We conclude that a 10 nm thick space frame can provide considerable
additional stiffness in support of a \(\sim\)1 nm thick vacuum
tight shell, and that the 10 nm thick space frame would add less than
the mass of the \(\sim\)1 nm thick shell. A quantitative analysis
of the increased stiffness is needed.

\subsection{Control}\label{control}

\subsubsection{Contact pillars}\label{contact-pillars}

Each SRU site has six conductive contact pillars connected by vias to
buried power, ground, and data conductors. The contact pillars are
manufactured by conventional semiconductor manufacturing techniques. The
contact pillars rise \(\sim\)60 nm above the surface. Each
contact pillar is rectangular in outline, about 60 nm \(\times\) 40 nm. They are
arranged in three opposed pairs. The long sides of each contact pillar
face the other contact pillar in the pair. The facing surfaces are
\(\sim\)40 nm apart. The SRU is positioned on top of the contact
pillars. After placement, the SRU extends three ``feet'', one into the gap between the two pillars of each pair. It then drives two opposed contact spikes from
each foot into the two contact pillars, making two separate electrical
connections per foot. The opposed lateral forces cancel. The contact
spikes are driven into the contact pillars at a slightly upward angle,
pulling the SRU slightly closer to the surface after they are driven
home. The contact spikes, assumed here to be nanotubes, provide both electrical contact and passive mechanical
retention without thermal annealing.

\begin{figure}[htbp]
  \centering
  \hypertarget{fig:028-layout-of-six-pillars-on-a-site}{}%
  \includegraphics[width=3.776in,height=0.72\textheight,keepaspectratio]{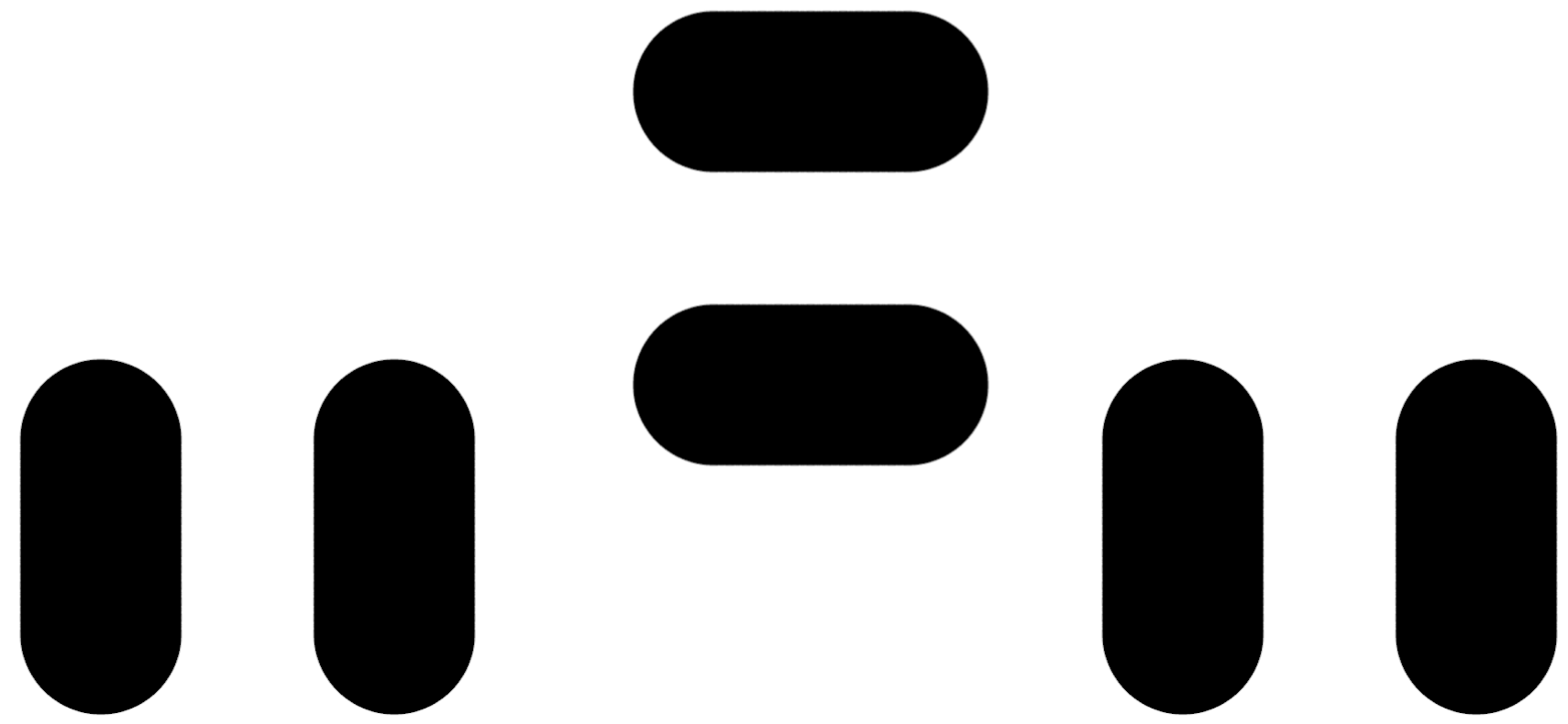}
  \caption{Arrangement of six contact pillars at an SRU site.}
  \label{fig:arrangement-of-six-contact-pillars-at-an-sru-site}
\end{figure}

A possible geometry is shown in Figure~\ref{fig:arrangement-of-six-contact-pillars-at-an-sru-site}.

\begin{figure}[htbp]
  \centering
  \hypertarget{fig:029-picture-1}{}%
  \includegraphics[width=4.2121in,height=0.72\textheight,keepaspectratio]{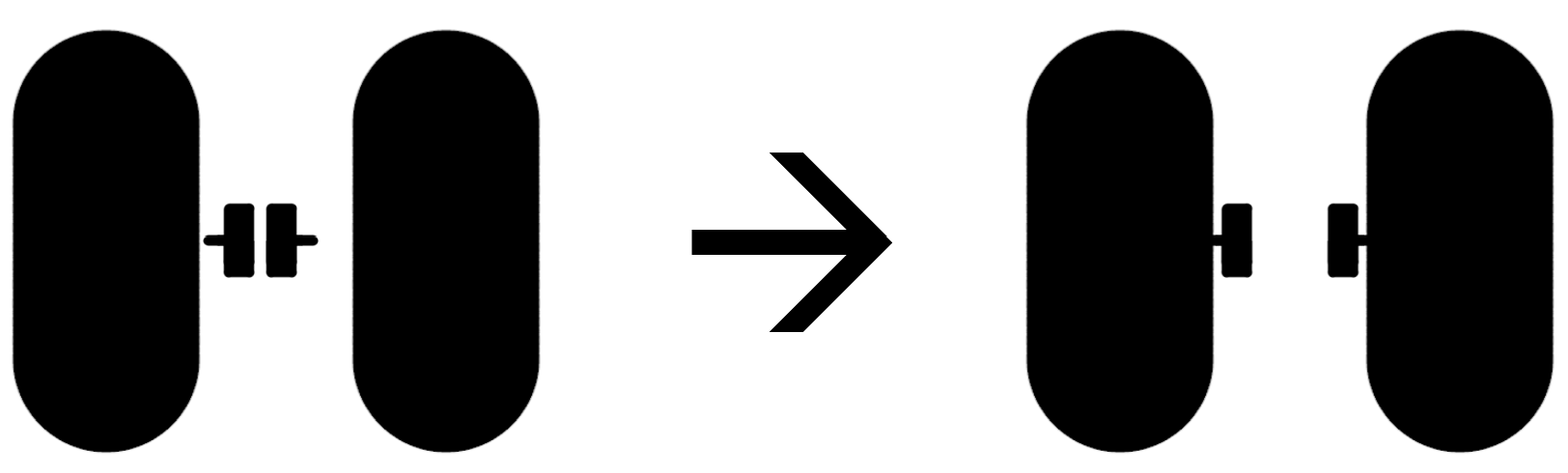}
  \caption{Self-centering of contact spikes on the contact pillars.}
  \label{fig:self-centering-of-contact-spikes-on-the-contact-pillars}
\end{figure}

The contact spikes self-center when they are driven into the contact
pillars. Even though the foot in the left panel is left-of-center, when
the two contact spikes are driven into their respective contact pillars,
the foot will be centered, as shown in the right panel (Figure~\ref{fig:self-centering-of-contact-spikes-on-the-contact-pillars}).

This self-centering is left-right for the left and right pairs of
contact pillars but is up-down for the central pair of contact pillars,
which are rotated 90\textdegree{} with respect to the left and right pairs. The feet
are designed to allow movement in the direction orthogonal to the
self-centering direction, allowing the feet to self-center the SRU in
both X and Y. This is a natural outcome if the feet are lowered into
position by rotation.

While this self-centering allows for control of two \hyperref[glossary:dof]{degrees of freedom},
and possibly three, the SRU has six positional degrees of freedom. There
are six contact pillars, so in principle if each contact pillar can
control one degree of freedom, we could control all six degrees of
freedom if there was one contact point between the SRU and each pillar.
Whether we should use the contact pillars for such positional control
while also using them for electrical contact
is unclear. We could add additional pillars or other features
specifically for positional control of the SRU. A great deal depends on
the details of the design of the pillars and their interaction with the
silicon surface.

The baseline assumption is that more complex positional control will not
be needed, but control of the SRU in 6DOF with respect to surface
alignment features is available as a risk mitigation; see
\hyperref[self-alignment-of-the-sru-in-6dof]{Self-alignment of the SRU
in 6DOF (Section~\ref*{self-alignment-of-the-sru-in-6dof})}.

Buried conductors carry Ground, \hyperref[glossary:v]{V+}, \hyperref[glossary:s1-s2-d1-d2]{S1}, S2, D1 and D2 across the die.
See \hyperref[the-demux]{The demux (Section~\ref*{the-demux})} for a brief overview of their
significance. Vias carry the signals from lower layers to the surface. A
single SRU with a 500 nm by 100 nm footprint would then sit on the die and connect electrically to the six contact pillars. The baseline assumes we adopt
some mechanism for self-alignment of the SRU with respect to features on
the silicon surface.

\subsubsection{Feet}\label{feet}

There are three feet, each 10 nm \(\times\) 20 nm \(\times\) 60 nm in size. They are held
in three indented cavities in the shell of about the same dimensions. A
shaft with an axis 5 nm from the end of the 60 nm length and anchored in
the SRU enables each foot to be rotated outwards until it extends at
right angles some 50 nm from the SRU. Once extended, one spike on each side of the foot can be thrust into the adjacent contact pillars.
As there are three feet, this enables contact to be made with six
contact pillars. Conveniently, this is the number of connections
required to drive the six electrical inputs to the baseline SRU: Ground,
V+, S1, S2, D1 and D2. See \hyperref[the-demux]{The demux (Section~\ref*{the-demux})} for more
information on these six electrical inputs.

More contact pillars could provide a higher data
rate to the SRU, resulting in a faster build rate but also drawing more
power and generating more heat.

Two feet are located at the ends of the SRU, and one foot in the middle.
The central foot is rotated 90\textdegree{} with respect to the other two feet. As
each foot must drive contacts into two contact pillars, we need to have
an electrically separate connection on each side of each foot.

The dimensions are as proposed above.

With these dimensions, we would have to extend a spike more than 10 nm from each side of each 20 nm wide foot, and possibly as much as 20 nm
or even somewhat more to make reliable contact with the contact pillar.
The greater extension of the spike might be needed if the foot were
off-center in the space between contact pillars, possibly pushing
against one of the contact pillars on one side and leaving a wider gap
on the other side.

Final foot design must be done in conjunction with the design of the die
to which the SRU will be attached.

\subsubsection{Wires}\label{wires}

There are six wires from the feet to the
\hyperref[differential-comb-drives]{Differential comb drives (Section~\ref*{differential-comb-drives})}.

The wires in the baseline design are (4,4) carbon nanotubes. The \((n,n)\)
\hyperref[glossary:glo-024]{armchair} nanotubes, including the (4,4) nanotube, are metallic. Although
the smaller (3,3) armchair nanotube has been observed experimentally,
its stability without the protection of a surrounding nanotube is
uncertain \cite{REF140}. Risk-reduction work is still needed to
demonstrate that short, unpassivated (4,4) nanotubes are stable in the
eutactic UHV environment and can be fused into longer conductive wires.

\begin{figure}[htbp]
  \centering
  \hypertarget{fig:030-picture-1}{}%
  \includegraphics[width=2.6585in,height=0.72\textheight,keepaspectratio]{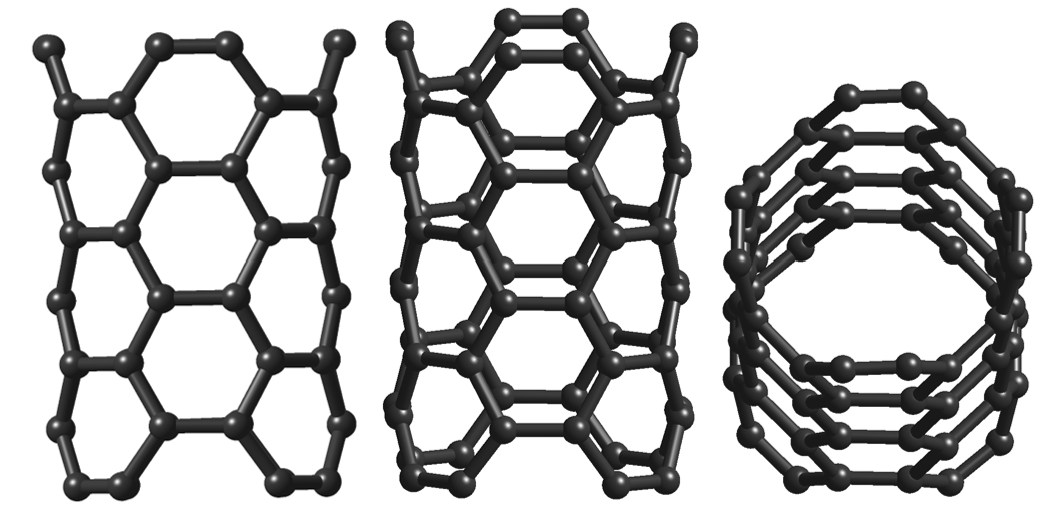}
  \caption{Molecular wire models calculated with AM1.}
  \label{fig:molecular-wire-models-calculated-with-am1}
\end{figure}

Three views of a 64-atom segment of a (4,4) carbon nanotube, minimized
with HyperChem's implementation of \hyperref[glossary:glo-048]{AM1}, are shown in Figure~\ref{fig:molecular-wire-models-calculated-with-am1}.

\subsubsection{Differential comb drives}\label{differential-comb-drives}

A differential comb drive converts a binary electrical signal (logical 0
or logical 1) into a binary mechanical signal in a binary Bowden cable
(logical 0 or logical 1). The binary electrical signal can be either V+
or Ground. If a logical 0 is represented by Ground, then the
illustration of a differential comb drive shows it with an input of
Ground (logical 0) and the comb drive all the way to the right
(mechanical logic 0). If the electrical signal switches to logical 1
(V+), then the differential comb drive would swing to its leftmost
position and would drive the attached inner cable of the binary Bowden
cable leftward as well. By this means, the comb drives in the SRU
convert binary electrical inputs into binary mechanical outputs.

\begin{figure}[htbp]
  \centering
  \begin{minipage}[b]{3.0000in}
    \centering
    \hypertarget{fig:031-differential-comb-drive}{}%
    \includegraphics[width=\linewidth,height=0.62\textheight,keepaspectratio]{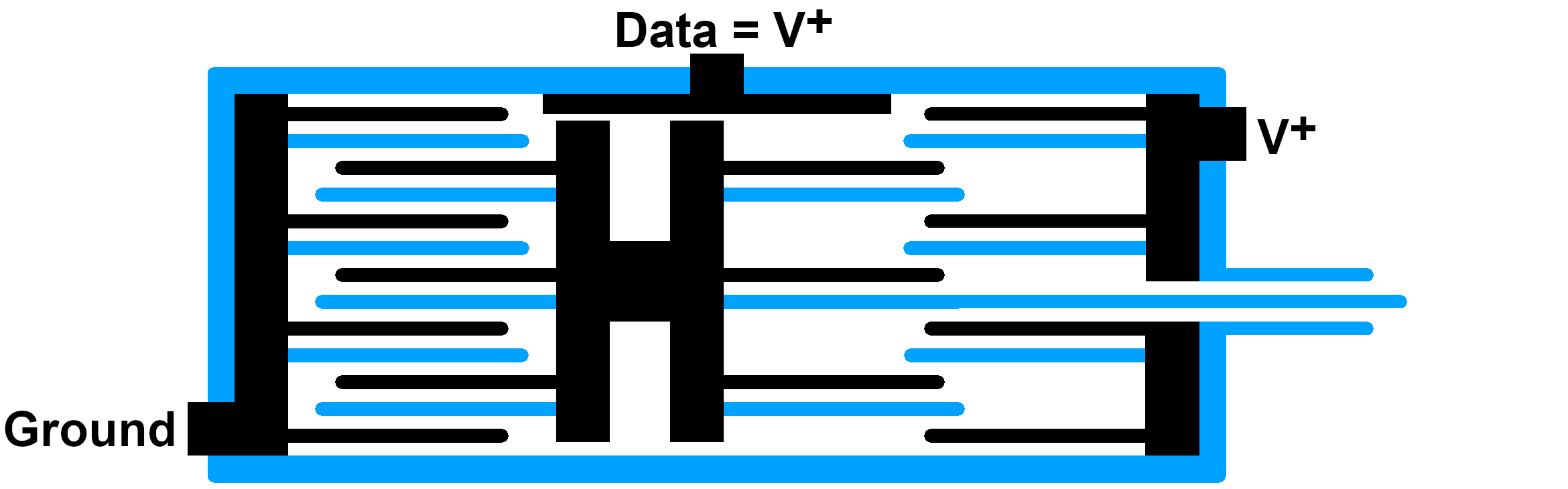}

    \smallskip (a)
  \end{minipage}%
  \hspace{0.015in}%
  \begin{minipage}[b]{3.0000in}
    \centering
    \hypertarget{fig:032-differential-comb-drive}{}%
    \includegraphics[width=\linewidth,height=0.62\textheight,keepaspectratio]{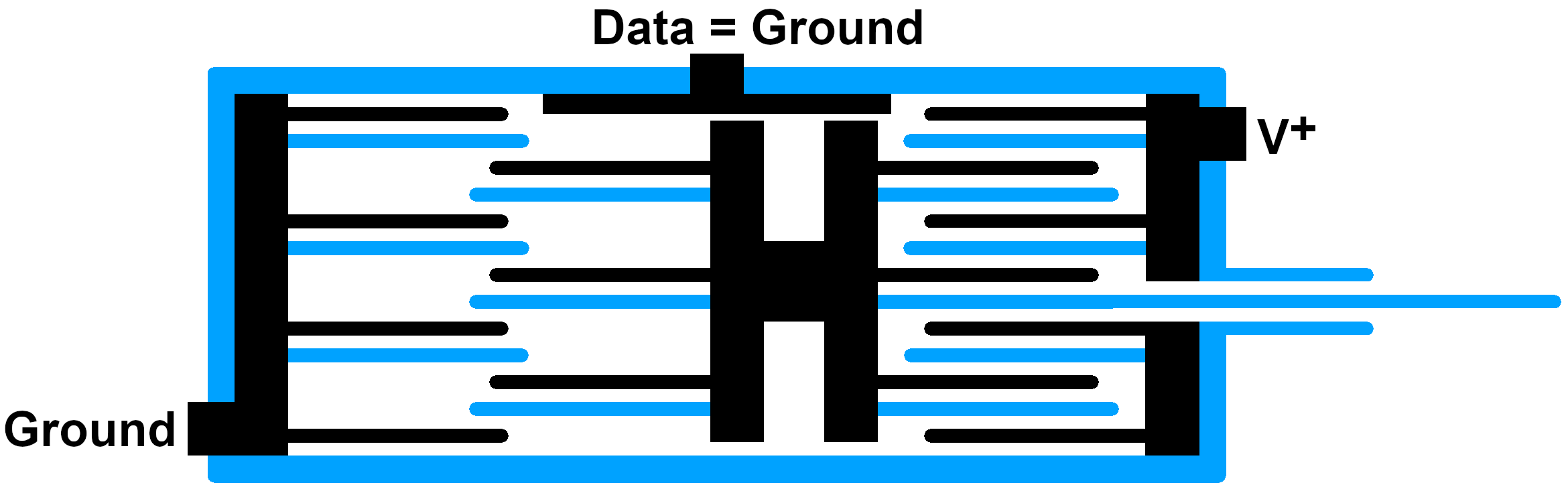}

    \smallskip (b)
  \end{minipage}%
  \caption{Differential comb drive displacement states: (a) Data = V+; (b) Data =
    Ground.}
  \label{fig:differential-comb-drive-displacement-states}
\end{figure}

All mechanical operations in the SRU are driven by four differential
comb drives. These four differential comb drives are in their turn
driven by six wires: Ground, V+, S1, S2, D1 and D2 (Figure~\ref{fig:differential-comb-drive-displacement-states}).

For a more complete description of differential comb drives, see
\hyperref[differential-electrostatic-comb-drives-for-all-actuation]{Differential
Electrostatic Comb Drives for All Actuation (Section~\ref*{differential-electrostatic-comb-drives-for-all-actuation})}.

The total volume allocated to the four differential comb drives operating on
0.19 V, with a 24 nm shuttle throw reduced 12:1 to a 2 nm output throw, is
227,205 nm\(^{3}\). The nominal output force is 1.25 nN before allowing
for shuttle acceleration, leaving approximately 1 nN available for actuation. See
\hyperref[baseline-design-for-a-differential-electrostatic-comb-drive]{Baseline
design for a differential electrostatic comb drive (Section~\ref*{baseline-design-for-a-differential-electrostatic-comb-drive})}.

The space available for differential comb drives is 95 nm \(\times\) 45 nm \(\times\) 57
nm = 243,675 nm\(^{3}\). We use all of it, mostly for the
comb drives but a little for supporting infrastructure.

The six electrical signals are:

\begin{enumerate}
\def\labelenumi{\arabic{enumi}.}
\item
  V+, the positive DC voltage supplied to the system, which is 0.19 V
\item
  Ground, 0 volts
\item
  S1, an abbreviation for ``Select One''
\item
  S2, an abbreviation for ``Select Two''
\item
  D1, an abbreviation for ``Drive One''
\item
  D2, an abbreviation for ``Drive Two''
\end{enumerate}

The labels ``S1'', ``S2'', ``D1'' and ``D2'' are also applied to the
corresponding contact pillars on the die surface, the internal wires
that carry the corresponding electrical signal, the differential comb
drives to which those wires are connected, and the binary Bowden cables
driven by those comb drives.

The labels ``V+'' and ``Ground'' are applied only to the appropriate
electrical contact pillars and the corresponding internal wires, not to
any comb drives or binary Bowden cables.

The data lines, S1, S2, D1 and D2, are binary and can be either V+ or
Ground. The binary Bowden cables S1, S2, D1 and D2 are the four inputs
to the \hyperref[glossary:demux]{demux}. For an explanation of what a demux is and what it does, as
well as what the four data lines do, see ``\hyperref[the-demux]{The
demux (Section~\ref*{the-demux})}''.

\subsubsection{Bowden cables}\label{bowden-cables}

\hyperref[glossary:bowden-cable]{Bowden cables}, much like the derailleur cables or brake cables in
bicycles, have an inner cable and an outer housing and can be used to transmit both
compressive and tensile forces. They can be used to conveniently
transmit force from the output of the differential comb drives to the
inputs of the demux, and from the outputs of the demux to the inputs of
the various devices around the SRU that need to be controlled. We
anticipate using binary Bowden cables, which need only allow the inner
cable to travel back and forth between two positions, separated by a
small distance, perhaps 2 nm. It is possible to use analog Bowden cables
for the transmission of analog data, such as an analog value between 0
and 1.~We do not anticipate using analog transmission, although this
would be possible. Multi-valued logic has generally lost against simple
binary logic except in specialized cases, such as high-density memory.

\subsubsection{The demux}\label{the-demux}

At a high level, a demux, or demultiplexer, takes a small number of
inputs and uses them to generate many outputs. This is most often used
when the data lines are relatively expensive compared with
the cost of the demultiplexer, and the lower data rate caused by using
fewer data lines is less significant than the cost savings. In our case,
we're taking four mechanical inputs provided by four binary Bowden
cables and generating \(\sim\)60 output pairs on
\(\sim\)120 binary Bowden cables (as discussed below).

The demux takes as input four binary Bowden cables: S1, S2, D1 and D2.
S1 and S2 (Select 1 and Select 2) select the pair of output binary
Bowden cables to be driven, while D1 and D2 (Drive 1 and Drive 2) drive
the selected output pair of binary Bowden cables. S1, S2, D1 and D2
begin their lives as electrical signals on wires, as discussed in the
section on \hyperref[differential-comb-drives]{differential comb
drives (Section~\ref*{differential-comb-drives})}. These signals then power four differential comb drives which
power four binary Bowden cables. All differential comb drives also each
have two more electrical inputs, V+ and Ground, which are also necessary
in the electrical-to-mechanical conversion process. In total, therefore,
there are six electrical inputs provided by six contact pillars on the
die that are carried into the SRU through three feet by six internal
wires (two wires per foot). These six electrical inputs are: V+, Ground,
S1, S2, D1 and D2.

For a broader discussion of the demux and the meaning of S1, S2, D1 and
D2, see \hyperref[broadcast-architecture]{Broadcast Architecture (Section~\ref*{broadcast-architecture})}.

There might be 60 outputs from the demux, each output consisting of two
binary Bowden cables. This implies the demux might have
\(\sim\)120 binary Bowden cables as outputs. The number of
outputs can be estimated as follows. There are 7 Stewart platforms in
the SRU. Four of these are in the \hyperref[glossary:programmable-fabricator]{programmable fabricator}, one is used
for the \hyperref[glossary:glo-006]{internal assembly arm}, and two (one on top of the other) are
used in the external assembly arm. Each of these Stewart platforms has
six struts, giving 6 degrees of freedom for each Stewart platform. We
assume the \hyperref[glossary:tool-holder]{tool holder} on each platform can grip a tool handle purely by
movements of the platform and does not require an additional explicit
degree of freedom to ``grip'' and ``ungrip'' the handle (see
\hyperref[stewart-platform]{Stewart platform (Section~\ref*{stewart-platform})}). This is 7 \(\times\) 6 = 42
degrees of freedom in the Stewart platforms, and perhaps another 8 to 12
or so degrees of freedom in various other devices, for a rough total
(with some additional margin) of 60 degrees of freedom, with each degree
of freedom being driven by two binary Bowden cables. This totals roughly
120 binary Bowden cables, which is a good enough approximation for the
moment.

\paragraph{The MacArthur Mechanism}\label{the-macarthur-mechanism}

\begin{figure}[htbp]
  \centering
  \hypertarget{fig:033-atomically-precise-animation-of-a-segment-of-the-demux-illustrating-the-}{}%
  \includegraphics[width=3.3333in,height=0.72\textheight,keepaspectratio]{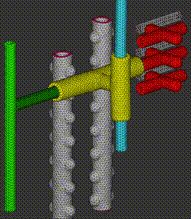}
  \caption{Atomically precise model of a demultiplexer segment by James MacArthur.}
  \label{fig:atomically-precise-model-of-a-macarthur-demultiplexer-segment}
\end{figure}

James MacArthur designed and modeled the atomically precise core of a
linear demultiplexer (see Figure~\ref{fig:atomically-precise-model-of-a-macarthur-demultiplexer-segment}), following exploration and
modeling work on several alternative designs \cite{REF148}.
The length of the demux is
two demux segments of 140 nm each, for a total length of 280 nm in the
\hyperref[sru-layout]{SRU layout (Section~\ref*{sru-layout})}, giving us 280/120 \(\approx\) 2.3 nm per
output, which should suffice. The two drive inputs to the demux, D1 and D2, operate in parallel, each driving one of the two 60-output demux segments. The two demuxes are physically positioned on opposite sides of
the SRU.

Three output nanotubes are shown in red. In the actual demux, there
would be \(\sim\)120 red output nanotubes, divided into two
groups of 60, one group driven by D1, the other by D2. The yellow
selector is moved from output to output by the two knobby nanotubes. 
The knobby nanotubes rotate beneath the yellow selector.
When one or both knobs face upwards, the two knobby nanotubes move the yellow selector to the next output.
Each knobby nanotube can individually slide past the yellow selector
when the knobs are rotated sideways,
while the other knobby nanotube holds the yellow selector
lever in position. Each knobby nanotube moves back and forth between two
axial positions and rotates between horizontal and vertical. That is, even
though the yellow selector moves between sixty different output
nanotubes, the two knobby nanotubes never move far at all: they just
move back and forth between two positions and rotate between
horizontal and vertical.

The two green nanotubes are driven by D1 and D2. The two green nanotubes
are not physically joined. The horizontal green nanotube slides along
the vertical green nanotube when the yellow selector is moved.
D1 drives the first
group of 60 outputs, and D2 drives the second group of sixty outputs.
Assume the picture is showing the first demux, driven by D1. When a
selected output is to be driven, a framework (not shown) drives the
entire long green vertical bar against the horizontal green bar which slides
through the yellow selector. When the long green bar pushes against the
horizontal green bar, the horizontal green bar then pushes against the
selected output.

There would be two yellow selectors, one selector for each group of
sixty red output nanotubes. Regardless of whether the two physical
demultiplexers are located apart from each other, side-by-side or one
after the other, the two logical selectors must be kept in logical sync
with each other. Keeping them in physical sync by having the yellow
selectors physically joined would be one implementation method for
keeping them in logical sync. In the present design, because the two
sections of the demux are physically separated, the yellow selectors in
the two separate sections will be driven in parallel by duplicated
copies of S1 and S2. That is, the two yellow selectors are not
physically joined together but must still be kept in logical sync. To do
this, the same signals will be used to drive both yellow selectors,
forcing both yellow selectors to move in sync even though they are
physically separated. This implies that the two input binary Bowden
cables carrying S1 and S2 must be split into four output cables carrying
S1A, S1B, S2A and S2B, with S1A = S1B and S2A = S2B. This physical
duplication of the signal carried by an input binary Bowden cable into
two output binary Bowden cables is not difficult, but it does imply that
S1 will have to deliver twice the force required to actuate S1A or S1B
individually. Similar comments apply to S2. This might require an
increase in the size of the comb drive driving S1 and S2. There is
substantial margin in the relevant parameters should this adjustment be
needed.

A \hyperref[glossary:glo-016]{four-phase clocking} sequence for the two knobby
nanotubes might be the following. If we assign the
knobby nanotubes the names of L (for Left) and R (for Right),
and treat their rotational positions as locked (the knob holds the yellow
selector in place) and unlocked (the knob is rotated out of the way and
does not hold the yellow selector in place), and start with L locked
and R unlocked, the four-phase clocking sequence might be:

\begin{enumerate}
\def\labelenumi{\arabic{enumi})}
\item
  Pull L back and push R forward (simultaneously), moving the selector back
  one
\item
  Unlock L and lock R (simultaneously), leaving the selector unchanged
\item
  Push L forward and pull R back (simultaneously), moving the selector back
  one
\item
  Lock L and unlock R (simultaneously), leaving the selector unchanged
\end{enumerate}

This sequence would advance the selector by two output positions per complete four-phase clock cycle. Reversing the sequence would move the selector in the opposite direction.

\paragraph{A screw drive}\label{a-screw-drive}

% Add reference to MacArthur et al. patent
We might use a variant of the MacArthur mechanism
\cite{REF148}
by driving the yellow selector
with a \hyperref[artificial-helical-structures-and-screw-drives]{screw
drive (Section~\ref*{artificial-helical-structures-and-screw-drives})} instead of with two knobby nanotubes. In this variant, the two
knobby nanotubes are replaced with a long screw, and the yellow selector
is attached to a nut that rides along the screw. The screw is rotated by
S1 and S2 in either a clockwise or counterclockwise direction. The pitch
of the threads moves the selector forwards or backwards one output after
a full four-phase clock cycle, depending on which direction the screw is
rotated.

As the screw's thermally induced angular uncertainty becomes worse the
longer the screw, and as any angular error translates into axial error
along the axis of the screw, this angular error must be carefully considered
and controlled in any design. By contrast, the MacArthur mechanism is
less sensitive to angular error. Until the angular error becomes so
large that the knobby nanotubes allow the selector to slip from one
position to the next, angular error does not cause axial error.

The axial positional uncertainty in a screw design,
where the screw has radius \(r\),
is:

% Check the following equations later
\begin{equation}
\sigma_z = \frac{p}{2\pi}\sqrt{\frac{k_B T L}{GJ}},
\end{equation}

where

\begin{equation}
J = \frac{\pi r^4}{2},
\end{equation}

\(k_B\) is Boltzmann\textquotesingle s constant,
\(J\) is the polar second moment of area,
\(L\) is the length of the screw,
\(r\) is the screw radius,
\(p\) is the screw lead,
\(T\) is the temperature, and
\(G\) is the shear modulus.
Reasonable approximations for our purpose might be:
\(L\) is 100 nm,
\(r\) is 1 nm,
for a single start
screw the screw lead is the same as the pitch
\(p\), which might be 0.7 nm,
\(T\) is 210 K, and
\(G\) for diamond is  \(\mathord{\sim}\)500 GPa.
This results in
\(\sigma_z \approx 2.14\,\mathrm{pm}\).

The binary Bowden cables from the demux to the four Stewart platforms of
the fabricator and the internal and external assembly Stewart platforms
are not shown on the layout. The binary Bowden cables to the second
external Stewart platform, which sits atop the first external Stewart
platform, are also not shown. Had they been shown, they would have
twined around the struts of the first external Stewart platform in a
loose-fitting helical fashion, allowing the struts to extend and
contract while not interfering with the function of the binary Bowden
cables that control the second external Stewart platform.

\subsection{Fabricator}\label{fabricator}

\subsubsection{Stewart platform}\label{stewart-platform}

\begin{figure}[htbp]
  \centering
  \hypertarget{fig:034-picture-1}{}%
  \includegraphics[width=1.8368in,height=0.72\textheight,keepaspectratio]{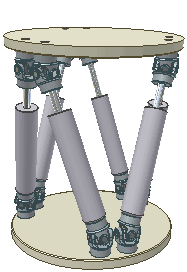}
  \caption{Stewart platform. Still frame from
    \href{https://commons.wikimedia.org/wiki/File:Hexapod_general_Anim.gif}{UtzOnBike’s
    \emph{Hexapod general Anim}} (frame 10), licensed under
    \href{https://creativecommons.org/licenses/by-sa/3.0/}{CC BY-SA 3.0}.}
  \label{fig:stewart-platform-arrangement}
\end{figure}

A Stewart platform consists of a base, a platform, and six struts. Each
strut can be lengthened or shortened. The platform can be positioned in
X, Y and Z and in roll, pitch and yaw with respect to the base.
Therefore, the Stewart platform is a 6DOF or six degrees of freedom
positional device. The geometry of Stewart platforms can vary
considerably, depending on the length of the struts, their positioning
on the platform and base, and the size and geometry of the platform and
base (Figure~\ref{fig:stewart-platform-arrangement}).

We assume the platform has a tool holder that can "pick up" or "put
down" a molecular tool. Each molecular tool has a handle which the tool
holder can grasp. The SRU fabricator has four Stewart platforms and can
wield four molecular tools at a time. The internal assembly arm wields
one tool, one end of which has a block-specific "\hyperref[glossary:glo-045]{gripper}" which grips a
block, while the other end has a handle that the tool holder can grasp.

We leave for future research a tool holder implemented as an active gripper with a single driven degree of freedom, as a hand might
close on the handle of a screwdriver. For the baseline, we assume the
tool holder is implemented purely by the positional motion of the
Stewart platform. Such passive robotic tool interface systems can have a
wide range of possible solutions. Various methods of sliding the tool
holder around or into the handle and possibly snapping it into place are
possible. \hyperref[glossary:glo-023]{van der Waals forces} rather than mechanical snaps could also
be used. Passive tool attachment avoids the need to provide an
additional active degree of freedom to attach and detach the handle,
reducing the need for an additional control line to the tool holder
\cite{REF040}. Similar comments apply to the external assembly arm, which
has an EAA tool holder that grasps the grip point on the external shell
of the SRU. See the discussion under \hyperref[assembly-tools]{Assembly
tools (Section~\ref*{assembly-tools})}.

\paragraph{Stewart Platform Strut}\label{stewart-platform-strut}

\begin{figure}[htbp]
  \centering
  \hypertarget{fig:035-picture-1}{}%
  \includegraphics[width=1.8985in,height=0.72\textheight,keepaspectratio]{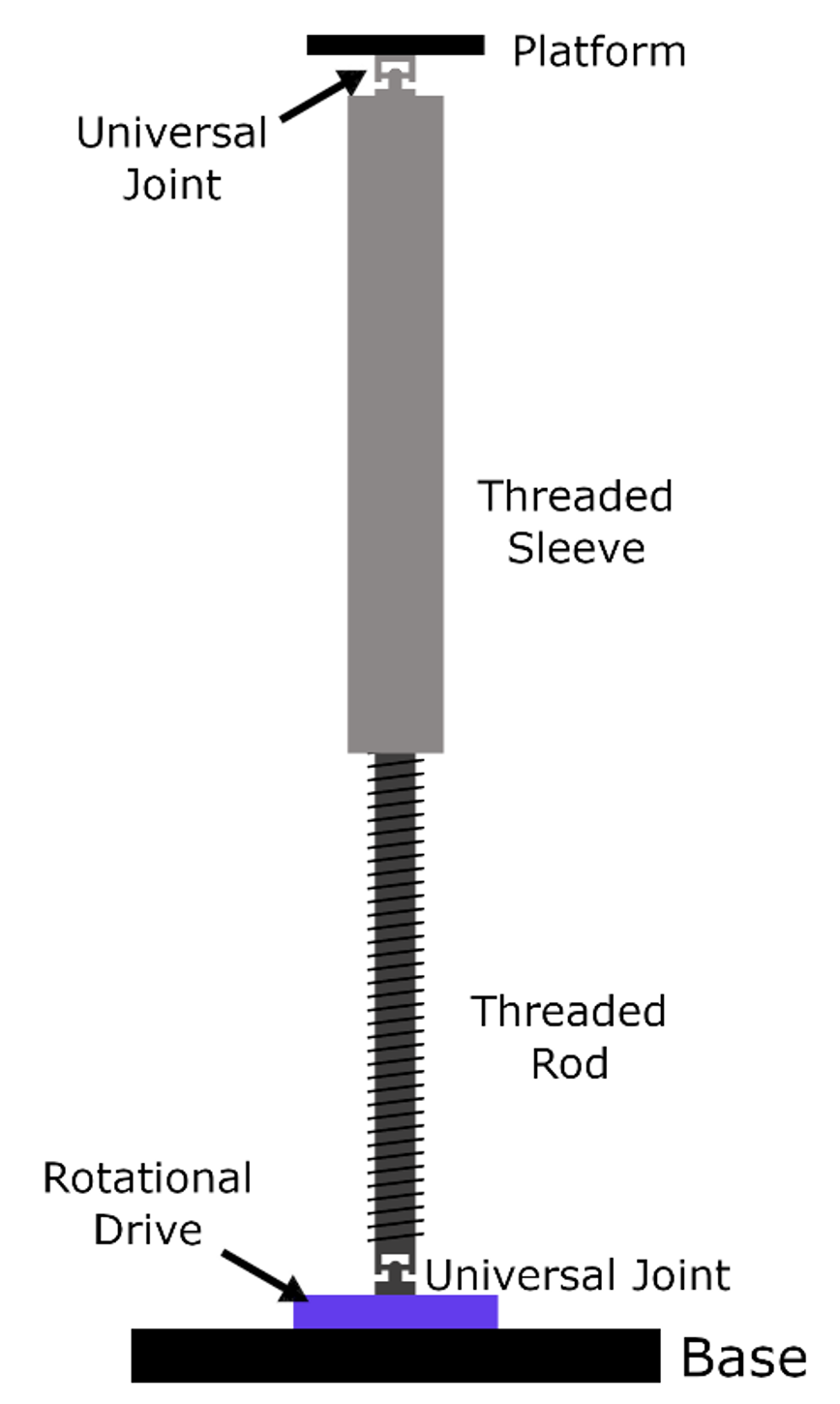}
  \caption{Threaded strut of a Stewart platform.}
  \label{fig:threaded-strut-of-a-stewart-platform}
\end{figure}

Each strut (Figure~\ref{fig:threaded-strut-of-a-stewart-platform})
consists of a threaded rod and a long internally threaded
sleeve (coupling nut), with both components contributing to the total
adjustable length of the actuator. Rotation of the threaded rod with
respect to the threaded sleeve causes the strut to lengthen or shorten,
much as a nut on a threaded rod will move along the rod when the rod is
rotated.

For our Stewart platform, each strut is driven by a pair of binary
Bowden cables. The pair of binary Bowden cables causes a rotational drive
to rotate the threaded rod in fixed rotational increments. This stepped
rotation can be either clockwise or counterclockwise, causing the strut
to extend or contract by a fixed increment. Each step causes the strut
to extend or contract by approximately 20 pm. See
\hyperref[driving-a-screw-drive-with-four-phase-logic]{Driving a screw
drive with four-phase logic (Section~\ref*{driving-a-screw-drive-with-four-phase-logic})} for more details.

The threaded rod and threaded sleeve are both
\hyperref[helical-structures]{helical structures (Section~\ref*{helical-structures})}. Such structures can
be made by repeating a single molecule, protein, or unit. Examples
include the tobacco mosaic virus and microtubules in cells. For our
design, the single repeating unit will be a block. See
\hyperref[impact-on-axial-stiffness-of-using-ap-blocks-for-struts]{Impact
on axial stiffness of using AP Blocks for struts (Section~\ref*{impact-on-axial-stiffness-of-using-ap-blocks-for-struts})} for a design approach
that maintains stiffness in a blockified design.

\subsubsection{Programmable fabricator}\label{programmable-fabricator}

Rather than use a hard-coded (hard automation) metabolizer, the baseline
SRU uses a programmable fabricator that doubles as a metabolizer
to metabolize feedstock. It has four six-degree-of-freedom positional
devices (Stewart platforms) that terminate in tool holders, allowing
them to pick up and put down a wide range of tools held in tool racks.
These programmable positional devices should also be able to handle all
the metabolic reactions involved in processing feedstock and recharging
molecular tools. This means the actual metabolic reactions can be
modified late in the design cycle, the changes being made by alterations
to the software driving the programmable fabricator.

The use of four 6DOF manipulators for the programmable fabricator was
suggested by informal conversations suggesting that this should be
sufficient for both metabolizing feedstock and recharging molecular
tools. It's also consistent with the fact that four tool tips each with
6DOF were sufficient for all the mechanosynthetic reactions in \emph{A
Minimal Toolset for Positional Diamond Mechanosynthesis} \cite{REF009}.
Given the computational and experimental experience with a single XYZ
positional device, four 6DOF manipulators should be sufficient for this
function.

We use a space frame (see
\hyperref[introduction-to-space-frames]{introduction to space frames (Section~\ref*{introduction-to-space-frames})})
to provide the metrological frame for the programmable fabricator. The
space frame wraps around the fabricator, providing a five-sided box. The
missing wall makes it possible for the fabricator to pass finished
blocks from the fabricator through to the internal assembly arm. The
programmable fabricator has a small hole (visible as a yellow region in Figure~\ref{fig:sru-layout-major-components-and-dimensions}) so
that liquid feedstock can gain access to the binding site from the
external solution. It also has one or two holes for the charging
probe(s) needed by the
\hyperref[electrochemistry-infrastructure]{Electrochemistry
infrastructure (Section~\ref*{electrochemistry-infrastructure})}.

In this layout, we use four Stewart platforms to provide the 6DOF
manipulators required by the fabricator. Each Stewart platform has a
range of motion that goes beyond the build volume, allowing it to access
tool holders and other supporting infrastructure. The gray square in Figure~\ref{fig:sru-layout-major-components-and-dimensions} outlines the build area on the surface of one wall upon which the four
Stewart platforms can cooperate to metabolize a feedstock molecule,
recharge a spent molecular tool, or build an AP Block. The expected
dimensions of the square are \(\sim\)20 nm from edge to edge,
a design target for building blocks up to 15 nm in size.

The struts in Figure~\ref{fig:sru-layout-major-components-and-dimensions} have a threaded rod estimated to be about 49 nm long,
and a threaded sleeve of about the same length. Rough analysis suggests
this should be sufficient to access the region within the square. A more
detailed analysis of the accessible working volume and the actual
reaction sequences and metabolic sequences will be needed to verify that
the range of motion of the proposed Stewart platforms is, in fact,
sufficient both to execute the necessary mechanosynthetic reactions and
to access the supporting tool racks and binding sites.

Now that we have one layout for the programmable fabricator, it is
easier to envision alternatives. We might, for example, alter the
various dimensions involved or substitute different types of robotic
arms for the Stewart platforms. More extensive modifications should be
possible. The field of robotics offers a rich set of possibilities.

\subsubsection{Assembly operations within the
fabricator}\label{assembly-operations-within-the-fabricator}

Although assembly operations are normally carried out by the internal
assembly arm, limited assembly operations can be carried out by the
fabricator, provided the finished assembly and all intermediates can fit
into the available space within the fabricator. Because the fabricator
has four Stewart platforms, it can more easily position multiple blocks
for complex assembly operations. In addition, the fabricator might have
greater positional accuracy than the internal assembly arm.

\subsubsection{Molecular Tools}\label{molecular-tools-1}

For a brief introduction to molecular tools, see the section on
\hyperref[molecular-tools]{Molecular Tools (Section~\ref*{molecular-tools})} in the
\hyperref[introduction]{Introduction (Section~\ref*{introduction})}. The fabricator wields molecular
tools to manufacture AP Blocks (or simply blocks when the context makes
clear what we are referring to). Blocks are atomically precise. Baseline
blocks are made from the elements H, B, C, N, O, Si, Ge, and Pt by
mechanosynthesis at 210 K. Each such block might typically have a few
hundred atoms. In the baseline proposal, we assume that blocks are
limited to a maximum of 1,000 atoms and 15 nm in their longest
dimension.

\subsubsection{Binding sites}\label{binding-sites}

One or more binding sites are used to bind to and bring into the SRU any
required feedstock molecules. The baseline assumes drawer-style binding
sites rather than sorting rotors. The binding sites are located within
easy reach of the programmable fabricator so that they can be operated
by the fabricator arms, avoiding the need for further binary Bowden
cables to control their operation. Feedstock molecules can be directly
metabolized by the programmable fabricator. The baseline feedstock
molecules, \hyperref[glossary:tetraethylgermane]{tetraethylgermane}, \hyperref[glossary:pentanenitrile]{pentanenitrile}, \hyperref[glossary:triethyl-borate]{triethyl borate}, \hyperref[glossary:glo-054]{tetraethyl orthosilicate (TEOS)}, and
(ethylcyclopentadienyl)trimethylplatinum(IV), provide all eight elements
in our baseline palette. In the baseline, excess H and N are vented as
H\(_{2}\) and N\(_{2}\) directly into the feedstock solution. Excess carbon would also
be vented directly into the feedstock solution as C\(_{2}\)H\(_{2}\) (acetylene) gas.
Excess oxygen is vented as CO\(_{2}\). Excess silicon is vented as
tetramethylsilane. As a consequence, removal of H\(_{2}\), N\(_{2}\), C\(_{2}\)H\(_{2}\), CO\(_{2}\), and
tetramethylsilane from the feedstock is required during intake. If
necessary to achieve reliable rejection of vented waste (and other
contaminants), a multistage cascade could be used (see
\hyperref[binding-site-leakage]{Binding site leakage (Section~\ref*{binding-site-leakage})}).

\subsection{Balancing element intake and
outflow}\label{balancing-element-intake-and-outflow}

Ingestion of feedstock which has a different ratio of our eight elements
than the product being built might result in excess amounts of any of
the eight elements. We need a strategy for dealing with this imbalance.

\begin{figure}[htbp]
  \centering
  \hypertarget{fig:036-picture-1}{}%
  \includegraphics[width=6.25in,height=0.72\textheight,keepaspectratio]{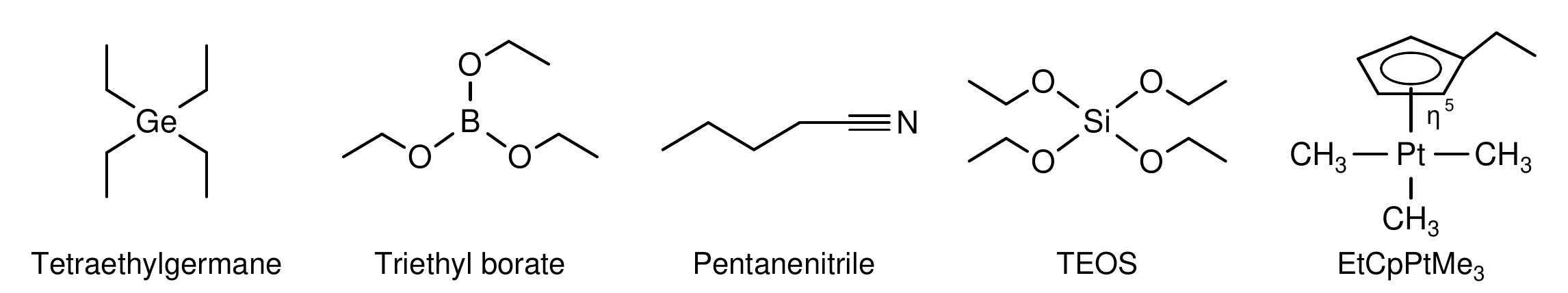}
  \caption{Baseline feedstock molecular structures.}
  \label{fig:baseline-feedstock-molecular-structures}
\end{figure}

Our baseline elemental palette is H, B, C, N, O, Si, Ge, and Pt. Our
baseline feedstock molecules are shown in Figure~\ref{fig:baseline-feedstock-molecular-structures}.

For our baseline, we avoid an excess of Ge by ingesting only enough
tetraethylgermane to provide for the actual Ge required in the product.
If we need additional C or H after ingesting enough tetraethylgermane to
satisfy our germanium requirement, we ingest some other feedstock
molecule.

We avoid an excess of B by the same method. We ingest only enough
triethyl borate to satisfy the actual requirement. If we need additional
H, C, N, O, or Si, we ingest either pentanenitrile or TEOS (\hyperref[glossary:tetraethyl-orthosilicate]{tetraethyl
orthosilicate}).

We avoid an excess of Pt by the same method. We ingest only enough
\hyperref[glossary:glo-026]{EtCpPtMe\textsubscript{3}} to satisfy the very limited actual
requirement.

This means we might have an excess of or a deficiency of any of H, C, N,
O or Si: the elements other than Ge, B, and Pt.

If we have a deficiency of any of these, we ingest additional
pentanenitrile or TEOS until the deficiency has been remedied.

Having ingested an excess of pentanenitrile or TEOS to remedy a
deficiency, we might have an excess of H, C, N, O, or Si.

If we have an excess of any of them, we vent waste molecules.

Excess H is dealt with by venting H\(_{2}\) gas. Excess N is dealt with by
venting N\(_{2}\) gas.

We are now left with a possible excess of C, O, or Si.

Excess Si is dealt with by venting liquid tetramethylsilane. The carbon
and hydrogen required come from pentanenitrile. 

We now have a possible excess of C or O.

Excess O is dealt with by venting CO\(_{2}\) gas. If we have a deficiency of
carbon, we ingest pentanenitrile until the deficiency is dealt with.
Excess nitrogen from this ingestion is dealt with by venting N\(_{2}\) gas.
Excess hydrogen from this ingestion is dealt with by venting H\(_{2}\) gas. We
ingest just enough pentanenitrile to cover the carbon needed for
removing excess oxygen.

This leaves us with a possible excess of C.

Excess C is dealt with by venting C\(_{2}\)H\(_{2}\) gas (acetylene, see
\hyperref[future-research-in-electromechanosynthetic-ems-reactions]{Future
research in electromechanosynthetic (EMS) reactions (Section~\ref*{future-research-in-electromechanosynthetic-ems-reactions})}). If we need extra
hydrogen to make the C\(_{2}\)H\(_{2}\), we ingest pentanenitrile. Nitrogen from this
ingestion is vented. Pentanenitrile is C\(_{5}\)H\(_{9}\)N. We dispose of the excess
carbons by venting C\(_{2}\)H\(_{2}\). Quantitatively, we vent five C\(_{2}\)H\(_{2}\) for every two
pentanenitriles ingested for carbon. Those five C\(_{2}\)H\(_{2}\) require 10
hydrogens, while the two pentanenitriles provide 18. The excess 8
hydrogens are vented as H\(_{2}\).

A detailed analysis of ingested and vented molecules would be needed to determine the amount of waste produced. Assuming a finite buffer of each element to reduce the immediate need to ingest feedstock molecules and vent waste would require a more detailed analysis. Optimizing the sequence of blocks manufactured to minimize the waste stream given the available buffer space would require a yet more detailed analysis. Nevertheless, the preceding analysis makes it clear that we can successfully synthesize product of whatever elemental composition might be required.

Qualitatively, the product is likely to have significantly less hydrogen
than the feedstock. The feedstock molecules tend to be hydrogen rich,
while structural elements tend to be larger with less surface available
for hydrogen, and some of that surface will be occupied by B and N to
facilitate dipolar bonds. Looking at proposed blocks for assembling the
shell leads to the conclusion that we might also have a significant
amount of excess carbon, as we would need to ingest significant amounts
of carbon to satisfy the requirement for structural B and N in, for
example, the hexagonal blocks in one proposal for the shell (see
\hyperref[decomposition-of-hexagonal-diamond-into-hexagonal-blocks]{Decomposition
of hexagonal diamond into hexagonal blocks (Section~\ref*{decomposition-of-hexagonal-diamond-into-hexagonal-blocks})}).

The baseline design calls for the production of \(\sim\)5 \(\times\) 10\(^{21}\)
atomically precise product atoms per day, equivalent to 100 mg/day if
the average atomic mass is that of carbon. The total volume of feedstock
to cover all 125 boards might be \(\sim\)one liter/board or 125
liters and possibly more. If we assume one kilogram/liter the total
weight of feedstock might be 125 kg, or \(\sim\)one million
times the weight of the product produced. Waste is likely to be roughly
similar in magnitude to the product, \(\sim\)100 milligrams/day.
This implies that after one day waste will constitute one millionth or
less of the feedstock by weight, even with no attempt to filter it out.
As outgassing will naturally remove H\(_{2}\), N\(_{2}\), C\(_{2}\)H\(_{2}\), and CO\(_{2}\) if we provide
this opportunity in the system design, we are left with C\(_{4}\)H\(_{12}\)Si
(tetramethylsilane). If we periodically heat the feedstock to above the
boiling point of tetramethylsilane, 299 K (near room temperature),
outgassing can also be used to remove it. The lowest boiling
point of any component is 391 K. Heating to \(\sim\)350 K should
suffice to purge the feedstock of tetramethylsilane. Given that
feedstock is filtered on intake by the SRU, relatively high levels of
waste could be tolerated if that proved useful for the system design.

\subsection{Using platinum to generate \texorpdfstring{H\(_{2}\)}{H2}
gas}\label{using-platinum-to-generate-h2-gas}

A route for producing molecular hydrogen inside a nanofactory would be
to use a small platinum collector surface as a passive recombination
target for mechanosynthetically delivered hydrogen. A GeRad-H tool
delivers individual hydrogen atoms to exposed sites on a platinum
surface. The platinum surface then performs the only chemically
nonpositional step required: two adsorbed hydrogen atoms migrate,
encounter one another, form H\(_{2}\), and desorb into the gas phase. The net
reaction is therefore 2H* \(\rightarrow\) H\(_{2}\)(g), where H* denotes hydrogen adsorbed on
the platinum surface.

The GeRad-H tool provides the atomically controlled transfer step; the
platinum collector releases H\(_{2}\) without positional control. Once hydrogen
has been deposited on platinum, H\(_{2}\) gas forms by conventional
diffusive processes. Hydrogen \hyperref[glossary:glo-041]{adsorption}, surface mobility,
recombinative desorption, and the catalytic competence of platinum for
hydrogen reactions are all well-established features of platinum surface
chemistry \cite{REF077,REF078,REF079}. The SRU delivers hydrogen to a
clean platinum target region, and H\(_{2}\) gas is released.

The platinum is a catalyst rather than a stoichiometric reagent; the
collector is not consumed during normal operation; it is merely cycled
through hydrogen adsorption and desorption states. The output product,
H\(_{2}\), is volatile under the relevant vacuum conditions and so naturally
leaves the surface, preventing permanent occupation of the catalytic
sites. The process is therefore self-clearing in the intended direction:
deposited hydrogen is converted into a stable gas molecule and removed
from the active collector.

As the H\(_{2}\) gas is released from an unspecified point on the Pt surface,
the entire process must be confined to an isolated chamber on the SRU to
prevent internal H\(_{2}\) poisoning. The gas in this small chamber will have
to be evacuated to the exterior of the SRU.

The method also has a useful failure mode. A missed GeRad-H stroke
leaves the tool still charged, or fails to add hydrogen to the
collector, rather than generating a highly reactive free radical in the
work volume. An over-supplied collector merely increases local hydrogen
coverage until recombination/desorption restores available surface
sites. The principal engineering requirements are consequently: maintain
a clean platinum surface, provide enough exposed area for the desired
hydrogen throughput, avoid catalyst poisons, and vent the produced H\(_{2}\).
The latter step could be carried out by a positive displacement pump. It
would not be necessary to pump down to a perfect vacuum over the
platinum catalyst, only to provide a sufficient vacuum that transfer of
hydrogen to the platinum surface was not blocked by the buildup of H\(_{2}\)
gas. The positive displacement pump would only need to expel excess H\(_{2}\)
gas.

Entry of GeRad-H into and removal of GeRad out of the platinum catalyst
chamber would need to be done using a method that blocked exit of H\(_{2}\)
from the chamber into the eutactic environment (vacuum environment) of
the SRU. Methods similar to those used during ingestion of feedstock to
prevent entry of H\(_{2}\) might be used.

The design is therefore modular, nonconsumptive with respect to the
catalyst, and compatible with our baseline architecture.

The energetics of the known GeRad-H recharge sequence suggest a second
and possibly more attractive route to mechanosynthetic hydrogen
generation: replace the GeRad hydrogen acceptor in the recharge step
with a low-coordinate platinum cluster. In the recharge reaction, the
transferable hydrogen is bound to the HAbst-H(GeRad) tool by only
\(\sim\)429 zJ (2.68 eV) \cite{REF009}, while formation of GeRad-H
is favored by \(\sim\)128 zJ (0.8 eV). Literature Pt--H
energetics indicate that low-coordinate Pt atoms and small Pt clusters
can bind H strongly enough to make the analogous transfer
thermodynamically favorable in some cases. However, we do not have \hyperref[glossary:glo-047]{DFT}
verification of the reaction, including checks for Pt--C or Pt--Ge side
bonding.

The gas-phase Pt--H bond is strong: a recent PtH-specific calculation
gives \(D_0\)(Pt--H) = 329.6 \(\pm\) 3.9 kJ mol\(^{-1}\) (\(\sim\)548 zJ (3.42
eV)) \cite{REF080}. This value places Pt--H in the same general range as
the Ge--H bond in the GeRad-H tool (\(\sim\)562 zJ (3.51 eV)),
and stronger than the weak donor C--H bond in the HAbst-H(GeRad) tool
used in the GeRad-H recharge sequence, \(\sim\)429 zJ (2.68 eV)
\cite{REF009}.

In principle, a single platinum atom might suffice to support the
generation of H\(_{2}\) gas.

We use the platinum collector method in the baseline for two primary reasons. First, the
generation of H\(_{2}\) gas from platinum is well established. Second, once we
ingest a small amount of platinum-containing feedstock and build the
collector, no continuous platinum supply is required. The disadvantages are as follows. First, the
development of the platinum ingestion and metabolism reactions requires
more work. Second, we would need to develop a suitable platinum tool and
develop and validate the reactions used to manufacture the small
platinum collector surface using said tool. Third, adsorption by the
platinum surface of H from a GeRad-H or HAbst-H(GeRad) tool needs to be
validated.

\subsection{Assembly}\label{assembly}

\subsubsection{Internal assembly arm}\label{internal-assembly-arm}

The internal assembly arm assembles AP Blocks. We assume that such
blocks must be positioned with six degrees of freedom to be properly
assembled. We also assume that they must be assembled in vacuum. This
means that blocks can be ``fused''. That is, blocks can have highly
reactive surfaces that bond to other blocks when brought into contact.
Because assembly is done inside the SRU shell, and the inside of the SRU
shell is a vacuum, this condition is satisfied.

Assembly operations can also take place within the fabricator, provided
the finished assembly and any intermediates can fit inside the
fabricator. This allows more positional devices to be used in the
assembly operation.

\paragraph{Range of motion of internal assembly
arm}\label{range-of-motion-of-internal-assembly-arm}

The range of motion for the internal assembly arm was estimated by
assuming that it would be sufficient if each of its struts were able to
move the full 100 nm range of the extrusion port plus an additional
20 nm past its far edge and another 
20 nm preceding its near edge. This leads to a range of motion
for each strut
of 20 nm + 100 nm + 20 nm = 140 nm.
As each strut consists of two telescoping tubes, each of which must be
at least 140 nm long, then the
length of
each strut from the base to the platform,
including a 40 nm margin, would
have to be \(2\times140+40 = 320\) nm. The margin was chosen rather
arbitrarily. An additional 10 nm was allocated for the drive mechanism
at the base-end of the strut. 
This gives the totals shown in the layout.

The tip of the platform of the internal assembly arm, if the platform
was small, would not be able to move beyond the rectangular outline of
the SRU shell into the extrusion port, which would be a significant
limitation. To mitigate this, the platform, as shown, has been extended
in length so that its "long nose" can extend into the extrusion port
beyond the rectangular outline of the shell.

The range of motion of the internal assembly arm extends to the
programmable fabricator, allowing the fabricator to hand off blocks to
the internal assembly arm, which can then add these blocks to the
daughter SRU being extruded through the extrusion port.

\subsection{Daughter Placement}\label{daughter-placement}

\subsubsection{An SRU extension mechanism}\label{an-sru-extension-mechanism}

At a high level, the extrusion mechanism consists of an extrusion sleeve
(shown in pink in the illustration of the \hyperref[sru-layout]{SRU
layout (Section~\ref*{sru-layout})}) through which daughter SRUs are extruded. The extrusion sleeve
itself has inner dimensions 100 nm \(\times\) 60 nm, matching the two shortest
exterior dimensions of the SRU itself. When an SRU is first extruded
from its parent, the extrusion sleeve is not extended and, in fact, most
of it remains to be built.

As a 60 nm \(\times\) 100 nm area is only 0.6 \hyperref[glossary:attohectare]{aha}, atmospheric pressure will only
exert \(\sim\)0.6 nN of force on the daughter SRU as it emerges
from the parent SRU (see
\hyperref[the-force-exerted-by-atmospheric-pressure-at-the-nanoscale.]{The
force exerted by atmospheric pressure at the nanoscale (Section~\ref*{the-force-exerted-by-atmospheric-pressure-at-the-nanoscale.})}).

Overcoming this pressure force is a requirement that the baseline proposal should be able to meet.

After the SRU has been extruded and placed on the die surface, its first
task is to manufacture and extrude the extrusion sleeve, through which
daughter SRUs will be extruded. The extrusion sleeve extends at least
225 nm beyond the shell of the SRU.

The extrusion sleeve is \(\geq\) 225 nm long because it must be at least as
long as the \(\sim\)225 nm external length of the contracted
external assembly arm, plus whatever allowance might be required to
ensure that whatever is extruded next completely blocks the extrusion
sleeve once the base of the EAA has cleared the end of the ES. If the
extrusion sleeve is not long enough, the base of the EAA will be clear
of the ES, allowing feedstock to pour into the interior of the SRU from
the far end of the ES before its near end can be blocked. This is more
easily understood by viewing the \hyperref[sru-layout]{SRU layout (Section~\ref*{sru-layout})}.

We will need a mechanism to extrude both the extrusion sleeve and also
the daughter SRU. We consider such mechanisms below.

\paragraph{A screw extrusion
mechanism}\label{a-screw-extrusion-mechanism}

The baseline assumes a screw mechanism to extrude both the extrusion
sleeve from the parent and the daughter from the extrusion sleeve.

If we are extending the daughter from the extrusion sleeve by this mechanism, we would conceptually press a screw
into the shell of the SRU, imprinting it with the complementary shape of
the screw pressed against it. In reality, of course, we would
manufacture the shell with this shape already built into it, but
conceptually it's easier to describe as forming the shell by pressing a
screw into it and thereby shaping it. If we do this at several sites
around the shell, we would then be able to apply a distributed force at
many places around the shell of the daughter by rotating a series of
screws pressed against the shell. Rotating the screws synchronously would move the daughter outward through
the port and out of the parent.

Having once extended the daughter out of the port by some small
distance, perhaps a few nanometers, the parent could then build an
additional layer of shell, including embedded screw threads, into the
newly built piece of the shell of the SRU. Additional components of the
daughter could also be added as was appropriate.

This ``build as you go'' method would let us build an entire SRU,
including the shell, in small incremental steps.

The same method could be used to extrude the sleeve from the parent.

While the imprint of the screws would mean the shell of the extruded
daughter would not be perfectly smooth, it would still not leak. Imagine
pressing a screw against a piece of clay, but only hard enough that the
ridges of the screw leave marks upon the clay. The valleys in the clay
are isolated, and if the hardened clay were pressed against a flat
rubber surface, liquid in one valley would not be able to leak into
another such valley.

\subsubsection{External Assembly Arm (EAA)}\label{external-assembly-arm-eaa}

The external assembly arm is a two-stage Stewart platform \cite{REF046}
stored in the SRU in fully contracted (not extended) form. In the fully
contracted form in which the two-stage Stewart platform is manufactured,
all twelve struts of both Stewart platforms are shortened as much as
possible to little more than half of their fully extended length, and
the second stage Stewart platform is folded back to overlap with the
first stage Stewart platform. The requirement for the EAA is that it
reach at least to the next site, lengthwise, from the parent SRU, and
that it be able to pass daughter SRUs hand-over-hand.
The baseline uses a 600 nm \(\times\) 200 nm site grid. The EAA must reach the daughter's grip point at the intended neighboring sites, including diagonal neighbors, and support hand-over-hand transfer. Corresponding positions on adjacent sites are 600 nm apart lengthwise, 200 nm apart widthwise, and approximately 632 nm apart diagonally. The exact arm extension also depends on the mounting and grip-point offsets and the required motion envelope.

\begin{figure}[htbp]
  \centering
  \hypertarget{fig:037-an-sru-parent-in-blue-in-a-grid-of-rectangles-illustrating-where-it-can-}{}%
  \includegraphics[width=6.25in,height=0.72\textheight,keepaspectratio]{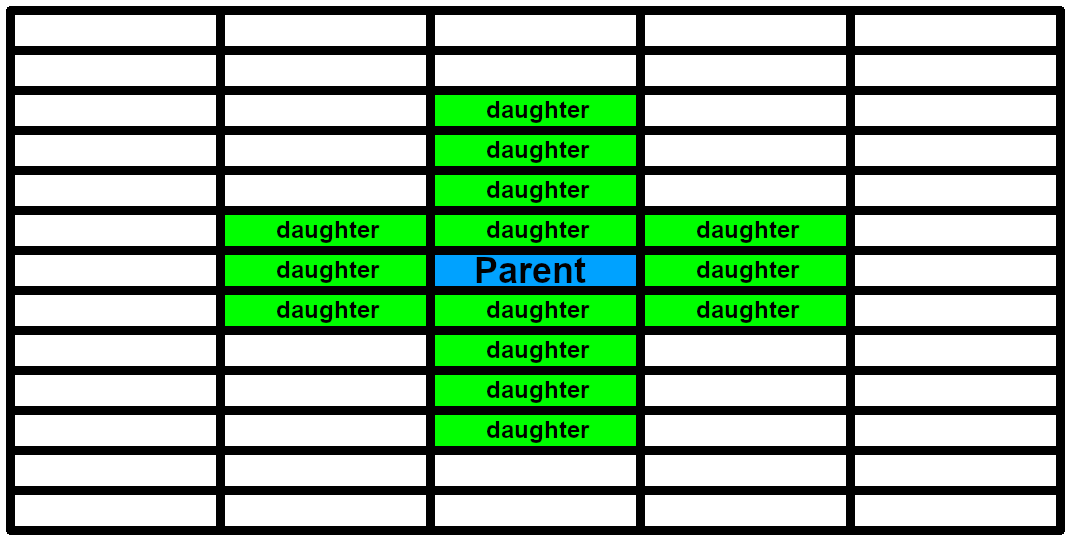}
  \caption{Baseline placement target for the External Assembly Arm of a parent SRU.}
  \label{fig:sites-reachable-by-the-external-assembly-arm-of-a-parent-sru}
\end{figure}

The baseline design target is the 14-site placement pattern in Figure~\ref{fig:sites-reachable-by-the-external-assembly-arm-of-a-parent-sru}, including adjacent sites lengthwise and four rows widthwise. Four widthwise site pitches correspond to 800 nm between corresponding site positions. This specifies the required placement capability; detailed kinematic validation remains necessary.
The parent is shown in blue; the sites where the parent can place the
daughter are shown in green.

\subsubsection{Extruding the daughter}\label{extruding-the-daughter}

After the parent SRU extrudes the daughter SRU
(Figure~\ref{fig:daughter-and-external-assembly-arm-extrusion}(a)), the
parent SRU initiates manufacture of the daughter's EAA.

\begin{figure}[htbp]
  \centering
  \hypertarget{fig:039-picture-17}{}%
  \includegraphics[width=4.0451in,height=0.72\textheight,keepaspectratio]{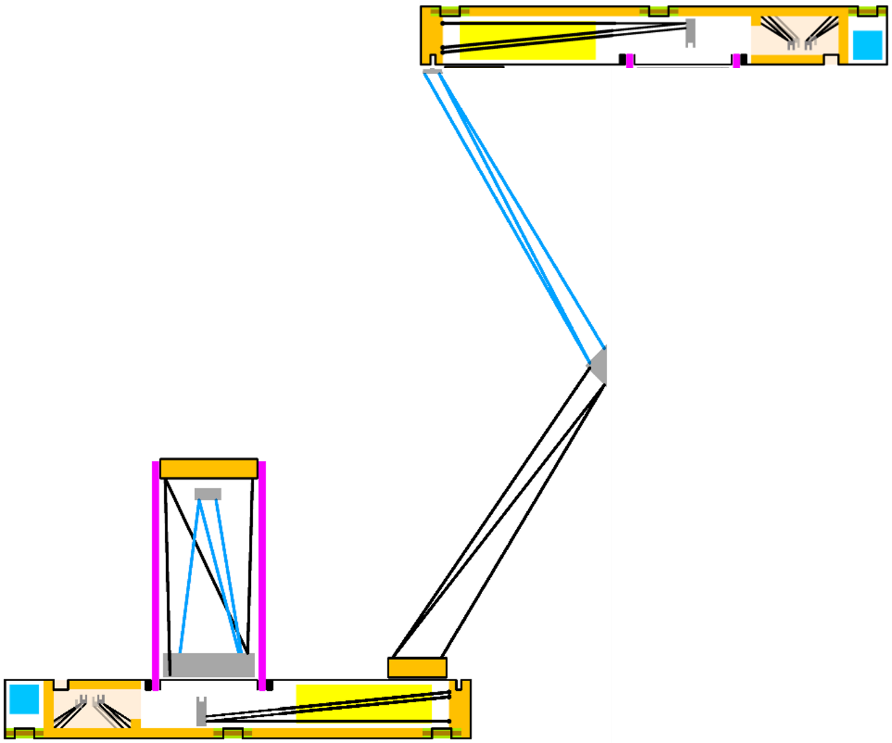}
  \caption{External Assembly Arm and extrusion sleeve during daughter placement.}
  \label{fig:external-assembly-arm-and-extrusion-sleeve-during-daughter-placement}
\end{figure}

Manufacture of the daughter's EAA causes continued extrusion of the
daughter SRU until the daughter SRU fully emerges from the ES, which
has, until this point, surrounded part of the daughter SRU and held it
in position. As the daughter SRU finally emerges from the ES (pushed out
by the daughter's EAA), it is gripped by the parent's EAA and held in
position until extrusion of the daughter SRU is complete. At this point,
the daughter SRU can be positioned by the parent's EAA in whatever
position might be desired
(Figure~\ref{fig:external-assembly-arm-and-extrusion-sleeve-during-daughter-placement}).

A possible concern is that the flow of liquid feedstock will create
forces on the daughter SRU that prevent it from being successfully
positioned. Approximating the daughter SRU as a cylinder 500 nm long and 50 nm in radius gives a lateral force of order 1 pN or less under the assumed feedstock-flow conditions. This is small compared with the approximately 1 nN available actuation force (see
\hyperref[force-on-daughter-from-fluid-flow]{Force on daughter from
fluid flow (Section~\ref*{force-on-daughter-from-fluid-flow})}).

The illustration in Figure~\ref{fig:external-assembly-arm-and-extrusion-sleeve-during-daughter-placement} shows the SRU after it has extruded its ES (shown in
pink), which extends 225 nm beyond the shell of the parent SRU and
surrounds the just manufactured daughter's EAA. Part of the base of the
daughter's EAA protrudes above the ES. The daughter SRU has been
extruded and is held by the parent's EAA.

Once the daughter's EAA has been manufactured, but while it is still in
the ES, the parent can position the daughter SRU over the extruded base
of the daughter's EAA and attach the EAA base to the daughter SRU.

There is a risk that in an array of closely packed parent SRUs on the
die surface, there might not be enough room for all the daughter SRUs to
be aligned with and attached to their EAAs at the same time. Should this
risk be realized, a mitigation would be for the parent SRUs to be
divided, for example, into six groups, with each group taking its turn to attach its daughters' EAAs.
In this way, each group would have plenty of room because when one group
was swinging its daughter SRU around, any adjacent parent SRUs that
might cause a conflict would be holding their daughter SRUs out of the
way.

Admittedly, this would mean only one parent SRU in six would be
attaching its daughter's EAA at a time, so this operation would take six
times as long, but this is acceptable for a risk mitigation strategy
because this operation is expected to use only an insignificant
percentage of the total replication time.

In summary: after extruding the ES and manufacturing both the daughter
SRU and the daughter EAA, the parent SRU attaches the daughter EAA to
the daughter SRU. After attachment, the EAA is controlled by binary
Bowden cables that run through the shell at the point of attachment (see
\hyperref[umbilicals]{Umbilicals (Section~\ref*{umbilicals})}).

Because there are two grip points, a daughter SRU can be passed from one
parent to an adjacent parent, with each parent gripping a different grip
point on the daughter SRU during the handoff. This allows parents to
pass daughters hand-over-hand, with alternating grip-points at each
handoff.

When an SRU is to be placed onto the die, it is necessary to extend its
feet and drive the electrical spikes in the feet into the contact
pillars. This requires power, at a point in time when the daughter SRU
is not yet connected to power. The adoptive parent is the SRU that places the daughter SRU into an open site; it might be remote from the manufacturing parent. The baseline assumes that the daughter supplies an \hyperref[glossary:umbilical]{umbilical}, which the adoptive parent connects to itself to provide power.

Once the daughter EAA is attached to the daughter SRU, the assembled
result is ready to either be (1) attached to the die surface or (2)
passed hand-over-hand to an open site, there to be attached to the die
surface.

\subsubsection{Placing the daughter on the die}\label{daughter-placement-1}

\protect\phantomsection\label{_Daughter_placement}{}The simplest placement method would use an adjacent SRU, already aligned to features on the die, to position the daughter relative to its own known position.
The accumulation of positional errors would be prevented by having the
daughter, following its own attachment to the die surface, determine its
own position with respect to alignment features on the die surface prior
to assisting in the placement of any subsequent adjacent SRUs onto the
die surface. See also
\hyperref[a-local-replication-and-routing-algorithm]{A Local Replication
and Routing Algorithm (Section~\ref*{a-local-replication-and-routing-algorithm})} and \hyperref[feet]{Feet (Section~\ref*{feet})}.

\clearpage
\section{Shell issues}\label{shell-issues}

Read Section~\ref{shell} (Shell) first; it describes the SRU shell. This section examines specific shell issues in greater detail.

\subsection{SRU Shell}\label{sru-shell}

See
\hyperref[decomposing-large-structures-into-small-blocks]{Decomposing
large structures into small blocks (Section~\ref*{decomposing-large-structures-into-small-blocks})} for more details about possible
molecular designs of blocks used to make the shell.

The SRU shell is a barrier between the feedstock solution outside and
the eutactic environment (vacuum) inside. It is made from AP Blocks made
by the SRU Fabricator that are assembled during the extrusion of the
daughter SRU by the parent. It is extruded through the
parent's extrusion sleeve, which uses a \hyperref[glossary:glo-008]{sliding seal} to
prevent entry of feedstock during the extrusion process. We assume the
sliding seal between the shell and the extrusion sleeve prevents entry
of undesired contaminants including H\(_{2}\) gas.

We will consider three types of blocks from which to make the shell.

\begin{enumerate}
\def\labelenumi{\arabic{enumi})}
\item
  The first kind of block might be termed \hyperref[glossary:molecular-lego-block]{molecular LEGO blocks}. They
  are modeled after LEGO bricks. See \hyperref[molecular-lego]{Molecular
  LEGO (Section~\ref*{molecular-lego})}. Like LEGO bricks, molecular LEGO blocks are rectangular and connect on
  their top and bottom faces, here via dipolar bonds.
\item
  The second kind of block we consider is also rectangular, but instead
  of having dipolar bonds on its top and bottom, it has dipolar
  bonds on the front, the back, the left, and the right faces. The top
  and bottom do not have linking groups. These blocks can form a sheet.
  See \hyperref[bno-molecular-lego-that-bond-on-four-sides]{BNO
  Molecular LEGO that bond on four sides (Section~\ref*{bno-molecular-lego-that-bond-on-four-sides})}.
\item
  The third kind of block is hexagonal. It has six sides, all of which
  can form dipolar bonds, and a top and bottom that do not form links to
  other blocks. See
  \hyperref[decomposition-of-hexagonal-diamond-into-hexagonal-blocks]{Decomposition
  of hexagonal diamond into hexagonal blocks (Section~\ref*{decomposition-of-hexagonal-diamond-into-hexagonal-blocks})}.
\end{enumerate}

We discuss these three types of blocks in turn.

\subsubsection{Blocks with dipolar links on top and
bottom}\label{blocks-with-dipolar-links-on-top-and-bottom}

\begin{figure}[htbp]
  \centering
  \hypertarget{fig:040-lego-brick-model-of-an-sru-extruding-a-daughter-sru-the-shell-of-both-is}{}%
  \includegraphics[width=4.875in,height=0.72\textheight,keepaspectratio]{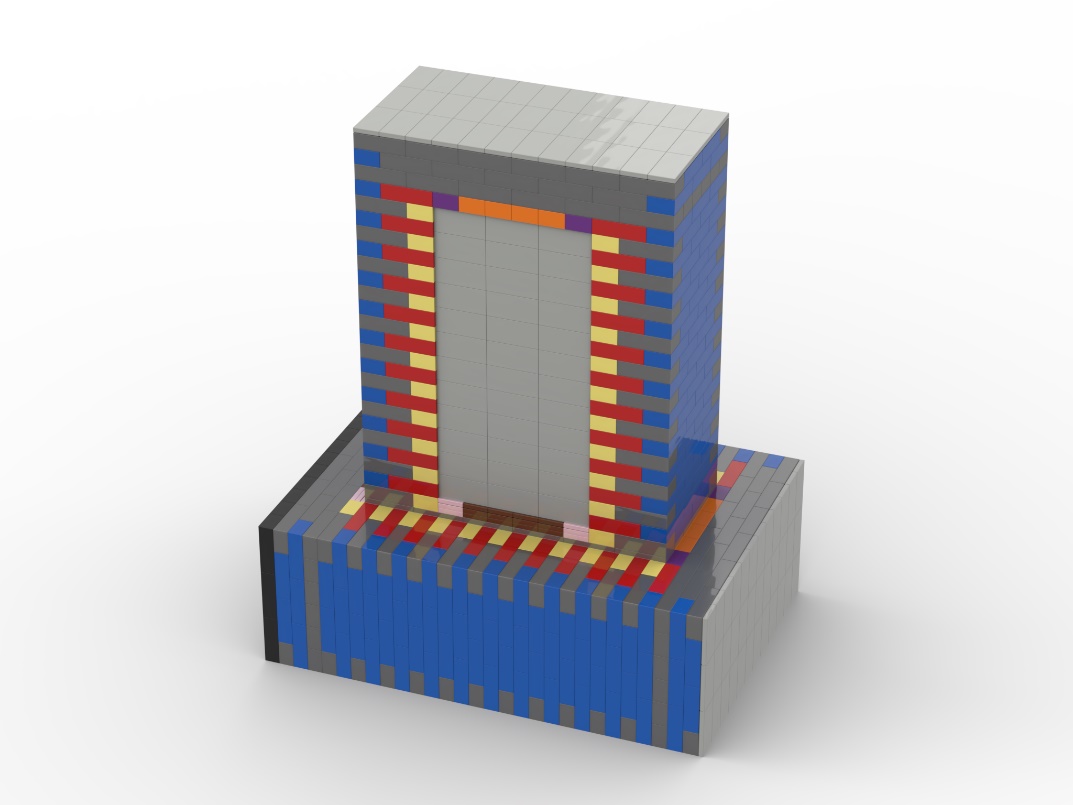}
  \caption{LEGO model of a shell assembled from LEGO bricks.
  This rendering shows the parent SRU extruding a daughter SRU, with the
top surface of the granddaughter SRU occupying the extrusion port of
the daughter SRU.
  }
  \label{fig:lego-model-of-a-shell-assembled-from-interlocking-blocks}
\end{figure}

An illustration of stacking LEGO bricks into a shell is shown in Figure~\ref{fig:lego-model-of-a-shell-assembled-from-interlocking-blocks} (the
structure and the LEGO bricks are not to scale).

Each brick is held in place in the shell by many dipolar bonds on its
top and bottom (see
\hyperref[exemplar-bn-molecular-lego-blocks]{Exemplar BN Molecular LEGO
Blocks (Section~\ref*{exemplar-bn-molecular-lego-blocks})}).

\subsubsection{Blocks with dipolar links on four
sides}\label{blocks-with-dipolar-links-on-four-sides}

A wall can be made from blocks that have dipolar bonds on four sides; see \hyperref[bno-molecular-lego-that-bond-on-four-sides]{BNO Molecular
LEGO that bond on four sides (Section~\ref*{bno-molecular-lego-that-bond-on-four-sides})}.

\subsubsection{Hexagonal blocks with dipolar links on six
sides}\label{hexagonal-blocks-with-dipolar-links-on-six-sides}

An attractive design alternative is the use of hexagonal blocks; see
\hyperref[decomposition-of-hexagonal-diamond-into-hexagonal-blocks]{Decomposition
of hexagonal diamond into hexagonal blocks (Section~\ref*{decomposition-of-hexagonal-diamond-into-hexagonal-blocks})}.

\subsubsection{Other linking groups}\label{other-linking-groups}

We could also assemble blocks in the shell by linking them with van der
Waals forces, dovetail joints, hooks, snaps, loops, nuts and bolts, and
the like. Fusion of surfaces (such as the diamond \((110)\) surface and possibly
others) would also be possible, though the difficulty of reversing such
fusion operations might introduce a requirement for a lower error rate
in their assembly. In addition, germanium radicals form relatively weak
bonds to each other and could be used in assembly operations that bond
blocks together.

\subsubsection{Summary}\label{summary-1}

At the moment, the leading candidates for blocks from which to assemble
the shell use dipolar bonds.

\clearpage
\section{Control issues}\label{control-issues}

This section should be read after reading the
\hyperref[control]{Control (Section~\ref*{control})} section under
\hyperref[the-simple-replicating-unit-or-sru]{The Simple Replicating
Unit or SRU (Section~\ref*{the-simple-replicating-unit-or-sru})}. This section covers specific issues surrounding control in
greater detail.

\subsection{Broadcast Architecture}\label{broadcast-architecture}

\subsubsection{Introduction}\label{introduction-2}

SRUs mounted on a die receive broadcast instructions through the contact
pillars on the die. Broadcast instructions are, by definition, identical
for all SRUs. There are variations on the broadcast architecture in
which there are different blocks, with each block having its own
computer broadcasting instructions to its own SRUs in its own block,
with different computers broadcasting different instructions to
different SRUs in different blocks. This approach is not in the
baseline.

We outline a baseline set of instructions that an SRU should be able to
decode and execute. As we want the SRU to be as simple as possible, the
instructions that the SRU can execute are intended to be implementable
on minimal hardware, while still providing adequate flexibility to
enable the SRU to carry out its primary functions.

Each SRU is placed on a die. A large part of the die's
surface is covered with a repeating pattern of SRU sites, each of which
has six contact pillars, the six contact pillars being V+, Ground, S1,
S2, D1, and D2. V+ is the positive DC voltage. Ground is 0 volts. S1,
S2, D1 and D2 are data signals that vary between Ground and V+. Together, these six
lines power and control four differential comb drives, which in turn drive a demux
on the SRU that controls all aspects of the SRU's function. S1, S2, D1
and D2 are connected to the control inputs of the four differential comb
drives that drive the mechanical demux. The S1 and S2 inputs cause the
demux to select the Next or Previous output pair by using four phase
clocking. The D1 and D2 inputs drive the selected output pair of binary
Bowden cables either forward or backward, again by using four phase
clocking.

That is, the six contact pillars provide power and control for four
electrostatic differential comb drives. These four differential comb
drives, along with their respective binary Bowden cable outputs, are
called S1, S2, D1 and D2. S1 and S2 are a pair of binary Bowden cables
that select an output, while D1 and D2 are a pair of binary Bowden
cables that drive the selected output. The selected output is also a
pair of binary Bowden cables.

S1 and S2 can be referred to collectively as S. D1 and D2 can be
referred to collectively as D.

\subsubsection{The Instruction Set}\label{the-instruction-set}

Our instruction set is oriented around the SRU. The SRU can be viewed as
a box run by several Stewart platforms, and each Stewart platform is run
by several struts. Our instruction set selects one strut from one
Stewart platform, and then either extends it or retracts it. It then
selects another strut (possibly from a different Stewart platform) and
extends or retracts this second strut. It then selects a third strut and
extends or retracts it. And so on. It keeps this up repeatedly, with all
the Stewart platforms in all the SRUs running in lockstep, and one strut
in each SRU being extended or retracted at a time.

Select a strut. Extend or retract. Select another strut. Extend or
retract. That's pretty much it. Some struts are in Stewart platforms
that carry out mechanosynthesis. Some struts are in Stewart platforms
that carry out assembly of AP Blocks. Some struts are in Stewart
platforms that take the finished daughter SRU and remove it from the
parent. Some struts run the binding sites that bring in feedstock. It's
all struts being extended and retracted.

Sometimes a subset of the SRUs will have to do something different. When
this happens, all the other SRUs are turned OFF and only the selected
SRUs continue to function. The selected SRUs do whatever they have to
do, then they carefully position themselves back to exactly where they
were when they diverged from their fellow SRUs. Then, everyone turns ON
and continues forward, again with everyone in lockstep.

That's the general idea. We now look in more detail at our baseline
realization. What are the instructions in the instruction set?

\subsubsection{Stepper S (Select)}\label{stepper-s-select}

Stepper S can be stepped forward or backward in single-step increments.
It is used to select among some number \(N\) of outputs. The outputs are
numbered from 0 to \(N-1\). Instructions available to Stepper S are:

Step S forward one output (A.K.A. Select Next Output).

Step S backward one output (A.K.A Select Previous Output).

If the output is currently set to 0, and the "Step S backward one
output" instruction is given, the output will remain at 0 and the SRU
will be set to the ``ON'' state.

If the output is currently set to \(N-1\), and the "Step S forward one
output" instruction is given, the output will remain at \(N-1\). If a \hyperref[glossary:test-unit]{Test
Unit} has been loaded into the Test Station and the Test Unit is TRUE,
then the SRU will enter the ``OFF'' state; otherwise, the SRU will remain
in the state that it is in.

\begin{figure}[htbp]
  \centering
  \hypertarget{fig:041-cartoon-of-a-demux-with-s1-s2-d1-and-d2-as-inputs-and-eight-pairs-of-out}{}%
  \includegraphics[width=2.7707in,height=0.72\textheight,keepaspectratio]{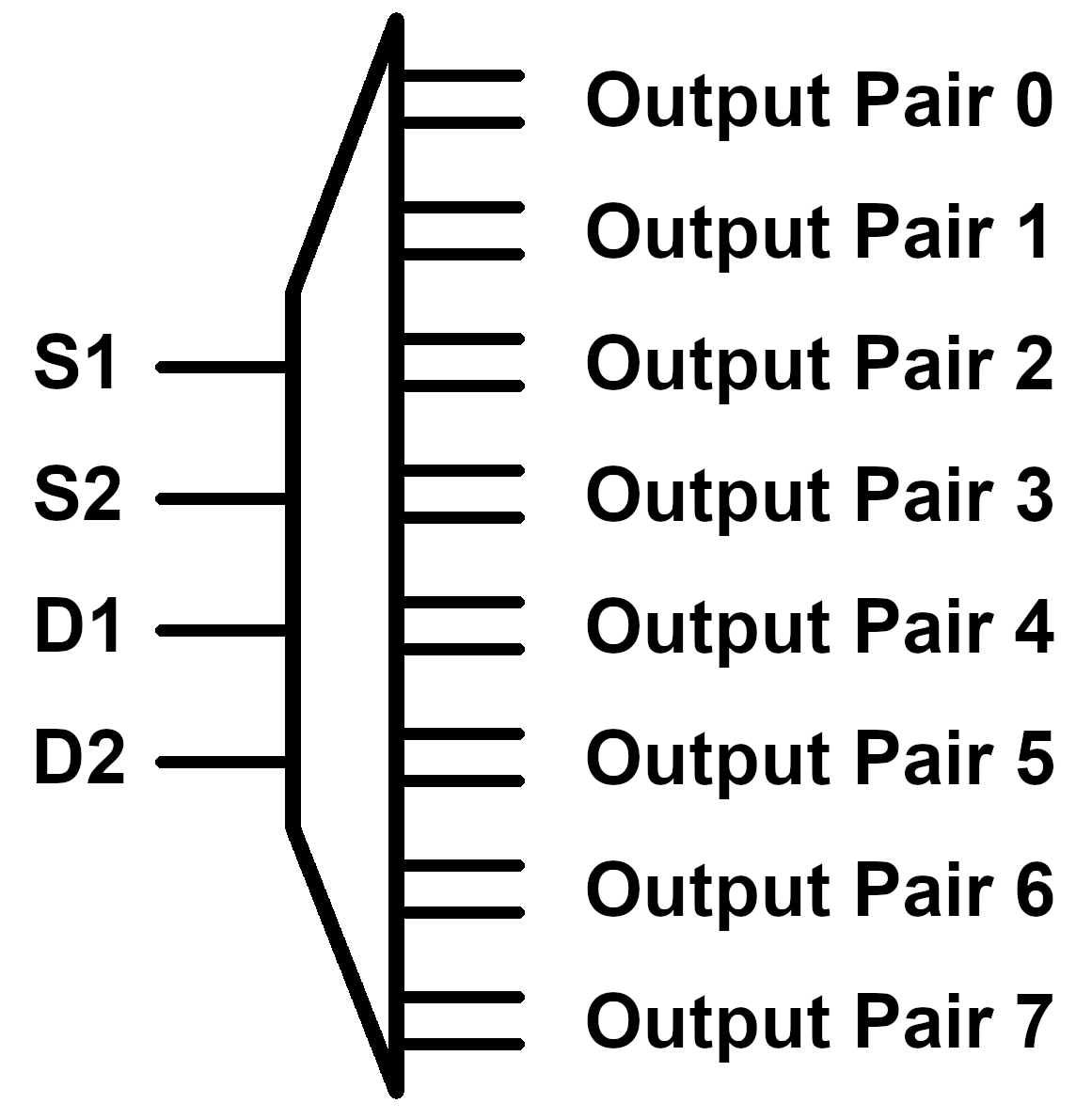}
  \caption{Demultiplexer with four binary Bowden cable inputs and eight output pairs.}
  \label{fig:demultiplexer-eight-output-pairs}
\end{figure}

The baseline instructions map directly onto the implementation of the
differential comb drives connected to the demux. Figure~\ref{fig:demultiplexer-eight-output-pairs} shows a demux
for a small example where \(N\) = 8. Each of the four input binary Bowden
cables to the demux is driven by its own differential comb drive. The
four input binary Bowden cables are called S1, S2, D1 and D2. The 16
output binary Bowden cables are divided into 8 pairs, Output Pair 0,
Output Pair 1, \ldots{} Output Pair 7. In the baseline system, \(N\) is
\(\sim\)60 (60 pairs of binary output Bowden cables, as discussed in Section~\ref{the-macarthur-mechanism}).

\subsubsection{Stepper D (Drive)}\label{stepper-d-drive}

Stepper D can likewise be stepped forward or backward in single-step
increments. It is used to drive the single selected output forward or
backward. A single output might be used to drive a single degree of
freedom of a robotic device, such as a fabricator or assembly arm.
Instructions available to Stepper D are:

Step D forward one step (A.K.A. Drive Current Output Forward).

Step D backward one step (A.K.A. Drive Current Output Backward).

If the given output is already at the forward limit of its range of motion and the
"Drive Current Output Forward" instruction is given, the driven output
does not move forward.

If the given output is already at the backward limit of its range of motion and the
"Drive Current Output Backward" instruction is given, the driven output
does not move backward.

\subsubsection{RESET}\label{reset}

To restore the system to a well-known state we need to have a RESET
instruction. The baseline method of synthesizing a RESET instruction
from the four instructions already described is to first Select Previous
Output \(N\) times, guaranteeing that the Selected Output is 0. This would
reset the Select Output stepper motor and turn the SRU ``ON''.

The method of resetting each individual driven output would depend on
the driven output but would typically consist of repeatedly executing
Drive Current Output Backward enough times to drive the selected degree
of freedom to the end of its range of motion.

\subsubsection{Turning the SRU ON or OFF}\label{turning-the-sru-on-or-off}

The SRU is in one of two modes: ON or OFF. In the ON mode, the SRU
executes instructions as it normally does: both Stepper S and Stepper D
are active and respond to instructions. In the OFF mode, Stepper S
continues to respond to selection instructions, but Stepper D is
disabled. Consequently, the fabricator, assembly arms, and other driven
mechanisms do not move. The SRU returns to ON when a backward-selection
instruction is issued with output 0 selected.

\subsubsection{Turn SRU ON}\label{turn-sru-on}

If the output is currently set to 0, and the "Step S backward one
output" instruction is given, the output will remain at 0 and the SRU
will be set to the ``ON'' state.\footnote{With thanks to James MacArthur
  for this proposed implementation.}

This instruction can be executed in either the ON or OFF mode. In the ON
mode, this instruction is a no-op, as the SRU is already ON. In the OFF
mode, this instruction turns the SRU ON.

Anyone familiar with the various supervisor states in current operating
systems will recognize this as the simplest and most basic of
possibilities for providing a mechanism for multiple operating states.
We adopt this mechanism primarily because implementing it is remarkably
simple compared with possible alternatives for conditional control. In
the computer industry the \hyperref[glossary:simd]{SIMD}
\href{https://en.wikipedia.org/wiki/SIMD}{(single instruction stream, multiple data stream) architecture} has been
known since at least the
\href{https://en.wikipedia.org/wiki/ILLIAC_IV}{\textbf{ILLIAC IV}}
(which the author programmed during a summer in the 1970s). It involves
many processing elements which benefit from a single common instruction
decode unit, but which are capable of either carrying out the decoded
instruction or doing nothing depending on a binary condition. This
architecture greatly simplifies the processing elements while still
retaining most of the flexibility of a conventional computer in data
handling. By using a similar architecture in the SRU, we can eliminate the need for an onboard computer and retain only enough local logic to enable or disable
execution of broadcast drive instructions while continuing to execute
selection instructions. A single bit in the SRU determines whether
Stepper D responds to drive instructions; Stepper S remains operational
in either mode. This might be viewed as a minimalist implementation of
the SIMD concept. In this implementation the hardware requirements
for the SIMD architecture boil down to (a) implementing a one-bit memory
that can be turned "on" or "off" by testing a condition and (b) an
ability to enable or disable the ``D'' driver output of the demux based
on whether the one-bit memory is "on" or "off".

\subsubsection{\texorpdfstring{IF \textless Test Unit\textgreater{} Turn SRU OFF}{IF \textless Test Unit\textgreater{} Turn SRU OFF}}\label{if-test-unit-turn-sru-off}

We now need some instruction that will conditionally turn OFF an SRU.

\begin{figure}[htbp]
  \centering
  \hypertarget{fig:042-picture-1}{}%
  \includegraphics[width=5.7229in,height=0.72\textheight,keepaspectratio]{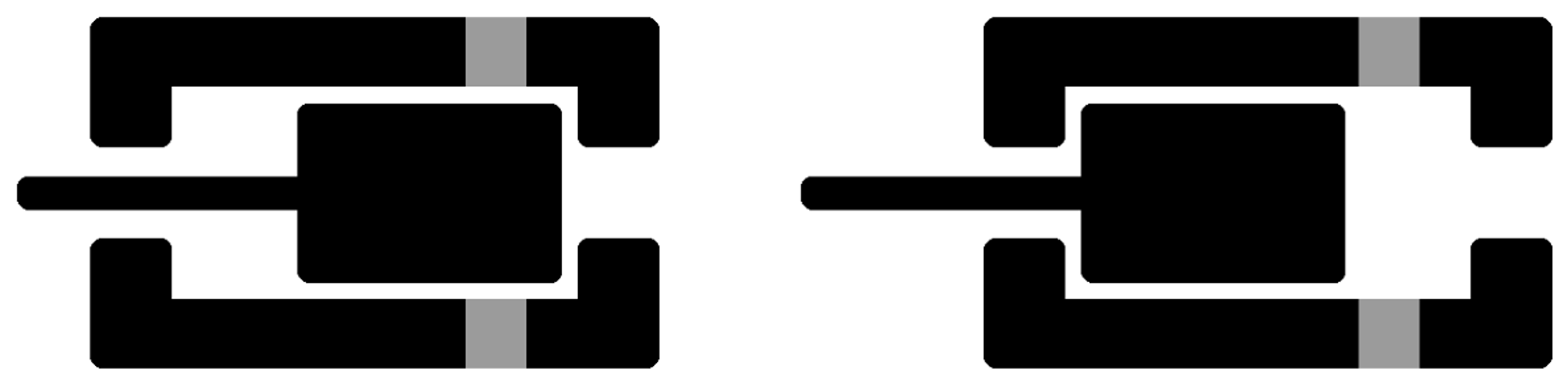}
  \caption{Conceptual bistable Test Unit.}
  \label{fig:conceptual-bistable-test-unit}
\end{figure}

At this point, we divide the process of testing a condition into two
parts. In the first part, we test the condition using a binary Test
Unit. The binary Test Unit has two stable states (TRUE and FALSE)
separated by a potential barrier. It can transition from one stable
state to the other by either being pulled on with sufficient force or
being pushed on with sufficient force. "Sufficient force" is likely
something in the range of a few nanonewtons, and the distance moved
might be anywhere from 0.1 to 2 nm, depending on the specifics of the
condition being tested for. A cartoon illustrating a simple concept for
a Test Unit is shown in Figure~\ref{fig:conceptual-bistable-test-unit}. Note that van der Waals forces will keep the
sliding block at one end or the other end of its throw once it has moved
there.

\begin{figure}[htbp]
  \centering
  \hypertarget{fig:043-picture-1}{}%
  \includegraphics[width=4.0911in,height=0.72\textheight,keepaspectratio]{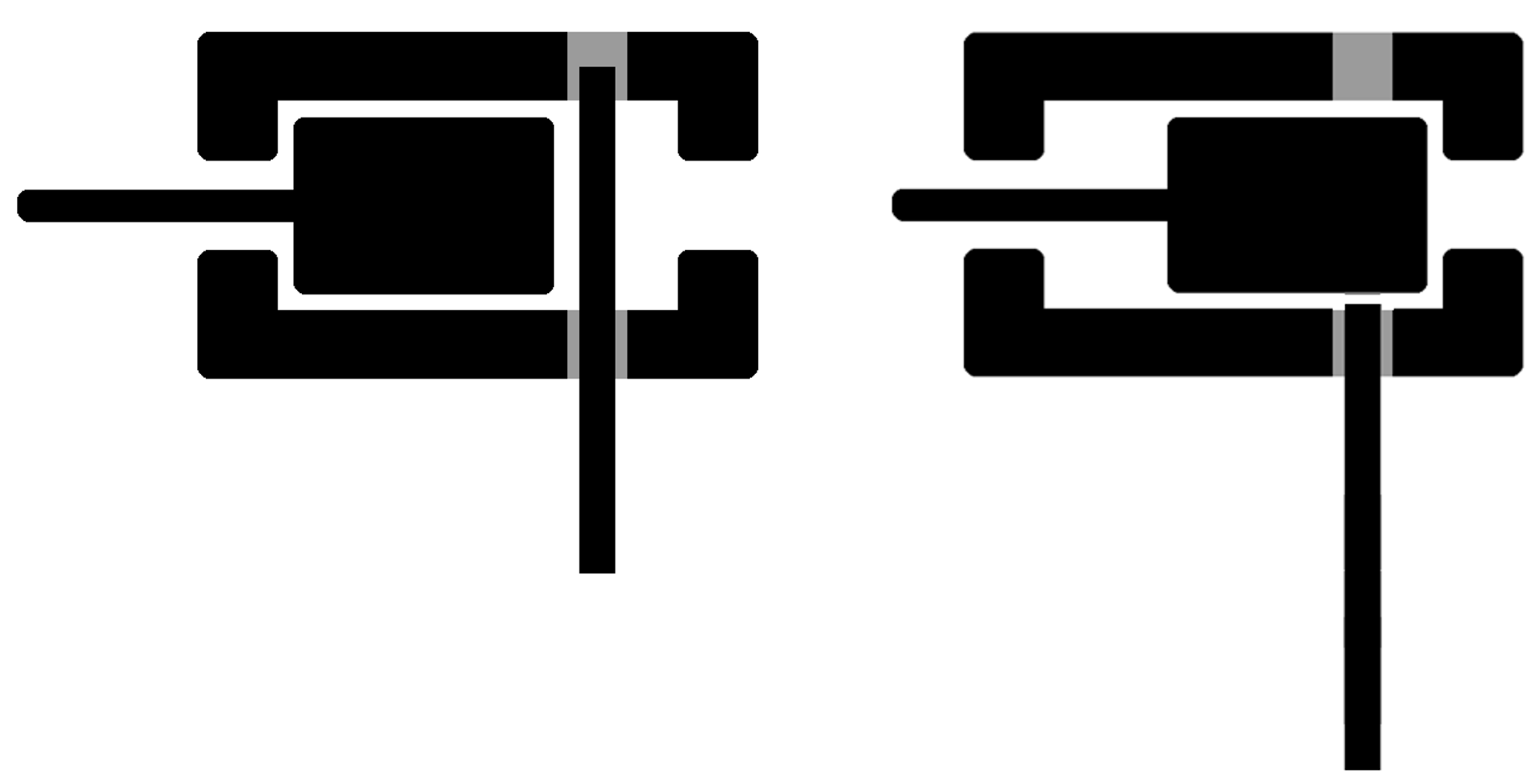}
  \caption{Probe readout of a Test Unit.}
  \label{fig:probe-readout-of-a-test-unit}
\end{figure}

Each Test Unit can be custom designed for the specific condition being
tested for, so that the force and displacement required to overcome
the barrier can be tuned for the specific condition being tested.
However, all of them must have a standard interface to be used by the
Test Station when interrogating whether the Test Unit is TRUE or FALSE,
as seen in Figure~\ref{fig:probe-readout-of-a-test-unit}, where a probe rod can be used to
interrogate the state of the Test Unit.

\begin{figure}[htbp]
  \centering
  \hypertarget{fig:044-picture-1}{}%
  \includegraphics[width=3.045in,height=0.72\textheight,keepaspectratio]{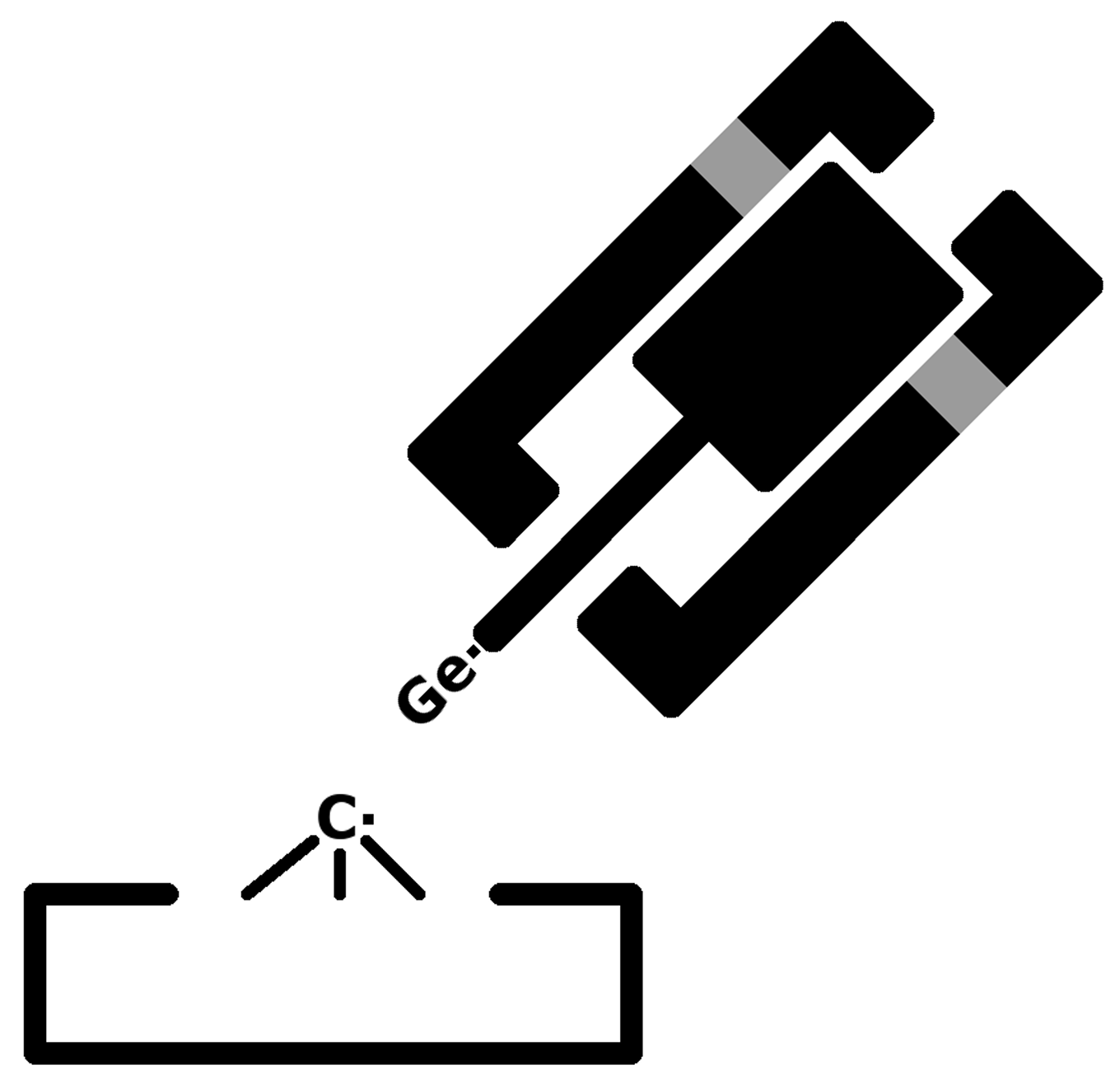}
  \caption{Conceptual Test Unit held by a molecular gripper.}
  \label{fig:test-unit-molecular-gripper}
\end{figure}

The Test Unit can be picked up by an assembly arm or fabricator
using a molecular gripper (Figure~\ref{fig:test-unit-molecular-gripper}),
positioned, and used to test something. It will then remain in one of its
two stable states reliably in the face of thermal noise and other
disturbances (such as might occur during normal handling) until it can
be read out in the Test Station to conditionally turn the SRU OFF.

A single SRU has a maximum power draw (\(P_{\max}\)) of one nanowatt, or
\(10^{-17}\) J (10 aJ) per clock cycle at our chosen 100 MHz
clock frequency (see \hyperref[sru-energy-usage]{SRU energy usage (Section~\ref*{sru-energy-usage})}).
If we want to set our Test Unit in one clock cycle, we must
live within that 10 aJ energy budget. We could (if necessary) spend
several cycles to set the Test Unit. Breaking a single C-C
bond requires about 0.55 aJ, so the 10 aJ budget seems reasonable.

Once the Test Unit has been set (either TRUE or FALSE), we can use it in
one of two instructions to conditionally turn off the SRU:

If \textless Test Unit\textgreater{} Turn SRU OFF

If NOT \textless Test Unit\textgreater{} Turn SRU OFF

Strictly speaking, we only need one instruction. For the sake of
flexibility (and the current exposition) we assume the availability of
two instructions.

Perhaps the simplest conceptual implementation would be to place the
Test Unit into a ``Test Station'', a mechanism that conditionally turns
the SRU OFF based on the condition of the Test Unit. We can imagine the
Test Station as a jig that holds the Test Unit in place when we try to
turn the SRU OFF. If the process of turning OFF the SRU involves a rod
driven at right angles to the Test Unit, much as in rod logic, then the
Test Station can test the state of the Test Unit using this rod. If the
Test Unit blocks the movement of the rod that turns the SRU OFF, then
the SRU won't turn OFF, and will instead remain ON. If
the Test Unit fails to block the rod, then the SRU will be turned OFF.
This might have an energy efficiency like rod logic. As we noted, we
have enough energy to be wasteful in this testing process. Simplicity in
this process seems (at least at the moment) more valuable than energy
efficiency, so we choose simplicity.

Complex logical queries involving multiple binary conditions can be
handled by using multiple Test Units, testing multiple binary
conditions, and then reading out the multiple Test Units in the Test
Station to determine what action to take next. In essence, the use of
multiple Test Units gives us flexible access to Boolean logic.~

While slow and inefficient, this kind of logic does not require that we
build any kind of logic units, computers, computational devices or the
like. The Test Units themselves can be quite simple. The Test Station
directly turns the SRU OFF based on the condition of the Test Unit. As
our need for logic operations is limited, this limited capability should
be sufficient.

A variety of options for speeding up testing are possible if this should
become a rate-limiting step in fabrication of AP Blocks. They are not
part of the baseline.

\subsubsection{Computing NOT}\label{computing-not}

Suppose, for example, that Test Unit C has been set with some result,
and we wish to set Test Unit D with the negation of the logical value in
Test Unit C. We might proceed as follows:

Turn SRU ON.

Execute a series of instructions that would set Test Unit D to the value
TRUE. This could be done by applying appropriate mechanical force to
Test Unit D using either an assembly arm or a fabricator arm.

Then, execute the instruction ``If NOT Test Unit C Turn SRU OFF''.

If Test Unit C was TRUE, then the SRU remains ON and continues to
execute instructions. If, however, Test Unit C was FALSE, the SRU is now
OFF.

Now execute a series of instructions that sets Test Unit D to FALSE.
This will only happen if Test Unit C was TRUE.

Turn SRU ON.

Test Unit D is now set to the negation of the logical value of Test Unit
C. If Test Unit C was TRUE, Test Unit D is FALSE. If Test Unit C was
FALSE, Test Unit D is TRUE.

\subsubsection{Computing AND}\label{computing-and}

Likewise, we could set Test Unit E to the logical AND of Test Unit C and
Test Unit D by using the following series of instructions:

Turn SRU ON.

Execute a series of instructions that sets Test Unit E to FALSE.

If NOT Test Unit C Turn SRU OFF.

If NOT Test Unit D Turn SRU OFF.

Execute a series of instructions that sets Test Unit E to TRUE. These
instructions will only be executed if both C and D are TRUE.

Turn SRU ON.

Test Unit E is now set to the logical AND of Test Unit C and Test Unit
D.

\subsubsection{Universal Boolean
Computing}\label{universal-boolean-computing}

As the combination of AND and NOT is universal, we can compute any
Boolean function.

\subsubsection{Enabling Simple Closed Loop
Mechanosynthesis}\label{enabling-simple-closed-loop-mechanosynthesis}

As this set of instructions can implement any Boolean function, it
should be sufficient to implement
\hyperref[simple-closed-loop-mechanosynthesis]{Simple Closed Loop
Mechanosynthesis (Section~\ref*{simple-closed-loop-mechanosynthesis})}.

\subsubsection{Summary of Instructions}\label{summary-of-instructions}

Step S forward one output (A.K.A. Select Next Output).

Step S backward one output (A.K.A Select Previous Output).

Step D forward one step (A.K.A. Drive Current Output Forward).

Step D backward one step (A.K.A. Drive Current Output Backward).

Synthesized instructions:

RESET: To reset the Output Selector, "Select Previous Output" \(N\) times.
For each output, repeat "Drive Current Output Backward" enough times to
drive that degree of freedom to the end of its range of motion.

Turn SRU ON: Execute Select Previous Output when Output is 0.

IF \textless Test Unit\textgreater{} Turn SRU OFF: Place \textless Test
Unit\textgreater{} in Test Station. Execute Select Next Output when
Output is \(N-1\). If \textless Test Unit\textgreater{} is TRUE, then the
state of the SRU is set to ``OFF''; otherwise, it remains unchanged.

IF NOT \textless Test Unit\textgreater{} Turn SRU OFF: Place \textless Test Unit\textgreater{} in the Test Station and use the inverted test. If \textless Test Unit\textgreater{} is FALSE, set the SRU state to ``OFF''; otherwise, leave it unchanged.

In Section~\ref{simple-closed-loop-mechanosynthesis} we describe how the baseline instruction set
might be used to improve the reliability of a mechanosynthetic hydrogen
abstraction reaction by using error checking and correction.

\subsection{SRU Failure Handling}\label{sru-failure-handling}

\subsubsection{Failures caused by radiation
damage}\label{failures-caused-by-radiation-damage}

Drexler \cite{REF005} analyzed radiation failure in eutactic systems, and
provided an approximate rate of damage of 10\(^{15}\)
hits/(kg\textperiodcentered{}rad), and an approximate damage rate, assuming background
radiation of 0.5 rad/year, of \(1.5 \times 10^{7}\) hits/(kg\textperiodcentered{}s). An
SRU with 10\(^{8}\) carbon atoms has
\(10^{8}/(6.02214076 \times 10^{23}\,\mathrm{mol}^{-1}) \approx\)
\(1.66 \times 10^{-16}\) moles of atoms per SRU.
There are 0.012 kg of carbon atoms per mole, implying one all-carbon SRU
has a mass of \((1.66 \times 10^{-16}\,\mathrm{mol})(0.012\,\mathrm{kg/mol}) \approx 1.99 \times 10^{-18}\,\mathrm{kg}\) per SRU.
Such an SRU would suffer \((1.99 \times 10^{-18}\,\mathrm{kg})(1.5 \times 10^{7}\,\mathrm{hits/(kg\cdot s)}) \approx 3.0 \times 10^{-11}\) hits per SRU per second.
Multiplying by 86,400 seconds per day gives approximately \(2.6 \times 10^{-6}\)
hits per SRU per day. Over one 10\(^{5}\) second replication
cycle, the corresponding rate is approximately 3.0 \(\times\) 10\(^{-6}\) hits per SRU,
about 330 times below the allowable failure probability of 0.001 per
replication cycle. This hit rate implies that \(2.6\times10^{-6}\times5.8\times10^{13}\approx1.5\times10^8\) SRUs in a baseline nanofactory would be hit every day. Under the deliberately pessimistic assumption that every hit causes failure, approximately \(1.5\times10^8\) SRUs would therefore fail each day. This is a carbon-equivalent
estimate; the result scales with the actual mass of the SRU and
therefore with its elemental composition.

There are two reasons to believe this estimate overstates the failure
rate. First, it assumes radiation errors occur randomly, when in fact
radiation hits are distributed not at random, but along particle tracks.
This clustering means that an SRU, if it is hit, is more likely to be
hit a second time, but is also less likely to be hit at all.

Second, we assume any damage at all causes the SRU to fail. It should be
clear that many types of damage will not interfere with SRU function, and
the SRU will continue operating. We have not analyzed such situations because
the analysis would be complex. Once we actually build SRUs, we can
experimentally determine their actual failure rate, and this
experimental result will include SRUs that have received some damage,
but which continue to function correctly despite this damage.

It should be possible to drive unrecoverable thermal errors that occur
during mechanosynthesis below this rate of \(2.6 \times 10^{-6}\)
radiation hits per SRU per day (see
\hyperref[simple-closed-loop-mechanosynthesis]{Simple Closed Loop
Mechanosynthesis (Section~\ref*{simple-closed-loop-mechanosynthesis})}), and the same should be true of failures caused by leakage of contaminants
into the internal eutactic volume of the SRU (see
\hyperref[leakage-of-h2-through-a-sliding-seal]{Leakage of H\(_{2}\) through a
sliding seal (Section~\ref*{leakage-of-h2-through-a-sliding-seal})}). The likely result of future evolution of nanofactories
is failure rates that approach the error rate dictated by radiation
damage, primarily because our ability to conveniently and inexpensively
reduce radiation damage appears to be limited. Shielding against all
background radiation seems difficult. At the same time, such rates
appear to be low enough that they do not appear to seriously impact the
economics of a nanofactory, and a variety of approaches for fault
tolerance are available.

\subsubsection{The target failure rate}\label{the-target-failure-rate}

While the radiation-induced failure rate of \(\mathord{\sim}3.0 \times 10^{-11}\) hits per SRU per second is interesting, does it
have any bearing on the failure rate we should target? For the baseline,
we would accept any failure rate that might be characterized as
``tolerable''. Spending resources on reducing the failure rate below
what is necessary does not seem like the preferred initial strategy,
even if, in the long term, we might seek failure rates similar to the
radiation failure rates.

What failure rate is ``tolerable''? It will take
\(\sim\)46 generations, starting from a single SRU, to produce
the \(5.8 \times 10^{13}\) SRUs in a nanofactory.
To populate one die takes \(\sim\)30 generations. A
one percent failure rate implies that 30 generations will leave a die
with 0.99\(^{30}\) \(\approx\) 74\% functioning SRUs. After 46 generations, \(0.99^{46}\approx63\%\) of the expected SRUs will be functioning. While this would be tolerable if we
could replace failed SRUs, in the baseline we're assuming fail-stop
without replacement. A 1\% failure rate seems too high under these
conditions. If we target a 0.1\% failure rate, or one in a thousand SRUs fails during a replication cycle, then
\(\sim\)97\% of the SRU sites on a die will be occupied by
functioning SRUs. If we consider 46 generations, we get
\(\sim\)95.5\% (though we can reasonably assume that each die
begins with a hand-picked functioning SRU).

A failure rate of 0.001 per SRU per replication cycle seems tolerable.

If one SRU in 1,000 can fail per replication cycle, this can also be
expressed as a failure rate of \(10^{-8}\) failures per SRU per
second, or 0.0864\% SRU failures per day. This can also be viewed as a
success rate of 0.999136 per day. Over the course of a year, this
results in (0.999136)\(^{365}\) \(\approx\) 73\% survival of the SRUs
in a nanofactory. This might be characterized as ``barely tolerable'',
and confirms it as our target failure rate, on the theory that ``barely
tolerable'' is a reasonable goal for the first nanofactory. Once we
achieve this ``barely tolerable'' error rate, we can then work on
reducing it into the ``tolerable'' and then ``acceptable'' range.

This ``barely tolerable'' error rate should become quite acceptable once
an effective means of replacing failed SRUs is incorporated into the
system design -- which we have rejected for the baseline design to keep
it simple.

\subsubsection{Fail-stop}\label{fail-stop}

This leads to a second question: what strategy should we take in
dealing with failures? For the baseline, we adopt the simplest strategy.
A failed SRU stops operation and stays in place, not working. More
formally, we adopt "fail-stop" as a strategy \cite{REF015}. In this
approach, each SRU is either functioning correctly, or it has failed and
has stopped executing. This approach simplifies error handling by
excluding the wide variety of possible error conditions in which the SRU
has suffered from an error condition which allows it to continue
functioning in an erroneous state. To minimize time spent in such an erroneous state, the SRU executes
frequent self-tests so that an error condition is detected promptly and
the fail-stop state is entered quickly following an error.

\subsubsection{Errors during
mechanosynthesis}\label{errors-during-mechanosynthesis}

One of the major functions of an SRU is mechanosynthesis of blocks. To
ensure the SRU complies with the fail-stop criteria, we assume testing
of the mechanosynthetic operations at a sufficient frequency to catch
errors promptly. At its most extreme, we could test following each
mechanosynthetic operation. Detection of an unrecoverable error would
cause entry into the fail-stop state. Note that many errors are not
unrecoverable. For example, errors that cause failure of the current
reaction sequence and disposal of the current block would not, in the
sense used here, be "unrecoverable". We might refer to the unrecoverable
errors we are talking about here as "hard unrecoverable errors". That
is, by definition, detection of a hard unrecoverable error causes the
SRU to immediately enter the fail-stop state.

Another way of phrasing this is to say every SRU is either functioning
correctly (including correct functioning during recovery from soft
failures) or has fail-stopped. We take care in the design of the SRU to
reduce the probability of any other possible state to a low enough level
that it can be neglected.

\subsubsection{Simple failure model}\label{simple-failure-model}

For our simple failure model, if a failure occurs during replication,
the SRU fail-stops. Both the SRU and the daughter have failed. This is
an all-or-none branching model in which, during each replication cycle,
a functioning parent either (1) survives and produces a functioning
daughter, contributing two functioning SRUs with probability \(q\), or (2)
both parent and daughter fail-stop with probability \(1-q\). Under that
model the expected population after \(g\) generations is \((2q)^{g}\).

\subsubsection{Letting fail-stopped SRUs accumulate: the
baseline}\label{letting-fail-stopped-srus-accumulate-the-baseline}

We now have a choice to make: do we simply allow fail-stopped SRUs to
accumulate, like so much dead wood, while the remaining SRUs continue
functioning despite their presence? Or do we replace fail-stopped SRUs? The first approach
is certainly the simplest. We adopt it for the baseline. Replacing
failed SRUs is more difficult but has the advantage that it can tolerate
a much higher error rate. It remains as a risk mitigation strategy.

If we allow failed SRUs to accumulate, then if we are populating a die
starting with a single SRU, we must have an algorithm that allows a
parent SRU to pass its daughter to some other parent (some other SRU
attached to the surface of the die) that will eventually let it reach a
parent that is next to an open slot on the surface of the die to which
it can attach the daughter. That is, daughter SRUs must be passed
hand-over-hand until they reach an open site on the silicon die to which
they can be attached. This means daughter SRUs must be routed around
dead parents. This means, at a minimum, that functioning SRUs must be
able to detect failed SRUs so that they do not attempt to pass daughter
SRUs to dead parents. We further require that this algorithm be very
simple, preferably using only a few bits of information, because the
SRUs have extremely limited information processing capacity.

\subsection{SRU Serial Numbers}\label{sru-serial-numbers}

In the baseline, each SRU has a location identifier to support routing
and coordination on the die. Here, an SRU's serial number identifies its
location on the die, rather than its manufacturing history. As there are
\(805{,}306{,}368 = 2^{14} \times 2^{14} \times 3\) SRUs on a die,
we can encode the location using a 14-bit X index and a 14-bit Y index
to identify a \(600\,\mathrm{nm} \times 600\,\mathrm{nm}\) square,
plus two bits to identify one of its three SRU sites, for a total of
30 bits.

Where might an SRU acquire these 30 bits?

The first SRU that we place on the die might be told by
a series of instructions to encode its position in its
scratchpad memory.

After attachment, a daughter could obtain the coordinates of its
adoptive parent or another neighbor and compute its own coordinates
from their known relative site positions.

One example where knowing your own serial number would be useful
would be coordination of nearby SRUs during manufacture of a
larger product.
When we divide our SRUs into 4 \(\times\) 10 arrays of 40 SRUs
to build products larger
than an SRU, each SRU has to know its position in the array.

Another example would be diagnostics. Suppose we are concerned that one
particular SRU is behaving abnormally, and we want to interrogate it. We
broadcast instructions to all the SRUs and either include the serial
number of the specific SRU (if we know it) or broadcast a series of test
conditions so that the SRU we're interested in can figure out which one
it is and then tell us its own serial number. We might then tell the
neighboring SRUs to carry out tests on the SRU we're interested in. Of
course, this gets into the issue of how to get data back from a single
selected SRU to the conventional instruction computer -- which is
expected to be slow, perhaps painfully so.

\subsubsection{Scratchpad memory}\label{scratchpad}

We assume the serial number is recorded on a scratchpad memory
that might be
described as a "binary abacus", where each bead on the abacus can occupy
one of two positions, and the number of beads is some reasonable number:
perhaps 100. Each bead can be pushed back and forth between its two
positions by using the internal assembly arm of the SRU. Which position
each bead is in could be tested by using a Test Unit.
As we have assumed there are 30 bits in the serial number,
and if we assume that it takes 1,000 instructions to interrogate each bit,
then it might take about
30,000 instructions for an SRU to interrogate its own
serial number while deciding on a course of action. At one instruction
per clock cycle and a clock frequency of 100 MHz, this would take
approximately \(300\,\mathrm{\mu s}\). As long
as the serial number is not accessed too frequently, this works.

In essence, the abacus provides a local scratchpad whose contents can
differ between SRUs. This scratchpad could be read
using Test Units and written using the internal assembly arm. The
instructions to do the reading and writing would come from the broadcast
instructions broadcast to all SRUs. These broadcasts would come through
the four data lines: S1, S2, D1 and D2. Using these scratchpads would
have poor performance. However, because these scratchpads would be
accessed infrequently, the overhead for using them in the
operations envisioned for the baseline should be acceptable.
Scratchpad consultation would be acceptable during initialization,
during routing, and
before deciding whether to manufacture or assemble a block.
Once a block's mechanosynthetic sequence begins, it proceeds without
further scratchpad accesses.

\subsubsection{Communication between neighboring SRUs}\label{communication}

One proposed arrangement would allow an SRU to communicate with its four
neighbors, designated N, S, E, and W. Each SRU would have four
communication rods, one for each neighboring site. Facing rods would
connect to form a bidirectional mechanical link. For example, a southern
SRU would extend a rod N, while its northern neighbor would extend a
rod S.

To accommodate some lateral misalignment, each rod might end in a flat
endplate. Facing endplates could couple through an attractive surface
interaction or a mechanical connection analogous to a hook-and-loop
fastener. The surface chemistry or mechanical construction remains to
be specified. The coupling would need to transmit both pushing and
pulling forces without slipping enough to confuse the two bit positions,
and remain effective in the surrounding feedstock.

During each transmission phase, one SRU would drive the connected rods
while the other allowed its rod to move and read its position. The
transmitting SRU would extend or retract the connected rods to encode a
0 or a 1, and the receiving SRU would use a Test Unit to distinguish
the two positions. Their roles would reverse in a subsequent phase,
allowing communication in both directions over the same link.

Both SRUs would receive the same broadcast instruction stream. During
northward transmission, each SRU would position its north-facing rod
according to its outgoing bit, while leaving its south-facing rod free
to move. A subsequent broadcast sequence would cause each SRU to read
the bit received through its south-facing rod. During southward
transmission, the roles of the north-facing and south-facing rods would
reverse. Eastward and westward communication would follow the same
pattern.

To use baseline actuation and sensing capabilities, the rods would be
moved back and forth by the internal assembly arm and read using Test
Units. Each rod would pass through a sliding seal in the SRU shell,
allowing the internal arm to move the externally connected rod while
maintaining the internal vacuum.

A connection and liveness test would also be needed to distinguish a
valid bit value from a disconnected link or a failed neighbor. A
stationary rod alone would not make this distinction.

\subsection{A Local Replication and Routing
Algorithm}\label{a-local-replication-and-routing-algorithm}

We consider the expansion of a population of simple replicating units,
or SRUs, on a finite two-dimensional square lattice. The lattice used in
the simulations in Figures~\ref{fig:initial-state-of-the-sru-population-simulator}--\ref{fig:sru-population-simulation-with-a-20-percent-failure-rate-per-generation} is (32 \(\times\) 32), although the algorithm is defined
for any rectangular grid. Each lattice site has four von Neumann
neighbors, corresponding to the north, south, east, and west directions.
Diagonal adjacency is not used.

Each site is in one of four states:

\begin{itemize}
\item
  EMPTY
\item
  LIVE
\item
  LIVE-WITH-DAUGHTER
\item
  DEAD
\end{itemize}

A LIVE site contains a fixed parent SRU connected to the die surface
wiring. A LIVE-WITH-DAUGHTER
site contains both a fixed parent SRU and
a mobile daughter SRU. An EMPTY site contains no SRU. A DEAD site
represents a permanently blocked location occupied by a non-functioning
parent SRU; no daughter may be placed on or transferred through a dead
site.

Each live parent maintains four Boolean routing flags:

\begin{center}
openN, openS, openE, openW
\end{center}

which represent local information about possible routes toward an open
site. These flags do not by themselves authorize movement in the
designated directions. Rather, they are local routing signals used to
bias daughter motion through the connected network of live parents.
Actual movement is permitted only into a valid neighboring site of the
appropriate type.

The simulation begins with a single live parent near the center of the
grid. All other sites are initially empty. Time is divided into
generations, and each generation is divided into discrete time steps.

\subsubsection{Generations}\label{generations}

Each baseline generation consists of a manufacturing phase followed by
a routing phase. During the manufacturing phase, every live parent that
does not already hold a daughter manufactures one daughter. Parents
that already hold daughters skip this phase. Newly placed SRUs begin
manufacturing in the next generation.

The routing phase lasts for a predetermined number of steps specified
by the control computer. The generation ends when this scheduled
interval expires, regardless of whether all daughters have been placed.
No feedback from the SRUs is required to determine the generation
boundary. Any unplaced daughters are retained for routing in the next
generation. If a parent holding an unplaced daughter dies, both the
parent and the daughter are treated as dead.

The original simulator (Section~\ref{the-simulator}) uses condition-based generation boundaries:
a generation ends when all daughters have been placed or routing stalls.
It does not terminate routing after a fixed number of steps. In the
simulations performed, routing always continued to completion at the
mortality rates investigated, although it could slow down. No daughters
carried over between generations. Mortality was applied independently
to all live parents between generations, before the next generation's
daughters were manufactured and routed.
Each live parent becomes permanently dead with probability
\(P_{\mathrm{mortality}}\), the mortality rate per generation. If all live
parents die, the simulation ends in failure. If no empty sites remain,
the grid is considered complete.

Cases in which a daughter is completely trapped and continues to pass
from parent to parent without reaching an empty site were not simulated.
Thus, the simulations did not exercise a stalled generation boundary or
the death of a parent holding a carried-over daughter. These simulation
conventions and limitations are distinct from the baseline's fixed
routing schedule and carryover policy; they do not require the baseline
controller to detect completion or failures across all SRUs.

\subsubsection{Synchronous Flag Update}\label{synchronous-flag-update}

At the beginning of each time step, all routing flags are updated
simultaneously using information from adjacent sites from the previous
time step.

A live parent adjacent to at least one empty site acts as an open
destination. Such a parent sets all four routing flags to true:

\begin{center}
openN == openS == openE == openW == TRUE
\end{center}

A live boundary parent adjacent to an empty site is also a local source. Its routing flags propagate inward along its row or column under the same update rules, allowing parents in the interior to route daughters toward that source.

Dead sites and grid boundaries block actual movement. A daughter may
never move into a dead site or outside the grid.

Routing information propagates through live parents directionally. If a
live parent has a live neighbor in direction (\(D\)), and the live parent is
not itself a local source adjacent to empty space, then its own flag in
direction (\(D\)) is set equal to the neighbor's flag in the same direction.
For example, if site (\(A\)) has a live neighbor (\(B\)) immediately east of it,
then

A.openE \(\leftarrow\) B.openE

The opposite flag is not used. Thus A.openE does not copy B.openW. The
interpretation is that openD means ``a daughter moving in direction (\(D\))
is moving along a locally indicated route toward open space.''

Previous flag values are retained unless changed by these rules. This
permits routing information to propagate through the live-parent network
over multiple time steps.
If a neighbor dies or the indicated direction has no neighbor at a grid
boundary, no flag is copied from that direction. The previous flag value
is retained unless the local-source rule sets all four flags to true.
Retaining a flag does not permit movement into a dead site or outside
the grid.

\subsubsection{Parallel Daughter Actions}\label{parallel-daughter-actions}

After the synchronous flag update, daughter motion occurs in three
ordered subphases:

\begin{enumerate}
\def\labelenumi{\arabic{enumi}.}
\item
  direct placement onto empty sites;
\item
  directed transfer along flag-supported directions;
\item
  fallback diffusion through the live-parent network.
\end{enumerate}

Each subphase is parallel. Eligibility is computed from the lattice
state at the beginning of that subphase. Candidate moves are then
resolved locally by a proposal-and-acceptance rule, and all accepted
moves are committed simultaneously.

A daughter may successfully move at most once during a time step.

\subsubsection{Direct Placement}\label{direct-placement}

A daughter on a parent adjacent to one or more empty sites may be placed
directly onto an empty neighboring site. The daughter then becomes a new
fixed parent, and the source parent remains live but no longer has a
daughter.

For each daughter with at least one adjacent empty site, a placement
proposal is generated. If the daughter has a remembered direction of
motion (see Section~\ref{persistent-daughter-motion}) and the empty site in that direction is available, the daughter
proposes that forward placement. Otherwise, it selects randomly among
adjacent empty sites.

If multiple daughters propose placement into the same empty site, the
empty site accepts one proposal uniformly at random. All accepted
placements occur simultaneously. Rejected daughters remain at their
source sites and may participate in later subphases only if doing so
does not violate the persistence rules described in Section~\ref{persistent-daughter-motion}.

Newly created parents start with all routing flags false. They do not
manufacture daughters until the next generation.

\subsubsection{Directed Transfer}\label{directed-transfer}

If a daughter is not placed directly, it may be transferred from its
current parent to an adjacent live parent that does not currently have a
daughter. A directed transfer from source site \(S\) to target site \(T\) in
direction \(D\) is eligible if

\begin{center}
S.openD == TRUE
\end{center}

and \(T\) is the live parent adjacent to \(S\) in direction \(D\), with no daughter
currently present.

Each eligible daughter proposes at most one directed transfer. If
multiple daughters propose to the same target parent, the target accepts
one proposal uniformly at random. All accepted transfers occur
simultaneously.

\subsubsection{Persistent Daughter Motion}\label{persistent-daughter-motion}

Daughters maintain a one-step memory of their direction of travel. This
prevents daughters from executing an unbiased random walk in the
interior of the live-parent region, where purely random back-and-forth
motion can dominate late in a generation.

Each daughter's remembered motion state consists of two components:

\begin{center}
\(d,s\)
\end{center}

where \(d \in \{\mathrm{N},\mathrm{S},\mathrm{E},\mathrm{W}\}\) is the remembered direction, and \(s\) is a Boolean
indicating whether that direction was supported by a true routing flag
at the time it was chosen.

There are therefore two persistence modes.

\paragraph{Unsupported persistence}\label{unsupported-persistence}

A daughter is in unsupported persistence when it is moving in a randomly
chosen direction that was not supported by a true routing flag. In this
state, the daughter continues in the same direction if the forward
target is available. However, if it locally encounters a different
available direction whose corresponding routing flag is true, it
switches to that flag-supported direction. Its persistence state then
becomes supported.

This rule allows daughters that initially wander randomly through an
apparently uninformative region to lock onto useful routing information
when they encounter it.

\paragraph{Supported persistence}\label{supported-persistence}

A daughter is in supported persistence when its remembered direction was
supported by a true routing flag. In this state, the daughter continues
in the remembered direction as long as the forward target is available.
It does not switch merely because a different flag-supported side
direction appears. It changes direction only if its current direction is
blocked.

Thus, unsupported persistence is exploratory, while supported
persistence is route-following.

\subsubsection{Random Diffusion Transfer}\label{random-diffusion-transfer}

If a daughter is not placed and does not perform a directed transfer, it
may perform a fallback diffusion transfer. This transfer does not
require the relevant routing flag to be true. It only requires an
adjacent live parent without a daughter.

The diffusion rule is also persistent. If the daughter has a remembered
direction and the forward target is available, it proposes the forward
move. If the remembered direction is blocked, the daughter randomly
selects among available neighboring live parents without daughters.

If the daughter is in unsupported persistence and observes a different
available flag-supported direction, it does not continue random
diffusion in its unsupported direction. Instead, it attempts to switch
into the flag-supported direction through the directed-transfer rule. If
it loses a proposal conflict for that target, it waits rather than
immediately turning sideways in the same time step.

As with other subphases, multiple proposals to the same target are
resolved locally by random acceptance.

\subsubsection{Local Conflict
Resolution}\label{local-conflict-resolution}

All parallel movement subphases use the same conflict-resolution
mechanism. Candidate moves are represented as directed edges

\begin{center}
\((S,T)\)
\end{center}

where \(S\) is the source parent containing a daughter and \(T\) is the proposed
target site.

The resolver enforces two constraints:

\begin{enumerate}
\def\labelenumi{\arabic{enumi}.}
\item
  each source may issue at most one proposal in a subphase;
\item
  each target may accept at most one incoming proposal.
\end{enumerate}

When a source has multiple candidate targets, one proposal is selected
randomly unless persistence uniquely determines the forward move. When a
target receives multiple proposals, it accepts one uniformly at random.
Accepted moves are then committed simultaneously.

This procedure is deliberately local. It does not compute a global
maximum matching or perform global path planning. Consequently, the
algorithm remains compatible with SRUs acting on local information.

\subsubsection{Time-Step Summary}\label{time-step-summary}

One time step consists of the following operations:

\begin{enumerate}
\item Update all routing flags synchronously.

\item Generate direct-placement proposals.

\begin{enumerate}
\item
Resolve placement conflicts locally.

\item Commit all accepted placements simultaneously.
\end{enumerate}

\item Generate flag-supported directed-transfer proposals.

\begin{enumerate}
\item
Resolve transfer conflicts locally.

\item Commit all accepted directed transfers simultaneously.
\end{enumerate}

\item Generate fallback diffusion-transfer proposals.

\begin{enumerate}
\item
Resolve diffusion conflicts locally.

\item Commit all accepted diffusion transfers simultaneously.
\end{enumerate}

\end{enumerate}

For the baseline, the time steps above are repeated 
until the predetermined number of time steps has
elapsed.

Once the predetermined number of time steps has elapsed,
the next generation begins. In the next generation,
parents that still hold daughters turn
OFF during the manufacturing phase so that they do not manufacture
another daughter. They return to ON when the manufacturing phase ends
and participate in routing their retained daughters.

\textbf{Interpretation}

The algorithm is intended to model growth by simple local units that
have no global map of the occupied region. Routing flags provide only
local information, and the update algorithm for the routing flags uses
only local information from adjacent SRUs and adjacent sites. Daughters
moving from parent to parent looking for an open site use this
information when available but can also diffuse in random directions
through the live-parent network when no routing signal is present. The
two-state persistence rule reduces unproductive backtracking while
preserving locality: daughters do not know where open space is globally,
but they can continue in a chosen direction and can switch from random
exploration to flag-supported routing when a local signal becomes
available.

The baseline uses a fixed routing schedule to avoid requiring feedback
from the SRUs to determine generation boundaries. For each generation,
the control computer specifies a routing interval based on an estimate
of the required number of steps, with an added margin. An interval
longer than necessary leaves some routing steps unused; an interval
shorter than necessary leaves some daughters unplaced. Unplaced
daughters carry over to the next generation, and their holding parents
skip that generation's manufacturing phase before rejoining routing.

During early development, the presence or absence of a daughter at a
site could be determined by examining the die under an optical
microscope. This examination could be done either by leaving the die
uncovered, or by using a transparent cover. This would allow empirical
evaluation of any formula used to determine how many steps are required
to find a site for all daughters.

The resulting dynamics combine parallel replication, local routing,
stochastic conflict resolution, and mortality. This makes the model
suitable for exploring whether a population of locally acting
replicators can efficiently spread across a finite substrate despite
obstacles, dead sites, and incomplete routing information.

\subsection{The Simulator}\label{the-simulator}

\begin{figure}[htbp]
  \centering
  \hypertarget{fig:045-output-of-the-simulation-showing-an-empty-grid-with-one-sru-on-it}{}%
  \includegraphics[width=6.25in,height=0.72\textheight,keepaspectratio]{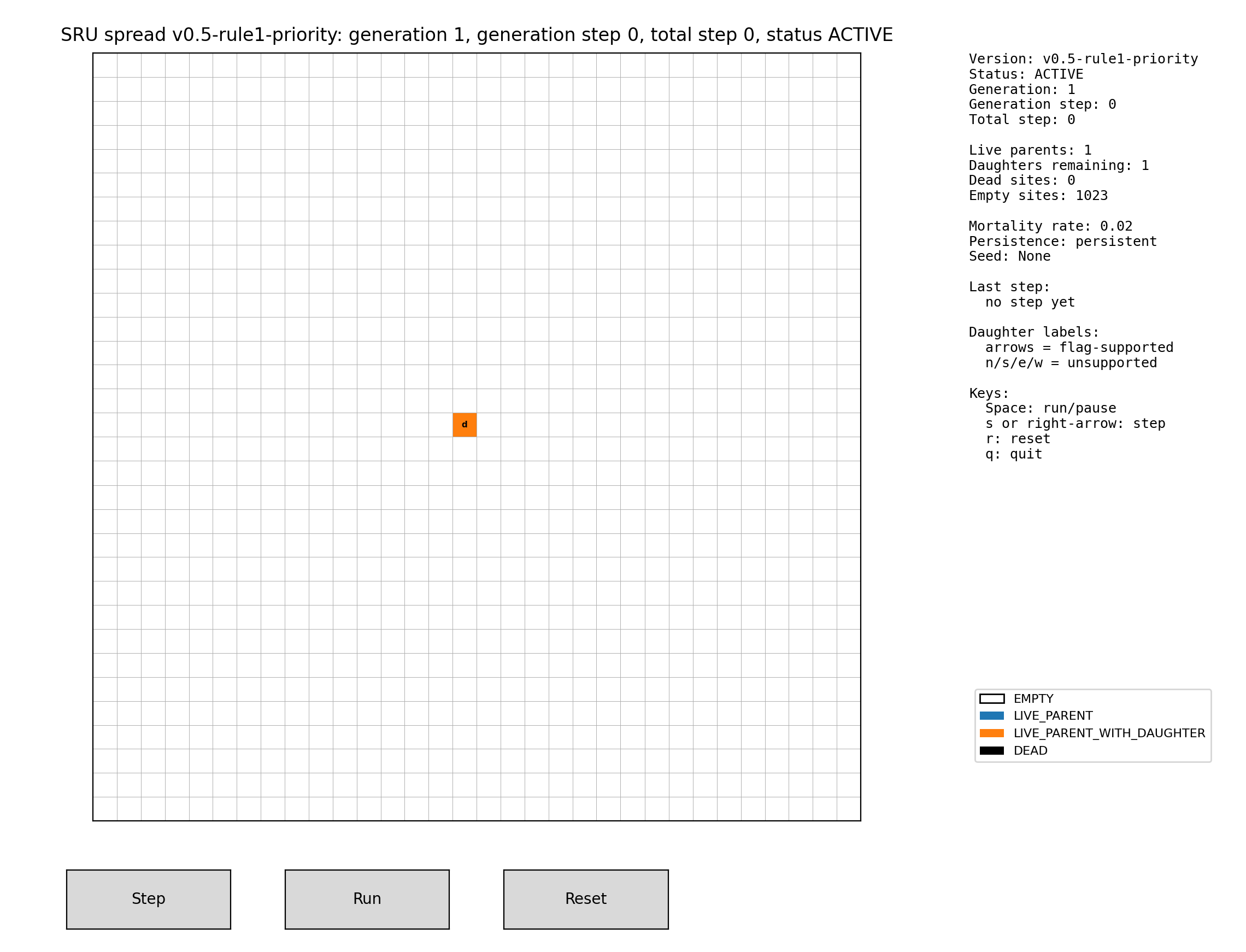}
  \caption{Initial state of the SRU population simulator. White sites are empty;
    blue sites contain live parents; orange sites contain live parents holding
    daughters; black sites contain dead SRUs.}
  \label{fig:initial-state-of-the-sru-population-simulator}
\end{figure}

\begin{figure}[htbp]
  \centering
  \hypertarget{fig:046-output-of-the-simulation-showing-a-grid-with-srus-on-it}{}%
  \includegraphics[width=6.25in,height=0.72\textheight,keepaspectratio]{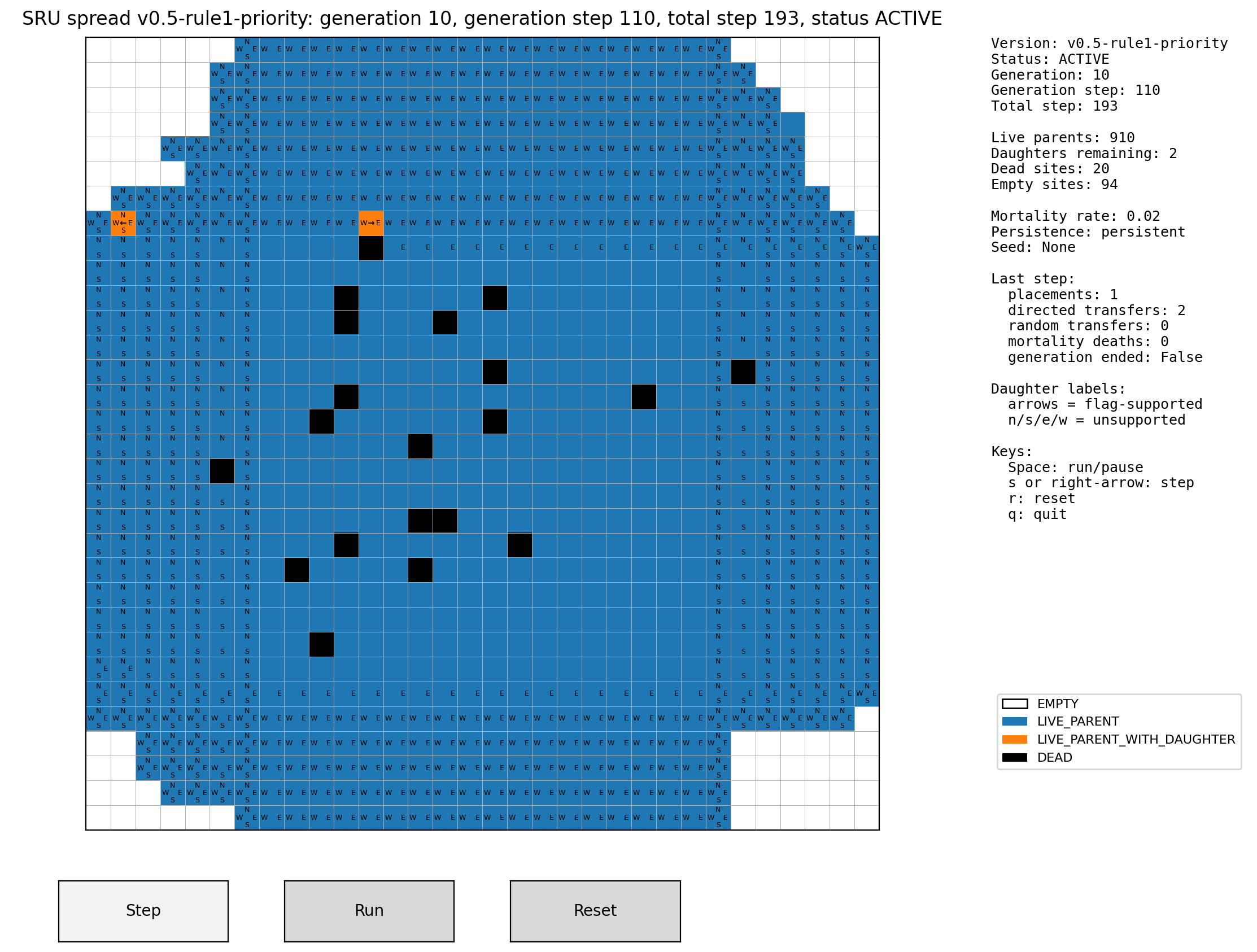}
  \caption{SRU population simulation with a 2 percent failure rate per generation.
    Site colors have the meanings given in Figure~\ref{fig:initial-state-of-the-sru-population-simulator}.}
  \label{fig:sru-population-simulation-with-a-2-percent-failure-rate-per-generation}
\end{figure}

A simulator for the algorithm described above was written for a 32 \(\times\) 32
grid. The initial state followed by snapshots of subsequent states is
shown in Figures~\ref{fig:initial-state-of-the-sru-population-simulator} and~\ref{fig:sru-population-simulation-with-a-2-percent-failure-rate-per-generation}.

Figure~\ref{fig:sru-population-simulation-with-a-2-percent-failure-rate-per-generation} 
shows an SRU population simulation with a 2 percent failure rate per generation.

This is generation 10 (Figure~\ref{fig:sru-population-simulation-with-a-2-percent-failure-rate-per-generation}). Had there been no failed SRUs, there would be
enough SRUs to fill every site. Because of the failed SRUs (shown as
black squares on the grid), there are not enough SRUs to fill the grid.
In this simulation, 2\% of parents are assumed to fail at the end of
each generation. In Figure~\ref{fig:sru-population-simulation-with-a-2-percent-failure-rate-per-generation}, we see the last two daughters
in generation 10 moving towards open sites.

The chosen 2\% per generation error rate is much higher than our
baseline error rate of 0.1\% (0.001) per generation. This algorithm is
robust to errors even at a much higher error rate than our baseline
error rate.

As a generation takes 10\(^{5}\) seconds for each parent to
manufacture a daughter, and as time steps might take \(\sim\)one
second, we see that the replication time of an SRU dominates the
timestep time in this simulation. Even for a full die containing \(8.05 \times 10^{8}\) SRUs, replication
time should still dominate routing time.
For a daughter to migrate from one end of the die to the other should
take less than 30,000 steps. At a second per step, this would be about 8
hours. The final generation out of 30 generations to populate a die
might take 10\(^{5}\) seconds to manufacture daughters, and
perhaps a day to route almost all of them to open sites. But this is the
final generation. Daughters from the preceding generation might migrate
half as far, and daughters from the generation preceding that would
migrate half as far again. The sum total of all migration time over all
\(\sim\)30 generations would be small compared with the total
manufacturing time, making a high migration time for the last few
generations acceptable. Eventually, for a large enough surface, the time
required for SRUs to migrate on the surface will become larger than the
manufacturing time spent by an SRU to fabricate a daughter SRU, but this
should not be an issue for the baseline parameters.

\begin{figure}[htbp]
  \centering
  \hypertarget{fig:047-deterministic-growth-pattern-of-srus-on-a-die}{}%
  \includegraphics[width=6.25in,height=0.72\textheight,keepaspectratio]{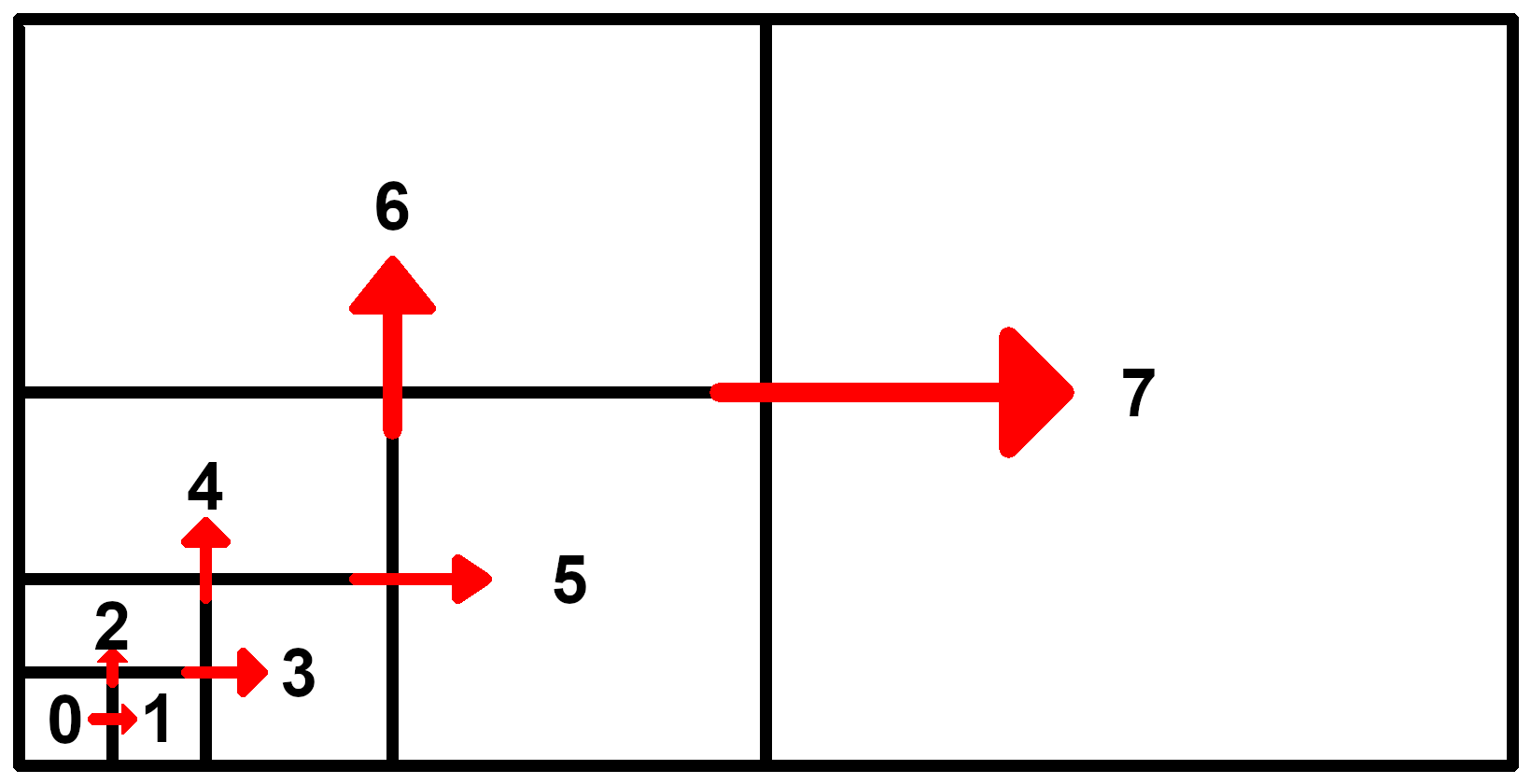}
  \caption{Deterministic SRU growth pattern on a die.}
  \label{fig:deterministic-sru-growth-pattern-on-a-die}
\end{figure}

Consider the following idealized case, which assumes that there are no
errors in any step and assumes a simple growth pattern in which each new
generation is numbered, and assumes each SRU occupies a square SRU site
for convenience in illustrating the principles. We start with the small
square in the lower left hand corner and assume it is already occupied
by a single SRU. Call this generation 0. Generation 0 replicates itself,
and the daughter SRU is moved one square to the right. This is
generation 1. Generation 0 and 1 then replicate themselves and move
their daughters one square up. This is generation 2. Generations 2 and
before all replicate themselves and move their daughters two squares to
the right. This is generation 3. Generations 3 and before all replicate
themselves and move their daughters two squares up. Generations 4 and
before all replicate themselves and move their daughters four squares to
the right. Generations 5 and before all replicate themselves and move
their daughters four squares up. Generations 6 and before all replicate
themselves and move their daughters eight squares to the right. At this
point, we have filled in the rectangle shown in the image. This pattern
can continue until the entire die is filled in (Figure~\ref{fig:deterministic-sru-growth-pattern-on-a-die}).

We adopt the convention that a single SRU occupying a single site on the
die can simultaneously be a member of many generations. We do this
because in most biological examples, parents die and are gone, so
earlier generations are no longer present. In replicating SRUs, earlier
generations persist indefinitely and continue to have offspring. This
leads to counterintuitive situations. While there seems to be no
perfectly intuitive convention for mapping generations onto SRUs,
allowing parents, grandparents, great grandparents, and so forth to be
members of the current generation because they are actively
manufacturing daughters leads to less confusion. This results in a
situation where a single SRU can be a member of many different
generations at the same time.

Generation 0 is the single parent occupying the first square SRU site in
the lower left hand corner of the die. When a new generation of daughter
SRUs is manufactured and extruded, both the parents doing the
manufacturing and the manufactured daughter SRUs are in the new
generation, generation \(g+1\). However, only the parents are in generation
\(g\).

Generation \(g\) occupies either (1) a square or (2) a rectangle made from
two squares fused along one edge. If \(g\) is even, it is a square \(2^{g/2}\) units
on a side; if \(g\) is odd, it is a rectangle with sides
\(2^{(g-1)/2}\) and \(2^{(g+1)/2}\).

The total population after replication cycle \(g\), including the
parents, is \(2^{g}\) SRUs. For \(g\geq 1\), the number of daughters
newly manufactured during that cycle is \(2^{g-1}\).

The maximum number of steps taken by a daughter in generation \(g\) is
\(2^{\lceil g/2 \rceil} - 1\). Thus, for successive generations, the maximum
movement distances are 1, 1, 3, 3, 7, 7, 15, 15, and so forth.

For even \(N\), the cumulative number of parallel routing time steps
required to complete generations 1 through \(N\) in this idealized
no-failure model is \(S_N\). Because daughters move in parallel, each
generation contributes its maximum routing distance rather than the
sum of all individual daughters' movements:

\begin{equation}
\begin{aligned}
S_N &= 1 + 1 + 3 + 3 + 7 + 7 + 15 + 15 + 31 + 31 + \cdots  \\ &\quad + (2^{N/2}-1) + (2^{N/2}-1).
\end{aligned}
\end{equation}

After a little math, we get:

\begin{equation}
\begin{aligned}
S_N &= 2^{N/2+2} - N - 4, \\
S_N &\approx 4\cdot2^{N/2}\qquad\text{for large even }N.
\end{aligned}
\label{eq:die-filling-steps}
\end{equation}

Here \(S_N\) measures cumulative elapsed routing time in units of one
routing step, for even \(N\) in the no-failure model.

We can double-check by computing the partial sums by hand, which gives
the series we want:

2, 8, 22, 52, 114

Equation~\eqref{eq:die-filling-steps} gives the same numbers for \(N\) = 2, 4, 6, 8 and 10.

The approximation in Eq.~\eqref{eq:die-filling-steps} neglects the \(N+4\) correction in the exact no-failure result.

For \(N\) = 30, \(S_{30}\) = 131,038. If one step takes one second, this
idealized model gives \(\sim\)36 hours of elapsed routing time on the
die, plus the time spent in the 30 replication cycles actually
manufacturing daughters. The
total time migrating daughters is not unreasonable compared with the
\(\sim\)35 days required to manufacture the 30 or so generations
of daughters required to populate the die.

Alternatives that could reduce die-population time by transferring
multiple SRUs onto a destination die are discussed in
\hyperref[faster-methods-of-populating-dies]{Faster methods of populating
dies (Section~\ref*{faster-methods-of-populating-dies})}.

This idealized routing-time estimate can inform the baseline's fixed
routing schedule. The actual scheduled routing time also includes the
margin allocated by the control computer for each generation.

When we introduce fail-stopped SRUs, the no-failure result in Eq.~\eqref{eq:die-filling-steps} becomes an approximation rather than an exact formula. Despite
that, it indicates that the time spent manufacturing daughters dominates
the time required to populate a die.

\begin{figure}[htbp]
  \centering
  \hypertarget{fig:048-picture-1}{}%
  \includegraphics[width=6.25in,height=0.72\textheight,keepaspectratio]{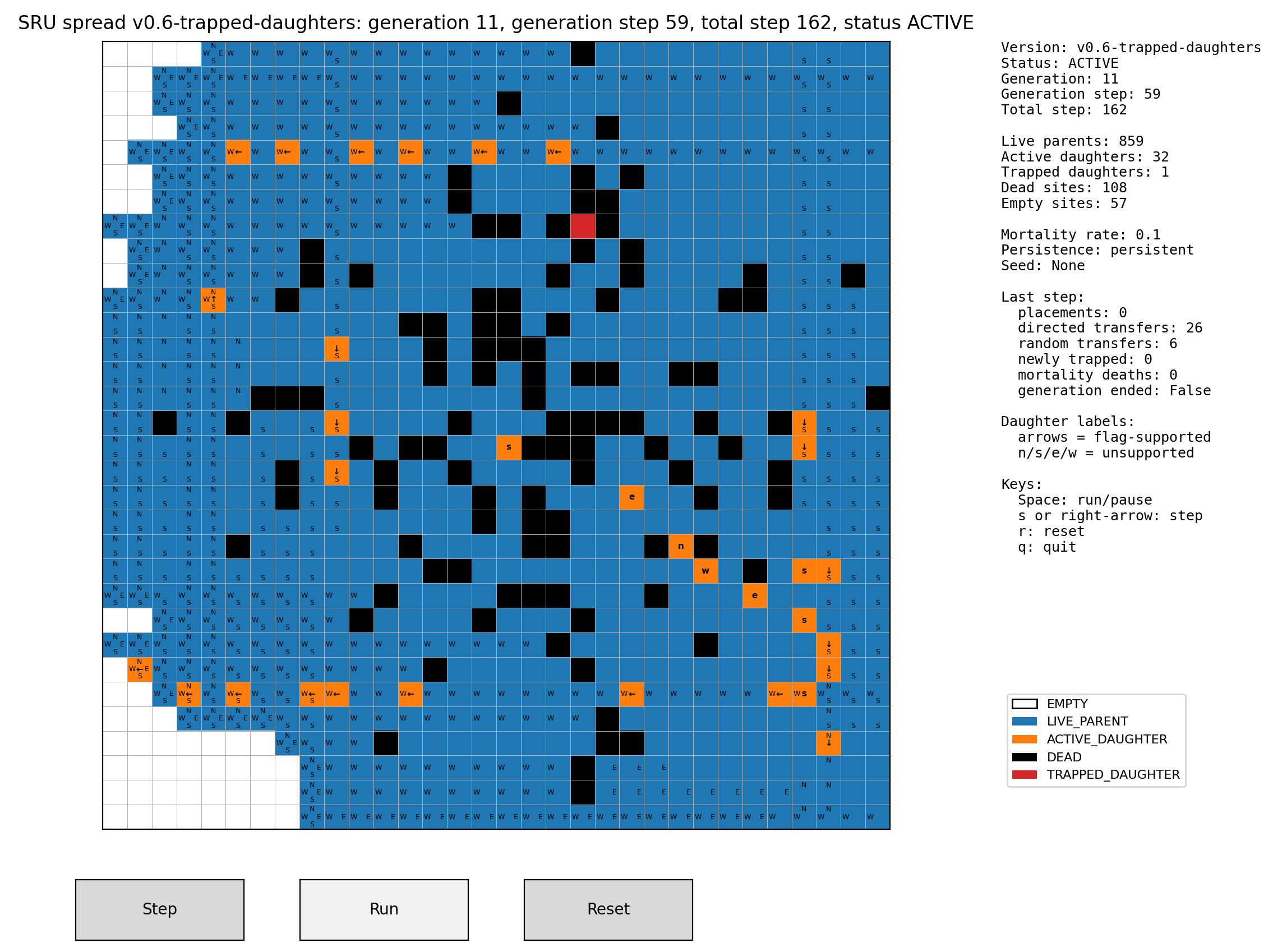}
  \caption{SRU population simulation with a 10 percent failure rate per generation.
    White sites are empty; blue sites contain live parents; orange marks
    active daughters; black sites contain dead SRUs;
    red sites contain trapped daughters.}
  \label{fig:sru-population-simulation-with-a-10-percent-failure-rate-per-generation}
\end{figure}

\begin{figure}[htbp]
  \centering
  \hypertarget{fig:049-picture-1}{}%
  \includegraphics[width=6.25in,height=0.72\textheight,keepaspectratio]{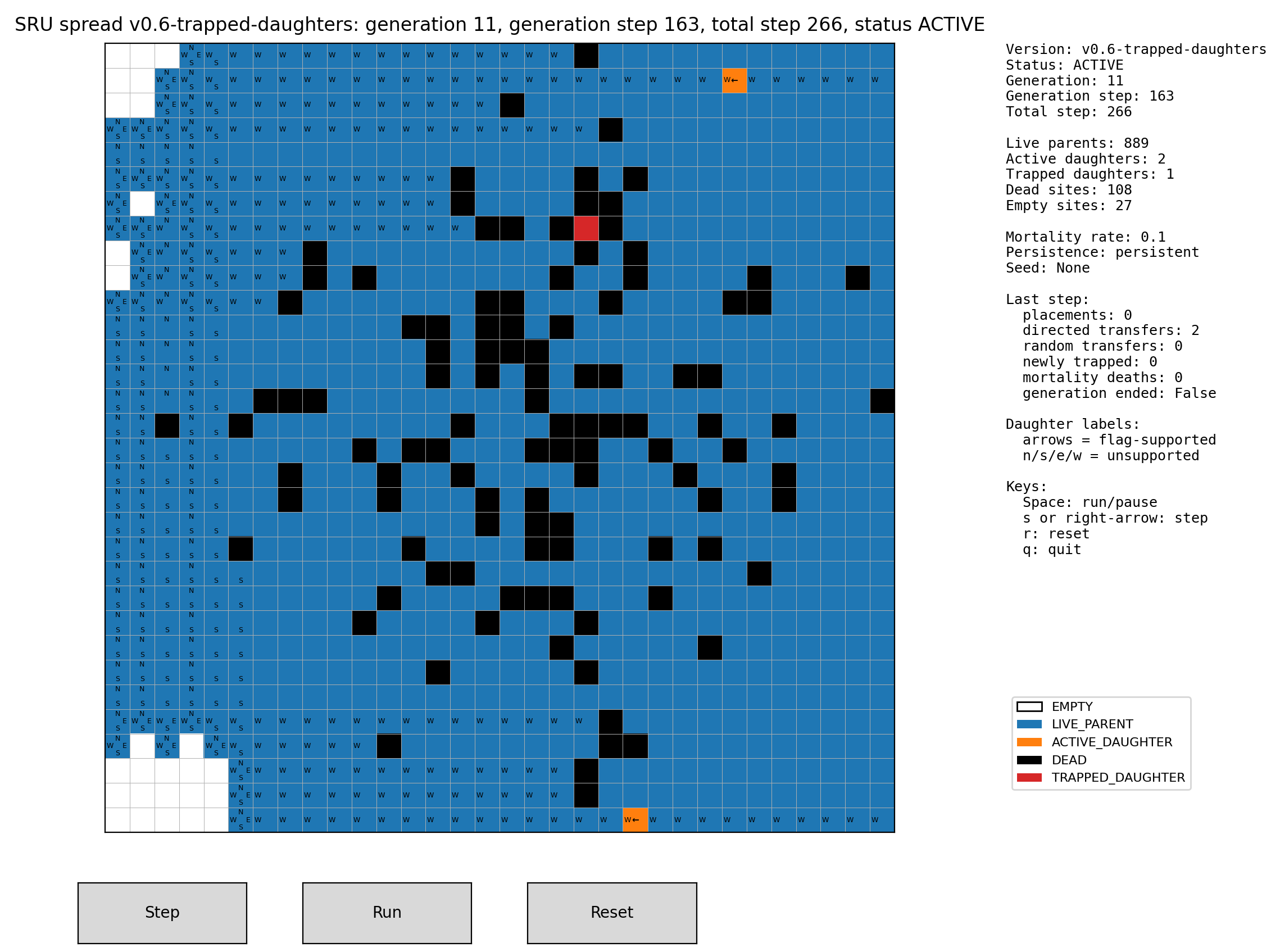}
  \caption{Additional view of the simulation with a 10 percent failure rate per
    generation. Site colors have the meanings given in
    Figure~\ref{fig:sru-population-simulation-with-a-10-percent-failure-rate-per-generation}.}
  \label{fig:additional-view-of-the-simulation-with-a-10-percent-failure-rate-per-generation}
\end{figure}

The baseline algorithm is remarkably simple and appears to meet our
requirements. Simplicity is important, as the computational capacity of
an SRU is extremely limited. Simulation results support the conclusion
that this algorithm works well with the baseline error rate of 0.1\% per
generation. Even with a failure rate of 10\% (0.1) per generation, it
still populates the die, though with a few trapped SRUs and some
additional time for nearly trapped SRUs to find their way out of
almost-cut-off regions (see Figures~\ref{fig:sru-population-simulation-with-a-10-percent-failure-rate-per-generation} and~\ref{fig:additional-view-of-the-simulation-with-a-10-percent-failure-rate-per-generation}).

Figure~\ref{fig:additional-view-of-the-simulation-with-a-10-percent-failure-rate-per-generation} shows an additional view of the simulation with a 10 percent failure rate per generation.

\begin{figure}[htbp]
  \centering
  \hypertarget{fig:050-picture-1}{}%
  \includegraphics[width=6.25in,height=0.72\textheight,keepaspectratio]{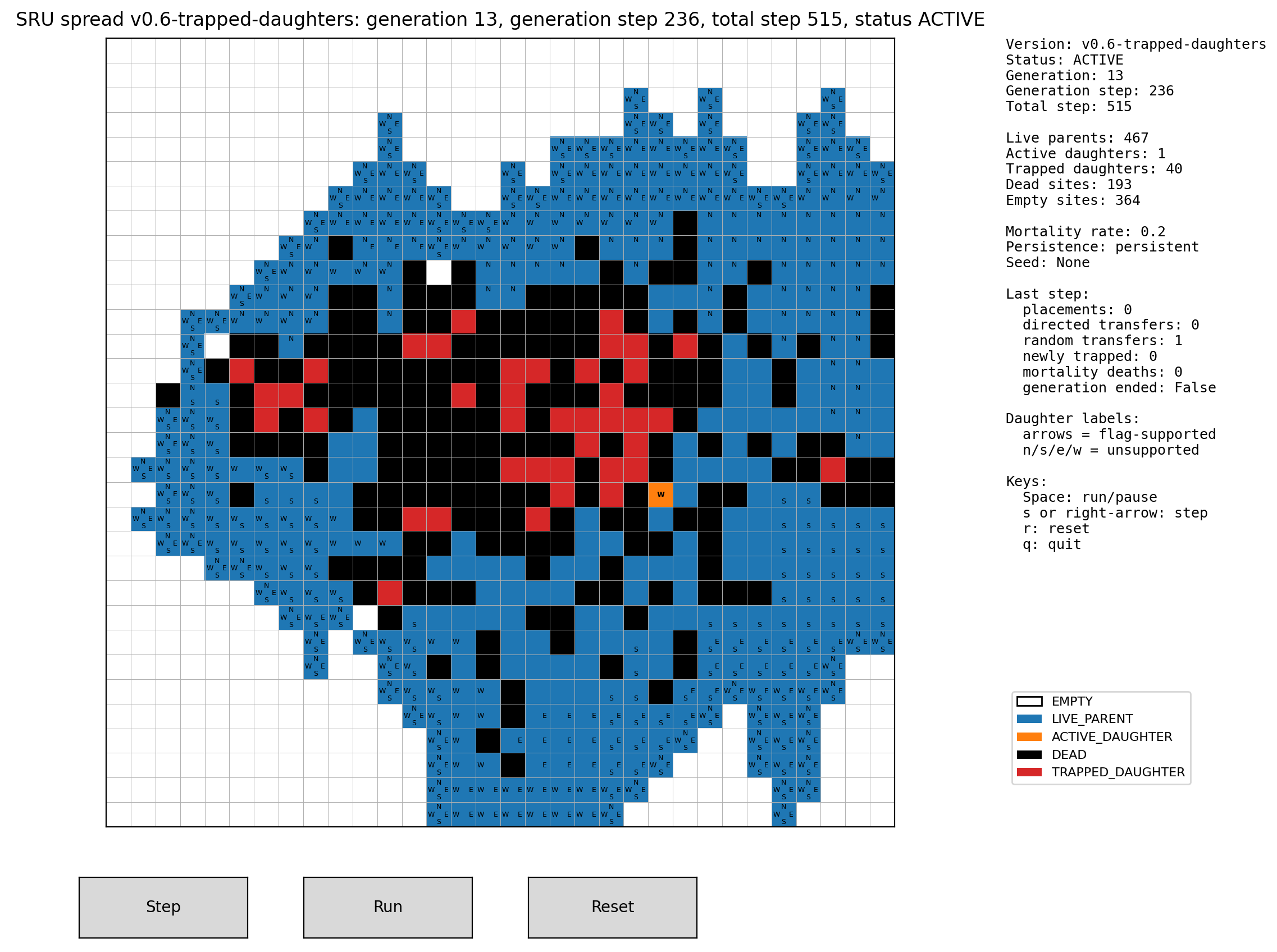}
  \caption{SRU population simulation with a 20 percent failure rate per generation.
    Site colors have the meanings given in
    Figure~\ref{fig:sru-population-simulation-with-a-10-percent-failure-rate-per-generation}.}
  \label{fig:sru-population-simulation-with-a-20-percent-failure-rate-per-generation}
\end{figure}

Even failure rates of 20\% (0.2) per generation could be tolerated with
small changes to the algorithm to abandon almost-trapped daughter SRUs
that would spend a very long time escaping from confinement or, in some
cases, never escape. Figure~\ref{fig:sru-population-simulation-with-a-20-percent-failure-rate-per-generation}
shows a result of running the simulator with a 20\% failure rate per generation.

\subsection{10\% fail-stopped SRUs on a die should be
tolerable}\label{fail-stopped-srus-on-a-die-should-be-tolerable}

Populating a die starting with a single SRU is a fundamental task in
manufacturing the baseline nanofactory. In each generation, the SRUs already
on the die (the parents) manufacture new SRUs (the daughters), thereby
doubling the population of SRUs. The daughter SRUs must then be attached
to the die, thereby becoming, in their turn, parents. To do this, each
daughter must be at an open site on the surface of the die and attached
to it or transported by a series of parents to such an open site and
attached to it. The percentage of fail-stopped SRUs populating the die
is an important factor in this analysis.

\begin{figure}[htbp]
  \centering
  \hypertarget{fig:051-output-of-the-simulation-showing-a-grid-with-srus-on-it}{}%
  \includegraphics[width=6.25in,height=0.72\textheight,keepaspectratio]{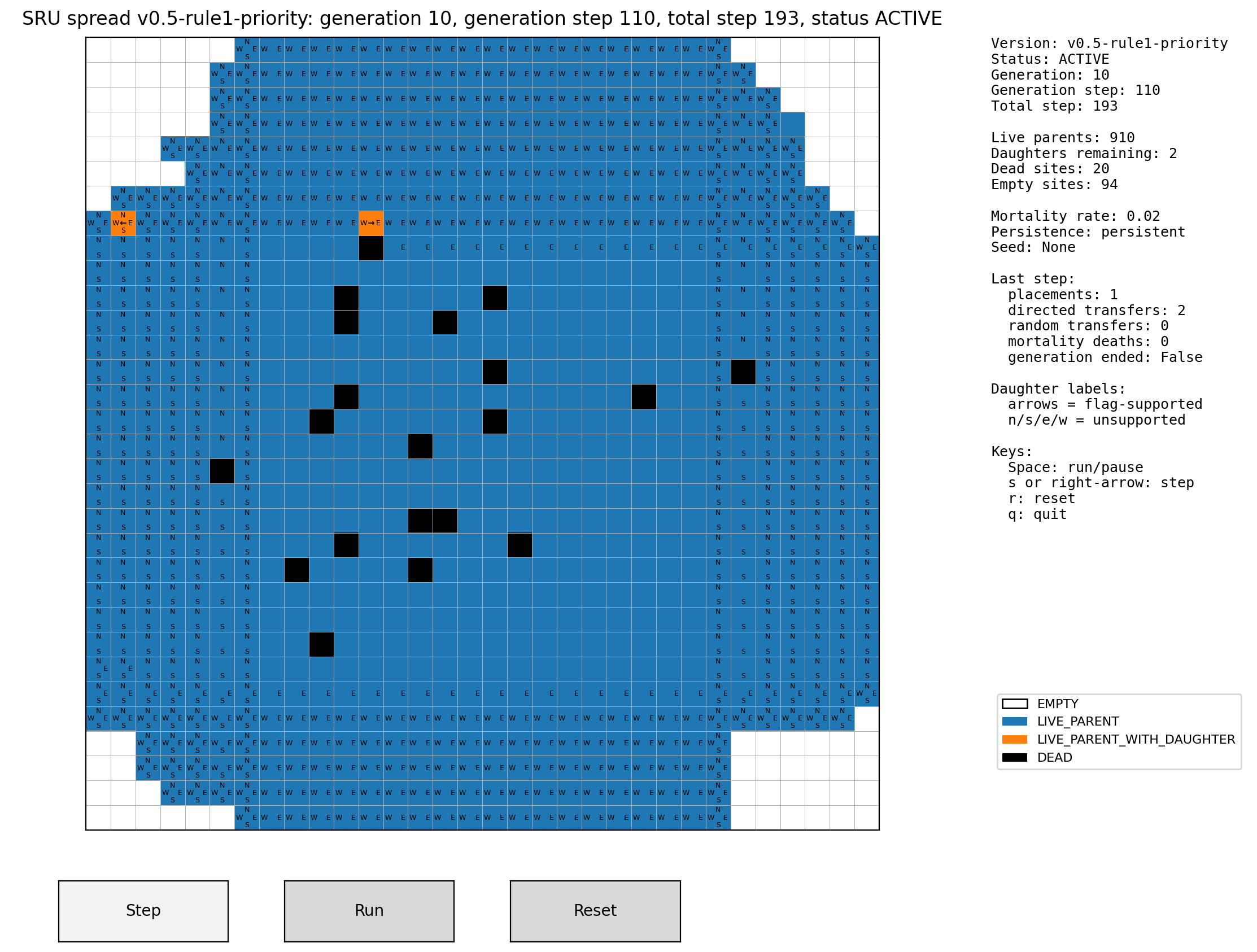}
  \caption{Simulated SRU population on a grid with failed sites.
    Screenshot repeated from Figure~\ref{fig:sru-population-simulation-with-a-2-percent-failure-rate-per-generation}.}
  \label{fig:simulated-sru-population-on-a-grid-with-failed-sites}
\end{figure}

The percentage of fail-stopped SRUs on a die is different than the
failure rate per SRU per replication cycle. A 1\% failure rate per SRU
per generation would lead, after 20 generations, to a much higher
percentage of failed SRUs on the die (Figure~\ref{fig:simulated-sru-population-on-a-grid-with-failed-sites}).

\begin{figure}[htbp]
  \centering
  \hypertarget{fig:052-a-grid-showing-a-central-parent-in-blue-and-reachable-sites-from-that-pa}{}%
  \includegraphics[width=6.25in,height=0.72\textheight,keepaspectratio]{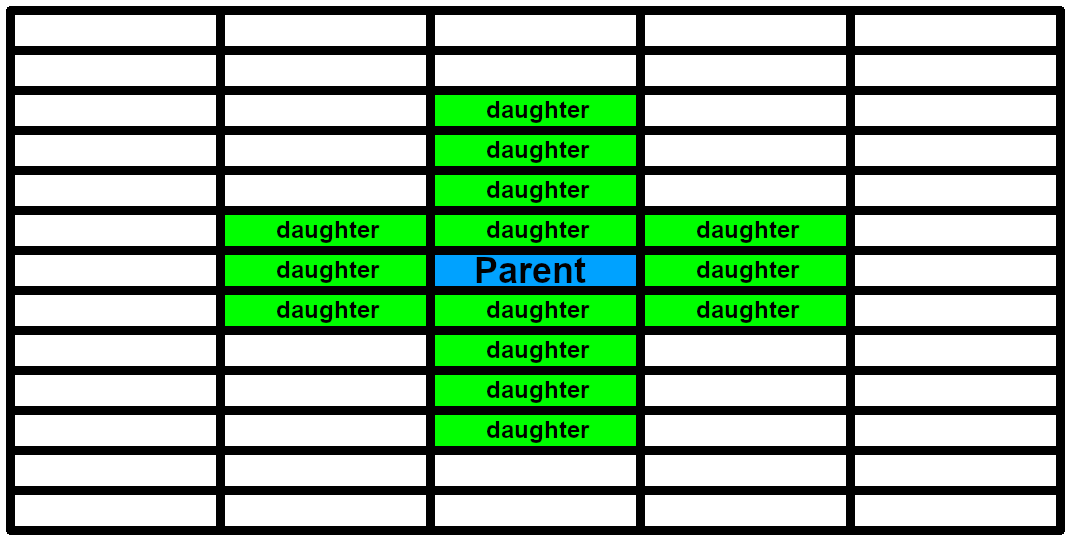}
  \caption{Sites reachable from a central parent SRU. Drawing repeated from
    Figure~\ref{fig:sites-reachable-by-the-external-assembly-arm-of-a-parent-sru}.}
  \label{fig:sites-reachable-from-a-central-parent-sru}
\end{figure}

We start by considering a single parent on an otherwise unpopulated grid
of sites and show a plausible map of the available sites to which it
might directly attach a daughter (Figure~\ref{fig:sites-reachable-from-a-central-parent-sru}).

The dimensions of this grid and the available sites are based on the
\hyperref[sru-layout]{SRU layout (Section~\ref*{sru-layout})}. By increasing the length of the
External Assembly Arm (EAA), the number of sites accessible to the
parent for placing a daughter can be increased. The number of accessible sites shown is a
reasonable minimum for a baseline SRU.

In Section~\ref{a-local-replication-and-routing-algorithm}, we analyzed the growth of SRUs on a die, assuming that each
SRU could populate only the four sites adjacent to it in four directions
on the surface: north, south, east and west. We concluded that growth
was robust even with high error rates per SRU (5\% per generation or
possibly more).

The baseline design target is for each SRU to place daughter SRUs onto the 14 neighboring sites shown; detailed kinematic validation remains necessary. This
substantially increases the ability of SRUs to grow reliably on a
surface, even with a substantial percentage of fail-stopped SRUs already
occupying that surface. By using a simulated annealing algorithm, in
which the probability of selecting a move towards the goal is high but
not unity, migrating daughter SRUs can avoid deterministic traps, that
is, configurations of fail-stopped SRUs that prevent a deterministic
algorithm from making progress because of an unwillingness to move away
from the goal for a few steps. Biased random algorithms might be
somewhat slower in cases where there are few fail-stopped SRUs, but will
be more robust in cases where many fail-stopped SRUs can block progress.
With the option of picking any of up to 14 direct next steps, and with a
probability of 10\% that any particular site is blocked, the probability
that all 14 sites are blocked drops to 0.1\(^{14}\) = one in
100 trillion. Even allowing for the fact that blockages on successive
sites along a path are somewhat correlated, it's clear that the
probability of blocking an algorithm that appropriately incorporates
some random movement will be very low.

Using an EAA with a longer reach would further improve the probability
of success.

Making the useful life of a nanofactory acceptable when failure rates
are so high requires that the nanofactory be able to replace
fail-stopped SRUs. If fail-stopped SRUs could be replaced, failure rates
of 10\% per SRU per replication cycle might be tolerable.

While this exercise suggests a remarkably high failure rate could be
tolerated, the baseline assumes a failure rate of 0.1\% per SRU per
generation. It is difficult to reduce the failure rate to below the radiation hit probability of \(\sim\)3.0 \(\times\) 10\(^{-6}\)
per SRU per replication cycle.
Appropriately designed SRUs should be able to reduce thermally caused
errors to below the radiation rate.

\subsection{Convergent assembly and error
mitigation}\label{convergent-assembly-and-error-mitigation}

In general, we need to keep errors under control during the
manufacturing process. We can do this using the concept of \hyperref[glossary:convergent-assembly]{convergent
assembly}, or hierarchy \cite{REF019}. Small parts make bigger parts make
yet bigger parts. When you assemble a bigger part from smaller parts,
test the bigger part thoroughly. If it fails the test, throw it out.
This way, the tested parts at every level of the hierarchy can have
negligible errors and yields of near perfect parts can be kept high at
all levels of the hierarchy.

Consider a single error during, for example, a mechanosynthetic
reaction. How might it be dealt with?

\begin{enumerate}
\def\labelenumi{\arabic{enumi}.}
\item
  We can deal with it by an error handling routine at the reaction level
  and correct the error. The mechanosynthetic reaction is corrected and
  is completed successfully. The reaction sequence for the block
  continues.

\item
  If a mechanosynthetic error is detected but cannot be corrected at the reaction level, recovery proceeds at the block level by aborting synthesis and disposing of the partially fabricated block.
  This would be a "soft" unrecoverable error, not a "hard" unrecoverable
  error. Synthesis of the block is aborted. The fabricator goes into
  idle mode until the broadcast fabrication sequence for that block ends, at which
  point ``block disposal'' is executed and the partially fabricated
  block is disposed of.
\item
  The error occurs during a mechanosynthetic reaction but is not
  detected. If the error is detected during a subsequent
  mechanosynthetic reaction that depends on the correct result of the
  failed operation, then we have the previous case where synthesis of
  the block can be aborted. If no subsequent mechanosynthetic step
  reveals the error (for example, if the error occurred as a final
  reaction on the surface of a block that would not be used in a
  subsequent reaction), we will not detect the error during the normal
  course of continued mechanosynthesis of the block.
\item
  Assume we don't detect the error, but the block is still damaged. If
  we are testing after each mechanosynthetic reaction to verify the
  reaction completed as expected, then somehow an error occurred even
  though we tested each and every reaction step to verify its
  correctness. This implies we are now dealing with a low probability
  event. ``Fail-stop'' of the entire SRU might be a reasonable strategy.
  We might, for example, inspect the finished block to make sure it is
  correct, and, upon detecting an error in the block, place the SRU in a
  ``fail-stop'' state, on the grounds that a very low probability error
  has occurred and the state of the SRU is unknown and attempts to
  recover might result not in recovery but in a further degraded state.
  That is, we treat this as a "hard" error.
\item
  Alternatively, we might inspect the block and if it fails to pass
  inspection, we could initiate the block disposal routine. However, as
  there is a good chance we are dealing with a form of damage not caused
  by a simple mechanosynthetic error, we should now start thinking about
  inspecting the fabricator itself for errors. Any of the molecular
  tools the fabricator wields might have been damaged, so as part of the
  block disposal routine we might also dispose of all molecular tools.
  We might also carry out a self-test routine to verify the fabricator
  can position all Stewart platforms correctly. As the simplest thing to
  do if we detect an error in the fabricator itself is to execute
  fail-stop, we need to weigh the cost of carrying out a thorough set of
  tests versus the (hopefully low) probability that an error actually
  occurred. That is, even if we might be able to throw out a part that
  is damaged following successful mechanosynthesis, we might find it
  simpler to treat this error as a "hard" error rather than a "soft"
  error. Which choice to make is likely to depend on idiosyncratic
  features of the error recovery method and its difficulty of
  implementation.
\item
  To the extent we can successfully detect hard failures and fail-stop
  the SRU, our problem then reduces to dealing with fail-stopped SRUs.
  The hope is that the probability of abnormally operating SRUs can be
  kept low by having enough tests that force entry into the fail-stopped
  state. If we wish to replace fail-stopped SRUs, then we need
  neighboring SRUs to have a method of detecting fail-stopped SRUs, of
  removing them, and of inserting a replacement SRU into the site
  vacated by the removed SRU. Replacing fail-stopped SRUs is not part of
  the baseline.
\item
  This suggests, as an opportunity, that the SRU manufacture a small and
  reliable "SRU mounting bracket" which attaches directly to the site,
  and to which the SRU then attaches. A fail-stopped SRU could then be
  removed from its mounting bracket by neighboring SRUs, leaving the
  mounting bracket intact for the replacement SRU.
\item
  If repeated attempts to replace an SRU at a given site fail, then
  there needs to be some method of simply marking the site (rather than
  the SRU at the site) as permanently failed and giving up. The
  permanently dead site would then just have to be worked around in any
  algorithm that dealt with SRUs on the surface as a group. For example,
  the algorithm that passes daughter SRUs to the edges of the block of
  parent SRUs that are already bonded to the die surface will have to
  flow daughter SRUs hand-over-hand around ``dead'' sites on the die
  surface, until the daughter SRUs reach the edge of the block and can
  be attached to the die.
\end{enumerate}

The expectation is that in early systems extensive error detection will
be used on mechanosynthetic reactions to ensure that any errors are
either immediately detected and corrected using relatively simple
correction methods or are instead detected and cause the SRU to
fail-stop. Anything that might be called sophisticated error recovery is
not part of the baseline. If this causes a significant number of SRUs to
fail-stop, then we tolerate it. Only in later systems might more
sophisticated error recovery be attempted should it prove necessary. As
has been discussed, system level function can continue in the face of
10\% or even more fail-stopped SRUs on a die.

Nanosystems \cite{REF005} mentions fail-stop on page 393. Fail-stop is a
well-known strategy for high reliability computation \cite{REF015}.

\subsection{Miscellaneous
observations:}\label{miscellaneous-observations}

An error in a fabricator in one SRU would not normally be able to cause
an error in a different SRU because SRUs are isolated from each other by
(a) the vacuum tight shell surrounding each SRU and (b) the distance
between SRUs. The only time an SRU would normally be able to damage
another SRU is during the construction and placement of the daughter.

Recoverable block-abort errors during mechanosynthesis cause disposal of (a) the workpiece
as well as disposal of (b) any molecular tools that might conceivably
have been damaged. This deals with the risk that such an error might
damage a molecular tool, which could then render the fabricator
permanently inoperable. The baseline proposal calls for molecular tools
to have a "handle" which can be grasped by a "tool holder" (also see the
discussion in the \hyperref[stewart-platform]{Stewart platform (Section~\ref*{stewart-platform})}
section). While the highly reactive "tool" end of a molecular tool might
suffer damage during an aborted reaction, the probability that the handle, which is
chemically inert, might suffer from a hard error should be no greater
than the probability that any other inert component of the SRU might
suffer a hard error.

The baseline proposal for an SRU does not include conveyer belts.
Conveyer belts will likely be faster but are more specialized in their
application, require greater design effort, and result in larger system
size and greater difficulty in isolating errors. Cascade errors are of
more concern as system size increases. Conveyer belts will likely be
used in later generations of nanofactories, but in earlier generations
generally, and in our baseline in particular, design simplicity and compact
size of the replicating component are of greater importance. Stewart
platforms or other programmable positional devices are slower but will
also be more compact and move design complexity out of hardware and into
more easily modified software.

Failure of a wire on the die will cause failure of all SRUs connected to
that wire. Failures of wires on dies are well studied. Semiconductor
technology is both well-known and mature. We will be using it well
within known boundaries. This source of failures can be well controlled.

An SRU has almost no logic in it. Logic operations are extremely
infrequent. On those occasions when a few logic operations are needed,
we can afford to use reliable, albeit slow, methods. This should result
in error rates in logic operations well within our desired operating
parameters. The control computer, which is a conventional computer
external to the SRUs and the die on which they reside, should have an
error rate that is well understood and can be as low as error rates in
well-designed high reliability computer systems can reasonably be.
Errors during transmission of the \(\sim\)100 MHz control signals
can likewise be kept to levels that are as low as a conventional mature
technology can reasonably achieve.

One of the benefits of the SRU approach is that it prevents cascading
errors from propagating beyond an SRU. Once an SRU has completed a
replication cycle, the daughter SRU is almost completely insulated from
errors in the parent and from other SRUs.

The SRU concept uses broadcast instructions. Therefore, errors in the
broadcast can propagate to all SRUs and disrupt system operation. This
risk is mitigated by the fact that the broadcast originates from and
takes place over existing well-known and well-studied technology, so
methods of controlling errors are well studied and mature. While the SRU
itself is new technology, the SRU is a eutactic environment and,
therefore, it should be possible to model the operations of the SRU both
to validate its proper operation and to find and correct many, if not
most, errors in its design early in the design process.~

The only mechanosynthetic reaction examined in detail in this error-recovery example, the
hydrogen abstraction reaction (see
\hyperref[simple-closed-loop-mechanosynthesis]{Simple Closed Loop
Mechanosynthesis (Section~\ref*{simple-closed-loop-mechanosynthesis})}), exhibits little propensity for hard errors. Recovery
from the soft errors to which it does seem prone does not seem to be
unduly difficult.

The hydrogen abstraction reaction, which appears to result in a modest
raw error rate and recoverable errors, seems more prone to errors
(abstraction of the wrong hydrogen) than radical-radical coupling
reactions, like that involving \(\bullet\)CH\(_{2}\) donation, which involves an existing
radical on the workpiece coupling to a \(\bullet\)CH\(_{2}\) radical positionally
controlled by GeRad. A GeRad-\(\bullet\)CH2 approaching a hydrogenated diamond
workpiece usually has a low probability of abstracting a hydrogen and a
high probability of reacting with a radical site even if its positional
accuracy is not perfect. An ethynyl radical will readily abstract the
wrong hydrogen if it is not positioned with sufficient accuracy. If we
can recover from errors caused by that highly reactive molecular tool,
we should be able to deal with errors caused by most other molecular
tools.

The fear that SRUs will fail at some very high frequency seems
excessive. Biology operates with error rates of 1 in 1,000 to 1 in
10,000. It does this by building a module (a protein) which it then
tests and throws out if it is faulty. We can do the same. Our module
size (atom count of a block) is dictated by the error rate. Given the
error rate, we select a block size that we can manufacture with some
high probability of success. Once we know the block size, we design the
whole system from blocks of that size. We can decompose large compound
diamond parts into such blocks (see
\hyperref[decomposing-large-structures-into-small-blocks]{Decomposing 
large structures into
small blocks (Section~\ref*{decomposing-large-structures-into-small-blocks})}).

We then manufacture the blocks, throwing out some small percentage of
the blocks when they prove to be faulty. The resulting perfect blocks
are then assembled. Assembly operations should be of higher reliability
than mechanosynthetic operations, because blocks are bigger than atoms
and the alignment requirements for assembly can be designed to be less
stringent than the alignment requirements for mechanosynthesis. Remember
that the alignment requirements for mechanosynthesis are dictated by
nature. The alignment requirements for assembly operations are designed
by us, and we can deliberately design assembly operations that favor
reliable assembly.

If, for some reason, we must use assembly operations that have low
reliability, we can add an additional level in the hierarchy of parts:
blocks, second level parts made from (perhaps) a dozen or so blocks, and
third level parts made from as many second level parts as we want.
Second level parts are then inspected and faulty second level parts are
thrown out. This simple hierarchical assembly approach lets us tolerate
a relatively high error rate in the assembly of blocks into second level
parts. This strategy might be used if we want to fuse blocks into second
level parts. The fusion (bonding) of blocks into second level parts
might be irreversible and might involve precise alignment requirements.
Errors during this process might occur at undesirably high rates,
forcing us to inspect and sometimes discard faulty second level parts.
See \hyperref[convergent-assembly-and-error-mitigation]{Convergent
assembly and error mitigation (Section~\ref*{convergent-assembly-and-error-mitigation})}.

If a fusion operation is irreversible, then the resulting fused part
should be small enough so that it can be discarded. If such errors occur
infrequently, a dedicated region (junk heap) can be devoted to holding
the discarded parts. If such errors occur more frequently, then the
discarded parts could be ejected from the SRU by means of a separate
\hyperref[glossary:glo-027]{airlock}.

We assume in the baseline proposal that assembly operations are either
reversible, or that if irreversible assembly operations are used, errors
occur at a low enough frequency that a dedicated region in the daughter
being manufactured can be used for the disposal of discarded parts.
Alternatively, if the error rate is very low indeed, the SRU can
fail-stop upon detection of such an error.

It would be possible, though not desirable, to include a separate
airlock for the ejection of discarded parts. This would be undesirable
because it would imply a high error rate necessitating a need to
discard a large volume of waste, because it would increase the
design complexity to include the disposal airlock and associated parts
handling in the design, and because it would result in a longer
replication time. It should, however, allow the system design to
tolerate a very high error rate. This high-error-tolerance is not in the
baseline but is available for risk mitigation.

\subsection{Simple Closed Loop
Mechanosynthesis}\label{simple-closed-loop-mechanosynthesis}

\subsubsection{Abstract}\label{abstract-1}

Open loop mechanosynthesis in the context of the broadcast architecture
involves "blind" positional control of molecular tools to carry out
sequences of mechanosynthetic reactions with a reliability sufficient to
ensure some predetermined probability that the entire sequence will
result in the successful fabrication of some desired block. Open loop
mechanosynthesis is driven by a fixed sequence of control instructions.
Low overhead \hyperref[glossary:glo-018]{closed loop mechanosynthesis} involves one or more binary
(true/false) tests mediated by Test Units (see
\hyperref[if-test-unit-turn-sru-off]{Test Unit conditional OFF operation (Section~\ref*{if-test-unit-turn-sru-off})}) but is
still driven by a fixed sequence of instructions and therefore remains
compatible with the broadcast architecture. This is accomplished by
effectively disabling the stream of instructions on one branch of the
binary test. Even though the fixed instruction sequence continues
whether the test is true or false, if the test is false the instruction
sequence is effectively disregarded. The goal remains the same: to carry
out a sequence of mechanosynthetic reactions with sufficient reliability
to achieve some predetermined probability that the overall sequence will
be successful.

\subsubsection{Hysteresis and backlash}\label{hysteresis-and-backlash}

An important point in the design of a low overhead closed loop system is
that the positional device (robotic arm) should be designed in such a
way that it does not exhibit \hyperref[glossary:glo-039]{hysteresis} or backlash. That is, when we
move to a particular position, the actual position of the device does
not depend on the history of operation of the device. As the signals throughout the control chain, up to the final rotations
that operate the screw drive, are binary, the issue of backlash is pushed into the
backlash in the screw drive mechanism controlling the extension and
contraction of the Stewart platform struts. As these mechanisms are
atomically precise, it is reasonable to require that when the screw
mechanism is nominally held in one position by the binary signal
controlling it, either (a) the barriers between any two minima on the
\hyperref[glossary:glo-034]{potential energy surface} of the screw are not significantly bigger than
ambient thermal noise (no backlash) or (b) minima separated by
significant barriers to rotation result in extension and retraction
errors of the strut that are smaller than the 20 pm objective (backlash
is small compared to the requirement).

The control chain starts with binary voltages on contact pillars, which
then drive binary differential electrostatic comb drives, which then
drive a binary demux, which then drives binary Bowden cables, which then
drive a binary rotational stepper mechanism, which then drives an
analogue screw mechanism. There will be no backlash in the binary chain.
If we imagine the rotational stepper mechanism at the very end of this
binary control chain stepping a toothed wheel, then a rotational error
that is small compared with the angular separation of two adjacent teeth
might be possible. Provided this angular error results in a positional
error of a size smaller than our desired positional accuracy, then we
can still achieve our desired positional accuracy.

The risk of accumulated positional error from hysteresis and backlash
could be mitigated by evaluating a specific
atomically precise design using molecular mechanics. This statement is a
specific instance of the more general claim that the atomically precise
design for an SRU could have its risks mitigated by the use of
computational chemistry methods.

We illustrate low overhead closed loop broadcast mechanosynthesis by
considering a simple hydrogen abstraction reaction, and how to achieve
higher reliability even if there is a risk that the HAbst molecular tool
abstracts the wrong hydrogen atom from the workpiece, therefore
requiring a "patch and correct" sequence to achieve a desired target
reliability.

\subsubsection{An Example: Abstracting a
Hydrogen}\label{an-example-abstracting-a-hydrogen}

We apply the SIMD concept to mechanosynthesis, and specifically to a
hydrogen abstraction reaction. See
\hyperref[turn-sru-on]{Turn SRU ON (Section~\ref*{turn-sru-on})} for a
summary of the SIMD concept as we apply it to the SRU. We assume we are
applying HAbst to abstract hydrogen \(H_A\), and that there is some risk that
we might abstract the wrong hydrogen, \(H_B\). We assume there is a 0.001
chance of abstracting \(H_B\), and a 0.999 chance of abstracting \(H_A\). We want
to increase the probability of abstracting \(H_A\) and decrease the
probability of abstracting \(H_B\). The labels \(H_A\), \(H_B\), and \(H_C\) denote individual hydrogen atoms, not hydrogen molecules. We also assume, for purposes of this
example, that the probability that one and only one of these two events has
occurred is high enough that we can neglect other conceivable error
states. That is, we have not abstracted some third hydrogen atom \(H_C\) nor
have we caused any other erroneous configuration of atoms on the build
surface.

The first instruction sequence is to apply HAbst to abstract \(H_A\). With
0.999 probability, we will have abstracted \(H_A\), and with only 0.001
probability we will have abstracted \(H_B\).

Then, we bring GeRad to the carbon atom that carries \(H_B\) (or to its radical site if \(H_B\) was erroneously abstracted). Either that site is occupied by \(H_B\), in which case the GeRad
will not bond to the carbon atom (because it is not a radical, the
carbon atom still being bonded to \(H_B\)) or \(H_B\) was erroneously abstracted
and the GeRad bonds to the carbon atom.

We are now able to perform a test by pulling back on the GeRad. Let us
assume that 1 nN of force applied to the GeRad will allow it to withdraw
from \(H_B\) if \(H_B\) was not abstracted, and the same 1 nN will not be
sufficient to withdraw it from the carbon atom if \(H_B\) was abstracted and
the GeRad was bonded to the carbon atom. We now have a simple binary
test that can be used to determine which of two states we are in, and
which of two courses of action we must follow. Either we abstracted \(H_B\)
(the wrong hydrogen atom) or we did not.

If we did not abstract \(H_B\), then we disable the next steps. There are
various ways, which we will consider later, of disabling the fabricator
so that it does not carry out these steps. Here, we simply note that if we did
not abstract \(H_B\), processing is disabled for the next few steps.

If we DID abstract \(H_B\), then we must remediate the incorrect abstraction.
We do this by the following sequence:

We first remove the bonded testing GeRad using a withdrawal force stronger than the 1 nN test force. We then use GeRad-H to donate a hydrogen to the carbon atom, thereby
replacing the abstracted \(H_B\). We then repeat the application of HAbst to
abstract \(H_A\).

We then re-enable the fabricator regardless of what the test result was
so that it can continue processing.

By this sequence of steps, we have enhanced the reliability of the
hydrogen abstraction reaction from 0.999 to 0.999999. That is, we have
one chance in 1,000 of failing the first time. If we succeed the first
time then all is well, and we continue successfully. If we fail on the
first attempt we try a second time. If we succeed on the second attempt
then all is well, and we continue successfully. Only if we fail on the
first attempt and fail on the second attempt do we fail overall, and
this occurs only one time in one million.

If we want a higher reliability than one error in a million attempts, we
can add an additional test. That is, in the abstract we would want to
use a looping construct that continues testing and repairing until we
are successful. However, because all fabricators must operate in
lockstep when instructions are being broadcast, we have to "unroll" the
loop some finite number of times and broadcast the instructions in the
loop this fixed and finite number of times. If each attempt has a
failure rate of 1 in 1,000, and we want a failure rate of 1 in
1,000,000,000, then we must unroll the loop into three sequential copies
and broadcast the instructions for the body of the loop three times,
testing after the first two copies of the instructions to see if we have
achieved the desired result. Unrolling the loop three times makes
execution of this operation three times longer for all fabricators but
makes the result exponentially more reliable. Because test-and-repeat
improves the reliability of the operation exponentially, the number of
repetitions will be a logarithmic function of the desired reliability.
This implies that in a typical case a small integer number of
repetitions will be sufficient to achieve the desired reliability.

This method does not guarantee that we will not fail, but it does allow
us to decrease the risk of failure and increase the probability of
success while remaining within the broadcast paradigm.

We have neglected the risk that the GeRad-H tool will fail, or that the
testing process itself will fail, but hopefully these failure modes have
a low probability. Donating a hydrogen should not have a high
probability of failure, and bonding of GeRad to a carbon radical should
also have a low probability of failure. In any event, before confident statements can be made about these probabilities, more
detailed analysis will be required.

\subsubsection{Disabling the Fabricator}\label{disabling-the-fabricator}

To carry out this method, a one-bit memory enables or disables the demux's D drive response and hence the fabricator's motion. When the memory is OFF, Stepper D does not respond to drive instructions; Stepper S continues to execute selection instructions. The memory is set or cleared using the \hyperref[if-test-unit-turn-sru-off]{Test Unit mechanism (Section~\ref*{if-test-unit-turn-sru-off})} to determine whether \(H_B\) has been abstracted.

See \hyperref[broadcast-architecture]{Broadcast Architecture (Section~\ref*{broadcast-architecture})} for a
discussion of how this might be done.

\subsubsection{Summary}\label{summary-2}

The broadcast architecture can simplify the system level design of a
nanofactory. The low overhead closed loop method allows us to use the
broadcast architecture even when we need to test and remediate some
mechanosynthetic reactions to achieve acceptable reliability. Further
analysis of specific reaction sequences will be needed to fully
understand the range of blocks that can be fabricated using this
approach.

\subsection{Build rate and replication time for an
SRU}\label{build-rate-and-replication-time-for-an-sru}

\protect\phantomsection\label{_Build_rate_and_1}{}The following estimate of total atoms processed per second is adapted from ``A Nanofactory Roadmap'' \cite{REF011}, section 3.4.1.4, Manipulator Speed and NFW Productivity, page 288. Here NFW means
Nanoscale Fabrication Workstation.

\begin{quote}
We make the following assumptions:
\end{quote}

\begin{enumerate}
\def\labelenumi{\arabic{enumi})}
\item
  Each atom placed requires the sequential application of four tools
\item
  Each tool moves 15 nm from the tool rack and 15 nm back
\item
  Each strut extends or contracts in 20 pm steps
\item
  Each step takes one clock cycle
\item
  Worst case, all six struts each have to take one step to move the
  platform 20 pm
\item
  The clock is 100 MHz
\end{enumerate}

15 nm is 15,000 pm. 15,000 pm / 20 pm is 750 steps per strut. To move
the platform 20 pm in the worst case requires that all six struts have to extend or contract by 20 pm. This means we have to multiply our
750-step budget by six to determine the total number of steps (clock
cycles) required to move the platform 15 nm. That is 6 \(\times\) 750 = 4,500
steps. But we also have to select the struts as well as drive them. This
implies using clock cycles to drive S1 and S2, as well as using clock
cycles to drive D1 and D2. However, over long distances we can select a
single strut and then drive the selected strut many times before
selecting the next strut. Therefore, assume we need 10\% of the steps
used for driving D1 and D2 to drive S1 and S2. This yields 4,500 + 450 =
4,950 steps per 15 nm movement of the platform, with each step taking
one clock cycle.

However, we do not take just one 15 nm trip; we have to move repeatedly
from the workpiece to the tool rack and back again four times, for a
total of eight trips of this length. This takes 8 \(\times\) 4,950 = 39,600
steps.

The eight-trip budget above is conservative; actual tool-refresh trips
may be fewer. As an aside, we note that we only need one tool to move back and forth
between the workpiece and the tool rack, as only one tool is modified by
a reaction and would need to be refreshed. If you want to abstract a
hydrogen, only one tool needs to be refreshed. If you abstract one
hydrogen, donate a CH\(_{2}\), and then donate a hydrogen, that requires the
application of three tools, and only three tools need to make the trip
from the tool rack to the build site and back.

Additional steps will be used to move the internal assembly arm and the
external assembly arm, but there are hundreds of steps used by the SRU
fabricator to position a molecular tool for each step used to position a
block made of hundreds of atoms. Positioning a molecular tool and
positioning an entire block both take a similar number of clock cycles.
Block assembly accounts for about 0.1\% of the total steps in the conservative positioning estimate below. The
total clock cycle budget is little changed by block assembly operations.

If blocks are 1,000 atoms, then there will be 10\(^{5}\)
blocks in a 100M atom SRU.

Even if we position each block with 20 pm accuracy and take 10,000 steps
(200 nm) in X, Y and Z, and a like number of steps for roll, pitch, and
yaw, and pad the resulting estimate to 10\(^{5}\) steps, it
should take no more than 10\(^{5}\) \(\times\) 10\(^{5}\) =
10\(^{10}\) clocks to position all 10\(^{5}\)
blocks. At 100 MHz this is just 100 seconds or 0.1\% of a
10\(^{5}\) second replication cycle.

We will have to metabolize feedstock to recharge our tools. A 15 nm trip to the binding site followed by a 15 nm return trip will be required
for each feedstock molecule we metabolize (assuming the binding site is
15 nm from the tool rack), as once the molecule to be metabolized has
been fetched it can be placed close to the tool rack. Further movements
back and forth between the molecule being metabolized and the tool rack
will be short. This means \(\sim\)10,000 steps to fetch the
feedstock molecule and bring it close to the tool rack. If metabolizing feedstock to recharge a tool requires a similar number of tool applications per atom of
feedstock processed, and if the distance between the tool rack and the
feedstock molecule is as large as 3 nm, we will need 20\% of the steps
taken by the mechanosynthetic process, or 39,600/5 = 7,920 steps. This
plus our 10,000 steps to fetch the feedstock molecule gives us a total
number of steps to process each atom added to the workpiece of 40,000 +
10,000 + 7,920 \textless60,000 steps.

This metabolizes the feedstock, allows for mechanosynthesis of blocks,
and covers the small number of steps needed for block assembly by the
internal assembly arm and the even smaller number of steps needed to
position daughter SRUs by the external assembly arm.

We assume we need \(\sim\)10\(^{5}\) steps per atom,
leaving us with an extra 40,000 steps to cover any remaining
miscellaneous tasks the SRU might need to carry out.

The budget needed for error testing and error recovery at the
per-reaction level is not clear at the present time. We assume that we
will bias SRU mechanosynthetic steps towards those that are reliable and
which need little if any error testing. For planning purposes and for
purposes of the 2026 baseline we assume that a total of
10\(^{5}\) steps per atom will be sufficient. See
\hyperref[faster-methods-of-populating-dies]{Faster methods of
populating dies (Section~\ref*{faster-methods-of-populating-dies})} and \hyperref[error-rates-in-mechanosynthesis]{Error
rates in mechanosynthesis (Section~\ref*{error-rates-in-mechanosynthesis})}.

If it takes 10\(^{5}\) steps to add an atom to a block, and
the clock rate is 100 MHz, then our average SRU fabricator build rate,
and hence the average SRU build rate, will be 1,000 atoms per second.

Rather than assuming that all blocks will be completed without error, we
assume that each block must pass multiple tests after its completion.
Failure of any test, either during or after completion, results in
rejection of the failed block.

A test immediately following each mechanosynthetic step, followed by
rejecting the block if the test failed, would add little overhead.
Picking up the test unit, setting the test unit to TRUE or FALSE based
on some condition, and then moving the test unit to the test station
would require about the same amount of time as any other tool
application. That is, instead of applying four tools we would apply five
tools, the fifth tool being the test unit. This would increase the
number of clock cycles required by only one quarter. We can, therefore,
frequently test for failure conditions that are infrequent, but which
would cause block failure if they occurred. If a failure occurred, we
would set the ``Block Abort'' flag and turn the SRU OFF until completion
of the current block fabrication cycle. Following the completion of each
block we test the ``Block Abort'' flag. If TRUE, we would execute the
block disposal sequence.

We can reduce the number of steps required by dedicating one of the four
SRU fabricator Stewart platforms to holding a mobile tool rack. In
concept, this is rather like a painter's palette. Painters can hold
their palette in one hand while painting with the other hand, allowing
them to recharge their brush with fresh paint by moving their brush a
short distance from their picture to their palette quickly and easily,
rather than painfully moving back and forth between their painting and a
palette on a table ten feet away. If one Stewart platform is holding the
tool rack, this implies there would only be three Stewart platforms
available for mechanosynthesis. However, if any particular reaction
required all four Stewart platforms, the one holding the tool rack could
put it down and join the mechanosynthetic process.

Holding a tool rack close to the workpiece could substantially reduce
the steps spent transporting tools between the rack and the workpiece.

In summary: we reserve 100,000 clock cycles for the placement of each
atom. Of those 100,000, 40,000 are reserved for the actual
mechanosynthetic steps required to fabricate the block, 20,000 are
reserved for metabolism of feedstock molecules, and the final 40,000
include the \textless1\% of the steps needed for block assembly and
placement of daughter SRUs. Most of the final 40,000 steps are a reserve
that can be deployed for unreliable reactions. The greatest uncertainty
in this estimate comes from the number of steps that will actually be
needed for checking and error correcting individual mechanosynthetic
steps. If individual steps are reliable, the reserve will go mostly
unused. If individual steps are frequently unreliable this reserve might
be exceeded, increasing the estimated replication time.

A build rate of 1,000 atoms/second per SRU corresponds to a
manufacturing rate of 60 \(\times\) 60 \(\times\) 1,000 = 3,600,000 atoms per hour, or 100
M atoms in 10\(^{5}\) seconds.

Our 10\(^{5}\) second (\(\sim\)28 hour) replication
time seems reasonable for a 100M atom SRU.

Assuming all atoms in the product being built are carbon atoms, and as
the mass of a carbon atom is \(\mathord{\sim}2 \times 10^{-26}\)
kg, the mass of a 100,000,000 atom SRU will be \(\mathord{\sim}2 \times 10^{-18}\) kg.

Assuming 4 contact pillars to transmit data gives \(4 \times 10^{8}\) bits/second \(\times\) 10\(^{5}\) seconds = \(4 \times 10^{13}\) bits = \(5 \times 10^{12}\) bytes = 5 TB.

Commercial 16 TB hard drives have specified maximum sustained transfer rates exceeding \(2\times10^9\) bits/s; for example, the Seagate Exos X16 specifies 261 MB/s at the outer diameter \cite{SeagateExosX16}.

This is feasible even without data compression.

\subsection{Power for a daughter}\label{power-for-a-daughter}

After a parent SRU produces a daughter SRU, at some point the daughter
will need to receive power. For the baseline we adopt the following
approach.

We assume the parent SRU receives power and control electronically from
the die on which it is mounted, and that the daughter SRU will
eventually receive power and control electronically from the die to
which it will likewise be mounted.~

The daughter is manufactured with an attached electrical umbilical
(6-conductor cable). The umbilical cable is spoolable and can pay out
from the daughter, like the fiber optic tether from a drone. The
daughter will be attached to the die by some adjacent already-connected
SRU. The adjacent SRU attaches the daughter's umbilical to itself. The
cable has sufficient length to allow the adjacent SRU to position the
daughter on the die surface, whereupon the (now powered) daughter can
deploy its feet to attach to the contact pillars on the die surface (or
carry out any other pre-attachment procedure that might be needed).

The astute reader might notice that the adjacent SRU is already holding
the daughter with its external assembly arm at the time that it must
attach the daughter's umbilical to itself. One method of solving this
puzzle is to have the relevant plug affixed to an appropriate surface of
the daughter SRU so that the adjacent SRU can position both the daughter
SRU and the plug simultaneously. This allows the adjacent SRU to plug in
the daughter's cable by appropriately positioning the entire daughter.

\subsubsection{Umbilicals}\label{umbilicals}

Power for the daughter SRU, if needed prior to its attachment to the
contact pillars on the die surface, is provided by a six-conductor
electrical umbilical from an adjacent SRU that is already electrically
connected to the die. This approach takes advantage of the systems
already present in the SRU to utilize electric power and instructions
from six electrical signal lines.

While a daughter is receiving power through an adjacent SRU, the
adjacent SRU may temporarily be required to supply both its own power
and the daughter's power. If both operated simultaneously at the
baseline power of 1 nW per SRU, the local load would be approximately 2
nW, or 10.5 nA at 0.19 V. The local contacts and power-distribution
branch could be designed to carry twice the nominal SRU current for a
short time. Alternatively, the baseline operating sequence might avoid
this doubled load by not actuating the supplying SRU and the daughter
simultaneously.

The simplest electrical umbilical would be six (4,4) nanotubes,
insulated from each other and possibly contained in an insulating sheath
around all six. Because it is insulated, such a cable need not rely on
the insulating properties of the feedstock solution. It carries electrical
signals from a previously attached SRU that is already connected to the
die and adjacent to the daughter SRU being attached.

Such a six-conductor cable would carry Ground, V+, S1, S2, D1, and
D2---the minimum electrical interface assumed by the baseline design.

\begin{figure}[htbp]
  \centering
  \hypertarget{fig:053-picture-1}{}%
  \includegraphics[width=4.9479in,height=0.72\textheight,keepaspectratio]{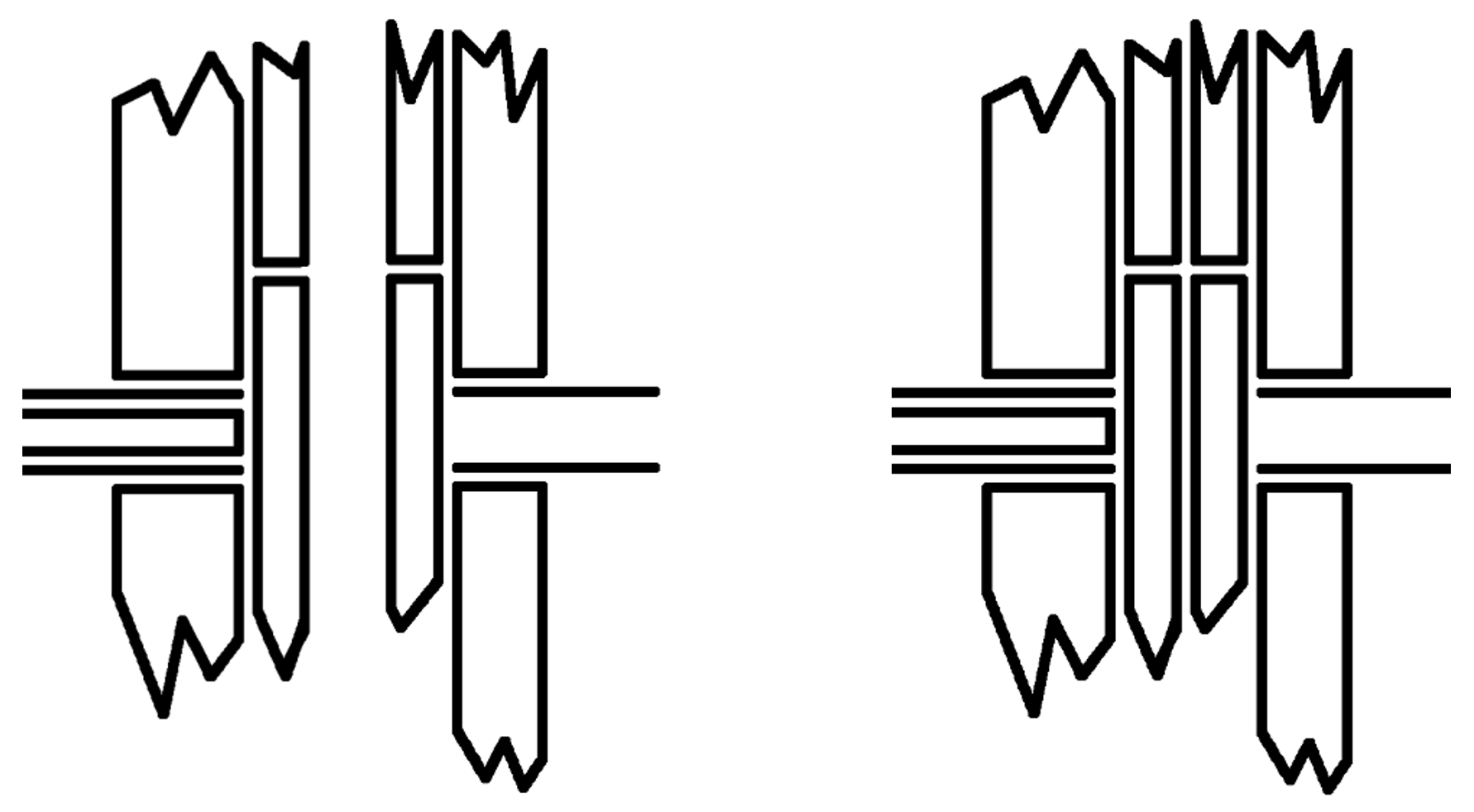}
  \caption{Umbilical connector approach and mating.}
  \label{fig:umbilical-connector-approach-and-mating}
\end{figure}

\begin{figure}[htbp]
  \centering
  \hypertarget{fig:054-picture-1}{}%
  \includegraphics[width=5.0052in,height=0.72\textheight,keepaspectratio]{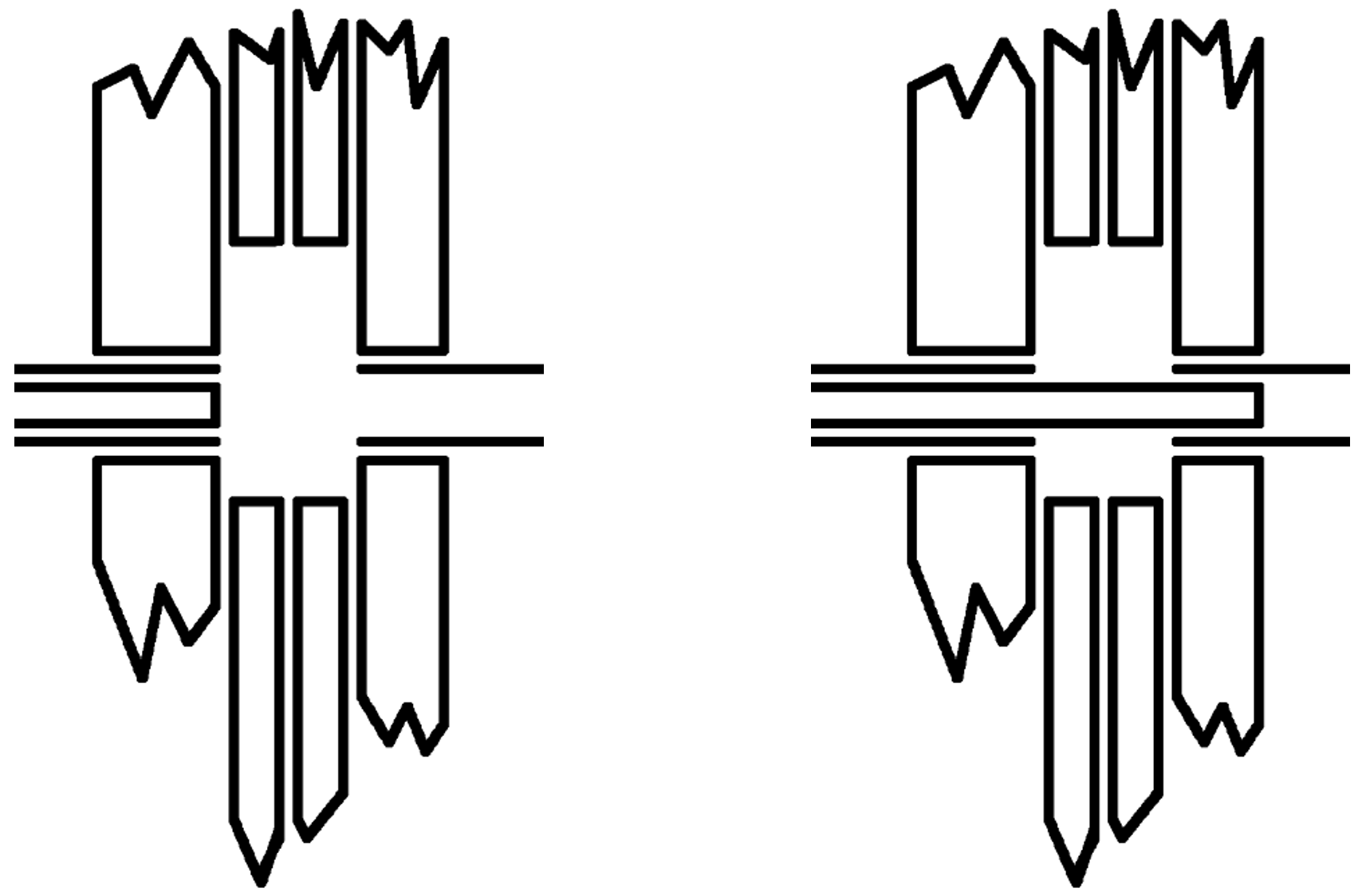}
  \caption{Opening the sliding seals and joining the umbilical nanotubes.}
  \label{fig:opening-the-sliding-seals-and-joining-the-umbilical-nanotubes}
\end{figure}

While nanotube plugs exposed to the surrounding feedstock seem likely to
work, we could use plugs designed to keep the nanotubes in vacuum during
their entire cycle of operation by using appropriate sliding seals, as
depicted in Figures~\ref{fig:umbilical-connector-approach-and-mating} and~\ref{fig:opening-the-sliding-seals-and-joining-the-umbilical-nanotubes}.

Initially, the left and right connectors are separated (Figure~\ref{fig:umbilical-connector-approach-and-mating}, left panel).

Then, the left and right connector faces are brought together, and the
two atomically precise surfaces are sealed together (Figure~\ref{fig:umbilical-connector-approach-and-mating}, right panel).

We open the sliding seals that separate the internal (vacuum sealed)
nanotubes (Figure~\ref{fig:opening-the-sliding-seals-and-joining-the-umbilical-nanotubes}, left panel).

We then slide one nanotube into the other inside the vacuum sealed
space (Figure~\ref{fig:opening-the-sliding-seals-and-joining-the-umbilical-nanotubes}, right panel).

This approach can also be used to connect mechanical umbilicals if we
wish to avoid contact with the feedstock and whatever impurities it
might contain. This assumes that a vacuum seal is required and that
sliding seals can be vacuum tight. The baseline assumption that sliding
seals can be vacuum tight seems reasonable but carries some risk.
De-risking by various theoretical methods would be helpful. Mitigation strategies, should this risk be realized, are reviewed in
\hyperref[sliding-seal-extrusion-risk-mitigation]{Sliding Seal Extrusion Risk Mitigation (Section~\ref*{sliding-seal-extrusion-risk-mitigation})}. A risk mitigation strategy might be to
use mechanical power transfer through wobble sticks. This would
eliminate the need for sliding seals in this case.

\clearpage
\section{Fabricator issues}\label{fabricator-issues}

This section should be read after the
\hyperref[fabricator]{Fabricator (Section~\ref*{fabricator})} discussion under
\hyperref[the-simple-replicating-unit-or-sru]{The Simple Replicating
Unit or SRU (Section~\ref*{the-simple-replicating-unit-or-sru})}. This section covers specific issues surrounding the design
and use of the fabricator in greater detail.

\subsection{Molecular composition of the
feedstock}\label{molecular-composition-of-the-feedstock}

If we are to fabricate products with H, B, C, N, O, Si, Ge, and Pt, we
need feedstock molecules that include all eight elements. The mixture
should be liquid at 210 K. We add the requirement that each pure
feedstock component be liquid at 210 K, as this is easier to validate.
All feedstock molecules should have an acceptable shelf life when mixed.
The feedstock molecules must be mutually soluble. In addition,
verification that the feedstock molecules and the waste molecules are
all mutually soluble and stable is needed.

\subsubsection{Elemental and functional
design}\label{elemental-and-functional-design}

\begin{itemize}
\item
  \textbf{C, H} \(\rightarrow\) pentanenitrile, TEOS
\item
  \textbf{Ge} \(\rightarrow\) tetraethylgermane
\item
  \textbf{N} \(\rightarrow\) pentanenitrile
\item
  \textbf{Si, O} \(\rightarrow\) tetraethyl orthosilicate (TEOS)
\item
  \textbf{B, O} \(\rightarrow\) triethyl borate
\item
  \textbf{Pt} \(\rightarrow\) (ethylcyclopentadienyl)trimethylplatinum(IV) (EtCpPtMe\(_{3}\))
\end{itemize}

\begin{figure}[htbp]
  \centering
  \hypertarget{fig:055-picture-1}{}%
  \includegraphics[width=5.5in,height=0.72\textheight,keepaspectratio]{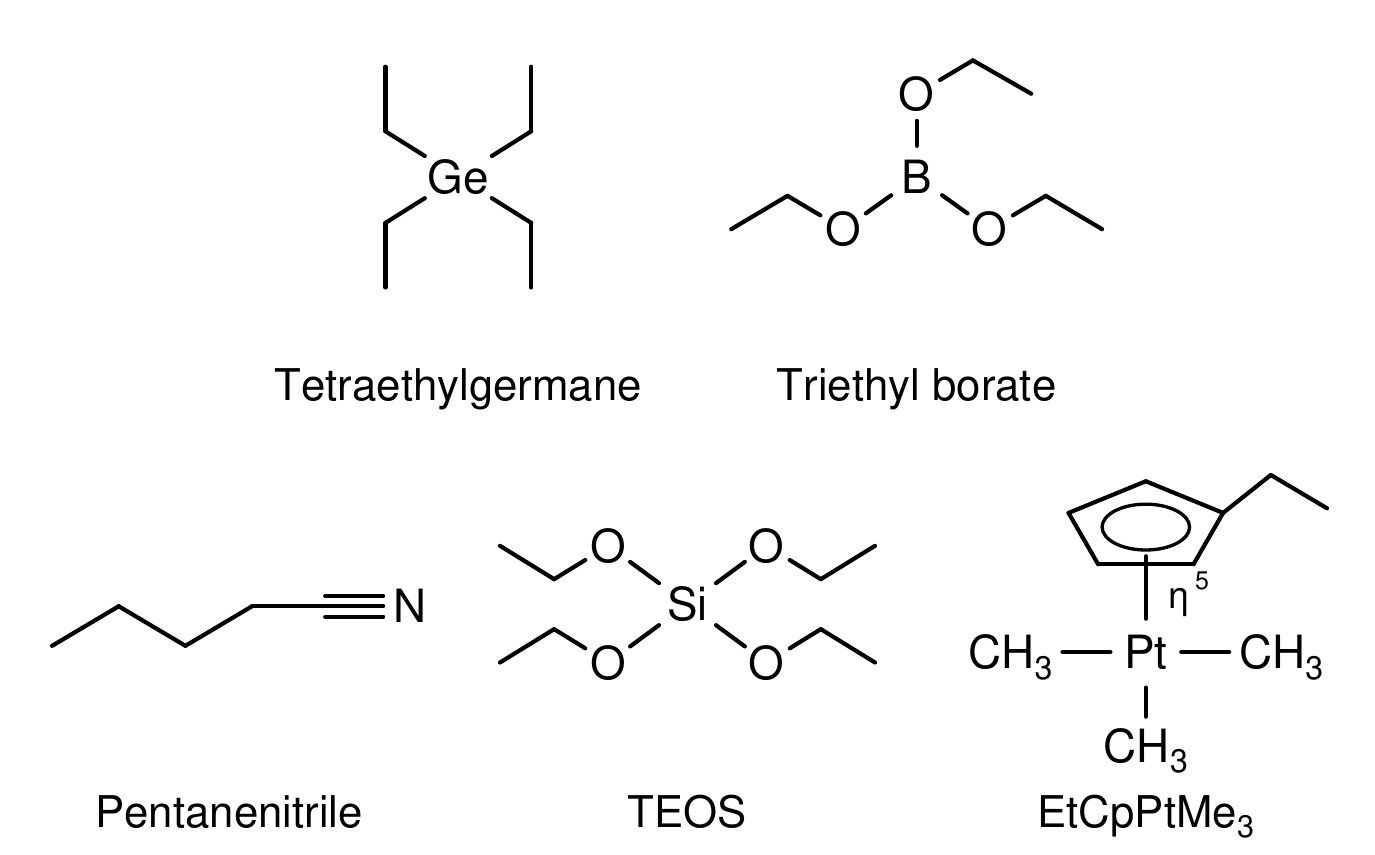}
  \caption{Molecular structures of candidate feedstock compounds.}
  \label{fig:molecular-structures-of-candidate-feedstock-compounds}
\end{figure}

From a chemistry standpoint, these candidate feedstock compounds
(Figure~\ref{fig:molecular-structures-of-candidate-feedstock-compounds})
form a heterogeneous set:

\begin{itemize}
\item
  nonpolar vs. polar aprotic
\item
  neutral organics vs. alkoxides
\item
  light vs. heavier main-group elements
\end{itemize}

The expectation is that they coexist as largely independent species in a
shared liquid environment.

\subsubsection{\texorpdfstring{Challenges \emph{in} stabilizing the
system}{Challenges in stabilizing the system}}\label{challenges-in-stabilizing-the-system}

Stability here has three distinct dimensions that must all be satisfied
simultaneously.

\paragraph{Chemical stability}\label{chemical-stability}

The most important reactivity channel in this system is hydrolysis:

\begin{itemize}
\item
  TEOS reacts with water to form silica (SiO\(_{2}\)-like networks) and ethanol
\item
  Triethyl borate hydrolyzes to boric acid and ethanol
\end{itemize}

These reactions are:

\begin{itemize}
\item
  thermodynamically favorable
\item
  triggered by trace water, not bulk conditions
\end{itemize}

The dominant requirement for chemical stability is therefore rigorous exclusion of
water (and other protic contaminants).

Temperature then modulates the rate:

\begin{itemize}
\item
  lower temperature \(\rightarrow\) slower kinetics
\item
  higher temperature \(\rightarrow\) faster kinetics
\end{itemize}

\paragraph{Phase stability}\label{phase-stability}

The mixture spans a wide polarity range:

\begin{itemize}
\item
  Pentanenitrile \(\rightarrow\) polar aprotic, non-basic
\item
  TEOS / triethyl borate \(\rightarrow\) polar, reactive alkoxides
\item
  Tetraethylgermane \(\rightarrow\) weakly polar organometallic
\end{itemize}

This creates a classical risk: mutual solubility is not guaranteed
across all conditions.

At low temperature this becomes more pronounced because:

\begin{itemize}
\item
  the stabilizing entropic contribution \(T\Delta S_{\mathrm{mix}}\) decreases
  with temperature (for ideal mixing)
\item
  phase separation becomes more favorable
\item
  crystallization thresholds are approached
\end{itemize}

Each component also has its own melting point; Table~\ref{tab:feedstock-phase-points} summarizes melting and boiling points of candidate feedstock compounds.

\hypertarget{tab:009-compoundmelting-point-boiling-pointteos-tetraethyl-orthosilicate-191-0-k}{}
\begin{longtable}[]{@{}
  >{\raggedright\arraybackslash}p{(\linewidth - 4\tabcolsep - 2\arrayrulewidth) * \real{0.3096}}|
  >{\raggedleft\arraybackslash}p{(\linewidth - 4\tabcolsep - 2\arrayrulewidth) * \real{0.2560}}|
  >{\raggedleft\arraybackslash}p{(\linewidth - 4\tabcolsep - 2\arrayrulewidth) * \real{0.1983}}@{}}
\caption{Melting and boiling points of candidate feedstock compounds.}
\label{tab:feedstock-phase-points}\\\hline
\begin{minipage}[b]{\linewidth}\centering
\textbf{Compound}
\end{minipage} & \begin{minipage}[b]{\linewidth}\raggedleft
\textbf{Melting point}
\end{minipage} & \begin{minipage}[b]{\linewidth}\raggedleft
\textbf{Boiling Point}
\end{minipage} \\\hline
\endfirsthead
\multicolumn{3}{c}{Table \thetable\ (continued)}\\\hline
\begin{minipage}[b]{\linewidth}\centering
\textbf{Compound}
\end{minipage} & \begin{minipage}[b]{\linewidth}\raggedleft
\textbf{Melting point}
\end{minipage} & \begin{minipage}[b]{\linewidth}\raggedleft
\textbf{Boiling Point}
\end{minipage} \\\hline
\endhead
\endlastfoot
TEOS / tetraethyl orthosilicate & \textbf{191.0 K}\newline
(\href{https://webbook.nist.gov/cgi/cbook.cgi?ID=C78104&Mask=6EF&Units=SI}{NIST
WebBook}) & \textbf{440 K} \\\hline
Triethyl borate & \textbf{188.4 K}\newline
(\href{https://webbook.nist.gov/cgi/cbook.cgi?ID=C150469&Mask=3BFF&Units=SI}{NIST
WebBook}) & \textbf{391 K} \\\hline
Tetraethylgermane & \textbf{180.5 K}\newline
(\href{https://webbook.nist.gov/cgi/cbook.cgi?ID=C597637&Mask=E&Units=CAL}{NIST
WebBook}) & \textbf{435 K} \\\hline
Pentanenitrile & \textbf{176.9 K}\newline
(\href{https://webbook.nist.gov/cgi/cbook.cgi?Name=pentanenitrile&Units=SI}{NIST
WebBook}) & \textbf{414 K} \\\hline
EtCpPtMe\(_{3}\) & \textbf{\(\leq\)195 K}\newline
(\href{https://patents.google.com/patent/US5929267A/en}{US5929267})
& \textbf{\(\sim\)443 K} \\\hline
\end{longtable}

Near their melting points, mixtures tend to show:

\begin{itemize}
\item
  partial crystallization
\item
  slush formation
\item
  local phase separation
\end{itemize}

\paragraph{Physical (transport) stability}\label{physical-transport-stability}

At low temperatures:

\begin{itemize}
\item
  viscosity increases
\item
  diffusion slows
\item
  equilibration times lengthen
\end{itemize}

Consequences include:

\begin{itemize}
\item
  persistence of local composition gradients
\item
  slower mixing
\item
  increased sensitivity to small perturbations
\end{itemize}

\subsubsection{Behavior of this mixture at 210
K}\label{behavior-of-this-mixture-at-210-k}

At 210 K, phase and transport behavior are more favorable than at the lower temperatures discussed above, although lower temperatures can improve chemical (kinetic) stability.

At 210 K, the temperature is at least 15 K above the pure-component melting point of EtCpPtMe\(_{3}\), reported as \(\leq195\) K; all other components have lower melting points.

\subsubsection{Overall stability
assessment}\label{overall-stability-assessment}

The pure-component melting points are encouraging: each component should
be liquid at 210 K when considered individually. They do not, however,
establish the phase behavior, mutual solubility, viscosity, diffusion
coefficients, or long-term chemical stability of the five-component
mixture. The mixture may exhibit phase separation, eutectic behavior,
compound formation, or crystallization not predictable from the
pure-component melting points alone. We therefore treat operation as a
homogeneous liquid at 210 K as a baseline assumption requiring
experimental validation.

\paragraph{Summary}\label{summary-3}

The available data make 210 K a plausible starting temperature, but
measurements of the actual mixture are required before its chemical,
phase, and transport stability can be characterized with confidence.

\subsection{Binding site leakage}\label{binding-site-leakage}

Binding sites for feedstock molecules might allow passage of either
feedstock contaminants or vented waste gases into the interior of the
SRU. If the rate of such leakage is low enough, the resulting SRU
failure rate will remain below our target of 0.1\% per SRU per replication
cycle. Above some threshold, it will exceed our target failure rate. How can leakage be kept below this threshold?

\begin{figure}[htbp]
  \centering
  \hypertarget{fig:056-figure-13-4-from-nanosystems-showing-a-multi-stage-sorting-system}{}%
  \includegraphics[width=3.7362in,height=0.72\textheight,keepaspectratio]{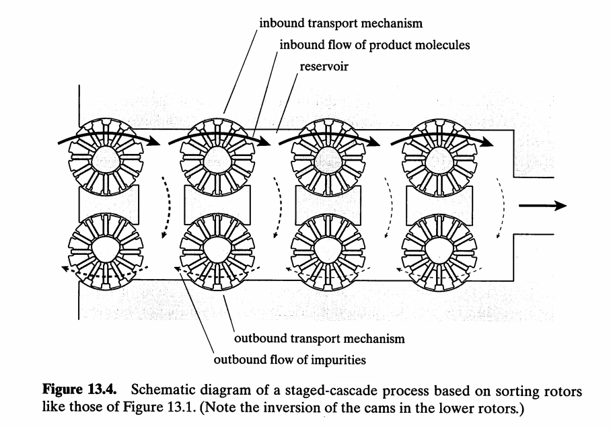}
  \caption{Multistage molecular sorting cascade, from \cite{REF005}.}
  \label{fig:multistage-molecular-sorting-cascade-from}
\end{figure}

The most basic strategy is to adopt a staged cascade. The following
figure, from \cite{REF005}, illustrates the concept (Figure~\ref{fig:multistage-molecular-sorting-cascade-from}).

We could implement the system more or less as shown, with separate
chambers holding liquid feedstock with varying concentrations of
impurities and the desired feedstock. Alternatively, we might actually
use only one feedstock molecule per ``chamber''. If a single stage
allows the passage of at most one feedstock molecule, we can then
interrogate the state of that (possibly absent) single feedstock
molecule by the use of \hyperref[glossary:test-unit]{Test Units}. Should the putative feedstock
molecule fail the test, it could either (1) be returned to the previous
stage or (2) be vented from the SRU. These two options are quite
different.

In the first case, illustrated in Figure~\ref{fig:multistage-molecular-sorting-cascade-from}, sorting of
product towards the output of the filtration process and sorting of
impurities backwards to eventually be ejected by the first stage back
into the feedstock both take place at the same time. This is the more
general case and, provided that at least some selective filtration takes
place at each stage, would, in the idealized case, eventually produce
any desired purity of output.

Each stage moving to the right would have a higher concentration of the
desired product molecule and a lower concentration of impurities. The
total volume being filtered forwards needs to match the total volume
being filtered backwards, and the net filtration moving to the right,
taking into account both filters between two adjacent chambers, needs to
at least somewhat improve the concentration of the desired molecule and
somewhat reduce the concentration of impurities. Conceptually, a
separate such filtration process would be used for each type of
feedstock molecule.

The simplest implementation of such a system would be a single stage
moving only forwards. That is, one binding site would bind to the
desired feedstock molecule directly from the feedstock solution and move
it into the SRU. Such an implementation would require that the single
stage achieve a level of selectivity sufficient to support further
operations at a reliability that would meet the 0.1\% failure rate per
SRU per replication cycle.

A second simplification would be to have a series of forward-only
stages, with rejected outputs from a stage being vented from the SRU. If
each stage has an independent false-acceptance probability \(p\), then \(n\)
stages reduce the false-acceptance probability to \(p^{n}\). If \(N\) contaminant
molecules are presented during one replication cycle, the corresponding
failure probability is bounded by approximately \(Np^{n}\). The number and
types of tests must therefore be chosen so that \(Np^{n}\) is below the target
failure probability of \(10^{-3}\) per SRU per replication cycle. Tests should
examine different molecular properties to reduce common-mode failures.
The probability of false rejection of the desired feedstock would have
to be low enough that a sufficient quantity of the desired feedstock
emerged from the final stage.

A sequence of such tests should be able to reliably pass only the
desired feedstock molecules. One such test would be to clamp the
putative feedstock molecule between two half-binding sites (half-sites).
Should the two half-sites close completely, that would constitute
passing one test. Should they fail to close completely, either because
the wrong feedstock molecule was present or because the desired
feedstock molecule was present but there was some additional (undesired)
molecule present, then the test would fail.

A second test would be to measure the force required to open the two
half-sites after they had closed. If the opening force was incorrect,
again, the test would fail.

A single test might be sufficient to achieve the desired reliability. If
not, additional tests would be added until the desired reliability was
achieved.

Finally, it would be possible to use the full system. This would use a
sequence of chambers connected sequentially from left to right, with each pair of
adjacent chambers having both a method of moving desired feedstock from
the left chamber to the right chamber, and a method of moving undesired
impurities from the right chamber to the left chamber. In such a system
(1) higher concentrations of the desired feedstock and lower
concentrations of impurities would be to the right, and (2) higher
concentrations of impurities and lower concentrations of the desired
feedstock would be to the left.

The actual method implemented would be the simplest that achieved the
target failure rate per SRU per replication cycle.

The general method lets us reject waste gases and impurities in the
feedstock with high reliability by increasing the number of stages of
filtration that each input is required to go through.

\subsection{AP Blocks and
Fabricators}\label{ap-blocks-and-fabricators}

We make the following assumptions about AP Blocks.

\begin{enumerate}
\def\labelenumi{\arabic{enumi}.}
\item
  \textbf{The SRU is assembled entirely from AP Blocks.}
\item
  \textbf{AP Blocks are atomically precise.}
\item
  \textbf{AP Blocks have a fixed maximum size.}
\item
  \textbf{AP Blocks are made by Fabricators.}
\item
  \textbf{Fabricators are assembled entirely from AP Blocks.}
\item
  \textbf{An SRU Fabricator is a subsystem within the SRU.}
\item
  \textbf{A workstation fabricator is a subsystem within a workstation.}
\end{enumerate}

We want to manufacture atomically precise products; therefore, we are
engaged in Atomically Precise Manufacturing, or APM. Further, we assume
we are manufacturing everything from Atomically Precise Blocks, or AP
Blocks. Think of LEGO bricks, only very small and very precise. When the
context is clear, we might refer to AP Blocks simply as ``blocks''.

AP Blocks are \emph{\textbf{assembled}}. That is, we refer to the
mechanical act of positioning two or more AP Blocks so that they remain
connected (fused, bonded, connected, interlocked, or otherwise joined)
as \emph{assembling} the AP Blocks. How AP Blocks are assembled depends
on the AP Blocks.

The workstation fabricator is assembled entirely from AP Blocks. The SRU
Fabricator, as a subsystem of the SRU, is also assembled entirely from
AP Blocks. The AP Blocks from which the workstation fabricator is
assembled are initially manufactured by the workstation. The workstation
fabricator can make the AP Blocks used to assemble further workstation
fabricators and also the AP Blocks used to assemble the first SRU.

As it seems likely that driving down the mechanosynthetic error rate in
early systems will both take time and be difficult, we should assume as
high a mechanosynthetic error rate as can be tolerated. We adopt a
simple model, assuming each atom placed has a fixed probability of being
placed in error. With such a model, if we wish to build atomically
precise blocks with 100 atoms with an error rate of 0.001 errors per
atom placed, we will have a probability of success per block of 90\%.
However, the probability of success for a 1,000 atom block would be
37\%. This would require rejecting almost two AP Blocks for every AP
Block that was accepted. This might be tolerable during the manufacture
of the first SRU but might be unacceptable in a production system. That
is, the workstation fabricator might be able to reject two out of three
blocks manufactured because it only has to manufacture enough blocks for the first SRU, but
such a high error rate seems unacceptable for the SRU fabricator.

While the workstation fabricator can dispose of waste blocks in the
workstation, which effectively has unlimited volume, the SRU fabricator
would ideally dispose of a small number of waste blocks inside the
daughter SRU being manufactured (or within the SRU-sized product being
manufactured), which has limited volume available for disposal of waste.
The baseline assumes the SRU fabricator has an error rate low enough
that the limited waste disposal space would be sufficient.

A mitigation strategy for dealing with a higher error rate would be to
dispose of a higher volume of rejected blocks. The SRU design could be
augmented by the addition of an airlock through which rejected blocks
could be ejected. This would allow an effectively unlimited number of
blocks to be rejected. While a high error rate would lengthen the SRU
replication time, it should not cause outright failure except in extreme
cases.

We assume that AP Blocks are manufactured by one of the following:

\begin{enumerate}
\def\labelenumi{(\roman{enumi})}
\item
  The workstation itself;
\item
  Molecular machinery within the workstation called the workstation
  fabricator; or
\item
  Molecular machinery within the SRU called the SRU Fabricator.
\end{enumerate}

We assume a maximum size of 1,000 atoms for a block (see
\hyperref[_APM_Blocks_1]{AP Blocks (Section~\ref*{_APM_Blocks_1})}). A plausible target error rate for
the workstation fabricator might be \(\sim\)0.001 errors per atom
placed during the manufacture of the first SRU. Target error rates for
the SRU Fabricator should be lower.

While the baseline assumes a maximum of 1,000 atoms per block, there is
an opportunity to design a nanofactory from AP Blocks that are smaller
in size: a few hundred atoms or even less. For the present theoretical
analysis, the exact maximum size of AP Blocks is less critical than the
fact that there is a maximum size, and that a complete atomically
precise design of an SRU based on AP Blocks would necessarily provide us
with a list of the blocks needed in its manufacture, and hence the
maximum block size needed to assemble an SRU from that design.

We note here that the workstation fabricator is likely to be made from
fewer AP Blocks, and smaller ones, than the SRU fabricator. The workstation fabricator
will operate more slowly and with a higher error rate than the SRU
Fabricator. There are reasons for this. The first workstation fabricator
must be made from AP Blocks ``hand crafted'' by the workstation. The
fewer and smaller they are, the better. The workstation fabricator can
literally take months to fabricate the AP Blocks needed for the first
SRU, while the SRU Fabricator needs to manufacture all the AP Blocks for
another SRU (including the SRU Fabricator) within one SRU replication
time of 10\(^{5}\) seconds. Both the manufacturing
constraints and the performance requirements are very different,
so the designs for the two fabricators are likely to differ.
There are good reasons to design two different fabricators for the two
different tasks.

To reiterate: the workstation makes the AP Blocks needed to assemble the
first workstation fabricator. Designing the workstation fabricator from
the fewest possible AP Blocks that are themselves possible for the
workstation to make directly in a reasonable time is important. The
workstation fabricator will presumably be able to make AP Blocks faster
than the workstation, making it possible to manufacture all the AP
Blocks needed for the first SRU within a matter of months.

The SRU Fabricator will be better yet, able to make all the AP Blocks
for an SRU within the 10\(^{5}\) second (\(\sim\)28
hour) replication cycle of the SRU.

The baseline assumes the design of the first SRU that we build (the
first generation) is the same as the design of subsequent generations of
SRUs. We make this assumption because (a) it's easier to design a single
SRU and (b) AP Blocks are largely the same, whether made by the
workstation fabricator or the SRU Fabricator.

This type of logic does not apply to the workstation fabricator. The
workstation fabricator will be different than the SRU Fabricator. The
SRU Fabricator will be a significant redesign and improvement over the
workstation fabricator. We expect that the workstation will have a
harder time making the AP Blocks for the first workstation fabricator,
and that we will diligently try to design the workstation fabricator
from the simplest and fewest AP Blocks. As the workstation fabricator
can take many months to make all the AP Blocks for the SRU, it can be
\(\sim\)100 times slower than the SRU Fabricator. This should
help simplify the design of the workstation fabricator.

The lower error rate of the SRU Fabricator creates an opportunity to
redesign the SRU using blocks that have more than 1,000 atoms. The
baseline does not do this because redesigning the SRU looks like
significant additional design work that is not strictly needed to make
the first SRU operational. Even if the mechanosynthetic error rate of an SRU fabricator is lower than the error rate of a workstation fabricator,
the initial SRU design would still work, even if it did not fully
benefit from the lower error rate. Therefore, we design the SRU from AP
Blocks that are of a size that can be manufactured by the workstation
fabricator.

We have to design an SRU, and that first design must necessarily be
composed of blocks that can be made by the workstation fabricator. Those
same blocks can be made by the SRU fabricator, so a second SRU design is
not required.

For the experimentalists reading this discussion, the lesson is simple.
The first experimental target for the workstation is building and
assembling enough AP Blocks to make the workstation fabricator.

This deceptively simple statement assumes that the design of a
workstation fabricator is a fixed target, when in fact there are many
possible designs for workstation fabricators. The selection of a
particular design for implementation involves choosing a design whose
implementation is feasible, and which can also make a sufficiently
useful range of AP Blocks to enable making the AP Blocks needed for the
SRU (as well as the workstation fabricator itself).

Experimentalists want AP Blocks that at least have a plausible pathway
for their experimental development. We must be able to make them in the
workstation without the assistance of any fabricator. Among other
things, this means the AP Blocks should have as few atoms and as few
different elements as possible. AP Blocks made from only the elements H,
C, and Ge might conceivably be enough to make a working workstation
fabricator. It's hard to estimate the minimum possible size of block
that would actually be sufficient.

Risk reduction for the assumption that the workstation fabricator could
be made from smaller AP Blocks should be possible by completing an
atomically precise design and theoretical analysis (including relevant
computational modeling) of a workstation fabricator. This analysis and
modeling should be simplified by the fact that the design will be broken
into AP Blocks, as well as by the fact that the design of the
workstation fabricator should be deliberately structured so that it can
be analyzed theoretically and modeled computationally.

The workstation fabricator must be able to fabricate the AP Blocks for
an SRU. To specify the AP Blocks needed for an SRU in full would seem to
require the design of an SRU. A complete atomically precise design and
theoretical analysis (including relevant computational modeling) of an
SRU should be feasible. Again, this analysis and modeling should be
simplified by the fact that the design will be broken into blocks, as
well as by the fact that the design of the SRU will be deliberately
structured so that it can be analyzed theoretically and modeled
computationally.

To summarize: while experimentalists will want the smallest AP Blocks
with the fewest elements, the design team will want the largest possible
AP Blocks with the largest palette of elements as this will simplify the
design problem. The larger the blocks and the more elements, and the
fewer restrictions on block structure, the easier it will be to design a
workstation fabricator. Large complex blocks with many elements will
unfortunately make the job of experimentalists more difficult.

\begin{figure}[htbp]
  \centering
  \hypertarget{fig:057-picture-1}{}%
  \includegraphics[width=6.026in,height=0.72\textheight,keepaspectratio]{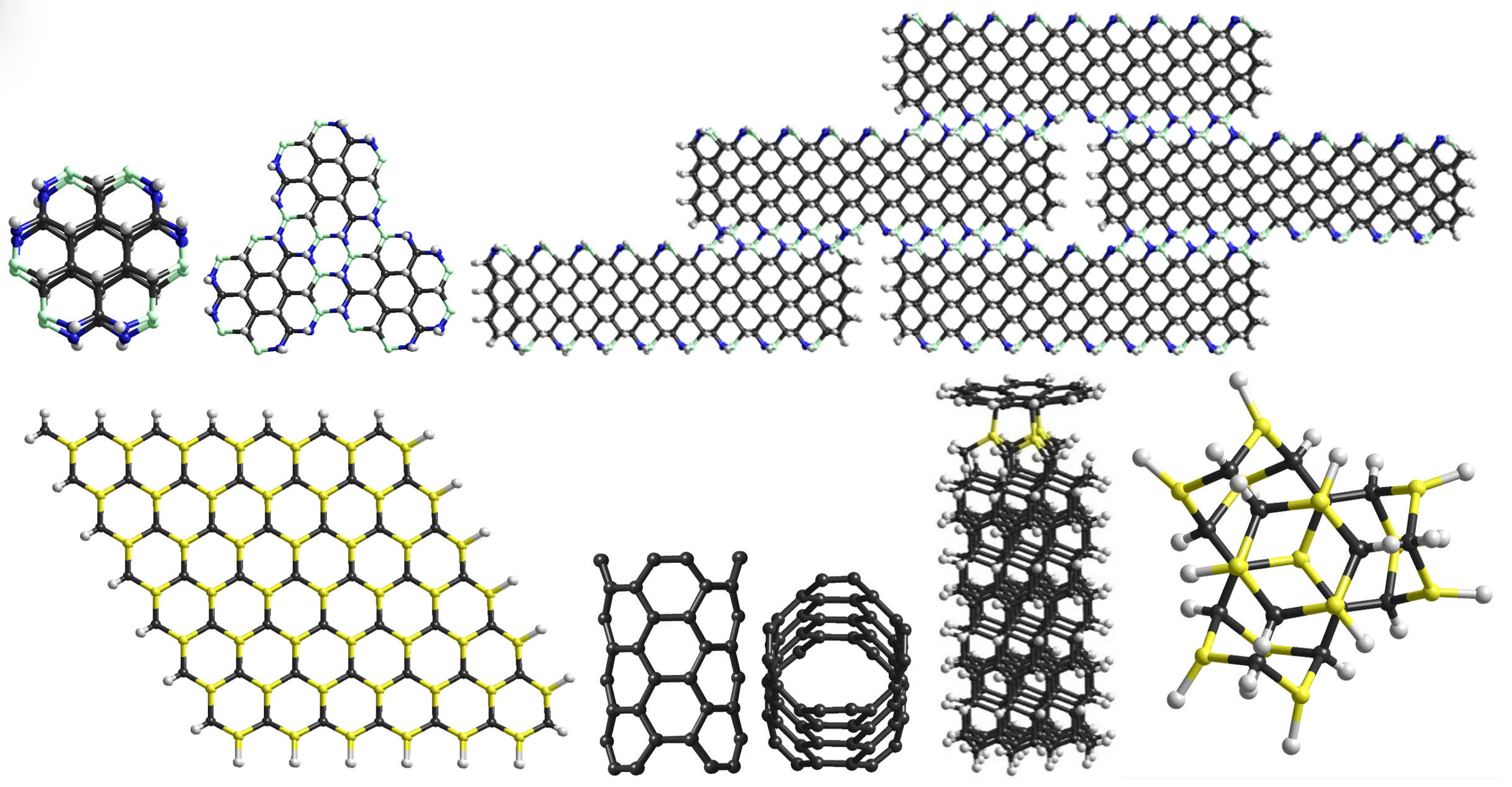}
  \caption{Candidate atomically precise building blocks.
    Some examples of candidate AP Blocks, including a segment of (4,4)
nanotube and a proposed TriGe build site.}
  \label{fig:candidate-atomically-precise-building-blocks}
\end{figure}

It seems likely that some negotiations will be involved before the
specifications of the AP Blocks are finalized. Some candidate AP Blocks
are shown here to illustrate the concept (Figure~\ref{fig:candidate-atomically-precise-building-blocks}).

\subsection{Decomposing large structures into small
blocks}\label{decomposing-large-structures-into-small-blocks}

It seems very possible that early fabricators will have high error
rates, limiting the size of blocks they can build. While
it\textquotesingle s unclear exactly how big such blocks might be,
it\textquotesingle s plausible to assume that early blocks might be
limited to 100 to 1,000 atoms in size. Should this be true, it would be
helpful to have some heuristic methods for decomposing larger diamond
and graphene structures into similar structures made from small blocks.

We discuss one such heuristic method here.

\subsubsection{Decomposing diamond into octahedrons and
tetrahedrons}\label{decomposing-diamond-into-octahedrons-and-tetrahedrons}

We start by assuming a large original structure is made from diamond.~

We take the original solid diamond structure and conceptually slice it
along \(\{111\}\) planes, where the \(\{111\}\) planes are defined by the usual Miller
indices in the diamond crystal lattice. Slicing along these planes
allows us to separate the structure into candidate small blocks, with
each candidate small block connected to adjacent candidate small blocks
by bonds that connect a single atom in one candidate small block to a
single atom in the adjacent candidate small block. In one approach, we
can slice any large diamond structure into octahedra and tetrahedra. We
can then take each bond that connects a single atom in one candidate
small block to a single atom in an adjacent candidate small block and
make one of the atoms a nitrogen and the other a boron. This means the
two candidate small blocks are now connected by dipolar bonds. We now
clean up the messy regions where three or more candidate small blocks
come together and cause problems (which is why this is a heuristic
approach, and not an algorithm) to finish the decomposition.

\begin{figure}[htbp]
  \centering
  \hypertarget{fig:058-picture-1}{}%
  \includegraphics[width=5.8411in,height=0.72\textheight,keepaspectratio]{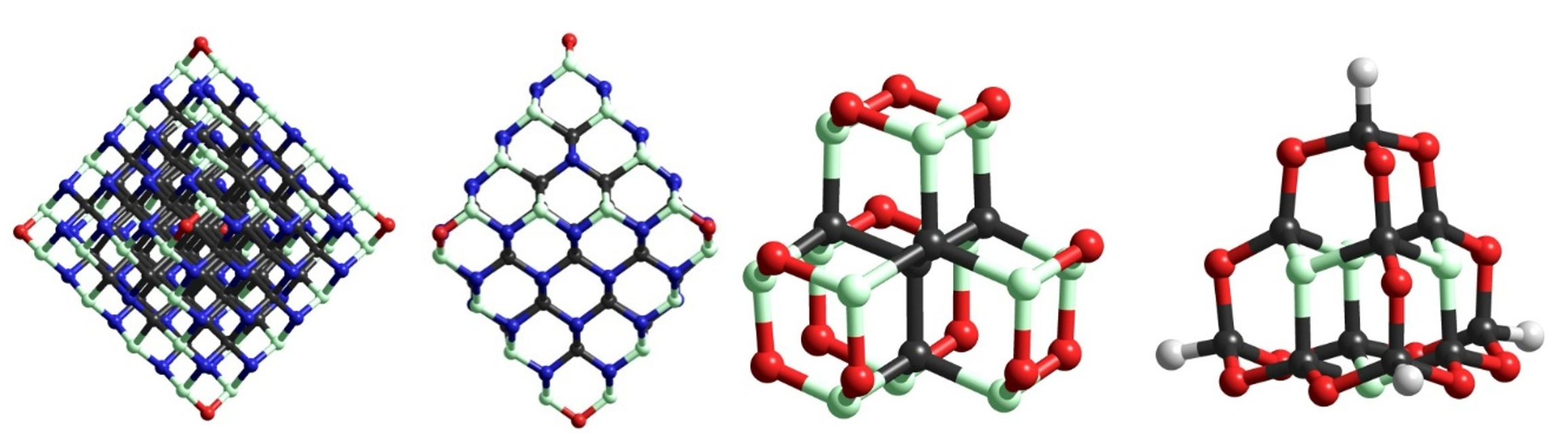}
  \caption{Octahedral and tetrahedral diamond building blocks.
    Two views of a 165 atom octahedron on the left, followed by two
tetrahedra on the right, the first of 30 atoms and the second of 29
atoms.}
  \label{fig:octahedral-and-tetrahedral-diamond-building-blocks}
\end{figure}

The result of applying this approach to create a general set of
octahedral and tetrahedral building blocks from which a structure like a
diamond of arbitrary size can be built is shown in Figure~\ref{fig:octahedral-and-tetrahedral-diamond-building-blocks}.

\begin{figure}[htbp]
  \centering
  \hypertarget{fig:059-assembled-tetrahedral-and-octahedral-blocks-linked-by-dipolar-bonds}{}%
  \includegraphics[width=4.45in,height=0.72\textheight,keepaspectratio]{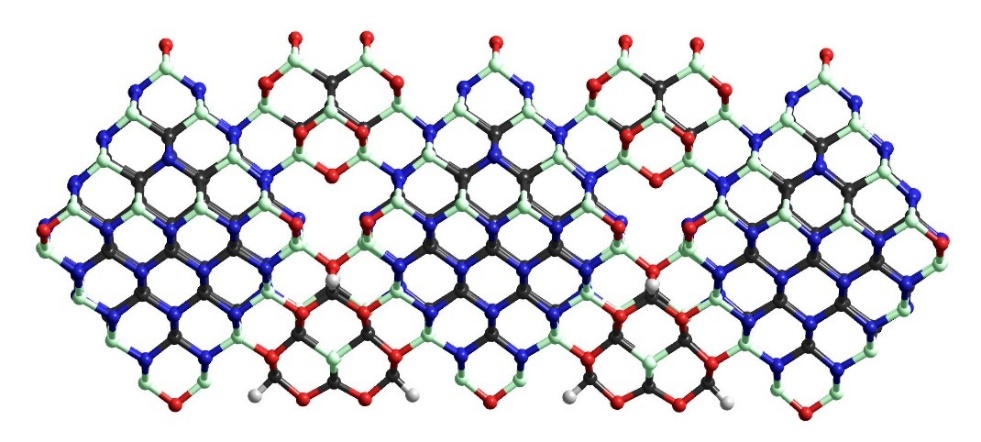}
  \caption{Assembly of octahedral and tetrahedral blocks with dipolar bonds.}
  \label{fig:assembly-of-octahedral-and-tetrahedral-blocks-with-dipolar-bonds}
\end{figure}

One possible assembly is shown in Figure~\ref{fig:assembly-of-octahedral-and-tetrahedral-blocks-with-dipolar-bonds}.

In this example, we have one repeated octahedron and two slightly
different repeated tetrahedra (Figure~\ref{fig:assembly-of-octahedral-and-tetrahedral-blocks-with-dipolar-bonds}). It is possible to find examples
where a single octahedral structure and a single tetrahedral structure
are repeated to fill 3-space.

For a more general discussion of how octahedra and tetrahedra can be
used to fill 3-space, see
\hyperref[introduction-to-space-frames]{Introduction to space frames (Section~\ref*{introduction-to-space-frames})}.

Design cuts in the original diamond structure can be made along not only
\(\{111\}\) planes, but also along \(\{110\}\) planes. Cuts along \(\{110\}\) planes can be
dealt with in a manner analogous to that described for cuts along
\(\{111\}\) planes. However, cuts along \(\{100\}\) planes require different treatment.
They might be made most easily by deleting atoms and hydrogenating the
resulting surfaces. This would not bond the resulting surfaces together,
which could be a disadvantage. If we want to bond the two surfaces
together with dipolar bonds, we might think about exploring a more
speculative approach outside the baseline elemental palette: 
we might try cuts along \(\{100\}\) planes and then change
atoms on one side of the cut to oxygen, and atoms on the other side of
the cut to beryllium. Whether or not this approach works in vacuum and
results in a stable beryllium-terminated surface that does not
reconstruct in some undesired fashion, and which will also bond
appropriately with the facing oxygen terminated surface, has not yet
been evaluated. The hope is that each oxygen atom would form two dipolar
bonds to two adjacent beryllium atoms in the neighboring block, and that
each beryllium atom would form two dipolar bonds to two adjacent oxygen
atoms in the neighboring block.

\subsubsection{Decomposing a flat diamond sheet into
blocks}\label{decomposing-a-flat-diamond-sheet-into-blocks}

\begin{figure}[htbp]
  \centering
  \hypertarget{fig:060-5-molecular-lego-blocks-stacked-into-a-wall}{}%
  \includegraphics[width=4.875in,height=0.72\textheight,keepaspectratio]{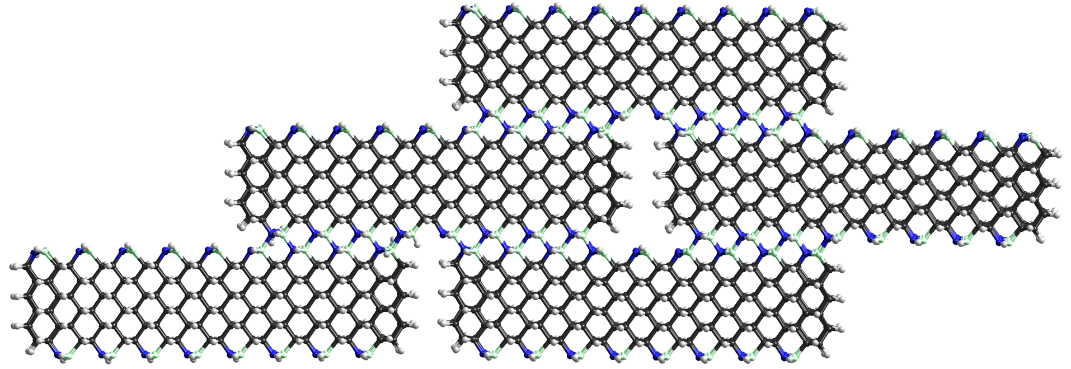}
  \caption{Rectangular molecular LEGO blocks assembled into a wall.}
  \label{fig:rectangular-molecular-lego-blocks-assembled-into-a-wall}
\end{figure}

A second example might involve cutting a diamond wall, perhaps intended
for use in the shell of the SRU or the tines in a comb drive, into
blocks (rectangular bricks) as shown in Figure~\ref{fig:rectangular-molecular-lego-blocks-assembled-into-a-wall}.

In this case, the resulting rectangular "bricks" (to use LEGO
terminology) have three pairs of faces, with Miller indices of \((110)\), \((\bar{1}10)\), and
\((001)\). The \((001)\) planes were not simply cut and replaced with B-N dipolar
bonds, as were the upper and lower \((110)\) surfaces, but in fact two layers
of atoms adjacent to the cut plane were deleted, and the resulting
dangling bonds were terminated with hydrogens. These \((001)\) surfaces are
not bonded together, weakening the structure even more than if dipolar
bonds had replaced the carbon-carbon bonds in the original structure,
but despite this, the resulting structure is stable because it is held
together by the bonds on the upper and lower surfaces of the small
blocks ("bricks") that resulted from the cutting process. For further
information, see \hyperref[molecular-lego]{Molecular LEGO (Section~\ref*{molecular-lego})}.

\subsubsection{A third decomposition of a flat diamond sheet into
blocks}\label{a-third-decomposition-of-a-flat-diamond-sheet-into-blocks}

\begin{figure}[htbp]
  \centering
  \hypertarget{fig:061-picture-1}{}%
  \includegraphics[width=1.61in,height=0.72\textheight,keepaspectratio]{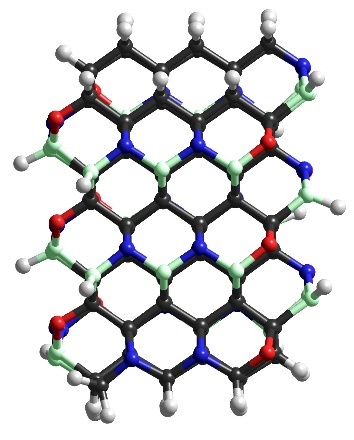}
  \caption{Diamond sheet building block with four bonding directions.}
  \label{fig:diamond-sheet-building-block-with-four-bonding-directions}
\end{figure}

In Figure~\ref{fig:diamond-sheet-building-block-with-four-bonding-directions}, we see a side view of a single AP Block. This AP
Block has \((110)\), \((\bar{1}10)\), and \((001)\) surfaces (like the previous AP Block).
However, it differs in how the surfaces bond to each other. The surface
facing us is the \((110)\) surface and the surface hidden
from us is the \((\bar{1}\bar{1}0)\) surface. The surfaces facing up and down in this
view are \((001)\) and \((00\bar{1})\), and the surfaces facing left and right are \((1\bar{1}0)\)
and \((\bar{1}10)\). All surfaces of the \(\{110\}\) family are terminated with boron and
nitrogen (or oxygen). Note that boron can also form dipolar bonds with
oxygen, as well as nitrogen. This AP Block can tile the \((001)\) plane, bonding to four neighboring blocks through its four \(\{110\}\) faces in the \([110]\),
\([1\bar{1}0]\), \([\bar{1}10]\) and \([\bar{1}\bar{1}0]\) directions, by dipolar bonds.

For further information on this AP Block, see
\hyperref[_Extending_the_standard]{Extending the standard 2 by 4 LEGO
brick (Section~\ref*{_Extending_the_standard})}.

\subsubsection{Decomposition of hexagonal diamond into hexagonal
blocks}\label{decomposition-of-hexagonal-diamond-into-hexagonal-blocks}

Rather than decomposing a block of diamond into blocks, we might try to
decompose a sheet of hexagonal diamond (also known as lonsdaleite) into
hexagonal blocks.

The three proposed blocks each have 72 atoms: 12 boron, 12 nitrogen, 24
carbons and 24 hydrogens. Swapping borons and nitrogens in these three
blocks creates two new blocks and one that remains the same.

\begin{figure}[htbp]
  \centering
  \hypertarget{fig:062-picture-1}{}%
  \includegraphics[width=6.0859in,height=0.72\textheight,keepaspectratio]{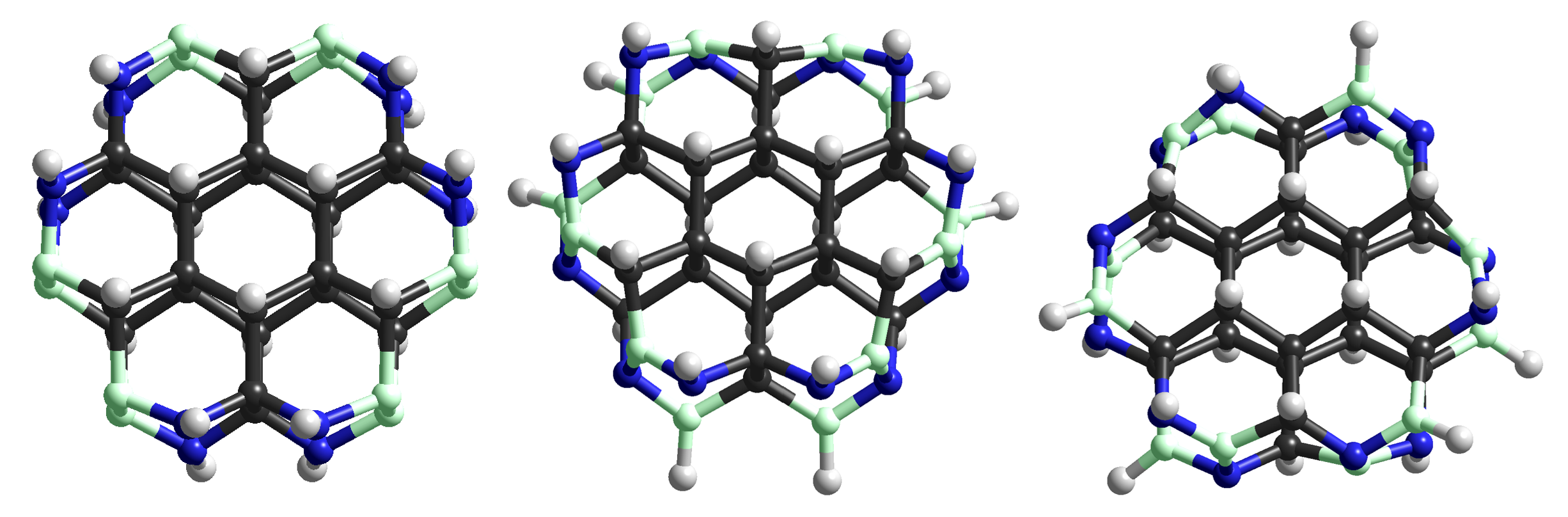}
  \caption{Hexagonal diamond building block.}
  \label{fig:hexagonal-diamond-building-block}
\end{figure}

As shown in Figure~\ref{fig:hexagonal-diamond-building-block}, these blocks
have a hexagonal motif. They have a carbon
interior which, because it is like unstrained hexagonal diamond,
provides a stable core. The front and back surfaces are hydrogenated,
which gives us a block that can be used to form sheets. The edges of the
sheet use boron and nitrogen (Figure~\ref{fig:hexagonal-diamond-building-block}).

\begin{figure}[htbp]
  \centering
  \hypertarget{fig:063-picture-1}{}%
  \includegraphics[width=5.3047in,height=0.72\textheight,keepaspectratio]{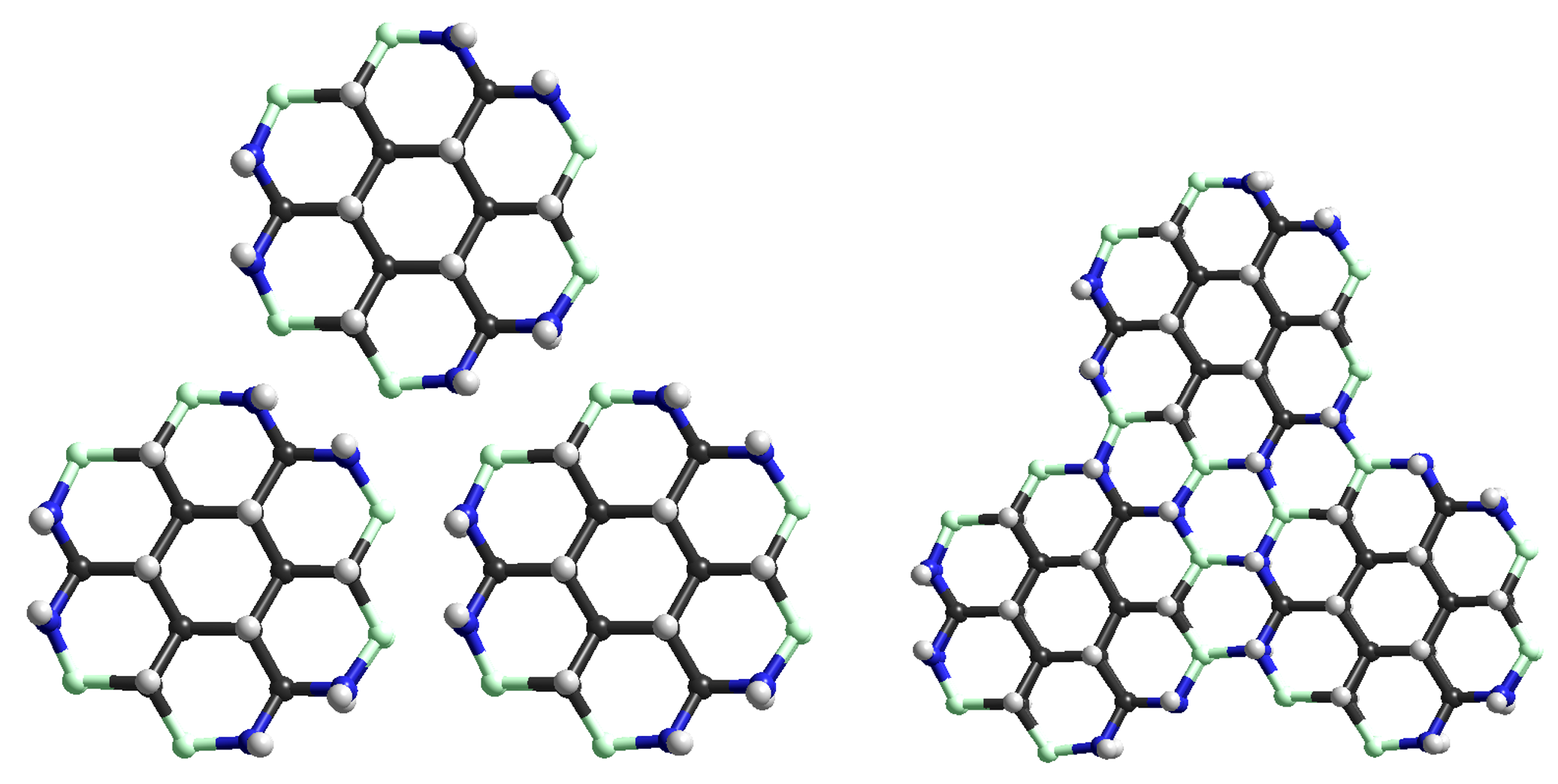}
  \caption{Three hexagonal diamond blocks fused into an assembly.}
  \label{fig:three-hexagonal-diamond-blocks-fused-into-an-assembly}
\end{figure}

When the B and N atoms are properly arranged on the edges of a block,
multiple identical copies of the same block can be assembled using
dipolar bonds between the blocks (Figure~\ref{fig:three-hexagonal-diamond-blocks-fused-into-an-assembly}). This lets the blocks tile the plane.

All five types of blocks can be fused using dipolar bonds and can tile
the plane. We illustrate this by showing three copies of one type of
block fused into a single assembly (Figure~\ref{fig:three-hexagonal-diamond-blocks-fused-into-an-assembly}).

The three assembled blocks are \(\sim\)3,124 zJ (19.5 eV) more
stable when assembled than they are unassembled, according to
HyperChem's implementation of AM1 (Figure~\ref{fig:three-hexagonal-diamond-blocks-fused-into-an-assembly}).

As there are four dipolar bonds between each pair of blocks and three
interfaces in the three-block assembly, this implies an average
stabilization of approximately 260 zJ (1.62 eV or 37.5 kcal/mol) per
dipolar bond. In a wall, each block would be connected to its six
neighbors by 24 such bonds, corresponding to an estimated total removal
energy of approximately 6,240 zJ (39 eV or 900 kcal/mol).

The bonded pair of 1-azaadamantane and 1-boraadamantane would be a useful
model system. Study of this system
could be used to estimate the strength of the dipolar bonds between
these proposed blocks.

The preliminary AM1 results suggest that the five proposed blocks may be
sufficiently stable for assembly in UHV at cryogenic temperatures.
Higher-level calculations and ultimately experiment are needed to test
this conclusion.

\begin{figure}[htbp]
  \centering
  \hypertarget{fig:064-hexagonal-blocks-should-be-able-to-tile-the-plane-as-illustrated-by-the-}{}%
  \includegraphics[width=4.2856in,height=0.72\textheight,keepaspectratio]{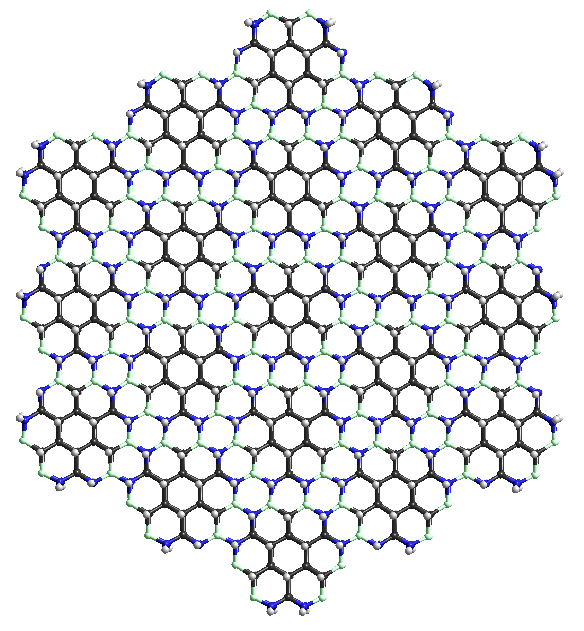}
  \caption{Nineteen hexagonal blocks tiling a segment of a wall.}
  \label{fig:nineteen-hexagonal-blocks-tiling-a-segment-of-a-wall}
\end{figure}

These blocks should be able to tile the plane, as illustrated by the 19
identical hexagonal AP Blocks in Figure~\ref{fig:nineteen-hexagonal-blocks-tiling-a-segment-of-a-wall}.

\paragraph{Leakage of \texorpdfstring{H\(_{2}\)}{H2} through a sliding
seal}\label{leakage-of-h2-through-a-sliding-seal}

During extrusion of the daughter from the parent SRU, the exterior of
the daughter's shell and the interior of the external extrusion sleeve
(ES) slide against each other. Assuming both surfaces are made from an
extended structure composed of hexagonal blocks, as depicted in Figure~\ref{fig:nineteen-hexagonal-blocks-tiling-a-segment-of-a-wall}, we
might ask whether an H\(_{2}\) molecule could squeeze between the two surfaces. A
simple approximation to this problem is to calculate the energy required to
insert an H\(_{2}\) between two surfaces each composed of 19 hexagonal blocks
(each like the 19-block assembly in Figure~\ref{fig:nineteen-hexagonal-blocks-tiling-a-segment-of-a-wall}). Using HyperChem's MM+
molecular mechanics force field, we find this energy is
\(\sim\)243 zJ if the two 19-block assemblies are rotationally aligned with
each other. However, if we initially misalign the two assemblies rotationally so that their facing crystal surfaces do not match up, the
energy required to insert H\(_{2}\) declines to 187 zJ. Thermal noise,
\(k_B T\) at 210 K, is \(\sim\)2.9 zJ. The insertion
energy for misaligned blocks is therefore approximately \(64.5\,k_B T\), corresponding to a Boltzmann factor of approximately \(10^{-28}\). If this factor bounds the leakage probability, as must be established by further research, the concern that such
leakage might compromise the eutactic environment within the shell of an
SRU would be effectively excluded.

If further calculations show that 187 zJ is a lower bound on the
activation barrier along the minimum-energy leakage pathway, the
following deliberately conservative attempt-rate calculation applies.

For a single SRU, H\(_{2}\) has \(\sim\)10\(^{5}\) seconds to
enter the crack between the external extrusion sleeve (ES) of the parent
and the shell of the daughter. This crack is 2 \(\times\) 100 nm + 2 \(\times\) 60 nm = 320
nm in length. If we assume the feedstock is one percent H\(_{2}\) (well beyond
the worst case) and that the attempt rate is \(10^{12}\,\mathrm{s}^{-1}\) per nm of crack (higher than plausible) then there will be 320 \(\times\)
\(0.01 \times 10^{12}\) attempts per SRU per second, or \(320 \times 10^{10}\) \(\times\) 10\(^{5}\) attempts per
10\(^{5}\) seconds, or \(3.2 \times 10^{17}\) attempts
per SRU per replication cycle. Even given these conservative
assumptions, the failure rate per SRU per replication cycle is estimated
to be \textless\(3.2 \times 10^{17}\) \(\times\) 10\textsuperscript{-28} =
\(3.2 \times 10^{-11}\). This is \(2.8 \times 10^{-11}\)
failures per SRU per day. As the nanofactory has \(5.8 \times 10^{13}\) SRUs the number of failed SRUs per day from this
cause would be \(2.8 \times 10^{-11}\) \(\times\) \(5.8 \times 10^{13}\) = 1,624. Among \(5.8 \times 10^{13}\) SRUs,
approximately 1,624 such failures per day would be negligible relative
to the baseline failure rate allowance of \textless0.0864\% per SRU per
day.

The estimated radiation caused failure rate is almost five orders of
magnitude higher: \(2.6 \times 10^{-6}\) radiation hits per SRU
per day (see Section~\ref{failures-caused-by-radiation-damage}). Once we reduce the failure rate from leakage to below the
failure rate from radiation, we have effectively done as well as we need
to do, although further investigation of the actual radiation caused
failure rate is still needed.

The baseline assumes that it is possible to design sliding seals that
interpose a high enough barrier to the relevant minimum-energy pathway
between the SRU's external (non eutactic) environment and its internal
(eutactic) environment to effectively reduce the probability of
contaminant entry to an acceptable level, specifically, to a level low
enough to meet our 0.1\% failure rate per SRU per replication cycle. A
preliminary calculation suggests this is possible. Further research to
validate this assumption is needed.

We adopt sliding seals able to effectively block contaminant entry as
our baseline.

\subsubsection{Decomposition into graphene
strips}\label{decomposition-into-graphene-strips}

\begin{figure}[htbp]
  \centering
  \hypertarget{fig:065-picture-1}{}%
  \includegraphics[width=6.25in,height=0.72\textheight,keepaspectratio]{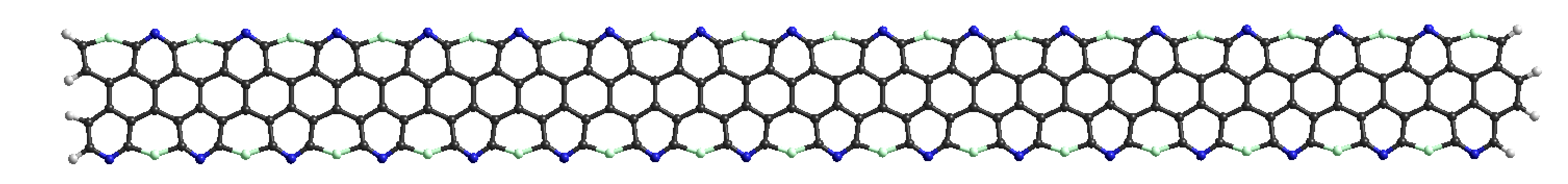}
  \caption{Graphene strip with dipolar bonding sites.}
  \label{fig:graphene-strip-with-dipolar-bonding-sites}
\end{figure}

We should be able to decompose a graphene sheet into strips that can be
linked together with dipolar bonds
(Figure~\ref{fig:graphene-strip-with-dipolar-bonding-sites}).

\begin{figure}[htbp]
  \centering
  \hypertarget{fig:066-picture-1}{}%
  \includegraphics[width=6.25in,height=0.72\textheight,keepaspectratio]{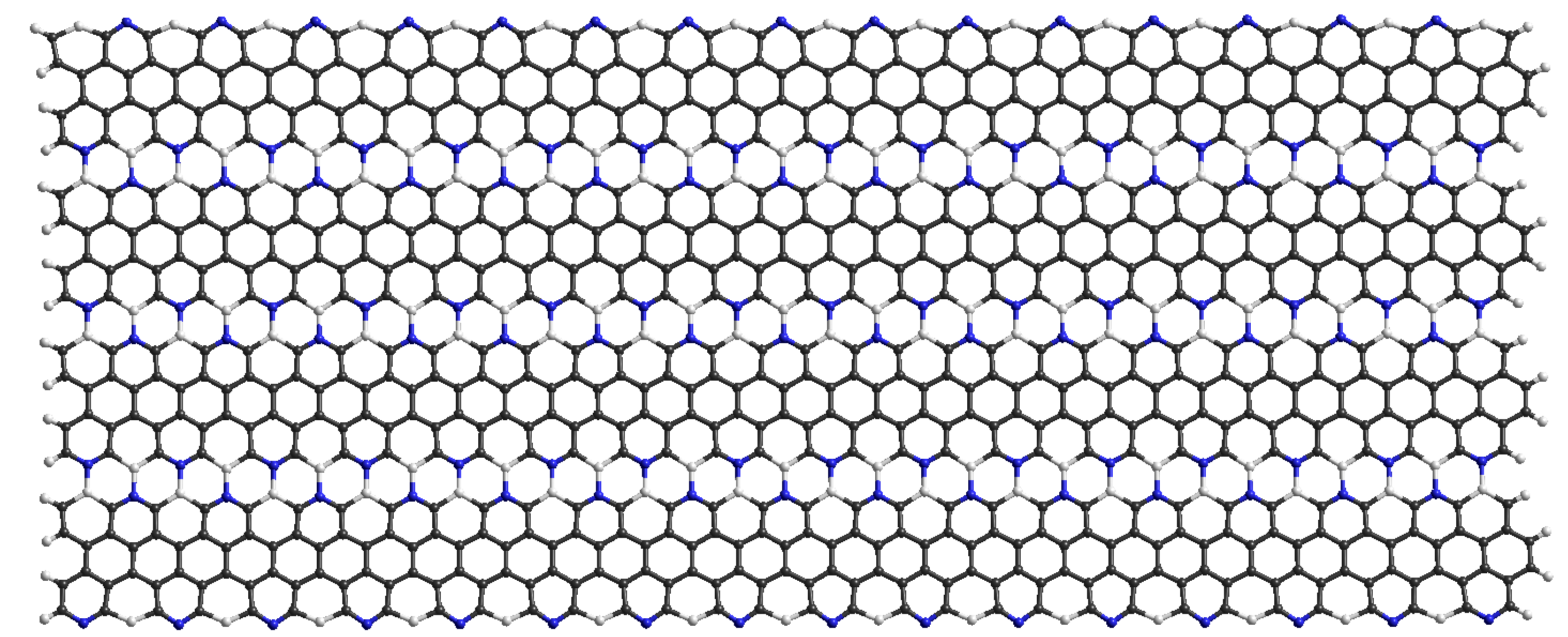}
  \caption{Graphene strips linked into a sheet.}
  \label{fig:graphene-strips-linked-into-a-sheet}
\end{figure}

This strip has 262 atoms and is 8.1 nm long. It should be conductive
along its length. Multiple such strips might be linked through dipolar
bonds to create a sheet, which should also be conductive along the
strips (Figure~\ref{fig:graphene-strips-linked-into-a-sheet}).

These strips might be held in place on structural elements by simple van
der Waals forces, making them useful as conducting surfaces for the
tines of electrostatic comb drives.

\subsubsection{Decomposition into coronene-like
blocks}\label{decomposition-into-coronene-like-blocks}

\begin{figure}[htbp]
  \centering
  \hypertarget{fig:067-picture-14}{}%
  \includegraphics[width=2.5167in,height=0.72\textheight,keepaspectratio]{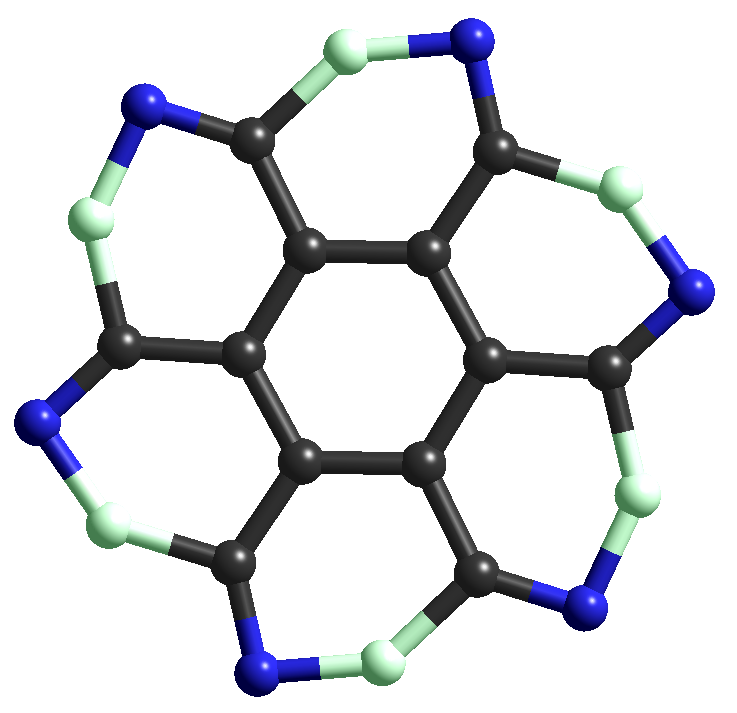}
  \caption{Coronene-like graphene building block.}
  \label{fig:coronene-like-graphene-building-block}
\end{figure}

We can repeat analogous statements for graphene based structures based
on coronene-like blocks (Figure~\ref{fig:coronene-like-graphene-building-block}).

\begin{figure}[htbp]
  \centering
  \hypertarget{fig:068-picture-39}{}%
  \includegraphics[width=4.5583in,height=0.72\textheight,keepaspectratio]{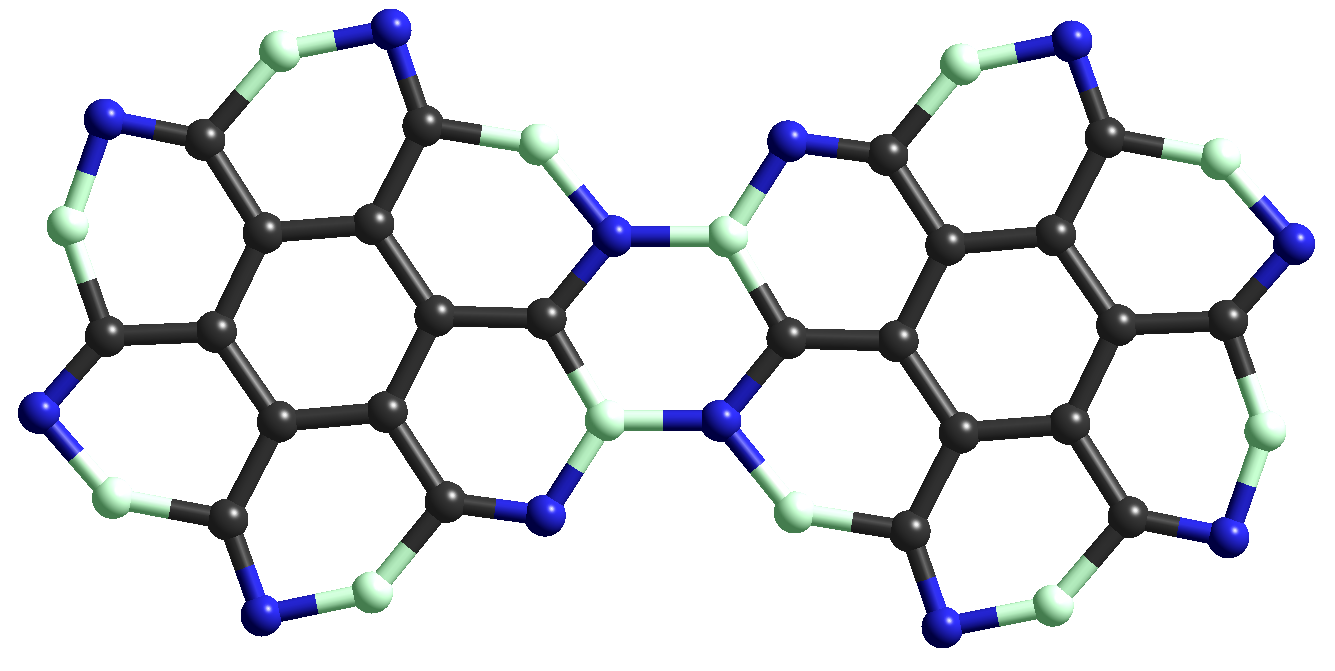}
  \caption{Assembly of coronene-like graphene blocks.}
  \label{fig:assembly-of-coronene-like-graphene-blocks}
\end{figure}

Figure~\ref{fig:assembly-of-coronene-like-graphene-blocks} shows an assembly of coronene-like graphene blocks.

\begin{figure}[htbp]
  \centering
  \hypertarget{fig:069-picture-40}{}%
  \includegraphics[width=2.5833in,height=0.72\textheight,keepaspectratio]{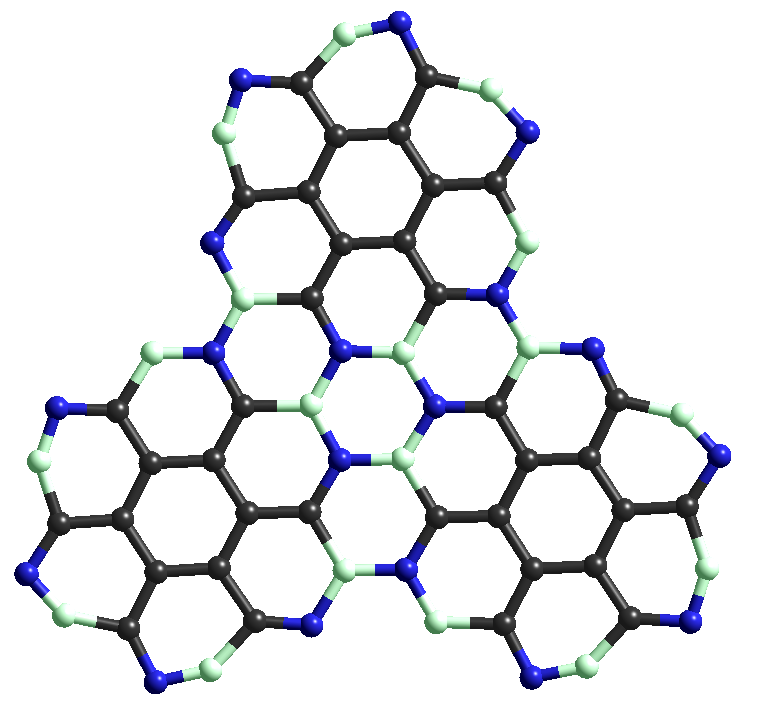}
  \caption{Three assembled coronene-like graphene blocks.}
  \label{fig:additional-view-of-coronene-like-graphene-blocks}
\end{figure}

Figure~\ref{fig:additional-view-of-coronene-like-graphene-blocks} shows an additional view of coronene-like graphene blocks.

\subsubsection{Decomposition into
parallelograms}\label{decomposition-into-parallelograms}

\begin{figure}[htbp]
  \centering
  \hypertarget{fig:070-picture-1}{}%
  \includegraphics[width=4.8255in,height=0.72\textheight,keepaspectratio]{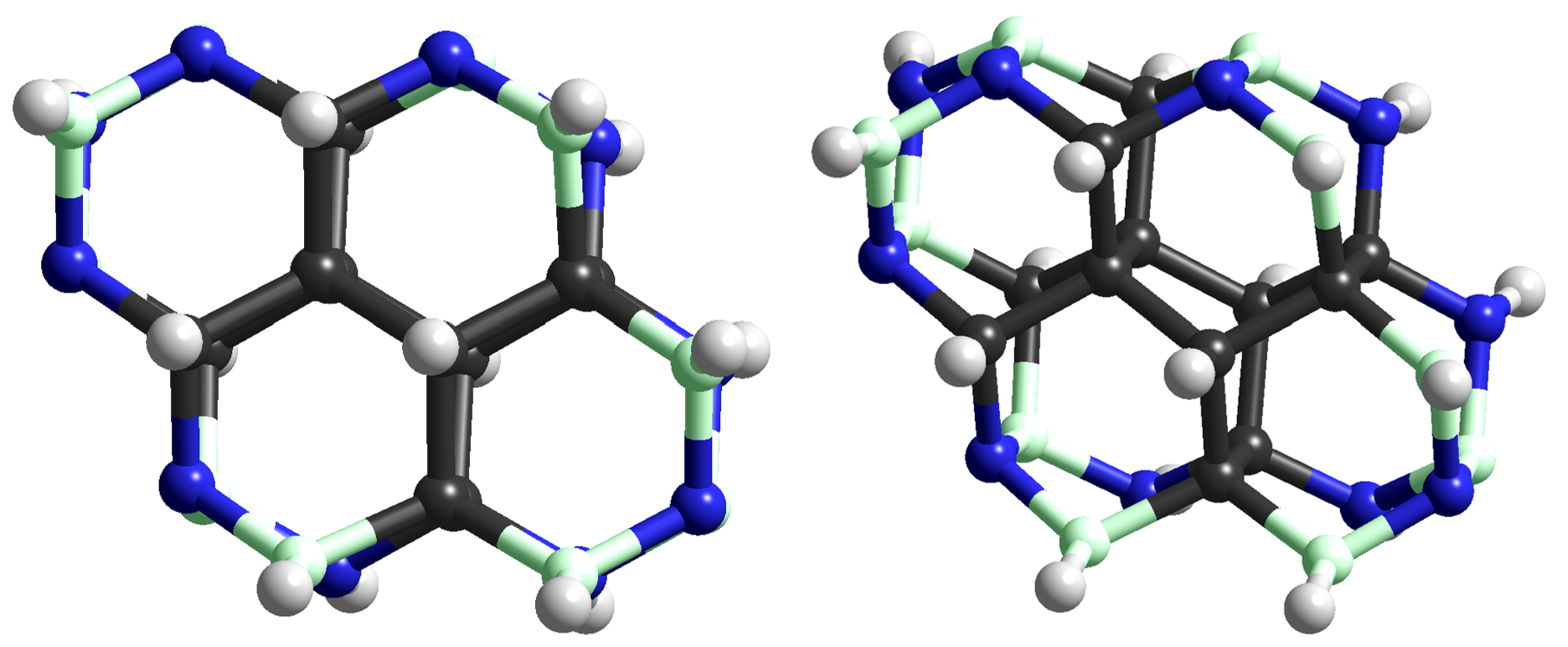}
  \caption{Parallelogram building block with a carbon core.}
  \label{fig:parallelogram-building-block-with-a-carbon-core}
\end{figure}

Hexagonal blocks are not the smallest blocks linked by dipolar bonds
that can tile the plane in a hexagonal pattern. The block in
Figure~\ref{fig:parallelogram-building-block-with-a-carbon-core} can tile
the plane like parallelograms can tile the plane.

The core of this block is again carbon
(Figure~\ref{fig:parallelogram-building-block-with-a-carbon-core}).
AM1 predicts it will be stable
in vacuum. Synthesis in solution might be challenging. Mechanosynthesis
should be feasible. This block has 48 atoms: 12 C, 10 B, 10 N, and 16 H.

\begin{figure}[htbp]
  \centering
  \hypertarget{fig:071-picture-17}{}%
  \includegraphics[width=3.4757in,height=0.72\textheight,keepaspectratio]{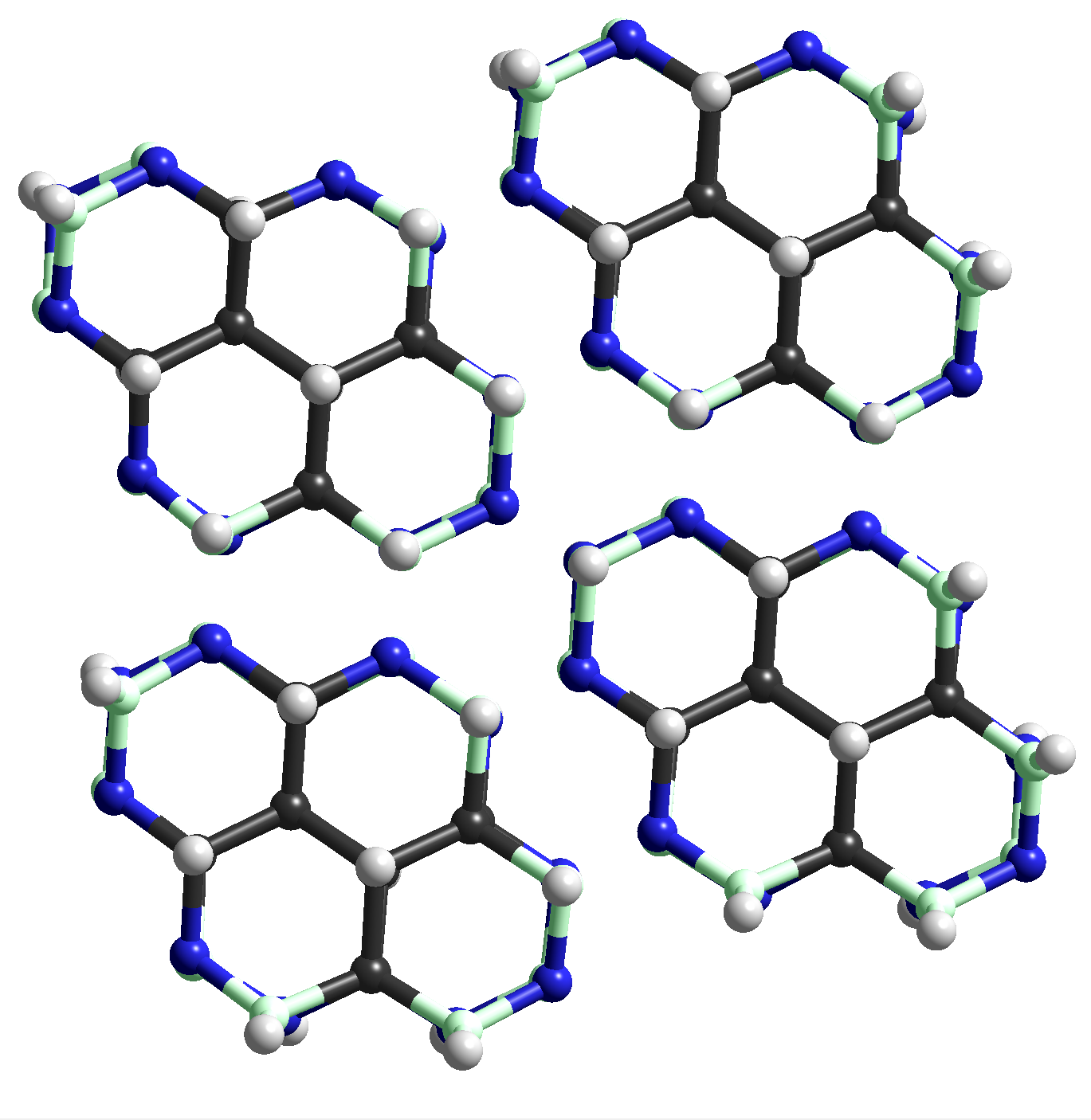}
  \caption{Four parallelogram blocks arranged for assembly.}
  \label{fig:four-parallelogram-blocks-arranged-for-assembly}
\end{figure}

If we arrange four such blocks so that they can be assembled by dipolar
bonds, we get the arrangement in Figure~\ref{fig:four-parallelogram-blocks-arranged-for-assembly}.

\begin{figure}[htbp]
  \centering
  \hypertarget{fig:072-picture-18}{}%
  \includegraphics[width=2.6812in,height=0.72\textheight,keepaspectratio]{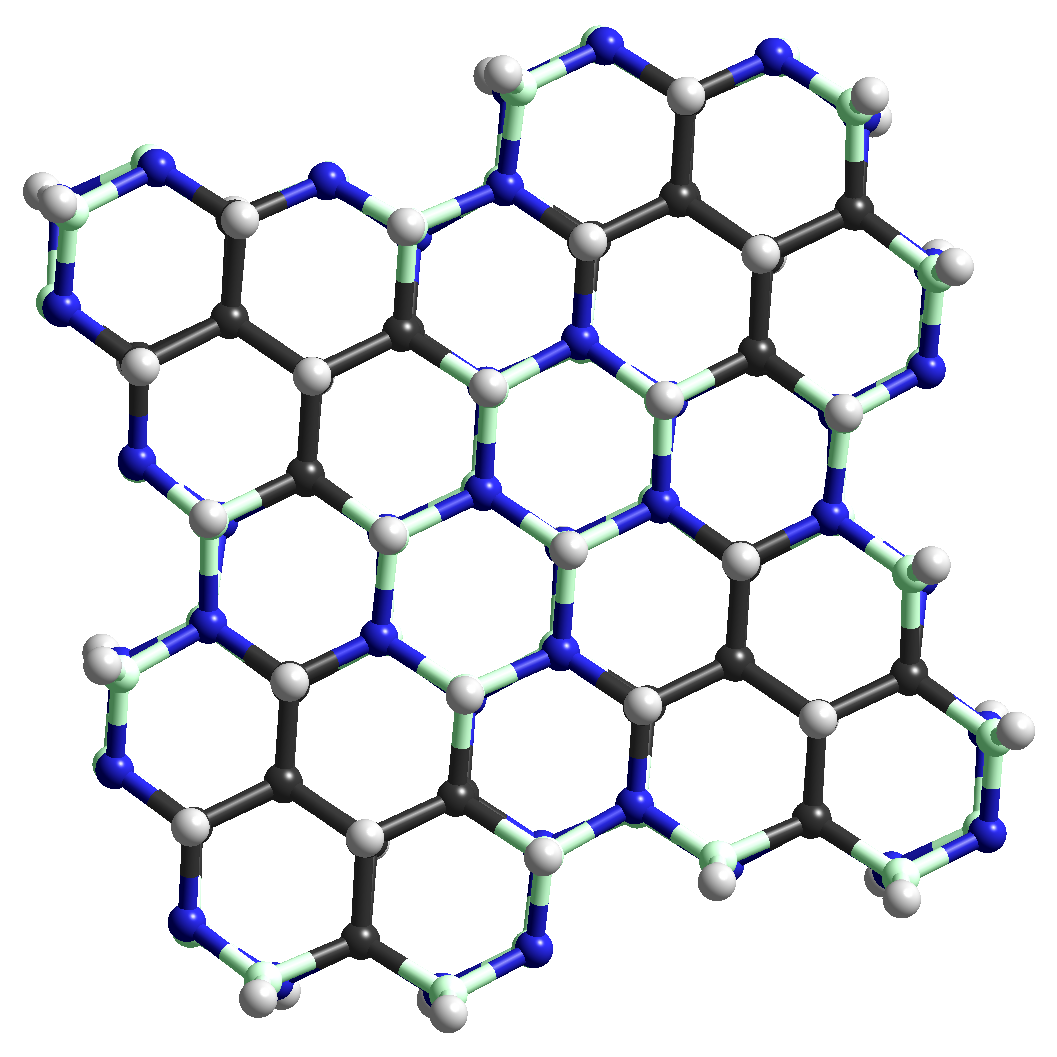}
  \caption{Four parallelogram blocks assembled with dipolar bonds.}
  \label{fig:four-parallelogram-blocks-assembled-with-dipolar-bonds}
\end{figure}

We can then assemble the four blocks using only dipolar bonds, producing
the assembly in Figure~\ref{fig:four-parallelogram-blocks-assembled-with-dipolar-bonds}.

Again, we anticipate the barrier to assembly will be negligible 
(Figure~\ref{fig:four-parallelogram-blocks-assembled-with-dipolar-bonds}). Having
shown how four such blocks can be assembled, it should be clear that
this block can tile the plane, and that this tiling should be able to
prevent passage of gas or liquid unless the tiling itself is physically
disrupted by, for example, high temperature or very reactive chemicals.

Again, further research is required.

\subsubsection{Decomposition into graphene
parallelograms}\label{decomposition-into-graphene-parallelograms}

\begin{figure}[htbp]
  \centering
  \hypertarget{fig:073-picture-43}{}%
  \includegraphics[width=2.9333in,height=0.72\textheight,keepaspectratio]{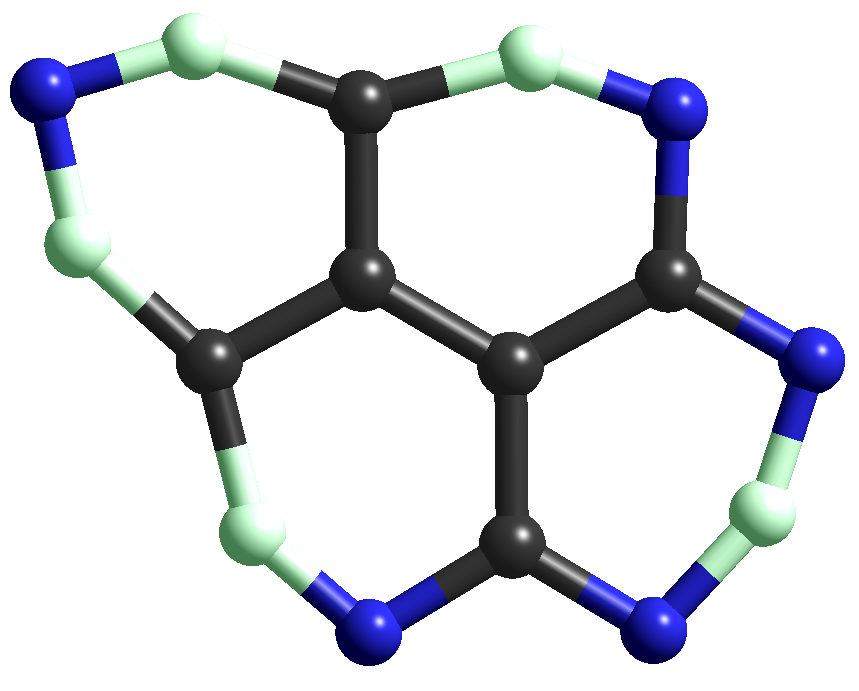}
  \caption{Graphene parallelogram building block.}
  \label{fig:graphene-parallelogram-building-block}
\end{figure}

Similar arguments can be applied to the graphene analog of the preceding
block (Figure~\ref{fig:graphene-parallelogram-building-block}).

\begin{figure}[htbp]
  \centering
  \hypertarget{fig:074-picture-42}{}%
  \includegraphics[width=2.7083in,height=0.72\textheight,keepaspectratio]{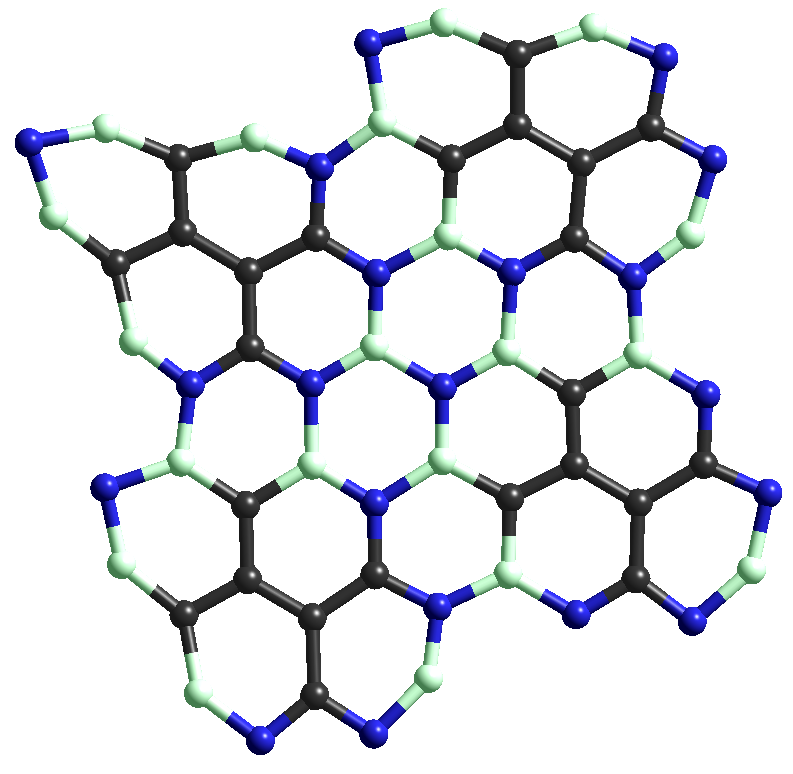}
  \caption{Assembly of graphene parallelogram blocks.}
  \label{fig:assembly-of-graphene-parallelogram-blocks}
\end{figure}

Figure~\ref{fig:assembly-of-graphene-parallelogram-blocks} shows an assembly of graphene parallelogram blocks.

\subsubsection{Decomposition into H-stabilized BN
blocks}\label{decomposition-into-h-stabilized-bn-blocks}

\begin{figure}[htbp]
  \centering
  \hypertarget{fig:075-picture-35}{}%
  \includegraphics[width=2.1736in,height=0.72\textheight,keepaspectratio]{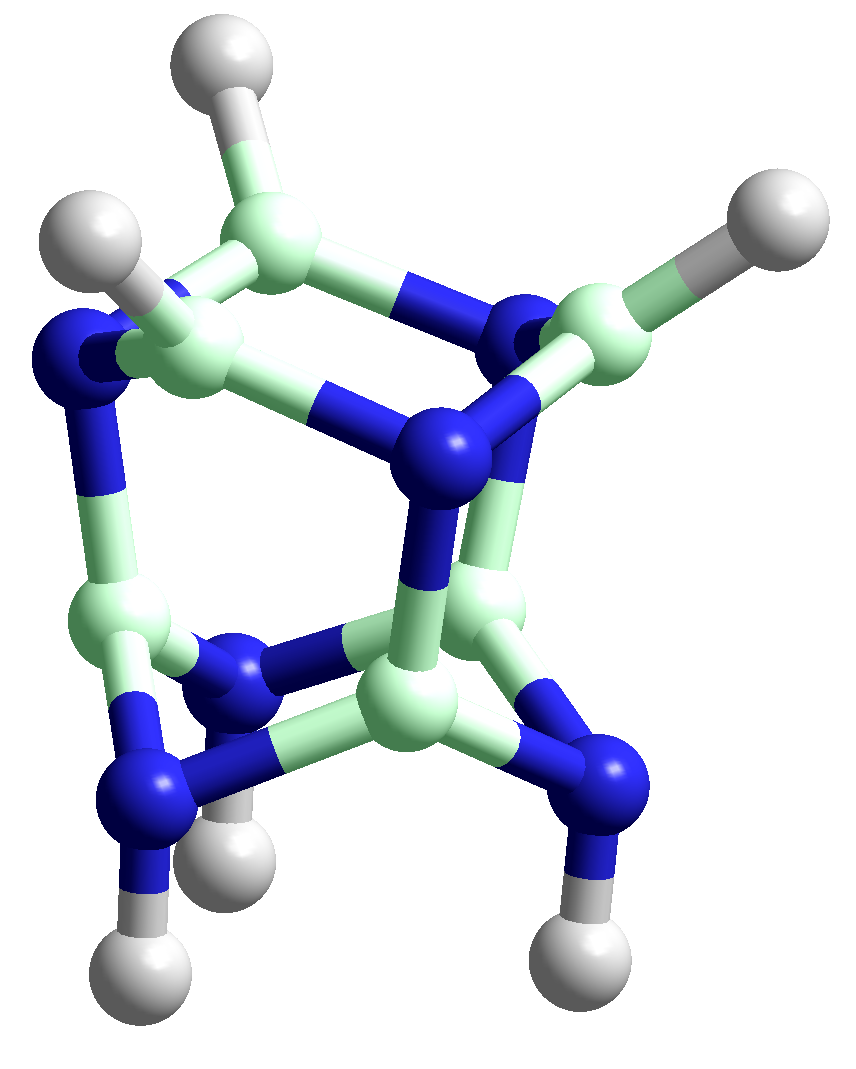}
  \caption{Hydrogen-stabilized boron nitride building block.}
  \label{fig:hydrogen-stabilized-boron-nitride-building-block}
\end{figure}

The previous blocks used a carbon core to provide stability and surface
borons and nitrogens to allow assembly with dipolar bonds. In a pure BN
block we eliminate carbon and use only boron and nitrogen. The stability
of the isolated blocks is less certain and will require more analysis.
However, if blocks are to be manufactured by the fabricator using
mechanosynthesis, which in this design takes place in vacuum, then we
should review blocks that theoretically should be stable in vacuum and
might lend themselves to assembly in vacuum. \hyperref[glossary:wurtzite-boron-nitride]{Wurtzite boron nitride} (w-BN), the boron nitride analog of hexagonal
diamond, has basal \((0001)\) surfaces analogous to the \((111)\) surfaces
of cubic diamond, but with different stacking. Calculations support
hydrogen termination as a means of stabilizing cubic BN \((111)\) surfaces
\cite{Ruuska2007CBN}. By analogy, hydrogen termination might stabilize
the corresponding \((0001)\) surfaces of w-BN blocks such as that in
Figure~\ref{fig:hydrogen-stabilized-boron-nitride-building-block}.
The stability of this particular block in vacuum requires further analysis.

\begin{figure}[htbp]
  \centering
  \hypertarget{fig:076-picture-1}{}%
  \includegraphics[width=3.5397in,height=0.72\textheight,keepaspectratio]{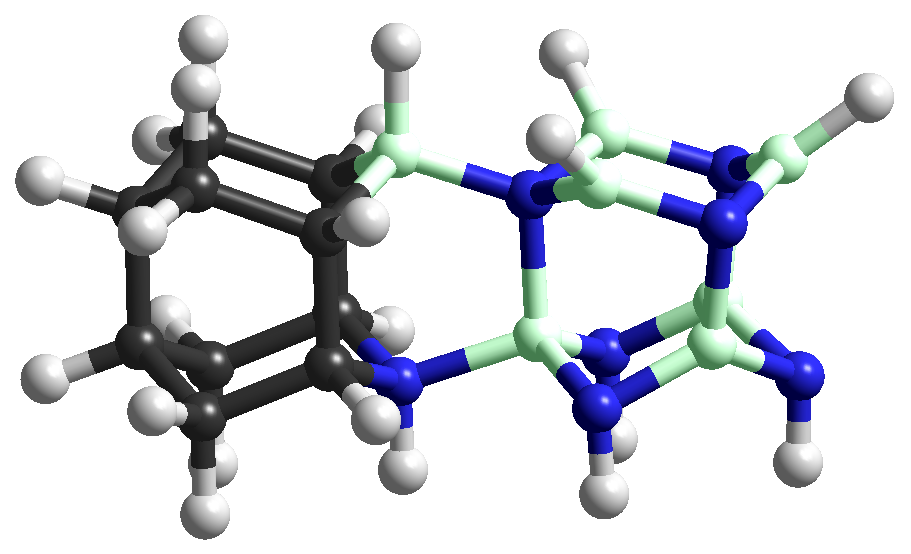}
  \caption{Adamantane gripper holding a boron nitride block.
    The adamantane gripper is on the left, the gripped block is on the
right. The adamantane gripper on the left would have to be extended to
include the handle, which is not shown in this model.}
  \label{fig:adamantane-gripper-holding-a-boron-nitride-block}
\end{figure}

Individual blocks could be gripped by an adamantane gripper which had a
boron and a nitrogen, allowing it to form two dipolar bonds with such a
block, as shown in Figure~\ref{fig:adamantane-gripper-holding-a-boron-nitride-block}.

\subsubsection{Decomposition into w-BN
blocks}\label{decomposition-into-w-bn-blocks}

\begin{figure}[htbp]
  \centering
  \hypertarget{fig:077-picture-1}{}%
  \includegraphics[width=1.7607in,height=0.72\textheight,keepaspectratio]{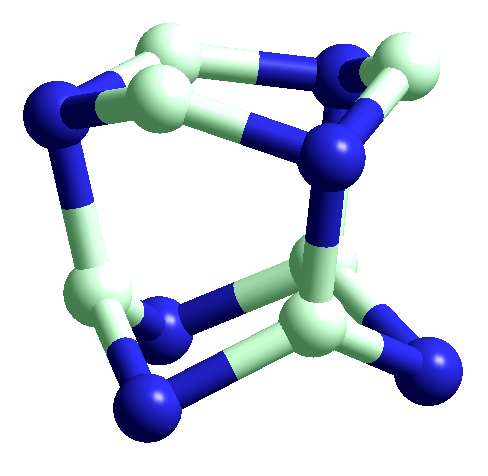}
  \caption{Minimal wurtzite boron nitride block.}
  \label{fig:minimal-wurtzite-boron-nitride-block}
\end{figure}

HyperChem's implementation of AM1 predicts that the minimal w-BN
``block'' in Figure~\ref{fig:minimal-wurtzite-boron-nitride-block} is unstable
(has an imaginary vibrational frequency).

\begin{figure}[htbp]
  \centering
  \hypertarget{fig:078-picture-1}{}%
  \includegraphics[width=2.9826in,height=0.72\textheight,keepaspectratio]{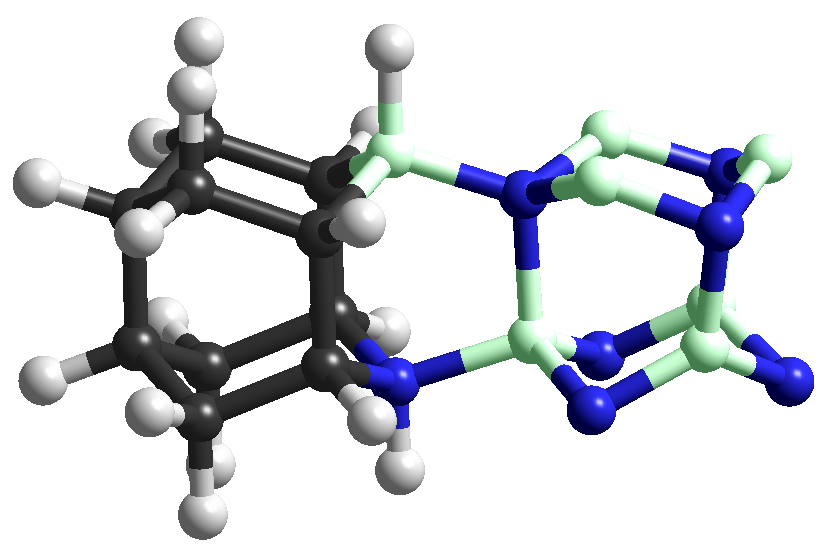}
  \caption{Minimal wurtzite boron nitride block held by a gripper.}
  \label{fig:minimal-wurtzite-boron-nitride-block-held-by-a-gripper}
\end{figure}

Interestingly, HyperChem's AM1 predicts that the molecular structure in
Figure~\ref{fig:minimal-wurtzite-boron-nitride-block-held-by-a-gripper},
corresponding to that same ``block'' held by a gripper,
\emph{\textbf{is}} stable (has all positive vibrational frequencies) in
vacuum.

\begin{figure}[htbp]
  \centering
  \hypertarget{fig:079-picture-1}{}%
  \includegraphics[width=1.5397in,height=0.72\textheight,keepaspectratio]{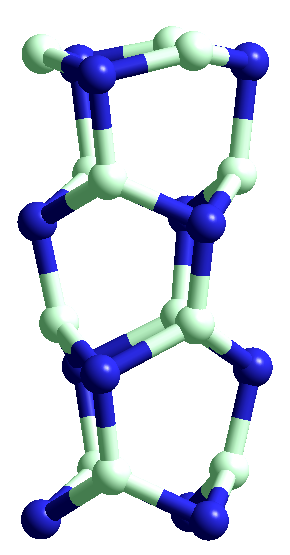}
  \caption{Two fused minimal wurtzite boron nitride blocks.}
  \label{fig:two-fused-minimal-wurtzite-boron-nitride-blocks}
\end{figure}

Fusing two such minimal w-BN blocks produces the structure in
Figure~\ref{fig:two-fused-minimal-wurtzite-boron-nitride-blocks}.

This not-quite-minimal piece of w-BN is, according to HyperChem's
implementation of AM1, stable (has all positive vibrational frequencies)
in vacuum (Figure~\ref{fig:two-fused-minimal-wurtzite-boron-nitride-blocks}).

This suggests a possible strategy for synthesizing w-BN in a wide
variety of shapes using mechanosynthesis. Use minimal blocks of w-BN
that are stable when held by a gripper and fuse them into larger w-BN
assemblies that can maintain their stability once fused into the larger
structure.

\begin{figure}[htbp]
  \centering
  \hypertarget{fig:080-picture-38}{}%
  \includegraphics[width=1.54in,height=0.72\textheight,keepaspectratio]{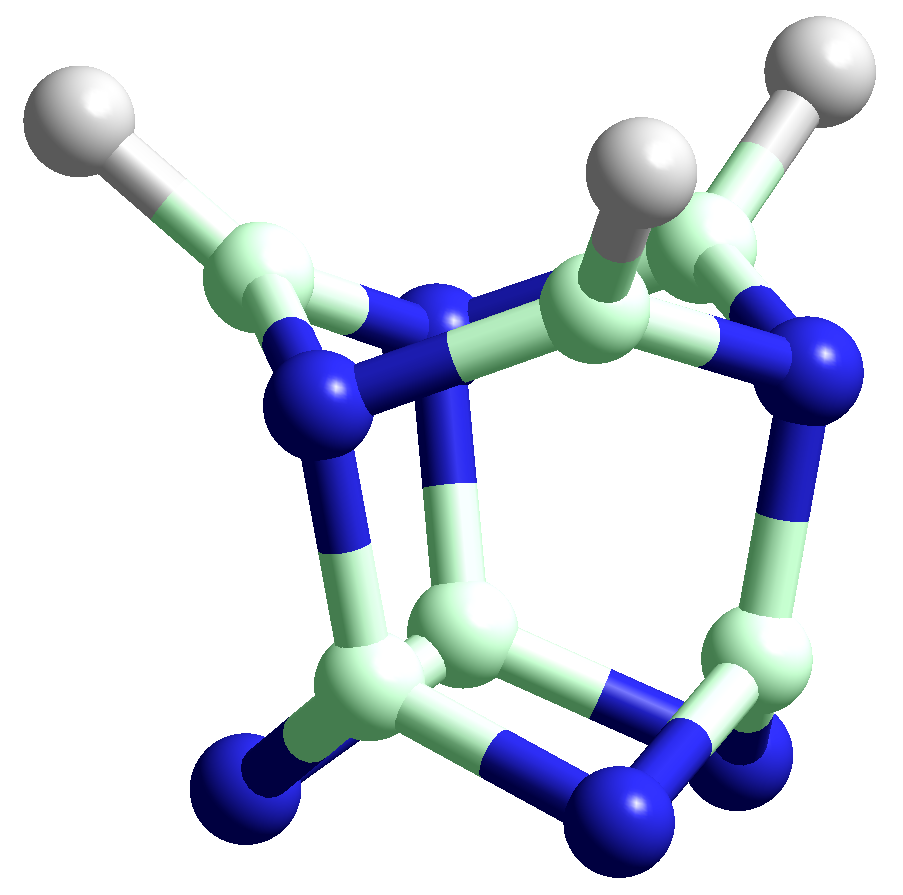}
  \caption{Wurtzite boron nitride block with a hydrogen-passivated surface.
    HyperChem's AM1 predicts this structure is stable.}
  \label{fig:wurtzite-boron-nitride-block-with-a-hydrogen-passivated-surface}
\end{figure}

Possible instability of the w-BN \((0001)\) surface might also be addressed
by using blocks that are H-passivated on one surface, such as the block in
Figure~\ref{fig:wurtzite-boron-nitride-block-with-a-hydrogen-passivated-surface}.

\begin{figure}[htbp]
  \centering
  \hypertarget{fig:081-picture-1}{}%
  \includegraphics[width=2.8402in,height=0.72\textheight,keepaspectratio]{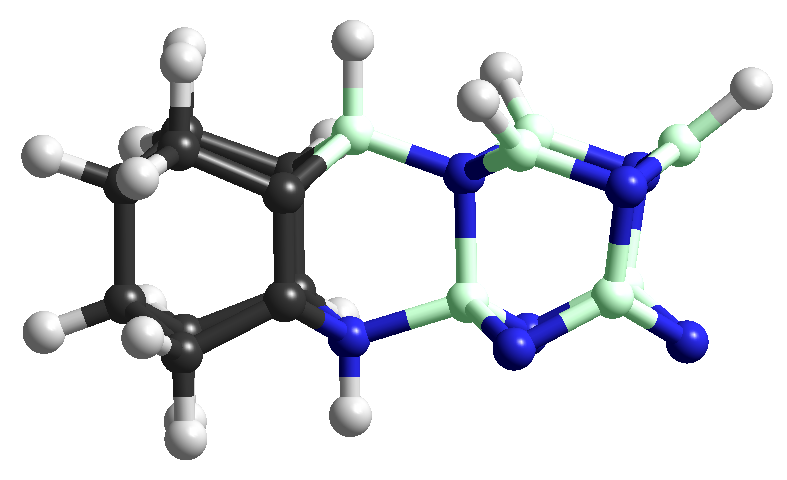}
  \caption{Gripper holding a hydrogen-passivated wurtzite boron nitride block.
    HyperChem's AM1 predicts this structure is stable.}
  \label{fig:gripper-holding-a-hydrogen-passivated-wurtzite-boron-nitride-block}
\end{figure}

This block can then be held by a gripper, as shown in Figure~\ref{fig:gripper-holding-a-hydrogen-passivated-wurtzite-boron-nitride-block}.

\begin{figure}[htbp]
  \centering
  \hypertarget{fig:082-picture-1}{}%
  \includegraphics[width=4.0426in,height=0.72\textheight,keepaspectratio]{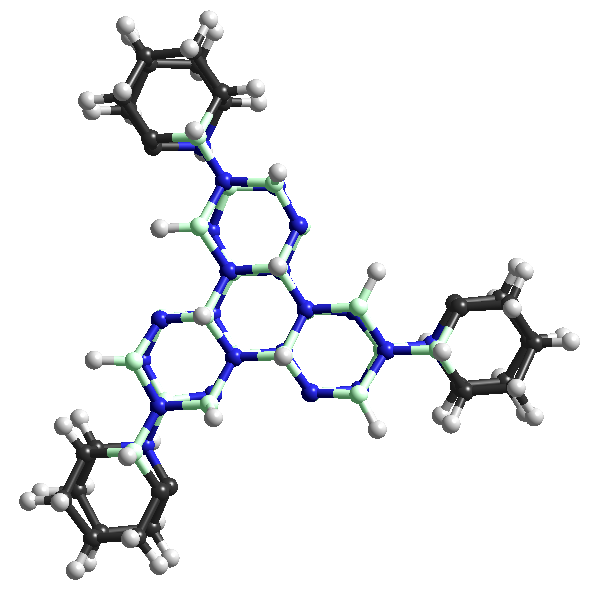}
  \caption{Assembly of wurtzite boron nitride blocks using three tools.}
  \label{fig:assembly-of-wurtzite-boron-nitride-blocks-using-three-tools}
\end{figure}

The gripped block in Figure~\ref{fig:gripper-holding-a-hydrogen-passivated-wurtzite-boron-nitride-block}
illustrates how three grippers could hold and position blocks during
assembly, as shown in
Figure~\ref{fig:assembly-of-wurtzite-boron-nitride-blocks-using-three-tools}.

\begin{figure}[htbp]
  \centering
  \hypertarget{fig:083-picture-1}{}%
  \includegraphics[width=2.1576in,height=0.72\textheight,keepaspectratio]{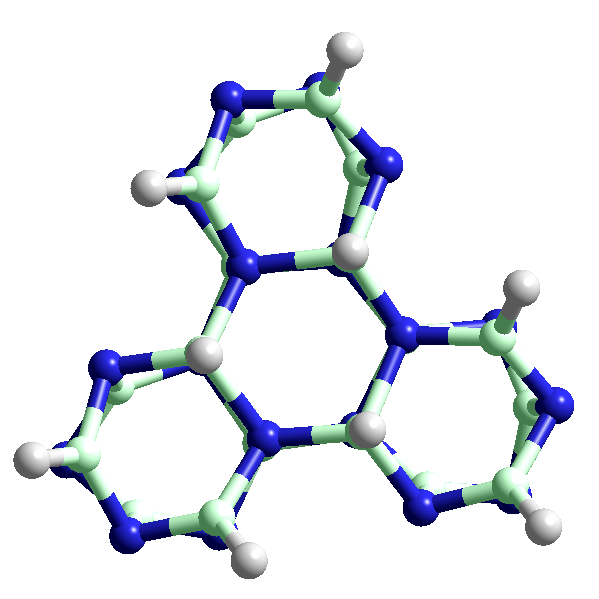}
  \caption{Wurtzite boron nitride assembly after removal of the tools.
    HyperChem's AM1 predicts this structure is stable.}
  \label{fig:wurtzite-boron-nitride-assembly-after-removal-of-the-tools}
\end{figure}

Removing the tools leaves the assembly shown in Figure~\ref{fig:wurtzite-boron-nitride-assembly-after-removal-of-the-tools}.

Clearly, further research on what w-BN and cubic boron nitride (c-BN) structures can be built,
and what tools can be used to build them, is needed. AM1 is used here to
provide only a preliminary assessment of the possibilities.

\subsubsection{Decomposition into h-BN
blocks}\label{decomposition-into-h-bn-blocks}

\begin{figure}[htbp]
  \centering
  \hypertarget{fig:084-picture-44}{}%
  \includegraphics[width=1.75in,height=0.72\textheight,keepaspectratio]{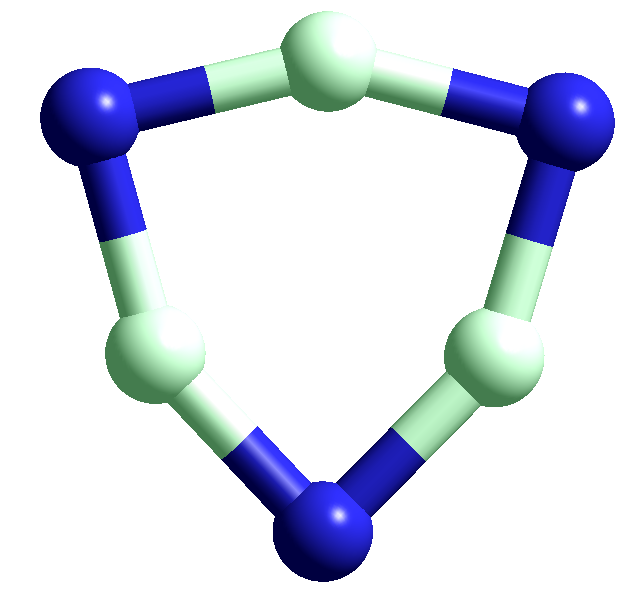}
  \caption{Minimal hexagonal boron nitride building block.}
  \label{fig:minimal-hexagonal-boron-nitride-building-block}
\end{figure}

Figure~\ref{fig:minimal-hexagonal-boron-nitride-building-block} shows the
simplest h-BN block.

\begin{figure}[htbp]
  \centering
  \hypertarget{fig:085-picture-41}{}%
  \includegraphics[width=4.5937in,height=0.72\textheight,keepaspectratio]{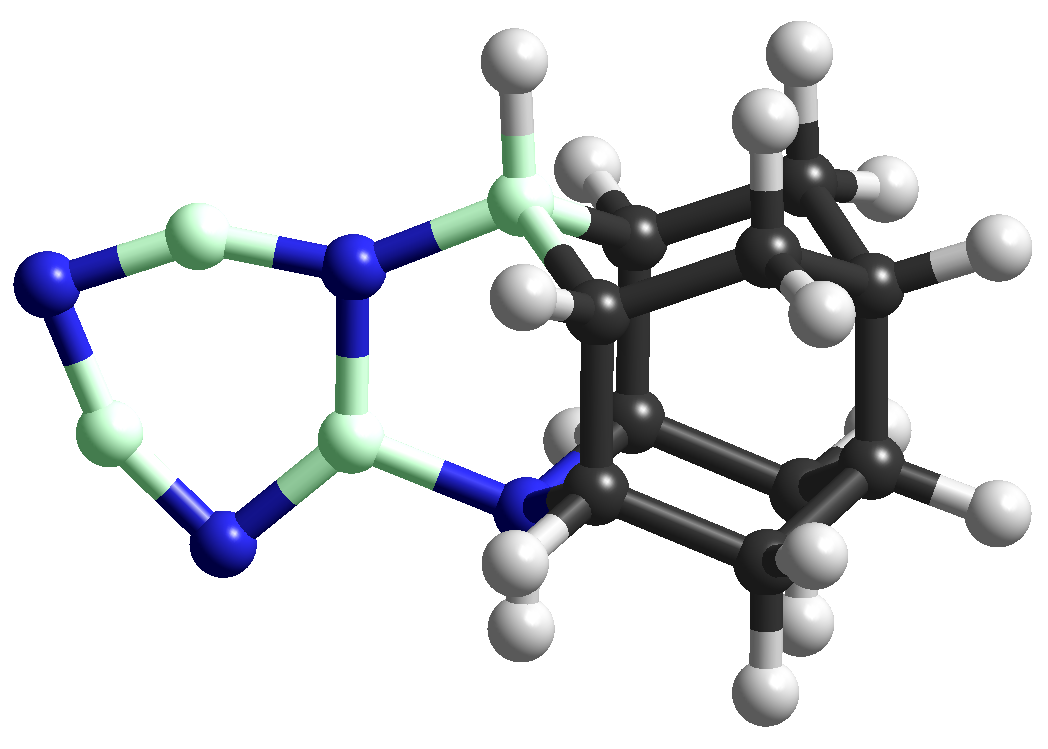}
  \caption{Gripper holding a hexagonal boron nitride block.}
  \label{fig:gripper-holding-a-hexagonal-boron-nitride-block}
\end{figure}

If we attach this block to a gripper (without the handle) we get the structure in Figure~\ref{fig:gripper-holding-a-hexagonal-boron-nitride-block}.

\begin{figure}[htbp]
  \centering
  \hypertarget{fig:086-picture-46}{}%
  \includegraphics[width=2.2604in,height=0.72\textheight,keepaspectratio]{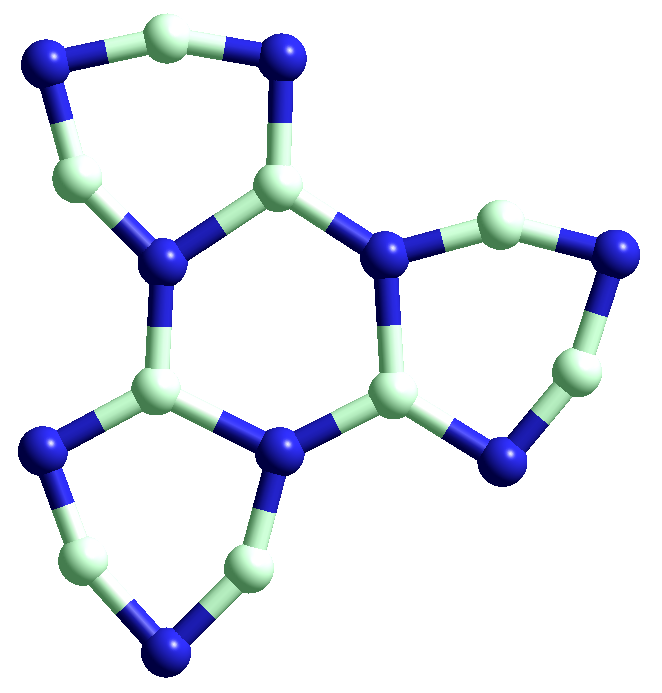}
  \caption{Three fused hexagonal boron nitride blocks.}
  \label{fig:three-fused-hexagonal-boron-nitride-blocks}
\end{figure}

When three minimal h-BN blocks are fused together, we get the structure in Figure~\ref{fig:three-fused-hexagonal-boron-nitride-blocks}.

HyperChem's AM1 also predicts that the three-block assembly is stable (Figure~\ref{fig:three-fused-hexagonal-boron-nitride-blocks}).

\begin{figure}[htbp]
  \centering
  \hypertarget{fig:087-picture-45}{}%
  \includegraphics[width=2.6458in,height=0.72\textheight,keepaspectratio]{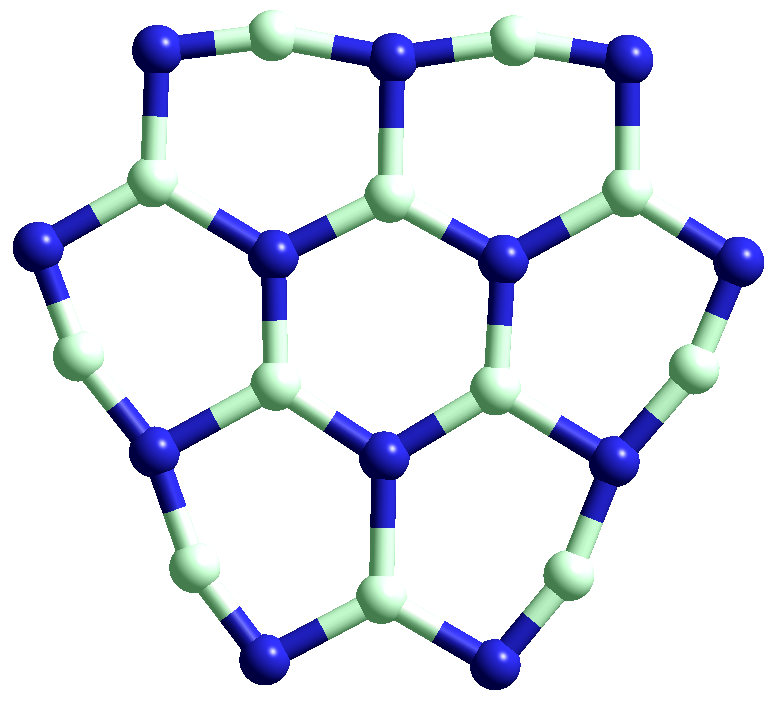}
  \caption{Hexagonal boron nitride analog of \hyperref[glossary:coronene]{coronene}.}
  \label{fig:hexagonal-boron-nitride-analog-of-coronene}
\end{figure}

HyperChem's AM1 predicts the coronene analog will also be stable
(Figure~\ref{fig:hexagonal-boron-nitride-analog-of-coronene}).

Because sheets of h-BN can be important components in comb drives, it
would be highly desirable to find stable h-BN blocks that could be
assembled into larger sheets of h-BN suitable for use in such comb
drives. See \hyperref[differential-comb-drives]{Differential comb
drives (Section~\ref*{differential-comb-drives})}.

Ideally, such a set of h-BN blocks would (1) be stable at the relevant
operating temperature in UHV and (2) be assemblable into larger h-BN sheets. While some purely B and N blocks would be
needed to assemble sheets of h-BN, blocks that were H passivated on at
least some edges would be needed to assemble an H-passivated h-BN sheet.

Should the simplest h-BN block in Figure~\ref{fig:minimal-hexagonal-boron-nitride-building-block} prove stable at some suitable
temperature in UHV and be amenable to handling by a gripper, and should certain
basic assembly operations prove feasible, then large sheets of h-BN
could be made by mechanosynthesis. Further research on this possibility
seems appropriate.

\subsubsection{A shell without interblock chemical bonds}\label{a-shell-using-no-bonds}

\begin{figure}[htbp]
  \centering
  \hypertarget{fig:088-picture-1033336634}{}%
  \includegraphics[width=4.875in,height=0.72\textheight,keepaspectratio]{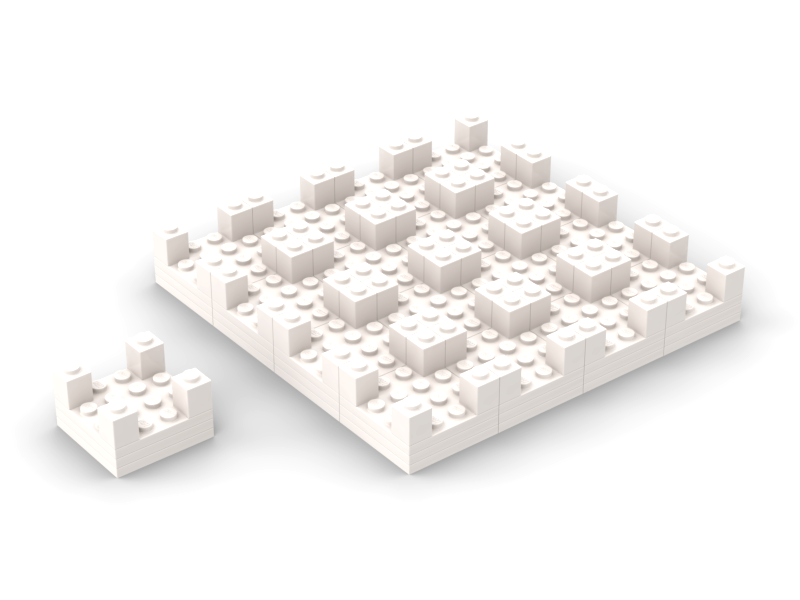}
  \caption{LEGO model of flat plates and their planar tiling.}
  \label{fig:lego-model-of-flat-plates-and-their-planar-tiling}
\end{figure}

\begin{figure}[htbp]
  \centering
  \hypertarget{fig:089-picture-1974981459}{}%
  \includegraphics[width=4.875in,height=0.72\textheight,keepaspectratio]{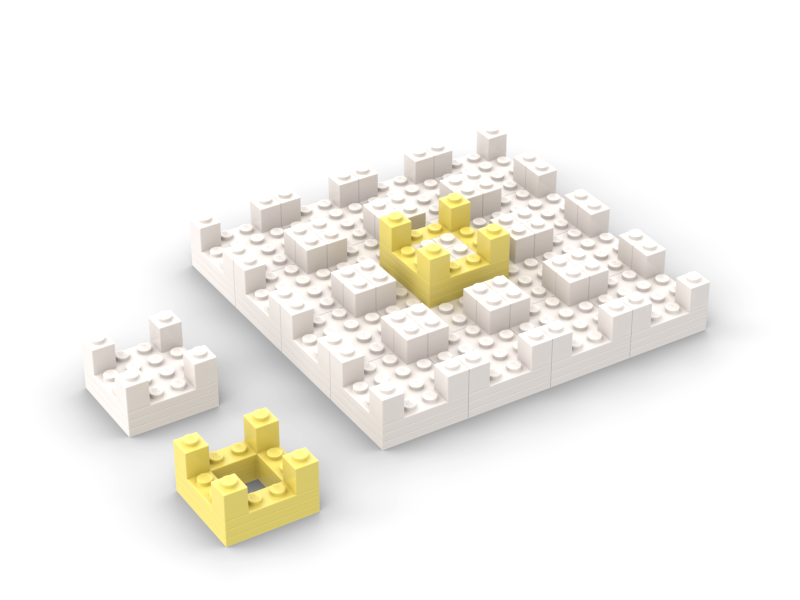}
  \caption{Ring plate joining four adjacent flat plates.}
  \label{fig:ring-plate-joining-four-adjacent-flat-plates}
\end{figure}

\begin{figure}[htbp]
  \centering
  \hypertarget{fig:090-picture-949760070}{}%
  \includegraphics[width=4.875in,height=0.72\textheight,keepaspectratio]{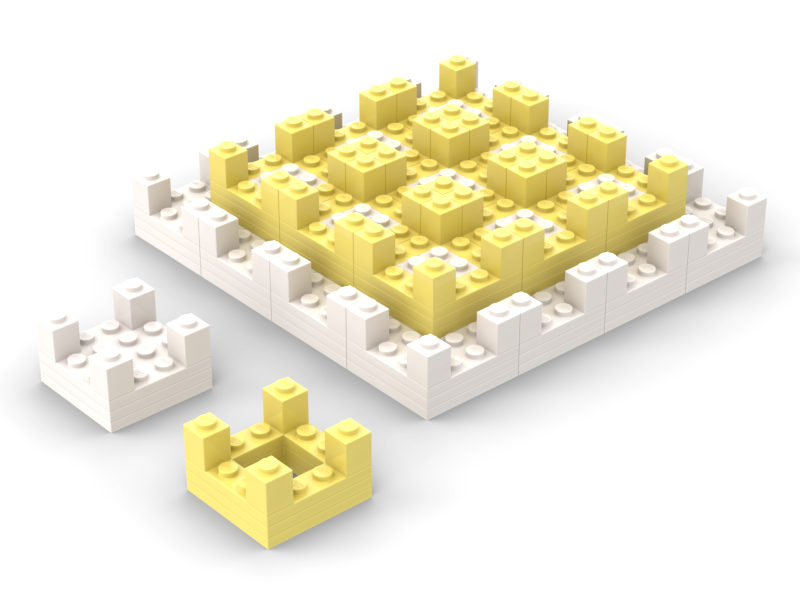}
  \caption{Ring plates securing a plane of flat plates.}
  \label{fig:ring-plates-securing-a-plane-of-flat-plates}
\end{figure}

\begin{figure}[htbp]
  \centering
  \hypertarget{fig:091-picture-649630836}{}%
  \includegraphics[width=4.875in,height=0.72\textheight,keepaspectratio]{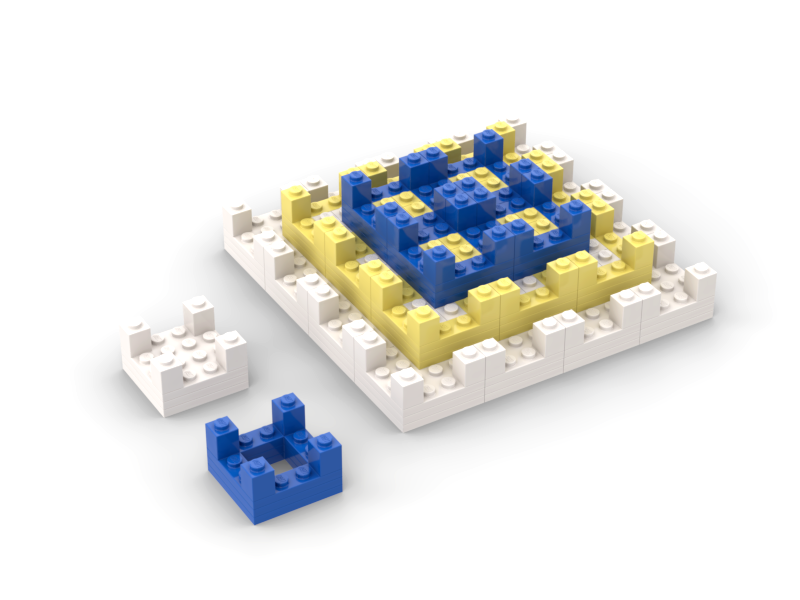}
  \caption{Two layers of ring plates stabilizing the underlying plates.}
  \label{fig:two-layers-of-ring-plates-stabilizing-the-underlying-plates}
\end{figure}

A possible design for a set of blocks without interblock chemical bonds
might be based on the conceptual LEGO models in
Figures~\ref{fig:lego-model-of-flat-plates-and-their-planar-tiling}--\ref{fig:two-layers-of-ring-plates-stabilizing-the-underlying-plates}.

The first building block, shown in Figure~\ref{fig:lego-model-of-flat-plates-and-their-planar-tiling}, left panel, is a flat plate with four
posts. These plates can tile a plane, shown in Figure~\ref{fig:lego-model-of-flat-plates-and-their-planar-tiling}, right panel. Note that four
posts from four adjacent plates form a 2\(\times\)2 cluster on the surface of the
tiling.

We can now create a second building block, shown in yellow in Figure~\ref{fig:ring-plate-joining-four-adjacent-flat-plates}, which
we might call a "ring plate" because it has a hole in the center which
forms a ring around the 2\(\times\)2 cluster created by the four posts from four
adjacent flat plates. Again, the ring plate has four posts. The image in Figure~\ref{fig:ring-plate-joining-four-adjacent-flat-plates} shows, on the left, a ring plate in isolation and, on the right, a single ring
plate ringing a 2\(\times\)2 cluster of posts, holding the four flat plates
together. Note that AP Blocks based on this motif would be held together
by van der Waals forces: the ring plate would be held in place by its
attraction to the four flat plates beneath it, and the four flat plates
would be held together both by van der Waals forces, and also by the
ring plate holding the four posts from the four flat plates together.

Add more ring plates to the surface of the plane of flat plates, holding
the flat plates together (Figure~\ref{fig:ring-plates-securing-a-plane-of-flat-plates}).

We can hold the first layer of ring plates together by adding a second
layer of ring plates
(Figure~\ref{fig:two-layers-of-ring-plates-stabilizing-the-underlying-plates}).
The yellow and blue ring plates are identical in design; the color difference is used simply to clarify the fact that
there is now an additional layer of ring plates added on top of the
first layer. Additional layers can be added, as might prove useful in
stabilizing the structure. The entire structure relies only on van der
Waals forces.

Note that the bumps on the LEGO bricks would not be present or used on
the blocks derived from this concept, and are present only because the
software used to generate these images adds them (Figure~\ref{fig:two-layers-of-ring-plates-stabilizing-the-underlying-plates}).

This planar structure can be extended in X and Y as far as might be
desired (Figure~\ref{fig:two-layers-of-ring-plates-stabilizing-the-underlying-plates}). Joining two such planar structures at a 90-degree corner will
require the design of a few additional custom blocks.

The flat plates are characterized by a height H (not including the
post), an X and Y size, and a post X and Y size: PX and PY. The height
of the post above the flat plate is also H, making the total height of
the plate plus post 2H. That is, the flat plates are characterized by
five numbers: H, X, Y, PX, and PY.

The ring plates also have a ring, characterized by an X and Y dimension
RX and RY, as well as the dimensions of the flat plate. Each ring plate
is characterized by seven numbers: H, X, Y, PX, PY, RX, and RY.

By adjusting the different dimensions and using the three types of
diamondoid blocks that have regular rectangular edges (with surface
orientations \((100),\ (010),\ (001)\),
\((110),\ (\bar{1}10),\ (001)\), and \((111),\ (\bar{1}10),\ (11\bar{2})\)) as the basis for our design,
we obtain a large set of flat plates and ring plates that we might
explore. We could extend the design space, but this range should suffice
for now. The impact of these parameters on the van der Waals forces, and
the consequences for the structural integrity and permeability of the
resulting wall, can reasonably be investigated. It seems likely that
walls that are sufficiently leakproof to reasonable feedstock solutions
can be found without unreasonable effort.

\subsubsection{On the relative merits of B-N bonds versus C-C
bonds}\label{on-the-relative-merits-of-b-n-bonds-versus-c-c-bonds}

The diamond \((110)\) surface is stable with respect to reconstruction. Fusing
two such stable surfaces on two AP Blocks might be a more desirable
alternative to the use of B-N dipolar bonds. Two such fused AP Blocks
would form a stronger and more rigid connection between the two AP
Blocks, as fusion allows the diamond crystal structure to continue, without
interruption, across the assembly interface. On the other hand, there
are some arguments against this. We consider the pros and cons of the
two approaches. Note that the comments here could be extended to include
oxygen and possibly a few other elements.

Favoring the B-N bonds would be the following:

Firstly, correctly fusing two \((110)\) diamond surfaces requires greater
positional accuracy. Misalignment along the trough by over 125 pm (half
of the \(\sim\)250 pm distance between carbon atoms) would place
each carbon radical more than halfway towards the next carbon radical,
thereby likely causing it to bond to the wrong carbon atom. In a simplified registration argument, alternating B and N
atoms along the trough doubles the complementary repeat distance from
approximately 250 pm to 500 pm. A shift of 250 pm aligns N with N and
B with B, preventing the intended dipolar bonds. The halfway threshold
for sliding into the next complementary potential well is thus about
250 pm, rather than the approximately 125 pm for carbon. This is a
registration argument, not a calculated potential energy surface or a
validated positional tolerance. By using a random placement
of B and N atoms on a surface, it should be possible to effectively
prevent two AP Blocks from bonding at all unless they are in perfect
alignment, using an approach that more closely resembles self-assembly
in solution than positional assembly in vacuum. Random assignment does
have the drawback that N-N and B-B bonds would be present on the
resulting surfaces, reducing stability.

Secondly, disassembling two AP Blocks held together with dipolar B-N
bonds should be feasible, allowing the correction of errors. The value
of this depends, of course, on both the error rate and the cost of
errors. If errors are sufficiently infrequent, then this is of little
value. Alternatively, if errors occur with some frequency, but are of
little consequence, then this would also be of little value. An example
of the latter might be if we used fusion of AP Blocks to build small
assemblies that could be tested for correctness. If the small assembly
failed the test, the whole assembly could be discarded at little cost.
On the other hand, if a large structure that could not be discarded was
being assembled, such as a feedstock transport system inside an
ultra-high vacuum, then a single leak might be catastrophic and the
inability to remove a fused piece placed in error might have a very high
cost. In such a case, the use of dipolar B-N bonds that allowed easy
removal of a piece placed in error would have high value.

Thirdly, the use of B and N allows the stabilization of the \((111)\) surface,
which reconstructs if the surface is purely unpassivated carbon. If B
and N atoms are appropriately placed on this surface, it can be quite
stable and not reconstruct. It would likely be easier to design stable
surfaces and small AP Blocks (which are mostly surface) if we allow the
inclusion of B and N in their design. If we do not allow either B or N,
the \((111)\) surface would have to be stabilized by hydrogen passivation.

Favoring the use of fused surfaces would be the following:

Firstly, C-C bonds are much stronger than dipolar B-N bonds. The force required to break a dipolar B-N bond is
smaller than that required to break a C-C bond.

Secondly, the surface area required to bond two AP Blocks together with
similar strength should be smaller, leading, possibly, to smaller AP
Blocks.

Third, a C–C bond is stiffer than a dipolar B-N bond, though this
argument is not as compelling as the first. The tensile strength of a
chain is limited by the strength of its weakest link. On the other hand,
the stiffness of that chain in tension is moderately dependent on a weaker link. For example, in an eleven-link chain, making one link 20\% as stiff as each of the other ten reduces the chain stiffness by about 27\% relative to eleven equally stiff links.

Fourthly, the inclusion of B and N complicates many system issues,
including the need to develop appropriate molecular tools, reaction
sequences for B and N, feedstock molecules, metabolic sequences, and the
like.

\textbf{Summary}

The general heuristic applied to cuts along the \(\{111\}\) and \(\{110\}\) planes
relies on replacing carbon atoms with boron, nitrogen or oxygen atoms in
such a fashion that small blocks are cut out from a larger block of
diamond, these small blocks having facing surfaces that have
complementary boron and nitrogen (or possibly oxygen) atoms that create
dipolar bonds that hold them together. When a cut along a \((001)\) plane is
viewed as desirable, strength is sacrificed by simply removing one or
two layers of atoms adjacent to the cut and hydrogenating the exposed
dangling bonds.

The resulting structure is weaker than the original all-carbon structure
but has the same general shape. The electrical properties might have
been altered. If general shape is the primary property of concern, this
approach seems useful.

This approach should also be useful when applied to graphene structures.
A nanotube, for example, might be separated into separate distinct
segments, with each segment terminated by rings of boron and nitrogen
atoms that would be complementary to the rings of nitrogen and boron
atoms that terminate adjacent segments. Again, the electrical properties
might be altered, but the mechanical properties should be similar, if
somewhat weaker.

This approach requires, of course, the ability to make blocks that
include at least boron and nitrogen, and possibly oxygen. As a
consequence, implementing this approach will require the design and
synthesis of appropriate molecular tools and reaction sequences for
using them. It should be possible to make relatively small blocks using
this approach, under a hundred atoms, as exposed surfaces of boron and
nitrogen will be able to stick directly to complementary surfaces of
nitrogen and boron on other blocks.

It should be noted that while the specific examples in this discussion
illustrate the principles involved, they might exhibit unknown errors or
pathologies. Until appropriate computational modeling and review have been conducted, or experimental validation confirms their expected
functioning, there is a risk that these particular examples might not
work even if the general principles are correct.~

\subsection{Simple AP Blocks using B and
N}\label{simple-ap-blocks-using-b-and-n}

As one of the premises of this design approach to a nanofactory is that
we can design it from AP Blocks, it might be worth taking some time to
consider why there are reasons for believing that we can build a truly
wide range of possible products, including simple nanofactories, from
even simple (small atom count) AP Blocks. This section gives examples of
some simple AP Blocks that might be used to build a reasonably wide
range of structures.

\begin{figure}[htbp]
  \centering
  \hypertarget{fig:092-picture-1}{}%
  \includegraphics[width=2.0807in,height=0.72\textheight,keepaspectratio]{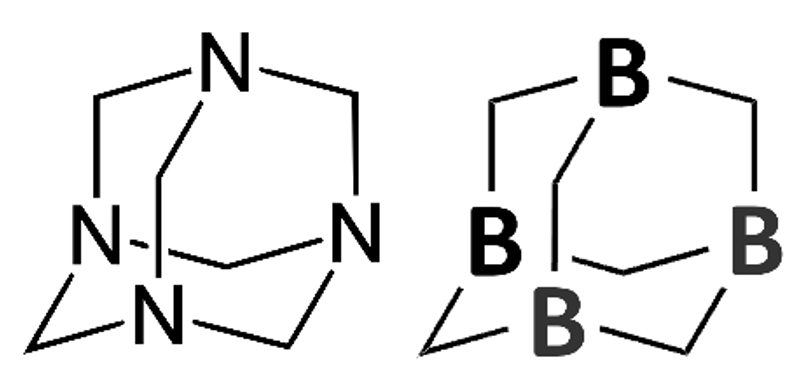}
  \caption{Chemical structures of tetra-aza-adamantane and tetra-bora-adamantane.}
  \label{fig:tetraaza-tetrabora-adamantanes}
\end{figure}

Dipolar bonds, especially between boron and nitrogen, can be used to
form a wide range of structures \cite{REF055,REF056,REF066,REF067}.
Two molecules that might be considered members of one of the simplest
classes of AP Blocks are tetra-aza-adamantane and its boron analog,
tetra-bora-adamantane \cite{REF066,REF067}
(Figure~\ref{fig:tetraaza-tetrabora-adamantanes}). Tetra-aza-adamantane has
been synthesized and is chemically stable. ``This white crystalline compound is highly soluble in water and polar organic solvents.'' \cite{OttoHexamine}.

\begin{figure}[htbp]
  \centering
  \hypertarget{fig:093-picture-1}{}%
  \includegraphics[width=2.2167in,height=0.72\textheight,keepaspectratio]{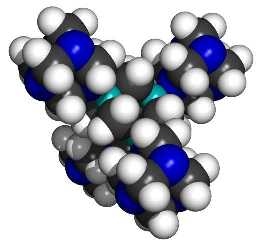}
  \caption{Tetrabora-adamantane linked to four tetraaza-adamantanes, from
    \cite{REF055}.}
  \label{fig:tetrabora-adamantane-linked-to-four-tetraaza-adamantanes-from}
\end{figure}

There is no readily available record of the synthesis of the boron
analog. Assuming it is stable in vacuum, the two could be used to build
structures that would be analogous to silicon carbide, with the nitrogen
substituted adamantanes replacing silicon and the boron substituted
adamantanes replacing carbon in the molecular structure. The Si-C bonds
in the silicon carbide would be replaced by dipolar bonds between B and
N atoms in neighboring adamantane molecules. Theoretical calculations
support the stability of the resulting crystal \cite{REF066,REF067}.
The 2009 study reports:
\begin{quote}
``Additionally, a
hypothetical molecular crystal in a zincblende structure, involving the
pair tetra-bora-adamantane and tetra-aza-adamantane, was investigated.
This molecular crystal presented a direct and large electronic bandgap
and a bulk modulus of 20 GPa. The viability of using those
functionalized molecules as fundamental building blocks for
nanostructure self-assembly is discussed.'' \cite{REF067}
\end{quote}
It's not clear that this pair of molecules provides
sufficient design flexibility to support the functionality of a
workstation fabricator or an SRU, but they would seem to provide a very
large design space with a remarkably small class of molecules. Even a
modest increase in the size of the allowed AP Blocks from the size of
this pair would cause a combinatorial explosion in the design space,
making it very difficult to search and therefore very difficult to make
definitive statements about what is not possible. The image in Figure~\ref{fig:tetrabora-adamantane-linked-to-four-tetraaza-adamantanes-from} is
from \cite{REF055} and shows ``a central 1,3,5,7 tetrabora-adamantane MBB
linked to four surrounding 1,3,5,7-tetraaza-adamantane MBBs.''

\begin{figure}[htbp]
  \centering
  \hypertarget{fig:094-picture-1}{}%
  \includegraphics[width=1.0417in,height=0.72\textheight,keepaspectratio]{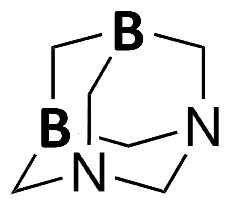}
  \caption{A diaza-dibora-adamantane molecular building block for extended assemblies.}
  \label{fig:molecular-building-block-for-extended-assemblies}
\end{figure}

A single building block (Figure~\ref{fig:molecular-building-block-for-extended-assemblies}) might suffice to create a very
large space of possible structures. Whether or not its actual properties
match the idealized properties one might hope for requires further
research.

In essence, this block can make structures that resemble sp\(^3\)
carbon-based polycyclic structures, with this block substituted for
carbon atoms in the structure. The orientation of this
diaza-dibora-adamantane must be correct, or instead of a dipolar (B-N)
bond, there will be a non-bond between either two nitrogens (N-N) or two
borons (B-B). This molecule could form five- and seven-membered rings of itself,
unlike the two molecules shown earlier, which can only form rings with an
even number of members. Its synthesis might be a worthwhile challenge,
should theoretical modeling show that it is stable in vacuum and could
be used in the manner hoped for. However, even if it could be so used,
designing all the components of a fabricator from this minimal AP Block
appears quite challenging.
This 22-atom minimal AP Block does inspire at least some hope that AP
Blocks with fewer than 50 atoms and using only C, H, Ge, N, and B
(see also Section~\ref{simple-ap-blocks-using-ge}) might
be sufficient, if only we were clever enough, to make a workstation
fabricator. Giving ourselves some additional leeway by increasing the
atom count to a few hundred arguably gives us a plausible chance to
design AP Blocks sufficient for a workstation fabricator.

\subsection{Molecular LEGO}\label{molecular-lego}

\begin{figure}[htbp]
  \centering
  \hypertarget{fig:095-picture-1}{}%
  \includegraphics[width=2.0833in,height=0.72\textheight,keepaspectratio]{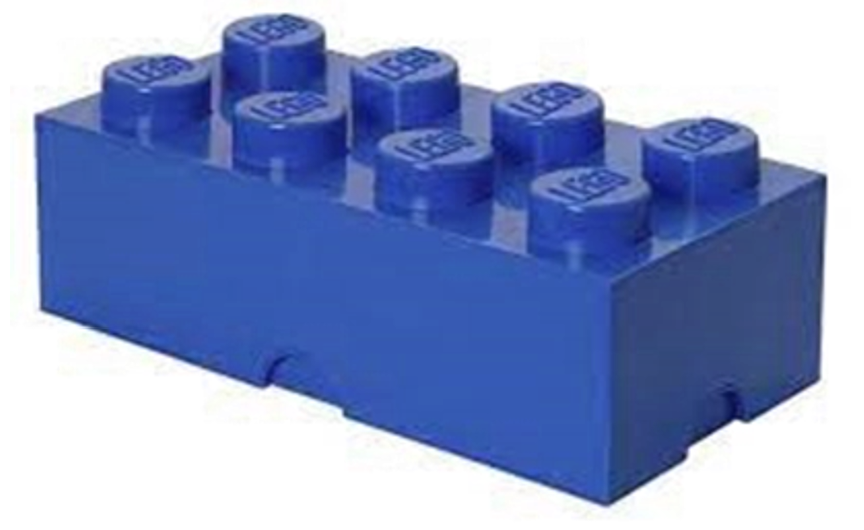}
  \caption{Standard 2-by-4 LEGO brick used to explain molecular construction rules.}
  \label{fig:standard-lego-brick}
\end{figure}

\subsubsection{Introduction}\label{introduction-3}

LEGO bricks are well-known general-purpose construction blocks with
well-defined properties. Technically, they might be described as
rectangular cuboids or right rectangular prisms. The standard 2\(\times\)4 LEGO
brick (Figure~\ref{fig:standard-lego-brick}) has the following properties:

\begin{enumerate}
\def\labelenumi{(\alph{enumi})}
\item
  Bonds on top and bottom (studs on top, holes on bottom)
\item
  Does not bond on its front, back or sides (no studs or holes)
\end{enumerate}

Such LEGO bricks can form a wide range of three-dimensional objects,
particularly including walls, ceilings, and floors. The walls can have
openings (windows or ports). Sealed enclosures (rooms, closets, boxes)
can readily be made from LEGO bricks.

If we could design molecular versions of LEGO bricks, we might be able
to use them for the SRU shell or other subsystems of the SRU.

\subsubsection{Terminology}\label{terminology}

LEGO bricks are usually referred to as ``bricks''. As our molecular
equivalent is a class of AP Blocks, we will refer to the molecular
version as blocks, molecular LEGO AP Blocks, AP Blocks, molecular LEGO
Blocks, or some such term. We beg indulgence from the LEGO community for
this deviation from LEGO orthodoxy in our terminology in the molecular
realm, as there is a long-standing tradition in the molecular realm of
talking about molecular building ``blocks'', rather than ``bricks''.

\subsubsection{The various ways in which LEGO bricks can be
connected}\label{the-various-ways-in-which-lego-bricks-can-be-connected}

Two standard 2\(\times\)4 LEGO bricks can be stacked directly on top of each
other, in which case 8 studs on one brick are inserted into 8 holes on
another brick. The two bricks are then connected or bonded together.
More commonly, two 2\(\times\)4 LEGO bricks can be bonded together by inserting four
studs on the end of one brick into 4 holes on the end of another brick.
We will not consider other types of bonding, such as those involving
only one or two studs. When two LEGO bricks are bonded using four studs,
either they form a straight bond, or they form a right-angle bond. A
standard LEGO brick can bond both ways, either a straight bond or a
right-angle bond.

It will prove convenient to have two types of molecular LEGO Blocks,
which we arbitrarily call A and B. A blocks can form straight bonds with
other A blocks but cannot form right-angle bonds with other A blocks.
Likewise, B blocks can form straight bonds with other B blocks but
cannot form right-angle bonds with other B blocks. A blocks can form
right-angle bonds with B blocks, and B blocks can form right-angle bonds
with A blocks.

\begin{figure}[htbp]
  \centering
  \hypertarget{fig:096-picture-1}{}%
  \includegraphics[width=6.0938in,height=0.72\textheight,keepaspectratio]{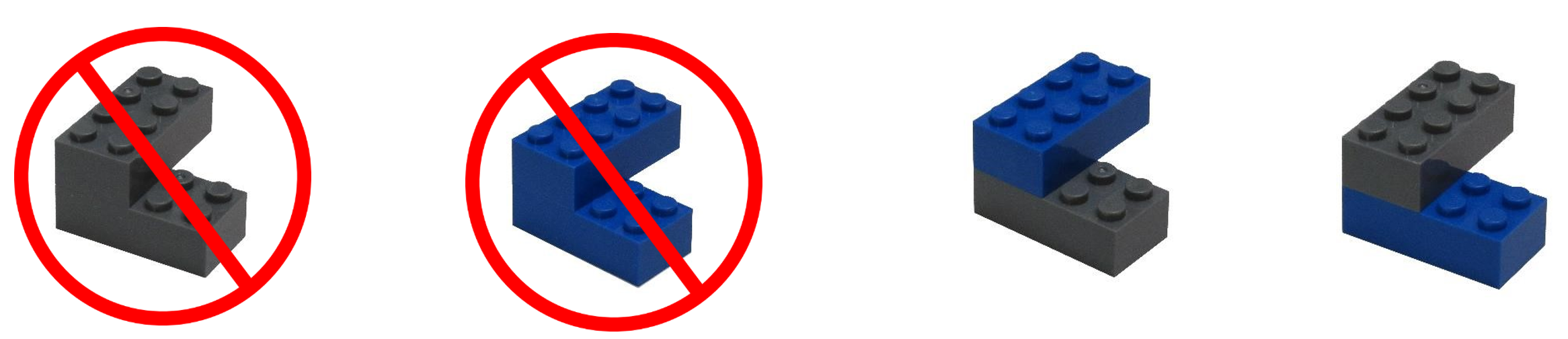}
  \caption{Allowed and prohibited right-angle connections of Type A and Type B blocks.}
  \label{fig:allowed-and-prohibited-right-angle-connections-of-type-a-and-type-b-blocks}
\end{figure}

\begin{figure}[htbp]
  \centering
  \hypertarget{fig:097-picture-1}{}%
  \includegraphics[width=5.8646in,height=0.72\textheight,keepaspectratio]{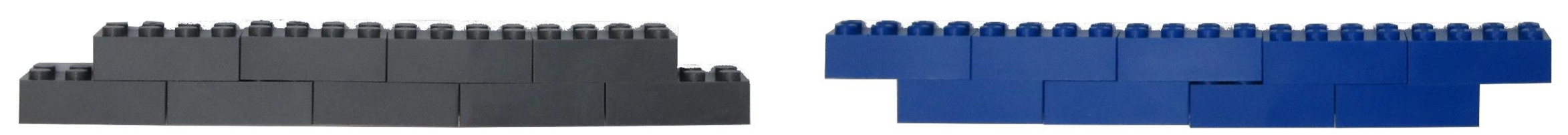}
  \caption{Straight connections forming struts of Type A or Type B blocks.}
  \label{fig:straight-connections-forming-struts-of-type-a-or-type-b-blocks}
\end{figure}

These rules are illustrated pictorially in Figures~\ref{fig:allowed-and-prohibited-right-angle-connections-of-type-a-and-type-b-blocks} and~\ref{fig:straight-connections-forming-struts-of-type-a-or-type-b-blocks}.
Type A (gray) and Type B (blue) blocks \emph{\textbf{cannot}} form
right-angle bonds with blocks of their own type but \emph{\textbf{can}}
form right-angle bonds with each other (Figure~\ref{fig:allowed-and-prohibited-right-angle-connections-of-type-a-and-type-b-blocks}).

A (gray) or B (blue) blocks \emph{\textbf{can}} form straight bonds with
themselves. This allows us to form molecular struts (long runs of straight bonds of
molecular LEGO blocks of one type), which can be made from either A
(gray) or B (blue) molecular LEGO blocks (Figure~\ref{fig:straight-connections-forming-struts-of-type-a-or-type-b-blocks}).
Each strut is a beam two bricks high, with the length needed to span the
face being constructed.

We adopt these rules because they will prove convenient when we start to
design our molecular LEGO Blocks. As these rules are fairly easy to
visualize with LEGO bricks, we continue to describe them in terms of
LEGO bricks before we turn to describing a molecular implementation.

\subsubsection{LEGO walls}\label{lego-walls}

\begin{figure}[htbp]
  \centering
  \hypertarget{fig:098-picture-425}{}%
  \includegraphics[width=6.0in,height=0.72\textheight,keepaspectratio]{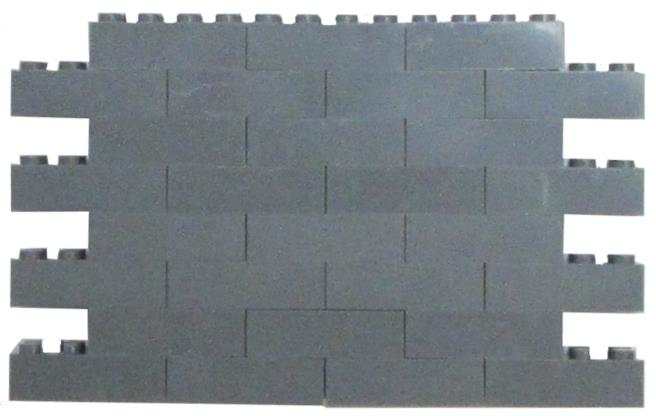}
  \caption{LEGO wall made from stacked struts.}
  \label{fig:lego-wall-made-from-stacked-struts}
\end{figure}

Struts of one type can be stacked on top of each other to form a wall (Figure~\ref{fig:lego-wall-made-from-stacked-struts}).

\begin{figure}[htbp]
  \centering
  \hypertarget{fig:099-picture-452}{}%
  \includegraphics[width=3.0958in,height=0.72\textheight,keepaspectratio]{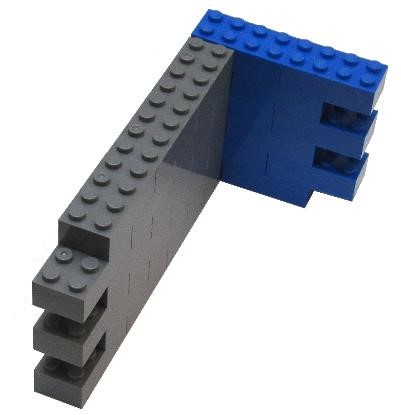}
  \caption{Two LEGO walls joined at a right angle.}
  \label{fig:two-lego-walls-joined-at-a-right-angle}
\end{figure}

Two walls can be connected at right angles (Figure~\ref{fig:two-lego-walls-joined-at-a-right-angle}).

\begin{figure}[htbp]
  \centering
  \hypertarget{fig:100-picture-461}{}%
  \includegraphics[width=3.43in,height=0.72\textheight,keepaspectratio]{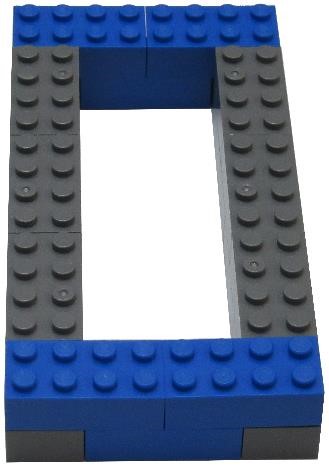}
  \caption{LEGO walls forming an enclosure.}
  \label{fig:lego-walls-forming-an-enclosure}
\end{figure}

These walls can also form an enclosure (Figure~\ref{fig:lego-walls-forming-an-enclosure}).

\subsubsection{LEGO floors and ceilings}\label{lego-floors-and-ceilings}

\begin{figure}[htbp]
  \centering
  \hypertarget{fig:101-picture-472}{}%
  \includegraphics[width=3.7319in,height=0.72\textheight,keepaspectratio]{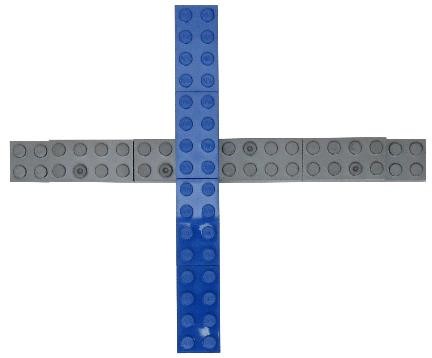}
  \caption{LEGO struts arranged for a floor or ceiling.}
  \label{fig:lego-struts-arranged-for-a-floor-or-ceiling}
\end{figure}

Each top or bottom face consists of two crossed layers of struts. Each
strut is two bricks high, so the completed face is four bricks thick.
Crossing two struts provides strength in both X and Y directions
(Figure~\ref{fig:lego-struts-arranged-for-a-floor-or-ceiling}).

\begin{figure}[htbp]
  \centering
  \hypertarget{fig:102-picture-477}{}%
  \includegraphics[width=4.4479in,height=0.72\textheight,keepaspectratio]{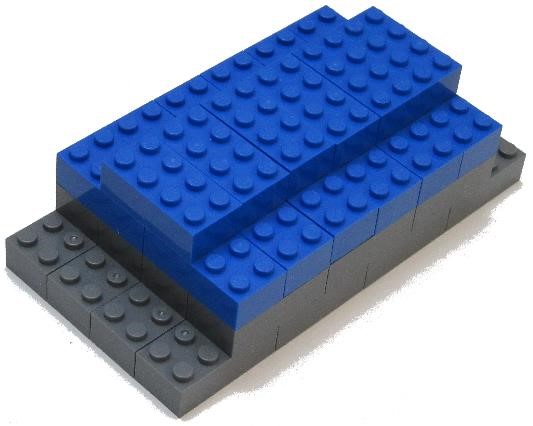}
  \caption{LEGO model of a floor or ceiling assembly.}
  \label{fig:lego-model-of-a-floor-or-ceiling-assembly}
\end{figure}

Crossing many struts in both directions creates an assembly that is four
bricks high (Figure~\ref{fig:lego-model-of-a-floor-or-ceiling-assembly}).

\begin{figure}[htbp]
  \centering
  \hypertarget{fig:103-group-6215}{}%
  \includegraphics[width=2.0in]{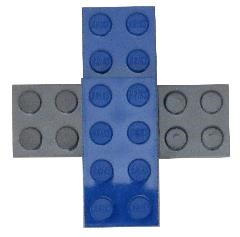}
  \caption{Additional view of a LEGO floor or ceiling assembly.}
  \label{fig:additional-view-of-a-lego-floor-or-ceiling-assembly}
\end{figure}

A solid assembly four bricks high, made of many crossed struts, will be
relatively strong. Looking down any single 2 \(\times\) 2 column in such an
assembly will show that the four 2\(\times\)4 bricks in that column connect that
column to four adjacent columns. This gives good strength to such an
assembly (Figure~\ref{fig:additional-view-of-a-lego-floor-or-ceiling-assembly}).

We have shown that 2\(\times\)4 LEGO bricks are sufficient to let us build walls,
enclosures, and even closed rooms with both walls and ceilings, and
further that we can restrict ourselves to using A and B blocks and still
achieve the same result.

\subsubsection{Crystal Structure}\label{crystal-structure}

The crystal surfaces of diamond blocks can be defined by Miller indices.
The families \(\{100\}\), \(\{110\}\), and \(\{111\}\) describe the three
principal surface families of diamond.\footnote{We use parentheses for
  a specific plane, such as \((100)\), braces for a family of equivalent
  planes, such as \(\{100\}\), and square brackets for a direction, such
  as \([100]\). An overbar negates an individual index. The
  \(\{100\}\) family includes \((100)\), \((010)\), \((001)\),
  \((\bar{1}00)\), \((0\bar{1}0)\), and \((00\bar{1})\).
  For the cubic diamond lattice, the plane \((hkl)\) is perpendicular
  to the direction \([hkl]\), so its normal has Cartesian components
  proportional to \((h,k,l)\) when the coordinate axes follow the cubic
  crystal axes. For example, \((\bar{1}10)\) has a normal vector
  \((-1.0, 1.0, 0.0)\). This correspondence does not hold in general
  for noncubic crystals such as lonsdaleite: plane normals are defined
  by reciprocal-lattice vectors, whereas crystallographic directions
  are defined by direct-lattice vectors.}
The Miller indices \((11\bar{2})\) describe a
well-known surface. For cubic diamond, two planes are perpendicular if
the dot product of their normal vectors is zero.\footnote{For two vectors \(\mathbf{a}=(a_1,a_2,a_3)\)
and \(\mathbf{b}=(b_1,b_2,b_3)\), their dot product is
\(\mathbf{a}\cdot\mathbf{b}=a_1b_1+a_2b_2+a_3b_3\).}
Using the Miller indices as the components of these normals, this
condition is \(h_1h_2+k_1k_2+l_1l_2=0\).

Here are three sets of three mutually perpendicular planes in cubic
diamond, specified by their Miller indices. You can verify that the
planes in each set are mutually perpendicular by applying this test
to every pair:

\((100),\ (010),\ (001)\)

\((110),\ (\bar{1}10),\ (001)\)

\((111),\ (\bar{1}10),\ (11\bar{2})\)

We can pick one of these three sets of orthogonal surfaces and use it as
the basis for defining a molecular LEGO block by assigning the
Top/Bottom face of the block to one Miller index in the set, the
Front/Back face of the block to a second Miller index in the set, and
the Left/Right face of the block to a third Miller index in the set.

Then we can pick a specific surface structure for each face.

For the Top/Bottom, we might assign B/N atom types to the Top, and
complementary B/N atom types to the Bottom, thus ensuring that we can
bond the bottom of the block to the top of an identical block below it.
While this would not be in our baseline, it might be used as a risk
mitigation or opportunity.

The Front/Back and Left/Right faces need only be terminated in some
stable fashion, although we might add the additional constraint that the
crack between two adjacent blocks should prevent or slow the diffusion
of individual molecules of a gas or liquid through the crack.

A variety of surface terminations are possible, including the alternatives
below. Each requires a suitable block orientation and compatible assignment
of the other faces; these are not simultaneous face assignments for a
single rectangular block:

\begin{enumerate}
\def\labelenumi{\arabic{enumi})}
\item
  Terminate Top/Bottom with Si or Ge radicals to form weak bonds with
  facing blocks.
\item
  Terminate Front/Back \((111)\) surfaces with nitrogen to facilitate sliding
  over facing \((111)\) surfaces, or to minimize leakage.
\item
  Terminate Left/Right \((100)\) surfaces with properly oriented oxygen to
  minimize leakage.
\item
  Terminate Left/Right \((110)\) surfaces with B/N to assist in bonding and
  strengthening a wall.
\end{enumerate}

Note that we are considering possibilities outside our baseline in this
discussion.

Molecular LEGO blocks might prove useful for, among other things:

\begin{enumerate}
\def\labelenumi{\arabic{enumi})}
\item
  The shell of an SRU
\item
  The lining of an extrusion sleeve
\item
  Curved molecular LEGO blocks for a 40-tooth gear
\item
  Curved molecular LEGO blocks for a threaded rod
\item
  Curved molecular LEGO blocks for a threaded sleeve
\end{enumerate}

\subsubsection{Molecular LEGO blocks using interfacial
Ge}\label{molecular-lego-blocks-using-interfacial-ge}

\begin{figure}[htbp]
  \centering
  \hypertarget{fig:104-picture-56}{}%
  \includegraphics[width=4.6458in,keepaspectratio]{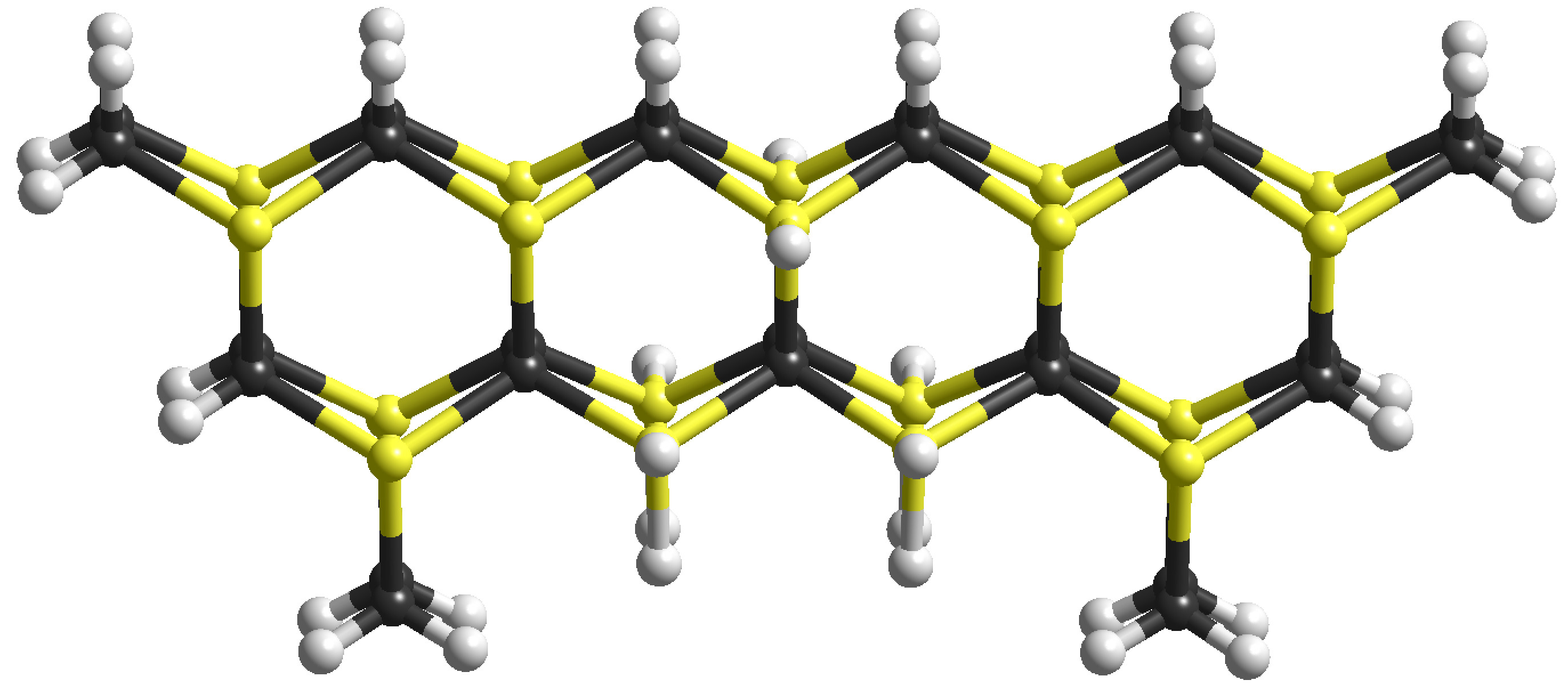}
  \caption{Top view of a molecular LEGO block with germanium radical bonding sites.}
  \label{fig:top-view-of-a-molecular-lego-block-with-germanium-radical-bonding-sites}
\end{figure}

The molecular LEGO block in 
Figure~\ref{fig:top-view-of-a-molecular-lego-block-with-germanium-radical-bonding-sites} 
uses only carbon, hydrogen, and
germanium. See also \hyperref[simple-ap-blocks-using-ge]{Simple AP
Blocks using Ge (Section~\ref*{simple-ap-blocks-using-ge})}. 
Assembly takes advantage of the fact that opposing Ge
radicals will bond to each other with no barrier.

Figure~\ref{fig:top-view-of-a-molecular-lego-block-with-germanium-radical-bonding-sites}
shows a top view of a molecular LEGO block. Note the three Ge radicals
on the left and the three Ge radicals on the right. An additional six radicals
are on the opposite side and are partially obscured in this view. It has 82
atoms.

\begin{figure}[htbp]
  \centering
  \hypertarget{fig:105-picture-48}{}%
  \includegraphics[width=4.7188in,height=0.72\textheight,keepaspectratio]{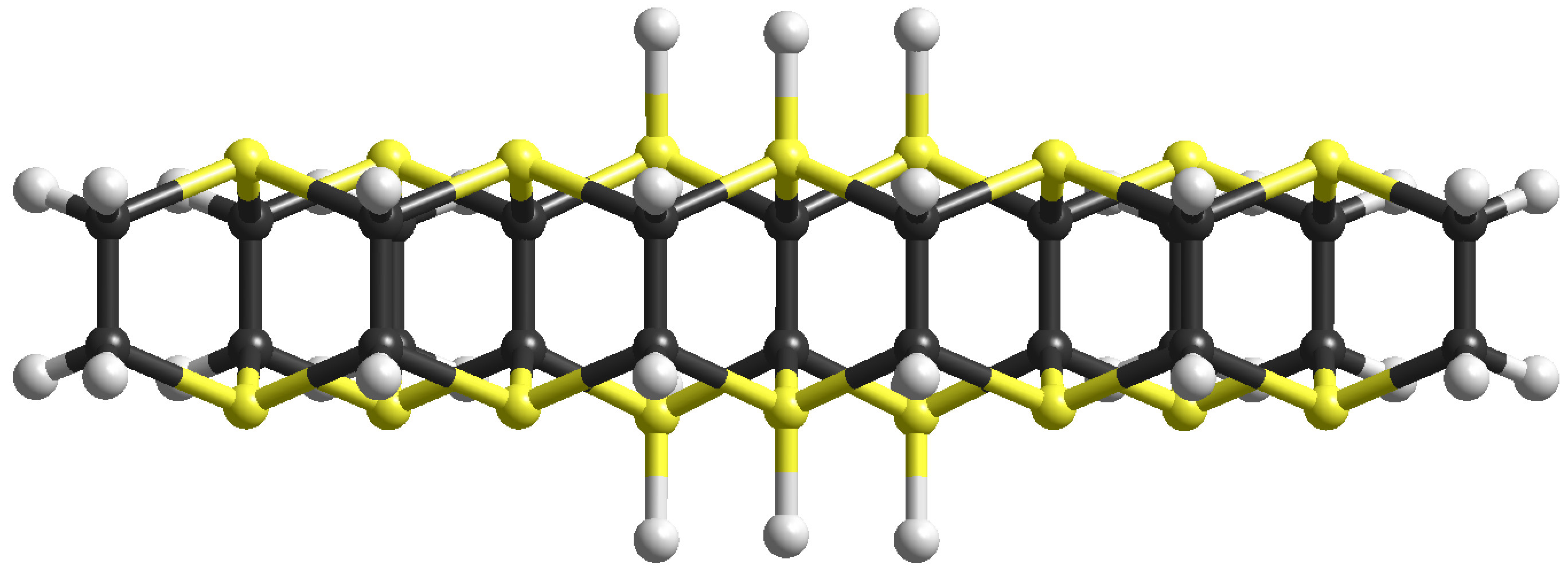}
  \caption{Side view of a molecular LEGO block with germanium radical bonding sites.}
  \label{fig:side-view-of-a-molecular-lego-block-with-germanium-radical-bonding-sites}
\end{figure}

Figure~\ref{fig:side-view-of-a-molecular-lego-block-with-germanium-radical-bonding-sites}
shows a side view of the same molecular LEGO block, showing all four
assembly points on the block, each assembly point consisting of three
Ge radicals.

\begin{figure}[htbp]
  \centering
  \hypertarget{fig:106-picture-47}{}%
  \includegraphics[width=4.8125in,height=0.72\textheight,keepaspectratio]{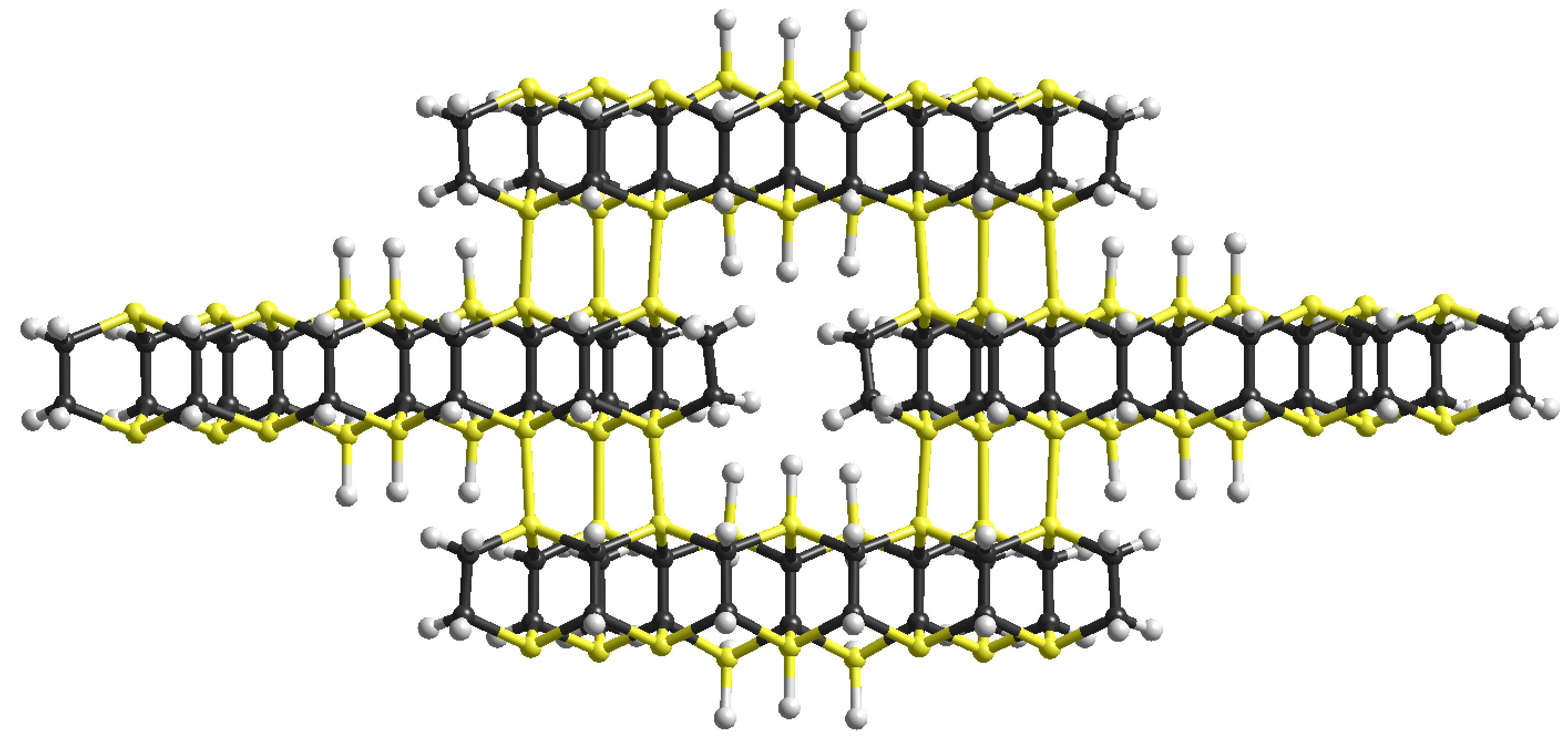}
  \caption{Side view of four molecular LEGO blocks bonded through germanium radicals.}
  \label{fig:side-view-of-four-molecular-lego-blocks-bonded-through-germanium-radicals}
\end{figure}

Figure~\ref{fig:side-view-of-four-molecular-lego-blocks-bonded-through-germanium-radicals} 
shows a side view of
four blocks bonded together using the Ge radicals.

We show only the ``A'' blocks and leave the design of the ``B'' blocks
as an exercise for the reader.

\subsubsection{An example: an SRU shell from LEGO
bricks}\label{an-example-an-sru-shell-from-lego-bricks}

An SRU shell could be made from four walls (front, back, left side,
and right side) and two assemblies for the top and bottom. This would be
sufficient to form a rectangular cuboid or right rectangular prism.
Given properly designed AP Blocks, such a 3D enclosure should be vacuum
tight.

\subsubsection{SRU shell from Type A and Type B LEGO
bricks}\label{sru-shell-from-type-a-and-type-b-lego-bricks}

\begin{figure}[htbp]
  \centering
  \hypertarget{fig:108-picture-559}{}%
  \includegraphics[width=3.2167in,height=0.72\textheight,keepaspectratio]{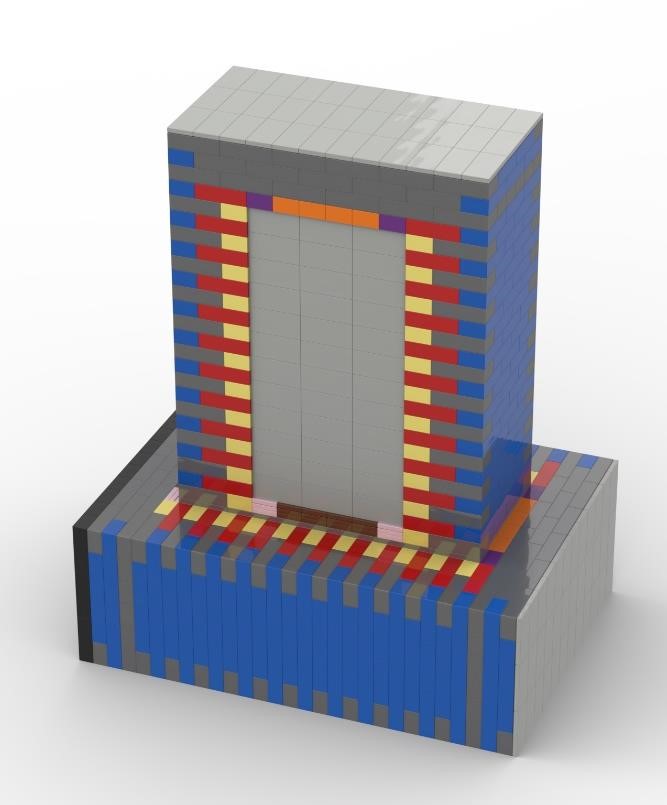}
  \caption{LEGO model of an SRU shell using Type A and Type B blocks.}
  \label{fig:lego-model-of-an-sru-shell-using-type-a-and-type-b-blocks}
\end{figure}

In this section, we show a design approach for an SRU shell illustrated
by a literal LEGO brick design. This design is not to scale, in the
sense that it has many fewer LEGO bricks than a corresponding design for
an actual SRU shell would have molecular LEGO blocks. However, this toy
design shows all the needed types of LEGO bricks that would be required,
even if there are orders of magnitude too few of them (Figure~\ref{fig:lego-model-of-an-sru-shell-using-type-a-and-type-b-blocks}).

\begin{description}
\item[Type A:] Dark gray: front face (the extrusion-port side) and back face; red: extrusion-port lining; green: extrusion-port lining, not visible.
\item[Type B:] Blue: left and right sides; light gray: top, visible in the extrusion port; black: bottom; yellow: extrusion-port lining; orange: lining near the top; brown: lining near the bottom; purple: lining at the top edges; pink: lining at the bottom edges.
\end{description}

\subsubsection{Justification for the use of A and B
blocks}\label{justification-for-the-use-of-a-and-b-blocks}

Now that we see the result, a small version of an SRU shell made from
LEGO bricks, we can also see why we adopted A and B blocks in the actual
molecular LEGO blocks. The walls made from molecular LEGO blocks must be
vacuum tight. At multiple points in the shell, blocks that meet
at right angles must seal tightly against each other along their lengths. To do this, their width must be half their
length, or they will not seal. Designing atomically precise blocks that
obey this constraint is both difficult and unnecessary. The A and B
blocks can more easily be designed to seal along their lengths by
separately designing the details of each block.

\subsubsection{Extending the standard 2 by 4 LEGO
brick}\label{extending-the-standard-24-lego-brick}

In a build where every LEGO brick has studs on the top and holes on the
bottom, every brick in the entire structure will be oriented with the
studs pointing ``up'' (in the same direction) and the holes pointing
``down''. While in-plane rotations of 90\textdegree{}, 180\textdegree{}, and 270\textdegree{} are allowed,
no other rotations (with the simple rules we've adopted) are allowed.

\protect\phantomsection\label{_Extending_the_standard}{}

\begin{figure}[htbp]
  \centering
  \hypertarget{fig:109-brick-modified-2-x-4-x-2-with-studs-on-sides-part-2434}{}%
  \includegraphics[width=2.5833in,height=0.72\textheight,keepaspectratio]{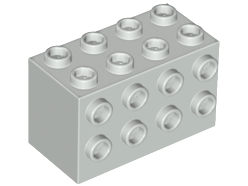}
  \caption{LEGO brick with side studs for connections in multiple orientations.}
  \label{fig:lego-brick-with-side-studs-for-connections-in-multiple-orientations}
\end{figure}

Another point of interest is that we adopted the constraint that our
molecular LEGO blocks bond only on the top and bottom, like the usual
LEGO bricks. However, the top, bottom, front, and back of the A
blocks are \(\{110\}\) diamond surfaces, so there is no reason we can't make
these four sides all bond, making a more flexible block that can more
easily form a wider range of more stable structures.\footnote{The B
  block is somewhat different, as the front and back belong to \(\{100\}\) and the left and right sides to \(\{110\}\). However, the same general principles
  apply. Four sides can be used to bond to other blocks, not just two.}
Such a brick could be stacked both vertically and horizontally. In LEGO
parlance, this is called a \hyperref[glossary:snot]{SNOT} (Studs Not On Top)\footnote{Although,
  technically, some SNOT bricks have holes (rather than studs) not on
  top.} brick. An example of a SNOT 2\(\times\)4 brick with side studs is shown
in Figure~\ref{fig:lego-brick-with-side-studs-for-connections-in-multiple-orientations}.

Once we allow SNOT bricks, a LEGO structure can have bricks that are
oriented upside down and sideways. That is, multiple rotations of 90\textdegree{}
are allowed around X, Y and Z axes for individual bricks in the build.

In our molecular LEGO blocks, however, rotations continue to be
disallowed. Our A and B blocks can only be translated and cannot be
rotated. Despite this, we can create builds using molecular LEGO blocks
like LEGO using SNOT bricks. Beyond our A and B blocks, we might wish to
introduce C, D, or even more block types, given our constraint that blocks
can only be translated.

\subsubsection{Questions of interest}\label{questions-of-interest}

How stiff is an SRU made of the proposed molecular LEGO Blocks? Is this
enough?

If not, how might the SRU be made stiffer?

Can we gain increased stiffness without increasing atom count?

How might we evaluate the sliding seals?

If a design for an SRU shell has some leakage during the replication
cycle, what measures could be taken to

(a) Reduce the amount of leakage or, alternatively,

(b) Deal with any leakage that does occur?

Could the proposed molecular LEGO Blocks be made smaller? What
advantages might this offer?

What other LEGO-based Blocks might be feasible?

What other four-high blocks have the property that every column is
connected to every adjacent column?

What advantages might be gained by going outside the LEGO-inspired
design framework? Adding exotically shaped bricks? Bonding on the
side(s) as well as top and bottom? Other significant components of the
SRU need to be broken down into building blocks. How far can these
methods be generalized, and what are their limitations?

\subsection{Exemplar BN Molecular LEGO
Blocks}\label{exemplar-bn-molecular-lego-blocks}

\begin{figure}[htbp]
  \centering
  \hypertarget{fig:110-picture-238}{}%
  \includegraphics[width=6.0in,height=0.72\textheight,keepaspectratio]{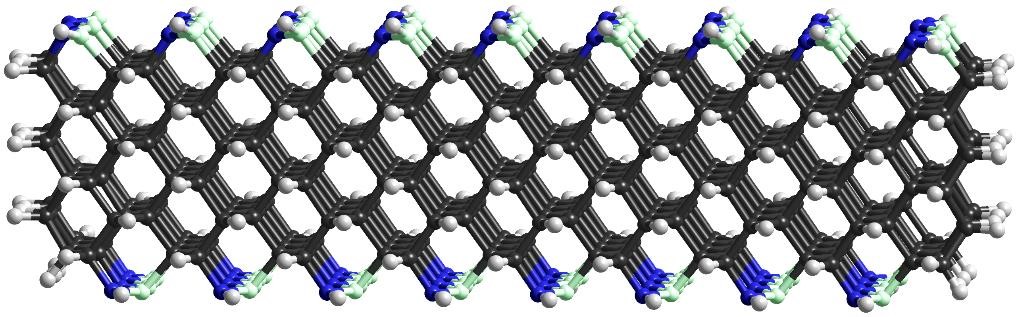}
  \caption{Exemplar Type A molecular BN LEGO block.}
  \label{fig:exemplar-type-a-molecular-bn-lego-block}
\end{figure}

Figure~\ref{fig:exemplar-type-a-molecular-bn-lego-block} shows an example
of a Type A molecular LEGO block (see
\hyperref[the-various-ways-in-which-lego-bricks-can-be-connected]{The
various ways in which LEGO bricks can be connected (Section~\ref*{the-various-ways-in-which-lego-bricks-can-be-connected})}). It is made of
carbon, hydrogen, boron and nitrogen. The element count is C: 432, B: 68, N: 68, H: 168,
for a total of 736 atoms.

It is boron--nitrogen-terminated on the top \((110)\) and bottom \((\bar{1}\bar{1}0)\).

It is H-terminated on the front \((\bar{1}10)\) and back \((1\bar{1}0)\).

It is H-terminated on the left \((001)\) and right \((00\bar{1})\) sides.

\begin{figure}[htbp]
  \centering
  \hypertarget{fig:111-picture-1}{}%
  \includegraphics[width=6.0in,height=0.72\textheight,keepaspectratio]{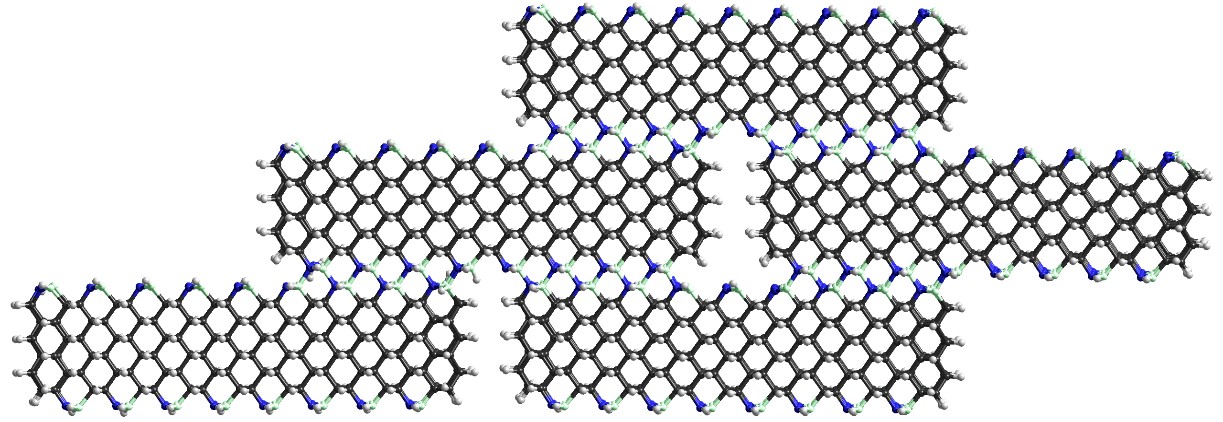}
  \caption{Wall segment assembled from Type A molecular BN LEGO blocks.}
  \label{fig:wall-segment-assembled-from-type-a-molecular-bn-lego-blocks}
\end{figure}

Five Type A blocks can be used to form part of a wall
(Figure~\ref{fig:wall-segment-assembled-from-type-a-molecular-bn-lego-blocks}). Such a wall
should substantially slow if not stop diffusion of most if not all
molecular species through the cracks between blocks. 
The horizontal center-to-center block pitch is 3.62 nm. Successive
staggered rows are separated vertically by 1.02 nm; corresponding block
centers in alternate rows are therefore separated vertically by 2.04 nm.

The area per Type A block in the plane of the wall is
3.69 nm\(^{2}\) (horizontal pitch times row spacing), giving an areal
atom count of approximately 200 atoms/nm\(^{2}\).

\begin{figure}[htbp]
  \centering
  \hypertarget{fig:112-picture-307}{}%
  \includegraphics[width=6.0in,height=0.72\textheight,keepaspectratio]{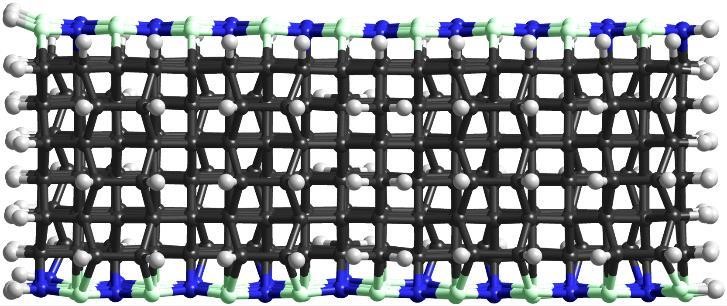}
  \caption{Exemplar Type B molecular BN LEGO block.}
  \label{fig:exemplar-type-b-molecular-bn-lego-block}
\end{figure}

Figure~\ref{fig:exemplar-type-b-molecular-bn-lego-block} shows an example
of a Type B molecular LEGO block. It is made of
carbon, hydrogen, boron and nitrogen. The element count is C: 432, B: 63, N: 63, H: 134,
for a total of 692 atoms.

It is boron--nitrogen-terminated on the top \((110)\) and bottom \((\bar{1}\bar{1}0)\).

It is H-terminated on the front \((001)\) and back \((00\bar{1})\).

It is H-terminated on the left \((1\bar{1}0)\) and right \((\bar{1}10)\) sides.

\begin{figure}[htbp]
  \centering
  \hypertarget{fig:113-picture-345}{}%
  \includegraphics[width=6.0in,height=0.72\textheight,keepaspectratio]{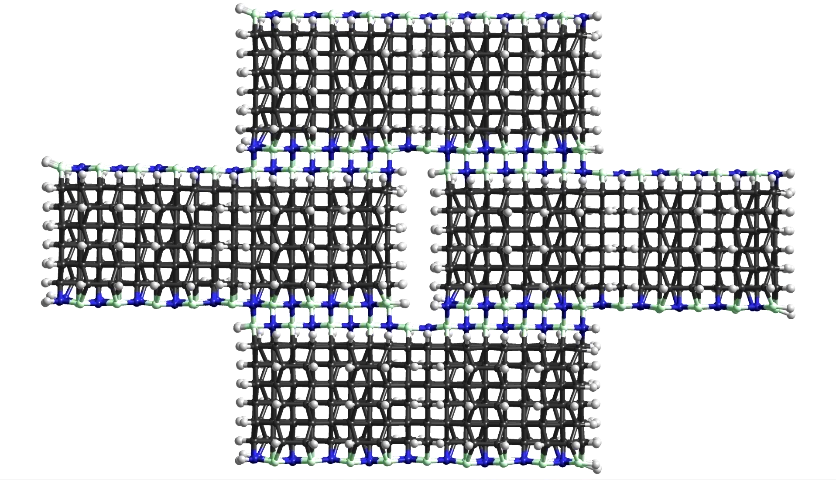}
  \caption{Wall segment assembled from Type B molecular BN LEGO blocks.}
  \label{fig:wall-segment-assembled-from-type-b-molecular-bn-lego-blocks}
\end{figure}

The Type B block has three pairs of opposite faces, with mutually perpendicular orientations 
represented by \((110)\), \((\bar{1}10)\), and \((001)\). Four such blocks can form part of a wall
(Figure~\ref{fig:wall-segment-assembled-from-type-b-molecular-bn-lego-blocks}).
Again, such a wall should effectively slow or stop diffusion of molecules
and even noble-gas atoms through the cracks between blocks.

The vertical block pitch is 1.02 nm and the horizontal block pitch is
2.54 nm. The area per Type B block in the plane of the wall is
2.59 nm\(^{2}\), giving an areal atom count of approximately
267 atoms/nm\(^{2}\) of wall face.

\begin{figure}[htbp]
  \centering
  \begin{minipage}[b]{2.5625in}
    \centering
    \hypertarget{fig:114-picture-1}{}%
    \includegraphics[width=\linewidth,height=0.62\textheight,keepaspectratio]{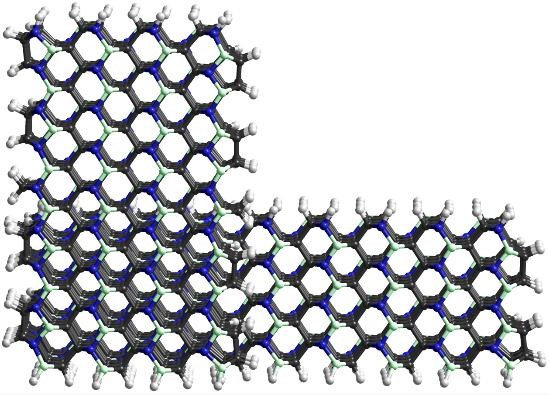}

    \smallskip (a)
  \end{minipage}%
  \hspace{0.015in}%
  \begin{minipage}[b]{3.6875in}
    \centering
    \hypertarget{fig:115-picture-2}{}%
    \includegraphics[width=\linewidth,height=0.62\textheight,keepaspectratio]{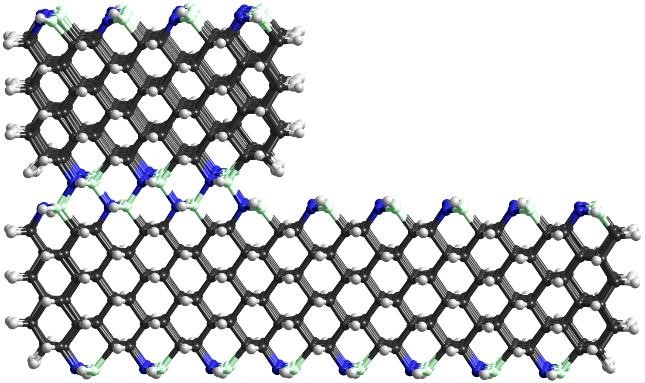}

    \smallskip (b)
  \end{minipage}%
  \caption{Right-angle connection of Type A and Type B molecular BN LEGO blocks: (a)
    right-angle connection of Type A and Type B molecular BN LEGO blocks. (b)
    additional view of the Type A and Type B right-angle connection.}
  \label{fig:right-angle-connection-of-type-a-and-type-b-molecular-bn-lego-blocks}
\end{figure}

Type A (bottom) and Type B (left) blocks can be connected at right
angles, as illustrated in Figure~\ref{fig:right-angle-connection-of-type-a-and-type-b-molecular-bn-lego-blocks}.

If we tiled the plane with either Type A or Type B blocks in the
orientation shown in
Figure~\ref{fig:right-angle-connection-of-type-a-and-type-b-molecular-bn-lego-blocks}(a),
a rectangular repeat region measuring
\(3.62\,\mathrm{nm} \times 2.54\,\mathrm{nm}\) (or the reverse) would
contain two blocks. The area per block in this tiling would therefore
be approximately 4.60 nm\(^{2}\), for either Type A or Type B.

\subsection{How many molecular BN LEGO Blocks in an SRU
shell?}\label{how-many-molecular-bn-lego-blocks-in-an-sru-shell}

SRU shell dimensions: 500 nm \(\times\) 100 nm \(\times\) 60 nm.

A face front area: 3.69 nm\(^{2}\) (dimensions measured from
HyperChem model)

B face front area: 2.59 nm\(^{2}\)

A or B top area: 4.60 nm\(^{2}\)

The four side faces are each one block thick. The top and bottom faces
are each four blocks thick, with two layers of Type A blocks and two
layers of Type B blocks. Thus, each block type accounts for half the
combined top-and-bottom block count. Let \(N_{A,\mathrm{top+bottom}}\)
and \(N_{B,\mathrm{top+bottom}}\) denote these counts for each type.

\begin{align}
\text{SRU A faces:}\quad \frac{2 \times 500 \times 100\,\mathrm{nm}^{2}}{3.69\,\mathrm{nm}^{2}} &\approx 27{,}100\,\text{A} \\
\text{SRU B faces:}\quad \frac{2 \times 500 \times 60\,\mathrm{nm}^{2}}{2.59\,\mathrm{nm}^{2}} &\approx 23{,}166\,\text{B} \\
N_{A,\mathrm{top+bottom}} = N_{B,\mathrm{top+bottom}} &= \frac{2 \times 2 \times 60 \times 100\,\mathrm{nm}^{2}}{4.60\,\mathrm{nm}^{2}} \approx 5{,}217.4 \\
\text{Subtract extrusion port:}\quad -\frac{60 \times 100\,\mathrm{nm}^{2}}{3.69\,\mathrm{nm}^{2}} &\approx -1{,}626\,\text{A}.
\end{align}

In the top-and-bottom calculation, the first factor of two counts the
two faces; the second counts the two layers of each block type per face.
Rounding each type's count upward gives 5,218 Type A blocks and 5,218
Type B blocks.

Total: 30,692 Type A blocks and 28,384 Type B blocks.

(The top and bottom faces are each four blocks thick; see
\hyperref[lego-floors-and-ceilings]{LEGO floors and ceilings (Section~\ref*{lego-floors-and-ceilings})}).

This gives a total of 59,076 molecular LEGO blocks for an SRU shell that is a
single layer of blocks thick except on the top and bottom, which are
four layers thick.
% table needs fixing
Table~\ref{tab:sru-shell-atom-counts} summarizes atom counts for Type A and Type B molecular BN LEGO blocks in an SRU shell.

\hypertarget{tab:010-atoms-pera-blockatoms-inall-a-blocksatoms-inall-a-and-b-blockscarbon-a43}{}
\begin{longtable}[]{@{}
  >{\raggedright\arraybackslash}p{(\linewidth - 12\tabcolsep - 3\arrayrulewidth) * \real{0.1613}}|
  >{\raggedleft\arraybackslash}p{(\linewidth - 12\tabcolsep - 3\arrayrulewidth) * \real{0.1613}}|
  >{\raggedleft\arraybackslash}p{(\linewidth - 12\tabcolsep - 3\arrayrulewidth) * \real{0.1892}}|
  >{\raggedleft\arraybackslash}p{(\linewidth - 12\tabcolsep - 3\arrayrulewidth) * \real{0.15}}@{}}
\caption{Atom counts for Type A and Type B molecular BN LEGO blocks in an SRU shell.}
\label{tab:sru-shell-atom-counts}\\\hline
\bfseries \begin{minipage}[b]{\linewidth}\raggedright
Element
\end{minipage} & \bfseries \begin{minipage}[b]{\linewidth}\centering
Atoms per\\
A Block\strut
\end{minipage} & \bfseries \begin{minipage}[b]{\linewidth}\centering
Atoms in\\
all A Blocks\strut
\end{minipage} & \bfseries \begin{minipage}[b]{\linewidth}\centering
Atoms in\\
all A and\\
B Blocks\strut
\end{minipage} \\\hline
\endfirsthead
\multicolumn{4}{c}{Table \thetable\ (continued)}\\\hline
\bfseries \begin{minipage}[b]{\linewidth}\raggedright
Element
\end{minipage} & \bfseries \begin{minipage}[b]{\linewidth}\centering
Atoms per\\
A Block\strut
\end{minipage} & \bfseries \begin{minipage}[b]{\linewidth}\centering
Atoms in\\
all A Blocks\strut
\end{minipage} & \bfseries \begin{minipage}[b]{\linewidth}\centering
Atoms in\\
all A and\\
B Blocks\strut
\end{minipage} \\\hline
\endhead
\endlastfoot
Carbon A &  432 &  13,258,944 &  \\\hline
Boron A &  68 &  2,087,056 &  \\\hline
Nitrogen A &  68 &  2,087,056 &  \\\hline
Hydrogen A &  168 &  5,156,256 &  \\\hline
All atoms (A) &  736 &  22,589,312 &  \\\hline
&  \bfseries Per B Block &  \bfseries All B Blocks &  \\\hline
Carbon B &  432 &  12,261,888 &  \\\hline
Boron B &  63 &  1,788,192 &  \\\hline
Nitrogen B &  63 &  1,788,192 &  \\\hline
Hydrogen B &  134 &  3,803,456 &  \\\hline
All atoms (B) &  692 &  19,641,728 &  \\\hline
All atoms (A + B) &   &  &  42,231,040 \\\hline
\end{longtable}

This proposal uses \(\sim\)42M atoms in the shell, somewhat less
than half of our 100M atom budget.

\subsection{BNO Molecular LEGO blocks that bond on four
sides}\label{bno-molecular-lego-that-bond-on-four-sides}

\begin{figure}[htbp]
  \centering
  \hypertarget{fig:116-picture-1}{}%
  \includegraphics[width=1.61in,height=0.72\textheight,keepaspectratio]{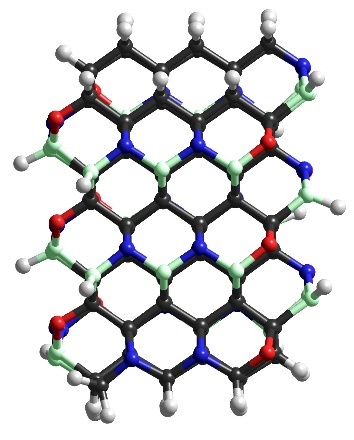}
  \caption{BNO molecular LEGO block with bonding sites on four sides. Drawing repeated
    from
    Figure~\ref{fig:diamond-sheet-building-block-with-four-bonding-directions}.
    This AP Block has 243 atoms/block and 229 atoms/nm\(^{2}\) of
wall face.}
  \label{fig:bno-molecular-lego-block-with-bonding-sites-on-four-sides}
\end{figure}

We illustrate a simple AP Block in Figure~\ref{fig:bno-molecular-lego-block-with-bonding-sites-on-four-sides} that can bond on four sides,
functioning like a molecular LEGO SNOT block. Notice that the bumps on
the left side correspond to hollows on the right side. Borons line up
with nitrogens or oxygens. The four sides are \((110)\), \((\bar{1}\bar{1}0)\), \((\bar{1}10)\), and
\((1\bar{1}0)\). The top and bottom are \((001)\) and \((00\bar{1})\). In Figure~\ref{fig:bno-molecular-lego-block-with-bonding-sites-on-four-sides}, we see a
side image of a single AP Block. The surface facing us is the \((110)\)
surface. The surfaces facing up and down in this view are \((001)\) and \((00\bar{1})\),
and the surfaces facing left and right are \((1\bar{1}0)\) and \((\bar{1}10)\). All surfaces of the \(\{110\}\) family are terminated with boron and nitrogen (or oxygen).
Note that boron can also form dipolar bonds with oxygen, as well as
nitrogen.

\begin{figure}[htbp]
  \centering
  \hypertarget{fig:117-picture-1}{}%
  \includegraphics[width=3.0052in,height=0.72\textheight,keepaspectratio]{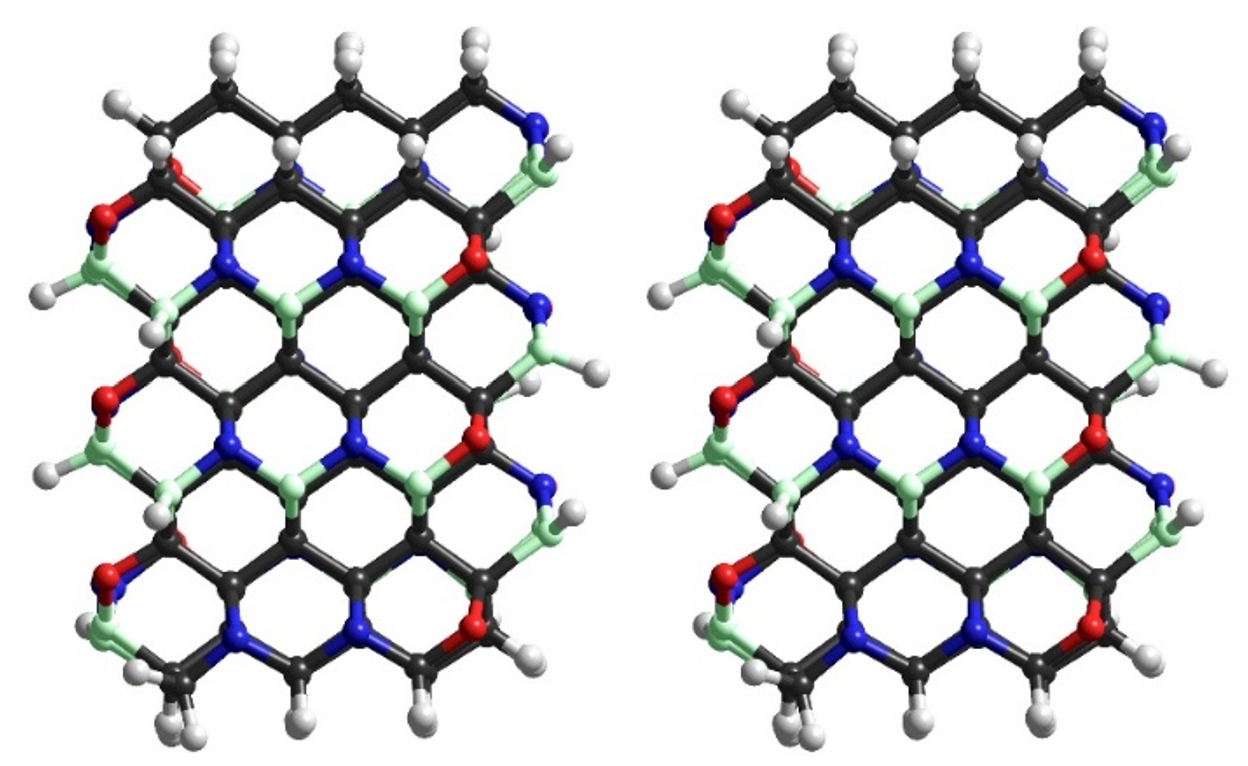}
  \caption{Side views of complementary surfaces of BNO molecular LEGO blocks.}
  \label{fig:side-views-of-complementary-surfaces-of-bno-molecular-lego-blocks}
\end{figure}

Figure~\ref{fig:side-views-of-complementary-surfaces-of-bno-molecular-lego-blocks}
shows two side views of this AP Block. Note that the ridges and
hollows on the right side of the AP Block fit into the hollows and
ridges on the left side of the AP Block.

\begin{figure}[htbp]
  \centering
  \hypertarget{fig:118-picture-2}{}%
  \includegraphics[width=2.94in,height=0.72\textheight,keepaspectratio]{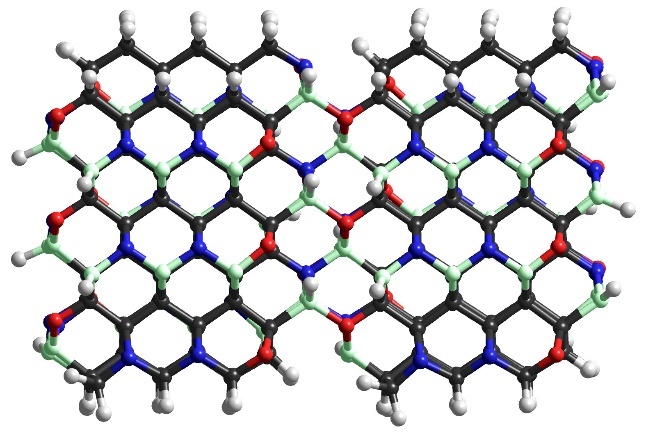}
  \caption{Two BNO molecular LEGO blocks joined by dipolar bonds.}
  \label{fig:two-bno-molecular-lego-blocks-joined-by-dipolar-bonds}
\end{figure}

The two AP Blocks can be assembled (fused) and will be held together by
dipolar bonds between boron atoms and either nitrogen or oxygen atoms,
as shown in Figure~\ref{fig:two-bno-molecular-lego-blocks-joined-by-dipolar-bonds}.

It is expected there will be little, if any, barrier to this assembly (Figure~\ref{fig:two-bno-molecular-lego-blocks-joined-by-dipolar-bonds}).

\begin{figure}[htbp]
  \centering
  \hypertarget{fig:119-picture-3}{}%
  \includegraphics[width=3.3in,height=0.72\textheight,keepaspectratio]{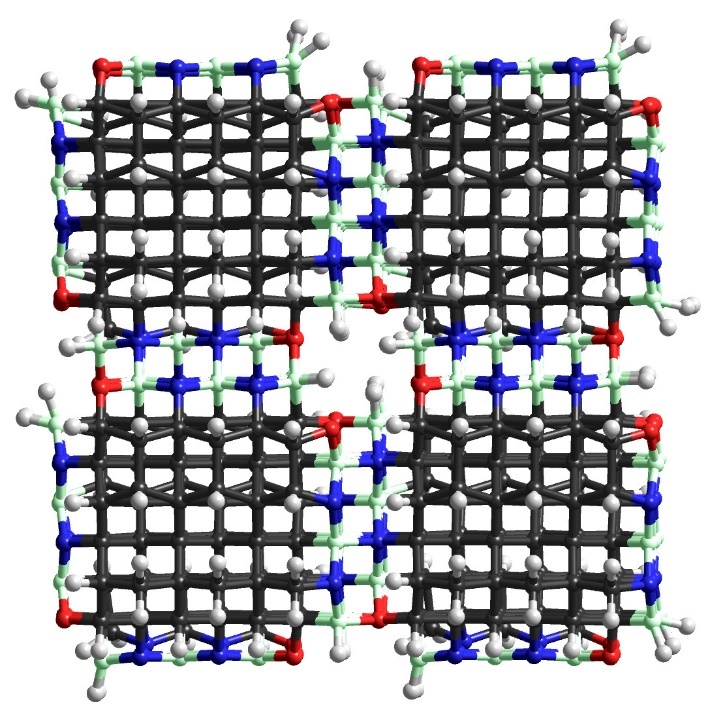}
  \caption{Top view of four joined BNO molecular LEGO blocks.}
  \label{fig:top-view-of-four-joined-bno-molecular-lego-blocks}
\end{figure}

Figure~\ref{fig:top-view-of-four-joined-bno-molecular-lego-blocks} shows a top view of four such molecular LEGO SNOT blocks
bonding to each other. This view has been rotated by 90\textdegree{} from the
previous view. The surface facing us is the \((001)\) surface. This block can
tile the plane of the page both to the left and right and also up and
down in this orientation. It should also be gas and liquid tight, as
passage of individual molecules through the central passage between the
four blocks is energetically implausible at room temperature. For
example, the barrier to passage of even H\(_{2}\) is at least 497 zJ (3.1 eV)
according to HyperChem's MM+. Each block in such a
tiling occupies a nearly square 1.018 nm \(\times\) 1.043 nm cell, again according to
HyperChem. As there are 243 atoms/block, this means there are 229
atoms/nm\(^{2}\) of wall face.

Had we not used oxygen in this AP Block, the nitrogen atoms at the edges
would each have required a hydrogen atom for proper termination. As can be seen
in Figure~\ref{fig:top-view-of-four-joined-bno-molecular-lego-blocks}, showing four AP Blocks, the region in the center where the
four AP Blocks meet would have been crowded with hydrogen atoms,
resulting in "hard" contacts. To avoid this, all instances of N-H were
replaced with O, freeing up space at the intersections of the AP Blocks
and avoiding hard contacts between hydrogen atoms.

\subsection{\texorpdfstring{\hyperref[glossary:molecular-tinkertoy]{Molecular Tinkertoys}}{Molecular Tinkertoys}}\label{molecular-tinkertoys}

We have drawn inspiration from LEGO bricks, which assemble in a certain
fashion into largely solid structures, such as walls. We can also draw
separate inspiration from \hyperref[glossary:tinkertoy]{Tinkertoys}. Unlike LEGO bricks, Tinkertoys are
divided into two types: rods and spools. Spools have holes that can
accept rods. If we ask what might be analogous to rods and spools at the
molecular scale, we think naturally of nanotubes.

Perhaps the simplest assembly method would be to insert one nanotube
into another. In particular, (4,4) nanotubes fit in (9,9) nanotubes.

\begin{figure}[htbp]
  \centering
  \hypertarget{fig:120-picture-1}{}%
  \includegraphics[width=5.0729in,height=0.72\textheight,keepaspectratio]{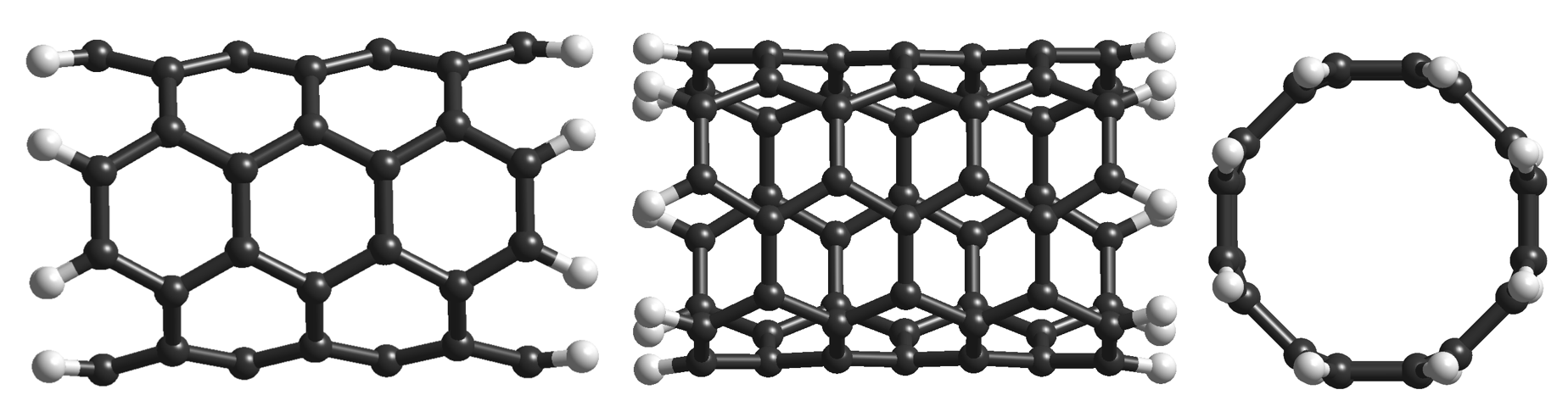}
  \caption{Three views of a short (4,4) nanotube segment.}
  \label{fig:three-views-of-a-short-4-4-nanotube-segment}
\end{figure}

First, we show three views of a short segment of a 72 atom (4,4)
nanotube (Figure~\ref{fig:three-views-of-a-short-4-4-nanotube-segment}).

\begin{figure}[htbp]
  \centering
  \hypertarget{fig:121-picture-1}{}%
  \includegraphics[width=5.9427in,height=0.72\textheight,keepaspectratio]{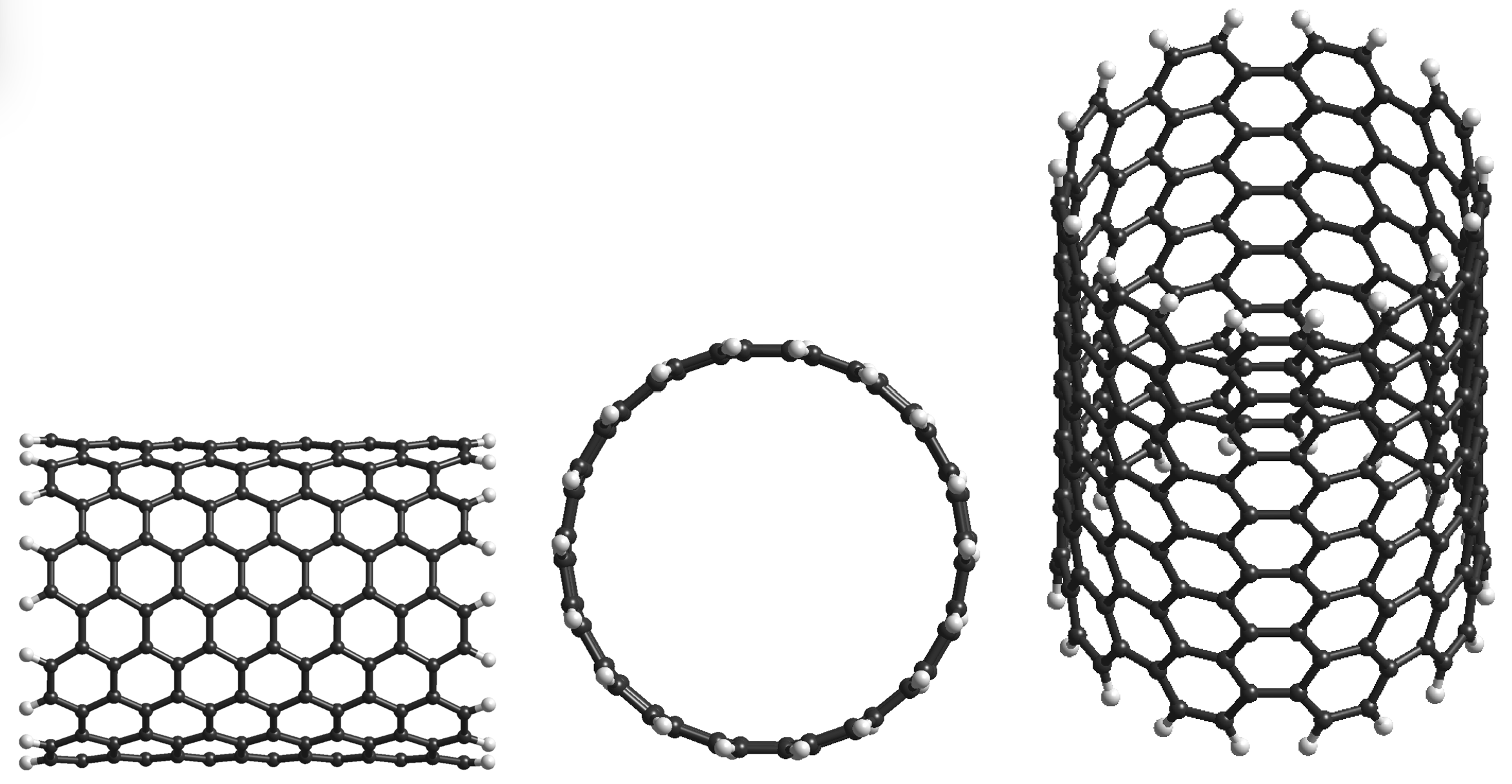}
  \caption{Three views of a (9,9) nanotube segment.}
  \label{fig:three-views-of-a-9-9-nanotube-segment}
\end{figure}

Second, we show three views of a 288 atom (9,9) nanotube (Figure~\ref{fig:three-views-of-a-9-9-nanotube-segment}).

\begin{figure}[htbp]
  \centering
  \hypertarget{fig:122-picture-1}{}%
  \includegraphics[width=3.8021in,height=0.72\textheight,keepaspectratio]{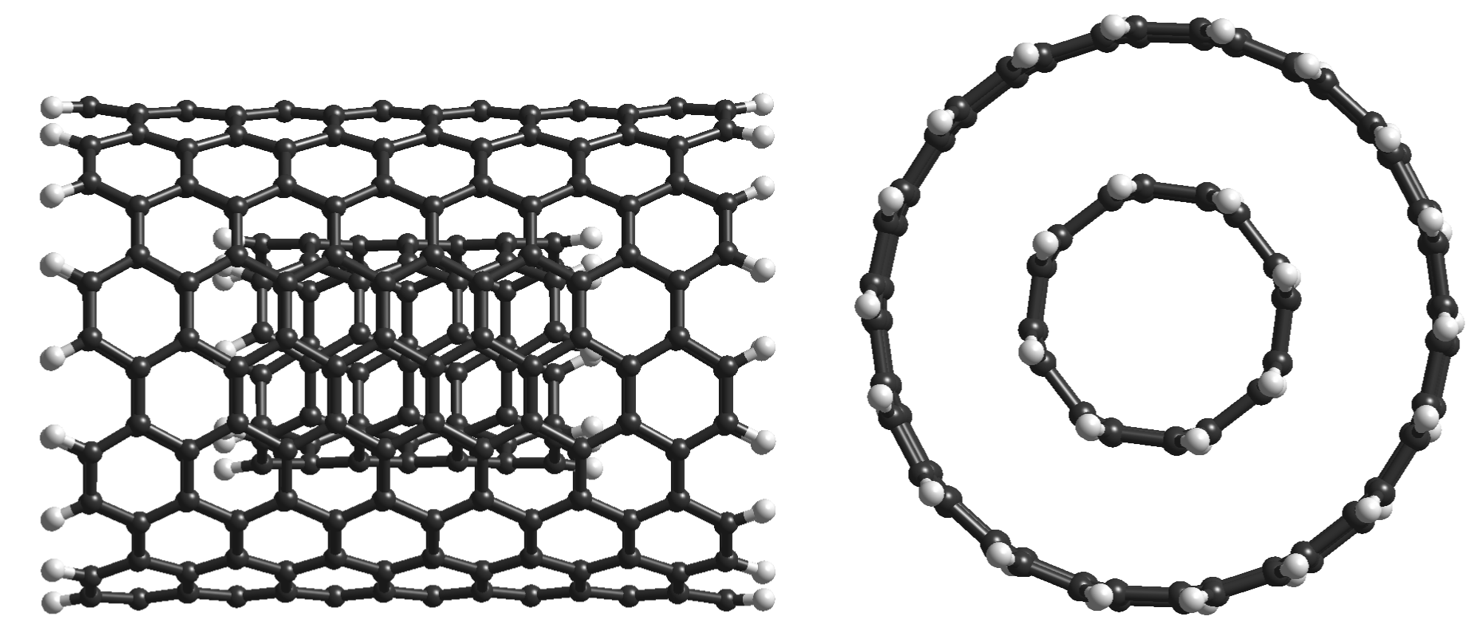}
  \caption{(4,4) nanotube nested inside a (9,9) nanotube.}
  \label{fig:4-4-nanotube-nested-inside-a-9-9-nanotube}
\end{figure}

Finally, we show the (4,4) nanotube nested in the (9,9) nanotube (Figure~\ref{fig:4-4-nanotube-nested-inside-a-9-9-nanotube}).

The energy of the (4,4) nanotube inside the (9,9) nanotube is 660 zJ (95
kcal/mol) lower than when they are separated (Figure~\ref{fig:4-4-nanotube-nested-inside-a-9-9-nanotube}). If we put the (4,4)
nanotube across the lip of the (9,9) nanotube (separate analysis, not
shown), the force pulling the (4,4) nanotube into the (9,9) nanotube is
0.73 nN (estimate using HyperChem's MM+).

\begin{figure}[htbp]
  \centering
  \hypertarget{fig:123-picture-1}{}%
  \includegraphics[width=1.899in,height=0.72\textheight,keepaspectratio]{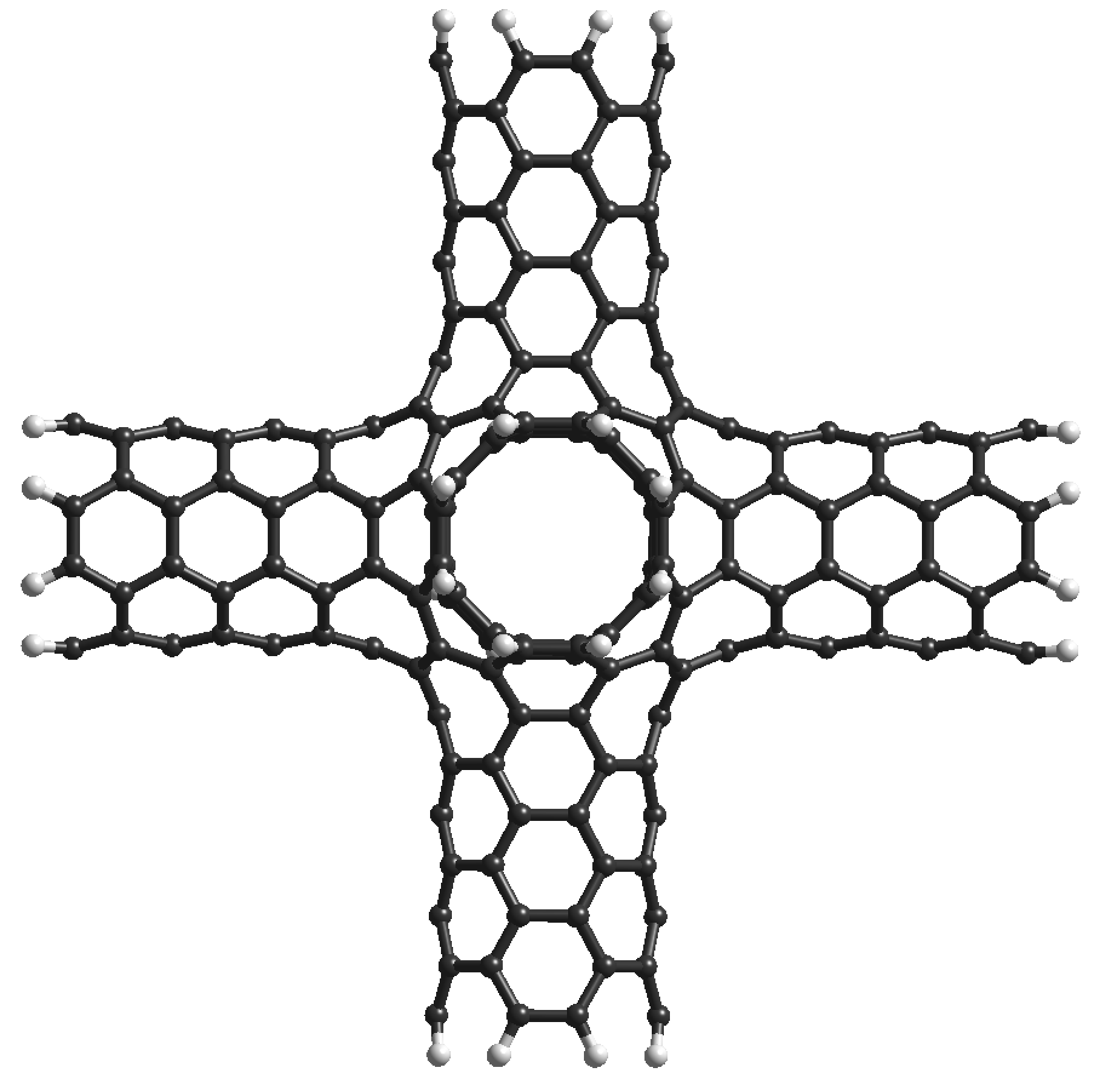}
  \caption{Six-way XYZ nanotube connector.}
  \label{fig:six-way-xyz-nanotube-connector}
\end{figure}

A 416 atom XYZ six-way block with six (4,4) nanotubes that can link to
adjacent blocks in X, Y, and Z is shown in Figure~\ref{fig:six-way-xyz-nanotube-connector}. It is composed only of five-, six-, and seven-membered rings. There are no four- or eight-membered rings.

\begin{figure}[htbp]
  \centering
  \hypertarget{fig:124-picture-1}{}%
  \includegraphics[width=3.8667in,height=0.72\textheight,keepaspectratio]{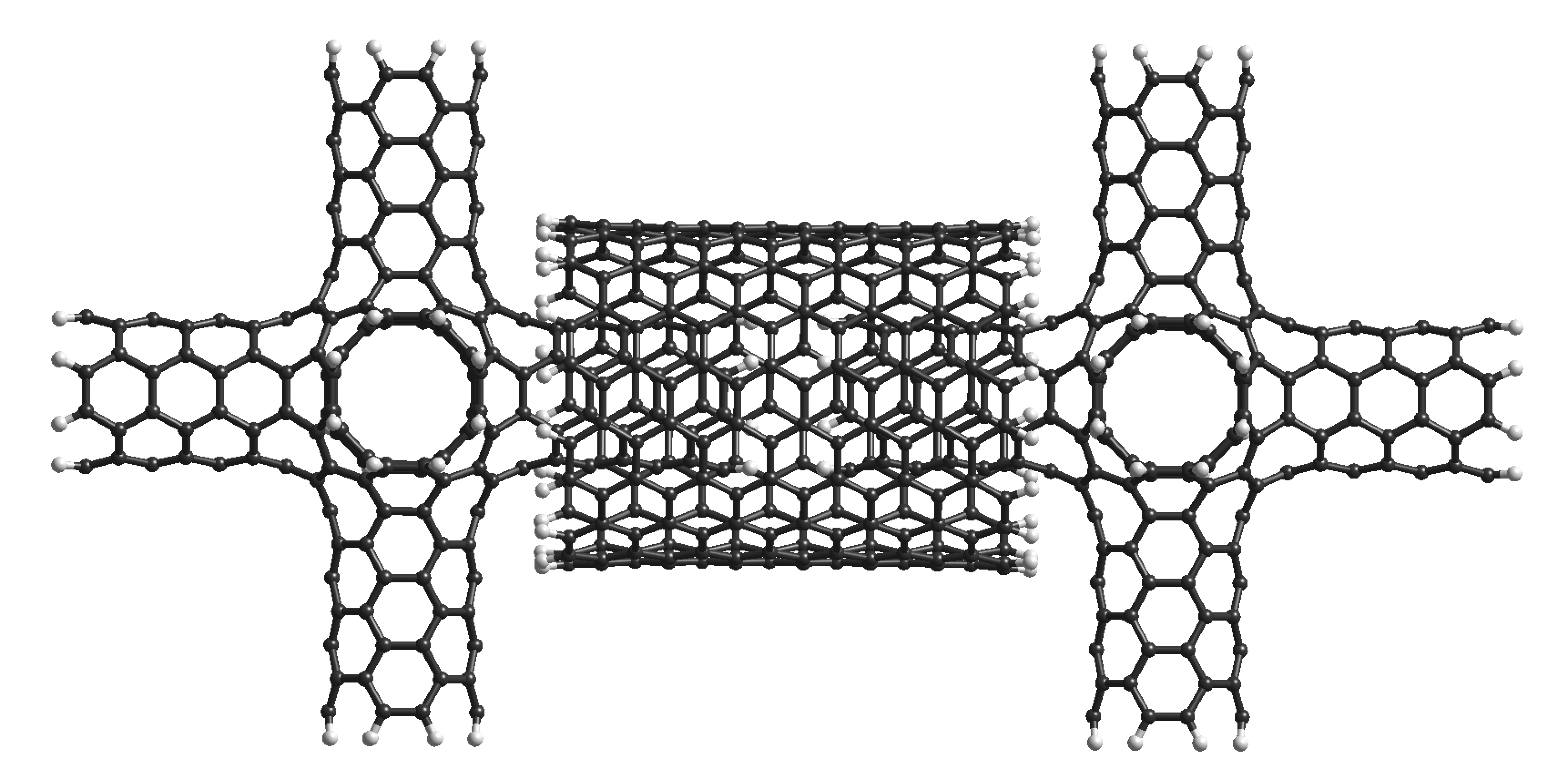}
  \caption{Two XYZ blocks joined by a (9,9) nanotube linker.}
  \label{fig:two-xyz-blocks-joined-by-a-9-9-nanotube-linker}
\end{figure}

Figure~\ref{fig:two-xyz-blocks-joined-by-a-9-9-nanotube-linker} shows two
adjacent XYZ blocks linked by a (9,9) linker.

Two (4,4) nanotubes can be linked by placing both inside a single
segment of (9,9) nanotube. As \(W=Fd\), where \(W\) is separation work, \(F\) is the approximate retaining force, and \(d\) is the pullout distance associated with the nanotube overlap, we can increase the binding
energy of a single block-block linkage by increasing the length of the
(4,4) nanotube segments and the length of the (9,9) linker. If the
approximate force is 0.73 nN, then 0.73 nN \(\times\) 1 nm = \(0.73 \times 10^{-18}\) J. Boltzmann's constant times temperature is
\(k_B T = (1.380649 \times 10^{-23}\,\mathrm{J\,K^{-1}})(210\,\mathrm{K})
\approx 2.9 \times 10^{-21}\,\mathrm{J}\). Dividing \(0.73 \times 10^{-18}\) J by
\(2.9 \times 10^{-21}\) J gives 252 times thermal noise. That is,
a one nanometer overlap between a (4,4) and a (9,9) nanotube takes about
252 times \(k_B T\) to break, implying this event will
essentially never occur from thermal noise. Even a 0.25 nanometer
overlap would be 63 times thermal noise, again implying the link would
effectively never be broken by thermal noise.

We conclude that a modest overlap between one (4,4) and one (9,9)
nanotube would result in a link effectively immune to thermal noise.
Multiple such links, as would occur in a three-dimensional ``jungle
gym'' of 6-way blocks, would be even more stable.

\begin{figure}[htbp]
  \centering
  \hypertarget{fig:125-picture-1}{}%
  \includegraphics[width=3.3042in,height=0.72\textheight,keepaspectratio]{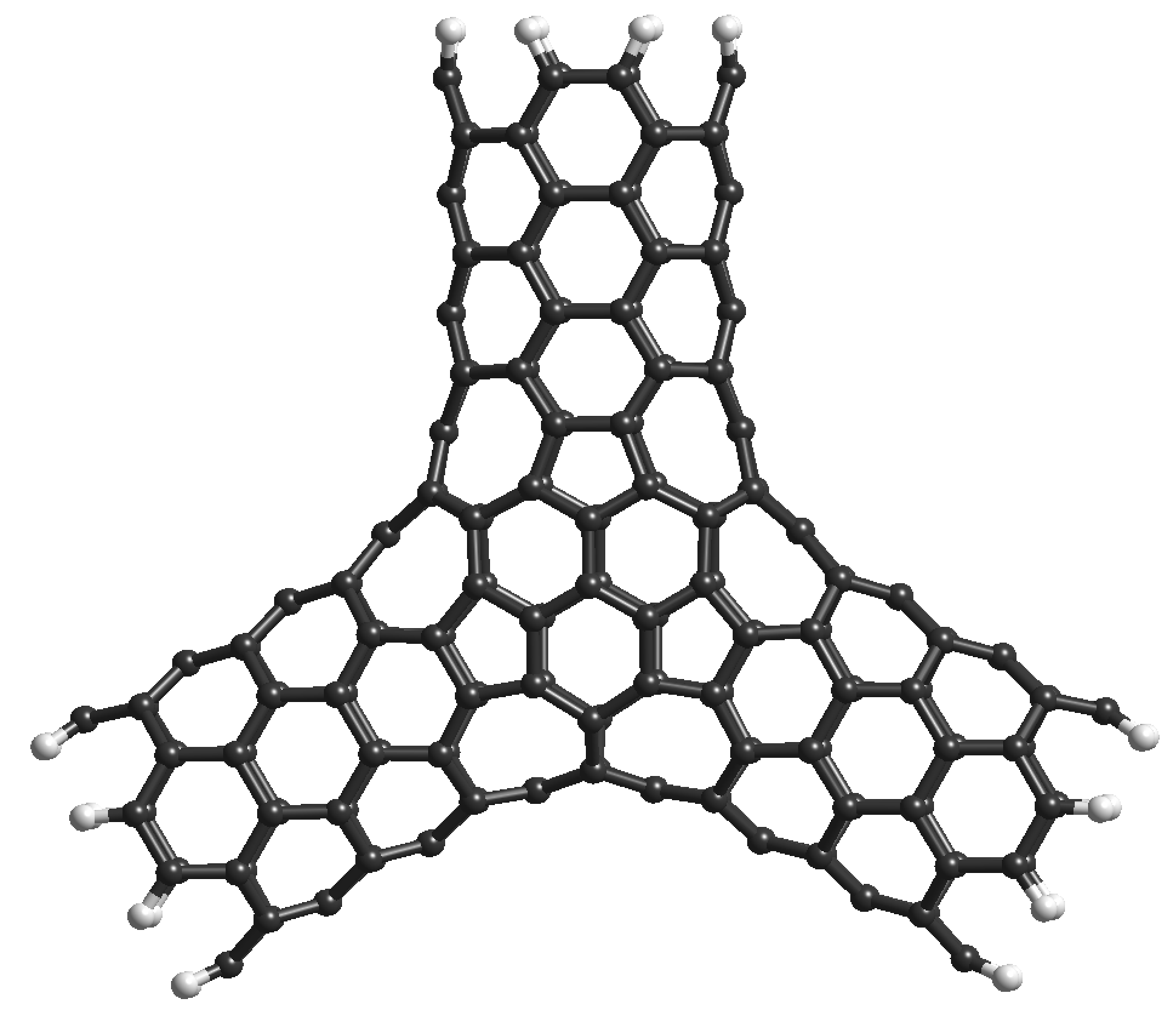}
  \caption{Planar three-way nanotube connector.}
  \label{fig:planar-three-way-nanotube-connector}
\end{figure}

Figure~\ref{fig:planar-three-way-nanotube-connector} shows a 224 atom
planar three-way block with three (4,4) nanotubes. Again, it is composed
of only five-, six-, and seven-membered rings.

\begin{figure}[htbp]
  \centering
  \hypertarget{fig:126-picture-1}{}%
  \includegraphics[width=3.2338in,height=0.72\textheight,keepaspectratio]{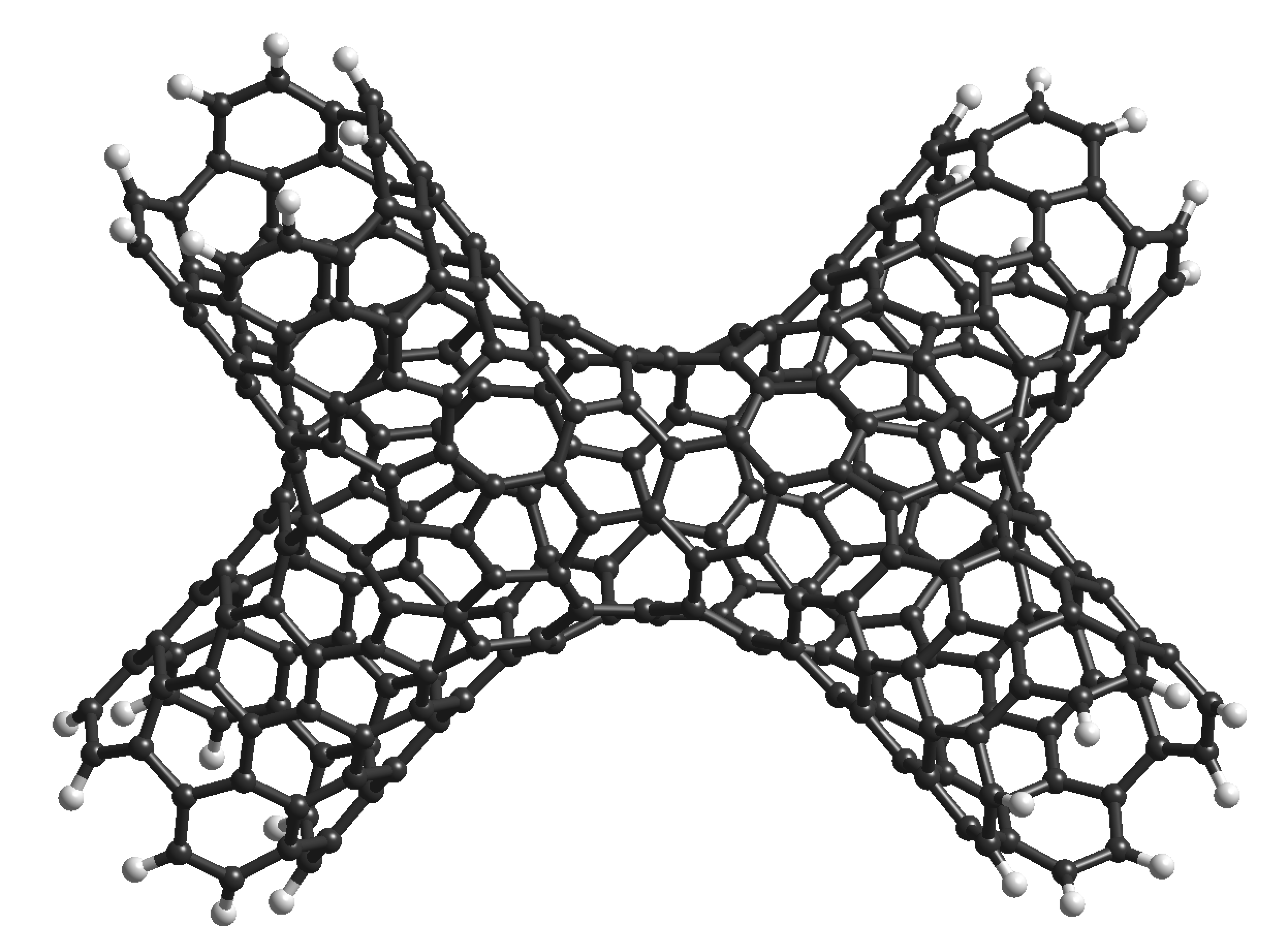}
  \caption{Four-way nanotube connector.}
  \label{fig:four-way-nanotube-connector}
\end{figure}

Figure~\ref{fig:four-way-nanotube-connector} shows a 336 atom 4-way block
with four (4,4) nanotubes, also composed of only five-, six-, and seven-membered rings.

\begin{figure}[htbp]
  \centering
  \hypertarget{fig:127-picture-1}{}%
  \includegraphics[width=2.7695in,height=0.72\textheight,keepaspectratio]{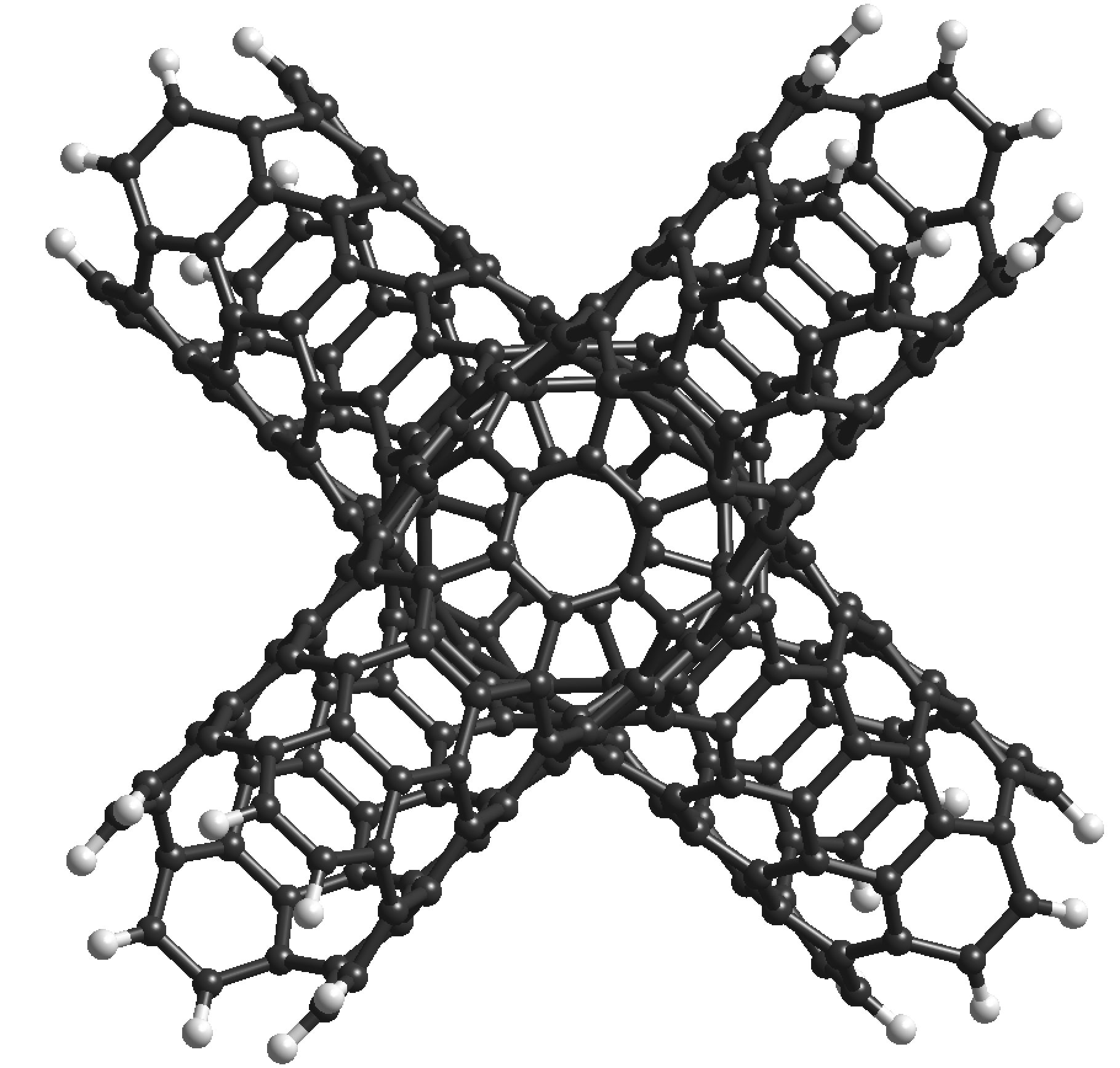}
  \caption{Additional view of a six-way XYZ nanotube connector.}
  \label{fig:six-way-xyz-connector-additional-view}
\end{figure}

Figure~\ref{fig:six-way-xyz-connector-additional-view} shows an additional view of a six-way XYZ nanotube connector.

\begin{figure}[htbp]
  \centering
  \hypertarget{fig:128-picture-1}{}%
  \includegraphics[width=2.71in,height=0.72\textheight,keepaspectratio]{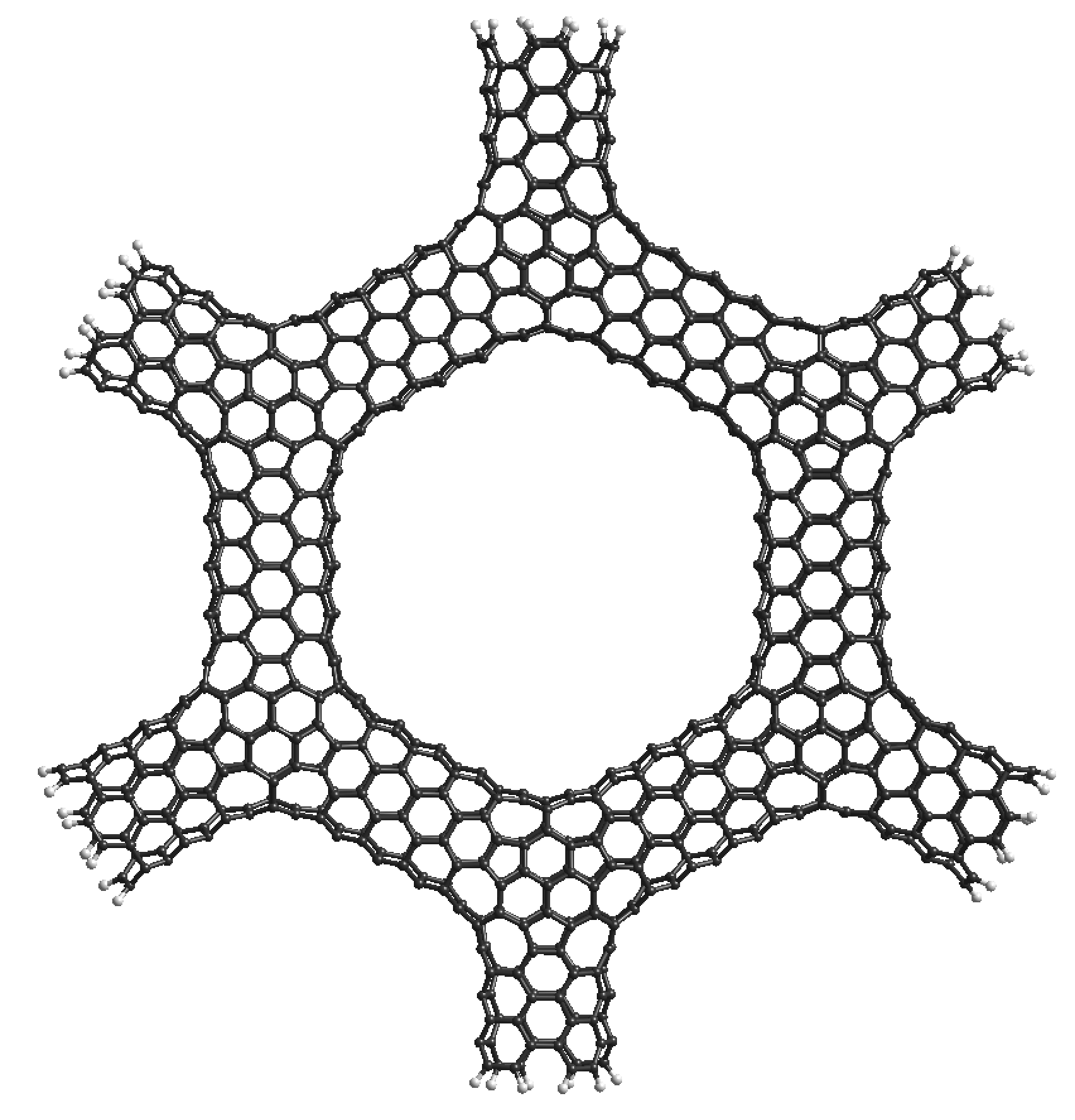}
  \caption{Planar six-way connector assembled from six three-way blocks.}
  \label{fig:planar-six-way-connector-assembled-from-six-three-way-blocks}
\end{figure}

We combine six reduced size (164 atom) 3-way blocks to create a 984 atom
6-way planar block (Figure~\ref{fig:planar-six-way-connector-assembled-from-six-three-way-blocks}).

\begin{figure}[htbp]
  \centering
  \hypertarget{fig:129-picture-1}{}%
  \includegraphics[width=2.1119in,height=0.72\textheight,keepaspectratio]{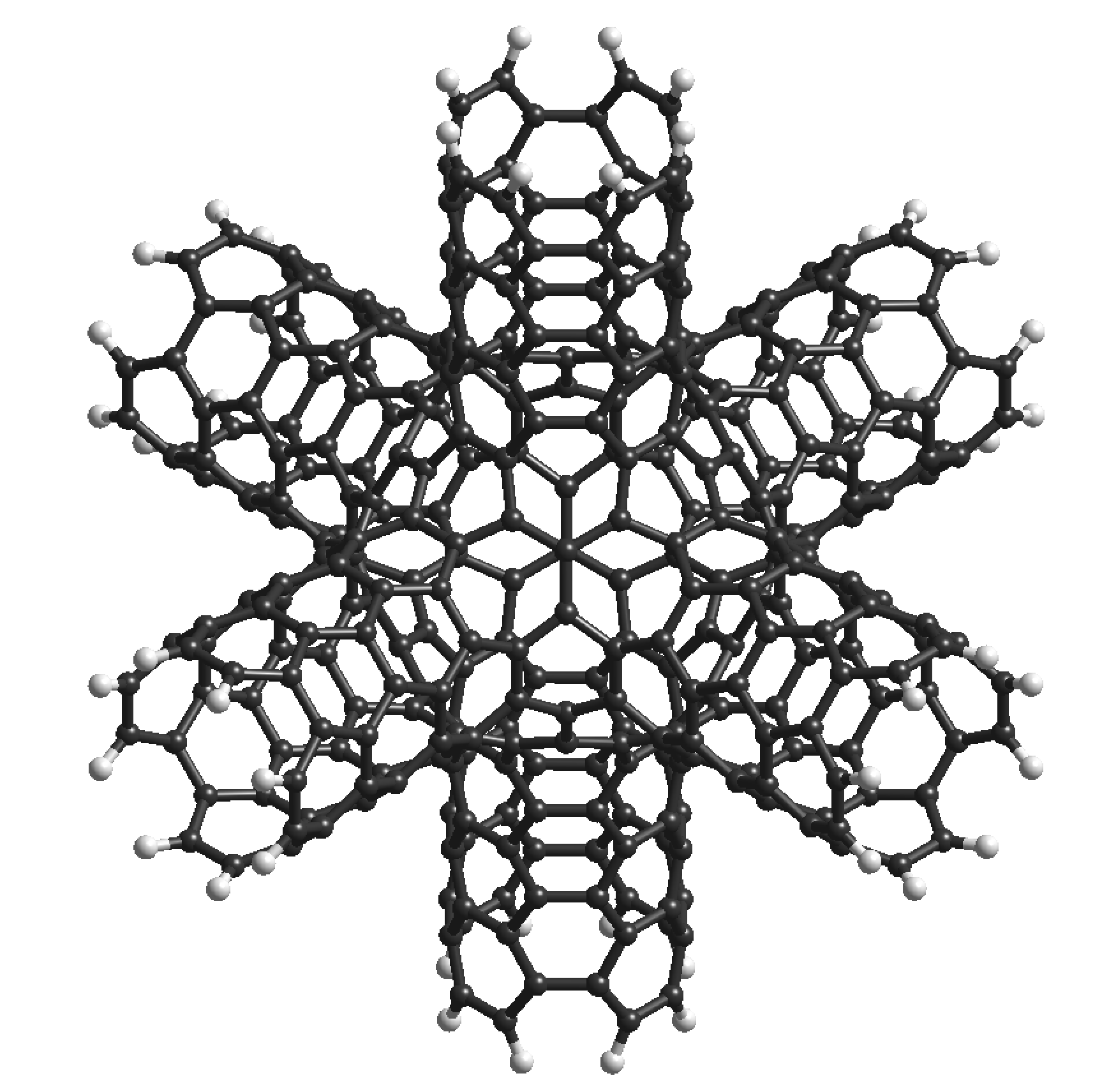}
  \caption{View showing the three-fold symmetry of a six-way XYZ connector.}
  \label{fig:view-showing-the-three-fold-symmetry-of-a-six-way-xyz-connector}
\end{figure}

If we look at the 6-way XYZ block from a different perspective, we can
see the three-fold symmetry inherent in a cube (Figure~\ref{fig:view-showing-the-three-fold-symmetry-of-a-six-way-xyz-connector}).

\begin{figure}[htbp]
  \centering
  \hypertarget{fig:130-picture-1}{}%
  \includegraphics[width=2.8333in,height=0.72\textheight,keepaspectratio]{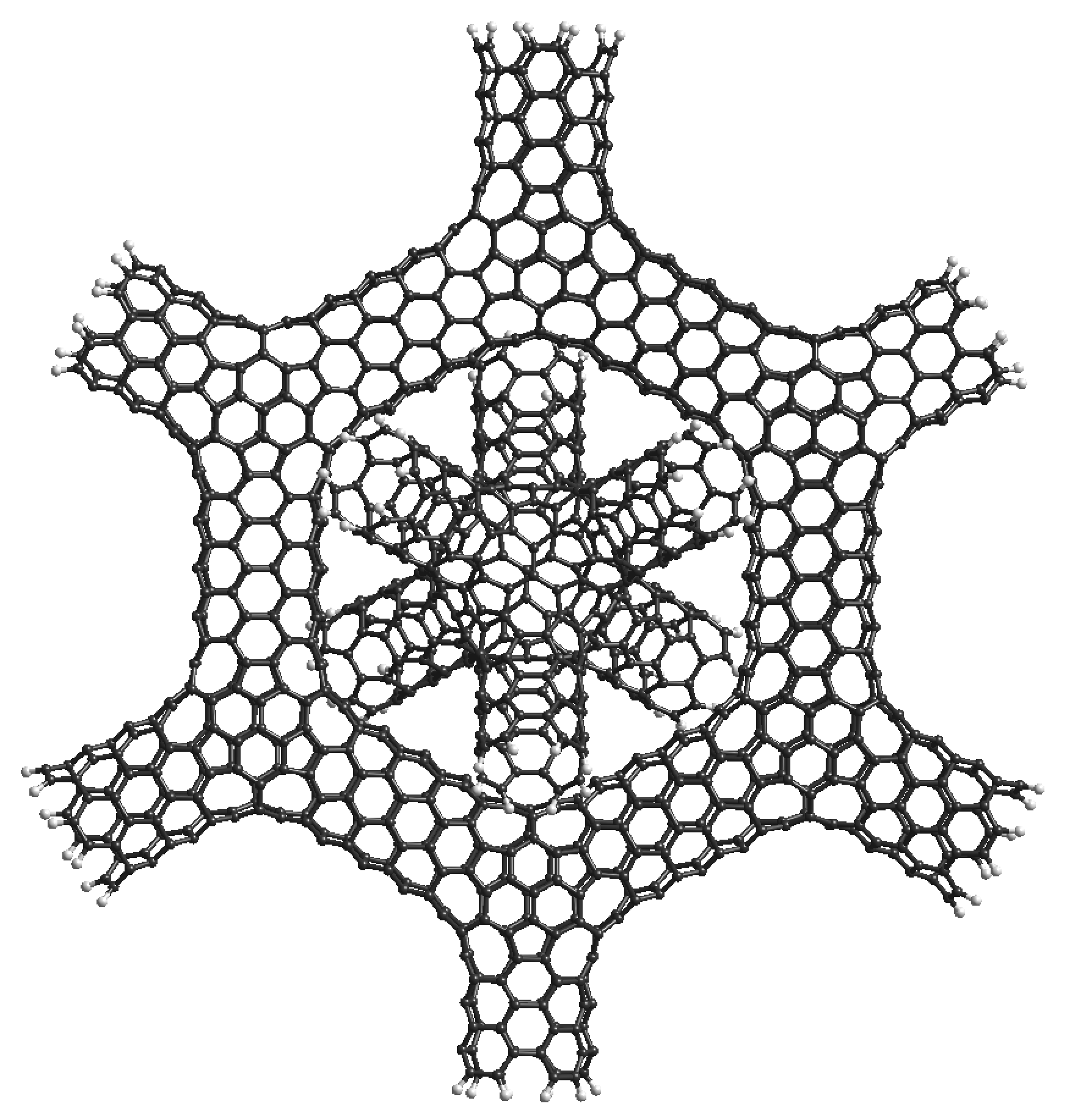}
  \caption{Twelve-way space-frame node combining planar and XYZ connectors.}
  \label{fig:twelve-way-space-frame-node-combining-planar-and-xyz-connectors}
\end{figure}

If we trap the 6-way XYZ block in the planar 6-way block, we get a 984 +
416 = 1,400 atom 12-way assembly which can be used as a node in a space
frame (Figure~\ref{fig:twelve-way-space-frame-node-combining-planar-and-xyz-connectors}).

\begin{figure}[htbp]
  \centering
  \hypertarget{fig:131-picture-1}{}%
  \includegraphics[width=3.0042in,height=0.72\textheight,keepaspectratio]{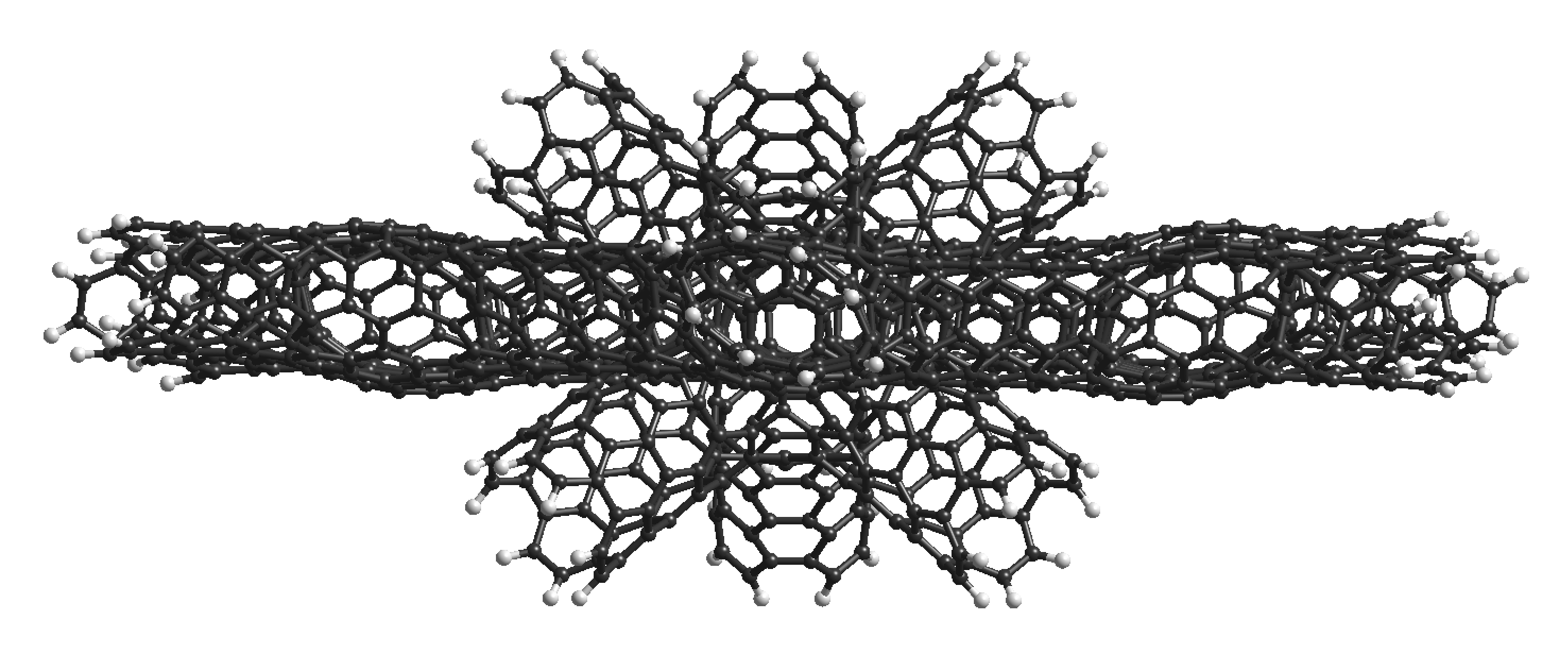}
  \caption{Additional view of the twelve-way space-frame node.}
  \label{fig:additional-view-of-the-twelve-way-space-frame-node}
\end{figure}

Figure~\ref{fig:additional-view-of-the-twelve-way-space-frame-node} shows an additional view of the twelve-way space-frame node.

\subsubsection{Assembling space frames}\label{assembling-space-frames}

A specific assembly sequence for a space frame depends on the order in
which the nodes and struts are assembled. While it would be most
pleasant if all assembly sequences were valid, this is not always the
case. If we wish to add the final node (the final 12-way strut) to the
middle of a space frame, there are issues of access. Even if we have
access, if linking two nodes requires that we first pull them apart
before being able to properly connect them, then we require enough
flexibility in what has been built so far to allow us to pull the
relevant nodes further apart than they will be in the final structure.
And if we wish to repair a space frame by removing a node, routing it
out of the space frame through a series of channels, and replacing it with
a node brought in through a series of channels, our difficulties
increase.

How can we insert a new 12-way block into the middle of an existing
space frame? If we assume that a single node in a space frame is
missing, even assuming we had access to put a new node into place, we'd
then have the problem of wrapping the (9,9) linker around the abutting
(4,4) nanotube ends to be linked. This would require the ability to pull
the ends apart far enough to slide the (9,9) linker onto both ends. This
might or might not be possible, depending on the length of the struts in
the space frame and our ability to push them aside during the joining
process.

Consider, however, the problem of building an arbitrary space frame de
novo.

We could divide the final assembled space frame into two halves along a
plane perpendicular to one of the twelve struts coming from a node (a
node is just the 12-way block). This would allow us to separate the two
halves far enough apart to slip the (9,9) linkers onto the exposed (4,4)
nanotubes on one half, and then bring the two halves together in a
single assembly operation.

Alternatively, we might design a different linker which could be wrapped
around a (4,4) nanotube without having to move it. Such a linker might
be U shaped, and could simply be slipped into place. This would
sacrifice some of the van der Waals surface area used to keep the butt
ends of the two (4,4) nanotubes together, but would simplify assembly.

By combining the 3-way, 4-way, XYZ 6-way, planar 6-way, and 12-way
blocks we can build more complex structures. The 12-way block lets us
build rigid space-frame lattices.

\subsubsection{Other chiralities}\label{other-chiralities}

\begin{figure}[htbp]
  \centering
  \hypertarget{fig:132-picture-1}{}%
  \includegraphics[width=6.25in,height=0.72\textheight,keepaspectratio]{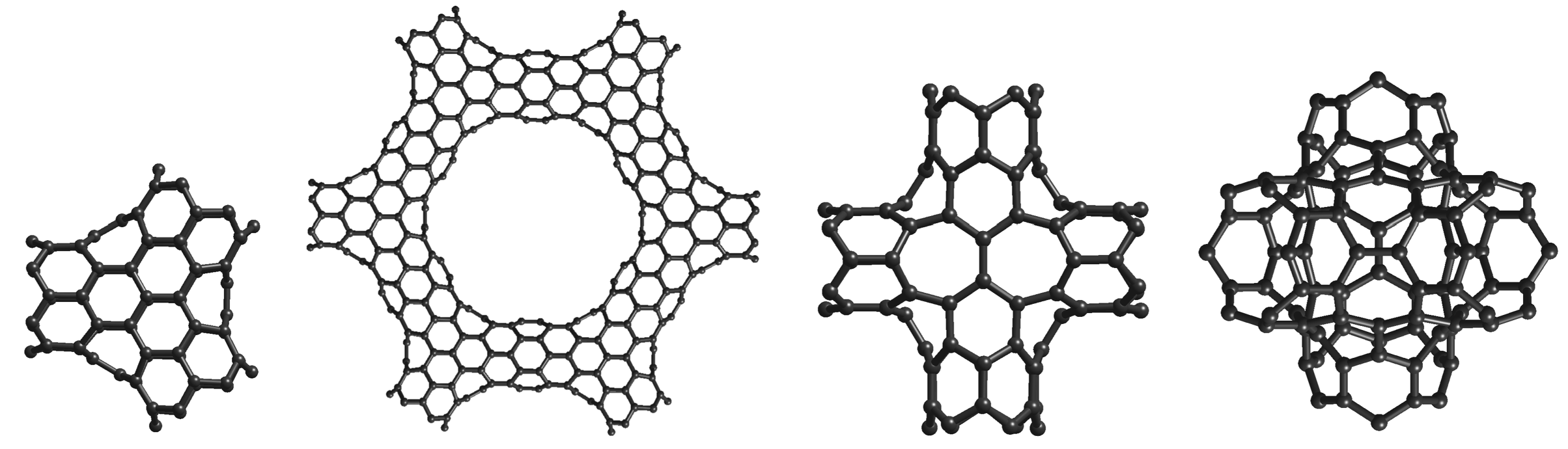}
  \caption{Nanotube building block with (6,0) chirality.}
  \label{fig:nanotube-building-block-with-6-0-chirality}
\end{figure}

Although we constructed the 3-way and other structures from (4,4)
nanotubes, the same thing can be done with other chiralities, for
example a (6,0) nanotube (Figure~\ref{fig:nanotube-building-block-with-6-0-chirality}).

\subsection{Fusing AP Blocks in the
fabricator}\label{fusing-ap-blocks-in-the-fabricator}

We generally assume that AP Blocks are manufactured in the fabricator
and then assembled either by the workstation or the internal assembly
arm of the SRU. However, in some cases it might be more convenient to
assemble some AP Blocks using the fabricator. In particular, the
fusion\footnote{Fusion operations involve the formation of covalent bonds,
  typically by pressing two reactive surfaces together. An example might
  be the diamond \((110)\) surface. It is stable against reconstruction, and
  when two such surfaces are pressed together with sufficiently accurate
  alignment, they should fuse to form a single unbroken diamond crystal
  structure. The \((100)\) surface has a known reconstruction, and when two
  such surfaces are pressed together they may form covalent bonds,
  possibly as four-membered rings or double bonds, without continuing
  the diamond crystal structure.} of two AP Blocks might better be done by the
fabricator. While extensive fusion operations of AP Blocks within the
fabricator run into size restrictions, a few AP Blocks could be fused
into a single assembly. This might be particularly advantageous in the
SRU fabricator, as it can hold and position four molecular tools
simultaneously during the fusion process, facilitating simultaneous
operations.

This raises an interesting point: in convergent assembly (see
\hyperref[convergent-assembly-and-error-mitigation]{Convergent assembly
and error mitigation (Section~\ref*{convergent-assembly-and-error-mitigation})}), an important component of the process is to
inspect and reject defective sub-assemblies before proceeding with
further assembly operations. By this means, it is possible to manufacture
large assemblies with high reliability even when the manufacture of the
sub-assemblies is error prone.

In our case, we want to inspect and reject defective AP Blocks within
the SRU fabricator prior to fusing them into larger structures. This
assumes there is an error rate involved in manufacturing AP Blocks which
is large enough that it must be mitigated. We consider a simple example.

\begin{figure}[htbp]
  \centering
  \hypertarget{fig:133-picture-1}{}%
  \includegraphics[width=6.25in,height=0.72\textheight,keepaspectratio]{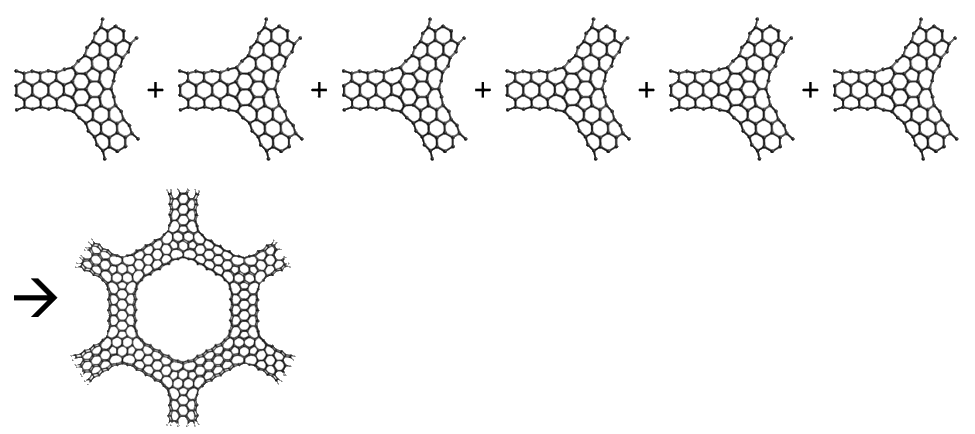}
  \caption{Assembly of a planar six-way connector from six three-way connectors.}
  \label{fig:assembly-of-a-planar-six-way-connector-from-three-three-way-connectors}
\end{figure}

We want to make a 6-way planar connector from six 3-way connectors (Figure~\ref{fig:assembly-of-a-planar-six-way-connector-from-three-three-way-connectors}).

However, we want to mitigate the risk that one of the 3-way connectors
is defective.

We assume that one arm of a 3-way connector can be fused with one arm
of another 3-way connector.

\begin{figure}[htbp]
  \centering
  \hypertarget{fig:134-picture-1}{}%
  \includegraphics[width=6.25in,height=0.72\textheight,keepaspectratio]{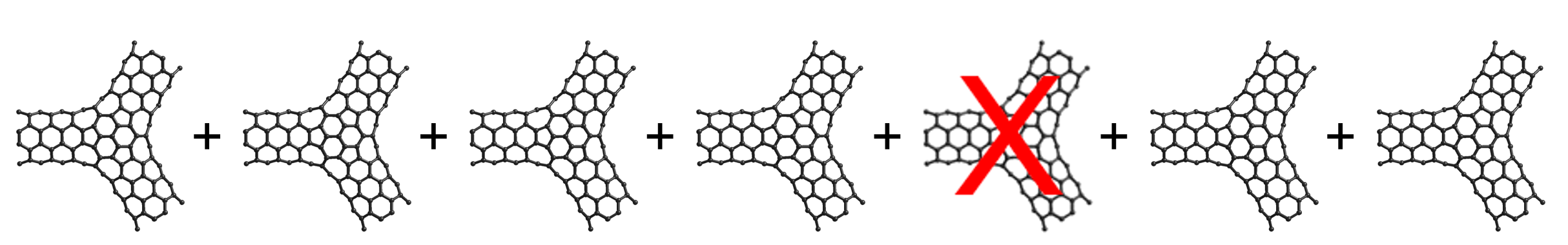}
  \caption{Redundant three-way connectors for assembly despite a defective block.}
  \label{fig:redundant-three-way-connectors-for-assembly-despite-a-defective-block}
\end{figure}

To mitigate the risk that one 3-way connector is defective, and
therefore that fabrication of the planar six-way connector fails, the
fabricator makes seven 3-way connectors. We assume one is defective for
purposes of this example (Figure~\ref{fig:redundant-three-way-connectors-for-assembly-despite-a-defective-block}).

We
are, however, using the broadcast architecture. How do we efficiently
deal with this case without a combinatorial explosion of instructions?

First, the SRU fabricator manufactures seven 3-way connectors and places
them on seven storage sites, numbered from one through seven. After
completing this task, the defective unit is identified. This might be
done by testing during manufacture to identify a failed mechanosynthetic
step, or by testing after the fact to determine that one of the 3-way connectors is defective.
Whenever the testing is conducted, we assume the defective unit is
identified and disposed of.

At this point, we have seven storage sites holding six successfully
manufactured 3-way connectors and one empty storage site. These seven
sites would be physical locations within the SRU fabricator.

Now we broadcast the following sequence of instructions:

If siteNumber 1 is empty, Move 3-way connector at siteNumber 2 to
siteNumber 1

If siteNumber 2 is empty, Move 3-way connector at siteNumber 3 to
siteNumber 2

If siteNumber 3 is empty, Move 3-way connector at siteNumber 4 to
siteNumber 3

If siteNumber 4 is empty, Move 3-way connector at siteNumber 5 to
siteNumber 4

If siteNumber 5 is empty, Move 3-way connector at siteNumber 6 to
siteNumber 5

If siteNumber 6 is empty, Move 3-way connector at siteNumber 7 to
siteNumber 6

(Do loops must be unrolled before they are broadcast. The actual
broadcast instructions must be fully decoded before they are
transmitted, as each SRU can only execute very simple instructions.)

The number of instructions broadcast to carry out these operations is
negligible compared with the much larger number of fully decoded
mechanosynthetic instructions that were broadcast to actually
manufacture the seven 3-way connectors.

Following completion of this instruction sequence, we now have six 3-way
connectors in sites one through six, waiting to be assembled into the
6-way planar connector.

In this example, if two connectors are defective, we cannot make the
desired six-way planar connector. This might result in a fail-stopped
SRU unless some other redundancy mechanism can deal with this error.
Fail-stop is acceptable if the probability of its occurrence is low
enough.

This concept generalizes to larger numbers of parts that have more
failures. The essential concept is that we manufacture enough more of
any particular type of AP Block to reduce the probability of running out
of that part to an acceptably low level. Further, this risk mitigation
can take place within the SRU fabricator provided the number of buffered
parts does not exceed the limits of the storage capacity of the SRU
fabricator.

This approach effectively allows the fabricator to make larger assemblies with more atoms than might first appear to be the case. It does require that the assemblies be decomposable into directly manufacturable AP Blocks that can be fused (or otherwise linked) together into a single larger structure.

\subsubsection{A question of terminology}\label{a-question-of-terminology}

Assume we use the method outlined above to make a 4,000 atom block from
five 800 atom blocks. The 800 atom blocks should clearly be called
``blocks'', because (a) they were manufactured in the fabricator, which
normally makes blocks; (b) they were manufactured using a
single reaction sequence; and (c) they form a single covalently
bonded network of atoms. These five blocks satisfy our 1,000 atom limit
on block size. However, the 4,000 atom ``block'' is larger than our
1,000 atom limit, even though it was made in the fabricator. It was not
made using a single reaction sequence. Instead, it was assembled from
five bona fide blocks. Should we call the assembly of five blocks an
``assembly'' because that's how it was made, or should we call it a
``block'' because a more reliable fabricator, able to make it in a
single reaction sequence, would legitimately call it a ``block'', or
should we call it a ``block'' because the fabricator made it, and we're
going to call anything the fabricator makes a ``block''?

To add to our confusion, the SRU's internal assembly arm can carry out
assembly operations, and some assembly operations fuse blocks together
into single covalently bonded networks of atoms. If the internal assembly
arm of the SRU manufactured our 4,000 atom assembly by assembling five
800 atom blocks, is it a ``block'' or an ``assembly''? Normally, the
SRU's internal assembly arm only makes assemblies and never blocks. Do
we call this an ``assembly'' because it was made by the SRU? Or an
``assembly'' because the operations that made it were assembly
operations? Or a ``block'' because it's a single covalently bonded
network of atoms?

As there does not appear to be a single answer that satisfies all our
goals, for purposes of this paper a ``block'' is anything made by a
single reaction sequence. If two blocks, each consisting of many atoms,
are fused together, the result is called an ``assembly'' whether the
fusion was done by the SRU or the fabricator.

From this perspective, only the fabricator makes blocks, but it also has
a limited capability to assemble blocks into assemblies. The SRU, using
the internal assembly arm, can only assemble blocks and assemblies of
blocks into assemblies.

This answer is not ideal, because we don't know, just by looking at a
structure, whether it is a block or an assembly. We only find out if we
ask about its history. But it does mean that only fabricators make
blocks, even though they can dabble in assembly, and the SRU only
assembles, even if some assemblies are single networks of covalently
bonded atoms.

\subsection{Graphene sheets from
coronene}\label{graphene-sheets-from-coronene}

\begin{figure}[htbp]
  \centering
  \hypertarget{fig:135-picture-1}{}%
  \includegraphics[width=5.1458in,height=0.72\textheight,keepaspectratio]{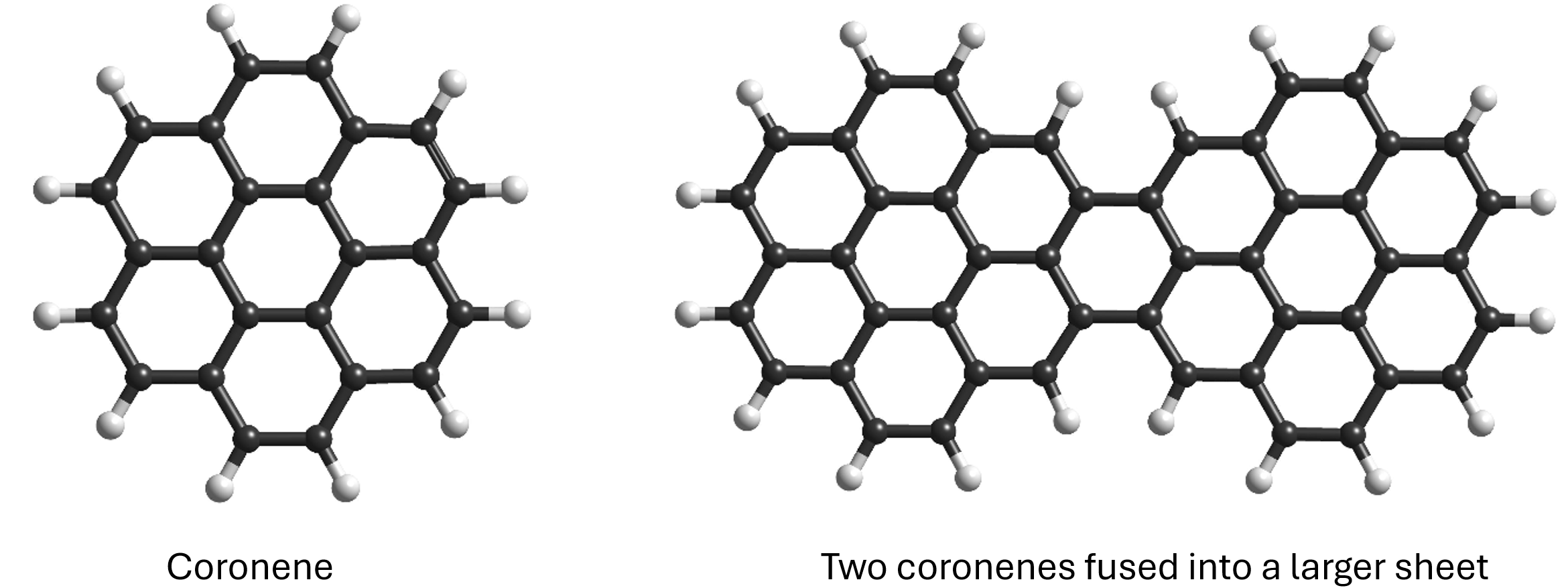}
  \caption{Growth of a graphene sheet by fusing coronene blocks.}
  \label{fig:growth-of-a-graphene-sheet-by-fusing-coronene-blocks}
\end{figure}

\begin{figure}[htbp]
  \centering
  \hypertarget{fig:136-picture-1}{}%
  \includegraphics[width=2.8638in,height=0.72\textheight,keepaspectratio]{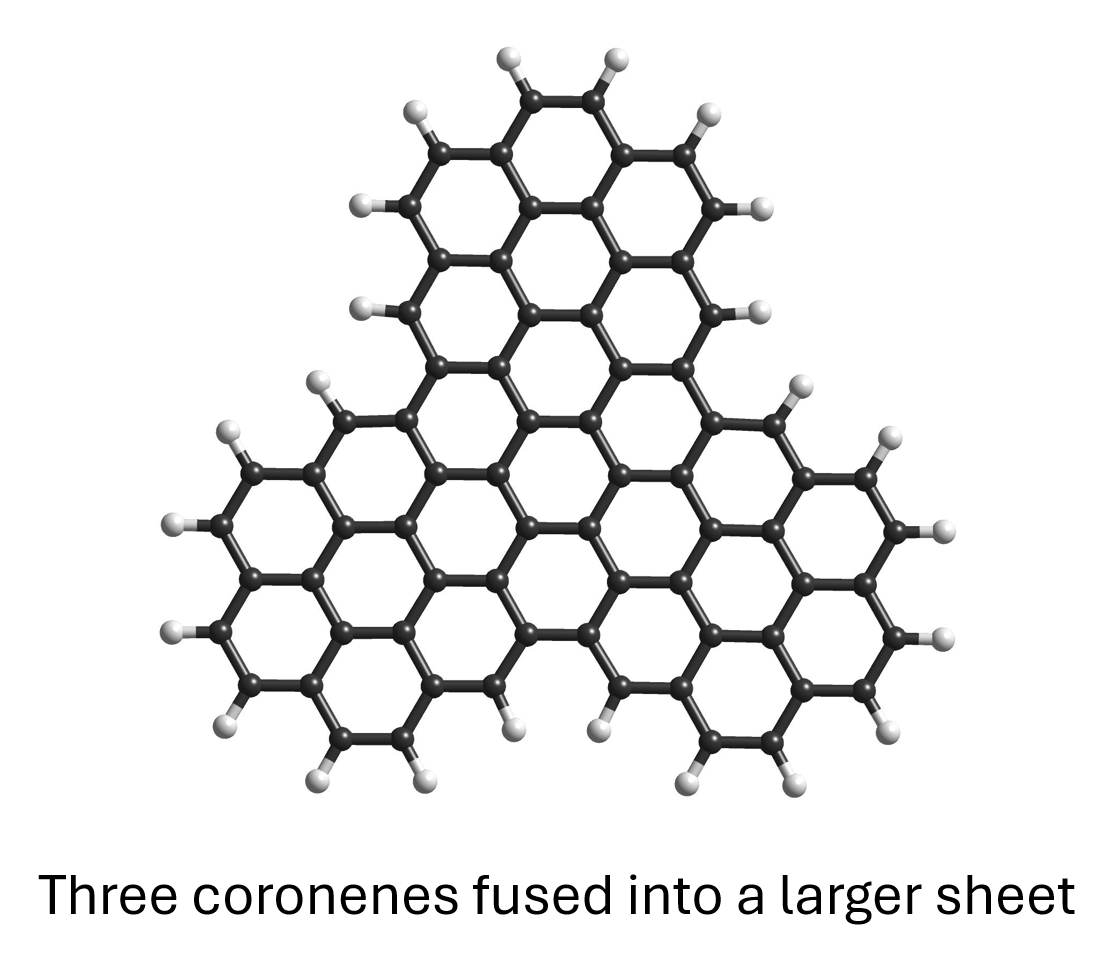}
  \caption{Additional view of a graphene sheet assembled from coronene blocks.}
  \label{fig:additional-view-of-a-graphene-sheet-assembled-from-coronene-blocks}
\end{figure}

We might use coronene as an AP Block and use it to make larger graphene
sheets in the fabricator. By dehydrogenating the edges of two coronene
molecules, we can fuse them together into a larger graphene sheet. By
fusing this larger sheet with another coronene molecule, we can make a
yet larger graphene sheet
(Figures~\ref{fig:growth-of-a-graphene-sheet-by-fusing-coronene-blocks}
and~\ref{fig:additional-view-of-a-graphene-sheet-assembled-from-coronene-blocks}).

\subsection{Simple AP Blocks using
Ge}\label{simple-ap-blocks-using-ge}

\begin{figure}[htbp]
  \centering
  \hypertarget{fig:137-picture-1}{}%
  \includegraphics[width=1.0417in,height=0.72\textheight,keepaspectratio]{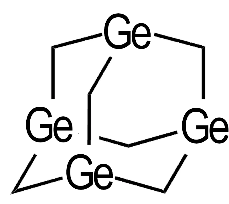}
  \caption{Chemical structure of a germanium-substituted adamantane building block.}
  \label{fig:chemical-structure-of-a-germanium-substituted-adamantane-building-block}
\end{figure}

Figure~\ref{fig:chemical-structure-of-a-germanium-substituted-adamantane-building-block} shows the simple AP Block \href{https://pubchem.ncbi.nlm.nih.gov/compound/101497703}{1,3,5,7-tetragermatricyclo[3.3.1.1\textsuperscript{3,7}]decane}.

By removing the hydrogen atoms from the germanium atoms, we would be
left with four germanium radicals that would readily bond to other
germanium radicals on other molecules. If the adamantane cage remains
stable, the resulting minimal AP Blocks might be used to build a wide
range of structures. Whether this approach, in vacuum, would allow
physical construction of the obvious set of design possibilities, and
whether this set of design possibilities would encompass a workstation
fabricator, are both open questions. The primary observation is that
remarkably simple AP Blocks open a very wide design space, making it
reasonable that modest increases in the AP Block atom count should open
a design space large enough to encompass a workstation fabricator, and a
somewhat larger increase in the atom count should make it less difficult
to actually find a design in that somewhat larger design space. That is,
search is easier when there are fewer constraints. A sufficiently small
search space will have no solutions. Increasing the search space might
admit one or two solutions, but they might require examining most of the
search space to find. Further increasing the search space can make it
easier to find solutions because there are fewer arbitrary constraints
to deal with.

\begin{figure}[htbp]
  \centering
  \hypertarget{fig:138-picture-1}{}%
  \includegraphics[width=4.9094in,height=0.72\textheight,keepaspectratio]{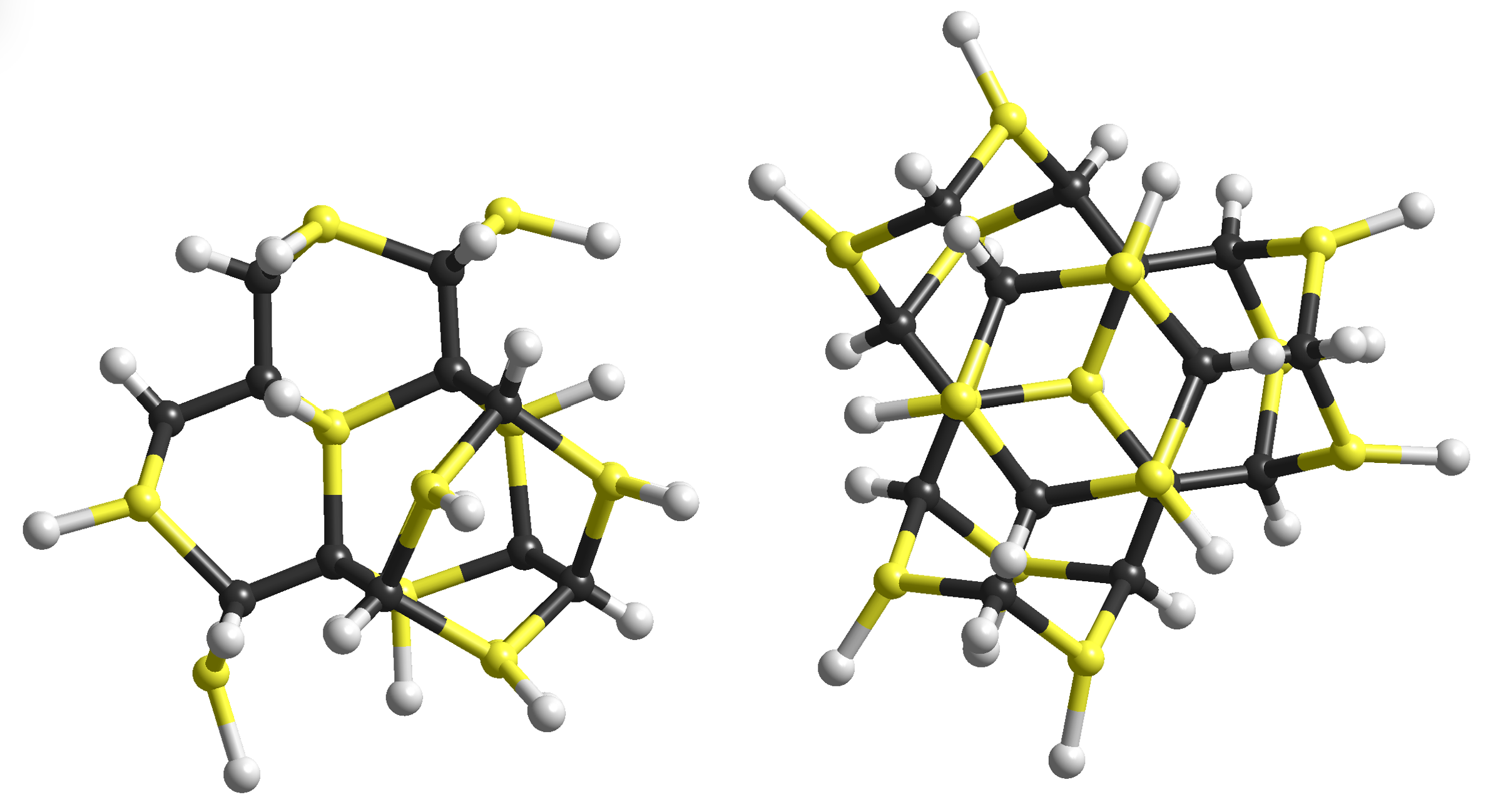}
  \caption{Complementary germanium-carbon adamantane building blocks.}
  \label{fig:complementary-germanium-carbon-adamantane-building-blocks}
\end{figure}

\begin{figure}[htbp]
  \centering
  \hypertarget{fig:139-picture-1}{}%
  \includegraphics[width=4.6276in,height=0.72\textheight,keepaspectratio]{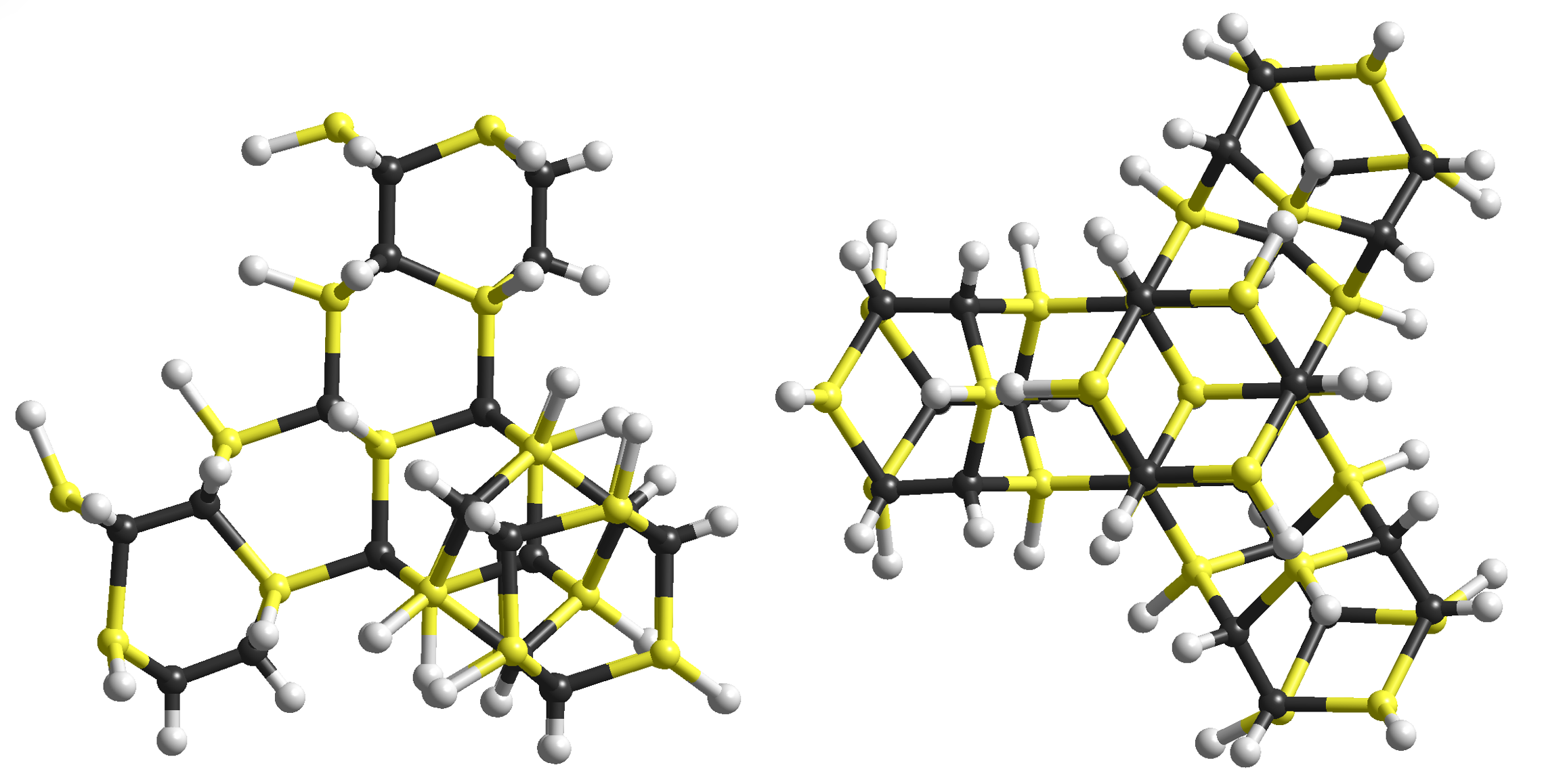}
  \caption{Assembly of complementary germanium-carbon adamantane blocks.}
  \label{fig:assembly-of-complementary-germanium-carbon-adamantane-blocks}
\end{figure}

Another candidate set of larger tetrahedral AP Blocks might be assembled
by bonding two blocks together by using Ge radicals on their surfaces.
These two blocks are both based on a substituted GeC adamantane core.
They fit together like the two elements in a zinc blende crystal lattice
structure. They are illustrated in Figures~\ref{fig:complementary-germanium-carbon-adamantane-building-blocks} and~\ref{fig:assembly-of-complementary-germanium-carbon-adamantane-blocks}.

Figure~\ref{fig:assembly-of-complementary-germanium-carbon-adamantane-blocks} shows an assembly of complementary germanium-carbon adamantane blocks.

Notice that we assemble these blocks by placing three Ge radicals on one
block adjacent to three Ge radicals on the other block, at which point
radical-radical bonding takes place. As each block has four linkage
sites, and each linkage site has three Ge radicals, each block in the
bulk is held in place by 12 Ge-Ge bonds. Blocks on the surface would be
held in place by three, six, or nine Ge-Ge bonds. This crystal lattice
resembles an aerogel, in that there are large holes in the structure
with nodes connected by long struts. If a denser structure is desired,
one method of increasing the density might be to build several similar
interpenetrating crystal frameworks, each displaced from its neighbors
so that their atoms do not overlap. This kind of interpenetrating
crystal structure has been seen experimentally
\cite{REF101}.

It might also be interesting to see what we can build from 1,000 atoms
of C, H, and Ge if we are limited to flat \((0001)\) lonsdaleite sheets only four layers thick. These basal
planes are analogous to cubic diamond \((111)\) planes, but with different
stacking. If the \((0001)\) Ge-up faces are stable against reconstruction
(plausible), then two such faces might reversibly bond to each other.
While there is no reason to believe that design examples using this
class to carry out basic functions required by a workstation fabricator
would be difficult to find, this has not yet been confirmed.

\begin{figure}[htbp]
  \centering
  \hypertarget{fig:140-picture-1}{}%
  \includegraphics[width=5.8293in,height=0.72\textheight,keepaspectratio]{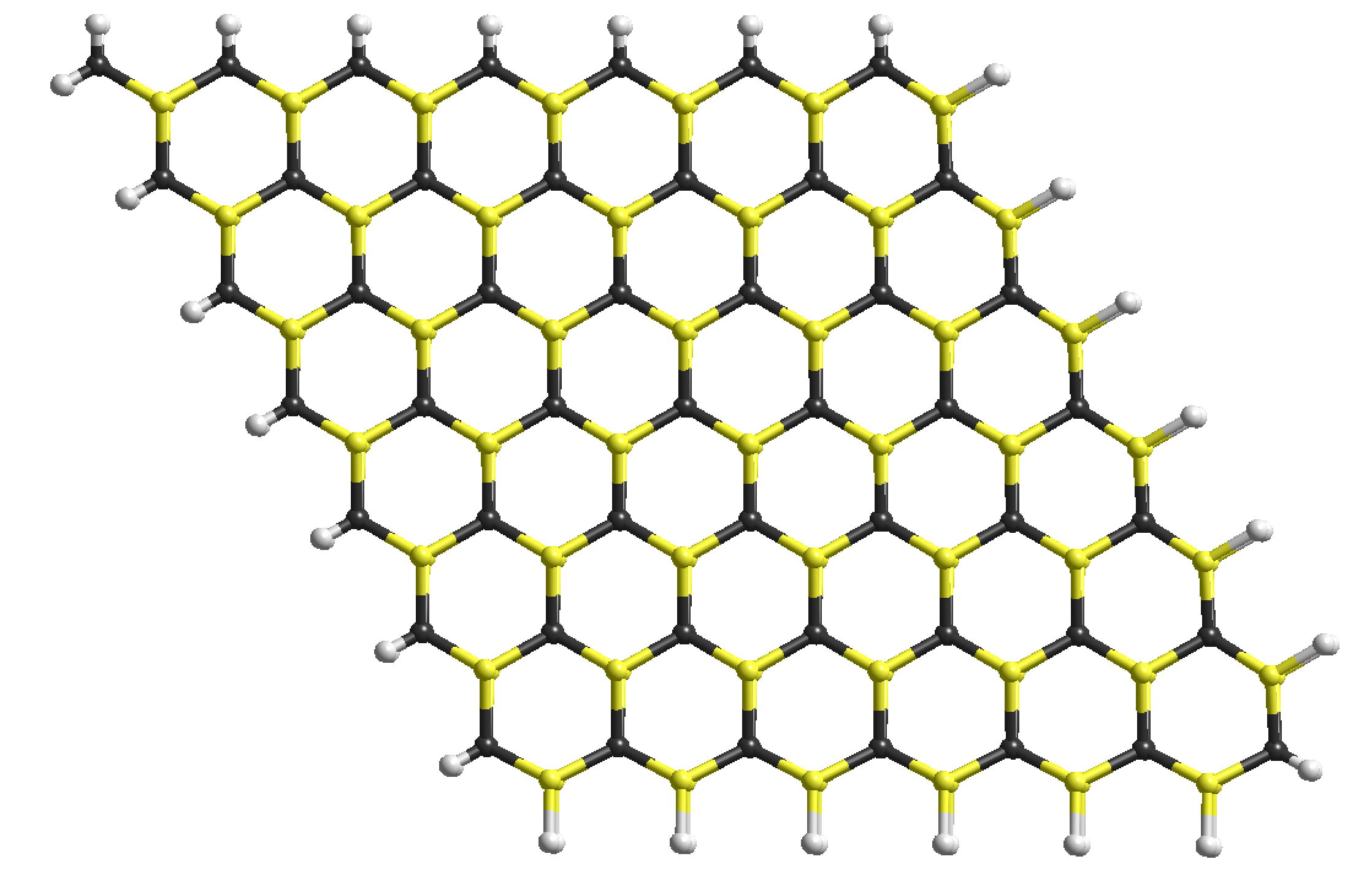}
  \caption{Germanium-carbon thin-sheet building block.}
  \label{fig:germanium-carbon-thin-sheet-building-block}
\end{figure}

We show an example (Figure~\ref{fig:germanium-carbon-thin-sheet-building-block}).

\begin{figure}[htbp]
  \centering
  \hypertarget{fig:141-picture-1}{}%
  \includegraphics[width=6.25in,height=0.72\textheight,keepaspectratio]{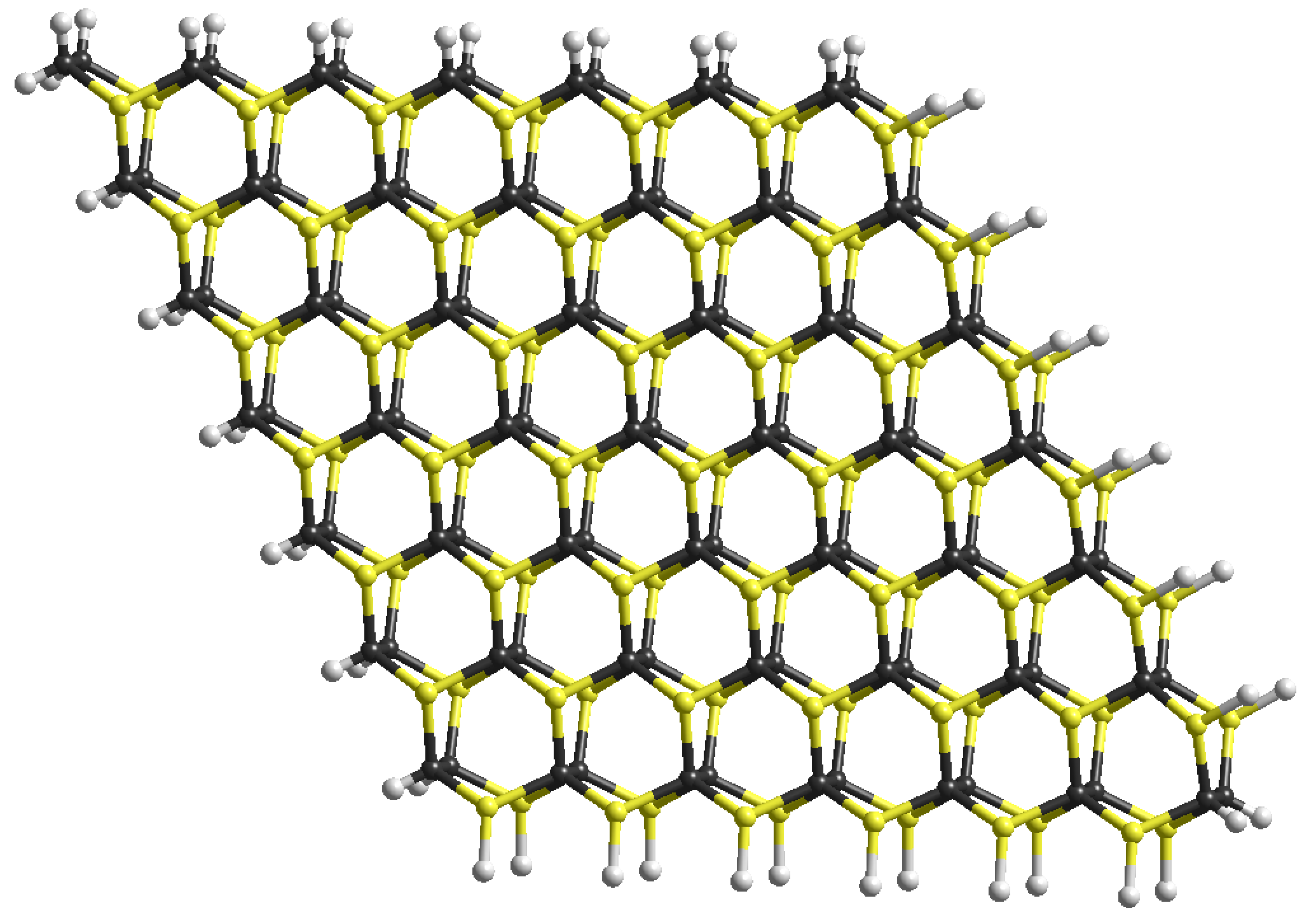}
  \caption{Additional view of a germanium-carbon thin-sheet building block.}
  \label{fig:additional-view-of-a-germanium-carbon-thin-sheet-building-block}
\end{figure}

Figure~\ref{fig:additional-view-of-a-germanium-carbon-thin-sheet-building-block} shows an additional view of a germanium-carbon thin-sheet building block.

\begin{figure}[htbp]
  \centering
  \hypertarget{fig:142-picture-1}{}%
  \includegraphics[width=6.25in,height=0.72\textheight,keepaspectratio]{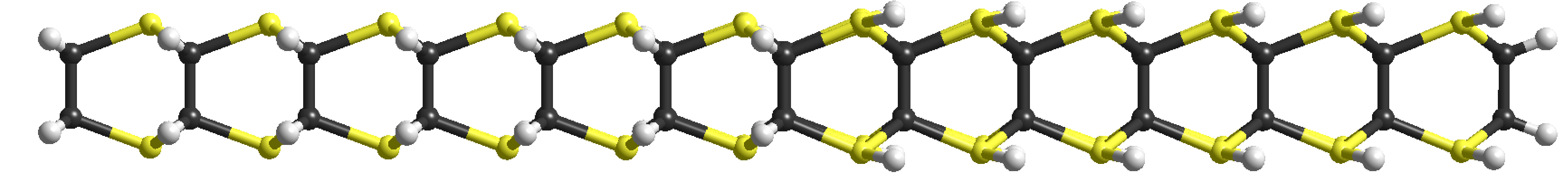}
  \caption{Bonding surfaces of a germanium-carbon thin-sheet building block.
    This AP Block has a total of 248 atoms: 54 H, 96 Ge, and 98 C.}
  \label{fig:bonding-surfaces-of-a-germanium-carbon-thin-sheet-building-block}
\end{figure}

Figure~\ref{fig:bonding-surfaces-of-a-germanium-carbon-thin-sheet-building-block} shows the bonding surfaces of a germanium-carbon thin-sheet building block.

\begin{figure}[htbp]
  \centering
  \hypertarget{fig:143-picture-1}{}%
  \includegraphics[width=6.25in,height=0.72\textheight,keepaspectratio]{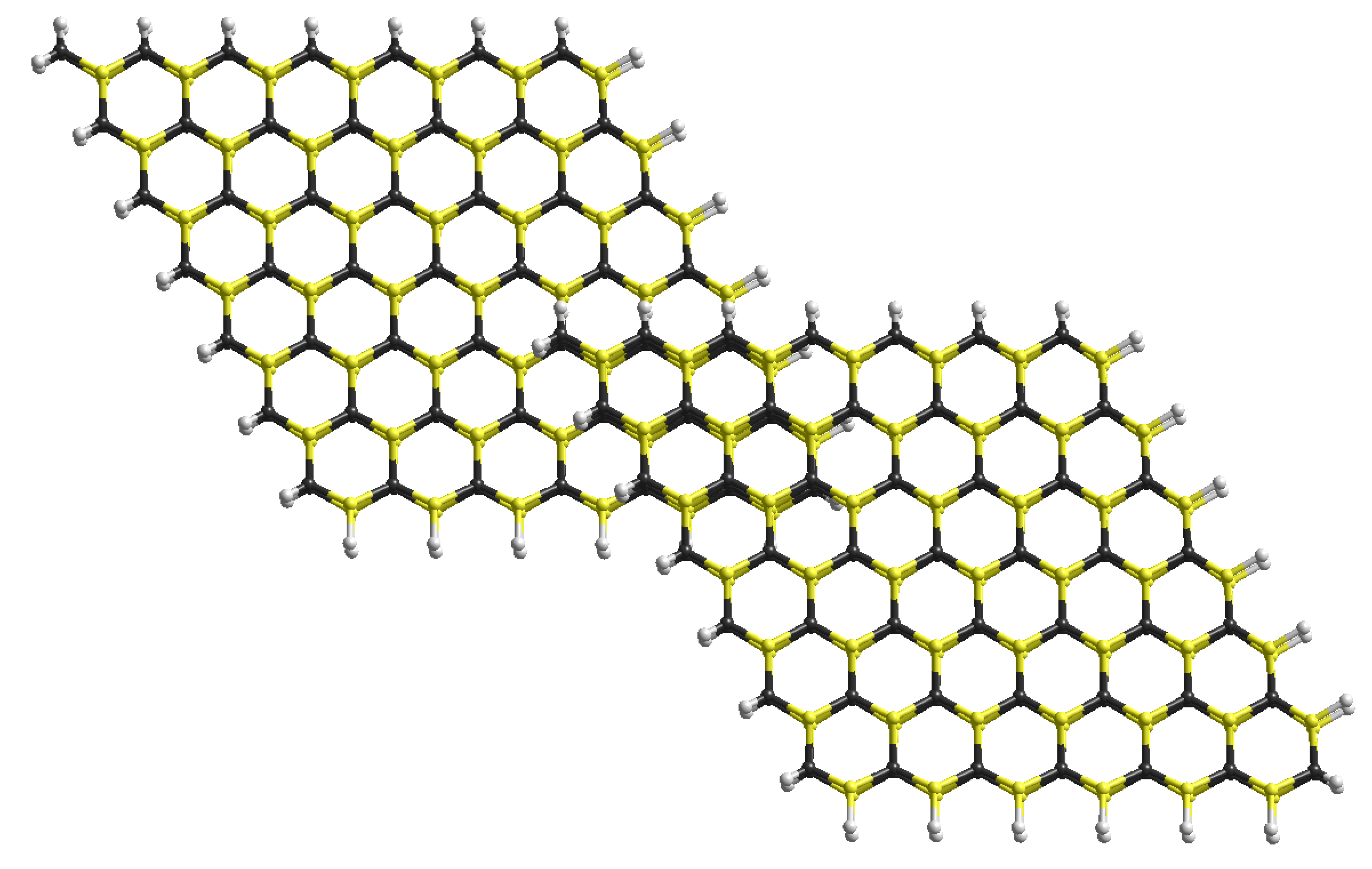}
  \caption{Overlapping germanium-carbon blocks forming a wall.}
  \label{fig:overlapping-germanium-carbon-blocks-forming-a-wall}
\end{figure}

The germanium atoms on the top and bottom are radicals, each having only
three bonds. This allows this AP Block to bond strongly to other blocks
on the top and bottom, as illustrated in Figure~\ref{fig:overlapping-germanium-carbon-blocks-forming-a-wall} with two blocks which are in
a ``quarter overlap'' structure. Technically, there is less than one
quarter overlap, as the central line of germaniums is left unbonded to
provide clearance for another block to fit adjacent to the first, but
the name seems appropriate.

\begin{figure}[htbp]
  \centering
  \hypertarget{fig:144-picture-1}{}%
  \includegraphics[width=6.25in,height=0.72\textheight,keepaspectratio]{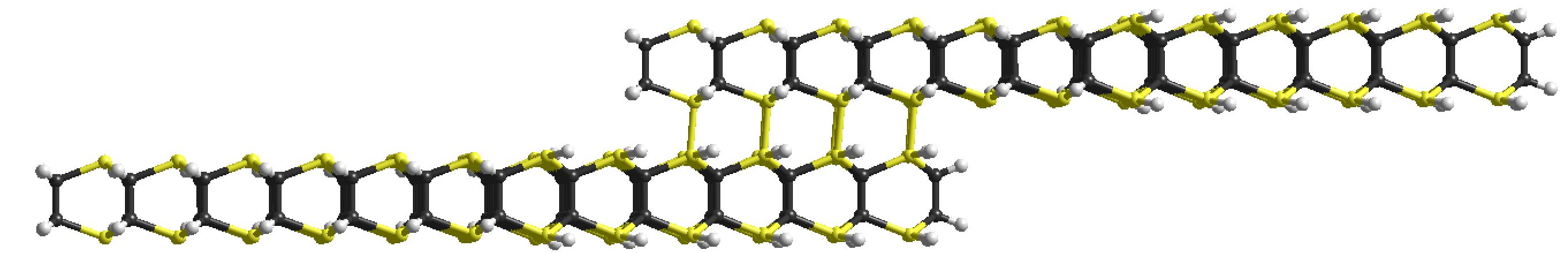}
  \caption{Additional view of overlapping germanium-carbon blocks.}
  \label{fig:additional-view-of-overlapping-germanium-carbon-blocks}
\end{figure}

Figure~\ref{fig:additional-view-of-overlapping-germanium-carbon-blocks} shows an additional view of overlapping germanium-carbon blocks.

\begin{figure}[htbp]
  \centering
  \hypertarget{fig:145-picture-1}{}%
  \includegraphics[width=6.25in,height=0.72\textheight,keepaspectratio]{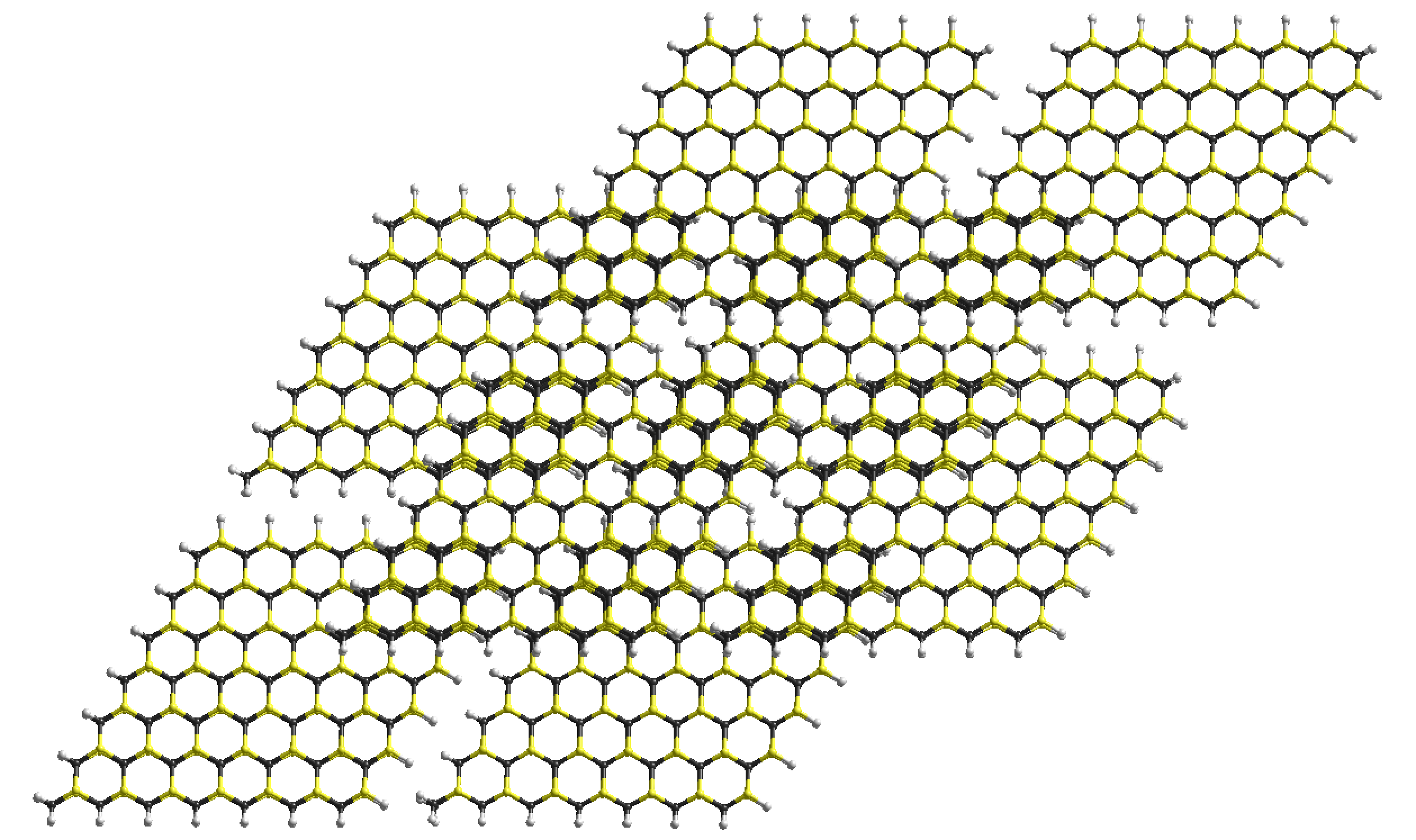}
  \caption{Eight germanium-carbon blocks arranged in two layers.}
  \label{fig:eight-germanium-carbon-blocks-arranged-in-two-layers}
\end{figure}

We could add further blocks, continuing this wall
of AP Blocks for as long as we might like and as high as we might like.
Figure~\ref{fig:eight-germanium-carbon-blocks-arranged-in-two-layers}
shows 8 blocks with four in each layer.

\begin{figure}[htbp]
  \centering
  \hypertarget{fig:146-picture-1}{}%
  \includegraphics[width=6.25in,height=0.72\textheight,keepaspectratio]{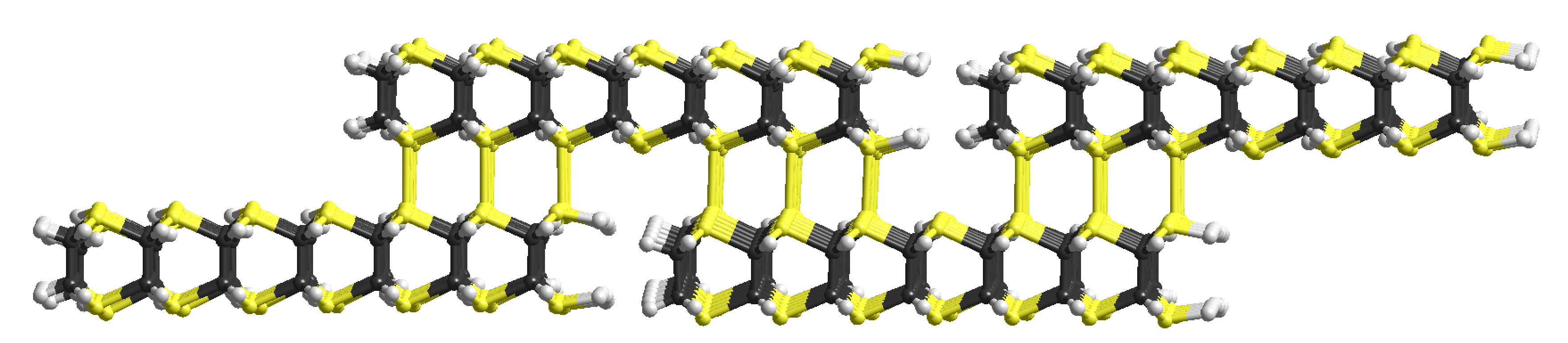}
  \caption{Additional view of the two-layer germanium-carbon assembly.}
  \label{fig:additional-view-of-the-two-layer-germanium-carbon-assembly}
\end{figure}

Figure~\ref{fig:additional-view-of-the-two-layer-germanium-carbon-assembly} shows an additional view of the two-layer germanium-carbon assembly.

\begin{figure}[htbp]
  \centering
  \hypertarget{fig:147-picture-1}{}%
  \includegraphics[width=6.25in,height=0.72\textheight,keepaspectratio]{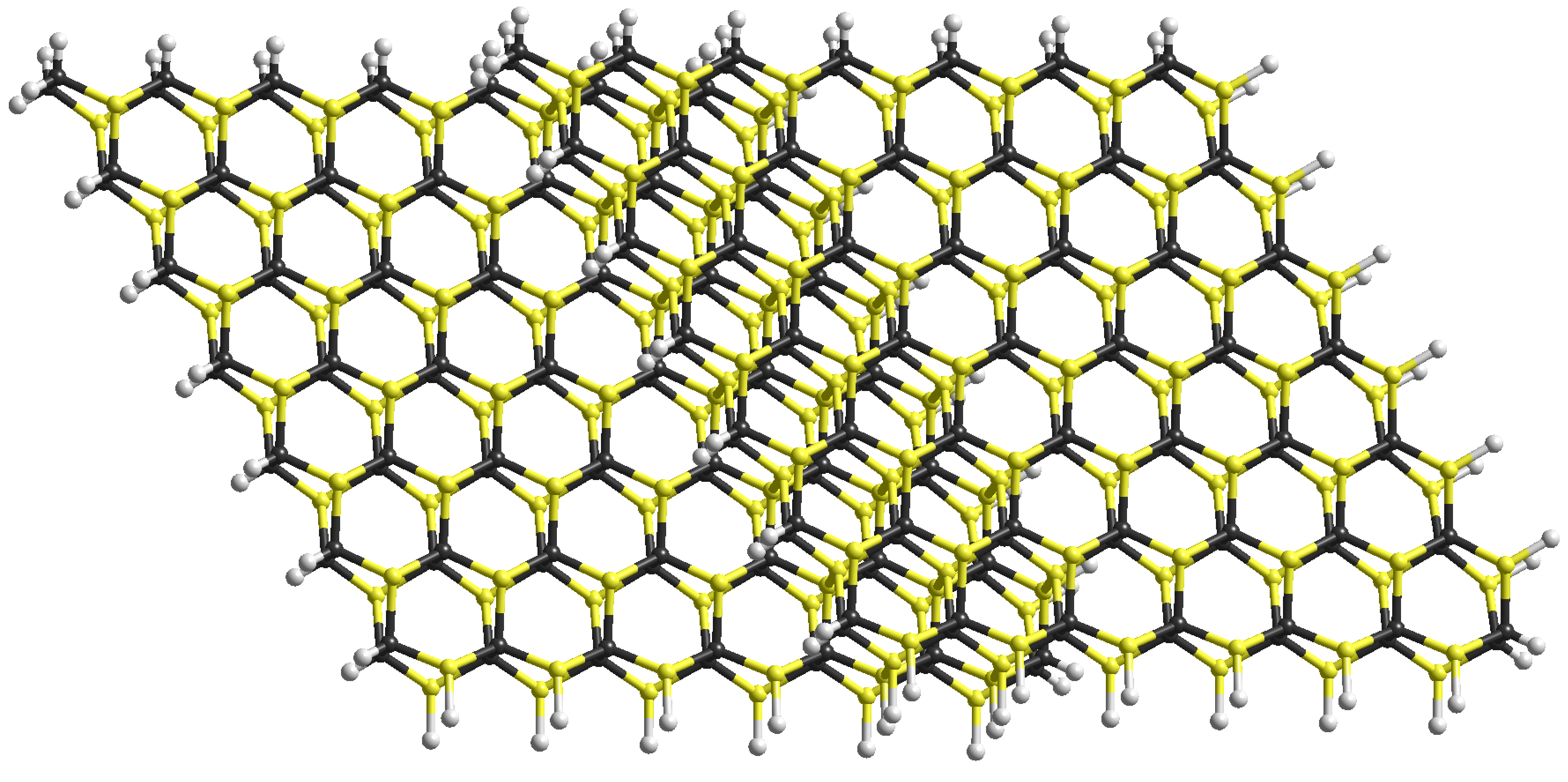}
  \caption{Half-overlap arrangement of germanium-carbon blocks.}
  \label{fig:half-overlap-arrangement-of-germanium-carbon-blocks}
\end{figure}

We can overlap these AP Blocks in various ways. We might, for example,
add four such blocks in a ``half overlap'' pattern (Figure~\ref{fig:half-overlap-arrangement-of-germanium-carbon-blocks}).

It seems clear that this construction pattern of multiple layers of what
might technically be called all Ge-up twinned hexagonal
germanium-carbide thin-sheet AP Blocks might be useful in a variety of
atomically precise construction projects.

Further analysis and research on the illustrated AP Blocks are needed
to confirm that they are stable, that the Ge radicals on one block will bond to
corresponding Ge radicals on a second block, that the resulting
assemblage of blocks is adequately stable, that they can be separated
without damage, that they are not prone to unexpected reconstructions,
and that we can use them to build useful molecular structures. In
particular, whether this particular block can be an effective barrier to
hydrogen, as required by the baseline design, has not yet been analyzed.

This class of AP Blocks has the potential to build a wide range of
two-dimensional shapes, is thin, can form layers that adhere to each
other, and uses only the elements C, H and Ge. Stacking layers should be
able to form 3D structures. Variants created by placing germanium
adatoms on the \((100)\) and \((110)\) surfaces will provide a variety of design
alternatives to investigate, as will modifications to the edge structure
to enhance the ability to block the passage of H\(_{2}\).

\subsection{Stewart Platform Struts}\label{stewart-platform-struts}

\begin{figure}[htbp]
  \centering
  \hypertarget{fig:148-strut-of-stewart-platform}{}%
  \includegraphics[width=2.4in, keepaspectratio,height=0.72\textheight,keepaspectratio]{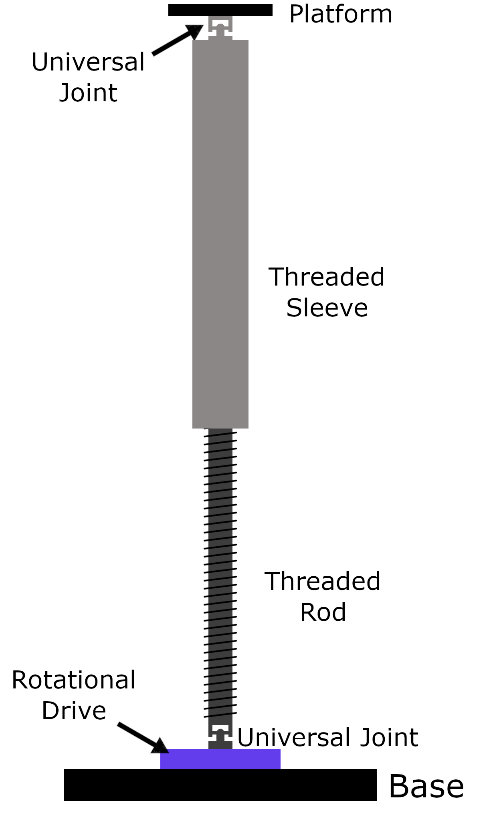}
  \caption{Stewart platform strut. Drawing repeated from
    Figure~\ref{fig:threaded-strut-of-a-stewart-platform}.}
  \label{fig:stewart-platform-strut-used-in-the-strength-and-stiffness-analysis}
\end{figure}

In this section we analyze the strength and stiffness of the struts of
the Stewart platforms (Figure~\ref{fig:stewart-platform-strut-used-in-the-strength-and-stiffness-analysis}).

We use continuum approximations to analyze (1) the \hyperref[glossary:glo-036]{buckling} force of a
strut (nN), (2) the longitudinal stiffness (N/m), (3) the tensile
strength (nN), and (4) the atom count. We compute these from the
geometry (length, radius) and material properties (the Young's modulus)
of the strut. Continuum mechanics is used as an order-of-magnitude
guide; atomistic modeling/MD would be used to validate at the smallest
diameters.

Struts in a Stewart platform are in pure tension or compression. The
universal joints at both ends of the strut ensure that bending moments
are small. Residual bending moments are neglected in this analysis.
There is little torsional force. The slight torsional force is a
consequence of the screw drive converting a small component of the
compressive and tensile forces into torsion of the strut. We neglect
this torsional force.

While the following designs assume the Young's modulus of diamond
(\(\sim\)one TPa), the actual designs will have to be converted
into multiple blocks, that is, ``blockified''. This blockification
process might cause a factor of four reduction in the Young's modulus
(see
\hyperref[impact-on-axial-stiffness-of-using-ap-blocks-for-struts]{Impact
on axial stiffness of using AP Blocks for struts (Section~\ref*{impact-on-axial-stiffness-of-using-ap-blocks-for-struts})}).

\subsubsection{Buckling-Limited Force in the Stewart Platform
Struts}\label{bucklinglimited-force-in-the-stewart-platform-struts}

The fundamental mechanical limit on the force that can be exerted by a
Stewart platform is, in practice, often set not by material strength but
by elastic buckling of its struts. The present analysis therefore begins
with a deliberately simple abstraction of each strut as a slender
tubular member loaded primarily in axial compression.

\subsubsection{Idealized Strut Model}\label{idealized-strut-model}

At the most basic level, each Stewart-platform strut may be modeled as a
\textbf{tube}: a thin-walled, high-stiffness tubular column of length \(L\),
elastic modulus \(E\), wall thickness \(w_t\), and second moment
of area \(I\). For such a member subjected to axial compression, the
governing failure mode for a sufficiently large slenderness ratio is
buckling rather than yielding.

For each tube, \(D_o\) is the outer diameter, \(D_i\) is the inner diameter, and \(D_m = (D_o+D_i)/2 = D_o-w_t\) is the mean diameter. The corresponding radii are \(r_o = D_o/2\), \(r_i = D_i/2\), and \(r_m = D_m/2\). Exact section-property formulas use \(D_o,D_i\); the thin-wall model uses \(D_m\) or \(r_m\).

Under these assumptions, the maximum sustainable compressive load is
given by the Euler critical buckling force

\begin{equation}
P_{cr} = \frac{\pi^2 E I}{(K L)^2}.
\label{eq:euler-buckling}
\end{equation}

Here \(K\) is the effective-length factor.

Because the struts are terminated with universal joints that permit
rotation and do not intentionally transmit bending moments, each strut
is modeled as a pinned--pinned column. Under this assumption, the
buckling load is reduced relative to a fixed-ended strut of the same
geometry. All subsequent buckling calculations use \(K = 1\) in Eq.~\eqref{eq:euler-buckling}, corresponding to pinned--pinned boundary conditions.

The following relations describe the buckling force and second moment of area:

  The critical buckling force is \textbf{inversely proportional to the
  square of the strut length}:
\[
P_{cr} \propto 1/L^2.
\]

  For a tubular strut the second moment of area for bending is
\begin{equation}
I = \frac{\pi}{4}\left(r_o^4-r_i^4\right).
\end{equation}

  For a tubular strut of fixed wall thickness and material, with mean
  radius \(r_m = (r_o+r_i)/2\) and wall
  thickness \(w_t\):
\begin{equation}
I = \pi r_m^3 w_t\left(1+\frac{w_t^2}{4r_m^2}\right).
\end{equation}

If \(w_t \ll r_m\) then
\(w_t^2/(4r_m^2)\) can be
neglected, and we get:

\begin{equation}
I \approx \pi r_m^3 w_t.
\end{equation}

If \(w_t/r_m = 0.2\), this approximation is accurate to 1\%.
Even if \(w_t/r_m = 0.4\), it is still accurate to 4\%. As a
consequence, we assume:

\begin{equation}
P_{cr} \approx \frac{\pi^2 E(\pi r_m^3w_t)}{L^2} = \pi^3 E w_t\frac{r_m^3}{L^2}.
\end{equation}

For \(E = 10^{12}\,\mathrm{Pa}\) and wall thickness \(w_t = 0.5\,\mathrm{nm}\), we have:

\begin{equation}
P_{cr} \approx \left(15{,}503\,\mathrm{N}/\mathrm{m}\right)\frac{r_m^3}{L^2}.
\label{eq:units-07-007}
\end{equation}

If \(r_m\) and \(L\) are in nanometers then \(P_{cr}\) will be in
nanonewtons.

That is, \(P_{cr} \propto r_m^3/L^2\).

The thin-wall scaling in Eq.~\eqref{eq:units-07-007} dominates the mechanical design space of the platform:
modest increases in strut diameter yield large gains in load capacity,
while increases in strut length rapidly degrade achievable force.

\subsubsection{Application to the Stewart
Platform}\label{application-to-the-stewart-platform}

In a Stewart platform, the platform-level force capability is obtained
by resolving the individual strut forces along the platform geometry.
Since each actuator must operate below its own buckling limit, the
\textbf{minimum buckling load among the six struts} effectively bounds
the maximum force of the entire mechanism.

Thus, even when material stresses remain far below yield, the platform
becomes buckling-limited well before material failure is approached.
Only when the platform is exerting forces in specific directions which
minimize or eliminate compressive forces on individual struts are we not
buckling-limited. This allows much larger forces to be exerted in
specific directions, which can be useful in some particular cases.

\subsubsection{Two-Piece Threaded Strut
Geometry}\label{twopiece-threaded-strut-geometry}

In this section, we carry out an approximate analysis to support the
feasibility of the design approach we have adopted. In particular, this
approach should be able to achieve the desired force and positional
accuracy within a volume that is not prohibitive.

In the design proposed here, each strut is not a single continuous tube
but is instead composed of two coaxial elements:

\begin{enumerate}
\def\labelenumi{\arabic{enumi}.}
\item
  A \textbf{threaded outer sleeve}, and
\item
  A \textbf{threaded inner rod}.
\end{enumerate}

This composite geometry introduces local variations in stiffness,
diameter, and moment of inertia along the strut length. Strictly
speaking, the Euler buckling load must therefore be computed using a
piecewise elastic column model with spatially varying \(EI\).

However, because the global buckling mode remains dominated by the full
strut length rather than by local instability in any of the sections,
the composite strut behaves like a uniform diamond tube with comparable
effective bending stiffness and pinned ends.

As a result, the critical buckling force of the assembled strut can be
approximated by that of an equivalent uniform tubular column.

\subsubsection{Governing Buckling
Equations}\label{governing-buckling-equations}

The analysis that follows therefore uses the Euler buckling law in Eq.~\eqref{eq:euler-buckling}.

This approach preserves the essential \(1/L^2\) and
\(r_m^3\) scaling and keeps the analysis simple.

These observations lead to fairly simple design heuristics. First,
determine the geometry and force you wish the platform to exert. If
possible, arrange for the direction of force application to be
geometrically favored so that the forces on the struts are primarily
tensile and not compressive. Then increase the radius \(r_m\) of the tubes
comprising the struts until they can carry the remaining compressive
loads without buckling.

\subsubsection{Modeling of a strut}\label{modeling-of-a-strut}

The parameters that describe the strut are listed below;
Table~\ref{tab:principal-symbols} provides a consolidated symbol and units reference.

\begin{itemize}
\item
  \(T\): temperature (K)
\item
  \(E\): Young's modulus (Pa)\footnote{See
    \hyperref[impact-on-axial-stiffness-of-using-ap-blocks-for-struts]{Impact
    on axial stiffness of using AP Blocks for struts (Section~\ref*{impact-on-axial-stiffness-of-using-ap-blocks-for-struts})}, where it is
    concluded that blockifying the strut design might reasonably degrade
    the Young's modulus by a factor of four.}
\item
  \(D_1\): outer diameter of threaded sleeve (m)
\item
  \(D_2\): outer diameter of threaded rod, treated as a tube (m)
\item
  \(D_m\): mean diameter of the inner rod, \(D_m=D_2-w_t\) (m), used for the conservative equivalent uniform tube.
\item
  \(L_{1}\): length of both sleeve and rod (m)
\item
  \(L_{2}\): length of rod extending beyond sleeve (m)
\item
  \(w_t\): wall thickness of both sleeve and rod (m)
\end{itemize}

Lengths in SI formulas are in meters; where nanometer inputs give nanonewton outputs, this is stated explicitly. We use the inner rod dimensions for the equivalent uniform tube as a conservative assumption.

We assume the temperature \(T\) is 210 K.

We assume \(E\) = the Young's modulus of diamond \(\approx\)
10\(^{12}\) N/m\(^{2}\) (or Pa). The actual value
is somewhat higher. This approximate value is adequate for the present
analysis, where a conservative bound is sufficient. For a block redesign
of this proposal it is likely that the Young's modulus will be reduced
by a factor of \(\sim\)four (see
\hyperref[impact-on-axial-stiffness-of-using-ap-blocks-for-struts]{Impact
on axial stiffness of using AP Blocks for struts (Section~\ref*{impact-on-axial-stiffness-of-using-ap-blocks-for-struts})}).

We assume the wall thickness \(w_t\) is 0.5 nm.

\begin{align}
\text{We assume}\quad D_2 &= D_1 - 2 w_t = D_1 - 1\,\mathrm{nm} \\
\text{Total end-to-end strut length}\quad L &= L_1 + L_2.
\end{align}

For modeling the buckling force, axial tensile strength, and positional
uncertainty in the length of the strut caused by thermal noise, we treat
the strut as a single tube with mean diameter \(D_m\) and wall thickness
\(w_t\). This model is least accurate when the threaded rod is fully retracted into the sleeve (\(L_2=0\)). In that case, the actual stiffness and buckling force will be higher than predicted by the model. The model will tend to understate the
actual stiffness and buckling strength, a conservative error.

This model will be most accurate when the strut is fully extended and
the strut is most likely to buckle. As this is the regime where buckling
is of most concern, increased accuracy in this regime is an attractive
property of this approximate model.

Axial stiffness follows Eq.~\eqref{eq:axial-stiffness}, with tube area \(A \approx \pi D_m w_t\). Thermal-noise axial uncertainty follows the \hyperref[glossary:glo-043]{equipartition} relation in Eq.~\eqref{eq:thermal-positional-uncertainty}. Buckling follows Eq.~\eqref{eq:euler-buckling} with \(K=1\) and \(I \approx \pi D_m^3 w_t/8\). The thin-wall specialization, using \(r_m=D_m/2\), is:

\begin{equation}
\begin{aligned}
P_{cr} &\approx \frac{\pi^2 E\pi(D_m/2)^3w_t}{L^2}
 = \frac{\pi^3 E w_t}{8}\frac{D_m^3}{L^2} \\
&\approx \left(1{,}938\,\mathrm{N}/\mathrm{m}\right)\frac{D_m^3}{L^2}.
\end{aligned}
\label{eq:units-07-009}
\end{equation}

If \(D_m\) and \(L\) are entered in nanometers the result is in nanonewtons.

The actual strut consists of a threaded sleeve and a threaded rod
(treated as a tube). The exact axial compliance depends on the series
and parallel combination of the sleeve, rod, and threaded overlap. For
this approximate analysis, however, we conservatively treat the strut as
a uniform tube having mean diameter \(D_m\), wall thickness \(w_t\), and
total length \(L\).

Carbon atom counts treat the sleeve and rod separately, and are
estimated from total diamond volume and an atom density of 176 C
atoms/nm\(^{3}\) (see \hyperref[useful-constants]{Useful
Constants (Section~\ref*{useful-constants})}).

For a tubular cylindrical strut segment of mean diameter \(D_m\) and wall thickness
\(w_t\) and length \(L\), the volume is:

\begin{equation}
V_{S} = \pi D_m w_{t} L.
\end{equation}

If the diameter \(D_m\), the wall thickness \(w_t\), and the length
\(L\) are all measured in nm, then the result will be in
nm\(^{3}\). If we multiply this by 176, the number of carbon
atoms in a cubic nanometer of diamond, we'll have the number of carbon
atoms in the strut segment. For a fixed thickness of 0.5 nm, and if \(D_m\)
and \(L\) are in nm, we have:

\begin{equation}
\begin{aligned}
\text{Carbon atoms} &\approx (176\,\mathrm{nm}^{-3})\pi w_t D_m L \\
&\approx (276\,\mathrm{nm}^{-2})D_m L.
\end{aligned}
\label{eq:units-07-011}
\end{equation}

Applying Eq.~\eqref{eq:axial-stiffness}, the axial stiffness of a tubular strut made of material with Young's
modulus \(E\), of mean diameter \(D_m\), length \(L\), and wall thickness
\(w_t\) is approximately:

\begin{equation}
k_s \approx \frac{E\pi w_t D_m}{L} \approx (1{,}571\,\mathrm{N}/\mathrm{m})\frac{D_m}{L}.
\label{eq:units-07-012}
\end{equation}

We also have the fundamental equation \cite{REF005}:

\begin{equation}
\sigma_x = \sqrt{\frac{k_B T}{k_s}}.
\label{eq:thermal-positional-uncertainty}
\end{equation}

Here, \(\sigma_x\) is the RMS axial positional uncertainty.

For the ideal continuous-diamond thin-wall stiffness above (\(E=1\,\mathrm{TPa}\)),

\begin{equation}
\sigma_x \approx \sqrt{\frac{k_B T L}{(1{,}571\,\mathrm{N}/\mathrm{m})D_m}}.
\label{eq:units-07-013}
\end{equation}

At \(T\) = 210 K, for this ideal continuous-diamond case, we get:

\begin{equation}
\sigma_x \approx (1.36\times10^{-12}\,\mathrm{m})\sqrt{\frac{L}{D_m}}.
\label{eq:units-07-014}
\end{equation}

For the baseline blockified strut, we assume an effective axial modulus \(E_{\mathrm{eff}}=E/4=0.25\,\mathrm{TPa}\), following Section~\ref{impact-on-axial-stiffness-of-using-ap-blocks-for-struts}. This divides axial stiffness by four and doubles RMS uncertainty relative to the ideal continuous-diamond examples. This derating is a design assumption requiring validation.

Table~\ref{tab:strut-uncertainty-examples} gives both cases for \(L=50\,\mathrm{nm}\) and \(D_m=10\,\mathrm{nm}\). Within this thin-wall estimate, increasing \(w_t\) from 0.5 to 2.0 nm multiplies \(k_s\) by four and halves \(\sigma_x\). The 12 pm comparison threshold is an illustrative estimate, not a specified tolerance or an allocated error budget; the baseline positional accuracy remains 20 pm. Tail probabilities are two-sided Gaussian probabilities \(P(|x|>12\,\mathrm{pm})\), calculated from the unrounded thermal uncertainties.

\begin{table}[htbp]
\centering\small
\caption{Thin-wall axial uncertainty estimates at 210 K for a 50 nm strut of mean diameter 10 nm. Ideal continuous-diamond and factor-four derated baseline cases are shown separately.}
\label{tab:strut-uncertainty-examples}
\label{eq:units-07-015}
\label{eq:units-07-016}
\begin{tabular}{@{}l|r|r|r|r@{}}
\hline
\textbf{Case} & \textbf{Wall (nm)} & \textbf{RMS (pm)} & \textbf{12 pm / RMS} & \textbf{Two-sided tail} \\\hline
Ideal, 1 TPa & 0.5 & 3.04 & 3.95 & \(7.81\times10^{-5}\) \\\hline
Ideal, 1 TPa & 2.0 & 1.52 & 7.90 & \(2.79\times10^{-15}\) \\\hline
Baseline, 0.25 TPa & 0.5 & 6.08 & 1.98 & \(4.83\times10^{-2}\) \\\hline
Baseline, 0.25 TPa & 2.0 & 3.04 & 3.95 & \(7.81\times10^{-5}\) \\\hline
\end{tabular}
\end{table}

\subsubsection{Tube section properties (both sleeve and
rod)}\label{tube-section-properties-both-sleeve-and-rod}

For either the sleeve or rod, modeled as a tube with outer diameter \(D_o\) and wall thickness
\(w_t\):

The inner diameter, cross-sectional area, and second moment of area about any transverse axis are:

\begin{subequations}
\begin{align}
D_i &= D_o-2w_t \label{eq:tube-inner-diameter} \\
A(D_o,w_t) &= \frac{\pi}{4}(D_o^2-D_i^2) \label{eq:tube-area} \\
I(D_o,w_t) &= \frac{\pi}{64}(D_o^4-D_i^4). \label{eq:tube-inertia}
\end{align}
\end{subequations}

(For circular tubes, buckling is isotropic in lateral direction.)

\subsubsection{\texorpdfstring{Longitudinal stiffness \(k_s\)
(N/m)}{Longitudinal stiffness ks (N/m)}}\label{longitudinal-stiffness-ks-nm}

\paragraph{Stiffness of each tube
segment}\label{stiffness-of-each-tube-segment}

Axial stiffness of a uniform member:

\begin{equation}
k_s = \frac{EA}{L}.
\label{eq:axial-stiffness}
\end{equation}

For the strut, whose total length is \(L_1 + L_2\), this gives the lower
bound on axial stiffness:

\begin{equation}
k_s \geq \frac{E A(D_2,w_t)}{L_1+L_2}.
\label{eq:strut-stiffness-bound}
\end{equation}

Here \(A(D_2,w_t)\) is the rod area from Eq.~\eqref{eq:tube-area}, since \(D_2\) is its outer diameter. The non-strict inequality includes equality in the uniform-member limiting case. This lower bound on stiffness is arrived at by the conservative
assumption that the stiffness of the most compliant segment of the strut
is the stiffness of the entire strut.

\paragraph{Longitudinal positional uncertainty from thermal
noise}\label{longitudinal-positional-uncertainty-from-thermal-noise}

Model the strut in the axial direction as a spring of stiffness
\(k_s\). At temperature \(T\), equipartition gives:

\begin{equation}
\frac{1}{2} k_s\langle x^2\rangle = \frac{1}{2} k_B T.
\end{equation}

The RMS axial positional uncertainty is \(\sigma_x=\sqrt{\langle x^2\rangle}\), given by Eq.~\eqref{eq:thermal-positional-uncertainty}, where \(k_B\) is Boltzmann's constant.

\paragraph{Tensile strength check (verify it exceeds
buckling)}\label{tensile-strength-check-verify-it-exceeds-buckling}

A simple ``material limit'' tensile-force estimate is:

\begin{equation}
F_{\mathrm{tensile,max}} = \sigma_{\mathrm{tensile}}\,A_{\mathrm{min}},
\label{eq:notation-07-023}
\end{equation}

where \(A_{\mathrm{min}}\) is the smaller of the sleeve and rod
cross-sectional areas, and \(\sigma_{\mathrm{tensile}}\) is the allowable
tensile stress.

Bending experiments on diamond nanoneedles, interpreted using finite-element modeling, indicate local tensile stresses at fracture up to 125 GPa \cite{REF081}. This experimental result is distinct from the theoretical, direction-dependent strength range used below.

Whether tensile strength is ``much more'' than buckling depends on slenderness. The exact section properties are given by Eqs.~\eqref{eq:tube-area} and~\eqref{eq:tube-inertia}.

Combining these section properties with Eqs.~\eqref{eq:notation-07-023} and~\eqref{eq:euler-buckling}, the thin-wall force ratio scales roughly like:

\begin{equation}
\frac{F_{\mathrm{tensile,max}}}{P_{cr}} \sim \frac{2}{\pi^2}\frac{\sigma_{\mathrm{tensile}}}{E}\left(\frac{L}{r_m}\right)^2.
\label{eq:tensile-buckling-ratio}
\end{equation}

Here \(r_m\) is the mean tube radius, and \(K=1\) as in Eq.~\eqref{eq:euler-buckling}.

The theoretical tensile strength of atomically precise diamond
nanoneedles is on the order of \textbf{\(\sim\)90--225 GPa},
depending on direction \cite{REF058}. The ratio of the tensile strength
to Young's modulus, \(\sigma_{\mathrm{tensile}}/E\), is therefore
\(\sim\)0.1 to 0.2. If we take \(\sigma_{\mathrm{tensile}}/E = 0.1\), then
the buckling force will equal the maximum tensile force when the \(L/r_m\) ratio is
\(\sim\)7. An approximate example might be a strut which was 5 nm
in mean radius and 35 nm long. The buckling force will fall below the
maximum tensile force as the strut grows longer than 35 nm. In compression,
longer struts buckle more easily.

For \textbf{longer, slender struts}, tensile strength rapidly becomes
far larger than buckling, making buckling the governing mode; for
\textbf{short, thick} struts, the two can be comparable.

\paragraph{Volumes}\label{volumes}

The sleeve and rod volumes and their total carbon count are:

\begin{equation}
\begin{aligned}
V_{\mathrm{sleeve}} &= A(D_1,w_t)L_1,\qquad V_{\mathrm{rod}} = A(D_2,w_t)L_1, \\
N_C &\approx (V_{\mathrm{sleeve}}+V_{\mathrm{rod}})(1.76\times10^{29}\,\text{atoms}/\mathrm{m}^3).
\end{aligned}
\label{eq:units-07-029}
\end{equation}

(Where all lengths/diameters are in meters in this formula.)

\paragraph{\texorpdfstring{Buckling force equations (pinned--pinned, \(K = 1\)).}{Buckling force equations (pinned--pinned, K = 1).}}\label{buckling-force-equations-pinnedpinned-k-1.}

The buckling load is given by Eq.~\eqref{eq:euler-buckling}, with \(K=1\) for the pinned--pinned strut.

\subsubsection{Impact on axial stiffness of using AP Blocks for
struts}\label{impact-on-axial-stiffness-of-using-ap-blocks-for-struts}

The plan for blockifying the tubular structures in a Stewart platform
strut is to use relatively long, thin blocks that overlap approximately
half their length. Imagine the staves in a barrel, and now extend the
barrel length by sliding every other stave half its length along the
axis of the barrel. Then, stack barrels on top of each other, each
barrel with half its staves interlocked with the barrel above, and the
other half interlocked with the barrel below. This overlapped tubular
structure provides good axial stiffness while breaking the structure
into blocks of roughly 500 atoms each
(see Section~\ref{number-of-carbon-atoms-in-a-block}).

For an order-of-magnitude estimate of the axial stiffness of an
overlapped tubular structure, assume each block is 11 nm long, 0.5 nm
wide, 0.5 nm thick, and made of diamond. Adjacent blocks overlap by
approximately 5 nm, leaving a 1 nm axial gap between the butt ends of
collinear blocks. Load transfer between overlapping blocks is assumed to
occur through Ge--Ge bonds formed between germanium-terminated surface
sites.

The relevant contact area per overlap is therefore approximately:

\begin{equation}
A_{\mathrm{overlap}} = 5\,\mathrm{nm} \times 0.5\,\mathrm{nm} = 2.5\,\mathrm{nm}^{2}.
\label{eq:units-07-031}
\end{equation}

Using the diamond \((111)\) up-atom surface density as the nominal density
of available termination sites gives roughly 18 sites/nm\(^{2}\). Because the
block face is only about 0.5 nm wide, edge effects and the requirement
for three back-bonds into the block are expected to reduce the usable Ge
termination density. Applying a derating factor of 2 gives an effective
Ge--Ge bond density of approximately:

\begin{equation}
\rho_{\mathrm{Ge-Ge}} \approx 9\,\text{bonds}/\mathrm{nm}^{2}.
\label{eq:units-07-032}
\end{equation}

Thus the number of Ge--Ge load-transfer bonds per overlap is estimated
as:

\begin{equation}
N_{\mathrm{Ge-Ge}} \approx \rho_{\mathrm{Ge-Ge}}A_{\mathrm{overlap}} \approx (9\,\mathrm{nm}^{-2})(2.5\,\mathrm{nm}^2) \approx 23.
\label{eq:units-07-033}
\end{equation}

Taking the effective tangential (shear-transfer) stiffness of a single
Ge--Ge linkage to be of order 50--100 N/m, the overlap joint stiffness
is estimated to be \(1.2 \times 10^{3}\)--\(2.3 \times 10^{3}\) N/m.

\begin{equation}
k_{\mathrm{joint}} \approx N_{\mathrm{Ge-Ge}}k_{\mathrm{Ge-Ge}} \approx 23(50\,\mathrm{N}/\mathrm{m}) \approx 1.2\times10^3\,\mathrm{N}/\mathrm{m}.
\label{eq:units-07-034}
\end{equation}

The axial stiffness of one diamond-like block segment is estimated from Eq.~\eqref{eq:axial-stiffness}, using the block cross section and effective length. With \(E\) \(\approx\) 1 TPa, \(A\) = 0.25 nm\(^{2}\), and an effective axial length of 11 nm,
this gives:

\begin{equation}
k_{\mathrm{block}} \approx \frac{(10^{12}\,\mathrm{Pa})(0.25\times10^{-18}\,\mathrm{m}^2)}{11\times10^{-9}\,\mathrm{m}} \approx 23\,\mathrm{N}/\mathrm{m}.
\label{eq:units-07-036}
\end{equation}

Thus, under these assumptions, the block compliance dominates the axial
compliance of a single load path:

\begin{equation}
\frac{1}{k_{\mathrm{path}}} \approx \frac{1}{k_{\mathrm{block}}} + \frac{1}{k_{\mathrm{joint}}}.
\end{equation}

Since \(k_{\mathrm{joint}} \gg k_{\mathrm{block}}\), the effective path stiffness is close to the
block stiffness, approximately 23 N/m. This suggests that, for the
assumed geometry and Ge--Ge bond density, the overlapped Ge--Ge joint is
not the limiting compliance; rather, axial compliance is dominated by
stretching of the narrow diamond-like block itself. Additional Ge--Ge
bonds would increase strength and redundancy but would provide little
additional axial stiffness unless the block cross section were also
increased.

The overlapping design results in an effective cross-sectional area of
the blocks which is about half the cross-sectional area of the
corresponding tubular design. Because each block is dominated by surface
area, we will likely see a further reduction in effective axial
modulus, possibly by as much as a factor of two. The total derating from the modulus of
diamond might therefore be as much as a factor of four; this assumption is
used for positional-uncertainty calculations and should be validated
experimentally and/or theoretically when a blockified design becomes
available.

We therefore assume the effective axial strut modulus, after
blockification, will be degraded from the modulus of diamond by a factor
of four.

This analysis neglects the further improvement in stiffness that might
be achieved by compressing the butt-ends of longitudinally adjacent
blocks into each other. This improvement could be significant.

While this general approach should be applicable to the axial strength
of the design, the shear load is not shared equally among the Ge-Ge
pairs because blocks stretch axially under load. The most heavily loaded
bonds might rupture first, limiting total strength of block-block connections.

\subsubsection{Number of carbon atoms in a
block}\label{number-of-carbon-atoms-in-a-block}

The number of carbon atoms in a single block can be estimated from its
volume and the atomic density of diamond. The block volume is:

\begin{equation}
V_{\mathrm{block}} = 11\,\mathrm{nm} \times 0.5\,\mathrm{nm} \times 0.5\,\mathrm{nm} = 2.75\,\mathrm{nm}^{3}.
\label{eq:units-07-038}
\end{equation}

Diamond contains approximately 176 carbon atoms/nm\(^{3}\). Therefore, the
number of carbon atoms in a single block is:

\begin{equation}
N_C \approx (176\,\mathrm{nm}^{-3})(2.75\,\mathrm{nm}^3) \approx 484.
\label{eq:units-07-039}
\end{equation}

Thus, a single 11 nm \(\times\) 0.5 nm \(\times\) 0.5 nm block contains approximately 500
carbon atoms. This estimate is consistent with the small cross-sectional
dimensions assumed above and indicates that edge and surface effects are
likely to be significant. A substantial fraction of the atoms reside at
or near the surface, supporting the expectation that the density of
germanium termination sites will be lower than the ideal density
predicted from an infinite diamond \((111)\) surface.

\subsubsection{Helical structures from overlapping
blocks}\label{helical-structures-from-overlapping-blocks}

We assume that the struts are made from multiple repeating units, like a
polymer made by connecting monomers. In our example 11 nm block, we can
reasonably assume that its 11 nm length is composed of a repeating unit
that might have a repeat length of 0.5 to 1.0 nm. This produces 10 to 20
repeat units in our 11 nm example block. To create a helical structure,
we consider a single slice down the full length of the tubular structure
(the tubular structure being composed of many individual overlapping
blocks). Recall that this tubular structure might be 50 to 200 nm in
length, with the slice being just as long. We then slide all blocks on
one side of the slice down by one repeat unit. That is, we slide all
blocks on one side of the slice down by 0.5 to 1.0 nm. The individual
repeat units remain aligned around the circumference of the tube. Most
blocks remain aligned with their neighbors as before.
As we go around the circumference once, one pair of blocks is misaligned
with its neighbor by one monomeric unit. This will not have a
significant effect on the axial stiffness of the tube but will create a
helical structure with the blocks now almost but not quite aligned with
the axis of the helix. The axial stiffness remains close to what it was
when the blocks were all perfectly aligned.

This is very close to the design method for helical structures described
in \hyperref[artificial-helical-structures-and-screw-drives]{Artificial
helical structures and screw drives (Section~\ref*{artificial-helical-structures-and-screw-drives})}.

A plane that cuts the tube at right angles to its axis will usually cut
through all the blocks around the circumference. However, such a plane
which cuts through the one nm axial gap between blocks will only cut
through half as many blocks. This is where we lost a factor of about two
in the axial stiffness of the tube.

If, instead of keeping all the axial gaps aligned axially around the
circumference, we spread them out along the axis of the tube, then each
plane cutting the tube would cut through almost all the blocks around
the circumference, restoring most of the factor of two lost from
aligning the gaps. Because there is a discrete integer number of blocks
going around the circumference, the axial displacement of successive
gaps must meet certain numerical conditions if we want the final gap in
a single turn around the circumference to line up with the first gap in
the next turn around the circumference.

We do not analyze this design approach here, other than to note that it
should increase both the axial stiffness and the axial strength. For
purposes of our baseline analysis, we assume that the axial stiffness of
our tube is derated by a factor of four from the axial stiffness of
diamond.

\subsection{Differential Electrostatic Comb Drives for All
Actuation}\label{differential-electrostatic-comb-drives-for-all-actuation}

\subsubsection{Overview}\label{overview}

\textbf{Key Takeaways}

A small fixed-size linear electrostatic module (comb drive) could be
used as the core for a family of linear electrostatic actuators.

This family could be used to meet all electrostatic actuation requirements
in the workstation fabricator and the SRU. Direct mechanical actuation
by motion of the SPM probe is a separate option.

This fixed-size module could be manufactured by a fabricator with a
limited build volume.

Multiple identical modules could be assembled into larger linear
electrostatic actuators with whatever force and throw might be required.

Continuous rotary motion can be derived from linear actuators.

\subsubsection{Balancing forces: the differential comb
drive}\label{balancing-forces-the-differential-comb-drive}

\begin{figure}[htbp]
  \centering
  \hypertarget{fig:149-published-sketch-of-differential-comb-drive}{}%
  \includegraphics[width=3.5417in,height=0.72\textheight,keepaspectratio]{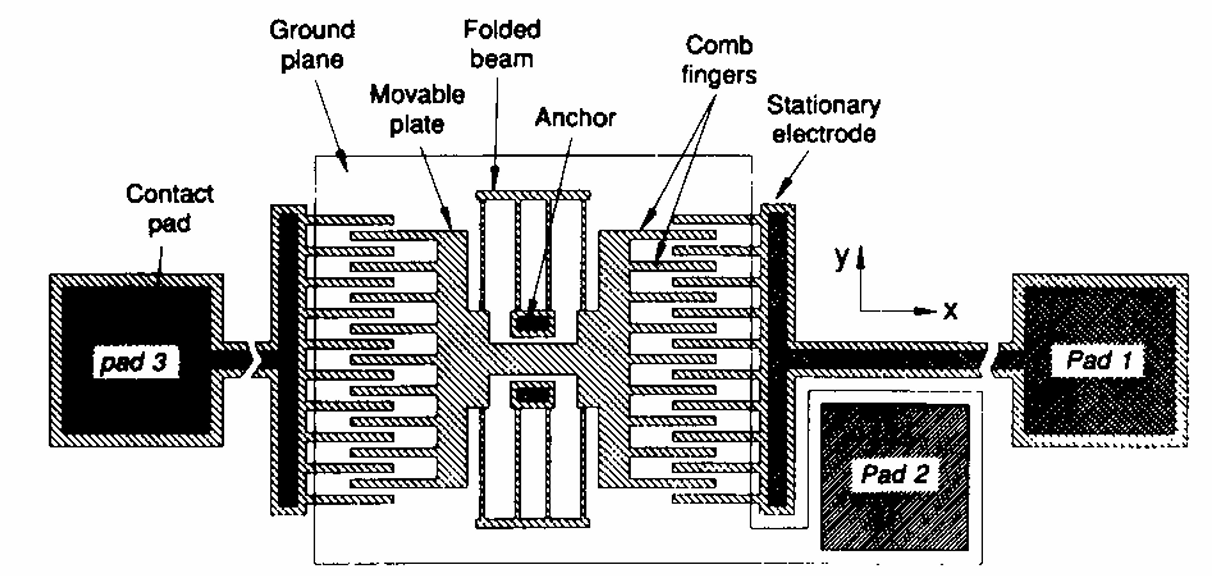}
  \caption{Published sketch of a differential comb drive, from \cite{REF129}.}
  \label{fig:published-sketch-of-a-differential-comb-drive-from}
\end{figure}

Differential comb drives were described by Tang et al. (1989)
\cite{REF129} who said ``the structure can be driven differentially
(push-pull) using the two combs'' (see Figure~\ref{fig:published-sketch-of-a-differential-comb-drive-from}).

When a single comb actuator is used, van der Waals forces tend to pull the
two combs together. If we used a single comb actuator as our linear
actuator there would be a force pulling the two combs together at all
times and pulling more forcefully when voltage is applied. If we only
want to apply force when voltage is applied to our electrostatic
actuator, then we must somehow cancel out the "resting" force. We prefer
a design where the van der Waals forces are almost balanced, and
only when the device is charged is the balance broken and net force
created.

Our baseline solution is to use a differential comb drive, as
illustrated (Figure~\ref{fig:differential-comb-drive-displacement-states-07}):

\begin{figure}[htbp]
  \centering
  \begin{minipage}[b]{3.0000in}
    \centering
    \hypertarget{fig:150-differential-comb-drive}{}%
    \includegraphics[width=\linewidth,height=0.62\textheight,keepaspectratio]{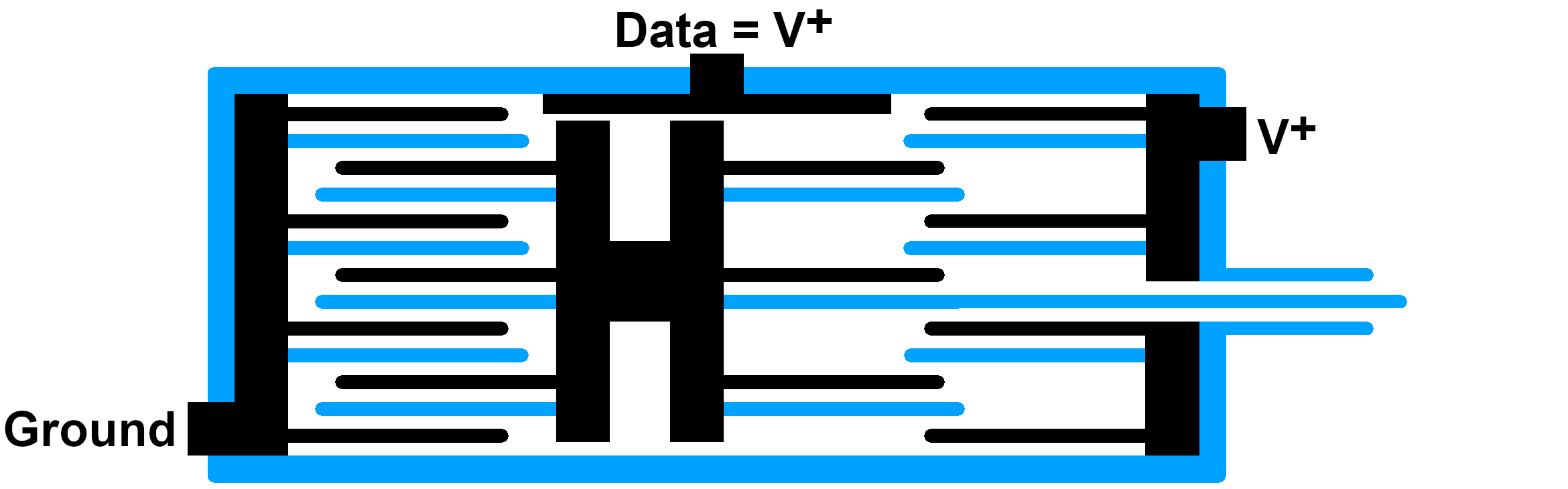}

    \smallskip (a)
  \end{minipage}%
  \hspace{0.015in}%
  \begin{minipage}[b]{3.0000in}
    \centering
    \hypertarget{fig:151-differential-comb-drive}{}%
    \includegraphics[width=\linewidth,height=0.62\textheight,keepaspectratio]{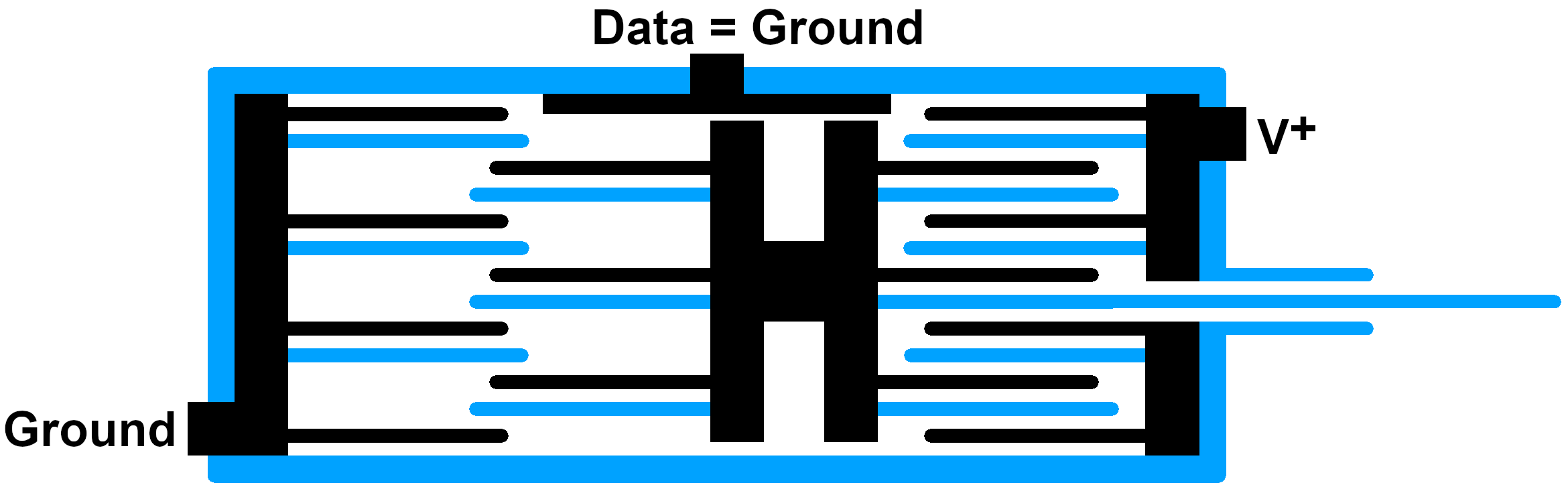}

    \smallskip (b)
  \end{minipage}%
  \caption{Differential comb drive displacement states: (a) Data = V+; (b) Data =
    Ground. Voltage can be applied to the central ``Data'' input to make the central
    black double comb move either left or right.
    Drawing repeated from
    Figure~\ref{fig:differential-comb-drive-displacement-states}(a) and
    Figure~\ref{fig:differential-comb-drive-displacement-states}(b).}
  \label{fig:differential-comb-drive-displacement-states-07}
\end{figure}

\subsubsection{Differential comb drives have constant
capacitance}\label{differential-comb-drives-have-constant-capacitance}

One differential comb drive consists of two opposing comb actuators acting on one shared shuttle. Each comb actuator has interdigitated stationary and moving tines. Four differential comb drives are installed in an SRU; one pair is enabled at a time, either S1 and S2 or D1 and D2
(see Section~\ref{differential-comb-drives}). Only one drive in the selected pair changes state during each clock phase. Here, an active pair means two complete differential comb drives, not the two comb actuators within one drive.

From a system perspective, an important property of a differential comb
drive is that its capacitance remains approximately constant. As the
capacitance of one opposing comb actuator increases because the overlap
of the tines increases, the capacitance of the other opposing comb actuator decreases by the same amount because the overlap of its tines decreases. The
capacitive load presented to the power supply remains the same.

\subsubsection{Baseline design for a differential electrostatic comb
drive}\label{baseline-design-for-a-differential-electrostatic-comb-drive}

The cartoon in Figure~\ref{fig:differential-comb-drive-displacement-states-07} is for an atomically precise design which is
described in the following paragraphs.

\subsubsection{The differential comb drive for the
SRU}\label{the-differential-comb-drive-for-the-sru}

This section covers the design of the differential comb drives required
by the SRU.

\paragraph{Notation}\label{notation}

\begin{figure}[htbp]
  \centering
  \hypertarget{fig:154-cartoon-of-comb-drive-with-dimensions-and-names}{}%
  \includegraphics[width=4.34in,height=0.72\textheight,keepaspectratio]{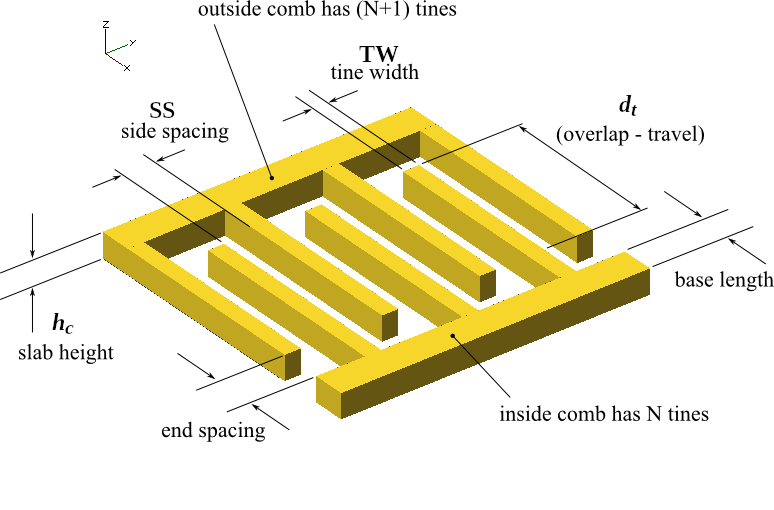}
  \caption{Comb drive geometry and notation.}
  \label{fig:comb-drive-geometry-and-dimensional-notation}
\end{figure}

The notation used in the equations for the various dimensions and
materials parameters is taken from the diagram in Figure~\ref{fig:comb-drive-geometry-and-dimensional-notation}, which
illustrates a \hyperref[glossary:glo-051]{MEMS} scale comb drive. With that notational issue out of
the way, we proceed with the discussion.

\paragraph{h-BN design}\label{h-bn-design}

The baseline h-BN differential comb drive operates from a 0.19 V supply
and has a 24 nm shuttle throw. A 12:1 transmission provides a 2 nm
output throw, with approximately 1 nN available to drive the SRU
machinery. These satisfy the requirements of the SRU.

In this design, we alternate five sheets of insulating hexagonal boron
nitride (h-BN) with one sheet of graphene. That is, we start with one
conductive graphene sheet connected to V+, then we add five h-BN sheets,
then we add one graphene sheet connected on the other side to ground,
then we add five h-BN sheets, then we add one graphene sheet again
connected to V+, then we add five h-BN sheets, then we add one graphene
sheet again connected to ground, and so forth.

\begin{figure}[htbp]
  \centering
  \hypertarget{fig:155-picture-1}{}%
  \includegraphics[width=5.75in,height=0.72\textheight,keepaspectratio]{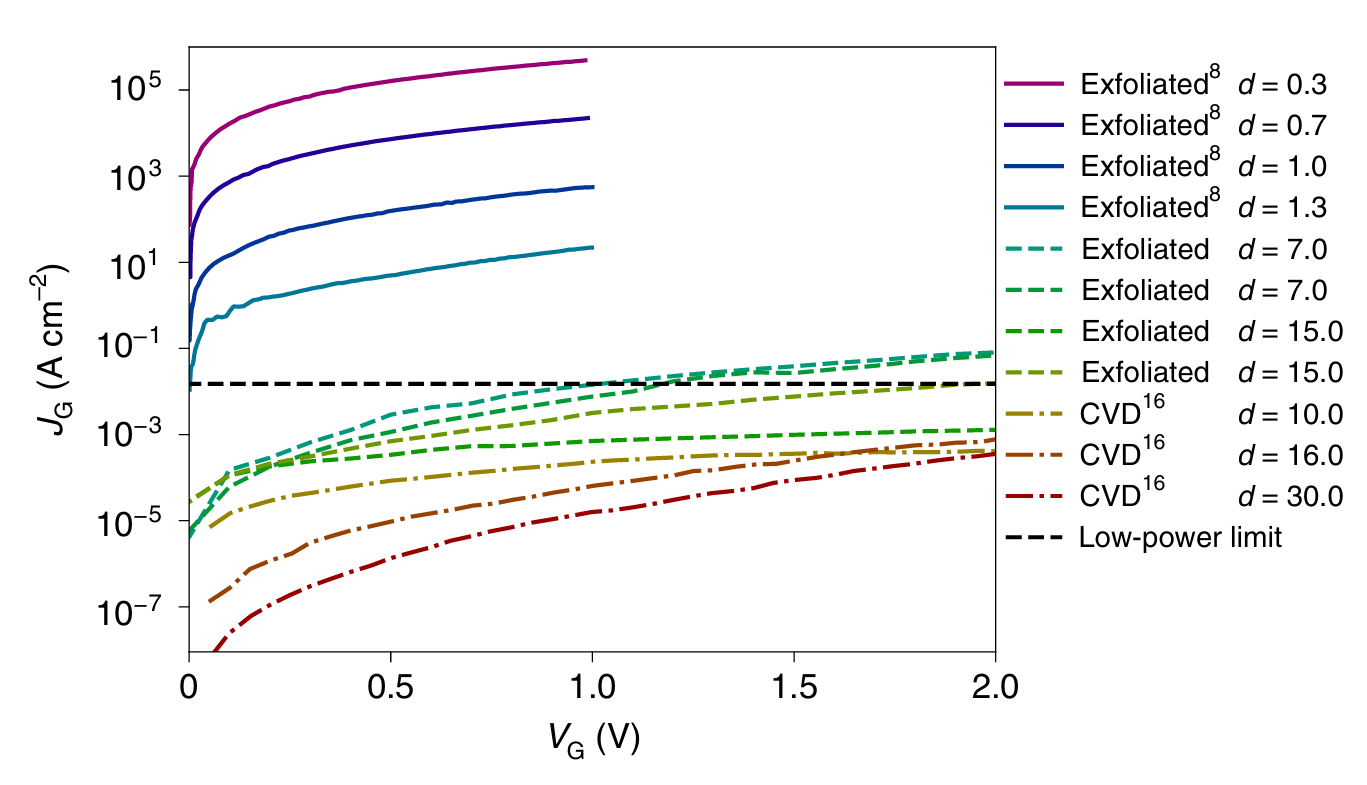}
  \caption{Measured leakage current density through h-BN samples of several
    thicknesses, reproduced from Figure 2 of \cite{REF049}, including measurements
    from \cite{REF134}. The horizontal axis is applied gate bias \(V_G\) (V);
    the vertical axis is current density \(J_G\) (A/cm\(^{2}\)).
    The legend gives physical h-BN thickness \(d\) in nm and distinguishes
    exfoliated and chemical-vapor-deposited (CVD) samples.}
  \label{fig:measured-leakage-current-through-one-to-four-layers-of-h-bn-from}
\end{figure}

For baseline power budgeting, we assume that five atomically precise
layers of h-BN (\(\sim\)1.65 nm thick) limit leakage current to
no more than 1 nA/\textmu{}m\(^{2}\) (1 fA/nm\(^{2}\)) at an applied voltage of 0.19 V.
Experimental measurements show that tunneling conductance decreases
exponentially with h-BN layer count \cite{REF134}
(Figure~\ref{fig:measured-leakage-current-through-one-to-four-layers-of-h-bn-from}). Inspection of the
reported finite-bias current-voltage curves, together with the
additional reduction expected from a fifth layer, suggests that 1 nA/\textmu{}m\(^{2}\)
is a conservative design value. Because the dielectric is manufactured
atomically precisely within the eutactic environment of the SRU, the
baseline assumes that it contains no unintended defect-assisted
conduction paths.

The Side spacing, or \(S_S\), is the thickness of five sheets
of h-BN. One sheet of h-BN is \(\sim\)330 pm thick, so the
insulator is five times that. The tine width is one graphene sheet, which
is also \(\sim\)330 pm thick. The inside comb has \(N\) tines (\(N\)
graphene sheets) connected to ground and the outside comb has \(N+1\) tines
(\(N+1\) graphene sheets) connected to V+. There are \(2N\) insulating
layers, each insulating layer being 5 \(\times\) 330 pm in thickness. These connections describe a single energized comb actuator; the complete
differential comb drive uses the Data-shuttle switching arrangement
described below. This makes
the comb drive total thickness:

\begin{equation}
\begin{aligned}
\text{Total thickness} &= 2N(5\times330\,\mathrm{pm}) + N(330\,\mathrm{pm}) \\
&\quad + (N+1)(330\,\mathrm{pm}) \\
&= (12N+1)(330\,\mathrm{pm}).
\end{aligned}
\label{eq:notation-07-040}
\end{equation}

We can set \(N\) to whatever value is convenient for our design. This means
the total thickness can be adjusted in increments of 3.96 nm. For
convenience in subsequent calculations, we approximate the total
thickness as \(N \times 3.96\,\mathrm{nm}\).

The slab height \(h_c\) (labeled \(h\) in Figure~\ref{fig:comb-drive-geometry-and-dimensional-notation}) is in a direction at right angles to the thickness. We
can set the height of the comb drive to whatever value is convenient for
our design.

The length is at right angles to both the height \(h_c\) and the thickness.
The total length changes as the comb drive extends and contracts.

The shuttle throw is denoted by \(d_t\) (labeled ``Throw'' in Figure~\ref{fig:comb-drive-geometry-and-dimensional-notation}). This is the travel before transmission, not the output throw at the binary Bowden cable. The length consists of the following components:

\begin{itemize}
\item
The overlap is \(d_t + 1\,\mathrm{nm}\) when the comb drive is in its contracted
position: the throw \(d_t\) plus 1 nm of margin.

\item The overlap is 1 nm when the comb drive is in its extended position
because of the 1 nm of margin.

\item The end spacing is 2 nm. There are 2 ends, which doubles the
contribution of the end spacing to the total length.

\item The base length is 2 nm. The base length contributes twice to the total
length, once at each end.
\end{itemize}

The total length in the contracted position (going sequentially through
the lengths): \(d_t + 1\,\mathrm{nm}\) (overlap margin)
\(+\,2 \times 2\,\mathrm{nm}\) (twice the end spacing)
\(+\,2 \times 2\,\mathrm{nm}\) (twice the base length)
\(= d_t + 9\,\mathrm{nm}\).

The total length in the extended position is the contracted length plus
the shuttle throw: \(2d_t + 9\,\mathrm{nm}\).

A single comb actuator therefore has a length of:

\begin{itemize}
\item
Length: \(d_t + 9\,\mathrm{nm}\) when contracted.

\item Length: \(2d_t + 9\,\mathrm{nm}\) when extended.
\end{itemize}

When used in a differential comb drive, sharing the central 2 nm base
between the two opposing comb actuators reduces the combined length by
2 nm. The length is therefore fixed at:

\begin{equation}
(d_t + 9\,\mathrm{nm}) + (2\,d_t + 7\,\mathrm{nm}) = 3\,d_t + 16\,\mathrm{nm}.
\label{eq:units-07-041}
\end{equation}

The three orthogonal directions for one differential comb drive are therefore:

\begin{itemize}
\item
Length: \(3d_t + 16\,\mathrm{nm}\)

\item Thickness: \(N \times 3.96\,\mathrm{nm}\) for any desired value of \(N\).

\item Height: any desired value.
\end{itemize}

The physical volume \(V_{\mathrm{drive}}\) of a single differential comb drive is:

\[
V_{\mathrm{drive}} = (3d_t + 16\,\mathrm{nm})(N\times 3.96\,\mathrm{nm})h_c
\]

By adjusting \(d_t\), \(N\), and \(h_c\) we can fit a comb drive into a rectangular
space. However, the force the comb drive will generate at a given
voltage might not be the force we desire. We could achieve a desired
force by adjusting the voltage or alternatively by using pulleys or
levers on the comb drive output.

The energy a comb drive delivers per throw is:

\begin{equation}
\text{Energy} = F\,d_t \propto d_t\,N\,(3.96\,\mathrm{nm})\,h_c\,V^{2}.
\label{eq:units-07-042}
\end{equation}

\paragraph{Mass of the shuttle}\label{mass-of-the-shuttle}

The shuttle is the two moving combs back to back, one from each opposing comb actuator. It has a central plate
with a total volume of:

\begin{equation}
\begin{aligned}
V_{\mathrm{Center}} &= \text{base}\,h_c\,N\,(3.96\,\mathrm{nm})  \\
&= (2\,\mathrm{nm})\,h_c\,N\,(3.96\,\mathrm{nm}).
\end{aligned}
\label{eq:units-07-043}
\end{equation}

Multiplying the number of shuttle tines, \(2N\), by the area of each tine
gives the total shuttle tine surface area:

\begin{equation}
\text{Shuttle tine surface area} = 2\,N\,(d_t + 3\,\mathrm{nm})\,h_c.
\label{eq:units-07-044}
\end{equation}

Diamond has \(\sim\)176 carbon atoms per nm\(^{3}\).

Graphene has \(\sim\)38.2 carbon atoms per nm\(^{2}\).

The number of carbon atoms in the central plate is:

\begin{equation}
C_{\mathrm{plate}} \approx (176\,\mathrm{nm}^{-3})\,[2\,\mathrm{nm}\,h_c\,N\,(3.96\,\mathrm{nm})].
\label{eq:units-07-045}
\end{equation}

While the calculation here assumes the plate is simple diamond, in fact
it would have to be made conductive, either by heavy doping with boron
or by the judicious additions of conductive graphene, so that the tines
to which it is connected will all carry the same voltage. The assumption
is that this (now explicitly required to be conductive) plate is in
sliding contact with an appropriate conductive strip which communicates
the data signal to the plate.

The number of carbon atoms in the shuttle's tines is:

\begin{equation}
C_{\mathrm{tines}} \approx (38.2\,\mathrm{nm}^{-2})\times 2\,N\,(d_t + 3\,\mathrm{nm})\,h_c.
\label{eq:units-07-046}
\end{equation}

\paragraph{Shuttle travel within one half-cycle.}\label{moving-the-shuttle-2-nm-within-one-half-cycle.}

The two shuttle designs are compared in Table~\ref{tab:shuttle-design-comparison}. The baseline mass used below is \(1.08\times10^{-20}\,\mathrm{kg}\).

\begin{table}[htbp]
\centering\small
\caption{Shuttle geometry and mass for the baseline h-BN design and a larger alternative without a 12:1 transmission. Atom counts use Eqs.~\eqref{eq:units-07-045} and~\eqref{eq:units-07-046}; mass uses \(1.993\times10^{-26}\,\mathrm{kg}\) per carbon atom.}
\label{tab:shuttle-design-comparison}
\label{eq:units-07-047}
\label{eq:units-07-051}
\begin{tabular}{@{}p{0.32\linewidth}|p{0.28\linewidth}|p{0.28\linewidth}@{}}
\hline
\textbf{Quantity} & \textbf{Baseline h-BN} & \textbf{Larger alternative} \\\hline
Tine count \(N\) & 7 & 22 \\\hline
Height \(h_c\) & \(22.5\,\mathrm{nm}\) & \(87\,\mathrm{nm}\) \\\hline
Shuttle throw \(d_t\) & \(24\,\mathrm{nm}\) & \(2\,\mathrm{nm}\) \\\hline
Plate carbon atoms & 219,542 & 2,667,963 \\\hline
Tine carbon atoms & 324,891 & 731,148 \\\hline
Total carbon atoms & 544,433 & 3,399,111 \\\hline
Shuttle mass & \(1.08\times10^{-20}\,\mathrm{kg}\) & \(6.77\times10^{-20}\,\mathrm{kg}\) \\\hline
\end{tabular}
\end{table}

From \(F = ma\) and \(d = \frac{1}{2}at^2\) we get:

\begin{equation}
d = \frac{1}{2}\frac{F}{m}\,t^2.
\label{eq:constant-force-travel}
\end{equation}

The available time is one half-cycle of the 100 MHz clock, 5 ns (the
cycle time is 10 ns). The force is 0.1036 nN, so the distance is:

\begin{equation}
d = \frac{1}{2}\frac{0.1036 \times 10^{-9}\,\mathrm{N}}{1.08 \times 10^{-20}\,\mathrm{kg}} \times (5 \times 10^{-9}\,\mathrm{s})^2 \approx 120\,\mathrm{nm}.
\label{eq:units-07-049}
\end{equation}

As the desired travel is 24 nm, this design meets the baseline
requirement. More to the point, it delivers enough force to move the
shuttle those 24 nm and then still has sufficient force to provide
\(\sim\)one nN to the molecular machinery of the SRU. At a 12:1
gear down, it provides \(12 \times 0.1036 \approx 1.25\) nN of force,
with \(\sim\)0.25 nN to simply move the shuttle within 5 ns and
the remaining \(\sim\)1 nN available to power the molecular
machinery of the SRU.

\paragraph{A design tradeoff}\label{a-design-tradeoff}

To reduce the energy spent accelerating the shuttle, we could increase the force and shorten the throw. Evaluating Eq.~\eqref{eq:comb-force} for the h-BN geometry gives:

\begin{equation}
F \approx N\,V^2\,h_c\left(0.0182\,\frac{\mathrm{nN}}{\mathrm{V}^2\,\mathrm{nm}}\right).
\label{eq:units-07-050}
\end{equation}

We can increase the force and shorten the throw while still delivering
the same energy per throw by increasing \(N\) and \(h_c\). If we increase \(N\) and \(h_c\)
significantly, the force increases and the required travel decreases,
which means we can move the shuttle more easily over a shorter distance
using a larger force. Ultimately, we could deliver approximately 1 nN of force directly
from the differential comb drive without any need to use a pulley system
or a lever. We leave this possibility for a future redesign. A
clean-slate redesign might place the comb drives with \(N\) and \(h_c\) aligning
with the 500 nm and 100 nm axes of the overall SRU, with the throw along its 60 nm axis. This is a layout alternative to the baseline.
For example, selecting \(h_c \mathord{\sim} 87\,\mathrm{nm}\) and \(N = 22\), with
\(N \times 3.96\,\mathrm{nm} \approx 87\,\mathrm{nm}\), and lowering the voltage to 0.17 V, gives a force of
\(\sim\)1.0 nN and requires a throw of 2 nm while avoiding the
need for a block and tackle or a lever.

For the larger alternative in Table~\ref{tab:shuttle-design-comparison},
the shuttle mass is \(6.77\times10^{-20}\,\mathrm{kg}\). Moving it 2 nm
in 5 ns requires, from Eq.~\eqref{eq:constant-force-travel}:

\begin{equation}
F = \frac{2dm}{t^2} = \frac{2(2\,\mathrm{nm})(6.77\times10^{-20}\,\mathrm{kg})}{(5\,\mathrm{ns})^2} \approx 0.011\,\mathrm{nN}.
\label{eq:units-07-053}
\end{equation}

This is only 1.1\% of the nominal 1 nN drive force. Shuttle acceleration
therefore consumes only a small fraction of the force available to
drive the SRU's molecular machinery and can be neglected in this approximation.

\paragraph{Electrostatic equations and
force}\label{electrostatic-equations-and-force}

For the comb-drive symbols and their units, see Table~\ref{tab:principal-symbols}.
The electrostatically active area of one comb actuator in the contracted position is:

\begin{equation}
A_{\mathrm{contracted}} = h_c\,(d_t + 1\,\mathrm{nm})\,2\,N.
\label{eq:units-07-054}
\end{equation}

The electrostatically active area of one comb actuator in the extended position is:

\begin{equation}
A_{\mathrm{extended}} = h_c\,(1\,\mathrm{nm})\,2\,N.
\label{eq:units-07-055}
\end{equation}

The total change in area of the plates between the contracted and
extended positions is the height times the throw times twice the number
of tines on the inside comb, or

\begin{equation}
\Delta A_{\mathrm{comb}} = h_c\,d_t\,2\,N.
\label{eq:notation-07-056}
\end{equation}

The total electrostatically active area of one differential comb drive is \(A_{\mathrm{drive}} = A_{\mathrm{contracted}} + A_{\mathrm{extended}}\):

\begin{equation}
A_{\mathrm{drive}} = A_{\mathrm{contracted}}+A_{\mathrm{extended}} = 2Nh_c(d_t+2\,\mathrm{nm}).
\label{eq:units-07-057}
\end{equation}

Here \(h_c\) and \(d_t\) are lengths, \(V\) is the applied
voltage, and \(N\) is the dimensionless tine count. The numerical
coefficients below carry units, so these variables represent physical
quantities rather than unitless numerical values. Here \(\epsilon_r\) is the relative permittivity of h-BN, and \(\epsilon_0\) is the vacuum permittivity. The force delivered by one differential comb drive is:

\begin{equation}
\begin{aligned}
F &= \frac{NV^2\epsilon_r\epsilon_0 h_c}{S_S} \\
&\approx NV^2h_c\left(0.0182\,\frac{\mathrm{nN}}{\mathrm{V}^2\,\mathrm{nm}}\right).
\end{aligned}
\label{eq:comb-force}
\end{equation}

The maximum energy one differential comb drive can deliver per throw is:

\begin{equation}
W = F\,d_t \approx N\,V^2\,h_c\,d_t\left(0.0182\,\frac{\mathrm{aJ}}{\mathrm{V}^2\,\mathrm{nm}^2}\right).
\label{eq:units-07-059}
\end{equation}

\paragraph{Electronic time constant and
heat}\label{electronic-time-constant-and-heat}

Applying the parallel-plate capacitance law in Eq.~\eqref{eq:notation-12-015} to one differential comb drive gives:

\begin{equation}
\begin{aligned}
C &= \frac{\epsilon_0\epsilon_r\,A_{\mathrm{drive}}}{S_S} = \frac{(8.85\times10^{-12}\,\mathrm{F}/\mathrm{m})\times3.4\,h_c\,(d_t+2\,\mathrm{nm})\,2N}{1.65\times10^{-9}\,\mathrm{m}} \\
&\approx (0.0182\,\mathrm{aF}/\mathrm{nm}^2)\,h_c\,(d_t+2\,\mathrm{nm})\,2N.
\end{aligned}
\label{eq:units-07-060}
\end{equation}

The coefficient is expressed in \(\mathrm{aF}/\mathrm{nm}^2\); multiplying by the area gives the capacitance.

A useful resistance scale is the resistance quantum:

\begin{equation}
R_K = \frac{h}{e^2} \approx 25{,}812\,\Omega,
\label{eq:units-07-061}
\end{equation}

where \(R_K\) is the resistance quantum, \(h\) is Planck's constant and \(e\) is the elementary charge.

For an illustrative estimate, assume a molecular circuit has about four
junctions, each with resistance of order \(R_K\), giving approximately
100 k\(\Omega\) (10\(^{5}\) \(\Omega\)). Actual junction resistances
depend on their electronic structure and contacts. The assumed resistance gives an RC time
constant below, where \(\mathrm{as}\) denotes attoseconds:

\begin{equation}
\begin{aligned}
\tau = RC &\approx (100\,\mathrm{k}\Omega)(0.0182\,\mathrm{aF}/\mathrm{nm}^2)h_c(d_t+2\,\mathrm{nm})2N \\
&= (1{,}820\,\mathrm{as}/\mathrm{nm}^2)h_c(d_t+2\,\mathrm{nm})2N.
\end{aligned}
\label{eq:units-07-062}
\end{equation}

Each differential comb drive maintains the same electrostatically active area \(A_{\mathrm{drive}}\) during operation: as one opposing comb actuator contracts, the other extends by the same amount. The total electrostatically active area and hence the leakage current per drive remain constant. For the two drives in the selected clock pair, \(A_{\mathrm{active}} = 2A_{\mathrm{drive}}\); for all four installed drives, \(A_{\mathrm{installed}} = 4A_{\mathrm{drive}}\). These areas distinguish the operating pair from the full installed set.

Five layers of h-BN are \(\sim\)1.65 nm thick and should reduce
leakage current to about 1 nA/\textmu{}m\(^{2}\) or 1
fA/nm\(^{2}\) for an applied voltage of 0.19 V (see above).

This gives a leakage current of:

\begin{equation}
I_{\mathrm{leak}} = j_{\mathrm{leak}}A_{\mathrm{drive}},\qquad j_{\mathrm{leak}}\approx1\,\mathrm{fA}/\mathrm{nm}^2.
\label{eq:units-07-063}
\end{equation}

Computing power loss from leakage current:

\begin{equation}
P_{\mathrm{leak}} = VI_{\mathrm{leak}} = Vj_{\mathrm{leak}}A_{\mathrm{drive}}.
\label{eq:units-07-064}
\end{equation}

\paragraph{Space occupied by four differential comb
drives}\label{space-occupied-by-four-differential-comb-drives}

The space available for four differential comb drives is 95 nm \(\times\) 45 nm \(\times\)
57 nm = 243,675 nm\(^{3}\).

The formula for the space occupied by one differential comb drive is:

\begin{equation}
V_{\mathrm{drive}} = (3d_t + 16\,\mathrm{nm})(N\times 3.96\,\mathrm{nm} + 0.330\,\mathrm{nm})h_c.
\label{eq:comb-drive-volume}
\end{equation}

Using Eq.~\eqref{eq:comb-drive-volume}, we might choose 88 nm \(\times\) 22.5 nm \(\times\) 28.05 nm as the dimensions for one of
the four differential comb drives. We allocate 90 nm in the length
dimension, providing a 2 nm allowance. This fits in the allotted space with
a small amount of additional space for either a block and tackle or a
lever to convert the low force long throw output into a high force short
throw output.

Setting the three corresponding dimensions to \(3d_t + 16\,\mathrm{nm}\), \(h_c\),
and \(N \times 3.96\,\mathrm{nm} + 0.330\,\mathrm{nm}\) gives us:

\begin{equation}
d_t = 24\,\mathrm{nm},\qquad h_c = 22.5\,\mathrm{nm},\qquad N = 7.
\label{eq:units-07-065}
\end{equation}

\paragraph{Force generated}\label{force-generated}

Evaluating Eq.~\eqref{eq:comb-force} for \(N=7\) and \(h_c=22.5\,\mathrm{nm}\) gives:

\begin{equation}
\begin{aligned}
F &\approx N\,V^2\,h_c\left(0.0182\,\frac{\mathrm{nN}}{\mathrm{V}^2\,\mathrm{nm}}\right)  \\
&= 7 V^2(22.5\,\mathrm{nm})\left(0.0182\,\frac{\mathrm{nN}}{\mathrm{V}^2\,\mathrm{nm}}\right)
 \approx (2.87\,\mathrm{nN}/\mathrm{V}^2)\,V^2.
\end{aligned}
\label{eq:units-07-066}
\end{equation}

And the energy generated by the differential comb drive is therefore:

\begin{equation}
W = F\,d_t \approx (2.87\,\mathrm{nN}/\mathrm{V}^2)\,V^2\,(24\,\mathrm{nm}) \approx (68.9\,\mathrm{aJ}/\mathrm{V}^2)\,V^2.
\label{eq:units-07-067}
\end{equation}

We need to deliver 2 nm \(\times\) 1.25 nN = 2.5 aJ of energy. Therefore:

\begin{equation}
V = \sqrt{\frac{2.5\,\mathrm{aJ}}{68.9\,\mathrm{aJ}/\mathrm{V}^2}} \approx 0.19\,\mathrm{V}.
\label{eq:units-07-068}
\end{equation}

The voltage, \(V\), is set to 0.19 V, and therefore \(F \approx V^2 \times 2.87\,\mathrm{nN}/\mathrm{V}^2 \approx 0.1036\,\mathrm{nN}\)

\begin{equation*}
W = Fd_t = (0.1036\,\mathrm{nN})(24\,\mathrm{nm}) \approx 2.49\,\mathrm{aJ}.
\end{equation*}

The force delivered directly from this differential comb drive is too
low. We use a block and tackle to increase the force. If the two blocks
both have 6 pulleys, this gives us a 12:1 mechanical advantage,
converting a force of 0.1036 nN over 24 nm to a force of
\(\sim\)1.25 nN over 2 nm.

\paragraph{RC time constant}\label{rc-time-constant}

Using Eq.~\eqref{eq:units-07-062}, the RC time constant is:

\begin{equation}
\tau = RC \approx (1{,}820\,\mathrm{as}/\mathrm{nm}^2)(22.5\,\mathrm{nm})(26\,\mathrm{nm})(14) \approx 15\,\mathrm{ps}.
\label{eq:units-07-070}
\end{equation}

One cycle is 10 ns or 10,000 ps. \(15\,\mathrm{ps} \ll 10{,}000\,\mathrm{ps}\).

\paragraph{Leakage current}\label{leakage-current}

The leakage current of one differential comb drive will be:

\begin{equation}
I_{\mathrm{leak}}\approx8.2\,\mathrm{pA},\qquad P_{\mathrm{leak}}=VI_{\mathrm{leak}}\approx1.56\,\mathrm{pW}.
\label{eq:units-07-071}
\end{equation}

For four differential comb drives this is 6.2 pW, or 0.6\% of our 1 nW
power budget per SRU. This is an acceptable leakage current.

\paragraph{Sliding Drag}\label{sliding-drag}

``Sliding drag'' is analogous to viscous drag and has power dissipation
governed by a similar equation \cite{REF014,REF137}. The sliding drag
equation that governs power dissipation when two atomically precise
surfaces slide over each other (shown assuming MKS units) is:

\begin{equation}
P_{\mathrm{drag}} = K_{\mathrm{drag}}\,S\,v^{2}\qquad\text{(sliding drag power equation)},
\label{eq:notation-07-072}
\end{equation}

where:

\(P_{\mathrm{drag}}\) is the power dissipated (in W or J/s) by the
sliding process.

\(S\) is the contact area in square meters (m\(^{2}\))
between the two sliding surfaces,

\(v\) is the interfacial speed in meters/second (m/s) between the two
sliding surfaces,

\(K_{\mathrm{drag}}\) is the applicable drag coefficient, which depends
on the temperature, the two surfaces, and the compressive force applied
between the two surfaces. It has units of J\textperiodcentered{}s/m\(^{4}\), also
equivalent to kg/(m\(^{2}\)\textperiodcentered{}s).

For our baseline differential comb drive, the relevant surface area is
\(S=A_{\mathrm{drive}}\) from Eq.~\eqref{eq:units-07-057}:

\begin{equation}
S = A_{\mathrm{drive}} = 2Nh_c(d_t+2\,\mathrm{nm}) \approx 8.190\times10^{-15}\,\mathrm{m}^2.
\label{eq:units-07-073}
\end{equation}

While the actual speed profile of the moving shuttle is not constant, we
approximate the interfacial speed as a constant for simplicity of
analysis, which introduces a tolerable quantitative error in an
essentially qualitative argument:

\begin{equation}
v = 24\,\mathrm{nm} / 5\,\mathrm{ns} = 4.8\,\mathrm{nm}/\mathrm{ns} = 4.8\,\mathrm{m}/\mathrm{s}.
\label{eq:units-07-074}
\end{equation}

Using the sliding-drag law in Eq.~\eqref{eq:notation-07-072}:

\begin{equation}
P_{\mathrm{drag}} = K_{\mathrm{drag}}Sv^2 \approx K_{\mathrm{drag}}(1.89\times10^{-13}\,\mathrm{m}^4/\mathrm{s}^2).
\label{eq:units-07-075}
\end{equation}

We need to keep the heat loss from sliding friction in the differential
comb drives under control. Quantitatively, we take this to mean that
\(P_{\mathrm{drag}} \leq 10\%\) of 1 nanowatt, or \(P_{\mathrm{drag}} \leq 10^{-10}\,\mathrm{W}\). Combining this bound with Eq.~\eqref{eq:units-07-075} gives:

\begin{equation}
K_{\mathrm{drag}} \leq \frac{10^{-10}\,\mathrm{W}}{1.89\times10^{-13}\,\mathrm{m}^4/\mathrm{s}^2} \approx 529\,\mathrm{kg}\,\mathrm{m}^{-2}\,\mathrm{s}^{-1}.
\label{eq:units-07-076}
\end{equation}

We need information on the coefficient of friction for h-BN on graphene,
which is addressed in ``Sliding friction of graphene/hexagonal-boron
nitride heterojunctions: a route to robust \hyperref[glossary:glo-025]{superlubricity}''
\cite{REF138}. The abstract says ``The origin of ultra-low friction
exhibited by heterogeneous junctions of graphene and hexagonal boron
nitride (h-BN) is revealed. For aligned interfaces, we identify a
characteristic contact size, below which the junction behaves like its
homogeneous counterparts with friction forces that grow linearly with
the contact area. Superlubricity sets in due to the progressive
appearance of Moir\'{e} patterns resulting in a collective stick-slip motion
of the elevated super-structure ridges that turns into smooth
soliton-like gliding with increasing contact size. Incommensurability
effects are enhanced in misaligned contacts, where the friction
coefficients further drop by orders of magnitude.''

If the two sliding surfaces are misaligned, the drag coefficient becomes
very small. ``Let us now turn to discuss the rotated interfaces with a
misfit angle of \(\theta\) = 30\textdegree{}.'' In this misaligned case ``The kinetic
friction coefficient of both the homogeneous and heterogeneous
misaligned junctions are found to be extremely small (in fact, below our
numerical accuracy)''. While there should be some drag, it seems as
though our baseline constraint, that \(K_{\mathrm{drag}}\leq529\,\mathrm{kg}\,\mathrm{m}^{-2}\,\mathrm{s}^{-1}\), can be
met by an appropriate atomically precise design. Further research on
this point to determine the drag of a specific differential comb drive
design should be pursued.

In our differential comb drive, it would seem sufficient to have long
strips of graphene and h-BN that slide past each other, with one aligned
so that its edges are zigzag, and the other aligned so its edges are
armchair. These two strips would both be hexagonal in structure, but
with their lattices rotated 30\textdegree{} with respect to each other. The repeat
distances (assuming both had the same lattice constant) would be
approximately 0.246 nm and 0.246 nm \(\times \sqrt{3} \approx\) 0.426 nm, which are
\hyperref[glossary:glo-035]{incommensurate}. The two lattice constants differ by
\(\sim\)1.8\%, so the purely mathematical result does not hold
exactly, but two rotationally misaligned strips a few tens of nm long
and wide should have remarkably low sliding friction.

We now discuss two ideas for further reducing sliding drag.

First idea: 
Five h-BN sheets between two graphene sheets provide six 
sliding interfaces: two graphene/h-BN and four h-BN/h-BN 
interfaces. If the five intervening h-BN sheets are
not held in place but are instead free to slide,
the relative motion between the sheets 
could be distributed across those six interfaces. 
With equal velocity sharing and comparable drag 
coefficients and contact areas, the velocity-squared 
drag model gives 
\(6K_{\mathrm{drag}}S(v/6)^2=K_{\mathrm{drag}}Sv^2/6\), 
approximately one-sixth of the dissipation of a single 
sliding interface. 

Second idea: we observe that drag is a function of contact area. 
If we turn
some of the h-BN sheets into Swiss cheese
it would nominally reduce the contact area, possibly by a significant
factor, which should reduce drag. Two sheets with the same pattern
of holes might well increase drag, so which sheets should be modified
and exactly how they might be modified requires further study.
An initial attempt might modify only the h-BN sheets
adjacent to graphene sheets. Putting holes
in some of the h-BN sheets
would also cause a drop in the
dielectric constant of the insulating layers; the resulting dielectric constant
would need to be evaluated.

\paragraph{Capacitance of one differential comb
drive}\label{capacitance-of-one-differential-comb-drive}

Evaluating the capacitance estimate in Eq.~\eqref{eq:units-07-060} gives
\[
C \approx (0.0182\,\mathrm{aF}/\mathrm{nm}^2)(22.5\,\mathrm{nm})(24\,\mathrm{nm}+2\,\mathrm{nm})(2\times7)
\approx149\,\mathrm{aF}.
\]

This design allows operation at 0.19 V instead of the 2 V used by the \hyperref[design-for-a-vacuum-dielectric-differential-electrostatic-comb-drive]{vacuum-dielectric alternative}, while maintaining the required performance in a smaller volume. Low-voltage operation is critical to reducing power consumption.

\paragraph{Friction and wear}\label{friction-and-wear}

Properly designed atomically precise surfaces can slide over each other
with remarkably little friction and without the asperity-driven wear
characteristic of conventional surfaces \cite{REF002,REF005,REF018},
allowing the atomically precise comb-drive design to meet the friction requirements (see
\hyperref[sliding-drag]{Sliding Drag (Section~\ref*{sliding-drag})}). Any residual wear would require
discrete events such as bond breaking, atom transfer, or surface
reconstruction. For thermally activated events, the probability is
governed approximately by the Arrhenius equation. The design objective
is to maintain sufficiently large activation barriers, including the
effects of applied mechanical stress, that the aggregate probability of
such an event remains below the baseline failure threshold of 0.1\% per
SRU per replication cycle. Nonthermal damage mechanisms, including
radiation damage, are treated separately; Drexler estimates them to
remain below this threshold under the assumed operating conditions
\cite{REF005}.

Using the deliberately conservative assumption that every one of the
100,000,000 atoms in an SRU is an independently susceptible site, we can
estimate the required activation barrier. Let the attempt frequency per
site be \(\nu_{0} = 10^{13}\,\mathrm{s}^{-1}\), the replication time be \(t = 10^{5}\,\mathrm{s}\), the number of potentially susceptible sites be \(N_s = 10^{8}\), and the
acceptable probability of at least one thermally activated failure
during a replication cycle be \(p = 0.001\). For rare independent events:

\begin{equation}
p \approx N_s\nu_0 t\exp\left(-\frac{E_a}{k_B T}\right).
\end{equation}

Solving for the required activation energy gives:

\begin{equation}
E_a > k_B T\ln\left(\frac{N_s\nu_0 t}{p}\right).
\end{equation}

At \(T\) = 210 K, \(k_B T\) \(\approx\) 2.90 zJ. Therefore:

\begin{equation}
\begin{aligned}
E_a &> 2.90\,\mathrm{zJ} \,\ln\left[\frac{10^8 \times 10^{13}\,\mathrm{s}^{-1} \times 10^5\,\mathrm{s}}{10^{-3}}\right] \\
E_a &> 2.90\,\mathrm{zJ} \,\ln(10^{29}) \approx 194\,\mathrm{zJ}.
\end{aligned}
\label{eq:notation-07-080}
\end{equation}

Thus, even under the extremely conservative assumption that every atom
in the SRU is a potential independent failure site, an activation
barrier greater than approximately 194 zJ would reduce the predicted
probability of a thermally activated failure to below 0.1\% per
10\(^{5}\) second replication cycle. This estimate assumes
independent events, a conventional attempt frequency, and no lowering of
the activation barrier by mechanical stress. A detailed design analysis
must therefore use the lowest stress-modified activation barrier along
the relevant failure pathways.

\paragraph{h-BN parameter values}\label{h-bn-parameter-values}

Table~\ref{tab:hbn-drive-parameters} separates the inputs and calculated outputs for one baseline differential comb drive. The 12:1 transmission uses two blocks with six pulleys in each block. The matching vacuum-design values appear in Table~\ref{tab:vacuum-drive-parameters}.

\begin{table}[htbp]
\centering\small
\caption{Baseline h-BN differential comb-drive inputs and outputs. Values are per complete differential drive, before transmission unless stated otherwise.}
\label{tab:hbn-drive-parameters}
\label{eq:units-07-081}
\label{eq:units-07-083}
\begin{tabular}{@{}p{0.27\linewidth}|p{0.14\linewidth}|p{0.22\linewidth}|p{0.27\linewidth}@{}}
\hline
\textbf{Parameter} & \textbf{Symbol} & \textbf{Value} & \textbf{Role / assumption} \\\hline
Side spacing & \(S_S\) & \(1.65\,\mathrm{nm}\) & Input; five 330 pm layers \\\hline
End spacing & --- & \(2\,\mathrm{nm}\) & Input \\\hline
Base length & --- & \(2\,\mathrm{nm}\) & Input \\\hline
Slab height & \(h_c\) & \(22.5\,\mathrm{nm}\) & Input \\\hline
Relative permittivity & \(\epsilon_r\) & \(\sim3.4\) & h-BN assumption \\\hline
Vacuum permittivity & \(\epsilon_0\) & \(8.85\times10^{-12}\,\mathrm{F}/\mathrm{m}\) & Physical constant \\\hline
Voltage & \(V\) & \(0.19\,\mathrm{V}\) & Selected operating input \\\hline
Tine count & \(N\) & 7 & Input \\\hline
Shuttle throw & \(d_t\) & \(24\,\mathrm{nm}\) & Input \\\hline
Raw shuttle force & \(F\) & \(0.1036\,\mathrm{nN}\) & Calculated; before transmission \\\hline
Transmitted force & --- & \(\sim1.25\,\mathrm{nN}\) & 12:1 transmission \\\hline
Transmitted throw & --- & \(2\,\mathrm{nm}\) & 12:1 transmission \\\hline
Capacitance per drive & \(C\) & \(149\,\mathrm{aF}\) & Calculated \\\hline
RC time constant & \(\tau\) & \(15\,\mathrm{ps}\) & Calculated \\\hline
Leakage per drive & \(I_{\mathrm{leak}}\) & \(8.2\,\mathrm{pA}\) & Estimated \\\hline
Leakage power per drive & \(P_{\mathrm{leak}}\) & \(1.56\,\mathrm{pW}\) & Estimated \\\hline
\end{tabular}
\end{table}

With \(N\) = 7, the exact thickness in Eq.~\eqref{eq:notation-07-040} is 28.05 nm.

Calculated dimensions of each differential comb drive: 88 nm \(\times\) 22.5 nm \(\times\) 28.05 nm.

Allocated dimensions of each differential comb drive, including the 2 nm
length allowance: 90 nm \(\times\) 22.5 nm \(\times\) 28.05 nm.

Dimensions of space allocated to the four differential comb drives: 90 nm
\(\times\) 45 nm \(\times\) 56.1 nm. This gives an allocated volume of 227,205 nm\(^{3}\).

\paragraph{Summary of h-BN electrostatic differential comb
drive}\label{summary-of-h-bn-electrostatic-differential-comb-drive}

The h-BN electrostatic differential comb drive, four of which are used
in the baseline design to drive the SRU, has a 24 nm shuttle throw.
A 12:1 transmission provides a 2 nm output throw with approximately
1 nN available to drive the SRU machinery. It operates at 0.19 V. Leakage current uses
\(\sim\)0.6\% of our power budget. The RC time constant
(electronic switching time) is 15 picoseconds, 0.15\% of the 10,000 ps
cycle time. Four such comb drives have a combined allocated volume of
227,205 nm\(^{3}\).

\textbf{The volume allocated to four differential comb drives, each of
which is able to deliver 1 nN of force from 0.19 V inputs, is 227,205
nm\(^{3}\). The capacitance of one differential comb drive is
149 aF.}

\subsubsection{Some System Level
Observations}\label{some-system-level-observations}

One of the purposes of the electrostatic actuator is to provide a
building block (basic module, actuator module, electrostatic actuator
module) which can be used throughout all stages of development.

The baseline module is intended to have the following properties.

1) It is conceptually simple. It consists of two end plates, graphene
tines attached to the right end plate, graphene tines attached to the
left end plate, and a shuttle that moves back and forth with graphene
shuttle tines separated from the left and right end plate tines by h-BN
dielectric attached to the left and right end plates. Variations on this
core design are possible.

2) The force that draws the two end plates together consists of (a) a
"fixed" van der Waals component that does not vary with the voltage
applied to the left and right tines, and (b) a "varying" electrostatic
component that varies depending on the voltage. Various methods of
canceling out the fixed force can be used, allowing the varying
electrostatic actuation force to dominate. In our design, the fixed
force is directly canceled because the shuttle is pulled in opposite
directions by the two opposing fixed forces. The fixed force is larger
in designs that use sliding contact between the conducting tines and the
insulating dielectric.

3) Multiple modules can be assembled into multi-module assemblies
(compound actuators) that have any desired force or throw. If the fabricator can manufacture a small module whose force or throw
is insufficient, that module can be incorporated into a larger compound
actuator.

4) It should be possible to carry out a static analysis of small
variants of the basic module to determine the force it can apply when
various voltages are applied, the leakage current that will flow at
those voltages, and its capacitance. The dynamic response of the module
can be approximated by a series of closely spaced static analyses,
giving us a semi-static analysis of the dynamic response.

5) Knowing the \(I/V\) and Force/\(V\) curves of an individual module, along
with its capacitance \(C\), should let us adequately characterize the module
for use in a fabricator or SRU.

6) We can adequately characterize the \(I/V\), Force/\(V\) and \(C\) characteristics
of a compound actuator given the \(I/V\), Force/\(V\) and \(C\) characteristics of
the modules from which it is composed.

7) All electrostatic actuation requirements during development and
operation of a nanofactory could be met by modular electrostatic
actuators. Some actuation requirements will be met by using the SPM
probe (e.g., by mechanical actuation using physical motion of the SPM
probe).

8) We could, in principle, design a single basic electrostatic actuator
module and use it for all actuation (other than simple mechanical
actuation mediated by the SPM probe) throughout the development and
operation of the baseline nanofactory.

9) The parameters describing a single electrostatic actuator or
differential comb drive could be systematically varied to evaluate and
optimize its performance based on any of a variety of criteria, such as
volume, throw, force, heat, internal drag, and the like.

Derisking these assumptions both individually as to the extent of their
individual validity, and collectively as to the value of them from the
perspective of the overall system, could initially be done
computationally using theoretical models, before experimental versions
are available.

\subsection{H-trees for delivering power to the differential comb
drives}\label{h-trees-for-delivering-power-to-the-differential-comb-drives}

\begin{figure}[htbp]
  \centering
  \hypertarget{fig:156-gif-of-h-tree}{}%
  \includegraphics[width=4.7147in, height=0.72\textheight, keepaspectratio]{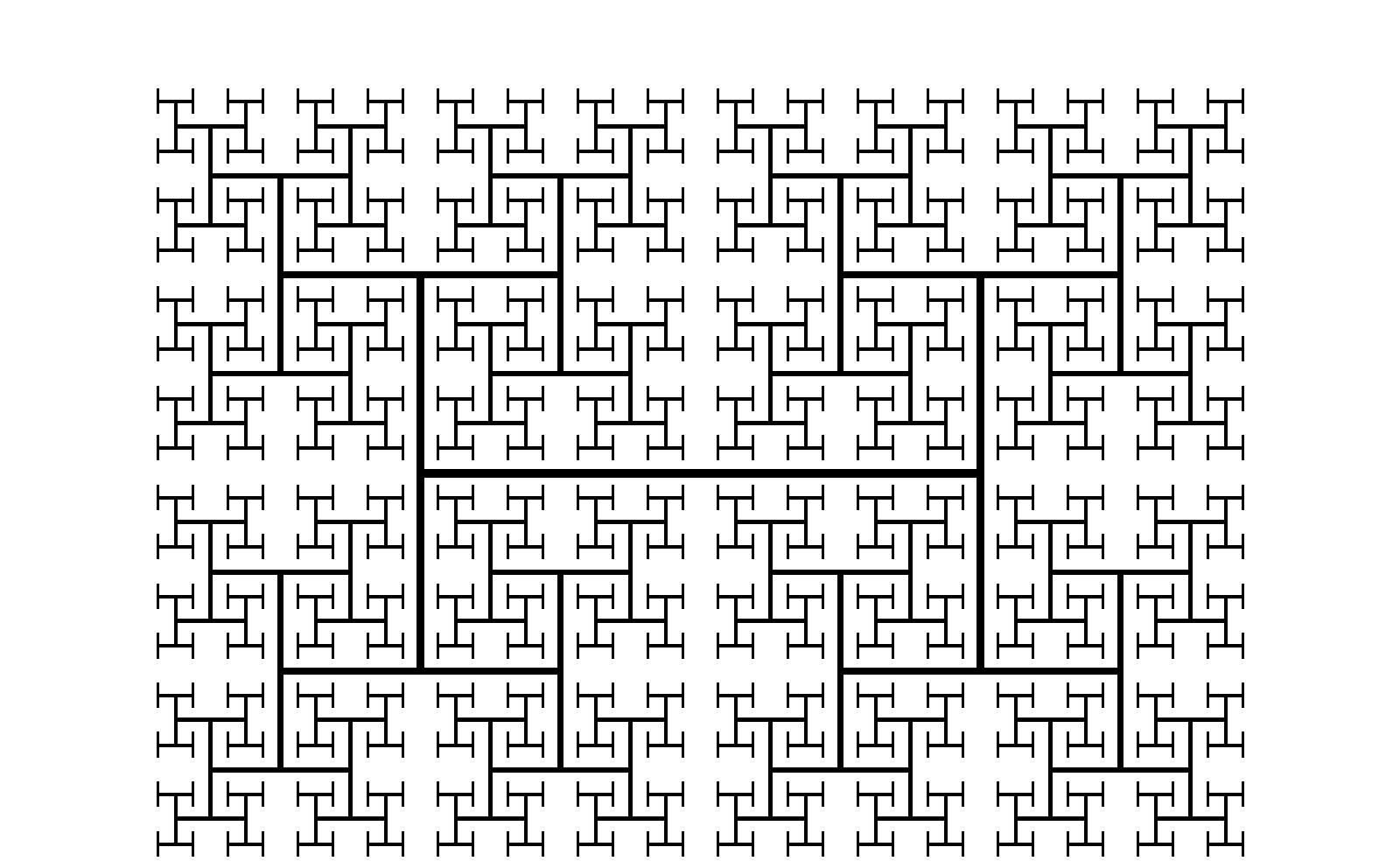}
  \caption{H-tree power distribution pattern. Static frame from
    \href{https://commons.wikimedia.org/wiki/File:H_tree_1600x1100f.gif}{Loopake's H-tree animation},
    licensed under \href{https://creativecommons.org/licenses/by-sa/4.0/}{CC BY-SA 4.0}.}
  \label{fig:h-tree-power-distribution-pattern}
\end{figure}

\begin{figure}[htbp]
  \centering
  \hypertarget{fig:157-it-s-turtles-all-the-say-down-big-turtle-on-top-with-each-foot-on-four-h}{}%
  \includegraphics[width=5.0in,height=0.72\textheight,keepaspectratio]{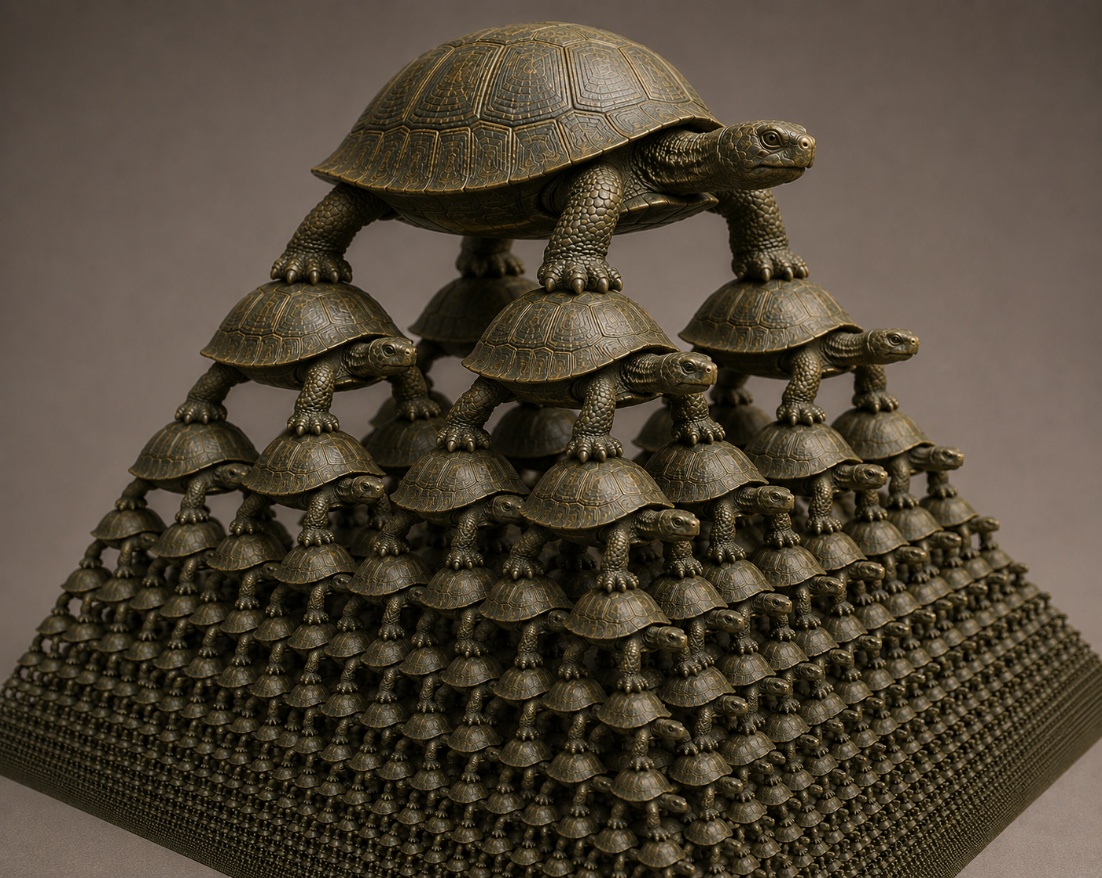}
  \caption{Turtle illustration of recursive branching. Picture by ChatGPT 5.6.
    Infinite turtles, all the way down.}
  \label{fig:turtle-illustration-of-recursive-branching}
\end{figure}

An H tree (Figure~\ref{fig:h-tree-power-distribution-pattern})
is a fractal pattern commonly used in semiconductor
electronics as a wiring pattern for distributing clock and other signals
to a large area. We use H trees to broadcast control signals to all the
SRUs on a die. The recursive branching is also illustrated by the
turtle analogy in Figure~\ref{fig:turtle-illustration-of-recursive-branching}. The three dimensional
turtle image reflects the fact that H trees in semiconductors often
cross multiple layers. From this perspective, a turtle is a single H
while the turtle's legs are
vias connecting a single H on one layer to the center of an H on
an adjacent layer. Such a three dimensional H tree provides increased
flexibility for (1) wires of greater width than would be allowed if the
entire fractal pattern were confined to
a single layer, and (2) breaks or deviations from the regular pattern.

\FloatBarrier

We first determine the total wire length of one H tree distributing
one of S1, S2, D1 or D2 to all the SRUs on a die.

Each die contains 2\(^{14}\) \(\times\) 2\(^{14}\) \(\times\) 3 =
805,306,368 SRUs. There are H trees at levels 0 through 13 plus a
14\textsuperscript{th} half-level which has only horizontal crossbars
and no vertical crossbars. The 14\textsuperscript{th} level has three
SRUs in a 600 nm \(\times\) 600 nm square with a single horizontal crossbar
connecting all three. This single crossbar covers all three SRUs at this
level. This crossbar runs 400 nm from the center of the first SRU across
the center of the 2nd SRU and terminates in the center of the third SRU.
Four such 0.6 \textmu{}m \(\times\) 0.6 \textmu{}m squares form the next level: a square that is
1.2 \textmu{}m \(\times\) 1.2 \textmu{}m. Call this level 13. Call the length of its sides "\(S_{13}\)".
Level 13 has an H with a horizontal crossbar that is 1/2 \(S_{13}\) in length,
and two vertical sidebars that are both 1/2 \(S_{13}\) in length. That is, this
level has wires that are 3/2 \(S_{13}\) in length. Therefore, each level 13
square has 3/2 \(\times\) 1.2 \textmu{}m = 1.8 \textmu{}m of wiring. As there are
2\(^{13}\) \(\times\) 2\(^{13}\) such level 13 squares, the
total length of level 13 wiring is 121 m.

In general, at level \(k\), the square side length is \(S(k) = (0.6\times10^{-6}\,\mathrm{m})2^{14-k}\).

Each successive coarser level has one-quarter as many squares and twice
the wire length per square, so its total wire length is halved.

Let \(L_{\mathrm{wire},0:13}\) denote the total length of wiring from level 13 to level 0 inclusive. Then:

\begin{equation}
\begin{aligned}
L_{\mathrm{wire},0:13} &= \left(2^{13} \times 2^{13} \times \frac{3}{2} S_{13}\right)
 \left(1+\frac{1}{2}+\frac{1}{4}+\cdots+\frac{1}{2^{13}}\right) \\
&\approx (121\,\mathrm{m})\times2 = 242\,\mathrm{m}.
\end{aligned}
\label{eq:notation-07-084}
\end{equation}

The terminal crossbars at level 14 add
\((400\,\mathrm{nm})2^{28}\approx107\,\mathrm{m}\), giving
\textbf{approximately 349 meters of wire per H tree}.

\subsubsection{Capacitance of the H tree wiring on a
die}\label{capacitance-of-the-h-tree-wiring-on-a-die}

On-chip interconnect capacitance depends on metal layer, linewidth,
spacing, and surrounding conductors, but 0.2 fF/\(\mu\)m (0.2 nF/m) is a
commonly used first-order estimate for metal wiring \cite{REF130}.

At 0.2 nF/m, 349 meters of wire is 69.8 nF for the wiring broadcasting
each of S1, S2, D1, and D2. This is the capacitance external to the SRUs
on a die and does not count the internal capacitance of the comb drives.

Each SRU also contributes an additional 149 aF from the differential
electrostatic comb drives internal to the SRU to which S1, S2, D1, and
D2 are connected. This is 2\(^{14}\) \(\times\) 2\(^{14}\)
\(\times\) 3 SRUs \(\times\) 149 aF/SRU = 120 nF for the whole die, bringing our total to
69.8 nF + 120 nF \(\approx\) \textbf{190 nF for each data line on the die.}

The electronic loss from charging this capacitive load with a square
wave will be \(CV^{2}\) per cycle. This loss occurs even if
the comb drives don't move. The two active lines dissipate \(2\times(190\,\mathrm{nF})\times(0.19\,\mathrm{V})^2\approx13.7\,\mathrm{nJ}\) per cycle; at \(10^8\) cycles/s this is \textbf{1.37 W per die}.

In addition to this electronic loss, there is also a mechanical loss.
While the core requirement is that each differential comb drive and its
transmission deliver an available output force of 1 nN, we design them
to deliver a nominal output force of 1.25 nN. While this appears
to be greater than our requirement, we found upon analysis that we
needed to design the drive assemblies to deliver 1.25 nN at the output so that
they will effectively be able to deliver 1 nN. There is a loss mechanism
that degrades the effective force; see
\hyperref[moving-the-shuttle-2-nm-within-one-half-cycle.]{Shuttle travel
within one half-cycle (Section~\ref*{moving-the-shuttle-2-nm-within-one-half-cycle.})}.

At the transmission output, the nominal force is approximately 1.25 nN
over a 2 nm throw. With \(W = F_{\mathrm{out}}d_{\mathrm{out}}\), where
\(d_{\mathrm{out}}\) is the output throw, this corresponds to approximately
2.5 aJ per throw. The mechanical actuation losses are therefore 2.5 aJ per active line per
throw. There are four throws per cycle, so this dissipates 10 aJ per
cycle, or at 100 MHz we lose 1 nW. Multiplying by the number of SRUs on
a die gives an additional loss of 0.805 W per die. Adding the mechanical
loss to the electrical loss gives \textbf{2.18 W per die} of electrical
and mechanical heat.

As there are 72,000 dies in the nanofactory, this is 157 kW. This is
\(\sim\)2.7 times the 58,000 W ``Actuation power budget per
Nanofactory''. The actuation power budget per Nanofactory is the maximum
power actually needed to actuate all the SRUs. It does not include the
electrical energy wasted in delivering that 58,000 watts to the SRUs,
nor the energy wasted by the SRUs themselves in converting square-wave
electrical power into mechanical power.

We have also not yet included the cooling costs, which are in addition
to what we have just computed. See
\hyperref[cooling-the-nanofactory]{Cooling the nanofactory (Section~\ref*{cooling-the-nanofactory})}.

\subsubsection{Power required to run the
nanofactory}\label{power-required-to-run-the-nanofactory}

\textbf{The present first-order estimate for H-tree, load, and SRU
switching dissipation is approximately 157 kW, excluding the additional
dissipation that might be introduced by the buffer network once it is
incorporated into the design.}

\textbf{With that qualification, the electrical power required to run
the baseline nanofactory, using a simple square wave non-recovering
power distribution method, should be \(\sim\)157 kW. Cooling this
load will require additional power.}

\subsubsection{LC delays in an H tree}\label{lc-delays-in-an-h-tree}

When a signal propagates from the root of an H tree to a leaf, there
will be an LC delay. This delay is not expected to be significant, as
the RC delay dominates, but we compute it anyway.

There is a useful first order approximation that says a wire has an
inductance of \(\sim\)1 nH for every mm of its length.

Combining this inductance estimate with a capacitance of 0.2 pF/mm gives
the signal propagation speed:
\[
v=\frac{1}{\sqrt{L'C'}}\approx7.07\times10^{7}\,\mathrm{m/s},
\]
where \(L'\) and \(C'\) are inductance and capacitance per unit length.
This is approximately 0.24 times the speed of light.

The die side length is \(S_0=(0.6\,\mu\mathrm{m})2^{14}\approx9.83\,\mathrm{mm}\).
The root-to-leaf path contributes \(S_0/2\) at the first stage, with
successive stage lengths halving. Including the final connection of at
most 200 nm to an SRU, the path length is approximately
\[
\ell\approx\frac{S_0}{2}\left(1+\frac12+\cdots+\frac{1}{2^{13}}\right)
\approx S_0\approx9.83\,\mathrm{mm}.
\]
The propagation delay is therefore:

\begin{equation}
\text{Delay} = \frac{\ell}{v} \approx 0.139\,\mathrm{ns}.
\end{equation}

At 100 MHz, this is 0.139 ns out of a 10 ns cycle. This is
\(\sim\)1.4\% of a cycle time, which is acceptable.

We conclude that the LC propagation delay between the root and a leaf
should not be a significant concern. Even variations in this delay
(jitter) should be small enough not to be a concern.

\subsubsection{\texorpdfstring{RC delays in an H tree}{RC delays in an H tree}}\label{rc-delays-in-an-h-tree}

RC delays are a significant concern in the design of a signal
distribution system. We expect to use an H tree to directly distribute
signals, but with signal buffering at one or more levels. Our analysis
here is intended to establish the need for and the feasibility of a
buffered H tree for distribution of S1, S2, D1 and D2, as well as to
provide a general understanding of the approach. Further analysis will
be needed to decide on the design of the buffered H tree, including what
level(s) need to be buffered and the specifics of the buffering system.

One method of scaling an H tree is to assume constant resistance for
each stage between successive levels of the H tree. The linear size
doubles, and the area quadruples, going from level \(k\) to level \(k-1\). Thus,
\(S(k-1) = 2S(k)\), and the corresponding wire lengths at level \(k-1\) are
twice those at level \(k\). To maintain constant resistance, the
cross-sectional area of the wires at level \(k-1\) must therefore also
double. For a rectangular wire of cross-sectional area height \(\times\) width,
we could scale both height and width by \(\sqrt{2}\). We choose conductor cross
sections at each level so that each stage contributes approximately 2.1
\(\Omega\) of resistance. There are 14 such stages from the root to an SRU,
giving a total root-to-SRU resistance of \(14 \times 2.1\,\Omega = 29.4\,\Omega\).

The final stage leading to level 14 is a special case because it breaks
the four-fold pattern and distributes the signal among three SRUs rather
than four half-size H subtrees. For this first-order analysis, we
nevertheless assign approximately the same 2.1 \(\Omega\) resistance to this
stage. The resulting approximation does not affect the qualitative
conclusions of the analysis.

Table~\ref{tab:h-tree-geometry} summarizes H-tree geometry and SRU population by level.

\hypertarget{tab:011-levelsquare-side-m-squares-diesrus-subtree09830-40001805-306-36814915-20}{}
\begin{longtable}[]{@{}
  >{\raggedleft\arraybackslash}p{(\linewidth - 6\tabcolsep - 3\arrayrulewidth) * \real{0.1029}}|
  >{\raggedleft\arraybackslash}p{(\linewidth - 6\tabcolsep - 3\arrayrulewidth) * \real{0.1672}}|
  >{\raggedleft\arraybackslash}p{(\linewidth - 6\tabcolsep - 3\arrayrulewidth) * \real{0.1929}}|
  >{\raggedleft\arraybackslash}p{(\linewidth - 6\tabcolsep - 3\arrayrulewidth) * \real{0.1929}}@{}}
\caption{H-tree geometry and SRU population by level.}
\label{tab:h-tree-geometry}\\\hline
\begin{minipage}[b]{\linewidth}\raggedleft
\raggedright{}\textbf{Level}
\end{minipage} & \begin{minipage}[b]{\linewidth}\centering
\textbf{Square side\\
(\textmu{}m)}\strut
\end{minipage} & \begin{minipage}[b]{\linewidth}\centering
\textbf{Squares /\\
die}\strut
\end{minipage} & \begin{minipage}[b]{\linewidth}\centering
\textbf{SRUs /\\
subtree}\strut
\end{minipage} \\\hline
\endfirsthead
\multicolumn{4}{c}{Table \thetable\ (continued)}\\\hline
\begin{minipage}[b]{\linewidth}\raggedleft
\raggedright{}\textbf{Level}
\end{minipage} & \begin{minipage}[b]{\linewidth}\centering
\textbf{Square side\\
(\textmu{}m)}\strut
\end{minipage} & \begin{minipage}[b]{\linewidth}\centering
\textbf{Squares /\\
die}\strut
\end{minipage} & \begin{minipage}[b]{\linewidth}\centering
\textbf{SRUs /\\
subtree}\strut
\end{minipage} \\\hline
\endhead
\endlastfoot
0 & 9830.4000 & 1 & 805,306,368 \\\hline
1 & 4915.2000 & 4 & 201,326,592 \\\hline
2 & 2457.6000 & 16 & 50,331,648 \\\hline
3 & 1228.8000 & 64 & 12,582,912 \\\hline
4 & 614.4000 & 256 & 3,145,728 \\\hline
5 & 307.2000 & 1,024 & 786,432 \\\hline
6 & 153.6000 & 4,096 & 196,608 \\\hline
7 & 76.8000 & 16,384 & 49,152 \\\hline
8 & 38.4000 & 65,536 & 12,288 \\\hline
9 & 19.2000 & 262,144 & 3,072 \\\hline
10 & 9.6000 & 1,048,576 & 768 \\\hline
11 & 4.8000 & 4,194,304 & 192 \\\hline
12 & 2.4000 & 16,777,216 & 48 \\\hline
13 & 1.2000 & 67,108,864 & 12 \\\hline
14 & 0.6000 & 268,435,456 & 3 \\\hline
\end{longtable}

The capacitance at the root is shown in Table~\ref{tab:h-tree-capacitance-delay} as \(1.898\times10^{5}\) pF
(189.8 nF). The corresponding resistance is shown as 29.4 \(\Omega\), allowing us
to compute the crude RC delay: approximately 5,580 ns. This is inaccurately long for
an H tree. An Elmore delay would be a better approximation. The simpler
RC delay (shown in Table~\ref{tab:h-tree-capacitance-delay}) conveys the qualitative message: we cannot
simply drive signals from the root; we need some sort of buffering at
one or more intermediate levels.

Buffered H trees are commonly used to distribute signals in integrated
circuits which are about 1 cm\(^{2}\) in size. The design of
a die able to deliver ground, V+, S1, S2, D1, and D2 to the roughly 800
M SRU sites while satisfying the requirements of the baseline should be
within the current state of the art.

Table~\ref{tab:h-tree-capacitance-delay} summarizes H-tree capacitance, resistance, and RC delay by level.

\hypertarget{tab:012-levelsubtree-wire-c-pf-subtree-sru-load-c-pf-subtree-total-c-pf-remainin}{}
\begin{longtable}[]{@{}
  >{\raggedleft\arraybackslash}p{(\linewidth - 10\tabcolsep - 5\arrayrulewidth) * \real{0.1005}}|
  >{\raggedleft\arraybackslash}p{(\linewidth - 10\tabcolsep - 5\arrayrulewidth) * \real{0.1971}}|
  >{\raggedleft\arraybackslash}p{(\linewidth - 10\tabcolsep - 5\arrayrulewidth) * \real{0.1971}}|
  >{\raggedleft\arraybackslash}p{(\linewidth - 10\tabcolsep - 5\arrayrulewidth) * \real{0.1971}}|
  >{\raggedleft\arraybackslash}p{(\linewidth - 10\tabcolsep - 5\arrayrulewidth) * \real{0.1501}}|
  >{\raggedright\arraybackslash}p{(\linewidth - 10\tabcolsep - 5\arrayrulewidth) * \real{0.1582}}@{}}
\caption{Estimated H-tree capacitance, resistance, and RC time constant by level for one signal tree. RC values are rounded to three significant figures.}
\label{tab:h-tree-capacitance-delay}\\\hline
\begin{minipage}[b]{\linewidth}\centering
\textbf{Level}
\end{minipage} & \begin{minipage}[b]{\linewidth}\centering
\textbf{Subtree wire \(C\)\\
(pF)}\strut
\end{minipage} & \begin{minipage}[b]{\linewidth}\centering
\textbf{Subtree SRU load \(C\)\\
(pF)}\strut
\end{minipage} & \begin{minipage}[b]{\linewidth}\centering
\textbf{Subtree total \(C\)\\
(pF)}\strut
\end{minipage} & \begin{minipage}[b]{\linewidth}\centering
\textbf{Remaining \(R\) to\\
center leaf (\(\Omega\))}\strut
\end{minipage} & \begin{minipage}[b]{\linewidth}\centering
\textbf{Crude \(RC\) time constant\\
(ps)}\strut
\end{minipage} \\\hline
\endfirsthead
\multicolumn{6}{c}{Table \thetable\ (continued)}\\\hline
\begin{minipage}[b]{\linewidth}\centering
\textbf{Level}
\end{minipage} & \begin{minipage}[b]{\linewidth}\centering
\textbf{Subtree wire \(C\)\\
(pF)}\strut
\end{minipage} & \begin{minipage}[b]{\linewidth}\centering
\textbf{Subtree SRU load \(C\)\\
(pF)}\strut
\end{minipage} & \begin{minipage}[b]{\linewidth}\centering
\textbf{Subtree total \(C\)\\
(pF)}\strut
\end{minipage} & \begin{minipage}[b]{\linewidth}\centering
\textbf{Remaining \(R\) to\\
center leaf (\(\Omega\))}\strut
\end{minipage} & \begin{minipage}[b]{\linewidth}\centering
\textbf{Crude \(RC\) time constant\\
(ps)}\strut
\end{minipage} \\\hline
\endhead
\endlastfoot
0 & 6.979E+04 & 1.200E+05 & 1.898E+05 & 29.400 & \(5.58\times10^6\) \\\hline
1 & 1.745E+04 & 3.000E+04 & 4.744E+04 & 27.300 & \(1.30\times10^6\) \\\hline
2 & 4.361E+03 & 7.499E+03 & 1.186E+04 & 25.200 & \(2.99\times10^5\) \\\hline
3 & 1.090E+03 & 1.875E+03 & 2.965E+03 & 23.100 & \(6.85\times10^4\) \\\hline
4 & 2.724E+02 & 4.687E+02 & 7.412E+02 & 21.000 & \(1.56\times10^4\) \\\hline
5 & 6.807E+01 & 1.172E+02 & 1.852E+02 & 18.900 & \(3.50\times10^3\) \\\hline
6 & 1.699E+01 & 2.929E+01 & 4.629E+01 & 16.800 & 778 \\\hline
7 & 4.237E+00 & 7.324E+00 & 1.156E+01 & 14.700 & 170 \\\hline
8 & 1.053E+00 & 1.831E+00 & 2.884E+00 & 12.600 & 36.3 \\\hline
9 & 2.605E-01 & 4.577E-01 & 7.182E-01 & 10.500 & 7.54 \\\hline
10 & 6.368E-02 & 1.144E-01 & 1.781E-01 & 8.400 & 1.50 \\\hline
11 & 1.520E-02 & 2.861E-02 & 4.381E-02 & 6.300 & 0.276 \\\hline
12 & 3.440E-03 & 7.152E-03 & 1.059E-02 & 4.200 & 0.0445 \\\hline
13 & 6.800E-04 & 1.788E-03 & 2.468E-03 & 2.100 & 0.00518 \\\hline
14 & 8.000E-05 & 4.470E-04 & 5.270E-04 & 0.000 & 0 \\\hline
\end{longtable}

Table~\ref{tab:h-tree-capacitance-delay} assumes the capacitance of a wire \(C\) = 0.2 fF per \textmu{}m
\cite{REF130}, and that the total resistance between levels is a constant
2.1 \(\Omega\).

\subsection{Driving a demux with four binary Bowden
cables}\label{driving-a-demux-with-four-binary-bowden-cables}

\hyperref[artificial-helical-structures-and-screw-drives]{Sub-angstrom
helical or screw drive (Section~\ref*{artificial-helical-structures-and-screw-drives})} mechanisms are an attractive approach for
achieving the 20 picometer positional accuracy required for
mechanosynthesis. At the same time, many decades of experience in the
manufacture of logic devices suggests that binary device designs are
advantageous when compared with analog or multi-valued digital device
designs. This supports the use of binary device designs as much as
possible, switching to rotary stepped motion only at the last moment
when it is required to drive the screw drive mechanism used by the
Stewart platforms. Rotational stepped motion might conveniently be
driven by binary mechanical signals from a pair of binary Bowden cables.
A pair of binary Bowden cables would be two cables, with each individual
inner cable being able to assume one of two fixed positions, one
position representing "0" and the other position representing "1". The
two positions of each inner cable might be separated by, for example, 2
nm. Various mechanical implementations can be used to convert a sequence
of 1s and 0s on a pair of binary
Bowden cables into stepped clockwise and counterclockwise motions of a
wheel, thus driving a screw drive and achieving the desired 20 pm steps
required for mechanosynthesis in the fabricator. See
\hyperref[driving-a-screw-drive-with-four-phase-logic]{Driving a screw
drive with four-phase logic (Section~\ref*{driving-a-screw-drive-with-four-phase-logic})}.

Given this, the output of the \hyperref[the-demux]{demux (Section~\ref*{the-demux})} might
reasonably be tens of pairs of binary Bowden cables, driving various
stepped wheels, stepped sliders (which could likewise be stepped left or
right to actuate various mechanical devices) or other devices as might
be required in the SRU.

The input to the demux might, in such a case, be four binary Bowden
cables (two pairs of binary Bowden cables). One input pair would select
which output pair would be driven and would allow the demux to select
the previous output pair or the next output pair, and the other input
pair would actually drive the selected output pair. That is, the demux
would have four input binary Bowden cables (two input pairs) and 2 \(\times\) N
output binary Bowden cables (N output pairs).

While we might well choose some other approach, this design is both
plausible and allows us to more clearly imagine "how it might work".

Four differential comb drives convert the electrical inputs S1, S2, D1
and D2 into the four binary Bowden-cable inputs to the demux. Each drive
has two opposing comb actuators sharing a shuttle attached to one inner
cable (Figure~\ref{fig:differential-comb-drive-displacement-states-07}); see
\hyperref[baseline-design-for-a-differential-electrostatic-comb-drive]{Baseline
design for a differential electrostatic comb drive
(Section~\ref*{baseline-design-for-a-differential-electrostatic-comb-drive})}.

\begin{figure}[htbp]
  \centering
  \hypertarget{fig:160-picture-1}{}%
  \includegraphics[width=3.8646in,height=0.72\textheight,keepaspectratio]{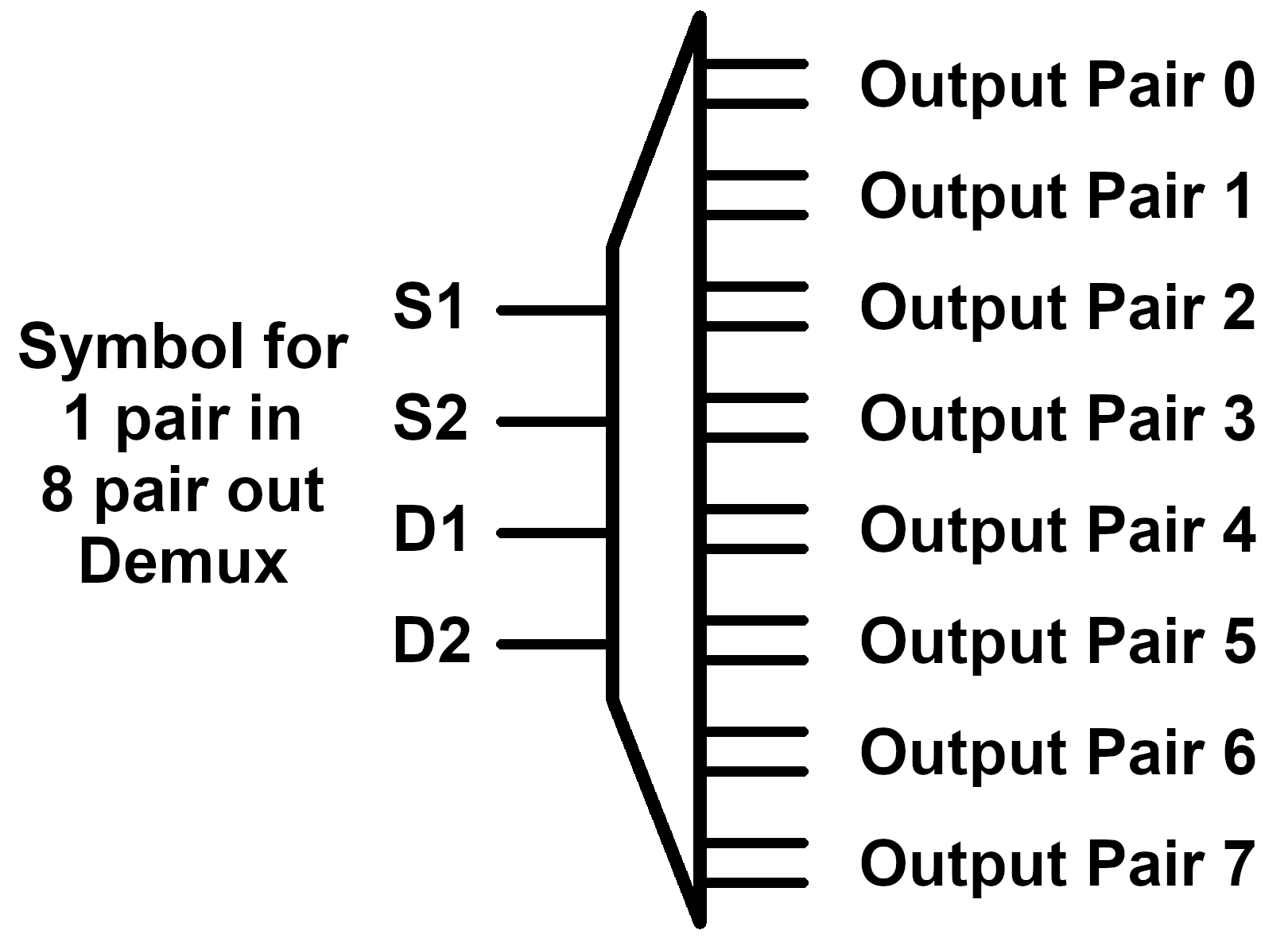}
  \caption{Demultiplexer symbol and binary Bowden cable connections.
    Each of the black lines going into or out of the demux is one
binary Bowden cable. On the left, we see four binary Bowden cables going
into the demux: S1, S2, D1 and D2.}
  \label{fig:demultiplexer-symbol-and-binary-bowden-cable-connections}
\end{figure}

The six electrical inputs---V+, Ground, S1, S2, D1 and D2---reach the SRU
through six contact pillars and six spikes on three feet; see
\hyperref[feet]{Feet (Section~\ref*{feet})} for the attachment mechanism.
The resulting control chain runs from the contact pillars through the
four comb drives and their Bowden cables to the demux, which drives
approximately 60 output pairs to actuate the SRU's mechanical devices.
Figure~\ref{fig:demultiplexer-symbol-and-binary-bowden-cable-connections}
shows a symbol for the demux and its cable connections.

The two selectors, S1 and S2, operate together to select which pair of
output binary Bowden cables is to be driven by the two drive inputs, D1
and D2. S1 and S2 use four-phase clocking to move sequentially forwards
and backwards through the output pairs, from zero to seven in the illustrative eight-output demux. After a pair
of output binary Bowden cables has been selected, that pair is driven by
the input pair of binary Bowden cables D1 and D2. For more, see
\hyperref[broadcast-architecture]{Broadcast Architecture (Section~\ref*{broadcast-architecture})}.

The contact pillars on the die are connected to an external computer.
The contact pillars are driven by the external computer at 100 MHz.

\subsection{Driving a screw drive with four-phase
logic}\label{driving-a-screw-drive-with-four-phase-logic}

The screw in a screw drive must be stepped through some fixed rotary
motion to advance the screw by a fixed distance. We have a positional
accuracy requirement of 20 pm (see
\hyperref[the-20-picometer-requirement]{The 20 picometer requirement (Section~\ref*{the-20-picometer-requirement})}).
A screw with threads with a pitch of \(\sim\)0.45 nm (as in the example screw drive in
Section~\ref{an-example-screw-drive}) would need to rotate 20/450 \(\times\) 360\textdegree{}
=16\textdegree{} to deliver a distance step of 20 pm. A full 360\textdegree{} rotation would take
22.5 such 16\textdegree{} steps. This leads to a requirement to rotate a screw by
roughly \(\leq\)16\textdegree{}. This requirement is equivalent to a requirement to rotate
a shaft or a gear by that same 16\textdegree{}. This requirement depends on the
pitch of the screw.

\subsubsection{Rotary motion from linear
motion}\label{rotary-motion-from-linear-motion}

The comb drives provide linear motion, which must be converted into
rotary motion to turn the screw drives. A piston driving a wheel
illustrates a simple conversion mechanism
(Figure~\ref{fig:four-successive-states-of-a-piston-driving-a-wheel}):

\begin{figure}[htbp]
  \centering
  \begin{minipage}[b]{1.5000in}
    \centering
    \hypertarget{fig:piston1}{}%
    \includegraphics[width=\linewidth,height=0.62\textheight,keepaspectratio]{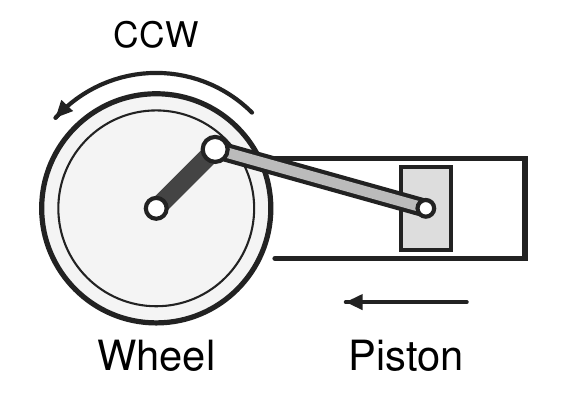}

    \smallskip (a)
  \end{minipage}%
  \hspace{0.015in}%
  \begin{minipage}[b]{1.5000in}
    \centering
    \hypertarget{fig:piston2}{}%
    \includegraphics[width=\linewidth,height=0.62\textheight,keepaspectratio]{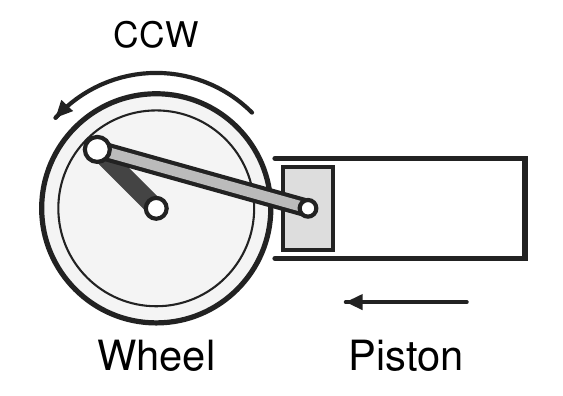}

    \smallskip (b)
  \end{minipage}%
  \hspace{0.015in}%
  \begin{minipage}[b]{1.5000in}
    \centering
    \hypertarget{fig:piston3}{}%
    \includegraphics[width=\linewidth,height=0.62\textheight,keepaspectratio]{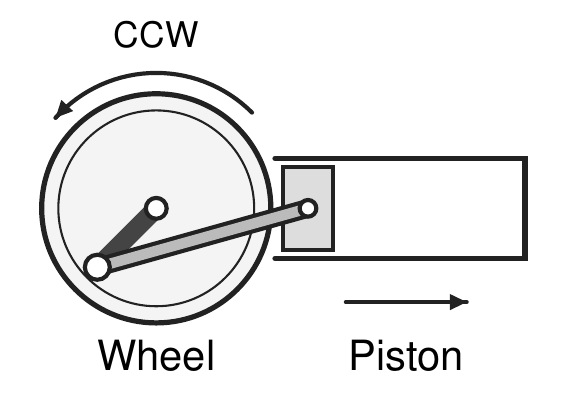}

    \smallskip (c)
  \end{minipage}%
  \hspace{0.015in}%
  \begin{minipage}[b]{1.5000in}
    \centering
    \hypertarget{fig:Diagram-of-a-piston-driving-a-wheel}{}%
    \includegraphics[width=\linewidth,height=0.62\textheight,keepaspectratio]{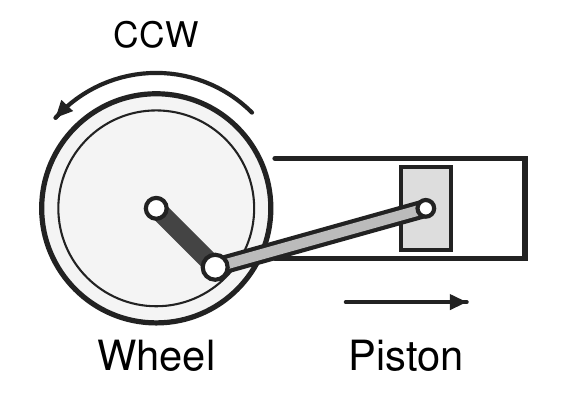}

    \smallskip (d)
  \end{minipage}%
  \caption{Four successive states of a piston driving a wheel counterclockwise
  (CCW). Arrows indicate motion. From a to b
  and from c to d, piston force
  makes the wheel spin faster. From b to c, and from d to a,
  inertia keeps the wheel spinning.}
  \label{fig:four-successive-states-of-a-piston-driving-a-wheel}
\end{figure}

We could imagine replacing the piston with an electrostatic comb drive
(or, indirectly, by a binary Bowden cable driven by a comb drive), which
would allow us to scale this method down to a very small size.
Unfortunately, the macroscopic piston relies on the momentum of the
wheel, which is essentially absent at the molecular scale. In the
absence of momentum, a molecular-scale wheel would randomly rotate
forward and backward under the influence of a linear driving force, such
as that provided by a single comb actuator.

We could, however, drive the wheel with two comb drives at right angles
to each other (Figure~\ref{fig:two-perpendicular-pistons-driving-a-wheel}):

\begin{figure}[htbp]
  \centering
  \hypertarget{fig:162-a-diagram-of-two-pistons-at-right-angles-driving-a-wheel}{}%
  \includegraphics[width=3in,height=0.72\textheight,keepaspectratio]{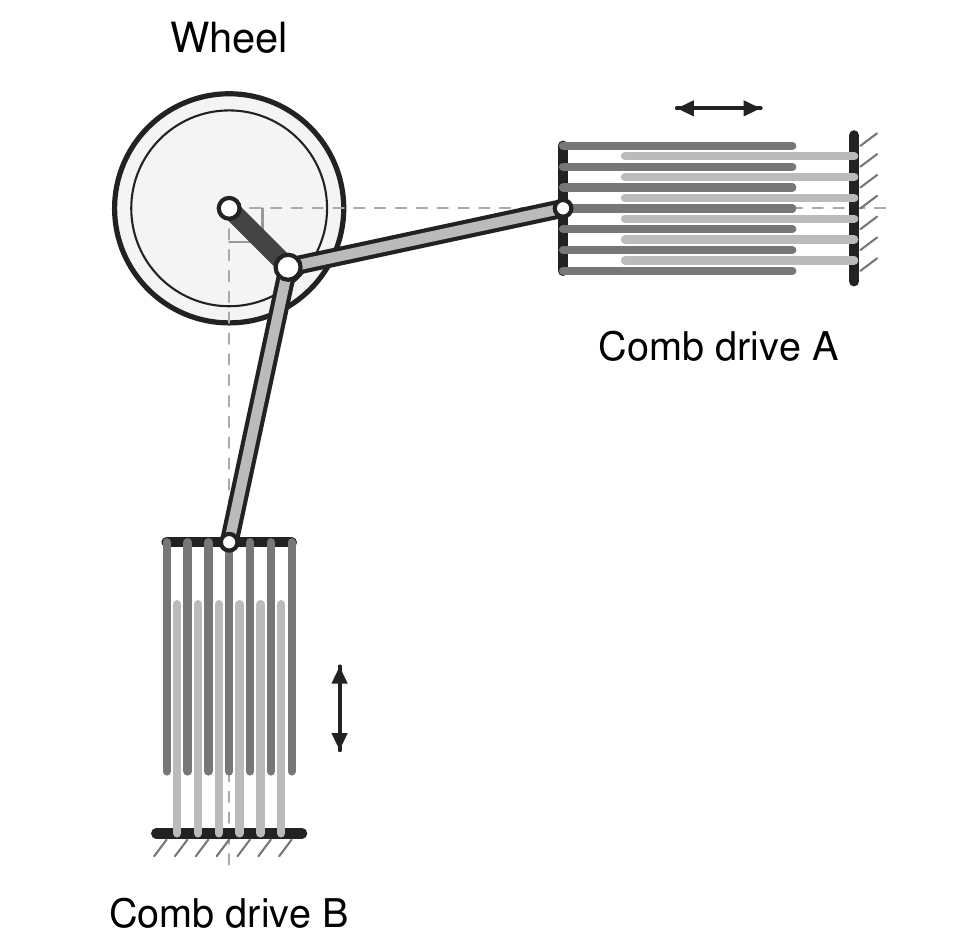}
  \caption{Two perpendicular comb drives acting on a shared crank pin. The
  crank position matches Figure~\ref{fig:four-successive-states-of-a-piston-driving-a-wheel}(d).
  The rotating wheel never coasts from inertia, but is always driven by
  one or the other comb.}
  \label{fig:two-perpendicular-pistons-driving-a-wheel}
\end{figure}

By using this method, the rotating wheel is never allowed to rotate
freely. It is always held in position and is never at "top dead center"
for both comb drives simultaneously, as would happen with a single comb
drive. This method also allows us to rotate the wheel either forward or
backward, by controlling the phase of the comb drives.

For the two binary inputs A and B, one four-phase cycle follows
\(00\rightarrow10\rightarrow11\rightarrow01\rightarrow00\).
Reversing this order reverses the wheel's motion. The perpendicular
connections shown in Figure~\ref{fig:two-perpendicular-pistons-driving-a-wheel}
let one drive maintain control as the other passes through dead center.

The main problem with these designs is that they rotate the output shaft
once per four-phase clock cycle, which is too rapid in many of our
applications. This can be addressed by gearing down the rotational
motion.

\subsubsection{The baseline: worm gears}\label{the-baseline-worm-gears}

\begin{figure}[htbp]
  \centering
  \hypertarget{fig:164-public-domain-clip-art-image}{}%
  \includegraphics[width=2.75in,height=0.72\textheight,keepaspectratio]{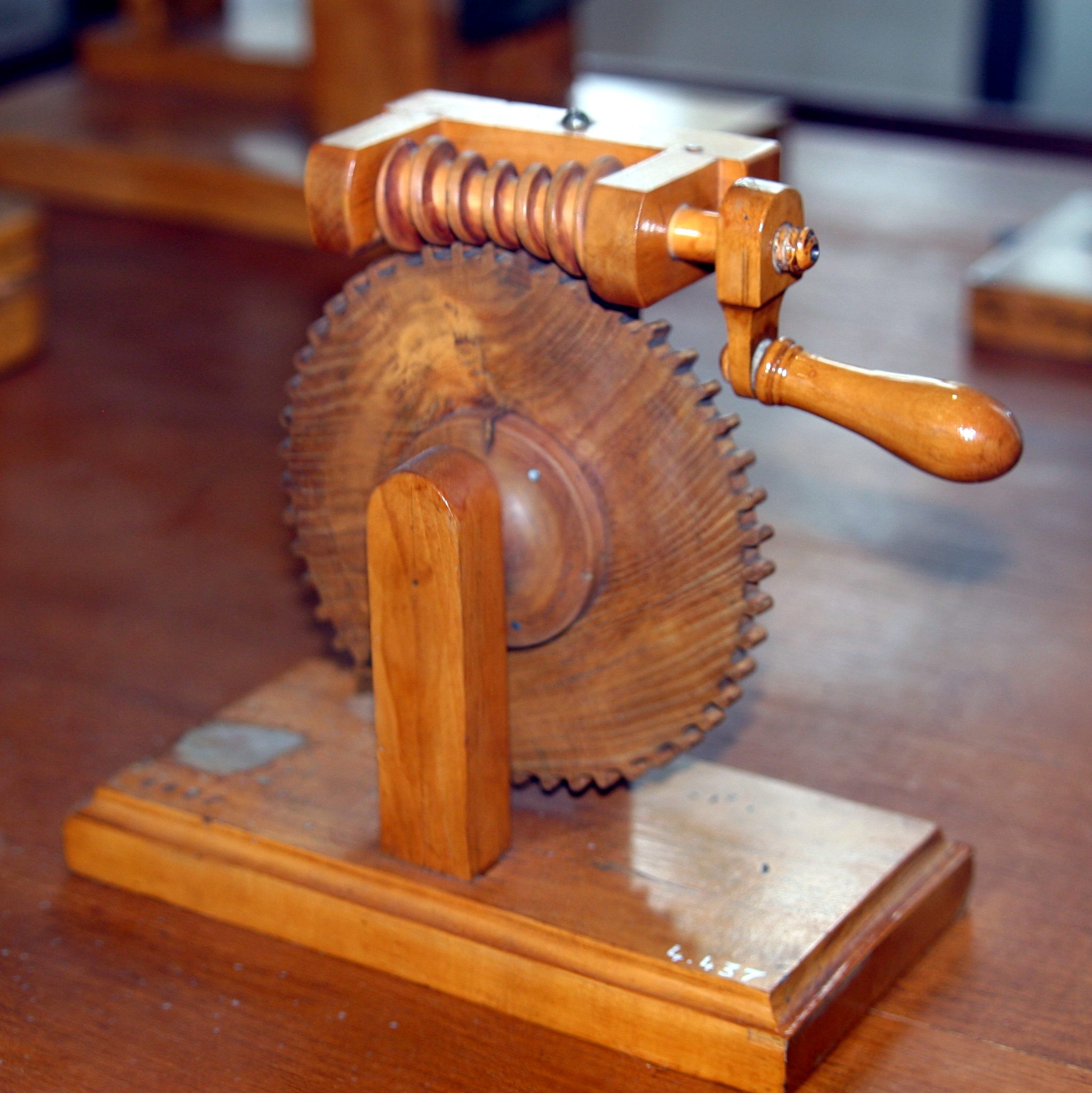}
  \caption{Wooden \hyperref[glossary:glo-015]{worm gear} transmission.
    Photograph: \href{https://commons.wikimedia.org/wiki/File:CNAM-IMG_0602.jpg}{Rama,
    \emph{Engrenage à vis creuse CNAM-IMG 0602}}, licensed under
    \href{https://creativecommons.org/licenses/by-sa/2.0/fr/}{CC BY-SA 2.0 France};
    reproduced without modification.}
  \label{fig:worm-gear-transmission}
\end{figure}

A worm gear (Figure~\ref{fig:worm-gear-transmission})
is a right-angle mechanical transmission consisting of a
screw-like shaft (the ``worm'') meshing with a toothed wheel. Rotation
of the worm advances the wheel by one tooth per turn, enabling very
large speed reduction and corresponding torque amplification in a
compact form. The sliding contact between worm and wheel often produces
a self-locking effect, allowing motion in one direction while resisting
back-driving.

If we had a gear with 24 teeth, then rotating that gear by one tooth
would step it 360\textdegree{} / 24 = 15\textdegree{}, which would in turn advance a helical
screw drive with a thread pitch of 450 pm by 450/24 = 18.75 pm.

\subsubsection{Summary}\label{summary-4}

If we are to use a screw drive to achieve our 20 pm positional accuracy
requirement, and the finest pitch of our screw is \(\sim\)450 pm,
this translates into a requirement for \(\leq\)16\textdegree{} rotational steps of the
screw. As we are using four-phase clocking, we must translate a
four-phase clock signal carried on two binary Bowden cables into
rotational steps of \(\leq\)16\textdegree{}.

Our baseline proposal is a worm gear. If the worm were directly driven
by two binary Bowden cables at one turn per clock cycle, a 24 tooth gear
would deliver 15\textdegree{} rotational increments per cycle, which meets our
requirements.

Implicit in this analysis and our use of Stewart platforms is that the
use of screw drives to extend and contract the struts of a Stewart
platform by increments of 20 pm will roughly translate into movement of
the platform by something like 20 pm. When the Stewart platform is close to a singular configuration, this assumption might be significantly in error. The layout of the Stewart
platforms and the expected operating envelopes are intended to avoid
singular configurations, making our crude analysis tolerable as a first
pass. A more accurate analysis of the kinematics of Stewart platforms
would be helpful.

\subsection{Helical structures}\label{helical-structures}

\subsubsection{Artificial helical structures and screw
drives}\label{artificial-helical-structures-and-screw-drives}

The design approach for making the large helical structures required for
the struts of the \hyperref[stewart-platform]{Stewart platform (Section~\ref*{stewart-platform})} (the
threaded sleeve and the threaded rod) from AP Blocks will be to find a
simple repeat unit from which they can be built. Consider, for example,
the simple hydrocarbon bearing (Figure~\ref{fig:hydrocarbon-bearing-as-a-starting-point-for-helical-structures}):

\begin{figure}[htbp]
  \centering
  \hypertarget{fig:165-hydrocarbon-bearing}{}%
  \includegraphics[width=2.0583in,height=0.72\textheight,keepaspectratio]{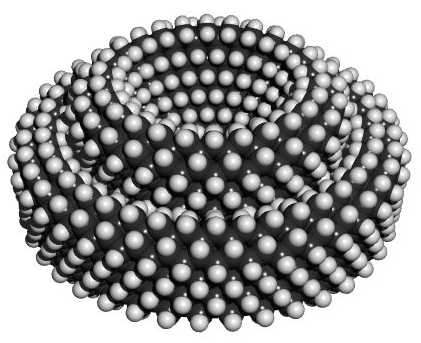}
  \caption{Hydrocarbon bearing as a starting point for helical structures.}
  \label{fig:hydrocarbon-bearing-as-a-starting-point-for-helical-structures}
\end{figure}

Now extend both the central shaft and the sleeve. Slice lengthwise and
slide one half of the slice one unit cell along the other half of the
slice. This creates two helices that slide smoothly against each other,
one being the threaded rod and the other being the threaded sleeve. Both
the threaded rod and the threaded sleeve are two-dimensional surfaces.
Cut two patches out of these two surfaces, each patch having fewer than
1,000 atoms. Adjust the patches so that, when repeated in two
dimensions, they will form two surfaces that approximate the original
two surfaces from which they were taken so that the resulting two
surfaces can slide over each other with a low barrier to helical
rotation. Experience in the design of atomically precise structures is
helpful in this endeavor.

The result will be two helical struts that can be screwed together, each
helical strut being formed from a single repeating small (\textless1,000
atom) atomically precise AP Block. This forms a screw drive.

For a more detailed description of how this might work with a blockified
design, see
\hyperref[helical-structures-from-overlapping-blocks]{Helical structures
from overlapping blocks (Section~\ref*{helical-structures-from-overlapping-blocks})}.

\FloatBarrier
\subsubsection{How to design screw drives}\label{how-to-design-screw-drives}

\begin{figure}[htbp]
  \centering
  \hypertarget{fig:166-picture-1}{}%
  \includegraphics[width=3.3935in,height=0.72\textheight,keepaspectratio]{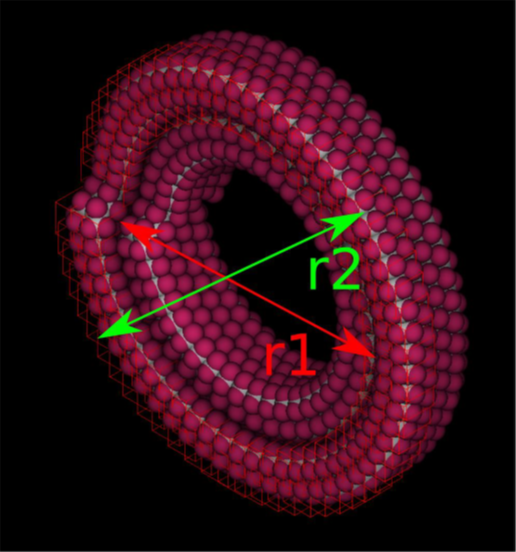}
  \caption{MacArthur molecular screw drive.
    From James MacArthur\textquotesingle s unpublished report \cite{MacArthurMolecularScrewDrive}.}
  \label{fig:macarthur-molecular-screw-drive}
\end{figure}

The screw drive in this section was designed by James MacArthur. This
section was adapted from his unpublished report \cite{MacArthurMolecularScrewDrive}.
The screw drive has a threaded
rod and a threaded sleeve. In Figure~\ref{fig:macarthur-molecular-screw-drive}, \(r_{1}\) is the diameter of the
threaded rod and \(r_{2}\) is the diameter of the threaded sleeve. In this
design, the threads of the threaded rod and of the threaded sleeve are
hydrogen atoms on the surface of lonsdaleite. If \(r_2-r_1\) is too big,
the threads won't engage and the screw drive will exert
little if any axial force. On the other hand, if \(r_2-r_1\) is too small, the torque required to rotate the screw drive will be too high.

While the design in this section cannot be manufactured by the SRU
Fabricator because it exceeds the allowed atom counts and needs to be
converted to AP Blocks, it illustrates an approach for designing an
atomically precise helical screw drive which is expected to require a
relatively small torque to rotate.

\begin{figure}[htbp]
  \centering
  \hypertarget{fig:167-picture-1}{}%
  \includegraphics[width=4.6052in,height=0.72\textheight,keepaspectratio]{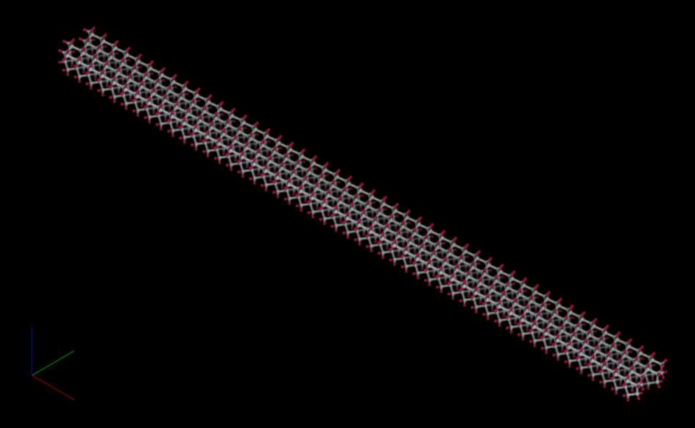}
  \caption{Lonsdaleite strip used to construct a helical screw drive.
    From James MacArthur\textquotesingle s unpublished report \cite{MacArthurMolecularScrewDrive}.}
  \label{fig:lonsdaleite-strip-used-to-construct-a-helical-screw-drive}
\end{figure}

To make the screw drive, start with a strip of lonsdaleite (Figure~\ref{fig:lonsdaleite-strip-used-to-construct-a-helical-screw-drive}).

\begin{figure}[htbp]
  \centering
  \hypertarget{fig:168-picture-1}{}%
  \includegraphics[width=2.6784in,height=0.72\textheight,keepaspectratio]{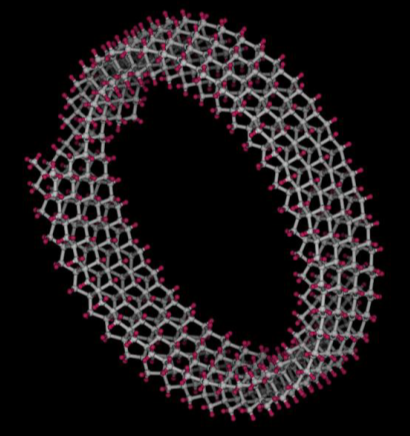}
  \caption{Lonsdaleite strip wrapped into an offset ring.
    From James MacArthur\textquotesingle s unpublished report \cite{MacArthurMolecularScrewDrive}.}
  \label{fig:lonsdaleite-strip-wrapped-into-an-offset-ring}
\end{figure}

Wrap it into a ring and offset the ends (Figure~\ref{fig:lonsdaleite-strip-wrapped-into-an-offset-ring}).

\begin{figure}[htbp]
  \centering
  \hypertarget{fig:169-picture-1}{}%
  \includegraphics[width=4.1458in,height=0.72\textheight,keepaspectratio]{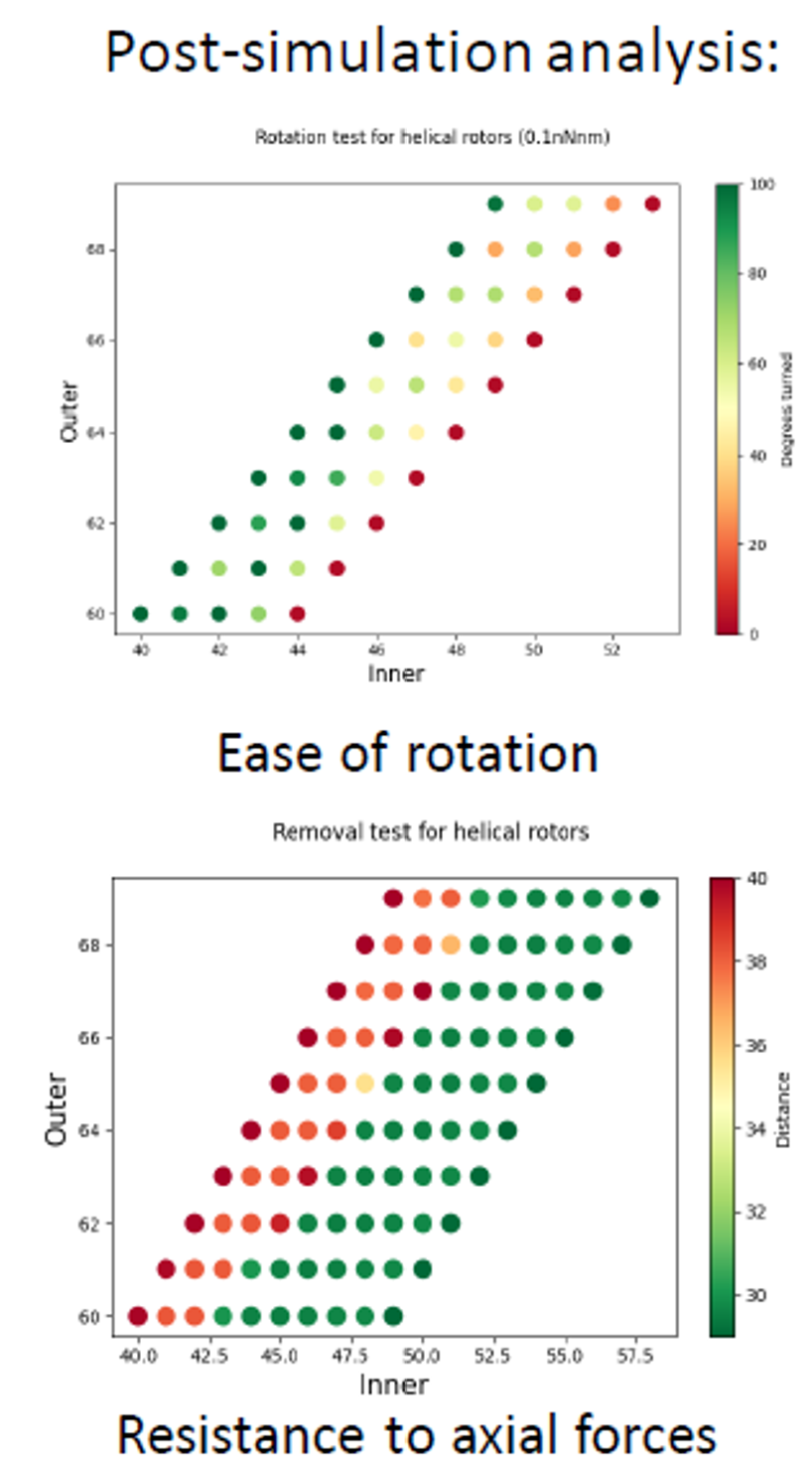}
  \caption{Calculated screw-drive tradeoff between ease of rotation and resistance to
    axial force.
    From James MacArthur\textquotesingle s unpublished report \cite{MacArthurMolecularScrewDrive}.}
  \label{fig:screw-drive-torque-force-tradeoff}
\end{figure}

MacArthur provides an illustrative analysis of 
the tradeoff between torque and axial force as a
function of \(r_{1}\) and \(r_{2}\)
(see Figure~\ref{fig:screw-drive-torque-force-tradeoff}).

\FloatBarrier
\subsubsection{An example screw drive}\label{an-example-screw-drive}

The screw drive in this section was designed by James Ryley. This
section was adapted from his unpublished report \cite{RyleyMolecularScrewDrive}.

As with the preceding design, this design exceeds the allowed atom counts and would need conversion to AP Blocks. It illustrates an atomically precise helical screw drive expected to require relatively little torque to rotate.

\paragraph{Inner rod design}\label{inner-rod-design}

A rectangular sheet of lonsdaleite was wrapped into a hoop, and the
edges fused. But, before edge fusing, one edge was shifted down a single
unit cell. A lonsdaleite unit cell is \(\sim\)4.4 \AA{} along the axis
of the hoop. This resulted in, if we apply CNT nomenclature to a diamond
hoop, something analogous to a 39-1 but instead of being made of
graphene, the hoop was made of a sheet of lonsdaleite 2 unit cells
thick.

\begin{figure}[htbp]
  \centering
  \hypertarget{fig:170-picture-32}{}%
  \includegraphics[width=2.3306in,height=0.72\textheight,keepaspectratio]{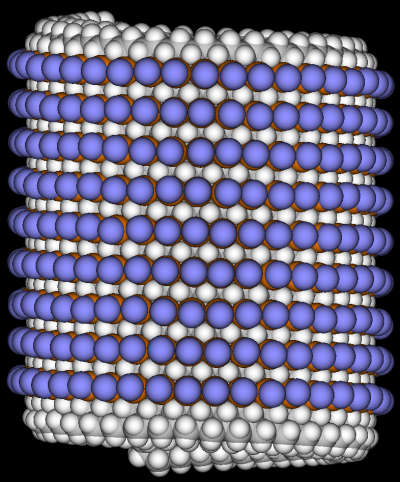}
  \caption{Side view of a lonsdaleite threaded rod with CN threads.
    From James Ryley\textquotesingle s unpublished report \cite{RyleyMolecularScrewDrive}.}
  \label{fig:side-view-of-a-lonsdaleite-threaded-rod-with-cn-threads}
\end{figure}

\begin{figure}[htbp]
  \centering
  \hypertarget{fig:171-picture-34}{}%
  \includegraphics[width=2.6882in,height=0.72\textheight,keepaspectratio]{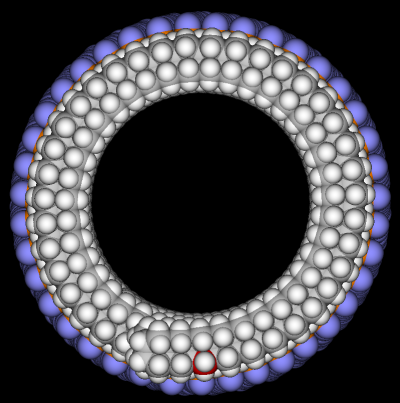}
  \caption{Top view of a lonsdaleite threaded rod with CN threads.
    From James Ryley\textquotesingle s unpublished report \cite{RyleyMolecularScrewDrive}.}
  \label{fig:top-view-of-a-lonsdaleite-threaded-rod-with-cn-threads}
\end{figure}

Because the hoop is a 39-1, with what in cubic diamond would be the \((111)\) face (in
lonsdaleite sometimes called the \((0001)\) face) pointing outward and inward,
a very gradual spiral (a double spiral or helix actually, because each unit cell is 2 hydrogens wide) is formed from what would normally
be straight rows of hydrogens on the surface. Every other hydrogen was
removed from the surface and replaced with -CN. This allows the -CN to
form threads that are raised above a hydrogenated trough, allowing
greater axial force
(Figures~\ref{fig:side-view-of-a-lonsdaleite-threaded-rod-with-cn-threads}
and~\ref{fig:top-view-of-a-lonsdaleite-threaded-rod-with-cn-threads}).

The inner rod's minimum radius is limited by how tightly diamond can be
bent without causing too much strain (Figure~\ref{fig:top-view-of-a-lonsdaleite-threaded-rod-with-cn-threads}). The chemical stability of this
structure has not yet been verified.

\paragraph{Outer threaded sleeve}\label{outer-threaded-sleeve}

\begin{figure}[htbp]
  \centering
  \hypertarget{fig:172-picture-48}{}%
  \includegraphics[width=4.749in,height=0.72\textheight,keepaspectratio]{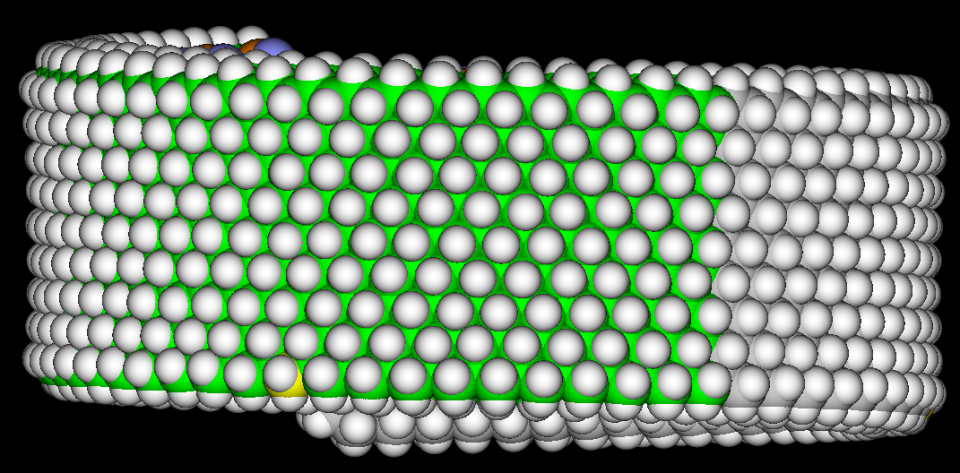}
  \caption{Side view of an internally threaded outer sleeve.
    From James Ryley\textquotesingle s unpublished report \cite{RyleyMolecularScrewDrive}.}
  \label{fig:side-view-of-an-internally-threaded-outer-sleeve}
\end{figure}

\begin{figure}[htbp]
  \centering
  \hypertarget{fig:173-picture-50}{}%
  \includegraphics[width=4.1667in,height=0.72\textheight,keepaspectratio]{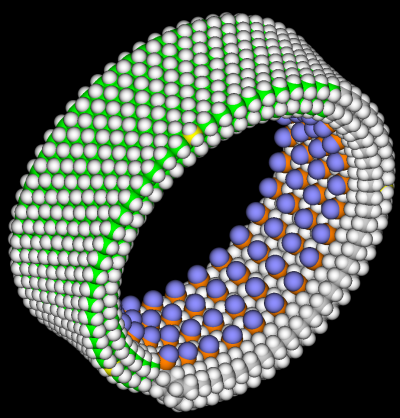}
  \caption{Oblique view of an internally threaded outer sleeve.
    From James Ryley\textquotesingle s unpublished report \cite{RyleyMolecularScrewDrive}.}
  \label{fig:oblique-view-of-an-internally-threaded-outer-sleeve}
\end{figure}

The outer threaded sleeve into which the threaded rod fits has to be
designed a bit differently. The -CN projections, when pointed inward,
are too crowded. So, every other one along the spiral path was removed.
The size of the threaded sleeve was determined empirically. It ended up
being a 63-1
(Figures~\ref{fig:side-view-of-an-internally-threaded-outer-sleeve}
and~\ref{fig:oblique-view-of-an-internally-threaded-outer-sleeve}).

\paragraph{Assembled screw drive}\label{assembled-screw-drive}

\begin{figure}[htbp]
  \centering
  \hypertarget{fig:174-picture-52}{}%
  \includegraphics[width=3.708in,height=0.72\textheight,keepaspectratio]{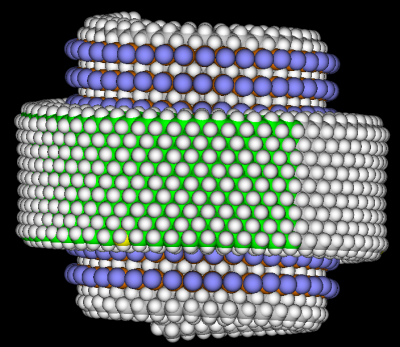}
  \caption{Side view of the assembled Ryley screw drive.
    From James Ryley\textquotesingle s unpublished report \cite{RyleyMolecularScrewDrive}.}
  \label{fig:side-view-of-the-assembled-ryley-screw-drive}
\end{figure}

\begin{figure}[htbp]
  \centering
  \hypertarget{fig:175-picture-54}{}%
  \includegraphics[width=3.3123in,height=0.72\textheight,keepaspectratio]{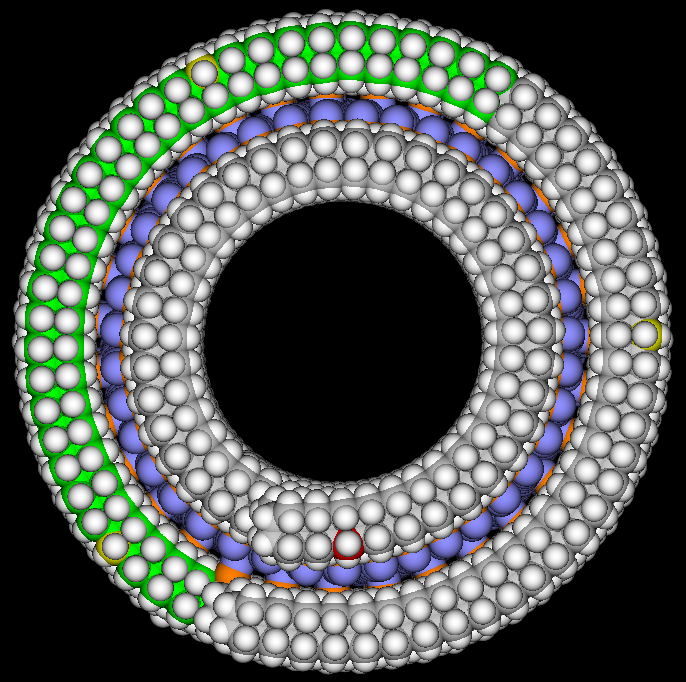}
  \caption{Top view of the assembled Ryley screw drive.
    From James Ryley\textquotesingle s unpublished report \cite{RyleyMolecularScrewDrive}.}
  \label{fig:top-view-of-the-assembled-ryley-screw-drive}
\end{figure}

The assembled mechanism is shown in side and top views
(Figures~\ref{fig:side-view-of-the-assembled-ryley-screw-drive}
and~\ref{fig:top-view-of-the-assembled-ryley-screw-drive}).

The diameter at the midpoint of the thread interface is about 42 \AA{},
making the circumference about 132 \AA{} (Figure~\ref{fig:top-view-of-the-assembled-ryley-screw-drive}). When looked at as an inclined
plane, given a pitch of about 4.54 \AA{}, the rise/run is about 1/29.

\paragraph{Incommensurate surfaces}\label{incommensurate-surfaces}

Before the axial offset that forms the helix is introduced, the inner 
and outer hoops have 39 and 63 periods around their circumferences, 
respectively. These counts share a factor of three, so their least common
multiple (LCM) is 819, rather than their product of 2457. In the modified
outer sleeve, every other inward-facing projection was removed along the
continuous helix. The resulting thread pattern can be described as a 31-1;
the alternation follows the helix rather than restarting on each turn.
The counts 39 and 31 share no common factor, so their LCM is their product,
1209. However, these repeat counts alone do not establish how easily the
rod and sleeve slide relative to each other. The lengths of the threads
and the extent of their overlap must also be considered.

Too short and you do not get the nice averaged out PES (Potential Energy
Surface) of the surfaces over the LCM. Too long and you start repeating
(and since they would exactly add up, partial repeats might make the
surfaces more commensurate). Since the threaded sleeve is only about 4
threads wide, this raises the question of how 4 overlaps of a 39-1 and a
31-1 behave.

\FloatBarrier

\clearpage
\section{Die issues}\label{die-issues}

\subsection{SRU-Die Interactions}\label{sru-die-interactions}

\textbf{Introduction}

The SRU (Simple Replicating Unit) is supported on a die. The baseline
die is a conventional lithographically produced semiconductor die.
\hyperref[glossary:ebl]{E-beam lithography} on smaller wafers at a custom fabrication facility might
be an attractive option. The SRU is an atomically precise box that draws
power and control signals from the die. System designs might involve
anywhere from one die in early research to the 72,000 dies in the
baseline system. Each die would be immersed in the baseline feedstock
solution at a temperature of 210 K.

\textbf{Size of an SRU}

The baseline SRU is 500 nm long and 100 nm wide. The height is 60 nm.
The gap separating two SRUs is 100 nm. An SRU site is 600 nm \(\times\) 200 nm.
The baseline SRU uses six spikes driven into six contact pillars. See
\hyperref[contact-pillars]{Contact pillars (Section~\ref*{contact-pillars})} for more information about
the spikes and contact pillars. Later generation SRUs might have as many
more electrical connections as might be accommodated given the
limitations for a device the size of an SRU and might use different
contact technologies. The baseline design uses contact pillars for
ground, V+, and four 100 MHz data lines. The baseline V+ voltage is 0.19
V. Operating frequencies well into the gigahertz range might be used in
later generations. We target a maximum actuation power draw in the range
of one nanowatt (\(10^{-9}\) watts) per SRU. SRUs are
arranged in a monolayer on the surface of the die and would not extend
into 3D in early generations.

\subsubsection{External electrical connections to the
die}\label{external-electrical-connections-to-the-die}

We assume that ground is carried across the die by a ground plane, and
that V+ is carried across the die by its own plane.

We assume the four control signals, S1, S2, D1 and D2, are carried by
four fractal H trees (see
\hyperref[h-trees-for-delivering-power-to-the-differential-comb-drives]{H-trees for
delivering power to the differential comb drives (Section~\ref*{h-trees-for-delivering-power-to-the-differential-comb-drives})}).

The six contact pillars at each SRU site above the surface of the die
connect to the fine 40 nm wide wires, the ground plane, and the V+ plane
by vias.

We provide connections through the die using \hyperref[glossary:tsv]{through-silicon vias}
(TSVs). These form a 16 \(\times\) 16 grid with 0.614 mm spacing. This would
produce 16 \(\times\) 16 = 256 TSVs. This reduces resistance to facilitate rapid
charging and discharging of the wires connected to the SRU differential
comb drives.

\subsubsection{Feet}\label{feet-1}

A single SRU has 3 "feet". Each foot is narrower than the gap between
two contact pillars on the surface of the die. Each foot could therefore fit between two contact pillars. Each foot would be atomically
precise. Atomically precise machinery in each foot extends a spike from
each side of the foot into the two contact pillars between which the
foot was placed. This allows the spikes to make good electrical
connections with the two contact pillars. As the baseline SRU requires
six connections, a baseline SRU has three feet, each foot making two
connections.

The gaps between paired contact pillars, the pillar heights, the relative
positions of the pillars, and the variation in these dimensions are critical if we are to ensure that the SRUs, which
are atomically precise, can make proper contact with the non-atomically
precise surface of the die at the SRU sites.~

\subsubsection{The first SRU}\label{the-first-sru}

After the first SRU is placed on the die, it then follows instructions
transmitted through the contact pillars, draws on feedstock, and
manufactures and extrudes a daughter SRU. The External Assembly Arm on
the parent SRU then positions the daughter SRU on the die adjacent to
the parent SRU. This requires that the parent be able to position the
daughter with respect to the SRU site chosen for the daughter. The
parent is positioned on its own contact pillars, so the parent knows its
own position. It positions the daughter properly on its adjacent contact
pillars. When the daughter drives the spikes home into the contact
pillars, each foot self-centers between them. This allows the daughter
to correct any slight drift that might have occurred in the parent's
position.

The feet of the daughter, and hence the daughter, must be positioned
with sufficient accuracy by the parent that the daughter's feet enter
between their contact pillars on the die surface.

\subsubsection{Subsequent SRUs}\label{subsequent-srus}

After the first few replication cycles, daughter SRUs might find that no site adjacent to their manufacturing parent is open. In this case, the daughter SRU would be
passed hand-over-hand, from parent to parent, until it reached the edge
of the occupied SRU sites. At this point, the parent SRU holding the
daughter SRU would place the daughter SRU into the unoccupied SRU site.

When a ``daughter'' is placed into a site on the die surface and
electrically connected, it becomes a ``parent''.

By repeatedly passing daughter SRUs hand-over-hand until they encounter
an unoccupied SRU site on the die surface and then placing the daughter
SRU into the unoccupied SRU site, the die surface becomes covered with
SRUs. Once completely covered, broadcast instructions would change.
Instead of manufacturing more SRUs, the instructions would cause the
SRUs to manufacture some useful atomically precise product.

\subsubsection{Questions}\label{questions}

The general picture is of a large number of small atomically precise
devices (boxes) sitting on a conventional silicon die. A device has a footprint of 100 nm by 500 nm and is 60 nm high. It might draw in the range
of \(10^{-9}\) W (one nW), at 0.19 V, giving a current draw
per device of as much as 5.3 nA. Each die is immersed in the baseline
feedstock solution at a temperature of 210 K. The device will be in electrical
contact with the six contact pillars on its site. The contact pillars
will provide ground, V+, and four 100 MHz control signals. The baseline
method of connecting to the contact pillars is through three "feet",
with each foot resting between two contact pillars and having two separate connections, one to each of the two contact pillars that
it's between.

This architecture raises several issues with respect to the manufacture
of the system.

1) E-beam lithography would seem better for prototyping and might be
acceptable in cost for production. What facilities for manufacturing
wafers are available, at what cost, and in what volume? What about
converting wafers into die? Early volumes in the tens of thousands of
die might be plausible.

2) The design of the dies. The baseline is to use a standard H tree
layout (see \hyperref[h-trees-for-delivering-power-to-the-differential-comb-drives]{H-trees
for delivering power to the differential comb drives (Section~\ref*{h-trees-for-delivering-power-to-the-differential-comb-drives})}) with buffer
drivers as might be needed. In essence, we're copying standard clock
distribution methods to distribute the broadcast control signals.
Backside delivery of ground, V+, S1, S2, D1 and D2 through TSVs seems
likely.

See \hyperref[contact-pillars]{Contact pillars (Section~\ref*{contact-pillars})} for further discussion
of this layout.

SRUs are mounted on pre-defined sites built using standard semiconductor
manufacturing methods. Each site has six ``contact pillars'' arranged in
three pairs. One contact pillar is ground and one is V+. The other four
contact pillars carry the four data signals. We assume ground is carried
by a ground plane and V+ is carried by its own plane. The first high
level question is: does the baseline proposal work? The second high
level question is: might there be a better way?~

3) Quantitatively, what sort of bandwidth might we support to each
device? We're targeting 100 MHz. Further research is needed to determine
how high a frequency can be achieved and what frequency would be a
desirable target in future generations.

4) What about ringing and noise? Crosstalk? We want very low error
rates. We would like to operate with a good probability of zero errors
for 24 hours (that is, we would like a single device to operate for a
24-hour period with no errors). As our overall allowable SRU failure
rate is \(\sim\)0.0864\% per day, the chance of a single error
caused by electronic transmission of data during that 24-hour period
must consume only part of that overall failure budget. This should be achievable.

5) How do we connect from an external computer to the die(s) at
\(\sim\)210 K reliably? TSVs from the backside?

6) At what temperature do the electrons in silicon freeze out and
semiconductor operations become either unreliable or flatly infeasible?
This should not be a problem at our baseline temperature of 210 K, but
during early research work or if we adopt lower temperatures for risk
mitigation this might become an issue.

7) Maintenance operations might involve thermal cycling, which is well
known to cause problems. Is there any experience with these issues that
we should be aware of? Can we mitigate this risk? Is thermal cycling
from room temperature to 210 K problematic? Lower temperatures?

8) Who might provide the kind of facility described here? Desiderata
include rapid prototyping, low volume, and reasonable cost.

9) Whether the first SRU is attached in liquid or vacuum remains open.
If attachment is in vacuum, positioning might involve macroscopic
nano-positioning and high-resolution imaging (possibly SEM). What
equipment might satisfy this requirement? The stability of the SRU under
SEM imaging has not been evaluated.

10) Subsequent devices can be positioned with respect to earlier devices
or positioned with respect to positional markers placed on the die
surface. What lithographic fiducial markers might be appropriate? What
fiducial markers have been used previously?

11) Can the baseline nanotube contact spikes make reliable electrical contact with the metal pillars? What modeling software is available for these nanotube-to-metal contacts? What can existing nanotube-to-silicon or nanotube-to-metal contact models contribute?

12) There has been some thought of providing feedstock through
microfluidics in the die. This might involve a thin film (tens of
nanometers) over a channel or reservoir in the silicon. The thin film
might possibly be made of silicon nitride (SiN), silicon dioxide (SiO\(_{2}\)),
or various metal thin films. An atomically precise needle would then
punch a hole in the thin film to access the contents of the reservoir.
Who might manufacture such thin films on silicon? What software is
available for modeling the behavior of such thin films? Who has
expertise in fluidics in silicon dies?~

\clearpage
\section{Bigger than an SRU}\label{bigger-than-an-sru}

Once we can populate multiple dies with SRUs, we will want to build
products that are bigger than an SRU. Perhaps the first product we'll
want to address will be medical nanorobots, both because they should be
able to save lives and because they should be very profitable. ``In 2021
alone, global spending on health reached a staggering \$9.8 trillion,
accounting for 10.3\% of global GDP. Yet, over the last decade, life
expectancy has stagnated in many countries, including the United States
(US), which alone spends over \$4 trillion annually on health.''
\cite{REF051}

The manufacture of medical nanorobots focuses on products that are
\(\sim\)2 \textmu{}m in linear dimensions.

Once we can manufacture such products, we'll want to reduce their
manufacturing costs. In essence, this means more SRUs that are more
energy efficient in a smaller volume, hence the discussion of moving
from 2D SRUs on a die to 3D SRUs in a space frame.

Finally, we'll want to build larger products. We might start this
exploration with products that are 10 mm in linear dimensions, perhaps
by extruding 10 mm product cubes from each 1 cm \(\times\) 1 cm die on a board.
To do this in a practical time frame would require a higher density of
SRUs on the die surface.

This section provides only a taste of the many ways that might be used
to build atomically precise products that are larger than an SRU. Once
we establish a beachhead in this new domain, we'll rapidly expand it.

First, we focus on how we might manufacture products that are 2 \textmu{}m in X,
Y and Z.

\subsection{How to build 2 \textmu{}m
products}\label{how-to-build-2-uxb5m-products}

\begin{figure}[htbp]
  \centering
  \hypertarget{fig:176-4-x-10-grid-of-srus-shown-as-2-4-microns-tall-and-2-0-microns-wide}{}%
  \includegraphics[width=2.1958in,height=0.72\textheight,keepaspectratio]{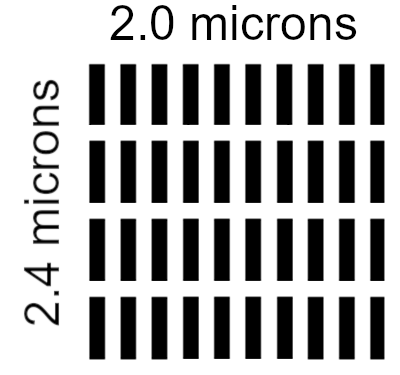}
  \caption{Four-by-ten SRU array for assembly of larger products.}
  \label{fig:four-by-ten-sru-array-for-assembly-of-larger-products}
\end{figure}

On the assumption that medical nanorobots are about 2 \textmu{}m in size, we can approximate
the problem of building them by asking how we might build
2 \textmu{}m \(\times\) 2 \textmu{}m \(\times\) 2 \textmu{}m products in a rectangular region on the die
surface that is 2.0 \textmu{}m by 2.4 \textmu{}m in area. A rectangular array of 40 SRUs is laid out in the rectangular region as shown (Figure~\ref{fig:four-by-ten-sru-array-for-assembly-of-larger-products}).

Each SRU is 500 nm \(\times\) 100 nm, on a surface site that is 600 nm \(\times\) 200 nm
in area. The total site size for 40 SRUs is 2.4 \textmu{}m \(\times\) 2.0 \textmu{}m.

Each SRU exports SRU-sized components which are then assembled in the
liquid environment by the external assembly arms on the 40 SRUs into
products, such as 2 \textmu{}m medical nanorobots.

We use a 2 \textmu{}m atomically precise cube as a volume proxy for a medical
nanorobot, assuming the same average atomic density as an SRU.
Table~\ref{tab:two-micron-product-estimate} summarizes the inputs and results.
The component count and manufacturing latency are:
\[
N_{\mathrm{components}}=\frac{V_{\mathrm{product}}}{V_{\mathrm{component}}},
\qquad
t_{\mathrm{product}}=\frac{N_{\mathrm{components}}t_{\mathrm{component}}}{40},
\]
where the volumes are those of the product cube and an SRU-sized component,
and \(t_{\mathrm{component}}\) is the time for one SRU to manufacture one component.
The product atom count follows from \(10^8\) atoms per component; dividing
the nanofactory's atom throughput by this count gives its product throughput.

\begin{table}[htbp]
\centering\small
\caption{Inputs and estimated results for manufacturing a 2 \textmu{}m product cube.}
\label{tab:two-micron-product-estimate}
\begin{tabular}{@{}p{0.51\linewidth}|p{0.43\linewidth}@{}}
\hline
\textbf{Input} & \textbf{Value} \\\hline
SRU-sized component dimensions & \(500\times100\times60\,\mathrm{nm}\) \\\hline
Component volume & \(3\times10^6\,\mathrm{nm}^3\) \\\hline
Product cube volume & \(8\times10^9\,\mathrm{nm}^3\) \\\hline
Atoms per component & \(10^8\) \\\hline
SRUs per manufacturing site & 40 \\\hline
Manufacturing time per component & \(10^5\,\mathrm{s}\) \\\hline
Nanofactory atom throughput & \(5\times10^{21}\) atoms/day \\\hline
\textbf{Result} & \textbf{Estimate} \\\hline
Components per product & \(\sim\)2,667 \\\hline
Atoms per product & \(2.7\times10^{11}\) \\\hline
Manufacturing latency & \(6.67\times10^6\,\mathrm{s}\), roughly 80 days \\\hline
Nanofactory product throughput & \(1.9\times10^{10}\) products/day \\\hline
\end{tabular}
\end{table}

The baseline nanofactory should produce \(\mathord{\sim}1.5 \times 10^{12}\) (1.5 trillion) medical nanorobots every 80 days,
each medical nanorobot being manufactured during the full 80 day period
on its own 2.4 \textmu{}m \(\times\) 2.0 \textmu{}m manufacturing site by the coordinated efforts
of 40 SRUs. Depending on the mission, these 1.5 trillion medical
nanorobots might constitute anywhere from one dose to 100 doses, where a
single dose might be injected into a person for a single specific
purpose. A mapping mission might use fewer medical nanorobots, possibly
allowing 100 doses. A more active mission might be an injection of
respirocytes. This might use the entire 1.5 trillion medical nanorobots
or even more for a single dose.

The baseline method of exporting finished 2-\textmu{}m products is to release
them into the surrounding fluid. Fluid flow would then carry them out of
the product manufacturing area and to some suitable product collection
and processing area. It would also be possible to take advantage of the
propensity of product objects to sink or float: products that sink could
be allowed to settle to the bottom of a collection area, while products
that float could be skimmed from the top.

\subsubsection{Assembly in vacuum}\label{assembly-in-vacuum}

If assembly requires vacuum rather than liquid feedstock, for example
to use reactive surfaces, the 40 SRUs could first build a product-sized
enclosure sealed around their upper surfaces. After pump-down, they
would manufacture components and assemble the product inside the enclosure;
see
\hyperref[vacuum-assembly-in-a-product-assembly-chamber-pac]{Vacuum
Assembly in a Product Assembly Chamber (PAC) (Section~\ref*{vacuum-assembly-in-a-product-assembly-chamber-pac})}.

\subsection{From 2D SRUs to 3D Space
Frames}\label{from-2d-srus-to-3d-space-frames}

\subsubsection{Introduction to space
frames}\label{introduction-to-space-frames}

This section is adapted from \cite{REF033}.

\begin{figure}[htbp]
  \centering
  \begin{minipage}[b]{1.3653in}
    \centering
    \hypertarget{fig:177-a-tetrahedron}{}%
    \includegraphics[width=\linewidth,height=0.62\textheight,keepaspectratio]{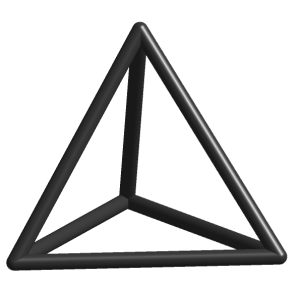}

    \smallskip (a)
  \end{minipage}%
  \hspace{0.015in}%
  \begin{minipage}[b]{1.5479in}
    \centering
    \hypertarget{fig:178-an-octahedron}{}%
    \includegraphics[width=\linewidth,height=0.62\textheight,keepaspectratio]{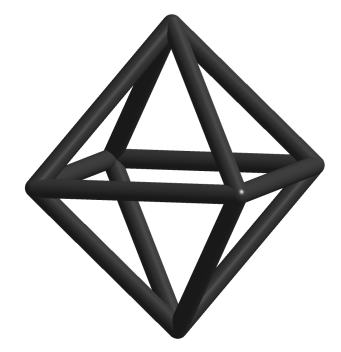}

    \smallskip (b)
  \end{minipage}%
  \caption{Tetrahedron and octahedron: (a) tetrahedron. (b) octahedron.}
  \label{fig:tetrahedron-and-octahedron}
\end{figure}

A space frame is an extremely lightweight, strong, rigid, three
dimensional structure that can have an arbitrary shape. It relies
heavily on the use of triangles, a structural element which offers great
stiffness at low weight. The simplest three dimensional structures that
can be made of triangles are the tetrahedron and octahedron (Figure~\ref{fig:tetrahedron-and-octahedron}).

\begin{figure}[htbp]
  \centering
  \hypertarget{fig:179-a-building-based-on-a-space-frame}{}%
  \includegraphics[width=2.6in,height=0.32\textheight,keepaspectratio]{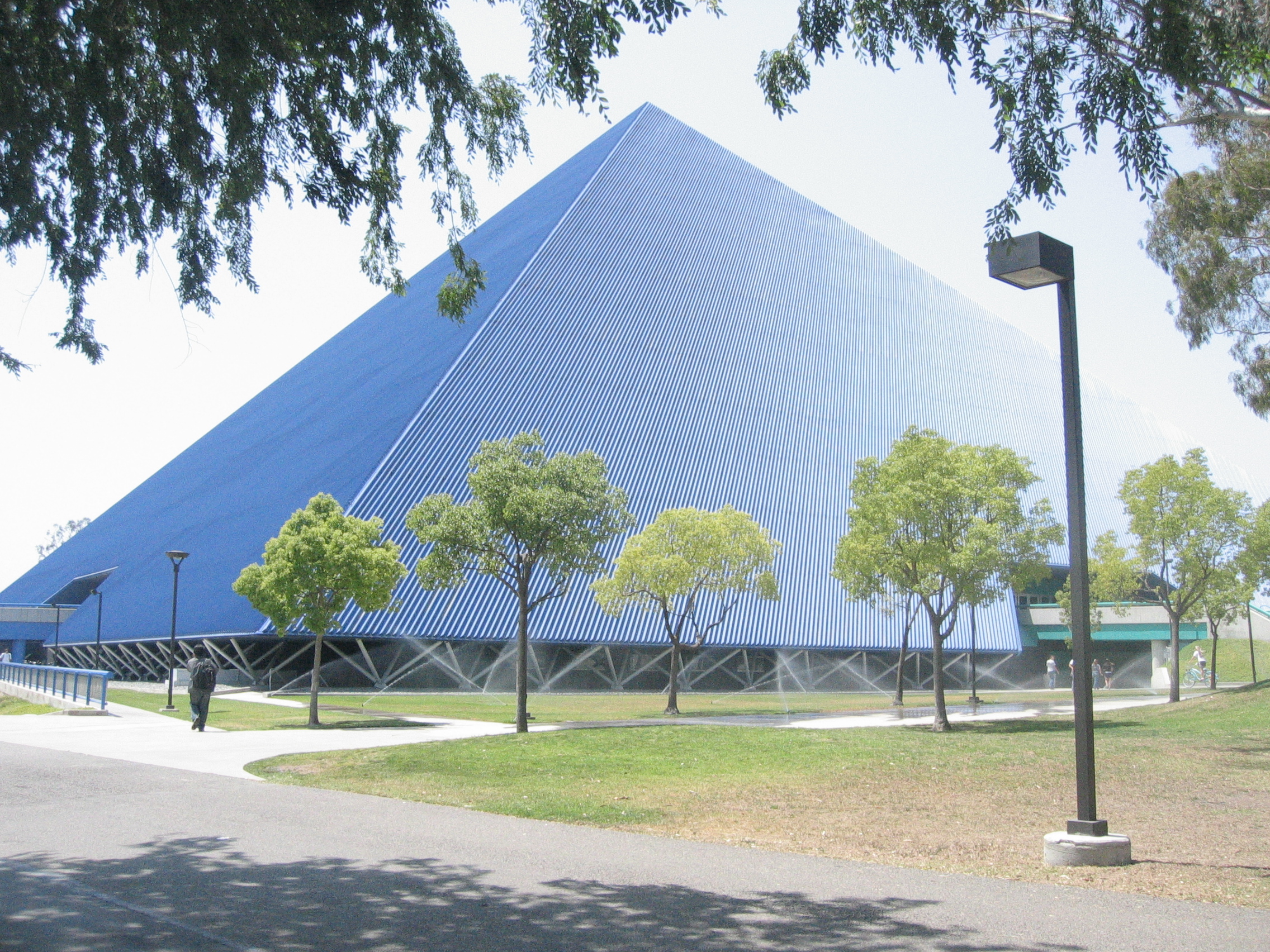}

  \smallskip (a)

  \medskip
  \hypertarget{fig:180-looking-up-inside-a-building-made-from-a-space-frame}{}%
  \includegraphics[width=6.25in,height=0.32\textheight,keepaspectratio]{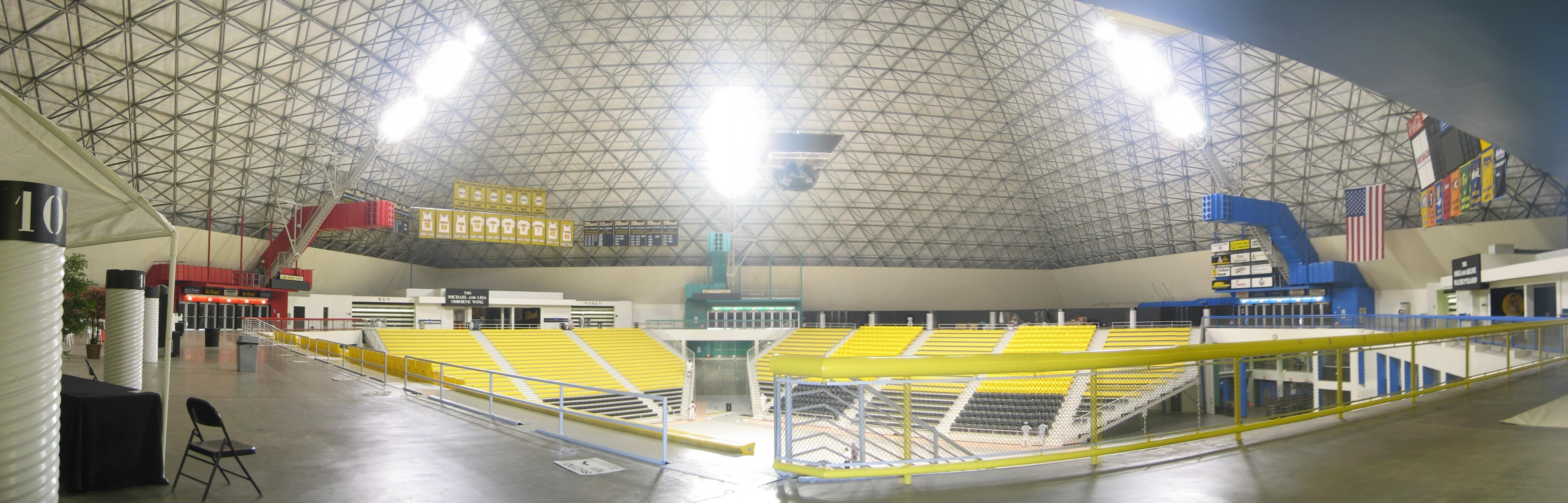}

  \smallskip (b)
  \caption{Exterior and interior views of the Pyramid space frame: (a) exterior of the
    Pyramid at California State University, Long Beach. (b) interior panorama
    showing the roof space frame. The Pyramid is the largest space frame in North
    America. Photos by Buchanan-Hermit:
    \href{https://commons.wikimedia.org/wiki/File:Csulb-pyr1.jpg}{\emph{Csulb-pyr1}}
    and \href{https://commons.wikimedia.org/wiki/File:Csulb12-pano.jpg}{\emph{Csulb12-pano}},
    reproduced unmodified under the attribution permissions on their source pages.}
  \label{fig:exterior-and-interior-views-of-the-pyramid-space-frame}
\end{figure}

If we combine these two geometrical forms in a uniform fashion we get a
space frame, common in architecture and construction (Figure~\ref{fig:exterior-and-interior-views-of-the-pyramid-space-frame}). Space
frames were independently invented by Alexander Graham Bell, Buckminster
Fuller, and others interested in high strength, light weight, and
simplicity \cite{REF034}.

\paragraph{Struts and Nodes}\label{struts-and-nodes}

Space frames are built from struts and nodes. Struts are in pure
compression or pure tension and connect nodes. In a uniform space frame,
all struts are the same length. Nodes are attached to as many as 12
struts. In a uniform space frame, a node is at the center of a rhombic
dodecahedron and the struts are orthogonal to its faces.

In non-uniform space frames, the length of struts can vary, as can the
angles between struts at a node. This results in multiple different
types of struts and nodes and can, in the worst case, result in every
strut and every node in the finished structure being unique. In a
uniform space frame, all struts and all nodes are identical -- which
greatly simplifies manufacturing, supply chain logistics, and assembly
operations.

A node can be thought of as a sphere in the center of a cube with twelve
short struts connecting to the centers of the 12 edges of the cube.

\begin{figure}[htbp]
  \centering
  \hypertarget{fig:181-picture-15}{}%
  \includegraphics[width=3.1321in,height=0.72\textheight,keepaspectratio]{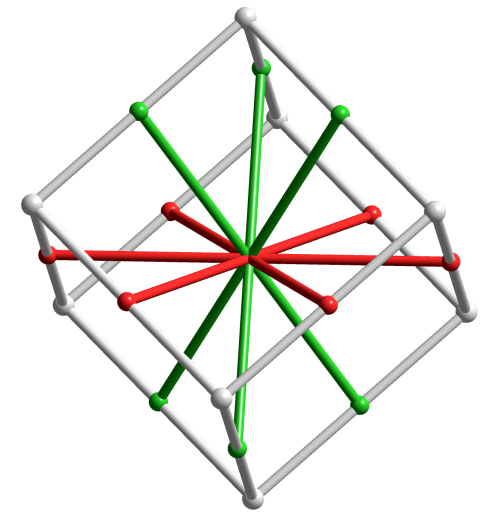}
  \caption{Tripodal view of a space-frame node.}
  \label{fig:tripodal-view-of-a-space-frame-node}
\end{figure}

In Figure~\ref{fig:tripodal-view-of-a-space-frame-node}, there are 12 connections, with the 6 colored red in a
plane, and the 6 colored green forming two tripods, one inverted. In
this view, a space frame can be thought of as a stacked set of planes,
each plane supported from below by tripods and supporting another plane
above on tripods. There are 4 sets of stacked planes, each set stacked
in parallel to one of the 4 faces of a tetrahedron, the 4 sets of stacked planes
interlocking to form the space frame. By inspection and symmetry, we can
see that any two red half-struts in the cube are at 60\textdegree{}, 120\textdegree{} or 180\textdegree{}
angles to each other.

\begin{figure}[htbp]
  \centering
  \hypertarget{fig:182-picture-14}{}%
  \includegraphics[width=2.9453in,height=0.72\textheight,keepaspectratio]{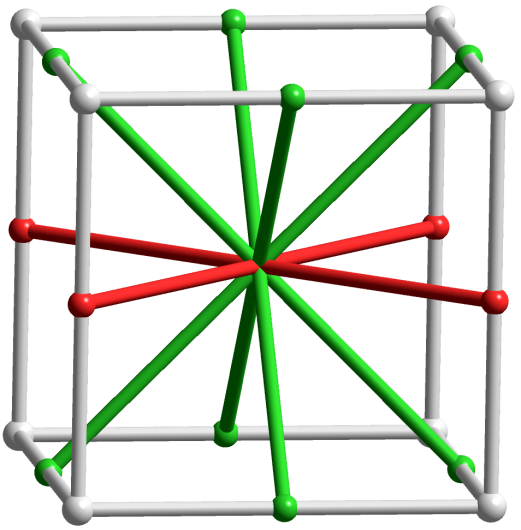}
  \caption{Tetrapodal view of a space-frame node.}
  \label{fig:tetrapodal-view-of-a-space-frame-node}
\end{figure}

Another perspective on a space frame is illustrated in Figure~\ref{fig:tetrapodal-view-of-a-space-frame-node}, in which
the 12 connections are divided into 4 colored red in a plane, and 8
colored green that form two four-legged tetrapods, one inverted. In this
case, the space frame can be thought of as a stacked set of planes, each
plane supported from below by tetrapods and supporting another plane
above on inverted tetrapods. There are 3 sets of stacked planes, each
set of planes stacked in parallel to one of the faces of the cube,
the 3 sets of stacked planes interlocking to form the space frame. By
inspection and symmetry, we can see that any two red half-struts in the
cube are at 90\textdegree{} or 180\textdegree{} angles to each other. We conclude that the angle
between any two struts or half-struts connected to a node must be 60\textdegree{},
90\textdegree{}, 120\textdegree{} or 180\textdegree{}.

Note that the cubes in this space frame occupy 3 dimensions much as the
red squares occupy a red-and-black checkerboard in 2 dimensions -- if
you move left, right, forward, backward, up or down from a cube in the
space frame, you find an empty cube-sized hole. There are also eight body-diagonal directions, which we might designate (1,1,1),
(1,1,-1), (1,-1,1), (1,-1,-1), (-1,1,1), (-1,1,-1), (-1,-1,1) and
(-1,-1,-1). We arbitrarily designate two members of this set of eight
directions as D1 and D2. If we are at any cube, we will find that by
moving in direction D1 and then moving in direction D2, we will again be
at some cube in this space frame, for any directions D1 and D2. If we
just move in direction D1, we will be in a cube-sized hole.

Note also that the frame of the cube illustrated in Figures~\ref{fig:tripodal-view-of-a-space-frame-node} and~\ref{fig:tetrapodal-view-of-a-space-frame-node},
outlined in gray, is not part of the physical space frame. It is
included in the illustration solely to help the mind understand the
nature and symmetries of the system. The 12 red and green half-struts
shown connecting the node at the center of the gray reference cube to its
edges constitute a single ``monomer''; when many copies of
it ``crystallize,'' they form a space frame. Each half-strut would
bond linearly to another half-strut on another monomer to form a whole
strut that would join the two nodes from the two monomers.

\begin{figure}[htbp]
  \centering
  \hypertarget{fig:183-picture-31}{}%
  \includegraphics[width=3.1887in,height=0.72\textheight,keepaspectratio]{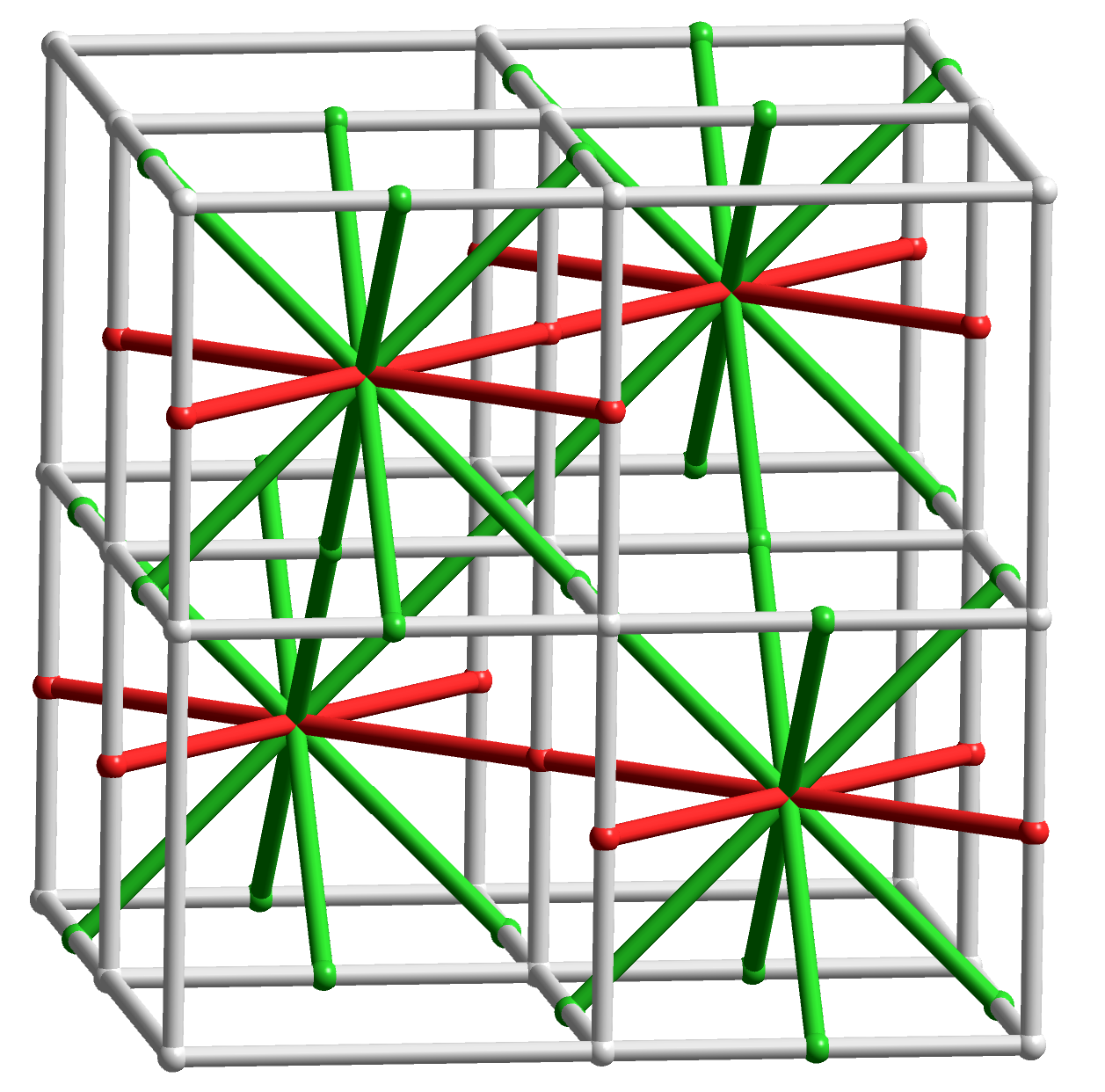}
  \caption{Space-frame unit cell containing four nodes and a tetrahedron.}
  \label{fig:space-frame-unit-cell-containing-four-nodes-and-a-tetrahedron}
\end{figure}

A unit cell of a space frame is illustrated in Figure~\ref{fig:space-frame-unit-cell-containing-four-nodes-and-a-tetrahedron}. It is
composed of 4 space frame nodes alternately occupying 4 of the 8 cubes
into which the unit cell can be divided.

\begin{figure}[htbp]
  \centering
  \hypertarget{fig:184-picture-17}{}%
  \includegraphics[width=6.0in,height=0.72\textheight,keepaspectratio]{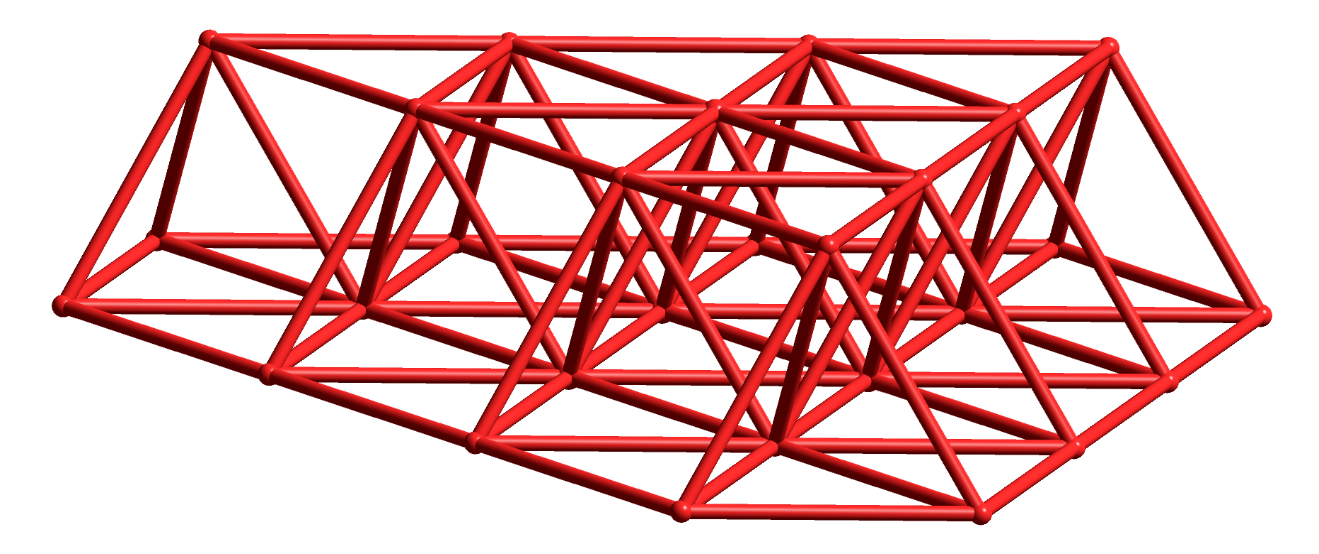}
  \caption{Tripodal view of a space frame with multiple nodes.}
  \label{fig:tripodal-view-of-a-space-frame-with-multiple-nodes}
\end{figure}

\begin{figure}[htbp]
  \centering
  \hypertarget{fig:185-picture-18}{}%
  \includegraphics[width=6.0in,height=0.72\textheight,keepaspectratio]{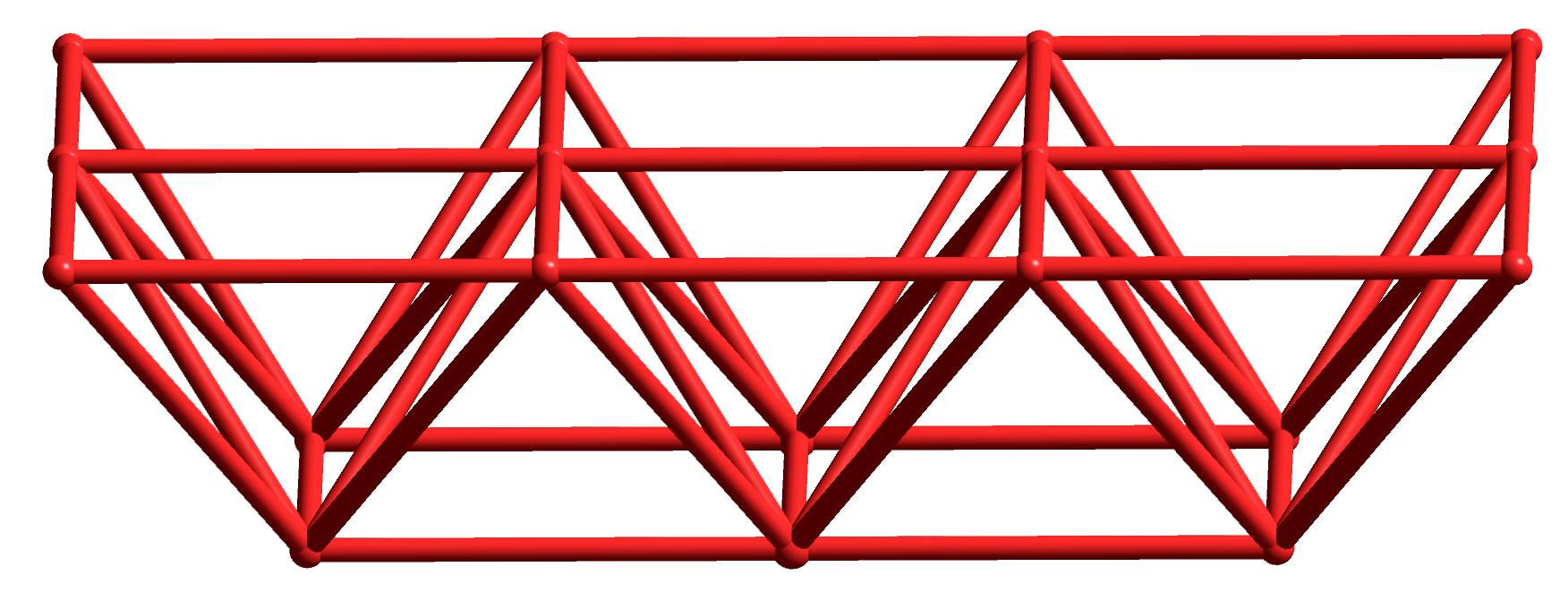}
  \caption{Tetrapodal view of a space frame with multiple nodes.}
  \label{fig:tetrapodal-view-of-a-space-frame-with-multiple-nodes}
\end{figure}

Consistent with the above discussion, Figure~\ref{fig:tripodal-view-of-a-space-frame-with-multiple-nodes} illustrates a segment
of space frame showing the tripods and inverted tripods between two
planes with triangular facets, while Figure~\ref{fig:tetrapodal-view-of-a-space-frame-with-multiple-nodes} illustrates a segment of
space frame showing the tetrapods and inverted tetrapods between two
planes with square facets. Note that the nodes are identical in both
illustrations. The difference is solely in the lattice plane we are
exposing on the surface. The square two-plane space frame motif is
typical in many open roof applications in architecture, for example, the
sheltering cover between buildings in a shopping center or in front of a
theater.

In a sufficiently large structure (that is, if we neglect the surface of
the structure and consider only the bulk) the ratio of struts to nodes
is 6 to 1, because every strut connects 2 nodes, and every node is
surrounded by 12 struts, each of which is shared with another node. To
put it another way, our finished structure could be made from a single
``monomer'': a node pre-attached to 12 half-struts. A space frame is
formed when these ``monomers'' form a three-dimensional ``polymer'' in
which the half-struts bond to each other.

As it requires only 3 coordinates to specify the location of a point
(neglecting singularities), the space frame, which ``specifies'' the
location of a node using 12 incident struts, has considerable redundancy in constraining each node. The shared inventory count is six struts per node because each strut joins two nodes. Put another way, the space frame architecture
can distribute a load applied to any given node among multiple struts
and nodes, and can degrade gracefully in the presence of weakness or
even failure of individual struts or nodes. On the other hand, by
eliminating superfluous struts and nodes, a space frame can be tailored
to provide a three dimensional scaffolding of the desired shape with
just the strength and stiffness that are required.

\subsubsection{Transitioning from surface SRUs to space frames}\label{from-2d-srus-to-3d-space-frames-1}

``SRUs on a surface'' has many advantages as a design motif for a
nanofactory that we want to build from existing technology. On the other
hand, if we want to increase the manufacturing rate by increasing the
density of SRUs per unit volume, then space frames become advantageous
as a design motif for future nanofactories. This raises the question of
how to transition from earlier surface-based nanofactories to later
space frame based nanofactories, which we address in this section.

\begin{figure}[htbp]
  \centering
  \hypertarget{fig:186-picture-965343353}{}%
  \includegraphics[width=4.9167in,height=0.72\textheight,keepaspectratio]{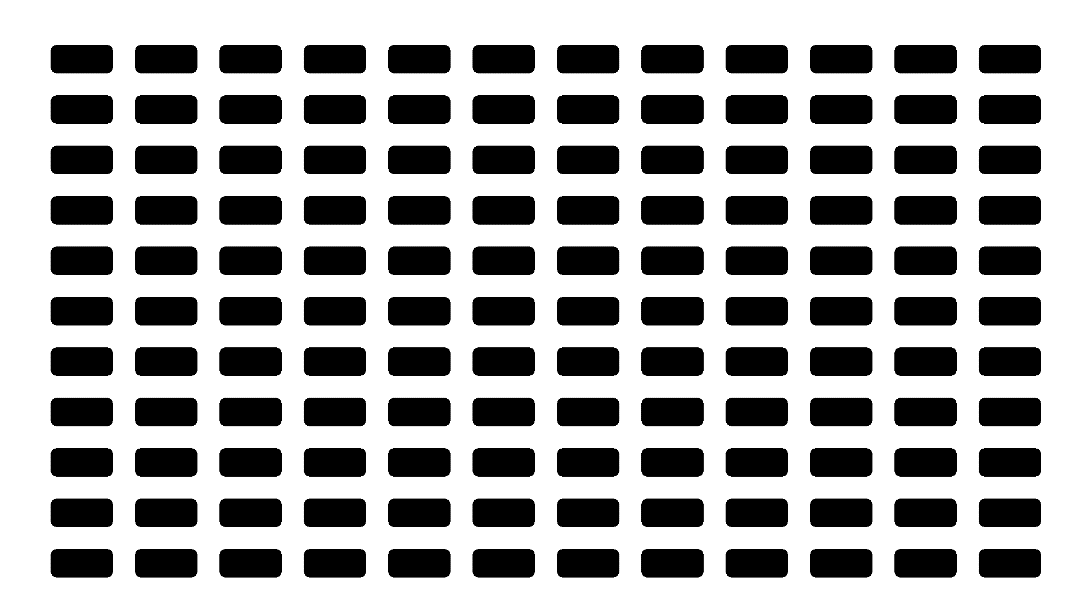}
  \caption{Rectangular SRU array used as the starting surface for space-frame assembly.}
  \label{fig:space-frame-starting-sru-array}
\end{figure}

\begin{figure}[htbp]
  \centering
  \begin{minipage}[b]{3.1250in}
    \centering
    \hypertarget{fig:187-picture-1745320384}{}%
    \includegraphics[width=\linewidth,height=0.62\textheight,keepaspectratio]{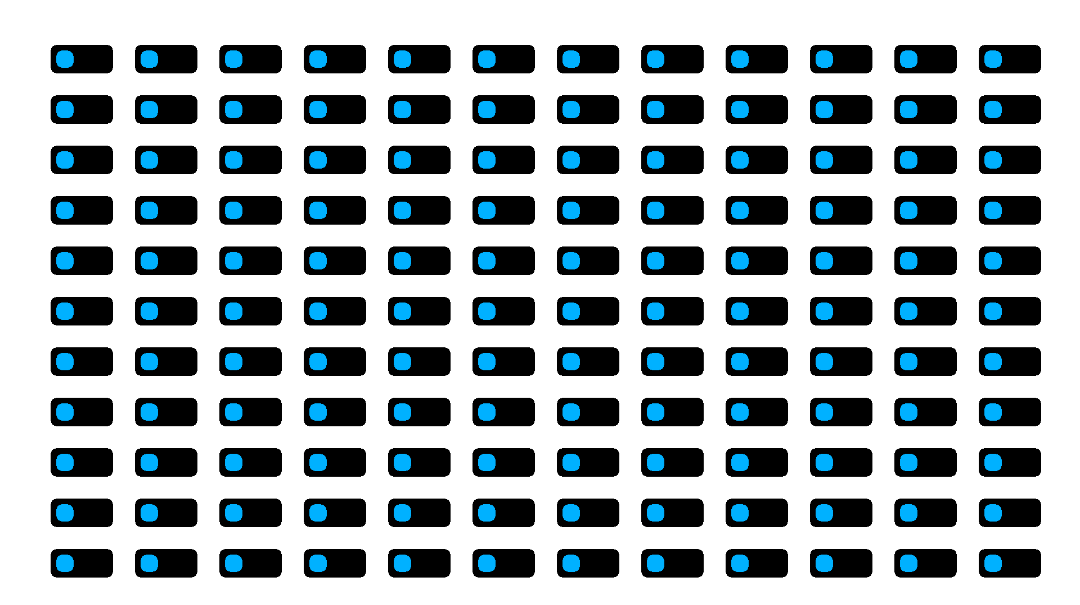}

    \smallskip (a)
  \end{minipage}%
  \hspace{0.015in}%
  \begin{minipage}[b]{3.1250in}
    \centering
    \hypertarget{fig:188-picture-190877292}{}%
    \includegraphics[width=\linewidth,height=0.62\textheight,keepaspectratio]{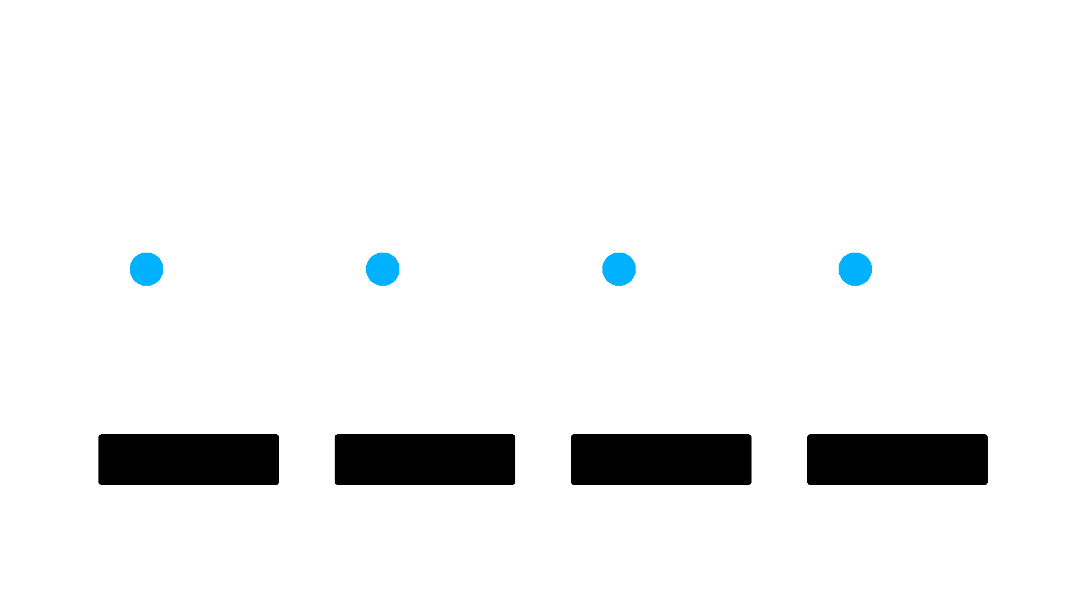}

    \smallskip (b)
  \end{minipage}%
  \caption{Space-frame nodes positioned above an SRU array: (a) plan view; (b) side
    view.}
  \label{fig:space-frame-nodes-above-srus}
\end{figure}

\begin{figure}[htbp]
  \centering
  \begin{minipage}[b]{3.1250in}
    \centering
    \hypertarget{fig:189-picture-1247057448}{}%
    \includegraphics[width=\linewidth,height=0.62\textheight,keepaspectratio]{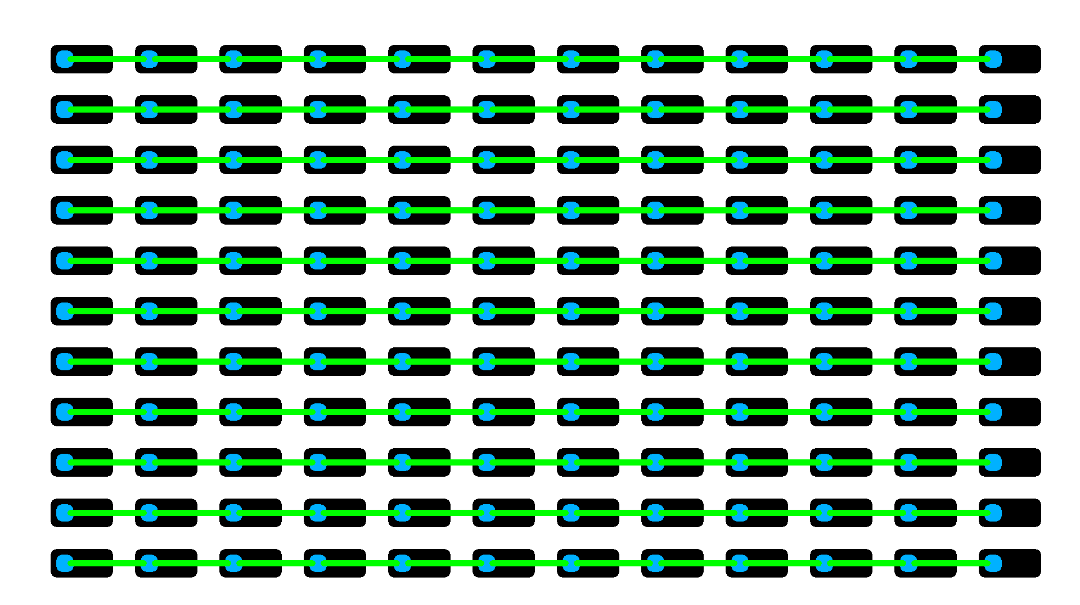}

    \smallskip (a)
  \end{minipage}%
  \hspace{0.015in}%
  \begin{minipage}[b]{3.1250in}
    \centering
    \hypertarget{fig:190-picture-232629272}{}%
    \includegraphics[width=\linewidth,height=0.62\textheight,keepaspectratio]{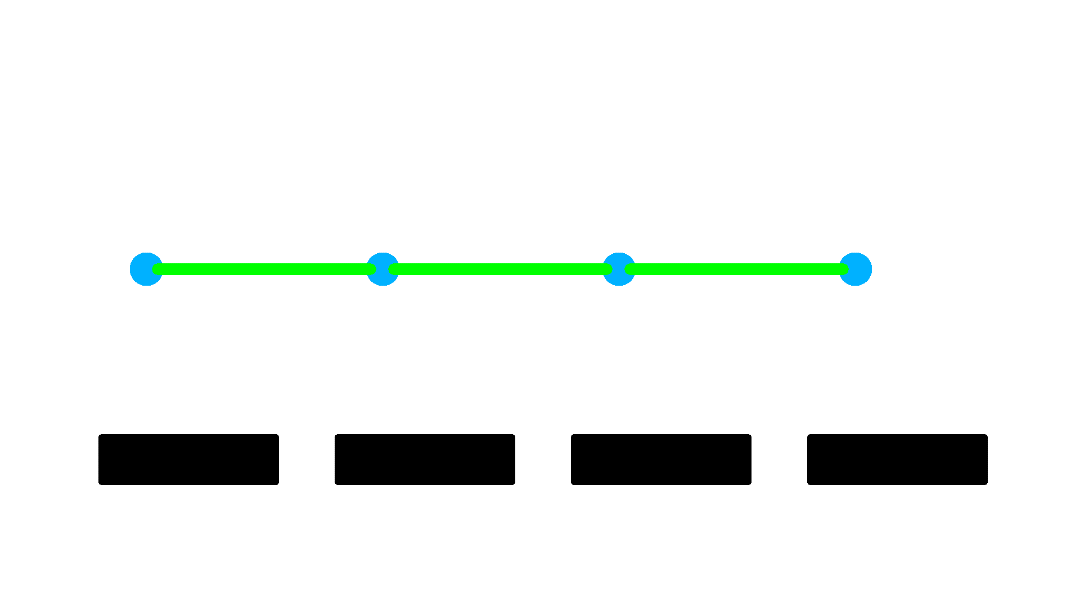}

    \smallskip (b)
  \end{minipage}%
  \caption{Space-frame nodes joined by horizontal struts: (a) plan view; (b) side view.}
  \label{fig:space-frame-horizontal-struts}
\end{figure}

\begin{figure}[htbp]
  \centering
  \begin{minipage}[b]{3.1250in}
    \centering
    \hypertarget{fig:191-picture-1462620971}{}%
    \includegraphics[width=\linewidth,height=0.62\textheight,keepaspectratio]{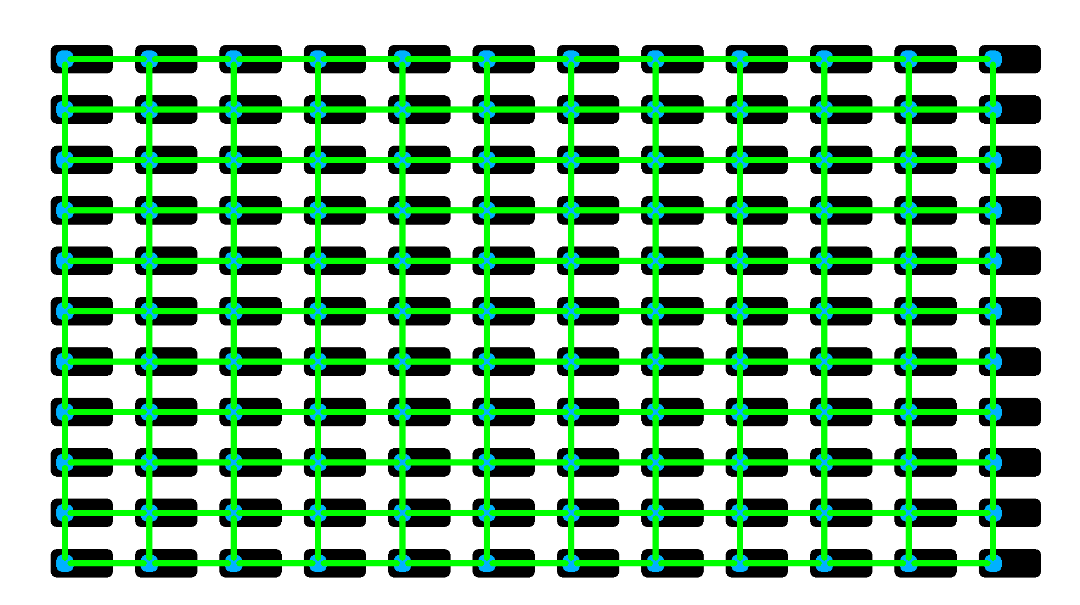}

    \smallskip (a)
  \end{minipage}%
  \hspace{0.015in}%
  \begin{minipage}[b]{3.1250in}
    \centering
    \hypertarget{fig:192-picture-646614053}{}%
    \includegraphics[width=\linewidth,height=0.62\textheight,keepaspectratio]{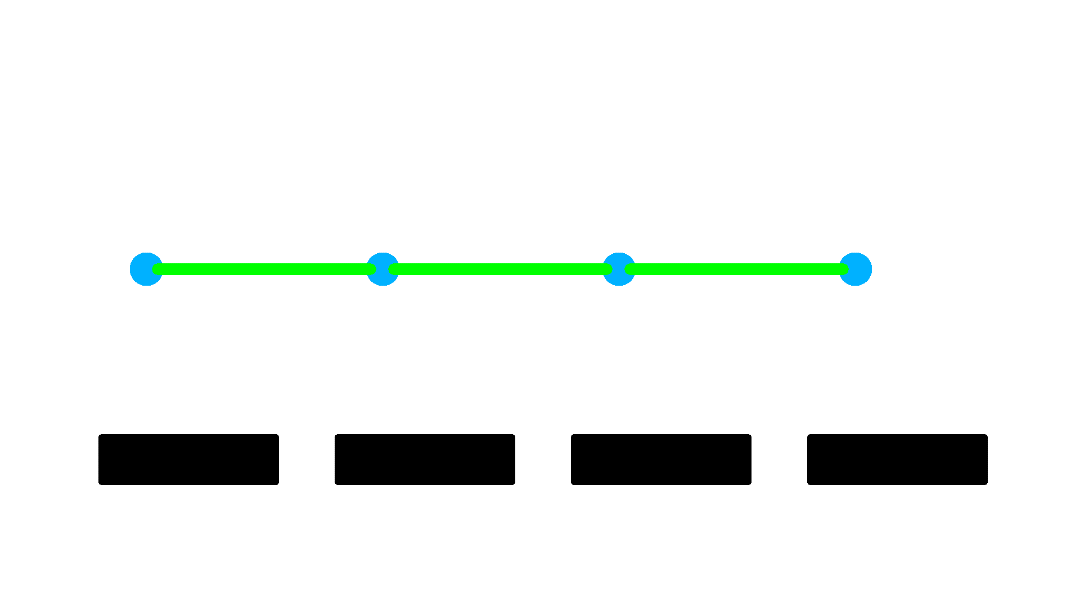}

    \smallskip (b)
  \end{minipage}%
  \caption{Space-frame nodes joined by horizontal and vertical struts: (a) plan view;
    (b) side view, unchanged from Figure~\ref{fig:space-frame-horizontal-struts}(b).}
  \label{fig:space-frame-horizontal-vertical-struts}
\end{figure}

\begin{figure}[htbp]
  \centering
  \begin{minipage}[b]{3.1250in}
    \centering
    \hypertarget{fig:193-picture-2015100929}{}%
    \includegraphics[width=\linewidth,height=0.62\textheight,keepaspectratio]{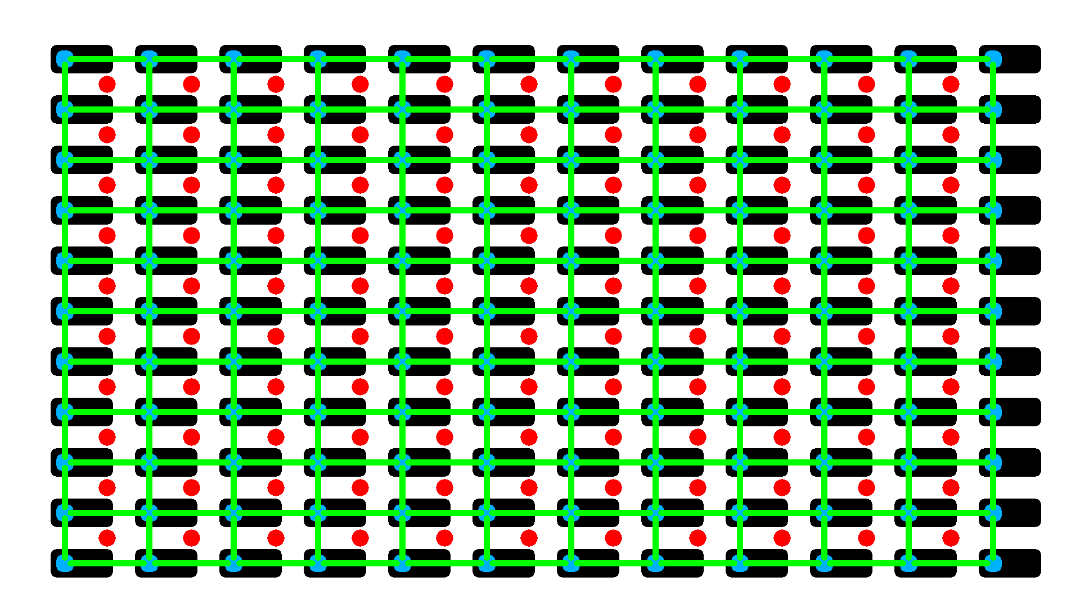}

    \smallskip (a)
  \end{minipage}%
  \hspace{0.015in}%
  \begin{minipage}[b]{3.1250in}
    \centering
    \hypertarget{fig:194-picture-1900478462}{}%
    \includegraphics[width=\linewidth,height=0.62\textheight,keepaspectratio]{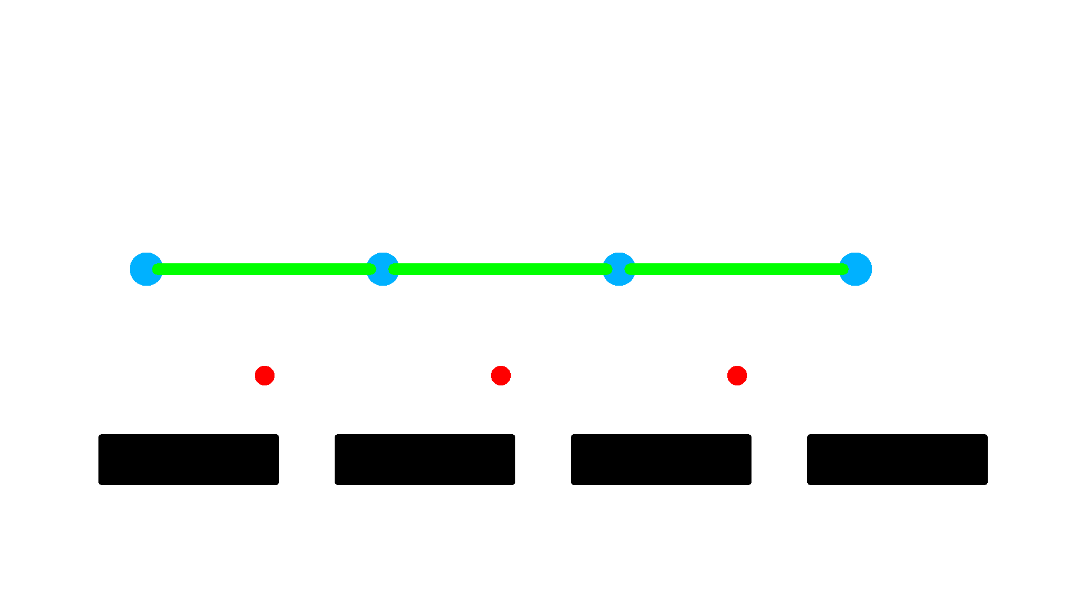}

    \smallskip (b)
  \end{minipage}%
  \caption{Additional nodes (red) positioned between the original nodes (blue): (a)
    plan view; (b) side view.}
  \label{fig:space-frame-additional-nodes}
\end{figure}

\begin{figure}[htbp]
  \centering
  \begin{minipage}[b]{3.1250in}
    \centering
    \hypertarget{fig:195-picture-54242876}{}%
    \includegraphics[width=\linewidth,height=0.62\textheight,keepaspectratio]{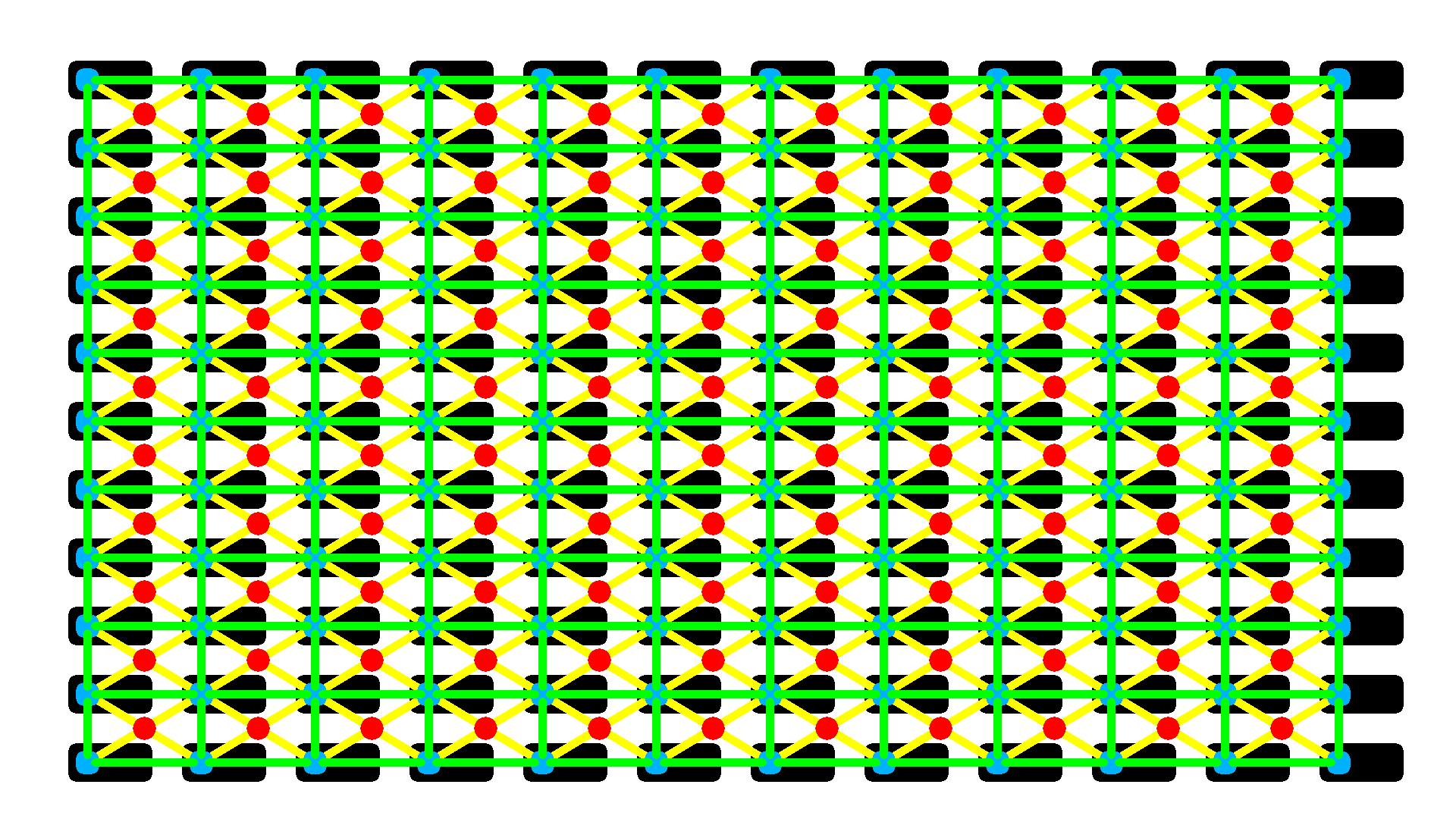}

    \smallskip (a)
  \end{minipage}%
  \hspace{0.015in}%
  \begin{minipage}[b]{3.1250in}
    \centering
    \hypertarget{fig:196-picture-1218552928}{}%
    \includegraphics[width=\linewidth,height=0.62\textheight,keepaspectratio]{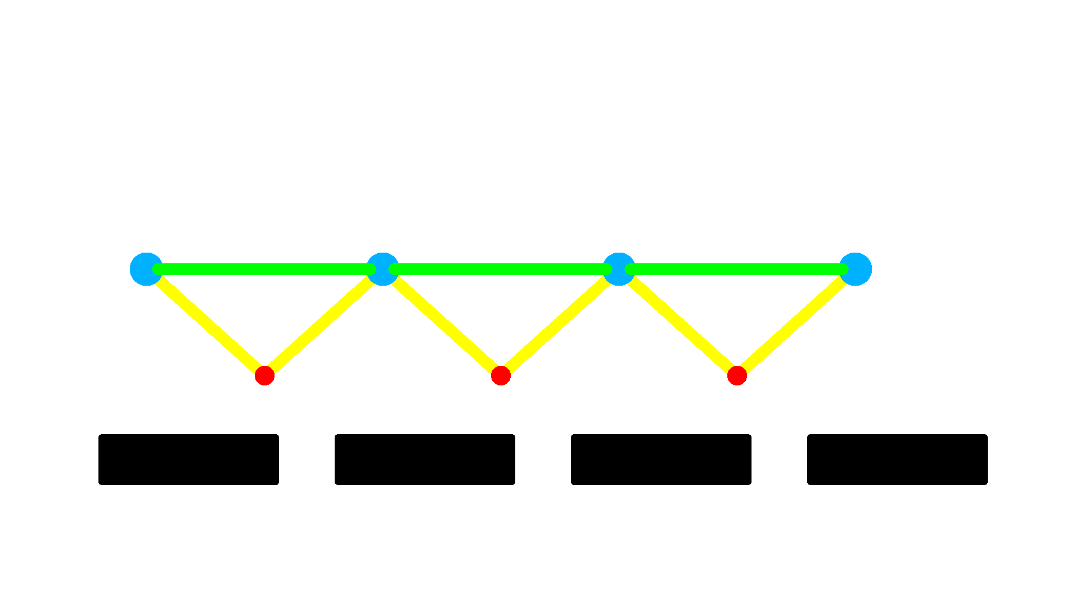}

    \smallskip (b)
  \end{minipage}%
  \caption{Diagonal struts (yellow) joining the additional nodes to the original nodes:
    (a) plan view; (b) side view.}
  \label{fig:space-frame-diagonal-struts}
\end{figure}

Figures~\ref{fig:space-frame-starting-sru-array}--\ref{fig:space-frame-diagonal-struts}
show the construction of a space frame from an orientation
showing it as layers of rectangular arrays of nodes connected by struts,
each layer offset from the layer above and below, and the nodes in each
layer connected to the nodes in the layer above and below by diagonal
struts. This perspective emphasizes the rectangular (rather than
triangular) nature of a space frame, which is helpful if we wish to
build a space frame starting with a rectangular array of SRUs on a
surface.

Figure~\ref{fig:space-frame-starting-sru-array} shows an array of SRUs viewed from above. Notice that this is a
rectangular array, hence building a rectangular face of a space frame is
relatively easy.

Figure~\ref{fig:space-frame-nodes-above-srus} shows an array of SRUs with nodes positioned above them. On the
left, the view from above. On the right, a view from the side. The nodes
would be held in position by assembly arms attached to the surface of
the SRUs. The assembly arms are not shown in this simple illustration.

Figure~\ref{fig:space-frame-horizontal-struts} shows an array of SRUs with nodes connected by horizontal struts
positioned above them. Both a view from above and a view from the side
are shown. The green struts would be positioned by a second set of
assembly arms and aligned with and attached to the blue nodes. A
variation on a dovetail joint should be sufficient for this attachment.

Figure~\ref{fig:space-frame-horizontal-vertical-struts} shows an array of SRUs with nodes connected by horizontal and
vertical struts positioned above them. On the left, the view from above.
On the right, a view from the side. Again, the vertical struts would be
positioned by a set of assembly arms and aligned with and attached to the
blue nodes, and again a variation on a dovetail joint should be
sufficient for this attachment.

Figure~\ref{fig:space-frame-additional-nodes} shows an array of SRUs with nodes connected by horizontal and
vertical struts positioned above them, and additional nodes (red)
centered between the blue nodes. On the left, the view from above. On
the right, a view from the side. Again, the red nodes would be held in
place during the assembly process by assembly arms attached to the
surfaces of the SRUs.

Figure~\ref{fig:space-frame-diagonal-struts} shows an array of SRUs with nodes connected by horizontal and
vertical struts positioned above them, and additional nodes (red)
centered between the blue nodes, and diagonal struts (yellow) between
the red nodes and the adjacent blue nodes. On the left, the view from
above. On the right, a view from the side. The diagonal struts (yellow)
would be positioned and attached between the blue and red nodes by
assembly arms mounted on the SRUs (black).

An additional set of horizontal and vertical green struts would then be
added between the red nodes, and the entire space frame layer would then
be pushed upwards and the entire process repeated as many times as
desired to build as many layers of space frame as might be needed.

While we have depicted a space frame in which the rectangular dimensions
of the space frame match the 600 nm \(\times\) 200 nm site dimensions, we might
prefer to have a space frame whose rectangular dimensions are 600 nm \(\times\)
600 nm, thereby covering three SRUs with one unit cell of the space
frame. This has the advantage that three external assembly arms would be
available during the construction of a unit cell, simplifying the
handling of struts and nodes during the construction of the space frame.

\subsubsection{Concepts for building larger
structures}\label{concepts-for-building-larger-structures}

Products larger than 2 \textmu{}m in size are not the focus of this paper.
However, once we have built the baseline nanofactory, there is a wide range of possible methods for increasing product size. We might start by
using some of the methods already discussed in the published literature
\cite{REF005,REF006,REF019}.

Once we have dies populated with SRUs, methods that start from this
existing capability might be used. For example, we might extrude a 3D
solid product as large in cross section as the 1 cm\(^{2}\)
die from which it is extruded by building it up layer by layer from just
above the die surface. In this approach, the \(8.05 \times 10^{8}\) SRUs on the die surface all contribute by adding
SRU-sized parts to the whole being built.

The major problem with this approach is that each SRU site adds only one SRU-sized product object to the growing product layer every \(10^5\) seconds. If we adopt the baseline packing density
of SRUs on the surface, every 600 nm \(\times\) 200 nm surface site will
contribute only one SRU-sized product object every replication cycle. On
average, one SRU-sized product object contributes 500 nm \(\times\) 100 nm \(\times\) 60
nm of product volume to a surface area of 600 nm \(\times\) 200 nm, or about 25
nm per replication cycle or \(\sim\)22 nm/day. By way of
comparison, fingernails grow almost 5,000 times faster at
\(\sim\)100,000 nm per day (\(\sim\)3 mm/month).

To boost this growth rate, we might stack SRUs in 3D above the die
surface. That is, the product that we extrude would be a space frame
with embedded SRUs. If we extrude 1,024 layers with embedded SRUs, the
product could grow at \(\sim\)22 \textmu{}m/day, about
one fifth that of a fingernail. If we design our growth properly it
should take us \(\sim\)12 days to grow 1,024 layers, as outlined
in the next few paragraphs.

Each layer, floating in feedstock and connected by electrical umbilical
cords and some easily changed mechanical links to the layers above and
below, would be designed so there is enough space between layers to
build a daughter layer, also connected by umbilical cords. To do this,
the umbilical cords must be twice as long as the distance between the
layers so that there is room to extrude the daughter SRUs from which the
daughter layer is composed. Once each daughter has been extruded and the
new umbilical connected between the parent and the daughter, as well as
the second new umbilical between the daughter and the parent SRU in the
next layer above, the old umbilical between the two parents can be
disconnected. The new layers are now
parent-daughter-parent-daughter-parent-daughter\ldots{} and the new
umbilicals can be extended to their full length by adjusting the
mechanical links that connect the layers, giving enough room for another
layer between every existing layer.

In this way, 1 layer becomes 2 layers becomes 4 layers becomes 8 layers
... becomes 512 layers becomes 1,024 layers. As each doubling of the
number of layers takes 10\(^{5}\) seconds, in
10\(^{6}\) seconds (\(\sim\)12 days) we have 1,024
layers.

If we have 1,024 layers of SRUs, and if each layer passes SRU-sized
products up the stack of layers to the top layer, and the SRUs on the
top layer then add these SRU-sized products to the growing end of the
one cm\(^{2}\) product object, then it will grow at not 22 nm
per day, but 22 \textmu{}m per day, or 660 \textmu{}m per month.

At this point we might ask: what limits our ability to carry out the
exponential growth of these one cm\(^{2}\) layers? There are
three immediate answers: broadcast signal degradation, feedstock, and
heating.

Broadcast signal degradation can be solved by using repeaters. These
receive the broadcast, restore it to its original form, and send it on
after some processing delay.

Feedstock provided in solution must flow at some sufficiently fast rate
to provide sufficient feedstock for manufacturing purposes. This rate is
typically low enough that it will not be the limiting factor.

Heating and the associated raw cost of energy are likely to be the first
and most significant limiting problems in scaling of this approach.
Actuation alone would dissipate approximately 824 W/cm\(^{2}\). Applying the
present baseline ratio between total switching heat and actuation power
suggests approximately 2.2 kW/cm\(^{2}\), before accounting for additional
repeaters and interlayer wiring. The precise result depends on the
three-dimensional power-distribution architecture.

It's useful to remember that each ``layer'' has as many SRUs as an
entire die as that term is used in the earlier sections of this paper.
One of the reasons for adopting a design in which a 1
cm\(^{2}\) die supports only a single layer of SRUs is that
this approach keeps heating to an actuation load of approximately 0.8 W
per die (a present first-order total switching load of approximately
2.18 W per die), which is quite manageable.

The actual energy efficiencies of the design proposals advanced herein
remain to be seen. Once we know the actual average power requirements of an SRU, we can consider how many layers might be reasonable. We can
reasonably expect rapid improvements in later systems. This new
technology is likely to see exponentially improving energy efficiency
for some time, just as computing systems have seen decades of
exponentially improving energy and manufacturing efficiency, with a
doubling time ranging from every 1.57 years to, more recently, every
2.29 years \cite{REF045}.

As average power consumption goes down, the cost of manufacturing also
goes down. The theoretical energy requirements for molecular mechanical
computation are remarkably small \cite{REF001,REF064}. This suggests
that nanofactories can be designed that dissipate many orders of
magnitude less energy than the crude 1 nW actuation power budget assumed
by our baseline proposal for an SRU.

Potatoes illustrate low-cost biological production using atomically
precise cellular machinery, with product costs well under \$10 per
kilogram. To
scale up nanofactory production to the volumes we see in agricultural
production, we need energy efficiencies that at least approach the
energy efficiency seen in plants. We should be able to do as well as plants, or
better, once the technology has matured.

\subsection{Building more product}\label{building-more-product}

At least a few paths forward for building more and bigger products once
the single-layer die can be made to work seem clear.

\begin{enumerate}
\def\labelenumi{\arabic{enumi})}
\item
  Use contact printing of dies to rapidly populate additional dies.
\item
  Stack SRUs on a die in 3D on top of each other as deeply as we can to
  increase productivity per die, limited primarily by energy efficiency
  (heat).
\item
  Incrementally (and hopefully rapidly) improve the energy efficiency of
  SRUs.
\item
  Extrude product from die surfaces.
\end{enumerate}

In other words, the immediate paths forward involve designing
nanofactories which have more dies, more productivity per die, and less
heat produced per gram of product.

\clearpage
\section{Critical Parameters}\label{critical-parameters}

\subsection{Productivity}\label{productivity}

Productivity of the nanofactory: 100 milligrams of carbon-equivalent product per day. This can also be
stated in atoms/day, which can be computed by noting that one mole of
carbon atoms is 12 grams or \(\mathord{\sim}6 \times 10^{23}\)~atoms (approximately Avogadro\textquotesingle s
constant, the exact value of which is
\href{https://physics.nist.gov/cgi-bin/cuu/Value?na}{\(6.022\,140\,76 \times 10^{23}\) mol\(^{-1}\)}). Dividing 12 grams by
120 gives 100 milligrams, while dividing \(6 \times 10^{23}\)~atoms by 120 gives \(5 \times 10^{21}\)~atoms. Therefore, 100 milligrams/day is also
\(\mathord{\sim}5 \times 10^{21}\)~atoms/day. This target was
chosen because it's enough to be profitable and small enough to be
achievable.

\subsection{Build Rate}\label{build-rate}

The build rate per SRU fabricator is 1,000 atoms/second. This build rate
was chosen because it should be achievable by an early design and
because it should be sufficient to achieve the 100 milligrams/day
productivity target.

There is one fabricator per SRU, so the build rate per SRU is also 1,000
atoms/second.

\subsection{SRU Count}\label{sru-count}

We need to know the total number of SRUs required to achieve the 100
milligrams/day manufacturing rate: \(5 \times 10^{21}\)~atoms/day divided by 24 \(\times\) 60 \(\times\) 60 seconds in a day gives \(\mathord{\sim}5.8 \times 10^{16}\)~atoms/second, which implies (at 1,000
atoms/second) that we need \(5.8 \times 10^{13}\)~SRUs (or
fabricators) in the baseline nanofactory.

\subsection{SRU site size}\label{sru-site-size}

The site size is 600 nm \(\times\) 200 nm. We arrive at this figure by starting
with the footprint of an SRU on a die and putting 100 nm in X and 100 nm
in Y between SRUs. An SRU has a 500 nm \(\times\) 100 nm footprint on the die
surface. Adding our assumed spacing between SRUs gives us an SRU site
size of 600 nm \(\times\) 200 nm.

\subsection{Die Size and Count}\label{die-size-and-count}

Three SRU sites with a site size of 600 nm \(\times\) 200 nm each will occupy a
square 0.6 \textmu{}m on a side. Using H trees starting from this size (see
\hyperref[h-trees-for-delivering-power-to-the-differential-comb-drives]{H-trees for
delivering power to the differential comb drives (Section~\ref*{h-trees-for-delivering-power-to-the-differential-comb-drives})}) gives us squares that
have side lengths of \(2^{14-k}\times0.6\) \textmu{}m for \(k\) = 0, 1, 2, 3, \ldots14. For
k=0, we have sides for our square that are \(\sim\)9.8 mm. The area of this square is close to 1 cm\(^{2}\). A die size of 1
cm\(^{2}\) is fairly typical in the semiconductor industry
for a laptop or desktop CPU. The actual die size will depend on detailed
decisions by the group doing the semiconductor die design. Regardless of
its actual size, we will continue to refer to it as a 1
cm\(^{2}\) die. Given the site size of 600 nm \(\times\) 200 nm, and
quantizing to 2\(^{14}\) \(\times\) 2\(^{14}\) \(\times\) 3 =
805,306,368 SRUs on a die, a nominally 1 cm\(^{2}\) die will
have \(\mathord{\sim}8.05 \times 10^{8}\) SRUs on it. If our
nanofactory requires \(5.8 \times 10^{13}\) SRUs, and each die has
\(\mathord{\sim}8.05 \times 10^{8}\) SRUs, then we need 72,000
dies to accommodate all \(5.8 \times 10^{13}\) SRUs, where each
die is nominally 1 cm\(^{2}\). We therefore assume our
nanofactory has 72,000 silicon dies, each die with \(\mathord{\sim}8.05 \times 10^{8}\) SRUs. Scaling the baseline nanofactory is easy. If
you want more product you add more dies to the nanofactory.

Nominal die size: 1 cm\(^{2}\)

SRUs per die: 805,306,368

Number of dies: 72,000

\subsection{PC Board Size and Count}\label{pc-board-size-and-count}

Each die is mounted in an IC package, and each package is mounted on a
printed circuit board (PCB). A typical reasonably large PCB might be 450
mm \(\times\) 450 mm. If each PCB holds a 24 \(\times\) 24 array of ICs, we get 352
mm\(^{2}\) of PCB area per package, which is compatible with
industry practice for a nominal one cm\(^{2}\) die. If we
have 805,306,368 SRUs per IC, and 576 ICs per board, we have
\(\mathord{\sim}4.64 \times 10^{11}\) SRUs per board. If we have
125 PC boards, this gives us 125 \(\times\) \(4.64 \times 10^{11}\) \(\approx\) \(5.8 \times 10^{13}\) SRUs, as required for the nanofactory.

PC Board size: 450 mm \(\times\) 450 mm

Packages per board (single sided): 576

SRUs per board: \(4.64 \times 10^{11}\)

Boards per nanofactory: 125

\subsection{SRU energy usage}\label{sru-energy-usage}

The simplest way to estimate the energy used by an SRU is to first
observe that all actuation power for an SRU comes from four differential
comb drives. Therefore, if we know the force and throw of these four
differential comb drives we can determine the energy they deliver per
throw from the classic equation \(W = Fd_t\), where \(d_t\) is the actuator throw.

This estimate neglects the power lost in delivering electrical power to
the four differential comb drives. Electrical losses when square waves are used to charge the wiring and the comb drives are significant and are
not accounted for in this ``actuation power per SRU'' computation. They are
accounted for separately. There are three types of power:

\begin{enumerate}
\def\labelenumi{\arabic{enumi})}
\item
  The actuation power required by the mechanical systems of the SRU (the
  ``Actuation power budget per SRU'')
\item
  The power lost delivering that actuation power and
\item
  The power required by the cooling system.
\end{enumerate}

We start by estimating the ``Actuation power budget per SRU''.

The four differential comb drives are operated in two pairs: two
``Select'' differential comb drives and two ``Drive'' differential comb drives. When a pair of
differential comb drives is active (selected for clocking), only one of them changes state and is being driven at
a time, while the other differential comb drive in the pair is not being
driven and hence not drawing power. S1 and S2 are 90\textdegree{} out of phase and
2.5 ns apart in a 10 ns cycle. When S1 is driven, S2 is not driven and
vice versa. This means that only one of these four differential comb
drives is drawing power during each phase of the four-phase clocking
cycle to drive mechanical actuators either forwards or backwards, while
the others are not.

This can also be seen by looking at the four-phase clock cycle. If we
have two clock signals, A and B, driving two differential comb drives,
and both A and B start low, then the clocking sequence is: A goes high,
B goes high, A goes low, B goes low. Power is drawn, and the
differential comb drives are actuated, only on a transition. As can be
seen, there are four transitions during one full clock cycle of the
four-phase clock signal. One full clock cycle at 100 MHz is 10 ns.
Therefore, one of the differential comb drives transitions every 2.5 ns.

We therefore multiply the energy required per throw by four times the
clock frequency to get the power used by the SRU.

If the force generated by the comb drives is sufficient to actuate the
molecular machinery of the SRU, that is, if the differential comb drives
do not actually stall because they cannot generate sufficient force, we
can neglect any inefficiencies in the molecular machinery of the SRU
itself. Once we have an upper bound on the force, and we know the
distance traveled, we can compute an upper bound on the energy required
per throw of a comb drive.

We also need to estimate the electrical losses in providing the power to
the comb drives, such as the resistance of the wires on the die through
which the current to the comb drives flows, the energy lost charging and
discharging those wires, the resistance through the nanotubes from the
wires to the comb drives, and the like. We also need to estimate the
power required for cooling. These are estimated in
\hyperref[power-required-to-run-the-nanofactory]{Power required to run the nanofactory (Section~\ref*{power-required-to-run-the-nanofactory})}.

A 2 nm throw with a force of 1 nN is more than adequate to provide
reliable mechanical actuation for a wide range of molecular machines, as
shown by proposals for molecular mechanical logic \cite{REF001,REF002,REF005,REF064}. This gives a maximum energy requirement (\(E_{\max}\)) per
actuation of \(2 \times 10^{-18}\) J. We provide a 25\% larger
energy budget because this particular design requires additional energy
to accelerate the shuttle within the available 5 ns between transitions of the same Drive signal
(there are 2.5 ns between successive transitions across the two Drive signals). This
increases the energy budget per actuation from \(2.0 \times 10^{-18}\) J to \(2.5 \times 10^{-18}\) J. We
emphasize that this additional \(0.5 \times 10^{-18}\) J
requirement is caused by the specific nature of the differential comb
drive design, and is not a general property of comb drives. See
\hyperref[mass-of-the-shuttle]{Mass of the shuttle (Section~\ref*{mass-of-the-shuttle})}.

\begin{equation}
E_{\max} = 2.5 \times 10^{-18}\,\mathrm{J}.
\end{equation}

Here \(E_{\max}\) is \textbf{the maximum energy that one of the four
differential comb drives powering an SRU will expend during a single
throw}.

This can also be expressed in terms of \(k_B T\) at our
expected operating temperature of 210 K, where \(k_B\) is
Boltzmann's constant. As \(k_B\) =
\href{https://www.nist.gov/si-redefinition/kelvin-boltzmann-constant}{\(1.380649 \times 10^{-23}\)~J K\(^{-1}\)}, \(k_B T\)
at 210 K is \(\mathord{\sim}2.9 \times 10^{-21}\) J. Therefore
\(E_{\max}/(k_B T)\) \(\approx\) \(2.5 \times 10^{-18}\) J / \(2.9 \times 10^{-21}\) J \(\approx\) 862. That is, \(E_{\max}\) \(\approx\) 862 \(\times\)
\(k_B T\). This is a more than adequate margin to ensure
reliable operation near the expected operating temperature of 210 K.

At our planned clock frequency of 100 MHz the actuation power will be
100 MHz \(\times\) 4 \(\times\) \(E_{\max}\) or
\((10^{8}\,\mathrm{s}^{-1})\times4\times(2.5\times10^{-18}\,\mathrm{J})
=1\times10^{-9}\,\mathrm{J/s}\) = one
nanowatt per SRU. Again, the factor of 4 is because four phase logic has
four clock transitions per cycle, and the differential comb drives draw
power during every clock transition.

\begin{equation}
P_{\max} \approx 10^{-9}\,\mathrm{W}.
\end{equation}

Here \(P_{\max}\) is \textbf{the maximum actuation power for one SRU}.

We expect that the energy required per throw will usually be less than
\(E_{\max}\) (less than \(2.5 \times 10^{-18}\) J) because less force will
be required than the full 1 nN. That is, the rising and falling edges of
the driving signal need not be vertical but could be sloped. The maximum
power draw would only occur if full force was required for the full
stroke. This occurs when the driving signal is a square wave.

The baseline assumes we use square waves and makes no attempt to use
\hyperref[glossary:ret]{resonant energy transfers}. It should be possible to substantially
improve the efficiency of the baseline proposal.

The \textbf{actuation power budget per SRU should be one nanowatt when
operating at 100 MHz}. This is sufficient to achieve 100 milligrams/day
(see \hyperref[summary-of-critical-parameters]{Summary of
Critical Parameters (Section~\ref*{summary-of-critical-parameters})}).

\subsubsection{Comb drive throw and force: 2 nm and 1
nanonewton}\label{comb-drive-throw-and-force-2-nm-and-1-nanonewton}

We briefly justify the claim that a 2 nm throw and a 1 nanonewton force
will be sufficient for the four differential comb drives that power the
SRU in the following discussion. Computational studies of molecular mechanical computer
designs suggest that a 2 nm output travel should be sufficient to achieve
highly reliable operation, and that substantially less than 1 nN of
force should also be sufficient. Applying the thermal uncertainty relation in Eq.~\eqref{eq:thermal-positional-uncertainty}, in variance form, gives

\begin{equation}
\sigma_x^2 = \frac{k_B T}{k_s}.
\end{equation}

Here \(\sigma_x\) is the RMS positional uncertainty in the direction of actuation, in meters, \(k_B\) is
Boltzmann's constant, \(T\) is temperature in kelvin, and \(k_s\)
is stiffness in N/m \cite{REF005}. Assuming a low \(k_s\) of 1
N/m for a molecular machine and \(T\) \(\mathord{\sim}\)210 K, we derive \(\sigma_x\) =
54 pm. A 10 \(\sigma_x\) positional error of 540 pm or 0.54 nm would have a
probability of about one chance in 10\(^{23}\). This
astronomically low probability suggests that positional errors caused
purely by thermal noise in properly designed molecular mechanical
systems can be neglected when an actuation distance of 0.54 nm is used.
Our use of 2 nm is more than enough to deal with errors caused by
thermal noise. Other sources of error can be dealt with (see
\hyperref[hysteresis-and-backlash]{Hysteresis and backlash (Section~\ref*{hysteresis-and-backlash})} and
\hyperref[friction-and-wear]{Friction and wear (Section~\ref*{friction-and-wear})}). We conclude a 2 nm
throw should be more than sufficient.

While other links in the actuation chain can be approximated by a
classical spring with a linear restoring force, the differential comb
drive itself is a constant force spring. That is, once the voltage on
the differential comb drive has settled to either ground or V+, the
force pushing or pulling the differential comb drive will be constant
until it has reached the end of its throw. The energy required to cause
the differential comb drive itself to be 0.2 nm out of position is
\(Fd\), with displacement \(d = 0.2\,\mathrm{nm}\): 1 nN \(\times\) 0.2 nm = \(0.2 \times 10^{-18}\) J. The probability
of such an error from thermal noise would be
\(e^{-\mathrm{energy}/(k_B T)} = e^{-((0.2 \times 10^{-18}\,\mathrm{J})/(1.38 \times 10^{-23}\,\mathrm{J/K} \times 210\,\mathrm{K}))}\)
\(\mathord{\sim}\)1 in 10\(^{30}\). Again, 2 nm is more than
sufficient.

The 2 nm throw comes more from issues of reliable mechanical actuation
than from issues of thermal noise. Reliably engaging and disengaging
with a tooth on a gear is easier if the tooth is not the smallest
possible and the clearances are not the minimum conceivable. Larger clearances can also reduce unwanted van der Waals interactions
with nearby surfaces.

We also need sufficient force to effectuate substantial mechanical
movements. Six nN is sufficient to break a carbon-carbon single bond. It
is reasonable to assume that significantly less than 6 nN will be
sufficient force to actuate a wide range of molecular machines,
including those in our SRU.

Very low forces are sufficient to actuate well designed atomically
precise rotary joints and molecular machines based on such actuation.
The rotary drag equation \cite{REF014} that governs the required force
and power dissipation when molecular rotary joints are used at ordinary
temperatures is:

\begin{equation}
P = K\,\omega^2 \qquad \text{(rotary drag power equation)},
\label{eq:notation-10-004}
\end{equation}

where:

\(P\) is the power dissipated (in W or J/s) by the rotational process.

\(\omega\) is the rotational speed (in radians/second or rad/s) between the
housing and the rotor.

\(K\) is the applicable rotary drag coefficient (in J\textperiodcentered{}s or kg
m\(^{2}\)/s), with radians treated as dimensionless in the power equation.

Equation~\eqref{eq:notation-10-004} is applicable at ``ordinary'' temperatures. As
temperatures become sufficiently low, this equation might significantly
overstate energy dissipation, even taking refrigeration into account
\cite{REF052} -- which is a conservative error, as dissipating less
energy than we estimate would still result in acceptable performance.

Computational results show that forces in the pN range are sufficient to
actuate well designed molecular mechanical logic systems \cite{REF014}.
Computationally, the rotary drag for an atomically precise bearing based
on a single bond, specifically the carbon-carbon acetylenic bond, has
been estimated. ``The acetylenic joint has a rotational frictional drag
coefficient of \(2 \times 10^{-35}\)~kg
m\(^{2}\)~s\(^{-1}\)'' \cite{REF002}. The power
loss when operating such a rotary joint at 10\(^{8}\) Hz
would therefore be:

\begin{equation}
\begin{aligned}
P &= K\omega^2 \\
&\approx (2\times10^{-35}\,\mathrm{kg}\,\mathrm{m}^2/\mathrm{s})(2\pi\times10^8\,\mathrm{s}^{-1})^2 \\
&\approx 7.9\times10^{-18}\,\mathrm{W}\qquad\text{(per acetylenic rotary joint)}.
\end{aligned}
\label{eq:units-10-005}
\end{equation}

As we are operating at 100 MHz our switching time is
\(10^{-8}\) seconds, giving roughly \((10^{-8}\,\mathrm{s})(7.9 \times 10^{-18}\,\mathrm{W})
= 7.9 \times 10^{-26}\,\mathrm{J}\) per
single-rotor switching operation. As \(W = Fd\) (work equals force times distance \(d\)) and we know \(W\) and our distance is
assumed to be 2 nm, we can compute \(F = W/d\) \(\approx\) \(7.9 \times 10^{-26}\) J / 2 nm \(\approx\) \(4 \times 10^{-17}\) N. Actual
logic operations have 10 to 100 rotary joints, so the force required to
overcome drag should be increased by a corresponding factor to
\(\sim\)\(10^{-15}\) N. The potential energy surface
is unlikely to be perfectly flat as a function of the rotational
position of the rotary joints. If the barriers to rotation are a
significant fraction of \(k_B T\) (thermal noise at the
operating temperature of the system), then some additional force might
be required to overcome them. The maximum computed torque in the
acetylenic rotary joint is 1.2 pN\(\cdot\)nm \cite{REF002}. For a 2 nm lever arm,
this torque corresponds to a force of 0.6 pN. While this is a simple
atomically precise rotor and actual forces in molecular machines using
acetylenic rotary joints are likely to be higher, it gives a feeling for
the kinds of magnitudes we are talking about.

It seems fair to state, given actuation forces that are \(\sim\)1
pN in the well-studied ideal molecular machine system given above, that
a margin of three orders of magnitude to 1 nN should be sufficient to move
the molecular machinery of the SRU.

The primary purpose of our 1 nN force is to allow, over several clock
cycles, the application of significant force, including bond-breaking
forces when that is needed, by the Stewart platform. Each complete clock cycle consists of four throws of D1 and D2,
producing one full rotation of the input shaft. Gearing converts this
rotation into approximately 15\textdegree{} of strut rotation, extending
or contracting the strut by approximately 20 pm, depending on the thread
pitch. At an available input force of 1 nN over 2 nm per throw, the four
throws supply a total mechanical work of approximately 8 aJ per clock
cycle. In a lossless transmission, this would correspond to an average
axial strut force of approximately 400 nN over the 20 pm displacement.
Gearing and other mechanical losses reduce the available force. Strut
force provides a useful proxy for the force available at the
Stewart-platform tip, although the actual tip force depends on the
platform geometry.

\subsubsection{A global perspective}\label{a-global-perspective}

Almost all clock cycles are devoted to moving the SRU fabricator
Stewart platforms by actuating their struts. An axial strut force of
400 nN acting through 20 pm requires 8 aJ per complete clock cycle,
matching the nominal mechanical work supplied by four 1 nN, 2 nm input
throws. The actuation-energy budget allows 2.5 aJ per throw, or 10 aJ
per complete clock cycle, including the allowance for shuttle
acceleration (see \hyperref[sru-energy-usage]{SRU energy usage
(Section~\ref*{sru-energy-usage})}). These figures describe the input
budget and ideal strut output; actual platform-tip force and displacement
depend on transmission losses and platform geometry.

\subsubsection{Other energy losses}\label{other-energy-losses}

We enumerate here the primary sources of energy loss which impact SRU
energy efficiency. These are the links in the chain from the electrical
power source to the robotic actuators.

\begin{enumerate}
\def\labelenumi{\arabic{enumi}.}
\item
  Losses in electrical signals traveling through the wires on a die and
  atomically precise molecular wires from the contact pillar on the die to
  the differential comb drives.
\item
  The conversion losses between the electrostatic actuator and
  mechanical motion. The baseline uses graphene/h-BN differential comb drives; their mechanical losses are estimated in Section~\ref{sliding-drag}. Vacuum-separated tines are an alternative, discussed in Section~\ref{design-for-a-vacuum-dielectric-differential-electrostatic-comb-drive}, with different loss mechanisms.
\item
  The losses in the \hyperref[the-demux]{demux (Section~\ref*{the-demux})}.
\item
  Any losses in transporting the signal from the demux to the actuators
  (losses in the binary Bowden cables).
\item
  Any losses in the actuators.
\item
  The losses in the four-phase screw drive that gives us sub-angstrom
  positioning accuracy (\hyperref[driving-a-screw-drive-with-four-phase-logic]{Section~\ref*{driving-a-screw-drive-with-four-phase-logic}}).
\end{enumerate}

\begin{itemize}
\item
  The losses in the demux, Bowden cables, actuators, and screw-drive
mechanisms are part of the losses involved in moving the molecular machinery. See
  \hyperref[comb-drive-throw-and-force-2-nm-and-1-nanonewton]{Comb drive
  throw and force: 2 nm and 1 nanonewton (Section~\ref*{comb-drive-throw-and-force-2-nm-and-1-nanonewton})}.
\end{itemize}

\subsubsection{Power requirements of the baseline
nanofactory}\label{power-requirements-of-the-baseline-nanofactory}

If our four differential comb drives have a 2 nm stroke with a maximum
of 1 nN force, this provides \(2 \times 10^{-18}\) J per stroke or
\(8 \times 10^{-18}\) J per clock cycle. This powers the SRU. We
have added a 25\% margin to this number, increasing our energy
dissipation to \(10^{-17}\) J per clock cycle. This results
in a mechanical actuation power at 100 MHz of one nW per SRU
(\(10^{-9}\) W). As there are \(5.8 \times 10^{13}\)
SRUs, this leads to a mechanical actuation power of 58 kW.

\textbf{The expected actuation power required by the baseline
nanofactory is 58 kW.}

\subsection{Cooling the nanofactory}\label{cooling-the-nanofactory}

As the actuation power used by a single SRU is 1 nW (see
\hyperref[sru-energy-usage]{SRU energy usage (Section~\ref*{sru-energy-usage})}) and there are
\(5.8 \times 10^{13}\) SRUs in a nanofactory, the actuation power
usage of a nanofactory \(\approx\) \(10^{-9}\) W/SRU \(\times\) \(5.8 \times 10^{13}\) SRUs = 58 kW.

However, that actuation power is the power used directly by the SRU and
does not include the power lost in charging and discharging the wires
leading to the SRU. When that is taken into account (see
\hyperref[power-required-to-run-the-nanofactory]{Power required to run
the nanofactory (Section~\ref*{power-required-to-run-the-nanofactory})}) the actual heat dissipated by the nanofactory is 157
kW.

We have structured the nanofactory as 125 boards immersed in liquid
feedstock. Each board produces \(\sim\)157 kW / 125 = 1,256 W of
heat. As the boards are already immersed in feedstock, the simplest
method of removing this heat is to flow feedstock over the boards. The
cooling analysis here uses tetraethylgermane\textquotesingle s
properties for illustration. For the full five-component feedstock
(tetraethylgermane, pentanenitrile, triethyl borate, TEOS,
EtCpPtMe\(_{3}\)), a more detailed heat-capacity and density
calculation of the actual mixture composition at 210 K is required to
establish final cooling requirements.

Tetraethylgermane has a heat capacity of \(\sim\)300 J/(mol\(\cdot\)K) at
298 K. We might plausibly estimate the heat capacity at 210 K as 250
J/(mol\(\cdot\)K). Each board will have to dissipate 1,256 W of heat. If we
assume a temperature rise of 10 K, this will require a flow of
tetraethylgermane of \(\sim\)0.50 moles/second. Tetraethylgermane
has a room temperature density of \(\mathord{\sim}5.2 \times 10^{-3}\) moles per cc \cite{REF141}. Using this room temperature density as an approximation at 210 K,
a flow of 0.50 moles/second is the same as a flow of 96
cc/second.~Therefore, a flow of tetraethylgermane of 96 cc/second over
each of our 125 boards should be sufficient to cool boards that each
generate 1,256 W, assuming a relatively modest 10 K temperature increase
in the flow of tetraethylgermane cooling the board. The total flow over
all 125 boards would be 125 \(\times\) 96 cc/sec \(\approx\) 12 liters per second.
The density and heat capacity of the final feedstock mixture at its
operating temperature are needed to refine this estimate.

We must then remove the 157 kW absorbed by the circulating feedstock and
cool the returning feedstock by the assumed 10 K temperature rise before
recirculation.

The \hyperref[glossary:glo-052]{COP} (Coefficient of Performance) of the cooling system could be at
best:

\begin{equation}
\mathrm{COP}_{\mathrm{Carnot}} = \frac{T_c}{T_h-T_c} = \frac{210\,\mathrm{K}}{300\,\mathrm{K}-210\,\mathrm{K}} \approx 2.33.
\label{eq:units-10-006}
\end{equation}

If we had this theoretically best possible cooling system, the actual
power required to cool a 157 kW load would be:

\(157\,\mathrm{kW}/2.33\approx67\,\mathrm{kW}\).

However, we don't have such a system. A more realistic COP might be 40\%
of the theoretical best, slightly less than half as good. In this case:

\(157\,\mathrm{kW}/(2.33\times0.4)\approx168\,\mathrm{kW}\).

Adding this to the 157 kW used to power the system, we can sum the
actuation, electrical, and cooling power together to get 325 kW.

In Ottawa, commercial power might run C\$0.17 per kWh. At this rate, the
325 kW load would cost \(\sim\)C\$55/hour to run the
nanofactory. This would be C\$1,320 per day. Electric power might cost
\(\sim\)C\$1,320 per 100 milligrams of product, varying with the
elemental mix of the product.

If we assume a single die has a cost of C\$50, then 72,000 dies would
cost C\$3.6M. Doubling this to roughly account for other infrastructure
required by the nanofactory might result in a cost of C\$7M to C\$8M.
Amortized over three years, this might be \(\sim\)C\$7,300 per
day. Adding this to the electric power gives costs approximating
C\$8,620 per day.

Over the course of a year, it might cost C\$3.1 M to operate the
nanofactory. A production rate of approximately 100 mg/day over 365 days gives 36.5
grams/year, or C\$3.1 M / 36.5 grams \textbf{\(\approx\) C\$85 K / gram}. The
baseline nanofactory might manufacture atomically precise products for
\textless{} C\$100,000 per gram.

These estimates are subject to significant uncertainty. 
For example, 
SRU failure rates are  difficult to reliably estimate today. 
As SRU reliability improves,
more SRUs will remain functional for longer, increasing productivity.
If they remain high, a more complex system able to replace
failed SRUs would be needed, which would increase productivity,
though at the cost of schedule delay (required to design the more
complex  system) and increased development costs.
Completion of the baseline nanofactory should be followed
by subsequent improvements and an exponential decline in
manufacturing cost over the following years. An example of this kind of
decline is the semiconductor industry, which has seen a factor of
\(\sim\)two decline in cost per transistor every 18 months for
decades. We can reasonably expect that a manufacturing technology that
manufactures itself would see declines in manufacturing cost at
least as great, if not greater,
particularly with the expected enhancement in
design capabilities provided by AI.

\clearpage
\section{Baseline Implementation (\enquote{2026 Baseline})}\label{baseline-implementation-2026-baseline}

\emph{The baseline is a nanofactory composed of \textbf{58 trillion
identical Simple Replicating Units (SRUs)}, each 500 nm \(\times\) 100 nm \(\times\) 60 nm
and containing \(\sim\)100M atoms, each mounted on a 600 nm \(\times\) 200
nm site on one of 72,000 nominally 1 cm\(^{2}\) silicon
dies.}

The performance figures below are nominal design estimates, assuming full
occupancy by functioning SRUs without product-rejection or utilization
losses. Replication time depends on the detailed manufacturing and
error-recovery schedule. The first-order power estimate excludes
buffer-network dissipation and other unbudgeted support loads.

\subsection{Core Architecture}\label{core-architecture}

\begin{itemize}
\item
  \emph{\textbf{Local control and routing:} Each SRU has a 30-bit
  location identifier stored in local scratchpad memory and can communicate
  with neighboring SRUs. A proposed mechanical implementation uses coupled
  rods passing through sliding seals, with actuation by the internal
  assembly arm and sensing by Test Units. See
  Section~\ref{sru-serial-numbers}, including
  Sections~\ref{scratchpad} and~\ref{communication}; coupling details
  and connection/liveness testing remain to be developed.}
\item
  \emph{\textbf{Elements (Baseline Palette):} H, B, C, N, O, Si, Ge, and
  Pt.}
\item
  \emph{\textbf{AP Blocks:} Diamondoid atomically precise blocks made of
  atoms drawn from the baseline palette (\(\leq\)1,000 atoms, \(\leq\)15 nm, rigid).}
\item
  \emph{\textbf{Feedstock:} A solution of (1) tetraethylgermane (C, H,
  Ge), (2) pentanenitrile (C, H, N), (3) triethyl borate (C, H, B), (4)
  tetraethyl orthosilicate (TEOS) (C, H, O, Si), and (5) EtCpPtMe\(_{3}\)
  ((ethylcyclopentadienyl)trimethylplatinum(IV)) (C, H, Pt).}
\item
  \emph{\textbf{Waste disposal:}} \emph{Waste molecules (H\(_{2}\), C\(_{2}\)H\(_{2}\), N\(_{2}\),
  CO\(_{2}\), C\(_{4}\)H\(_{12}\)Si (tetramethylsilane)) vented directly into the feedstock.
  Tetramethylsilane is a liquid at 210 K; the other waste species are
  treated as gases under the assumed operating pressures.}
\item
  \emph{\textbf{SRU failure rate:} \textless0.1\% per replication cycle.
  Alternatively, \textless0.0864\% per day.}
\item
  \emph{\textbf{SRU position on the silicon surface:} self-aligned.
  The method of self-alignment is unspecified; it awaits specifics of the
  fabrication process used to make surface alignment features.}
\item
  \emph{\textbf{SRU structure:} Several subsystems inside a vacuum-tight
  \textbf{shell}, all made by assembling AP Blocks.}
\item
  \emph{\textbf{Failure handling strategy:} fail-stop. Failed SRUs are
  allowed to accumulate in place.}
\item
  \emph{\textbf{SRU Fabricator:} a programmable \textbf{fabricator} 100
  nm \(\times\) 100 nm \(\times\) 60 nm within the SRU able to make AP Blocks. It provides
  \textbf{mechanosynthetic capability} at \textbf{210~K} using 4 Stewart
  platforms, each with 6DOF, positionally controlling four molecular
  tools in vacuum, with \textbf{20 pm positional accuracy}. Struts
  extend and contract using screw drives.}
\item
  \emph{\textbf{Internal Assembly Arm:} a Stewart Platform able to
  assemble AP Blocks made by the SRU fabricator. It has access to the
  base of the daughter SRU as it is being manufactured and extruded and
  also access to the fabricator output.}
\item
  \emph{\textbf{External Assembly Arm:} two stacked Stewart Platforms
  external to the SRU able to pass daughter SRUs to adjacent SRUs till
  the daughters can be placed on the die surface.}
\item
  \emph{\textbf{Control:} Broadcast architecture---6 contact pillars per
  SRU (Ground, V+, S1, S2, D1, D2) at \textbf{100 MHz} for the data
  lines. All ON SRUs execute identical instructions in lockstep (SIMD).}
\item
  \emph{\textbf{SIMD architecture:} Single Instruction stream, Multiple
  Data stream. Each SRU is either ON or OFF. SRUs that are ON decode the
  instruction broadcast. SRUs that are OFF continue to execute selection
  instructions but do not execute drive instructions. SRUs can be turned
  ON or OFF in response to various conditions.}
\item
  \emph{\textbf{Actuation:} 4 differential electrostatic comb drives
  (0.19 V, h-BN dielectric, 24 nm shuttle throw) \(\rightarrow\) 12:1
  transmissions (2 nm output throw, approximately 1 nN available force)
  \(\rightarrow\) binary Bowden
  cables \(\rightarrow\) mechanical demux \(\rightarrow\) \(\sim\)60 output pairs (120
  cables) driving all SRU degrees of freedom.}
\item
  \emph{\textbf{Wires:} (4,4) carbon nanotubes.}
\item
  \emph{\textbf{H\(_{2}\) generation:} Platinum catalysis to generate
  H\(_{2}\) from HAbst-H(GeRad).}
  See Section~\ref{using-platinum-to-generate-h2-gas}.
\item
  \emph{\textbf{Replication:} \(\sim\)28 hour cycle, 1,000
  atoms/sec build rate. Daughter SRU extruded through a sliding seal,
  then placed on die via External Assembly Arm (EAA).}
\item
  \emph{\textbf{Scale:}} 125 \emph{PC boards \(\times\) 576 ICs \(\times\)} 805,306,368
  \emph{SRU sites/die = 57,982,058,496,000 \(\approx\) 58T}
\item
  \emph{\textbf{Actuation power budget:} 58 kW.}
\item
  \emph{\textbf{First-order electrical dissipation, including
  non-recovering capacitive switching losses:} approximately 157 kW.}
\item
  \emph{\textbf{Estimated total electrical input including
  refrigeration:} approximately 325 kW.}
\end{itemize}

\subsection{Risks and Mitigation
Strategies}\label{risks-and-mitigation-strategies}

Table~\ref{tab:baseline-risks-mitigations} summarizes baseline design risks and corresponding mitigations.

\hypertarget{tab:013-riskmitigation-s-1sliding-seal-leakage-during-daughter-extrusion-feedsto}{}
\begin{longtable}[]{@{}
  >{\raggedright\arraybackslash}p{(\linewidth - 4\tabcolsep - 2\arrayrulewidth) * \real{0.0360}}|
  >{\raggedright\arraybackslash}p{(\linewidth - 4\tabcolsep - 2\arrayrulewidth) * \real{0.3621}}|
  >{\raggedright\arraybackslash}p{(\linewidth - 4\tabcolsep - 2\arrayrulewidth) * \real{0.6019}}@{}}
\caption{Baseline design risks and corresponding mitigations.}
\label{tab:baseline-risks-mitigations}\\\hline
\bfseries \begin{minipage}[b]{\linewidth}\raggedright
\end{minipage} & \begin{minipage}[b]{\linewidth}\raggedright
\emph{\shadecell{LightGray}{\raggedright{}\textbf{Risk}}}
\end{minipage} & \begin{minipage}[b]{\linewidth}\raggedright
\emph{\shadecell{LightGray}{\raggedright{}\textbf{Mitigation(s)}}}
\end{minipage} \\\hline
\endfirsthead
\multicolumn{3}{c}{Table \thetable\ (continued)}\\\hline
\bfseries \begin{minipage}[b]{\linewidth}\raggedright
\end{minipage} & \begin{minipage}[b]{\linewidth}\raggedright
\emph{\shadecell{LightGray}{\raggedright{}\textbf{Risk}}}
\end{minipage} & \begin{minipage}[b]{\linewidth}\raggedright
\emph{\shadecell{LightGray}{\raggedright{}\textbf{Mitigation(s)}}}
\end{minipage} \\\hline
\endhead
\endlastfoot
\emph{1} & \emph{\textbf{Sliding seal leakage} during daughter extrusion
--- feedstock enters vacuum interior} &
\begin{minipage}[t]{\linewidth}\raggedright
\begin{enumerate}
\def\labelenumi{\arabic{enumi}.}
\item
  \emph{Cycle die between feedstock \& vacuum;}
\item
  \emph{Multi-stage seals with inter-stage pumps;}
\item
  \emph{Pressurized inert gas (He) inside SRU;}
\item
  \emph{"Flooded SRU" with only the fabricator in vacuum behind an
  airlock;}
\item
  \emph{Nanofluidic channels in die, die surface in vacuum.}
\end{enumerate}
\end{minipage} \\\hline
\emph{2} & \emph{\textbf{Waste disposal} --- binding sites may fail to
reject vented H\(_{2}\), C\(_{2}\)H\(_{2}\), N\(_{2}\), CO\(_{2}\), or C\(_{4}\)H\(_{12}\)Si during feedstock ingestion}
& \begin{minipage}[t]{\linewidth}\raggedright
\begin{enumerate}
\def\labelenumi{\arabic{enumi}.}
\item
  \emph{Use a multi-stage cascade, or test each putative feedstock
  molecule individually using, for example, \hyperref[glossary:half-site-closure-test]{half-site closure} or
  \hyperref[glossary:half-site-opening-test]{half-site opening tests}, to achieve the desired reliability} (see
  \hyperref[binding-site-leakage]{Binding site leakage (Section~\ref*{binding-site-leakage})});
\item
  \emph{Package waste gas in \hyperref[glossary:buckyball]{buckyballs} (e.g., C\(_{26460}\)
  holding \(\sim\)30,000 H\(_{2}\); see
  \hyperref[buckyballs-as-a-storage-method-for-hydrogen-gas]{Buckyballs
  as a storage method for hydrogen gas (Section~\ref*{buckyballs-as-a-storage-method-for-hydrogen-gas})});}
\item
  \emph{store gas internally and vent in batch after daughter is
  complete.}
\end{enumerate}
\end{minipage} \\\hline
\emph{3} & \emph{\textbf{Platinum catalyst} --- Generation of H\(_{2}\) gas
using a platinum catalyst might not work.} & \emph{Use AzAdam
electrochemistry (see \hyperref[generating-h2-using-azadam]{Generating
H\(_{2}\) using AzAdam (Section~\ref*{generating-h2-using-azadam})}).} \\\hline
\emph{4} & \emph{\textbf{(4,4) nanotube stability} --- unpassivated
segments might not be stable or fusible} & \emph{Use other nanotube
chiralities or an entirely different design for nanowires.} \\\hline
\emph{5} & \emph{\textbf{Rotary motion gear down} --- worm gear baseline
may not meet requirements} & \begin{minipage}[t]{\linewidth}\raggedright
\begin{enumerate}
\def\labelenumi{\arabic{enumi}.}
\item
  \emph{\hyperref[glossary:split-ring-compound-planetary-gear]{Split-ring compound planetary gear};}
\item
  \emph{reversed \hyperref[glossary:harmonic-drive]{harmonic drive};}
\item
  \emph{dual-indexer gear drive.}
\end{enumerate}
\end{minipage} \\\hline
\emph{6} & \emph{\textbf{Operating temperature too high} (210 K) ---
positional uncertainty or marginal reaction reliability blocks
mechanosynthesis} & \begin{minipage}[t]{\linewidth}\raggedright
\begin{enumerate}
\def\labelenumi{\arabic{enumi}.}
\item
  \emph{Thermal cycling: enlarge SRU to hold all feedstock internally at
  210 K, then (1) ingest all the feedstock required to build one SRU at
  210 K, (2) cool to temperature required for mechanosynthesis, (3)
  build the daughter, and finally (4) rewarm to 210 K before ingesting
  feedstock for the next SRU replication
  cycle.}
\item
  \emph{Use feedstock substances that are liquids or gases at lower temperatures.
  Use ethylene, germane, diborane, silane, N\(_{2}\), and drop oxygen.
  A compatible platinum source would also be required; a suitable
  precursor and its solubility and stability at the selected operating
  temperature remain to be established.}
\end{enumerate}
\end{minipage} \\\hline
\emph{7} & \emph{\textbf{Daughter power before die attachment} ---
a 6-conductor umbilical from an adjacent already-connected SRU doesn't work.}
& \begin{minipage}[t]{\linewidth}\raggedright
\begin{enumerate}
\def\labelenumi{\arabic{enumi}.}
\item
  \emph{Use a chemical or mechanical battery, ejectable after use.}
\item
  \emph{Attach unpowered daughter to die.}
\end{enumerate}
\end{minipage} \\\hline
\emph{8} & \emph{\textbf{Extrusion mechanism} --- screw-based extrusion
may be insufficient} & \begin{minipage}[t]{\linewidth}\raggedright
\begin{enumerate}
\def\labelenumi{\arabic{enumi}.}
\item
  \emph{Staggered-peg mechanism (pegs in shell holes, spring-driven);}
\item
  \emph{MacArthur mechanism (knobbed rods with locking/unlocking
  cycle---fully reversible, no "snaps").}
\end{enumerate}
\end{minipage} \\\hline
\emph{9} & \emph{\textbf{Mechanosynthetic error rate} too high for
1,000-atom blocks} & \emph{Simple Closed Loop Mechanosynthesis:
test-and-repeat within the broadcast paradigm (exponential reliability
improvement with logarithmic overhead). Airlock for ejecting rejected
blocks if waste volume is insufficient. Temperature reduction to lower
error rates.} \\\hline
\emph{10} & \emph{\textbf{Build rate too low} --- the actual operations at a
100 MHz clock rate take much longer than expected.} & \emph{Allow
replication time to take significantly longer than
10\(^{5}\) seconds. Increase clock speed to more than
100 MHz. Decrease number of clock cycles to add an atom to a build site.
Increase the number of data lines from four to six or more. See
\hyperref[_Build_rate_and_1]{Build rate and replication time of an
SRU (Section~\ref*{_Build_rate_and_1})}.} \\\hline
\end{longtable}

Several items have been assumed but should be further analyzed.

\subsubsection{Baseline metabolism}\label{baseline-metabolism}

While Freitas and Merkle \cite{REF009} provide a metabolism that achieves
quantitative closure for H, C, and Ge, including how to regenerate all
the tools they proposed starting from those selfsame tools, and while
there is a body of both theoretical and experimental evidence supporting
the feasibility of mechanosynthesis \cite{REF008,REF035,REF036,REF044,REF057,REF059,REF060,REF062,REF063,REF072,REF086,REF090,REF091,REF092,REF094,REF095,REF096,REF103,REF110,REF146,REF147}, there has been no analysis of a complete set of
mechanosynthetic reactions for the eight element baseline palette.
What's needed is

\begin{enumerate}
\def\labelenumi{\arabic{enumi}.}
\item
  A complete description of the baseline toolset.
\item
  Reaction sequences that recharge all tools in the baseline toolset
  starting from the baseline feedstock molecules.
\item
  Reaction sequences that build every tool starting with the baseline
  tools.
\item
  A description of baseline AP Blocks.
\item
  Reaction sequences that build a reasonable subset of baseline AP
  Blocks. This provides evidence supporting the claim that this toolset
  can make ``most'' baseline AP Blocks.
\item
  Verification of all reaction sequences using a credible level of
  theory (DFT with a good basis set, or better).
\end{enumerate}

Items 2 and 3 must jointly achieve quantitative closure. A set of reaction sequences that gradually exhausts any critical resource (other than the feedstock molecules) does not exhibit quantitative closure.

Developing and verifying the baseline metabolism computationally will
require a significant amount of work. This effort could begin now, as it
does not require experimental capabilities.

\subsubsection{Positional compliance
budget}\label{positional-compliance-budget}

Computational work on a compliance budget can begin now. It should
combine all sources of compliance in tool-tip positioning to estimate
positional uncertainty at 210 K. A
similar compliance budget for the internal assembly arm and the external
assembly arm is also needed.

\subsubsection{Strut design}\label{strut-design}

A significant component of the compliance budgets depends on the
atomically precise design of the Stewart platforms. The ideal strut-stiffness estimate and the derated design assumption
(Section~\ref{impact-on-axial-stiffness-of-using-ap-blocks-for-struts})
indicate the magnitude but do not provide the actual stiffness of a
specific atomically precise design. Again, work on the design and analysis of an
atomically precise strut can begin now.

\subsubsection{Comb drive force}\label{comb-drive-force}

The baseline assumes that a one nN force delivered by each of the four
differential comb drives will be adequate. The actual force depends on
the details of the driven molecular machinery. In the absence of a
detailed design, a ``best estimate'' was used based on experience
designing molecular mechanical computers. Further analysis is needed,
preferably based on a full atomically precise design of the relevant
molecular machinery.

\subsubsection{Feedstock mutual
solubility}\label{feedstock-mutual-solubility}

A more detailed analysis of the mutual solubility of the proposed
feedstock components is needed. A best guess about the elemental composition of the
SRU would allow an estimate of the ratios of the feedstock molecules in
the feedstock solution. The mutual solubility of the components could
then be more carefully evaluated.

\clearpage
\section{Risk Mitigations}\label{risk-mitigations}

\subsection{Self-alignment of the SRU in
6DOF}\label{self-alignment-of-the-sru-in-6dof}

\begin{figure}[htbp]
  \centering
  \hypertarget{fig:197-picture-1}{}%
  \includegraphics[width=3.2292in,height=0.72\textheight,keepaspectratio]{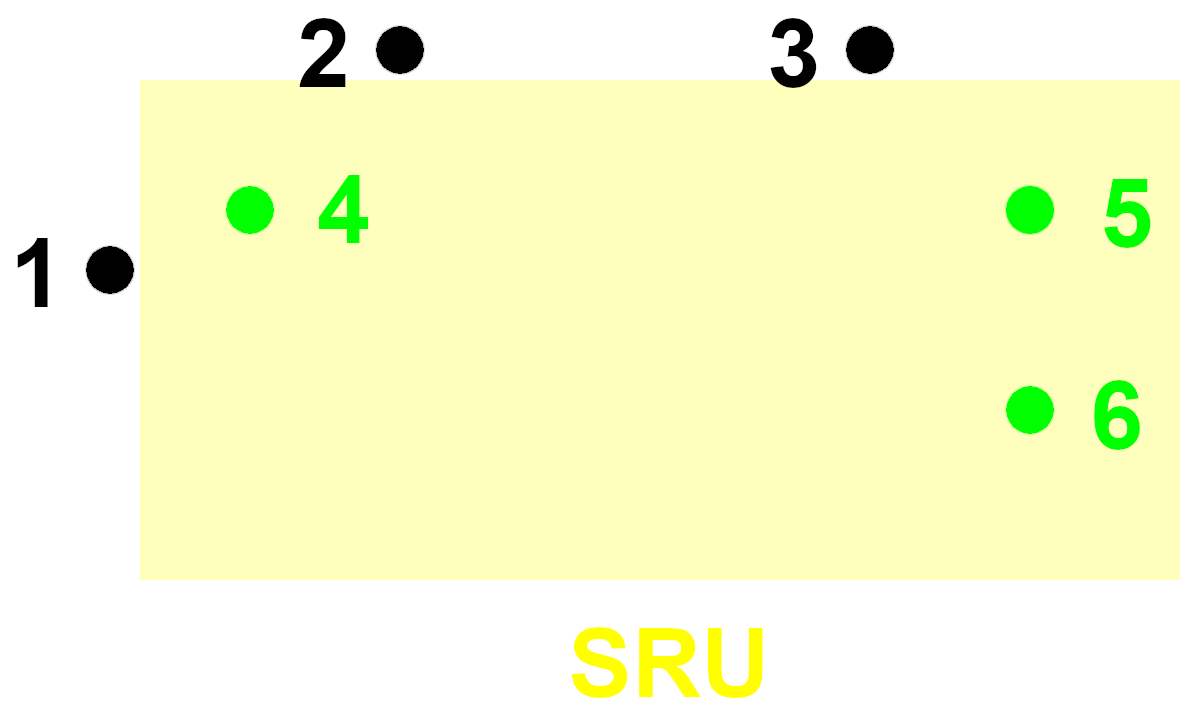}
  \caption{Six-contact arrangement for self-alignment of an SRU on the die.}
  \label{fig:six-contact-arrangement-for-self-alignment-of-an-sru-on-the-die}
\end{figure}

If we want to self-align the SRU with features on the silicon surface,
that is, we want to adjust its position in six degrees of freedom, then
six contact points should suffice. If the six contact points are on some
form of pillar, whether electrically active or not, the semiconductor
fabrication process can provide some degree of control over the pillar
location and the pillar height. Ignoring, for the moment, the issue of
electrical conductivity and focusing purely on 6DOF positional control,
there are many ways of distributing the six contact points. We
illustrate one example (Figure~\ref{fig:six-contact-arrangement-for-self-alignment-of-an-sru-on-the-die}).

The SRU, shown in yellow, sits atop three short green pillars, 4, 5 and
6, and is in contact with three tall pillars, 1, 2, and 3. If the SRU is
pushed into the page (-Z), as well as left (-X) and up (Y), then it will
contact all six pillars, the black pillars on their sides and the green
pillars on their tops. Adjusting the height of pillar 4 controls the
roll. Adjusting the height of pillar 6 adjusts the pitch. Adjusting the
height of all three green pillars adjusts the Z position. Adjusting the
position of pillar 2 adjusts the yaw. Adjusting both pillars 2 and 3
adjusts the Y position. Adjusting the position of pillar 1 adjusts the X
position.

The fabrication process will define the position and variance of these
six contact points. If the positional control provided by this approach
is insufficient, it would be possible for the SRU to use six screws to
control the six contact points with greater precision. That is, six
small pads would be pushed out of the SRU surface at the six contact
points, these pads being mounted on the end of a screw that would allow
their position to be adjusted with respect to the SRU surface.
Such fine adjustment would require reference points more accurate than
those provided by fabrication on the silicon surface; an adjacent SRU
might provide them.

Such fine control over SRU position may not be needed, but could be
investigated for risk mitigation should the need arise.

\subsection{Generating \texorpdfstring{H\(_{2}\)}{H2} using
AzAdam}\label{generating-h2-using-azadam}

Our feedstock is generally richer in H than the products being
manufactured, so we must dispose of the excess hydrogen. The risk
mitigation strategy described here is to generate H\(_{2}\) using an
electrochemical extension to mechanosynthesis that is based on AzAdam
tools and is compatible with our baseline architecture. These tools incorporate a
nitrogen atom at the adamantane bridgehead. Excess H\(_{2}\) would then be
directly vented from the SRU.

Electrochemistry offers a conceptually simple proposal for generating
H\(_{2}\).
It requires that we pursue one
of the following options:

\begin{quote}
(1) Select a voltage for V+ compatible with both electrochemical
generation of H\(_{2}\) and operation of the electrostatic differential comb
drives, or

(2) Introduce a seventh and possibly an eighth contact pillar for the
positive and negative voltages required for the electrochemical
production of H\(_{2}\) or

(3) Boost V+ to internal voltages sufficient for electrochemical
production of H\(_{2}\) or

(4) Something else.
\end{quote}

For this mitigation strategy, we assume we use conventional voltage
boosting methods coupled with an elementary \hyperref[glossary:ems]{electromechanosynthetic}
reaction utilizing AzAdam. The core reaction has been validated
computationally (see discussion below).

\subsubsection{Hydrogen donation with
AzAdam-H+}\label{hydrogen-donation-with-azadam-h}

While GeRad-H can effectively donate a hydrogen in many cases, there are
cases where it is not effective. In particular, in this section we
discuss the generation of H\(_{2}\) gas via mechanosynthesis. Unfortunately,
the reaction

\begin{equation}
\text{GeRad-H} + \text{H-GeRad} \rightarrow \text{GeRad} + \text{H}_{2}  + \text{GeRad}
\end{equation}

is both endoergic and has a barrier. However, the reaction

\begin{equation}
\begin{aligned}
&\text{e}^{-} + \text{AzAdam-H}^{+} + \text{H-GeRad}  \\
&\rightarrow \text{AzAdam-H} + \text{H-GeRad}  \\
&\rightarrow \text{AzAdam} + \text{H}_{2}  + \text{GeRad}
\end{aligned}
\end{equation}

is exoergic.

Even more exoergic would be

\begin{equation}
\begin{aligned}
&2\,\text{e}^{-} + \text{AzAdam-H}^{+} + \text{H-AzAdam}^{+}  \\
&\rightarrow \text{AzAdam-H} + \text{H-AzAdam}  \\
&\rightarrow 2\,\text{AzAdam} + \text{H}_{2}
\end{aligned}
\label{eq:azadam-hydrogen-release}
\end{equation}

\begin{figure}[htbp]
  \centering
  \hypertarget{fig:198-picture-11}{}%
  \includegraphics[width=1.4014in,height=0.72\textheight,keepaspectratio]{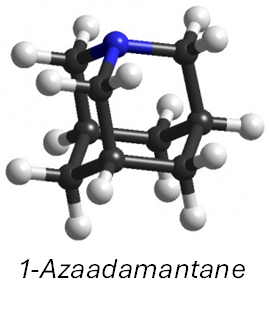}
  \caption{1-Azaadamantane active tip of the AzAdam tool used for hydrogen donation.}
  \label{fig:azadam-tip-hydrogen-donation}
\end{figure}

This reaction should not only be strongly exoergic but should also have
no barrier. Figure~\ref{fig:azadam-tip-hydrogen-donation} shows the AzAdam tool tip used for hydrogen donation.

Calculations
by Damian Allis (2013) show that the electromechanosynthetic (EMS)
reaction

\begin{equation}
\text{GeRad-H} + \text{AzAdam}^{+} \rightarrow \text{GeRad} + \text{AzAdam-H}^{+}
\label{eq:gerad-azadam-h-transfer}
\end{equation}

favors the production of AzAdam-H+ by 44 zJ (0.27393 eV) with a barrier
of \(\sim\)16 zJ (0.1 eV).

Donation of H from HAbst-H(GeRad) to AzAdam+ should be more favorable
energetically than donation from GeRad-H by 181 zJ (see Table~\ref{tab:donation-energies}).
Therefore, the reaction

\begin{equation}
\text{HAbst-H(GeRad)} + \text{AzAdam}^{+} \rightarrow \text{HAbst-GeRad} + \text{AzAdam-H}^{+}
\label{eq:habst-azadam-h-transfer}
\end{equation}

should be energetically favorable by 44 zJ + 181 zJ = 225 zJ.

\subsubsection{Ionizing AzAdam}\label{ionizing-azadam}

To donate H from either GeRad-H or HAbst-H(GeRad), we must first ionize
AzAdam to produce AzAdam+.

The ionization potential of 1-Azaadamantane is 1,272 zJ (7.94 eV)
\cite{REF023}. The baseline operating voltage of the SRU is 0.19 V. By
boosting the operating voltage using standard methods \cite{REF026}, we
can generate the voltage needed to ionize AzAdam and implement the
electromechanosynthetic reaction

\begin{equation}
\text{AzAdam} \rightarrow \text{AzAdam}^{+} + \text{e}^{-}
\label{eq:azadam-ionization}
\end{equation}

thereby producing the required charge state on the nitrogen.

\subsubsection{AzAdam+ on diamond}\label{azadam-on-diamond}

AzAdam+ bonded to an otherwise perfect diamond support is expected to
behave as a localized, deep, nitrogen-centered surface redox state
rather than as a shallow donor whose charge delocalizes into the diamond
bulk. Migration of the positive charge into the diamond would require
formation of a bulk or surface hole state, or transfer involving some
other defect/dopant level, and is therefore not expected in ideal
insulating diamond. Quantitative confirmation is needed using, for
example, a charged slab or embedded-cluster DFT calculation of the
AzAdam/AzAdam+ 0/+ transition level relative to the diamond band edges.

\subsubsection{Mechanosynthetic generation of
\texorpdfstring{H\(_{2}\)}{H2}}\label{mechanosynthetic-generation-of-h2}

A theoretically supported path for generating H\(_{2}\) within the context of
the current SRU architecture is to use electrochemistry. What does it
mean to carry out an electrochemical reaction in the context of
mechanosynthesis? To answer this question, we consider the AzAdam tool.
See \hyperref[hydrogen-donation-with-azadam-h]{Hydrogen donation with AzAdam-H+ (Section~\ref*{hydrogen-donation-with-azadam-h})}.

\begin{figure}[htbp]
  \centering
  \hypertarget{fig:199-group-4}{}%
  \includegraphics[width=1.3986in, keepaspectratio,height=0.72\textheight,keepaspectratio]{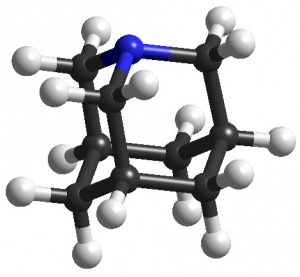}
  \caption{1-Azaadamantane active tip of the AzAdam tool, illustrating its molecular structure.}
  \label{fig:1-azaadamantane-active-tip-of-the-azadam-tool}
\end{figure}

The
AzAdam tool is a molecular tool much like the other molecular tools that
have been proposed: GeRad, HAbst, and the like. Unlike the other tools,
its active tip involves a nitrogen atom. The active tip of the AzAdam
tool is 1-Azaadamantane, shown in Figure~\ref{fig:1-azaadamantane-active-tip-of-the-azadam-tool}.

Nitrogen participates in many reactions in both its neutral state and in
its ionized +1 state. Removing an electron from ammonia produces a radical cation, 
which can combine with a hydrogen atom to form ammonium. 
AzAdam follows an analogous sequence. This reaction is written:

\begin{equation}
\mathrm{NH}_{3}^{\bullet+}  + \mathrm{H}^{\bullet} \rightleftharpoons \mathrm{NH}_{4}^{+}
\end{equation}

For purposes of mechanosynthesis we're going to consider the following
states of the AzAdam tool:

\begin{center}
AzAdam
\end{center}

\begin{center}
AzAdam+
\end{center}

\begin{center}
AzAdam-H+ (stable)
\end{center}

\begin{center}
AzAdam-H (unstable, releases H)
\end{center}

We can convert from AzAdam to AzAdam+ by removing an electron as in Eq.~\eqref{eq:azadam-ionization}. We can then donate a hydrogen from HAbst-H(GeRad) to AzAdam+ using Eq.~\eqref{eq:habst-azadam-h-transfer}.

The stable AzAdam-H+ can then be converted to AzAdam + H\(\bullet\) by adding an
electron in a second electromechanosynthetic reaction:

\begin{equation}
\begin{aligned}
\text{AzAdam-H}^{+} + \text{e}^{-} &\rightarrow \text{AzAdam-H} \\
&\rightarrow \text{AzAdam} + \text{H}^{\bullet}
\end{aligned}
\label{eq:azadam-neutral-h-release}
\end{equation}

It is essential that AzAdam+ and AzAdam-H+ be stable in vacuum. If a
stray electron tunneled to the tip and neutralized the positive charge,
the tools would fail to work. Fortunately, the AzAdam tip is mounted on
a larger diamond pyramid. Diamond is an insulator, so by enlarging the
diamond pyramid on which the AzAdam tip is mounted we can provide
whatever insulation might be required to prevent a stray electron from
tunneling to the tip. Further, there are no ``stray electrons'' in a
eutactic structure, only electrons that are present by design. It will
still be necessary to prevent tunneling from any electron that, by design, is
present within tunneling distance of the tip.

We should be able to design a molecular tool that will keep both AzAdam+
and AzAdam-H+ stable in the context of an SRU once they have been
created.

To create AzAdam+ we must remove an electron from AzAdam: we must ionize
it. Before we do this, we must know its ionization potential.

\paragraph{The required voltage}\label{the-required-voltage}

The ionization potential of NH\(_{3}\) is 1,631 zJ (10.18 eV). The ionization
potential of 1-Azaadamantane is 1,272 zJ (7.94 eV) \cite{REF023}. The
work function of a carbon SWNT is \(\sim\)801 zJ (5 eV)
\cite{REF109}. This suggests that charging a hemispherically capped
carbon (4,4) nanotube to +4 V might be sufficient to ionize an AzAdam to
AzAdam\(^{+}\). That is, an electron would prefer to move to
the +4 V nanotube by 641 zJ (4 eV) because of its +4 V electric potential,
plus an additional \(\sim\)801 zJ (5 eV) from the work function,
giving a 1442 zJ (9 eV) total bias. This should overcome the 1,272 zJ
(7.94 eV) ionization potential. On this simplified energy-level
estimate, the electron transfer is energetically favorable by
approximately 170 zJ (1.1 eV). A detailed calculation must include the
finite probe geometry, probe charging energy, image-charge effects,
local electric field, molecular orientation, separation, and
electron-transfer rate. Regardless of the specific value, the use of
voltage boosting (Section~\ref{voltage-boosting}) should be able to provide sufficient
voltage to ionize an AzAdam molecular tool.

\paragraph{Donating H to AzAdam+}\label{donating-h-to-azadam}

Assuming we can create an AzAdam+, we must now add a hydrogen atom to
it.

\begin{figure}[htbp]
  \centering
  \hypertarget{fig:200-picture-6}{}%
  \includegraphics[width=5.2432in,height=0.72\textheight,keepaspectratio]{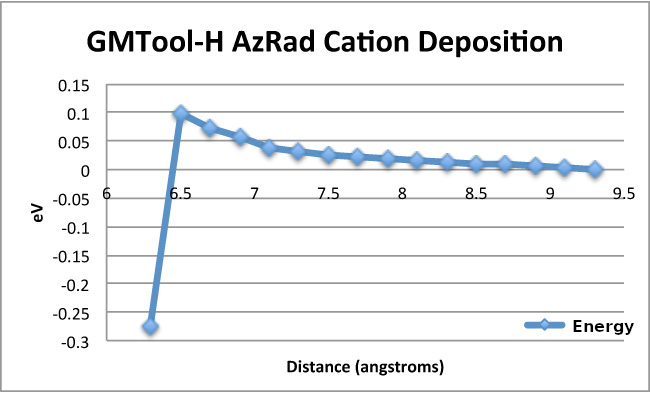}
  \caption{Calculated energy profile for hydrogen donation to AzAdam+.
    Energy (vertical axis, eV) is plotted against the approach distance of GeRad-H
    toward AzAdam+ (horizontal axis, angstroms).
    Calculation by Damian Allis, March 13, 2013.}
  \label{fig:azadam-hydrogen-donation-energy-profile}
\end{figure}

\begin{figure}[htbp]
  \centering
  \hypertarget{fig:201-picture-5}{}%
  \includegraphics[width=3.875in,height=0.72\textheight,keepaspectratio]{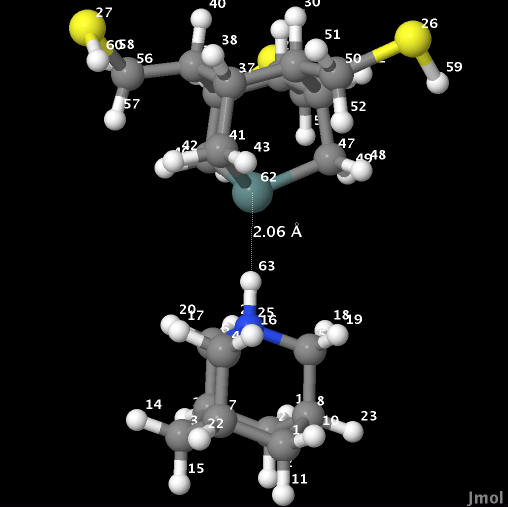}
  \caption{Molecular geometry for hydrogen donation to AzAdam+.
    Calculation by Damian Allis, March 13, 2013.}
  \label{fig:azadam-hydrogen-donation-geometry}
\end{figure}

Calculations by Damian Allis (Mar 13 2013) show that the 
mechanosynthetic reaction in Eq.~\eqref{eq:gerad-azadam-h-transfer} 
favors the production of AzAdam-H+ by 44 zJ (0.27393 eV) with a barrier
of \(\sim\)16 zJ (0.1 eV)
(Figure~\ref{fig:azadam-hydrogen-donation-energy-profile}). At 210 K (the baseline
operating temperature for the SRU), \(k_B T\) is 2.9 zJ (where
\(k_B\) is Boltzmann's constant, \(1.380\,649 \times 10^{-23}\,\mathrm{J\,K^{-1}}\)). The exoergicity is approximately \(44/2.9\approx15\) times \(k_B T\), implying the probability that the hydrogen would be found on the GeRad rather than
the AzAdam+ would be less than one in three million. The molecular
geometry is shown in Figure~\ref{fig:azadam-hydrogen-donation-geometry}.

The BDE of GeRad-H is \(\sim\)610 zJ and that of HAbst-H(GeRad)
is \(\sim\)429 zJ (see
\hyperref[hydrogen-donation-and-gerad-h]{Hydrogen donation and
GeRad-H (Section~\ref*{hydrogen-donation-and-gerad-h})}). If we donate an H from HAbst-H(GeRad) that should be 181 zJ
more favorable than a donation from GeRad-H.

Therefore, future research should consider the reaction in Eq.~\eqref{eq:habst-azadam-h-transfer}.

\paragraph{Releasing H from
AzAdam-H+}\label{releasing-h-from-azadam-h}

AzAdam-H\(^{+}\) should be stable in vacuum and can readily
be converted to AzAdam-H by the addition of an electron. AzAdam-H is the
neutral species and does not form a bond to the hydrogen, despite the
reactivity of atomic hydrogen. This has obvious utility in any situation
where the selective addition of a single hydrogen might be useful, but
where there might otherwise be a barrier to the addition. This would be
useful when donating H to Ge, as in one reaction required in
\cite{REF009}.

AzAdam-H\(^{+}\) could be positioned opposite a second
GeRad-H and, with the addition of an electron via a suitable negative
probe, the following electrochemical reaction should take place:

\begin{equation}
\text{AzAdam-H}^{+} + \text{H-GeRad} + \text{e}^{-} \rightarrow \text{AzAdam} + \text{H}_{2}  + \text{GeRad}
\end{equation}

As the formation of H-H yields 724 zJ, while breaking the GeRad-H bond
costs only 610 zJ, there is 114 zJ favoring the reaction (assuming the
neutral AzAdam-H bond has negligible strength).

The two-AzAdam hydrogen-release reaction in Eq.~\eqref{eq:azadam-hydrogen-release} would have the entire 724 zJ of the H-H bond driving it forwards.
This requires the donation of two electrons.

Summary: By extending our mechanosynthetic framework to include
electrochemistry, we should be able to generate one H\(_{2}\) gas molecule from
two GeRad-H molecular tools. The particular mechanosynthetic reactions
proposed require the use of nitrogen. This implies a requirement for the
ingestion and metabolism of a nitrogen-bearing feedstock in our baseline
proposal.

\subsubsection{Electrochemistry
infrastructure}\label{electrochemistry-infrastructure}

These three mechanosynthetic reactions, when used in sequence, should be
able to synthesize H\(_{2}\):

\begin{enumerate}
\def\labelenumi{\arabic{enumi})}
\item
  \(\text{AzAdam} \rightarrow \text{AzAdam}^{+} + \text{e}^{-}\)
  (electrochemical with positive probe)
\item
  \(\text{AzAdam}^{+} + \text{H-GeRad} \rightarrow
  \text{AzAdam-H}^{+} + \text{GeRad}\) (no probe)
\item
  \(\text{AzAdam-H}^{+} + \text{H-GeRad} + \text{e}^{-}
  \rightarrow \text{AzAdam} + \text{H}_2 + \text{GeRad}\) (electrochemical with negative
  probe)

  \begin{enumerate}
  \def\labelenumii{\alph{enumii}.}
  \item
    Alternative reaction:\\
    \(2\,\text{AzAdam-H}^{+} + 2\,\text{e}^{-} \rightarrow
    2\,\text{AzAdam} + \text{H}_2\) (electrochemical with negative probe)
  \end{enumerate}
\end{enumerate}

To use these electrochemical reactions we must first provide an
infrastructure capable of supporting them. That is, we must be able to
add and remove electrons as required.

One method would be to approach a mechanosynthetic tip with a charging
probe. For example, to remove an electron from an AzAdam tip, we might
approach it with a positively charged small diameter single-walled nanotube (SWNT) with a hemispherical \hyperref[glossary:glo-055]{fullerene} cap, such as a (4,4)
nanotube.

The voltage at the end of the charging probe must be measured with
respect to some reference voltage, such as the voltage in "free space"
surrounding the end of the probe. In our context, ``free space'' is the
volume within the SRU fabricator. To provide a reference voltage within
the SRU fabricator we might put it in a conductive enclosure made of
graphene and conductive nanotubes connected to ground. Ground is one of
the six contact pillars to which the SRU is connected. Openings in this
enclosure would be required in a few places but should not substantially
alter its ability to provide a ``free space'' reference voltage for the
mechanosynthetic reactions taking place within the volume of the SRU
fabricator.

\begin{figure}[htbp]
  \centering
  \hypertarget{fig:202-group-17}{}%
  \includegraphics[width=2.974in, keepaspectratio,height=0.72\textheight,keepaspectratio]{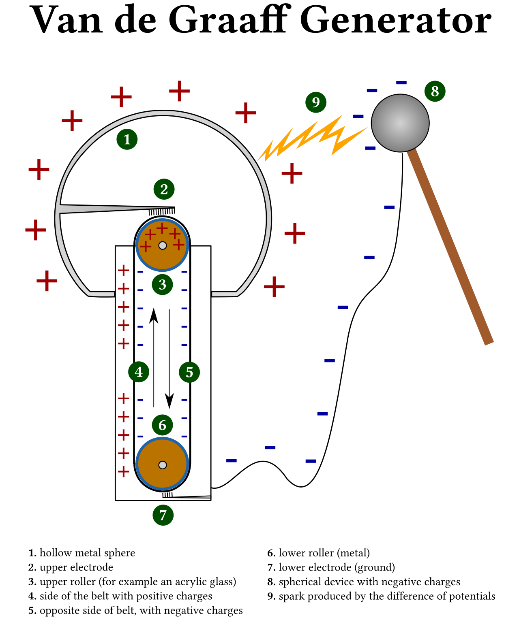}
  \caption{Van de Graaff generator illustrating an electric potential inside a
    conducting enclosure. Raster reproduction of
    \href{https://commons.wikimedia.org/wiki/File:Van_de_Graaff_Generator.svg}{Omphalosskeptic’s diagram},
    after Dake and Gonfer00, licensed under
    \href{https://creativecommons.org/licenses/by-sa/3.0/}{CC BY-SA 3.0}.}
  \label{fig:van-de-graaff-enclosure}
\end{figure}

A typical Van de Graaff generator is a conductive metallic sphere with an
opening to allow entry of charge on a belt. The free space voltage
within the sphere is very close to the voltage of the metallic sphere
itself, even though there is a hole in the metallic sphere (Figure~\ref{fig:van-de-graaff-enclosure}).

Another example of an enclosure that provides a voltage in free space
within its volume might be the (20,20) carbon SWNT used as the gate in
the molecular Field Effect Transistor (mFET) in \cite{REF016}. This
enclosure is a cylinder that is 4.7 nm long and 2.8 nm in diameter.
Despite the open ends of this cylindrical ``enclosure'', the spatial
region near the center of the cylinder should have a free space voltage
that is a close enough approximation to the gate voltage to allow this
mFET to function.

In a similar fashion, even though our conductive enclosure embedded in
the walls of the SRU fabricator has openings to allow access to the
charging probes that provide positive and negative voltages for
electrochemical reactions, it should be sufficient to provide a
reference voltage when we remove a single electron from our AzAdam
molecular tool tip and when we add a single electron to our AzAdam-H+
molecular tool tip.

Our electrochemical infrastructure therefore consists primarily of the following:

\begin{enumerate}
\def\labelenumi{\arabic{enumi})}
\item
  A conductive enclosure surrounding the SRU fabricator;
\item
  Two charged probes, one positive and one negative, that enter through
  openings in the conductive enclosure, and which donate and abstract
  individual electrons, as needed, to specific mechanosynthetic
  reactions. As carbon SWNTs have a work function of \(\sim\)801
  zJ (5 eV) \cite{REF109}, it would be advantageous to use them for the
  positive probe which removes electrons. For the same reason, it would
  be disadvantageous to use them for the negative probe. The use of an
  ohmic contact to a diamond probe which had nitrogen-terminated \((111)\)
  faces and one hydrogenated face through which electrons could be
  donated is one possibility that might be considered. The hydrogenated
  diamond \((111)\) surface has a negative electron affinity, which would be
  helpful in donating electrons, while the nitrogen terminated \((111)\)
  surface is expected to have a positive electron affinity, which would
  be helpful in preventing electrons from departing the diamond probe at
  random undesired locations.
\item
  A voltage-boost subsystem (described below) providing the positive and
  negative voltages needed for the two probes.
\end{enumerate}

\subsubsection{Voltage boosting}\label{voltage-boosting}

Having once placed our SRU fabricator in a conductive enclosure tied to
ground, we must then boost the voltage of V+ to a suitable value to
allow the desired electrochemical reactions to proceed.

Voltage~boosting is the art of taking a direct-current (DC) source---say
a 3~V DC source---and stepping it up to a
higher, more useful level, such as the 12~V needed to drive a string of
white LEDs.

\begin{figure}[htbp]
  \centering
  \hypertarget{fig:203-in-the-gain-phase-the-capacitor-is-charged-to-vin}{}%
  \includegraphics[width=4.0in,height=0.72\textheight,keepaspectratio]{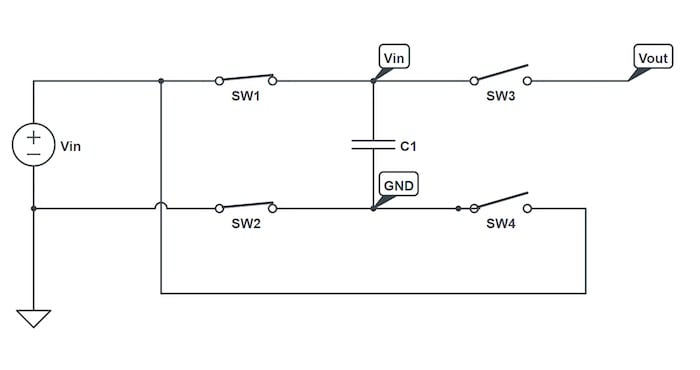}
  \caption{Charging phase of a switched-capacitor voltage booster.
    From \cite{REF026}.}
  \label{fig:gain-phase-of-a-switched-capacitor-voltage-booster}
\end{figure}

Compact voltage boosters can be made from a handful of capacitors in a
switched-capacitor \hyperref[glossary:charge-pump]{charge pump}. By rapidly re-wiring
between charging one (or more) capacitors and discharging them
in series, a charge pump can double,
triple, or even invert a supply, making it useful for on-chip tasks
like biasing AMOLED displays or driving GaN gate drivers \cite{REF026,REF027}.
The trade-off is that the output resistance rises with each
added stage, so efficiency fades as load current climbs
(Figure~\ref{fig:gain-phase-of-a-switched-capacitor-voltage-booster}).

\begin{figure}[htbp]
  \centering
  \hypertarget{fig:204-in-the-common-phase-the-capacitor-maintains-the-voltage-across-it-by-boo}{}%
  \includegraphics[width=4.0567in,height=0.72\textheight,keepaspectratio]{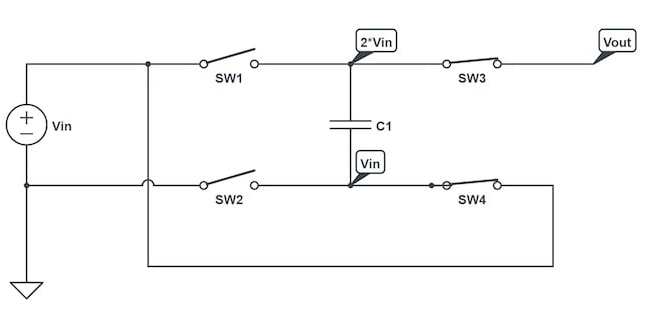}
  \caption{Series discharging phase of a switched-capacitor voltage booster.
    From \cite{REF026}.}
  \label{fig:common-phase-of-a-switched-capacitor-voltage-booster}
\end{figure}

Figure~\ref{fig:common-phase-of-a-switched-capacitor-voltage-booster} shows the common phase of a switched-capacitor voltage booster.

Voltage boosting is conceptually simple. A capacitor C1 has two
terminals. Referring to Figures~\ref{fig:gain-phase-of-a-switched-capacitor-voltage-booster}
and~\ref{fig:common-phase-of-a-switched-capacitor-voltage-booster}, we start
with SW1 and SW2 closed, while SW3 and SW4 are open.
Capacitor C1 is charged by Vin. Then, SW1 and SW2 are opened and SW3 and
SW4 are closed. Vin and C1 are now connected in series, and the voltage
across them is summed, effectively doubling the voltage of Vin.

This is the essence of voltage boosting. Charge a capacitor from an
input voltage, disconnect the capacitor, and then reconnect the
capacitor in series with the input voltage to provide a boosted output
voltage.

This process can be repeated in multiple stages, each stage providing an
additional voltage boost.

This process requires switches. Although a detailed design for a
P-channel mFET (molecular Field Effect Transistor) is available
\cite{REF016}, this approach, at least for now, has some drawbacks. Among
them are the lack of a similar design for an N-channel mFET, the need to
design circuits able to handle high voltages and minimize leakage
currents, and the greater design effort as compared with mechanical
switches. Unless the electronic circuit was driven by an electronic
controller of some sort, it could still only operate at the mechanical
speed of the mechanical drivers (the outputs of the demux) already used
in the SRU.

\begin{figure}[htbp]
  \centering
  \hypertarget{fig:205-picture-1}{}%
  \includegraphics[width=4.8906in,height=0.72\textheight,keepaspectratio]{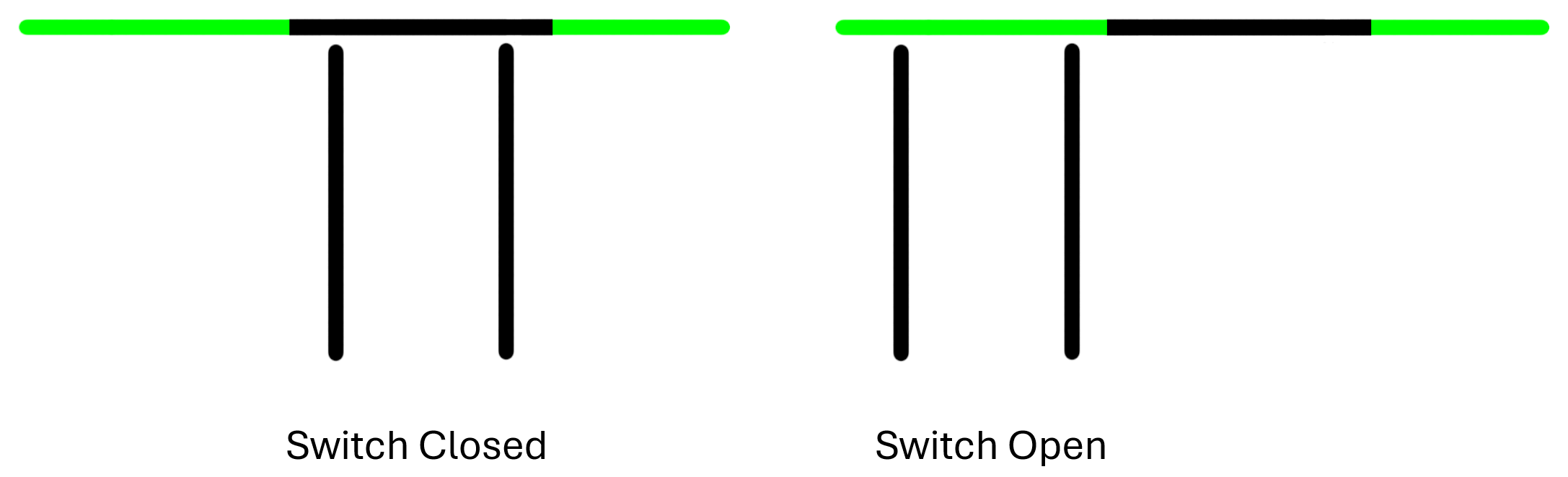}
  \caption{Closed and open states of a nanoscale switch for the voltage booster.
  Black is conductive, green is insulating.}
  \label{fig:voltage-booster-switch-states}
\end{figure}

A mechanical switch might be made from carbon nanotube wires, possibly
by sliding a length of wire
between two parallel wires, opening and closing the switch.
In Figure~\ref{fig:voltage-booster-switch-states},
the black lines are conductors, possibly (4,4) carbon SWNT,
while the green lines are insulators, possibly chirally matching h-BN.
Sliding the horizontal connecting wire back and forth opens and closes
the switch. While the geometry shown minimizes contact area between the
sliding wire and the switched wires, this is primarily for convenience
of this illustration. In 3D, other options that increase contact area
are available. One can imagine the vertical conductors are nanotubes
terminated with a 4-way planar connector large enough to surround the
horizontal conductor/insulator. Leakage current in an appropriately
designed switch falls exponentially with increasing separation
between the poles. A separation of a few nanometers is proposed.

\subsubsection{Sizing the voltage-boost
capacitors}\label{sizing-the-voltage-boost-capacitors}

To estimate the volume required for the voltage-boost capacitors, we
consider an idealized capacitor consisting of two square graphene
plates, each measuring 10 nm \(\times\) 10 nm, separated by 2 nm of vacuum. We
use its calculated capacitance and active volume as a reference for
scaling to the approximately 20 aF capacitance required by the
voltage-boost circuit.

\paragraph{Capacitance of a parallel-plate
capacitor}\label{capacitance-of-a-parallelplate-capacitor}

\begin{equation}
C = \frac{\epsilon_r\,\epsilon_0\,A}{d}.
\label{eq:notation-12-015}
\end{equation}

Here \(\epsilon_r=1\) for vacuum, \(\epsilon_0\approx8.85\times10^{-12}\,\mathrm{F}/\mathrm{m}\) (see \hyperref[physical-constants]{Physical Constants (Section~\ref*{physical-constants})}), \(A=(10\,\mathrm{nm})(10\,\mathrm{nm})=1.0\times10^{-16}\,\mathrm{m}^2\), and \(d=2\,\mathrm{nm}\). Thus,

\begin{equation}
C = \frac{(8.854\times10^{-12}\,\mathrm{F}/\mathrm{m})(1.0\times10^{-16}\,\mathrm{m}^2)}{2.0\times10^{-9}\,\mathrm{m}} \approx 4.4\times10^{-19}\,\mathrm{F} = 0.44\,\mathrm{aF}.
\label{eq:notation-12-016}
\end{equation}

A 10 nm \(\times\) 10 nm parallel-plate geometry with a 2 nm vacuum gap has a
calculated capacitance of approximately 0.44 aF. Capacitance and active
volume scale linearly with plate area when the plate separation is held
constant.

\paragraph{Capacitance of a wire}\label{capacitance-of-a-wire}

On-chip interconnect capacitance depends on metal layer, linewidth,
spacing, and surrounding conductors, but 0.2 fF/\(\mu\)m (0.2 aF/nm) is a
commonly used first-order estimate for dense, minimum-pitch metal wiring
\cite{REF130}.

\paragraph{Inductance of a wire}\label{inductance-of-a-wire}

We similarly use 1 nH/mm (\(\approx\)1 pH/\textmu{}m) as an order-of-magnitude
placeholder. The actual inductance and propagation velocity must be
calculated from the complete signal-and-return geometry \cite{REF133}.

\paragraph{Volume of a small
capacitor}\label{volume-of-a-small-capacitor}

A 10~nm \(\times\) 10~nm vacuum-gap parallel-plate capacitor with a 2~nm
plate separation, charged to 2~V, holds a classical charge of \(8.9 \times 10^{-19}\) C.

The active volume between the plates is 10 nm \(\times\) 10 nm \(\times\) 2 nm = 200 nm\(^{3}\).

\paragraph{Volume of the voltage boosting
capacitors}\label{volume-of-the-voltage-boosting-capacitors}

If we deliver the electrons from the voltage boosting circuitry to the
charging probe through a molecular wire we must charge the wire, which
has a capacitance of \(\sim\)0.2 aF/nm
(Section~\ref{capacitance-of-a-wire}). A 100 nm wire
(somewhat longer than we require) should be \(\sim\)20 aF. If we
want to charge the wire's capacitance in a few boost cycles, we'd need a
capacitor of roughly similar capacitance to that of the wire: 20 aF. As
a 0.44 aF capacitor has a volume of 200 nm\(^{3}\), our 20 aF
capacitor will need about 200 nm\(^{3}\) \(\times\) 20/0.44
\(\approx\) 9,100 nm\(^{3}\) of active volume. Properly switched, we
can boost voltage from V+ to 6 V using approximately (6 V) / V+ such
capacitors, rounded up to an integer. For this arrangement, the total
active capacitor volume therefore depends on the selected input voltage
V+, with a higher input voltage requiring fewer capacitors. There
will be a drop in voltage when we first charge the molecular wire, but a
few cycles can charge the molecular wire to our required 4 V and more.

\subsubsection{Summary of generation of \texorpdfstring{H\(_{2}\)}{H2} using
AzAdam}\label{summary-of-generation-of-h2-using-azadam}

The nanofactory uses small feedstock molecules which have excess
hydrogen. We could dispose of excess hydrogen by generating H\(_{2}\) using an
electrochemical extension of mechanosynthesis. For this approach, the
SRU fabricator is placed in a (not entirely enclosing) conductive
enclosure made from graphene and nanotubes connected to the ground
contact pillar, one of the six contact pillars to which the SRU is
electrically connected. The ``free space'' voltage within the fabricator
is therefore ground (or close to it). The V+ voltage provided by a
second contact pillar connected to the SRU is then boosted to 6~V using a
standard capacitive voltage boosting circuit which uses mechanical
switches. This voltage boosting circuitry then charges the wire
connecting this circuitry to a charging probe in the fabricator. The
wire and the charging probe must charge to 4 V. We could boost to a
higher voltage if needed. The capacitor volume depends on the selected
input voltage, target voltage, and capacitances. If this mitigation is
adopted, the supply voltage would need to be revisited along with the
circuit design and its volume and power requirements; it need not remain
at the baseline value of 0.19 V. The positive charging probe, a carbon SWNT operated at the boosted
voltage, ionizes two AzAdam tools. Each receives a hydrogen from GeRad-H, producing
two AzAdam-H\(^{+}\) tools. Donation of two electrons from the negative
probe then allows the two tools to release H\(_{2}\) and regenerate two
neutral AzAdam tools (Eq.~\eqref{eq:azadam-hydrogen-release}). The H\(_{2}\) is then ejected
from the SRU. The feedstock intake must filter out the H\(_{2}\) gas to
preserve the internal SRU eutactic environment (see
\hyperref[binding-sites]{Binding sites (Section~\ref*{binding-sites})}). H\(_{2}\) gas entering the SRU is
assumed to create a hard failure that must be prevented by blocking its
entry.

\subsection{Disposal of excess gases other than
venting}\label{disposal-of-excess-gases-other-than-venting}

\subsubsection{Disposal of excess gas in
containers}\label{disposal-of-excess-gas-in-containers}

The baseline waste products are H\(_{2}\), C\(_{2}\)H\(_{2}\), N\(_{2}\), CO\(_{2}\), and tetramethylsilane. A uniform
method for disposing of excess gases would be to package them into large
spherical containers, such as large buckyballs. Volume increases as the
cube, area as the square. As the radius increases, the material needed
to build the sphere becomes an ever smaller fraction of the waste it
contains. For simplicity, we would prefer to avoid pressures
that solidify the waste gases. At 210 K, H\(_2\) and N\(_2\) do not solidify at 1,000 atmospheres and reach densities comparable to their normal-boiling-point liquids, as quantified below.

CO\(_{2}\) solidifies well below 1,000 atmospheres. Tetramethylsilane and
acetylene might solidify at 1,000 atmospheres. If we wish to dispose of
a waste molecule which goes through a phase transition to a solid below
1,000 atmospheres, we could add waste to our waste-containing sphere
until it had reached an equilibrium where it was largely but not
completely solid. At this equilibrium content, where the solid phase and
either the liquid or gas phase co-existed, the shape of the solid phase
would be able to adjust to the spherical shape of the waste container.
This equilibrium point would also provide space efficient storage, as
the waste would mostly be in the solid phase. As this equilibrium
pressure would be different for different waste molecules, it might be
necessary to use separate waste containers for separate types of waste.

At 210 K and 1,000 atmospheres, hydrogen reaches approximately 86\% of the density of liquid hydrogen at its normal boiling point. Further compression is possible, but with diminishing returns: nearly doubling the pressure increases density by only about 37\% \cite{HydrogenDensity2008,ChartFluidProperties}. At 210 K and 1,000 atmospheres, nitrogen likewise reaches approximately 86\% of the density of liquid nitrogen at its normal boiling point. Nearly doubling the pressure increases its density by only about 18\% \cite{NitrogenEOS2000,ChartFluidProperties}. These comparisons are density benchmarks; neither fluid is liquid at 210 K, and ordinary liquid density is not an ultimate compression limit.

We carry out the calculations for H\(_{2}\). Packaging gases under pressure
into buckyballs has the advantage of using relatively few carbon atoms,
as the surface area (hence carbon atom count) of a buckyball increases
as the square of the diameter, d\(^{2}\), while its volume
increases as d\(^{3}\). In addition, large buckyballs will
not clog up input binding sites. A disadvantage is that we might have to
assemble them from AP Blocks using the internal assembly arm. Two possible AP Blocks would be coronene and corannulene (C\(_{20}\)H\(_{10}\)), a curved molecule with a five-membered ring at its center instead of a six-membered ring. Corannulene has 20 carbon atoms, as opposed to coronene's 24. As
buckyballs have exactly twelve five-membered rings, we could assemble a
240 atom buckyball from 12 corannulene blocks. The assembly operation
would presumably require selective dehydrogenation of pairs of carbon
atoms during the assembly of the curved corannulene blocks, as the
assembly operation in this case would involve bonding of carbon atoms.
Larger buckyballs could be produced by adding coronenes as well as the
12 corannulene molecules into the buckyball. The assembly operation in this case
would seem to require selective dehydrogenation of specific carbon atoms
from the two coronene molecules to be bonded together, unless the
unhydrogenated perimeters of coronene and corannulene were sufficiently
stable before assembly. As the diameter of C\(_{240}\) is 1.42 nm,
and the atom count is smaller than the 1,000 atom size limit we have
adopted for an AP Block, we could manufacture C\(_{240}\) in the fabricator and
export it after it had been filled with, for example, H\(_{2}\) molecules.
Unfortunately, such a small buckyball would not contain many H\(_{2}\)
molecules.

C\(_{26\,460}\) has a diameter of \(\sim\)15 nm and should be able to
contain \(\sim\)30,000 molecules of H\(_{2}\) at 1,000 atmospheres of
pressure at 210 K. Bond strain caused by the internal pressure would be
\(\mathord{\sim}\)50 pN per bond, \textless1\% of the C-C bond rupture
force of \(\sim\)6 nN (6,000 pN). See
\hyperref[buckyballs-as-a-storage-method-for-hydrogen-gas]{Buckyballs as
a storage method for hydrogen gas (Section~\ref*{buckyballs-as-a-storage-method-for-hydrogen-gas})}. It might be possible to manufacture
the entire sphere and load it with H\(_{2}\) while still in the fabricator. It
could then be exported as a sealed unit for disposal. For manufacturing
purposes, the sphere could be broken down into blocks, each block
consisting of a graphene sheet surrounded by an edge, the edges being
designed to assemble/bond to other edges. Principles of convergent
assembly (see
\hyperref[convergent-assembly-and-error-mitigation]{Convergent assembly
and error mitigation (Section~\ref*{convergent-assembly-and-error-mitigation})}) could be used to mitigate the impact of assembly
failures.

The complexity of this design would have to be compared with the
complexity of designing binding sites that blocked entry of waste gas.
It would also be necessary to analyze what happens to a large number of
15 nm buckyballs expelled from the SRU.

\subsubsection{Internal storage of waste
gas}\label{internal-storage-of-waste-gas}

Another method of dealing with waste gases would be to store them
internally until manufacture of the daughter SRU was completed, after
which they would be expelled at once. Following this, the feedstock
would be cleared of the expelled waste gases prior to initiating further
ingestion.

This would create a cycle: build a daughter while storing waste gas
internally. After manufacture of the daughter had been completed, vent
the waste gas. Then pump down the feedstock to remove the expelled waste
gas. This last step could be extended over a period of some hours given
that the time to manufacture a daughter is over a day. Removal of the
gas-infused feedstock and pump down to a vacuum would be feasible if
necessary. Finally, reintroduction of feedstock that did not have waste
gas would establish the preconditions for repeating the cycle.

\subsubsection{More general balance}\label{more-general-balance}

Alternatively, we could have multiple feedstock molecules (more than
two), each one rich in a particular element. For illustration, consider just the hydrogen--carbon balance with two feedstocks: we could have one feedstock molecule that was carbon rich
and one that was hydrogen rich. If the carbon rich feedstock had enough
carbon, we could simply process more of the carbon rich feedstock if we
needed more carbon, and more of the hydrogen rich feedstock when we
needed more hydrogen.

Numerically, if each carbon atom in the carbon rich feedstock has Hc
hydrogen atoms, and each carbon atom in the hydrogen rich feedstock has
Hh hydrogen atoms, and each carbon atom in the product has Hp hydrogen
atoms, then we must have Hh \textgreater{} Hp \textgreater{} Hc. If our
hydrogen rich feedstock were methane (CH\(_{4}\)), then the other feedstock
might be carbon nanotubes.

Most small feedstock molecules have more hydrogen than can be used in
the manufacture of products. Notable exceptions are all-carbon feedstocks, including fullerenes such
as C\(_{60}\) and C\(_{70}\), and carbon nanotubes.
Plausible metabolic pathways for buckyballs have so far not been
developed. Nanotubes are an attractive option. These remain
opportunities at this time.

\subsection{Another Way of Generating Rotary
Motion}\label{another-way-of-generating-rotary-motion}

The \hyperref[glossary:ratchet-and-pawl]{ratchet and pawl} can be used to drive a rotary shaft, as illustrated
here (Figure~\ref{fig:ratchet-and-pawl-mechanism-for-driving-a-rotary-shaft}):

\begin{figure}[htbp]
  \centering
  \hypertarget{fig:206-picture-41}{}%
  \includegraphics[width=6.25in,height=0.72\textheight,keepaspectratio]{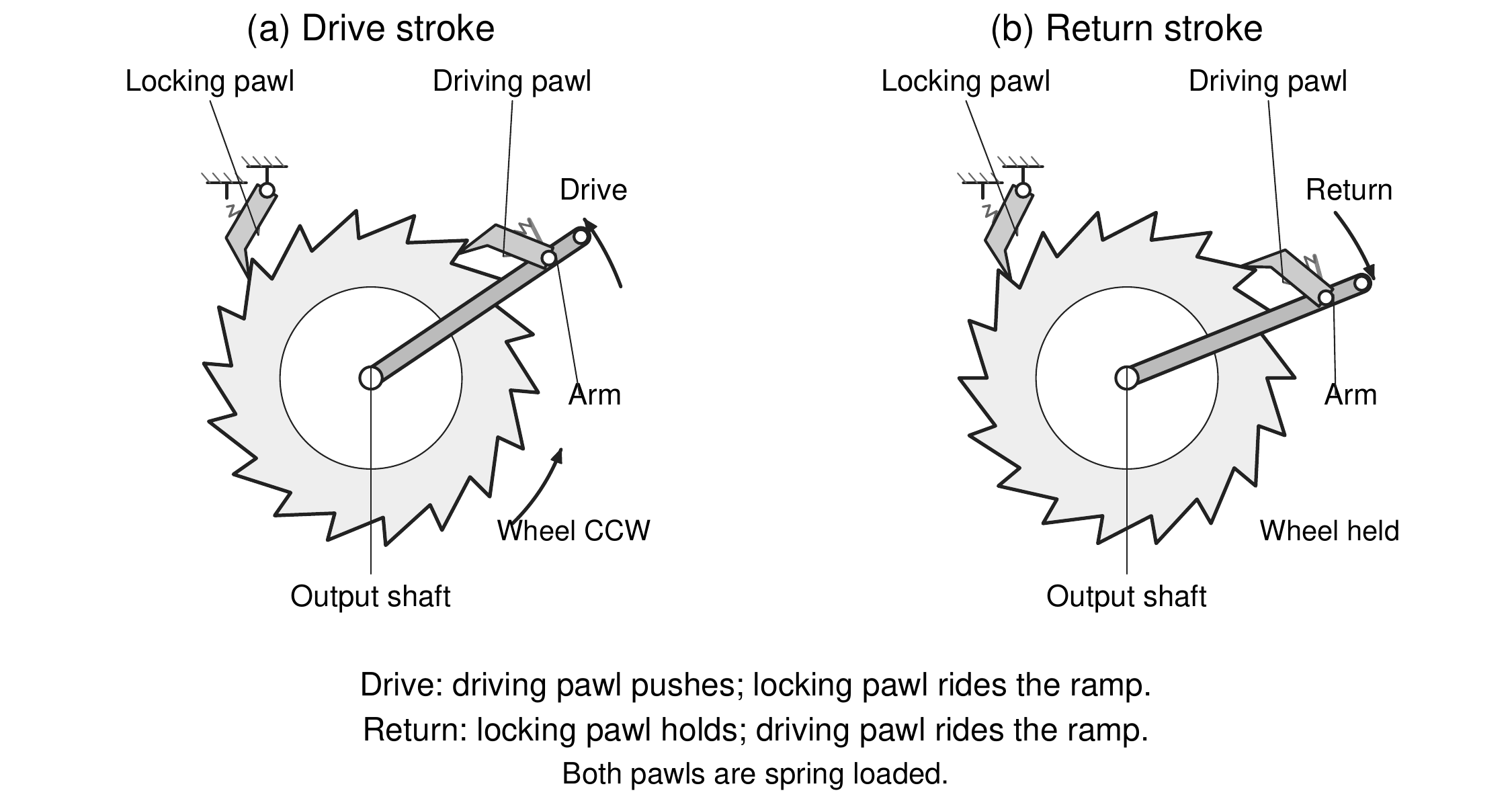}
  \caption{Ratchet-and-pawl mechanism, shown schematically. (a) The driving
    arm advances the wheel counterclockwise while the locking pawl rides
    over a sloped tooth face. (b) On the return stroke, the
    locking pawl holds the wheel while the driving pawl rides over a sloped
    tooth face.}
  \label{fig:ratchet-and-pawl-mechanism-for-driving-a-rotary-shaft}
\end{figure}

An actuator attached to the end of the driving-pawl arm should be sufficient (Figure~\ref{fig:ratchet-and-pawl-mechanism-for-driving-a-rotary-shaft}). When
actuated, it would cause the driving-pawl arm to move counterclockwise and advance the ratchet wheel by one tooth. The actuator
would then return the arm to its original position.
During this return stroke, the locking pawl holds the wheel against
reverse motion while the driving pawl rides over the next tooth,
ready for another advance.

The major disadvantage of this approach is that it involves two springs
and two "snapping" motions that are inherently dissipative. To make sure
it operates reliably, each snapping motion must dissipate energy much greater than
\(k_B T\). If the additional energy
budget can be tolerated, the resulting concept appears otherwise to be
attractive.

If our clock is 100 MHz, then we might drive the pawl once per clock
cycle. The actual power stroke might be one of the four clock
transitions.

Total energy dissipation might be on the order of 100
\(k_B T\) for the locking pawl, and another 100
\(k_B T\) for the driving pawl, plus whatever energy was
required to apply actual force to the rotating wheel. That is, there
would be an overhead of about 200 \(k_B T\) above and beyond
the actual energy cost of the useful force applied to rotate the shaft
and produce some useful mechanical motion. The useful mechanical energy budget per clock transition is approximately
690 \(k_B T\) at 210 K; the full 2.5 aJ actuator budget, including the
25\% margin, is approximately 862 \(k_B T\) (see
\hyperref[summary-of-critical-parameters]{Summary of Critical
Parameters (Section~\ref*{summary-of-critical-parameters})}). Recall that driving an output uses four clock transitions
per clock cycle (two transitions for D1 and two for D2). Our 200
\(k_B T\) is well below this limit, even assuming we drive the
mechanism through the ``snap'' using only the power from a single clock
transition.

If we assume a system operating frequency of 100 MHz and a system
operating temperature of \(\sim\)210 K, then each such device
will have a power dissipation in snapping per SRU of about
\[
(10^{8}\,\mathrm{s}^{-1})(200)(1.38\times10^{-23}\,\mathrm{J/K})(210\,\mathrm{K})
\approx 5.8\times10^{-11}\,\mathrm{W}.
\] If the power requirements of one SRU are
10\textsuperscript{-9} W, then we are using \(5.8 \times 10^{-11}\) / 10\textsuperscript{-9} or 5.8\% of our power
on ``snaps''. Another way of viewing this: 58 trillion SRUs operating at
100 MHz in our nanofactory implies we would waste about 3,364 watts in
heat out of our 58 kW budget because we used a ratchet and pawl
mechanism. This is again 5.8\% of our heat budget. Additional heat would
be dissipated actually driving the output load on the output shafts.

The astute reader will notice that the mechanism illustrated will drive
rotary motion in one direction only. The reader might enjoy thinking
about how to drive motion in two directions before googling "reversible
ratchet and pawl".

\subsection{Split ring compound planetary
gear}\label{split-ring-compound-planetary-gear}

Among the many possible gearbox designs which might be used to reduce
the rotational speed of a shaft, of particular interest is the split
ring compound planetary gear, illustrated here (Figure~\ref{fig:split-ring-compound-planetary-gear-mechanism}):

\begin{figure}[htbp]
  \centering
  \hypertarget{fig:207-picture-2}{}%
  \includegraphics[width=6.25in,height=0.72\textheight,keepaspectratio]{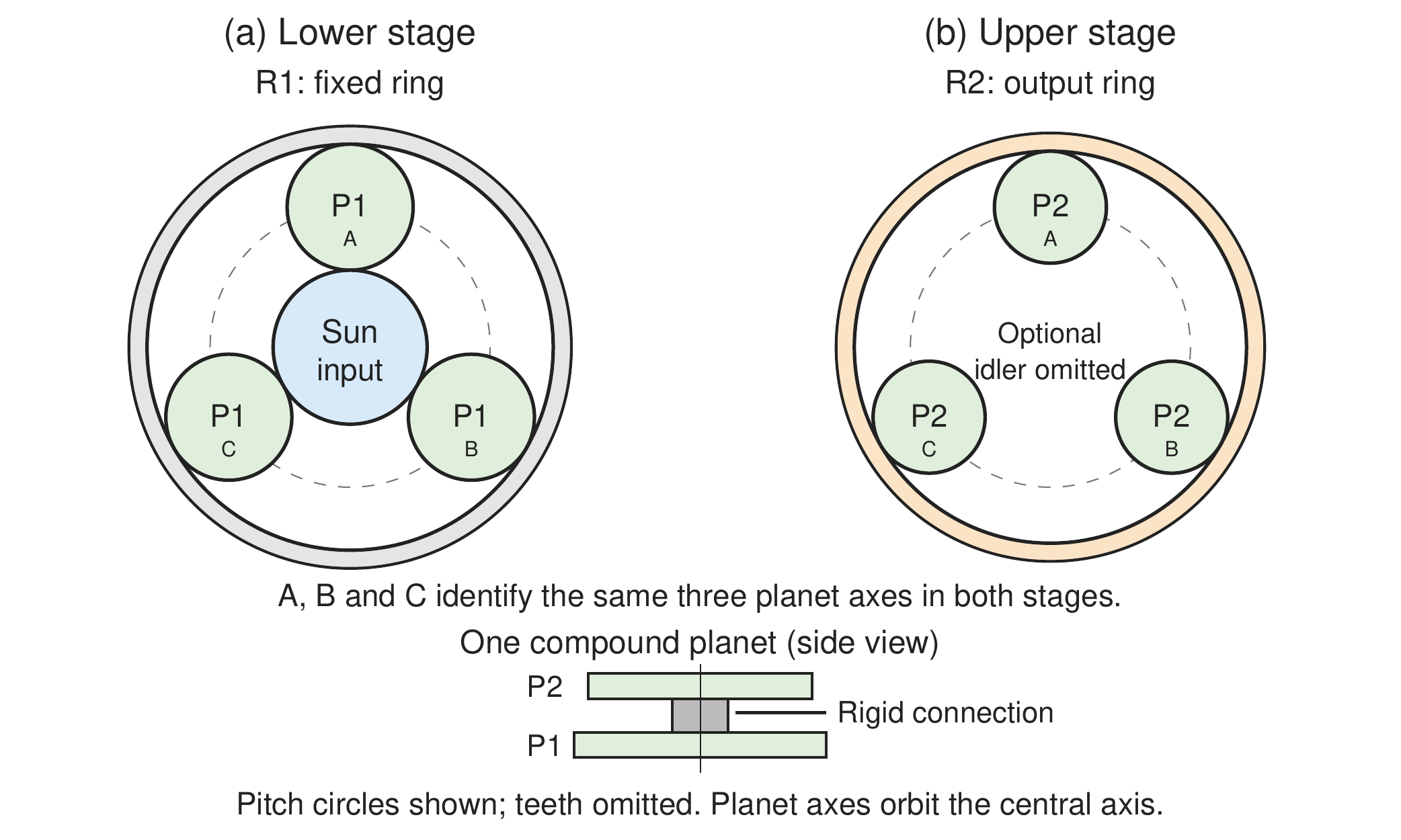}
  \caption{Split-ring compound planetary gear mechanism \cite{REF041}: (a) lower stage
    with input sun and fixed ring; (b) upper stage with output ring.
    Corresponding planet sections P1 and P2 are rigidly connected on each
    of the three planet axes. Pitch-circle schematic; optional upper idler
    omitted. For a related implementation, see the
    \href{https://hackaday.io/project/164732-mprt-modified-planetary-robotics-transmission}{MPRT project}.}
  \label{fig:split-ring-compound-planetary-gear-mechanism}
\end{figure}

The split-ring compound planetary gear is a specialized gear mechanism
designed to achieve exceptionally high reduction ratios within a compact
and rigid structure. Unlike harmonic drives, which rely on flexible
components, this gear system utilizes entirely rigid parts, making it
suitable for applications where flexibility is undesirable or
impractical.

At its core, the split-ring compound planetary gear comprises two
distinct ring gears---commonly referred to as the top and bottom
rings---with slightly different tooth counts. For instance, one
configuration might feature 49 teeth on the top ring and 50 on the
bottom. These rings interact with compound planet gears, each consisting
of two gears mounted on the same axis which rotate together but which
differ in size. The bottom sun gear provides the input and drives the
planet gears, which simultaneously engage both ring gears. The bottom
ring gear is held stationary, while the top ring gear is driven by the
planets. The top ring gear provides the output. The slight difference in
tooth count between the ring gears causes a gradual phase shift as the
planets rotate, resulting in a significant reduction in output speed.
The top sun gear, if present, is just an idler to keep the planets
axially aligned and engaged with the top ring gear.

This design enables the gear system to achieve a very large combined
reduction ratio. For example, a bottom stage reduction of 3.5:1 combined
with a top stage reduction of 49:1 yields an overall reduction of
approximately 171.5:1. Such high reduction ratios are typically
challenging to attain with conventional gear systems without increasing
size or complexity.

\begin{figure}[htbp]
  \centering
  \begin{minipage}[b]{3.2700in}
    \centering
    \hypertarget{fig:208-picture-6}{}%
    \includegraphics[width=\linewidth,height=0.62\textheight,keepaspectratio]{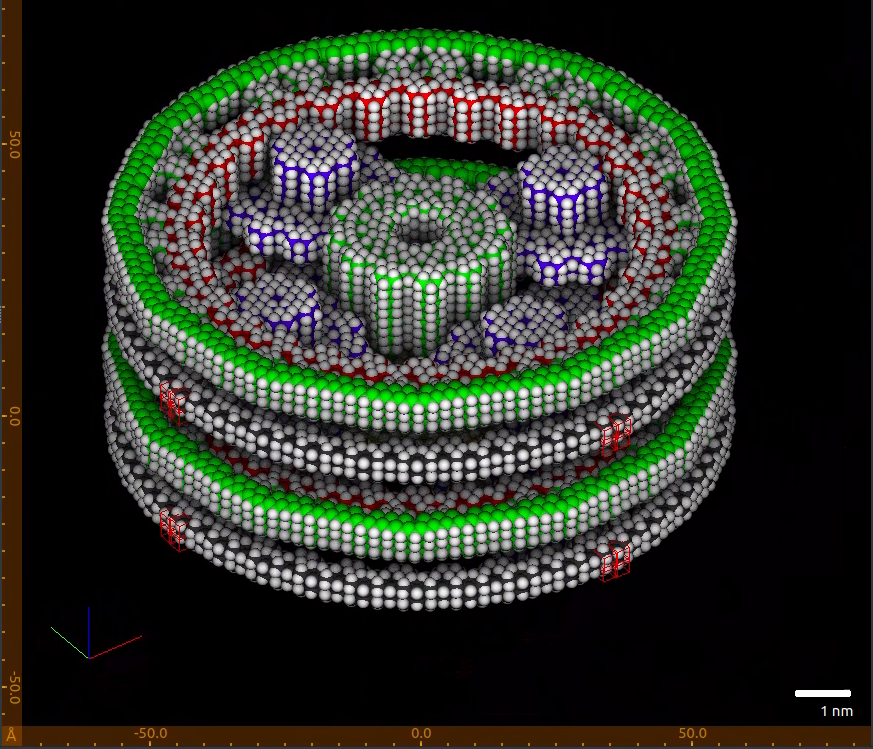}

    \smallskip (a)
  \end{minipage}%
  \hspace{0.015in}%
  \begin{minipage}[b]{2.8100in}
    \centering
    \hypertarget{fig:209-slr-gearbox-100-1-36000deg-4k-v3-16x}{}%
    \includegraphics[width=\linewidth,height=0.62\textheight,keepaspectratio]{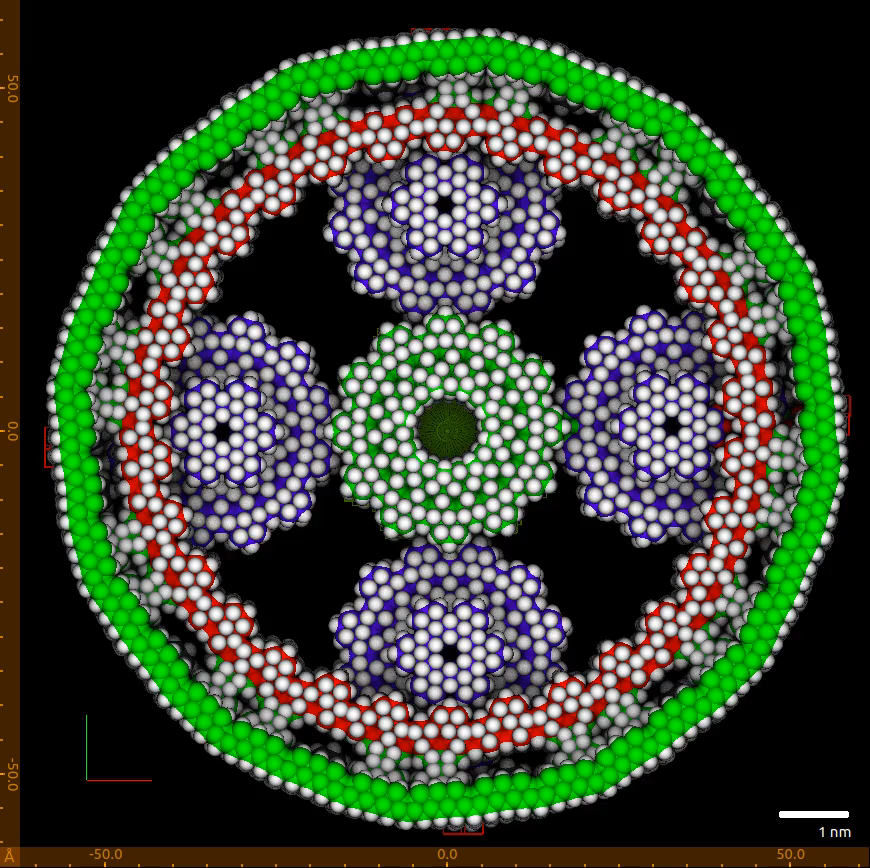}

    \smallskip (b)
  \end{minipage}%
  \caption{Two-stage split ring compound planetary gear,
  100:1 Gear Ratio.
  Two views of the same gear.
  Atomically precise design by Mark Jobes, 2024-09-27,
  from an unpublished internal presentation \cite{JobesCompoundPlanetaryGear}.
    }
  \label{fig:split-ring-compound-planetary-gear-views}
\end{figure}

In summary, the split-ring compound planetary gear offers a compact and
efficient solution for achieving high reduction ratios with entirely
rigid components. Its unique configuration makes it an attractive option
for precision applications where space is limited, and flexibility is
not desired \cite{REF041,REF042,REF043} (Figure~\ref{fig:split-ring-compound-planetary-gear-views}).

\subsection{Split ring planetary
gear}\label{split-ring-planetary-gear}

\begin{figure}[htbp]
  \centering
  \hypertarget{fig:210-picture-1}{}%
  \includegraphics[width=6.25in,height=0.72\textheight,keepaspectratio]{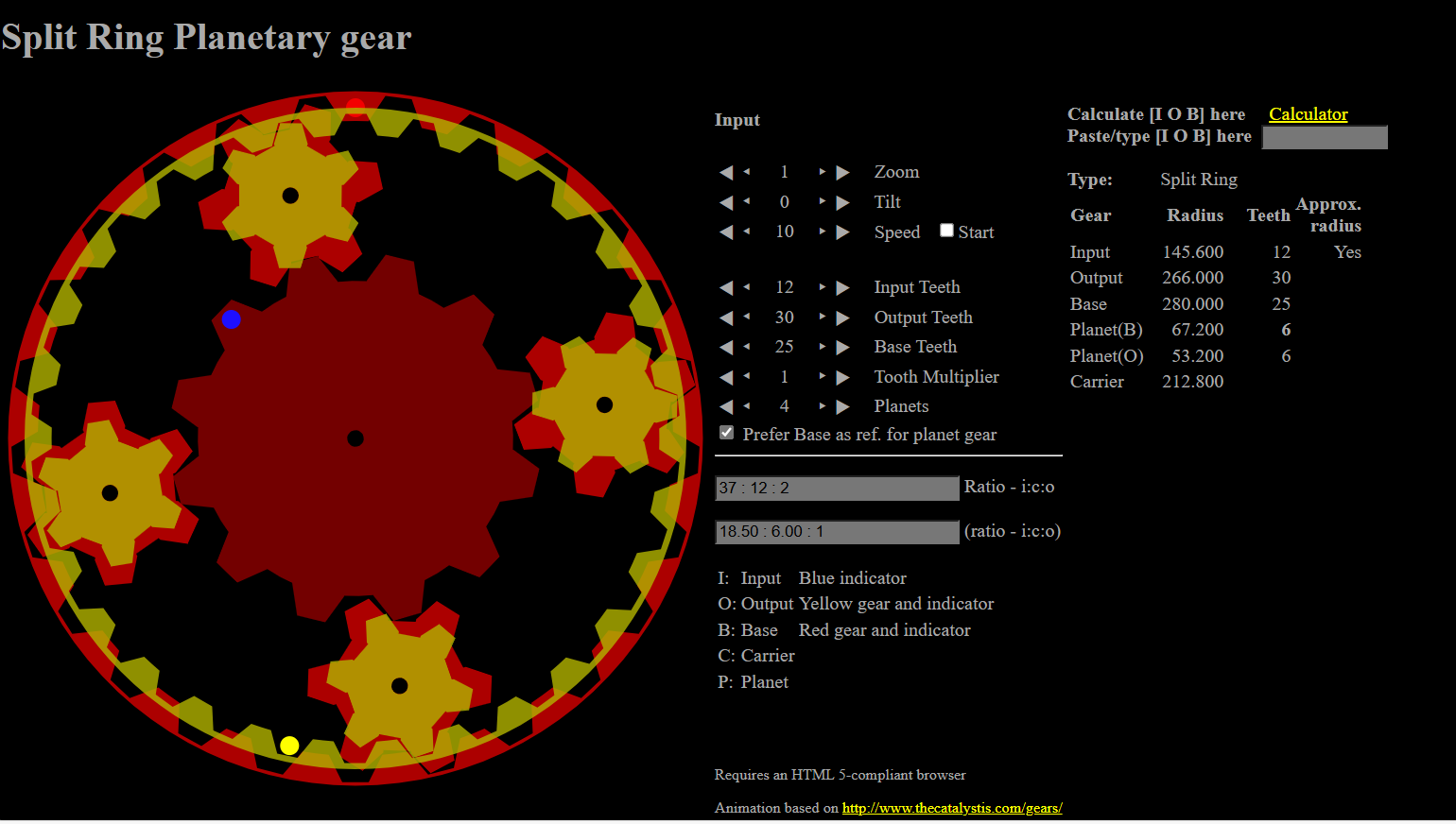}
  \caption{Split-ring planetary gear arrangement with 25 base-ring teeth and an indicated input/output ratio of 18.5:1, from Saugstad's calculator \cite{REF042}.}
  \label{fig:split-ring-planetary-gear-design}
\end{figure}

\begin{figure}[htbp]
  \centering
  \hypertarget{fig:211-picture-1}{}%
  \includegraphics[width=6.25in,height=0.72\textheight,keepaspectratio]{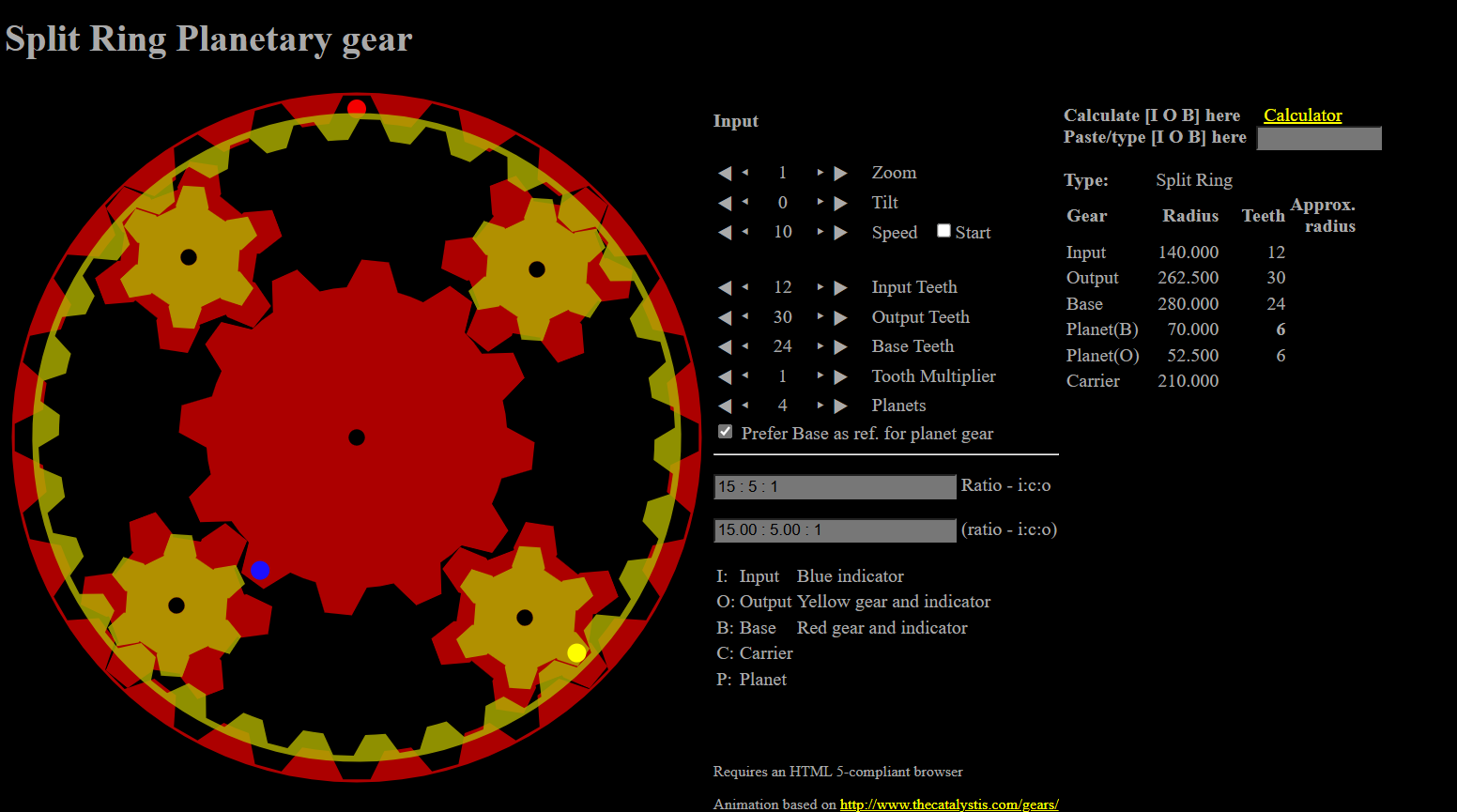}
  \caption{Split-ring planetary gear arrangement with 24 base-ring teeth and an indicated input/output ratio of 15:1, from Saugstad's calculator \cite{REF042}.}
  \label{fig:additional-view-of-a-split-ring-planetary-gear-design}
\end{figure}

Figures~\ref{fig:split-ring-planetary-gear-design} and~\ref{fig:additional-view-of-a-split-ring-planetary-gear-design} illustrate possible split-ring gearing arrangements generated with Pål Saugstad's calculator \cite{REF042}. These use single planet gears rather than the paired, coaxial planet gears of the preceding compound design. They illustrate gearing options rather than specific atomically precise designs.
\FloatBarrier

\FloatBarrier

\subsection{Reversed Harmonic Drive}\label{reversed-harmonic-drive}

\begin{figure}[htbp]
  \centering
  \hypertarget{fig:212-reversed-harmonic-drive}{}%
  \includegraphics[width=6.25in,height=0.72\textheight,keepaspectratio]{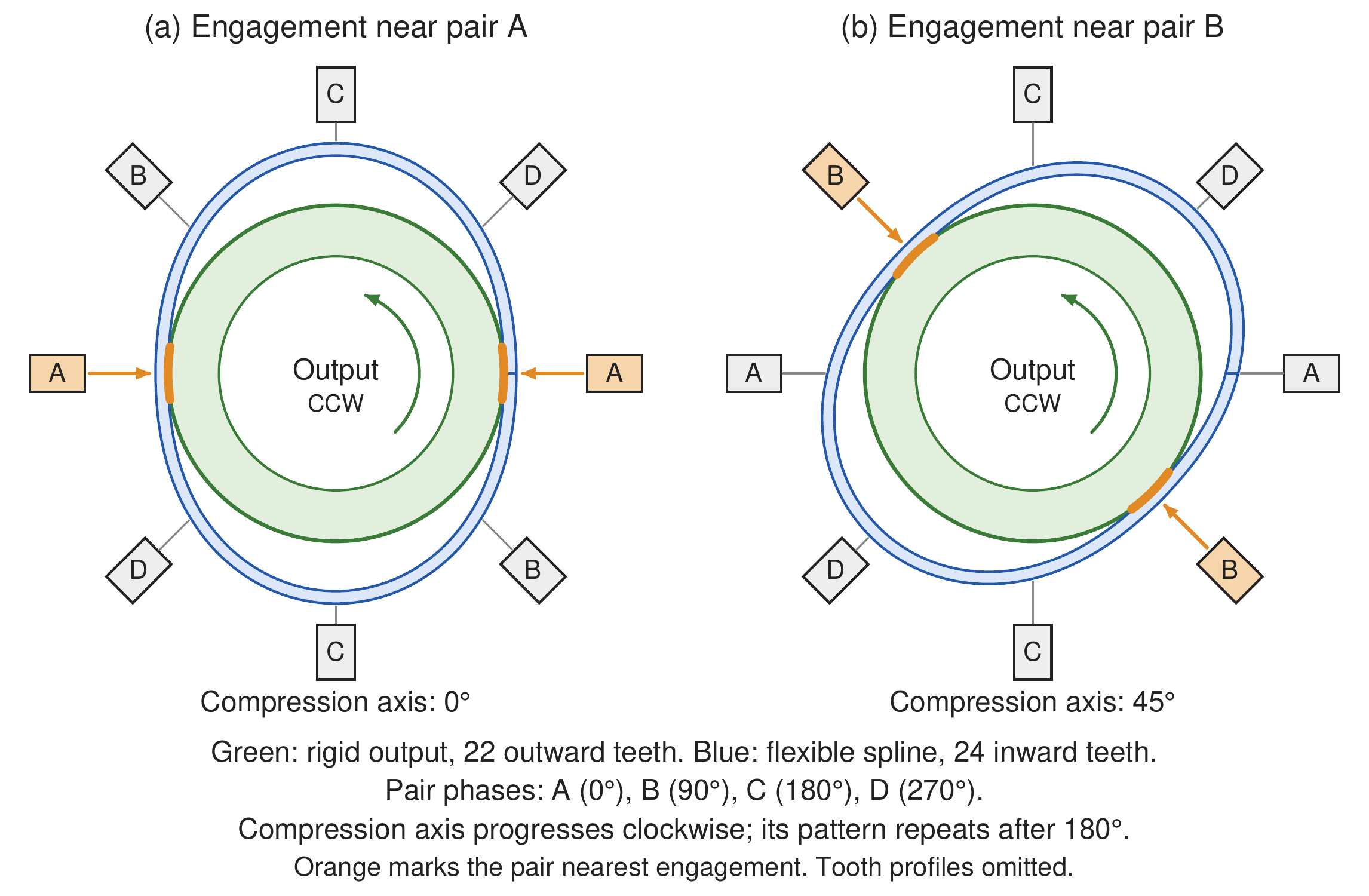}
  \caption{Planar schematic of the reversed harmonic drive in two successive
    compression positions. Equal letters identify opposing actuator pairs.
    Orange highlights the actuator pair nearest the engagement regions.
    The blue flexible spline drives
    the green rigid output counterclockwise as the compression axis advances
    clockwise. Tooth profiles are omitted.}
  \label{fig:reversed-harmonic-drive-mechanism}
\end{figure}

Matt Moses suggested the use of a reversed harmonic drive (or "direct
drive strain wave motor") \cite{MosesReversedHarmonicDrive}
(Figure~\ref{fig:reversed-harmonic-drive-mechanism}).

In the reversed harmonic drive, the teeth on the rigid output gear
(shown in green) are driven by teeth on a flexible spline (shown in
blue). There are also eight linear actuators, which in our case would be
driven by two binary Bowden cables. This is because each of the four
pairs is driven by one phase, and two of the four phases in four phase
clocking can be derived from the other two phases by inverting them. We
can provide two phases, 0\textdegree{} and 90\textdegree{}, with two binary Bowden cables. We
can then generate the other two phases by inverting the first two. The
inverse of 0\textdegree{} is 180\textdegree{} and the inverse of 90\textdegree{} is 270\textdegree{}. Once we have all
four phases, we drive each of the four pairs of actuators with one of
the four phases, thus driving all eight actuators from two binary Bowden
cables. The two actuators in each pair are directly opposite each other across
the center of the circle. The two actuators in a pair compress the blue
spline teeth into the green gear teeth at the same time, and then both
paired actuators pull the blue spline teeth away from the green gear
teeth at the same time. The opposing engagement regions advance around
the circle, creating a rotating wave of compression during the four-phase
clock cycle. Because each pair acts at opposite points, the compression
pattern repeats after a half-turn. Because there are 22
outward facing green teeth and 24 inward facing blue teeth, one complete
clock cycle causes the inner green teeth to rotate one tooth
counterclockwise.

\begin{figure}[htbp]
  \centering
  \hypertarget{fig:213-picture-1}{}%
  \includegraphics[width=6.25in,height=0.72\textheight,keepaspectratio]{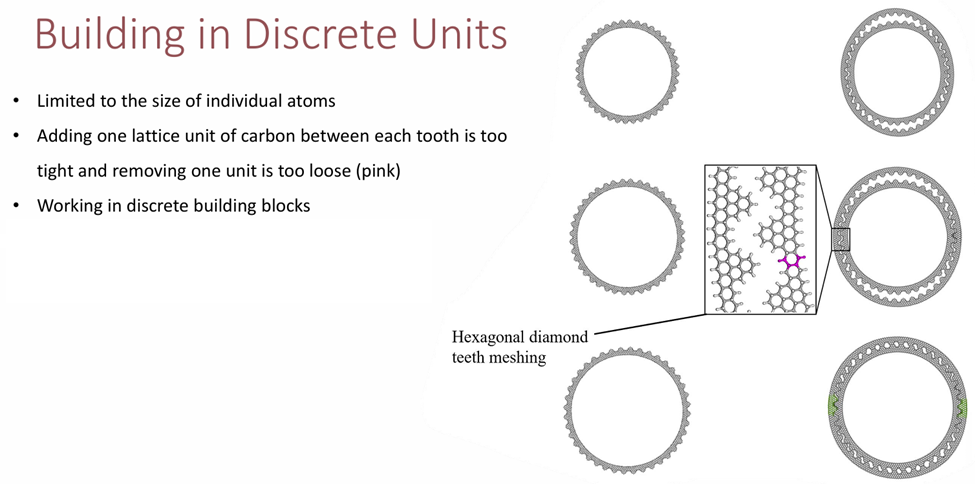}
  \caption{Building discrete units for Sheldon Haird's atomically precise reversed
    harmonic drive (slide courtesy of S. Haird).}
  \label{fig:sheldon-haird-atomically-precise-reversed-harmonic-drive-design}
\end{figure}

We next show an atomically precise design by Sheldon Haird (slides
courtesy of S. Haird) (Figure~\ref{fig:sheldon-haird-atomically-precise-reversed-harmonic-drive-design}).

\begin{figure}[htbp]
  \centering
  \hypertarget{fig:214-picture-1}{}%
  \includegraphics[width=6.25in,height=0.72\textheight,keepaspectratio]{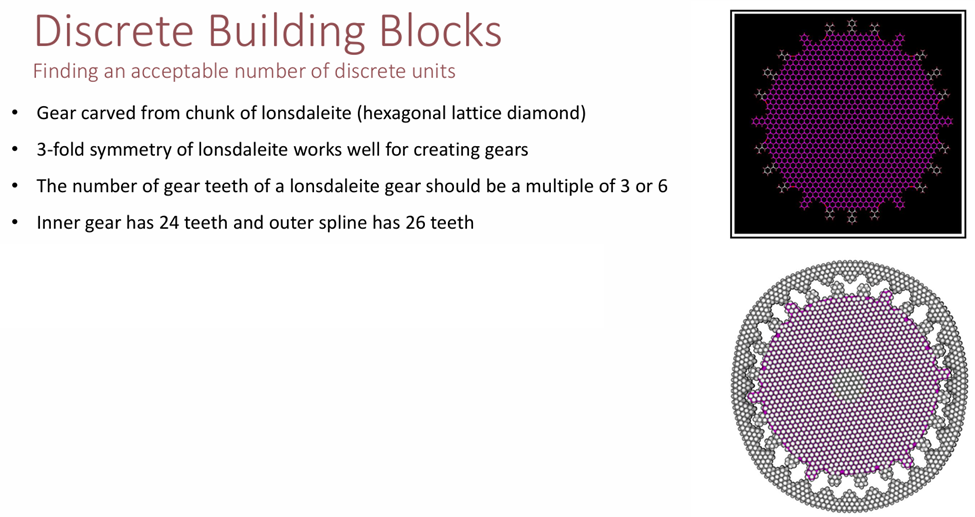}
  \caption{Discrete building blocks for the reversed harmonic drive (slide courtesy of
    S. Haird).}
  \label{fig:additional-design-view-of-the-atomically-precise-reversed-harmonic-drive}
\end{figure}

Figure~\ref{fig:additional-design-view-of-the-atomically-precise-reversed-harmonic-drive} shows the discrete building blocks for the reversed harmonic drive.

\begin{figure}[htbp]
  \centering
  \hypertarget{fig:215-picture-1}{}%
  \includegraphics[width=6.25in,height=0.72\textheight,keepaspectratio]{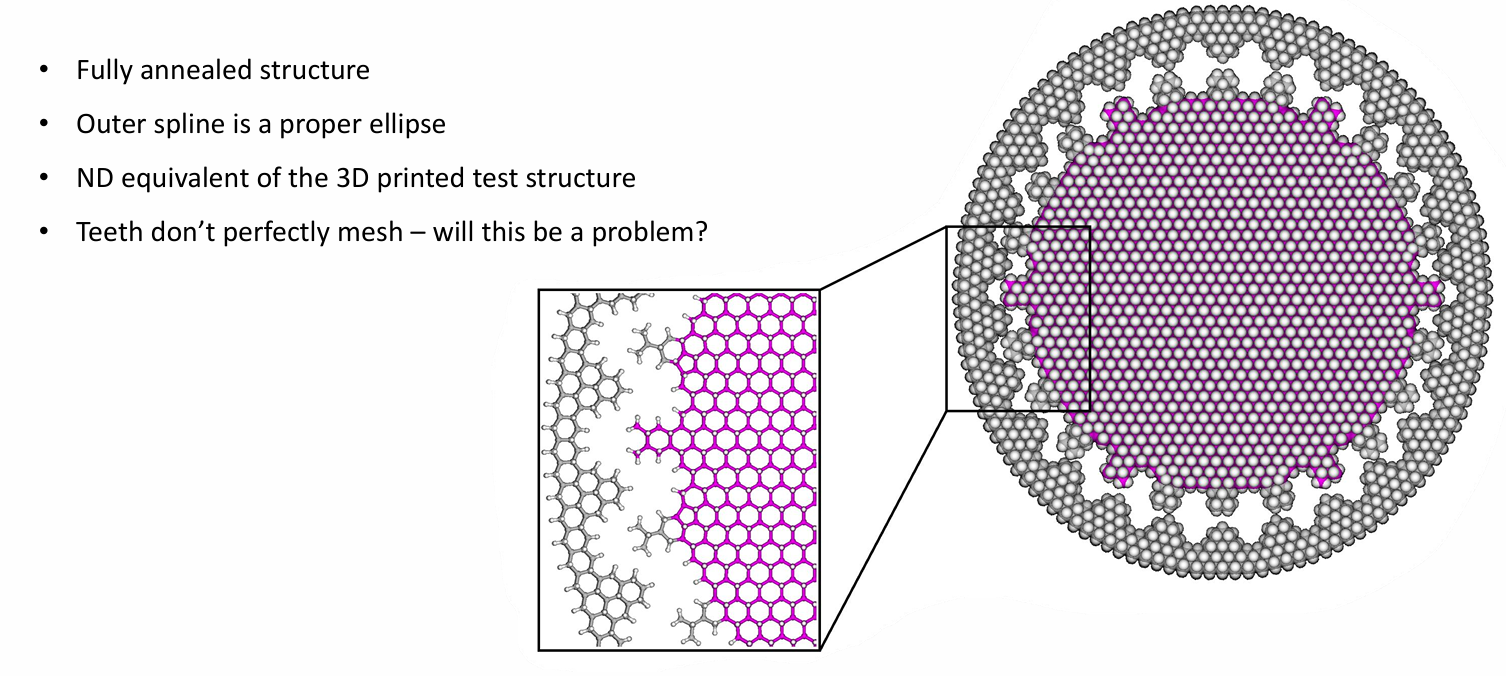}
  \caption{Assembled reversed harmonic drive and tooth-meshing geometry (slide courtesy
    of S. Haird).}
  \label{fig:further-design-view-of-the-atomically-precise-reversed-harmonic-drive}
\end{figure}

Figure~\ref{fig:further-design-view-of-the-atomically-precise-reversed-harmonic-drive} shows the assembled reversed harmonic drive and its tooth-meshing geometry.

\begin{figure}[htbp]
  \centering
  \hypertarget{fig:216-picture-1}{}%
  \includegraphics[width=6.25in,height=0.72\textheight,keepaspectratio]{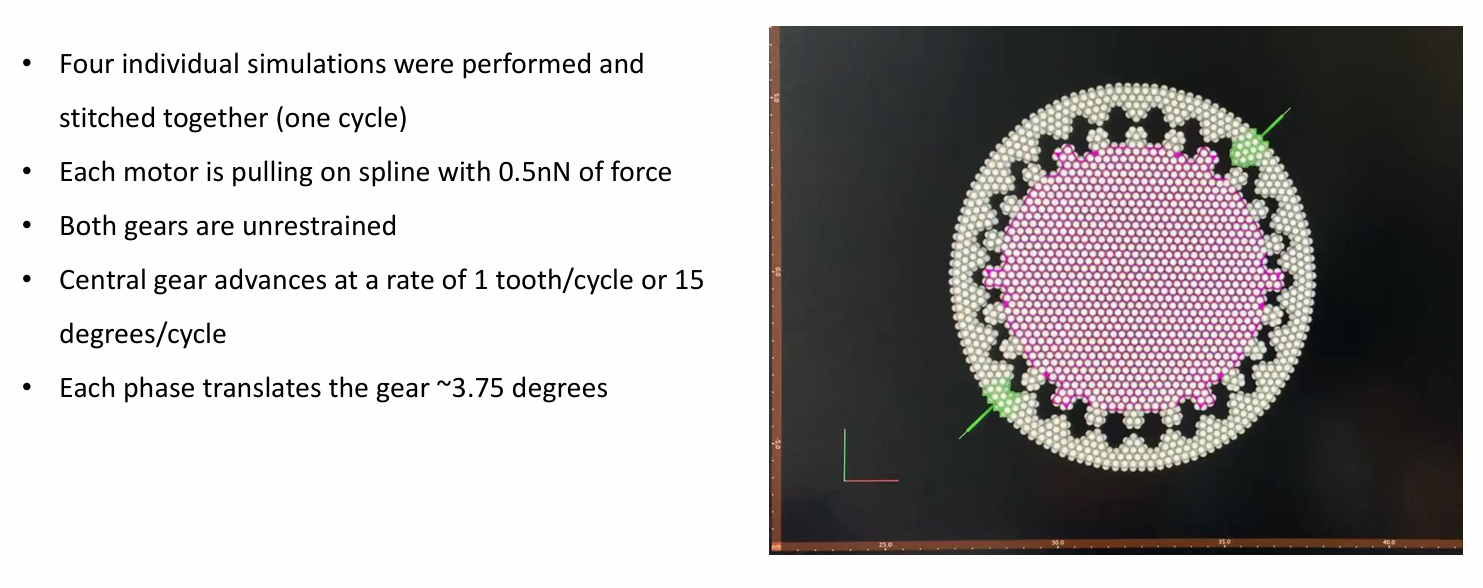}
  \caption{Simulated actuation of the reversed harmonic drive (slide courtesy of S.
    Haird; owned by Nanofactory CBN and reproduced with permission).
    In the reported four-phase simulation, the central gear advances
    approximately 3.75\textdegree{} per phase and 15\textdegree{} (one tooth) per complete cycle.}
  \label{fig:additional-details-of-the-atomically-precise-reversed-harmonic-drive}
\end{figure}

Figure~\ref{fig:additional-details-of-the-atomically-precise-reversed-harmonic-drive} shows a simulated actuation of the reversed harmonic drive.

\subsection{Using two indexers to rotate a
gear}\label{using-two-indexers-to-rotate-a-gear}

If we have two binary Bowden cables driven by four phase clocking, and
want to drive our gear forwards one tooth per clock cycle, we might:

\begin{enumerate}
\def\labelenumi{\arabic{enumi})}
\item
  Insert an indexer between two teeth.
\item
  Drive the indexer forwards by the distance between two teeth.
\item
  Withdraw the indexer from between the two teeth.
\item
  Restore the indexer by moving it back to its position just prior to Step 1.
\end{enumerate}

The insert/withdraw motions would be controlled by the first binary
Bowden cable, while the drive/restore motion would be controlled by the
second binary Bowden cable.

This works if we assume the gear doesn't move after the indexer has been
withdrawn. On the molecular scale, this is a bad assumption. We will
need a second indexer that is (a) inserted when the first indexer is
withdrawn and (b) withdrawn when the first indexer is inserted. The gear
will remain locked in place during the interval in which one indexer is
being withdrawn while the other is being inserted, if their movements, sizes,
and the sizes of the gear teeth are chosen properly.

With this, the movements of the second indexer, synced to the timesteps
of the first indexer, are:

\begin{enumerate}
\def\labelenumi{\arabic{enumi})}
\item
  Withdraw the second indexer from between two teeth.
\item
  Do nothing.
\item
  Insert the second indexer between two teeth.
\item
  Do nothing.
\end{enumerate}

The insert/withdraw motions of the two indexers are both driven by the
first cable, but 180\textdegree{} out of phase. As a result, the gear is always locked
in position. When the first indexer is inserted and the second indexer
withdrawn, it is locked into position by the first indexer. When the
second indexer is inserted and the first indexer withdrawn, it is locked
into position by the second indexer.

During the cycle when the first indexer is being withdrawn and the
second indexer is being inserted, the gear is locked into position
provided we assume that it is locked into position if either indexer is
more than half inserted. To provide some margin for error in the timing
of the insertion and withdrawal of the two indexers, they should be
designed so that the gear is locked into position as long as either
indexer is more than, say, 30\% inserted. Only when one indexer is more
than 70\% withdrawn is it clear of the gear. This way, small errors in
timing of the insertion and withdrawal of the two indexers will never
leave the gear entirely unlocked.

This approach can be used to drive a toothed wheel forwards by one tooth
every clock cycle. When the four-phase clock cycle is put into reverse,
the gear will also move in reverse, as each step in this cycle is itself
reversible. A similar mechanism was described by Tom Moore (personal communication).

If we use the two ``Do nothing'' intervals to ``Restore the second
indexer to its position just prior to step 3'' and ``Drive the second
indexer forwards by the distance between two teeth'', then we can move
forwards (or backwards) by two teeth every clock cycle.

\subsection{Design for a vacuum dielectric differential electrostatic
comb
drive}\label{design-for-a-vacuum-dielectric-differential-electrostatic-comb-drive}

\subsubsection{Classic comb drives}\label{classic-comb-drives}

\begin{figure}[htbp]
  \centering
  \hypertarget{fig:217-picture-1}{}%
  \includegraphics[width=3.9375in,height=0.72\textheight,keepaspectratio]{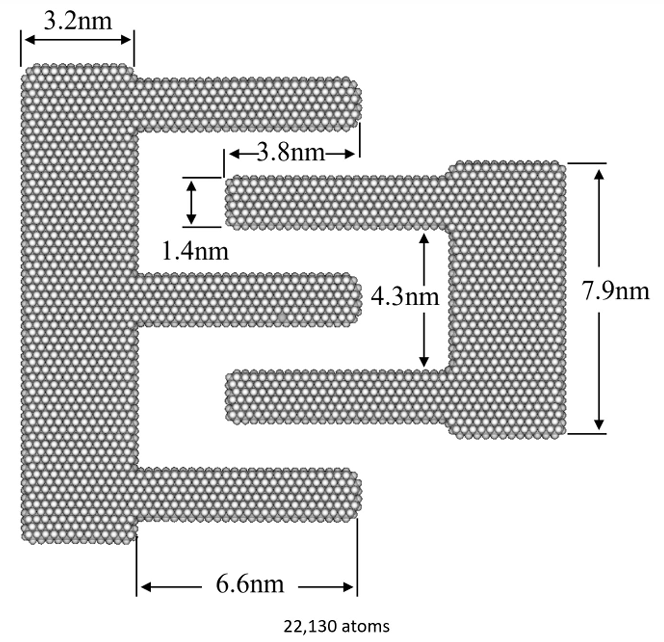}
  \caption{Classic electrostatic comb drive. Image owned by Nanofactory CBN;
    reproduced with permission.}
  \label{fig:classic-electrostatic-comb-drive}
\end{figure}

The classic comb drive involves tines separated by vacuum or air
\cite{REF128,REF129}. This can be scaled to an atomically precise design
using either boron-doped diamond (per the available B from triethyl
borate feedstock; the design shown is courtesy of Sheldon Haird) or an
alternative design in which the tines are covered with graphene to
provide electrical conductivity, while mechanical strength to keep the
tines straight in the presence of van der Waals forces is provided by
the diamond supporting structure (Figure~\ref{fig:classic-electrostatic-comb-drive}).

\begin{figure}[htbp]
  \centering
  \hypertarget{fig:218-picture-1}{}%
  \includegraphics[width=5.4375in,height=0.72\textheight,keepaspectratio]{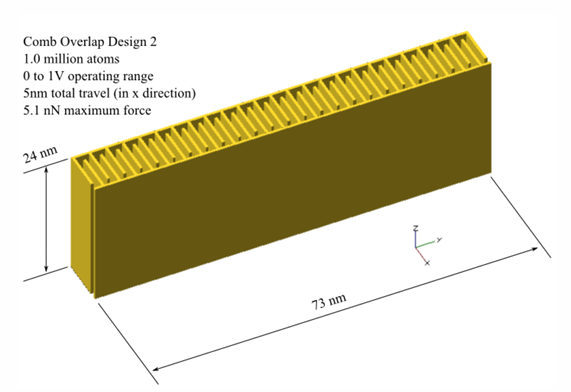}
  \caption{Classic comb drive with a specific set of design parameters.
    Image owned by Nanofactory CBN; reproduced with permission.}
  \label{fig:classic-comb-drive-with-a-specific-set-of-design-parameters}
\end{figure}

Figure~\ref{fig:classic-comb-drive-with-a-specific-set-of-design-parameters}
shows the classic design with a specific set of parameters.

This design meets the baseline force, travel, and leakage requirements
for the SRU; its atom count and volume remain major design constraints.
When we assume a dielectric constant of 5.7 for diamond
\cite{REF073} and consider that the force generated by a comb drive is
proportional to the dielectric constant, an idealized comparison
at unchanged geometry predicts approximately
5.7 times the force with diamond rather than vacuum as the dielectric.
This suggests size savings might be possible.

If we used diamond between the tines, the analysis of (a) the leakage
current and breakdown voltage of diamond and (b) the drag when the tines
slide over the dielectric during comb drive actuation would both be more
complex. However, if we adopt vacuum as our dielectric, both of these
issues become simpler to analyze, and the analysis itself is both easier
to understand and less prone to error.

In the classic design, current through the 2 nm vacuum gap assumed below is
small enough that it can be neglected. As we assume atomically precise
surfaces with no asperities, irregularities or particles to facilitate a
conductive path from one plate to another, the theoretical tunneling
current (which is substantially smaller than our leakage limit) should be
applicable. To put it another way, if we design a classic eutactic comb
drive with vacuum as the dielectric, the leakage current should be well
within our requirements.

The final issue is how to convert this solid diamond design into AP
Blocks. One general approach is to build the structural elements such as
tines and the supports for the tines from AP Blocks whose surfaces are
terminated with Ge radicals, like those illustrated in
\hyperref[molecular-lego-blocks-using-interfacial-ge]{Molecular LEGO
blocks using interfacial Ge (Section~\ref*{molecular-lego-blocks-using-interfacial-ge})} and
\hyperref[simple-ap-blocks-using-ge]{Simple AP Blocks using Ge (Section~\ref*{simple-ap-blocks-using-ge})}. The
electrical components could be made from graphene and conductive
nanotubes, such as the (4,4) nanotube (see \hyperref[wires]{Wires (Section~\ref*{wires})}).
Graphene sheets composed of several hundred carbon atoms could be attached to the structural elements by bonding radical sites on the graphene to the Ge radical sites on the supports.

Another approach would be to use dipolar bonds to link diamond blocks
for structural elements (see
\hyperref[decomposing-large-structures-into-small-blocks]{Decomposing
large structures into small blocks (Section~\ref*{decomposing-large-structures-into-small-blocks})}). Conductive elements might be
composed of nanotubes and various graphene structures. For example,
graphene strips with B- and N-terminated edges could be used (see
\hyperref[decomposition-into-graphene-strips]{Decomposition into
graphene strips (Section~\ref*{decomposition-into-graphene-strips})}). An atomically precise design for a comb drive should
be feasible. Further research to design and analyze specific atomically
precise designs is needed.

\begin{figure}[htbp]
  \centering
  \begin{minipage}[b]{3.0000in}
    \centering
    \hypertarget{fig:219-differential-comb-drive}{}%
    \includegraphics[width=\linewidth,height=0.62\textheight,keepaspectratio]{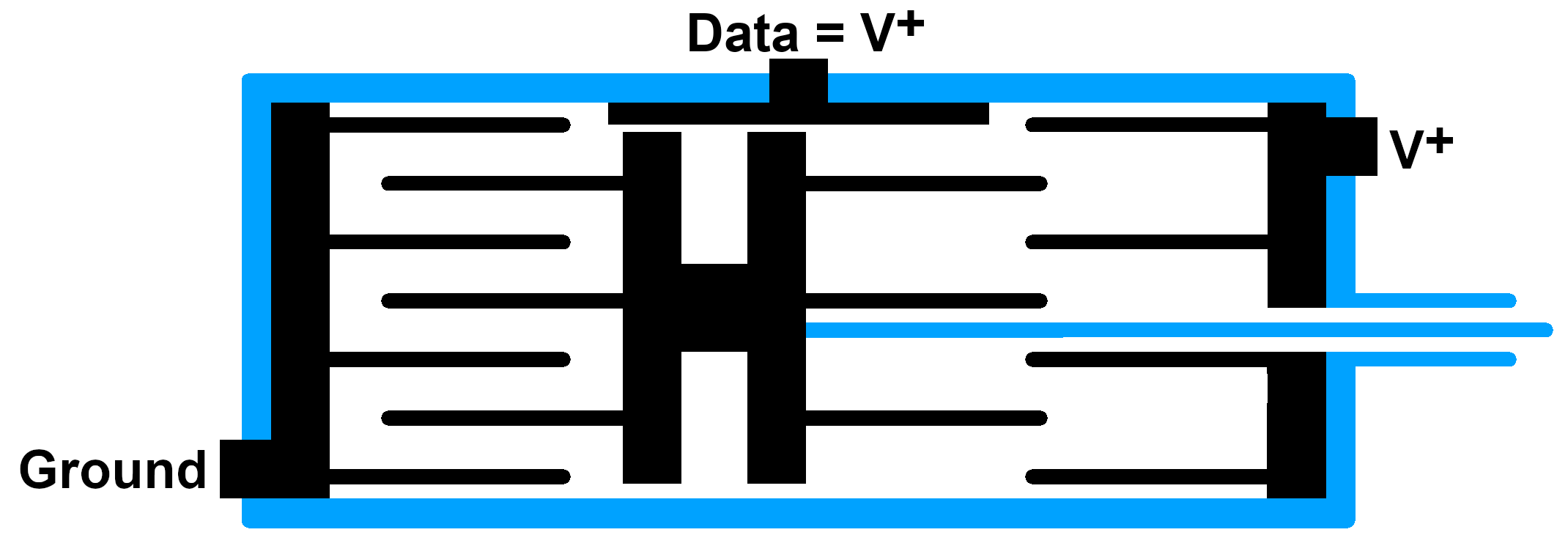}

    \smallskip (a)
  \end{minipage}%
  \hspace{0.015in}%
  \begin{minipage}[b]{3.0000in}
    \centering
    \hypertarget{fig:220-differential-comb-drive}{}%
    \includegraphics[width=\linewidth,height=0.62\textheight,keepaspectratio]{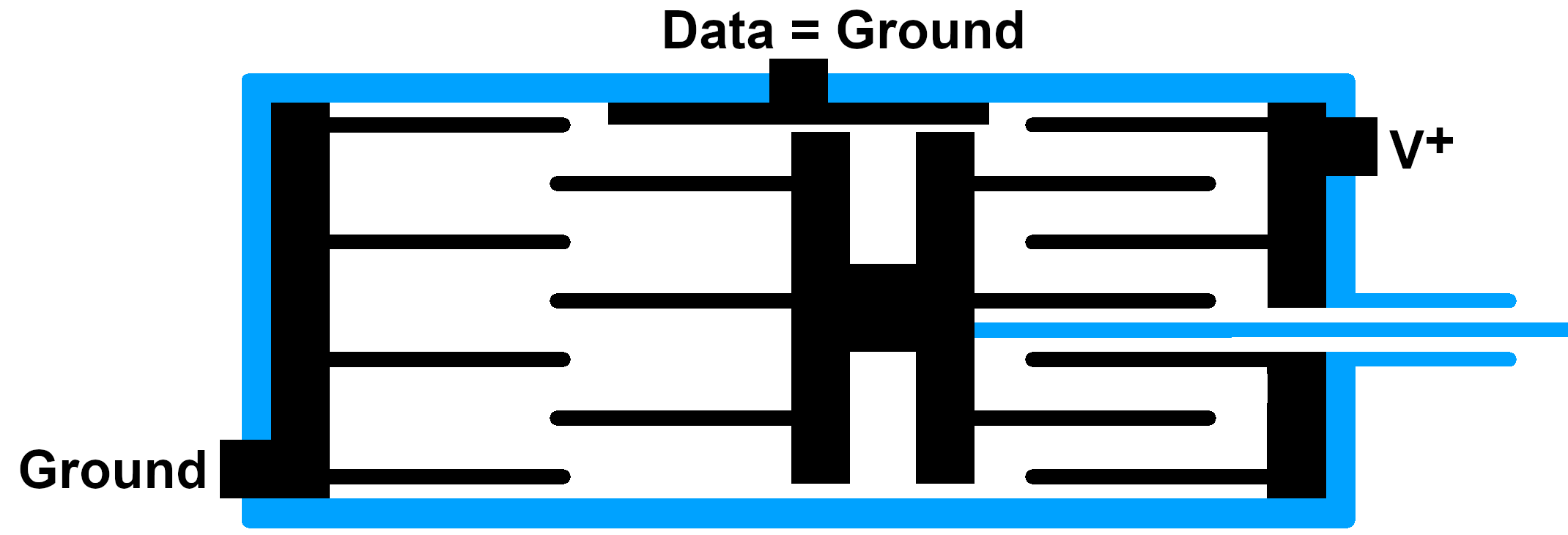}

    \smallskip (b)
  \end{minipage}%
  \caption{Atomically precise differential comb drive displacement states: (a) Data =
    V+; (b) Data = Ground.}
  \label{fig:atomically-precise-differential-comb-drive-displacement-states}
\end{figure}

The cartoon in Figure~\ref{fig:atomically-precise-differential-comb-drive-displacement-states} is for an atomically precise design which is
described in the following paragraphs.

\subsubsection{Direct tunneling between vacuum-separated graphene
electrodes}\label{direct-tunneling-between-vacuum-separated-graphene-electrodes}

For two clean graphene sheets separated by a vacuum gap in UHV, the
leakage mechanism at sub-nanometer to nanometer separations is expected
to be direct quantum tunneling. The dominant material parameter is the
graphene work function. Measurements and analyses of graphene commonly
place the work function near that of graphite, approximately 721 zJ (4.5
eV) -- 737 zJ (4.6 eV). Yu et al. \cite{REF069} note a graphite-like
value near 737 zJ (4.6 eV) as a useful reference point.

The current density was estimated using a Simmons/\hyperref[glossary:glo-053]{WKB} direct-tunneling
model. Simmons \cite{REF068} derived the standard thin-barrier tunneling
expression for electrodes separated by an insulating film, including the
case of an arbitrary barrier profile; a vacuum gap can be treated as the
limiting case in which the insulating barrier height is set primarily by
the electrode work function. For a first estimate, the barrier is
modeled at zero bias as a rectangular barrier of height

\begin{equation}
\Phi \simeq W_G \simeq 721.0\,\mathrm{zJ}\quad (4.5\,\mathrm{eV}).
\end{equation}

The barrier becomes trapezoidal when tilted by the applied voltage \(V\) across a gap \(d\). Neglecting
image-force lowering, atomic-scale roughness, and momentum-selection
effects, the intermediate-bias Simmons form may be written approximately
as

\begin{equation}
\begin{aligned}
J &\approx \frac{e}{2\pi h d^2}\Biggl[\left(\Phi-\frac{eV}{2}\right)
\exp\left(-\frac{4\pi d}{h}\sqrt{2m\left(\Phi-\frac{eV}{2}\right)}\right)  \\
&\qquad - \left(\Phi+\frac{eV}{2}\right)
\exp\left(-\frac{4\pi d}{h}\sqrt{2m\left(\Phi+\frac{eV}{2}\right)}\right)\Biggr],
\end{aligned}
\label{eq:simmons-tunneling}
\end{equation}

where \(e\) is the elementary charge, \(h\) is the Planck constant, \(d\) is the
vacuum separation, \(\Phi\) is the barrier energy, \(m\) is the free-electron mass,
and \(V\) is the applied bias.

Equation~\eqref{eq:simmons-tunneling} should be regarded as an order-of-magnitude tunneling
estimate, not as a substitute for an atomistic nonequilibrium
Green's-function calculation.

Using \(\Phi=721.0\) zJ (4.5 eV), Table~\ref{tab:vacuum-gap-tunneling} summarizes estimated leakage current densities for the listed gaps and applied biases.

\hypertarget{tab:014-vacuum-gapdapplied-biasvelectric-fieldestimatedjcurrentper-nm20-5-nm1-v2}{}
\begin{longtable}[]{@{}
  >{\centering\arraybackslash}p{(\linewidth - 8\tabcolsep - 4\arrayrulewidth) * \real{0.1252}}|
  >{\centering\arraybackslash}p{(\linewidth - 8\tabcolsep - 4\arrayrulewidth) * \real{0.1415}}|
  >{\centering\arraybackslash}p{(\linewidth - 8\tabcolsep - 4\arrayrulewidth) * \real{0.1446}}|
  >{\centering\arraybackslash}p{(\linewidth - 8\tabcolsep - 4\arrayrulewidth) * \real{0.1583}}|
  >{\centering\arraybackslash}p{(\linewidth - 8\tabcolsep - 4\arrayrulewidth) * \real{0.1093}}@{}}
\caption{Estimated tunneling current across vacuum gaps at selected applied biases.}
\label{tab:vacuum-gap-tunneling}\\\hline
\begin{minipage}[b]{\linewidth}\centering
\textbf{Vacuum gap\\
\(d\)}\strut
\end{minipage} & \begin{minipage}[b]{\linewidth}\centering
\textbf{Applied bias\\
\(V\)}\strut
\end{minipage} & \begin{minipage}[b]{\linewidth}\centering
\textbf{Electric field}
\end{minipage} & \begin{minipage}[b]{\linewidth}\centering
\textbf{Estimated\\
\(J\)}\strut
\end{minipage} & \begin{minipage}[b]{\linewidth}\centering
\textbf{Current\\
per nm\(^{2}\)}\strut
\end{minipage} \\\hline
\endfirsthead
\multicolumn{5}{c}{Table \thetable\ (continued)}\\\hline
\begin{minipage}[b]{\linewidth}\centering
\textbf{Vacuum gap\\
\(d\)}\strut
\end{minipage} & \begin{minipage}[b]{\linewidth}\centering
\textbf{Applied bias\\
\(V\)}\strut
\end{minipage} & \begin{minipage}[b]{\linewidth}\centering
\textbf{Electric field}
\end{minipage} & \begin{minipage}[b]{\linewidth}\centering
\textbf{Estimated\\
\(J\)}\strut
\end{minipage} & \begin{minipage}[b]{\linewidth}\centering
\textbf{Current\\
per nm\(^{2}\)}\strut
\end{minipage} \\\hline
\endhead
\endlastfoot
0.5 nm & 1 V & 2 V/nm & \(\sim\)\(2 \times 10^{5}\)
A/cm\(^{2}\) & \(\sim\)2 nA \\\hline
1.0 nm & 1 V & 1 V/nm & \(\sim\)3 A/cm\(^{2}\) & \(\sim\)30 fA \\\hline
2.0 nm & 2 V & 1 V/nm & \(\sim\)10\textsuperscript{-8} A/cm\(^{2}\)
& \(\sim\)10\textsuperscript{-22} A \\\hline
\end{longtable}

These values are best interpreted logarithmically. The exponential
sensitivity to distance is the main result. For a 721.0 zJ (4.5 eV)
vacuum barrier, the WKB decay constant is approximately

\begin{equation}
\kappa = \frac{\sqrt{2\,m\,\Phi}}{\hbar} \simeq 10.9\,\mathrm{nm}^{-1},
\label{eq:notation-12-019}
\end{equation}

so the transmission factor scales roughly as

\begin{equation}
T \sim \exp(-2\,\kappa\,d).
\label{eq:notation-12-020}
\end{equation}

Consequently, reducing the vacuum gap from 1.0 nm to 0.5 nm increases
the tunneling probability by approximately

\begin{equation}
\exp\left(2\kappa(0.5\,\mathrm{nm})\right) \sim 5 \times 10^4.
\end{equation}

This exponential dependence also implies that an uncertainty of only 0.1
nm in the effective separation changes the predicted current by roughly
a factor of

\begin{equation}
\exp(2\kappa\,(0.1\,\mathrm{nm})) \sim 9.
\label{eq:notation-12-022}
\end{equation}

Thus, the estimate is not precise at the atomic scale unless the
separation and electrode geometry are specified with comparable
precision.

The calculated values omit image-potential lowering of the vacuum
barrier, which would tend to increase the current. They should therefore
not be interpreted as conservative upper bounds on leakage. Monolayer
graphene near charge neutrality has finite \hyperref[glossary:glo-042]{quantum capacitance}, so some
of the applied voltage can appear as a shift of the graphene chemical
potentials rather than as an electrostatic drop across the vacuum gap.
For gaps of 0.5--2.0 nm, this correction is typically a
factor-of-order-unity effect and does not change the qualitative
conclusion. The unmodified-barrier Simmons model predicts leakage in the
tens-of-femtoamps-per-square-nanometer range for a 1 nm vacuum
separation at 1 V and approximately 10\(^{-22}\) A/nm\(^{2}\) for a 2 nm separation at
2 V. The robust conclusion is the extreme sensitivity of leakage to the
effective gap and barrier profile; a more complete calculation including
image-potential effects would be required to establish the actual
leakage current.

As the total area of all four differential comb drives (see
\hyperref[electrostatically-active-area-of-four-differential-comb-drives]{Electrostatically active area of four differential comb drives (Section~\ref*{electrostatically-active-area-of-four-differential-comb-drives})}) is 1,920 nm\(^{2}\),
and our estimated leakage current is 10\textsuperscript{-22}
A/nm\(^{2}\), our estimated total leakage current per SRU
will be 1.9 \(\times\) 10\textsuperscript{-19} A. \(P = VI\), giving us about \(3.8 \times 10^{-19}\) watts of lost power from leakage current per
SRU. As our power budget per SRU is 10\textsuperscript{-9} watts, this
is less than a billionth of our power budget.

In summary, vacuum-separated graphene electrodes provide a comparatively
well-defined limiting case for leakage estimation. For 2 V across a 2 nm
gap, leakage should be negligible.

\subsubsection{Notation}\label{notation-1}

Table~\ref{tab:principal-symbols} summarizes the symbols and units used below.

One differential comb drive consists of two opposing comb actuators acting on one shared shuttle. Four differential comb drives are installed; one pair is enabled at a time, either S1 and S2 or D1 and D2. Only one drive in the selected pair changes state during each clock phase. Here, active refers to membership in the selected pair, not simultaneous switching. An active pair therefore means two complete differential comb drives.

\begin{figure}[htbp]
  \centering
  \hypertarget{fig:221-cartoon-of-a-comb-drive-with-all-dimensions-and-their-names-shown}{}%
  \includegraphics[width=4.34in,height=0.72\textheight,keepaspectratio]{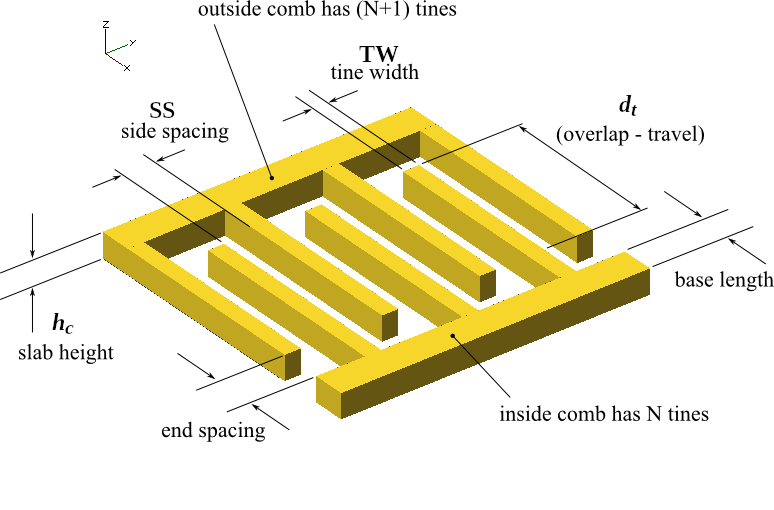}
  \caption{Comb drive dimensions and their names. Drawing repeated from
    Figure~\ref{fig:comb-drive-geometry-and-dimensional-notation}.}
  \label{fig:comb-drive-dimensions-and-their-names}
\end{figure}

The notation used in the equations for the various dimensions and
materials parameters is shown in the diagram in Figure~\ref{fig:comb-drive-dimensions-and-their-names}, which illustrates
a MEMS scale comb drive using vacuum as its dielectric. With that
notational issue out of the way, we proceed with the discussion.

\subsubsection{The design}\label{the-design}

This alternative design is for a differential comb drive driven by
2 volts, with a 2 nm shuttle throw and a force of 1 nN.

The Side Spacing (\(\mathrm{SS}\)) is the distance between tines, that is, the
distance between the facing conductive coverings of the diamond tines.
A continuous carbon nanotube around each tine is a conceptually simple
example; the choice and construction of the conductive covering remain
open. The
\(\mathrm{SS}\) is 2.0 nm. The Tine Width (\(\mathrm{TW}\)) of each tine is 2.5 nm, including the
conductive covering. As \(N\) = 6, the inside comb has 6 tines and the outside
comb has 7 tines. There are 2 \(\times\) \(N\) = 12 insulating vacuum layers between
tines that are \(\mathrm{SS}\) = 2.0 nm in thickness. This makes the comb drive total
thickness:

\begin{equation}
\begin{aligned}
\text{Total thickness} &= 12\,\mathrm{SS}+(6+7)\,\mathrm{TW} \\
&=12(2\,\mathrm{nm})+13(2.5\,\mathrm{nm})=56.5\,\mathrm{nm}.
\end{aligned}
\label{eq:units-12-023}
\end{equation}

The slab height \(h_c\) is in a direction at right angles to the thickness. We
can set the height of the comb drive to whatever value is convenient for
our design. We set the height \(h_c\) of the comb drive to 10 nm.

The length is at right angles to both the height \(h_c\) and the thickness.
The total length changes as the comb drive extends and contracts.

The actuator throw is denoted by \(d_t\) (labeled ``Throw'' in Figure~\ref{fig:comb-drive-dimensions-and-their-names}). The length consists of the following components (with \(d_t = 2\,\mathrm{nm}\)):

\begin{quote}
The overlap is 3 nm when the comb drive is in its contracted position, 2
nm of throw plus 1 nm of margin.

The overlap is 1 nm when the comb drive is in its extended position
because of the 1 nm of margin.

The end spacing is 1.5 nm (when the comb drive is in its contracted
position). There are 2 ends, which doubles the contribution of the end
spacing to the total length.

The base length is 3.5 nm. The base length contributes twice to the
total length, once at each end.
\end{quote}

The total length in the contracted position (going sequentially through
the lengths): 3 nm (overlap) + 2 \(\times\) 1.5 nm (twice the end spacing) + 2 \(\times\)
3.5 nm (twice the base length) = 13 nm.

The total length in the extended position is the length in the
contracted position + the throw. This is 13 nm + 2 nm = 15 nm.

The dimensions, throw margin, and tine count are collected in Table~\ref{tab:vacuum-drive-parameters}.

In summary, the length is 13 nm (when contracted), the height is 10 nm,
and the thickness is 56.5 nm. This gives a total volume of 7,345
nm\(^{3}\) for a single comb actuator when contracted. When
extended it would occupy 8,475 nm\(^{3}\). A single
differential comb drive would occupy 7,345 nm\(^{3}\) + 8,475
nm\(^{3}\), as one opposing comb actuator will be contracted and the other
extended, giving 15,820 nm\(^{3}\). \textbf{Four such
differential comb drives would occupy 63,280 nm\(^{3}\).}

\subsubsection{Parameter values}\label{parameter-values}

The following are the parameter values used to define these four
electrostatic differential comb drives. Here \(V_{\mathrm{comb}}\) is the volume of a single comb actuator, and \(V_{\mathrm{drive}}\) is the volume of one differential comb drive.

\begin{table}[htbp]
\centering\small
\caption{Vacuum differential comb-drive inputs and outputs, using the same columns as the baseline comparison in Table~\ref{tab:hbn-drive-parameters}.}
\label{tab:vacuum-drive-parameters}
\label{eq:notation-12-024}
\begin{tabular}{@{}p{0.27\linewidth}|p{0.14\linewidth}|p{0.22\linewidth}|p{0.27\linewidth}@{}}
\hline
\textbf{Parameter} & \textbf{Symbol} & \textbf{Value} & \textbf{Role / assumption} \\\hline
Side spacing & \(\mathrm{SS}\) & \(2.0\,\mathrm{nm}\) & Input; vacuum gap \\\hline
End spacing & --- & \(1.5\,\mathrm{nm}\) & Input \\\hline
Base length & --- & \(3.5\,\mathrm{nm}\) & Input \\\hline
Tine width & \(\mathrm{TW}\) & \(2.5\,\mathrm{nm}\) & Input; includes sheath \\\hline
Slab height & \(h_c\) & \(10\,\mathrm{nm}\) & Input \\\hline
Relative permittivity & \(\epsilon_r\) & 1 & Vacuum assumption \\\hline
Vacuum permittivity & \(\epsilon_0\) & \(8.85\times10^{-12}\,\mathrm{F}/\mathrm{m}\) & Physical constant \\\hline
Voltage & \(V\) & \(2\,\mathrm{V}\) & Input \\\hline
Tine count & \(N\) & 6 & Input; 7 outer tines \\\hline
Actuator thickness & --- & \(56.5\,\mathrm{nm}\) & Calculated \\\hline
Throw margin & --- & \(1.0\,\mathrm{nm}\) & Input \\\hline
Shuttle throw & \(d_t\) & \(2\,\mathrm{nm}\) & Input; no transmission \\\hline
Raw shuttle force & \(F\) & \(\sim1.06\,\mathrm{nN}\) & Calculated \\\hline
Actuator length & --- & \(13\text{--}15\,\mathrm{nm}\) & Contracted--extended \\\hline
Volume per actuator & \(V_{\mathrm{comb}}\) & \(7{,}345\text{--}8{,}475\,\mathrm{nm}^3\) & Contracted--extended \\\hline
Volume per drive & \(V_{\mathrm{drive}}\) & \(\sim15{,}820\,\mathrm{nm}^3\) & Two opposing actuators \\\hline
Capacitance per drive & \(C\) & \(2.1\,\mathrm{aF}\) & Calculated \\\hline
\end{tabular}
\end{table}

\subsubsection{Electrostatic equations and
force}\label{electrostatic-equations-and-force-1}

For one opposing comb actuator, the contracted and extended overlaps are 3 nm and 1 nm, respectively. The corresponding active areas and area change are:

\begin{subequations}
\begin{align}
A_{\mathrm{contracted}} &= h_c(3\,\mathrm{nm})2N = 360\,\mathrm{nm}^2 \label{eq:units-12-025} \\
A_{\mathrm{extended}} &= h_c(1\,\mathrm{nm})2N = 120\,\mathrm{nm}^2 \label{eq:units-12-026} \\
\Delta A_{\mathrm{comb}} &= h_c d_t 2N = 240\,\mathrm{nm}^2. \label{eq:units-12-027}
\end{align}
\end{subequations}

Evaluating Eq.~\eqref{eq:comb-force} for the vacuum-design inputs gives:

\begin{equation}
\begin{aligned}
F &= \frac{N\,V^2\,\epsilon_r\,\epsilon_0\,h_c}{\mathrm{SS}} \\
&= \frac{6 \times (2\,\mathrm{V})^2 \times 1 \times (8.85 \times 10^{-12}\,\mathrm{F}/\mathrm{m}) \times (10 \times 10^{-9}\,\mathrm{m})}{2.0 \times 10^{-9}\,\mathrm{m}} \approx 1.06 \times 10^{-9}\,\mathrm{N}.
\end{aligned}
\label{eq:units-12-028}
\end{equation}

\subsubsection{Electrostatically active area of four differential comb
drives}\label{electrostatically-active-area-of-four-differential-comb-drives}

Using the contracted and extended areas in Eqs.~\eqref{eq:units-12-025} and~\eqref{eq:units-12-026}, the electrostatically active area of one differential comb drive is \(A_{\mathrm{drive}} = A_{\mathrm{contracted}} + A_{\mathrm{extended}} = 360\,\mathrm{nm}^2 + 120\,\mathrm{nm}^2 = 480\,\mathrm{nm}^2\). The two drives in the selected clock pair have \(A_{\mathrm{active}} = 2A_{\mathrm{drive}} = 960\,\mathrm{nm}^2\). \textbf{All four installed differential comb drives have} \(A_{\mathrm{installed}} = 4A_{\mathrm{drive}} = 1{,}920\,\mathrm{nm}^2\). This last value is the total area used in the leakage estimate for the installed set.

\subsubsection{Capacitance of differential comb
drives}\label{capacitance-of-differential-comb-drives}

The capacitance of a single differential comb drive, using Eq.~\eqref{eq:notation-12-015} with \(A=A_{\mathrm{drive}}\), is:

\begin{equation}
C = \frac{\epsilon_0\epsilon_r\,A_{\mathrm{drive}}}{\mathrm{SS}} = \frac{(8.85 \times 10^{-12}\,\mathrm{F}/\mathrm{m})\,(480 \times 10^{-18}\,\mathrm{m}^2)}{2 \times 10^{-9}\,\mathrm{m}} \approx 2.1 \times 10^{-18}\,\mathrm{F}.
\label{eq:units-12-029}
\end{equation}

Here \(\epsilon_r = 1\) is the relative permittivity of vacuum,
\(\epsilon_0 \approx 8.85 \times 10^{-12}\,\mathrm{F}/\mathrm{m}\) is the vacuum permittivity, the area \(A_{\mathrm{drive}}\) of the two opposing comb actuators within one differential comb drive was derived in the previous
section as 480 nm\(^{2}\), and the spacing between plates is
the side spacing SS specified as 2.0 nm for this vacuum-dielectric alternative.

\textbf{The combined capacitance of the two differential comb drives in the selected clock pair is 4.2 aF.}

There are four differential comb drives, but only two of them are active
at any given time.

\subsubsection{Electronic time constant and
heat}\label{electronic-time-constant-and-heat-1}

The resistance quantum \(R_K\approx25{,}812\,\Omega\), introduced in Eq.~\eqref{eq:units-07-061}, gives a characteristic scale for resistances through atomically precise nanojunctions.

A molecular circuit might involve a few such junctions, making 100 k\(\Omega\)
(10\(^{5}\) \(\Omega\)) a plausible resistance. This gives an RC time
constant of:

\begin{equation}
\tau = RC \approx (4\times25{,}812\,\Omega)(2.1\times10^{-18}\,\mathrm{F}) \approx 0.22\times10^{-12}\,\mathrm{s},
\end{equation}

or less than one picosecond. This is three orders of magnitude margin
compared with our requirements of \(\sim\)one nanosecond, as we
require a bandwidth comfortably above our clock frequency of 100 MHz.

Leakage current across a 2.0 nm vacuum gap at two volts is negligible.

\subsubsection{Summary of vacuum electrostatic differential comb
drive}\label{summary-of-vacuum-electrostatic-differential-comb-drive}

This electrostatic differential comb drive, four of which could replace
the main h-BN differential comb drives that drive the SRU in the
baseline design, has a 2 nm throw and can apply a 1 nN force. Its 2 V operation, in place of the baseline 0.19 V, would require a revised supply or voltage boosting (Section~\ref{voltage-boosting}). Two
differential comb drives are active at a time: either (a) S1 and S2 or
(b) D1 and D2. All four are never active at the same time. Leakage
current at two volts between tines over a 2.0 nm gap is negligible.
Capacitance of a single differential comb drive is \(2.1 \times 10^{-18}\) F. A typical resistance of four atomically
precise electrical connections in series might be 100,000 \(\Omega\). The
resulting RC time constant (electronic switching time) is less than one
picosecond, much faster than the approximately 1,000 ps electrical-response requirement for operation at 100 MHz. The two active differential comb drives have a
combined total capacitance of \(4.2 \times 10^{-18}\) F. This
capacitance does not change during actuation of the comb drive but
instead remains constant. All four differential comb drives have a combined total
volume of \(\sim\)63,280 nm\(^{3}\). Adding an
allowance to account for supporting structures, the total volume for four vacuum-dielectric comb drives proposed as an alternative to run an SRU
should be less than 80,000 nm\(^{3}\).

\subsection{Power for a daughter}\label{power-for-a-daughter-1}

\subsubsection{Batteries}\label{batteries}

Batteries add additional design and implementation overhead but might
offer advantages in some scenarios. They are not in the baseline, but
might be useful both as an opportunity and a risk mitigation strategy.
Battery operation would likely be required for less than a second, just
enough time for the daughter SRU to attach its three feet, each making contact with two pillars, to the six contact pillars, after which the contact pillars would provide power to
the daughter.

A mechanical battery has low energy density, but would work reliably and
be relatively simple to design and manufacture. It could be manufactured
in the fully wound state and ejected from the daughter SRU after use,
allowing recovery of the space that it occupied.

A candidate one-shot bootstrap source might be a hydrogen--fluorine fuel
cell. At 210 K both H\(_{2}\) and F\(_{2}\) are gases, while the HF reaction product
is liquid rather than solid. The fluorine and HF chamber could be lined
with a fluorine-terminated Si-up SiC\((111)\) surface, which is remarkably
chemically inert. An atomically precise membrane containing negatively
charged proton-conducting pores would transport protons from the
hydrogen compartment while excluding fluoride ions. The principal
remaining uncertainties are the design and stability of the membrane's
active sites, electron transfer at the fluorine electrode, and
prevention of liquid HF from obstructing the reaction interface.

\subsection{Extrusion Mechanism}\label{extrusion-mechanism}

\subsubsection{Staggered pegs}\label{staggered-pegs}

An alternative approach, available for risk mitigation, would be to
adopt the method proposed for the Merkle--Freitas Hydrocarbon Molecular
Assembler \cite[Sec.~4.11.3.4, item~10]{REF006}. In this method, we
start with a series of pegs inserted into small holes around the shell
of the daughter. By exerting force on the pegs, the shell can be moved
incrementally out of the extrusion port. Each peg can then be moved to
another hole in the shell that is closer to the parent. That is, a ring
of holes around the shell is filled with pegs, and then the subsequent
rings of holes, initially empty, are available for the pegs to be moved
to as the daughter is gradually extruded from the parent.

In more detail, each peg is pulled outward through the extrusion port by
a spring attached to the inside shell of the parent. Each spring is weak
enough that the peg to which it is attached can be pulled back by the
internal assembly arm of the parent, but is strong enough that, taken
collectively, the sum of the spring forces will reliably move the
daughter out of the parent through the extrusion port. Initially, each
peg rests against a stop on the parent that prevents the daughter from
sliding further out the extrusion port, even though it is being pulled
by a spring attached to the parent. Then, the internal assembly arm of
the parent successively moves each peg to the next hole, where it is no
longer against the stop. At some point, the force pulling the daughter
out is large enough to exceed the force pushing it in, at which point it
wants to slide out, but is prevented by the remaining pegs that are up
against the stops. The remaining pegs, which are now preventing the
daughter from sliding out, continue to be pulled out and put in their
new holes. Eventually, all the pegs have been placed in their new holes,
and the daughter slides out one "step" into its new position.

When only the last peg is holding the daughter in place, the daughter
might be "tipped" in the extrusion port. If this is an issue, a more
complex design that locks the daughter in place until all the pegs have
been moved and then abruptly unlocks the daughter at multiple points
(rather than a single point), allowing the daughter to slide smoothly and
without tilting, could be used.

It is worth noting that the small holes in the shell of the daughter will not
cause leaks during extrusion. This is because the extrusion sleeve
extends long sidewalls after the parent SRU has been extruded from
\emph{its} parent. As long as the holes in the shell are shorter than
the length of the sidewalls of the extrusion sleeve, liquid entering the
holes will not be able to enter the parent but will remain confined in
the holes.~We refer to these sidewalls as the ``Extrusion Sleeve'' or ES
for short.

A major purpose of the extrusion mechanism is to maintain a vacuum tight
seal during the extrusion process. The entry of any molecules of gas or
liquid into the interior of the SRU is highly undesirable, and the
probability of such entry during a replication cycle should be kept very
low. For more on this topic,
see~\hyperref[sliding-seal-extrusion-risk-mitigation]{Sliding Seal
Extrusion Risk Mitigation (Section~\ref*{sliding-seal-extrusion-risk-mitigation})}.

\subsubsection{\texorpdfstring{The MacArthur
Mechanism}{The MacArthur Mechanism}}\label{the-macarthur-mechanism-1}

A second alternative mechanism, also available for risk mitigation,
might adapt \hyperref[the-demux]{MacArthur's atomically precise proposal
for a demultiplexer (Section~\ref*{the-demux})}. In MacArthur's proposal, two rods labeled A and B
with knobs on them are rotated, extended and retracted in a specific
pattern that moves an orthogonal rod lying across them either forwards
or backwards along their length.

To adapt this approach, take 2N rods, divided into A rods and B rods,
and distribute them around the base of the daughter to be extruded.
Assume the A and B rods only have knobs at one location along their
lengths (although it would be possible to have a few knobs, if this was
thought desirable) unlike the A and B rods in the demux, which had many
knobs along the entire long length of their A and B rods. That is, to
extrude the shell we use short rods rather than the long rods used in
the demultiplexer application. When the A or B rods rotate, their knobs
can rotate into transverse slots in the shell of the daughter, locking
the rod and the shell together. There are many slots along the length of
the shell. When the knobs are rotated out of the slots in the shell the
rod is not locked to the shell and is free to move independently of it.

Start with the A-rod knobs locked into their slots on the shell, and the
B-rod knobs free of their slots. The A-rods are in their "back" position,
while the B-rods are in their "forward" position.

\begin{enumerate}
\def\labelenumi{\arabic{enumi}.}
\item
  The A rods move forward and the B rods move back. 
  The A rods are engaged, so the daughter slides out one step, 
  while the B rods are disengaged, so their movement back does not move the daughter.
\item
  The A and B rods both rotate 90\textdegree. This causes the A rods to disengage, and the B rods to engage.
\item
  The A rods move back and the B rods move forward.
  The B rods are engaged, so the daughter slides out one step, 
  while the A rods are disengaged, so their movement back does not move the daughter.
\item
  The A and B rods both rotate -90\textdegree. This causes the A rods to engage, and the B rods to disengage.
\end{enumerate}

Repeat steps 1-4 as needed to extrude the shell.

It is worth noting that the MacArthur mechanism has wide utility in a
variety of applications. It is fully reversible conceptually, and with
proper design and reduced speed can approach thermodynamic reversibility
as closely as might be desired. That is, there are no fundamentally
irreversible steps in its operation, nothing that ``snaps'' or
``clicks'', no springs or latches, just continuously and smoothly moving
mechanical operations. We can have many knobs and a short moving element
that comes into contact with only one or a few knobs (as in the demux),
or we can have one or a few knobs that come into contact with a long
moving element (as in the example of the daughter being extruded from
the parent). Either works, and the number of knobs in contact with the
moving element can be adjusted as might be desired.

\subsection{Sliding Seal Extrusion Risk
Mitigation}\label{sliding-seal-extrusion-risk-mitigation}

\begin{figure}[htbp]
  \centering
  \hypertarget{fig:222-picture-1}{}%
  \includegraphics[width=1.875in,height=0.72\textheight,keepaspectratio]{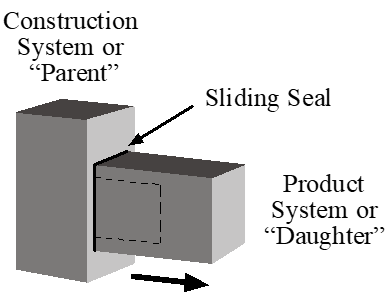}
  \caption{Sliding seal between the daughter shell and the parent extrusion sleeve.}
  \label{fig:sliding-seal-between-the-daughter-shell-and-the-parent-extrusion-sleeve}
\end{figure}

In the SRU concept the daughter is extruded from the parent during a
10\(^{5}\) second (\(\sim\)28 hour) replication cycle.
This extrusion process ideally assumes that a sliding seal exists
between the shell of the extruded daughter and the extrusion sleeve of
the parent (Figure~\ref{fig:sliding-seal-between-the-daughter-shell-and-the-parent-extrusion-sleeve}).

\subsubsection{Analysis of sliding seal risk when using hexagonal
blocks}\label{analysis-of-sliding-seal-risk-when-using-hexagonal-blocks}

\begin{figure}[htbp]
  \centering
  \hypertarget{fig:223-19-hexagonal-blocks-assembled-into-a-hexagonal-segment-of-a-wall}{}%
  \includegraphics[width=2.0in,height=0.72\textheight,keepaspectratio]{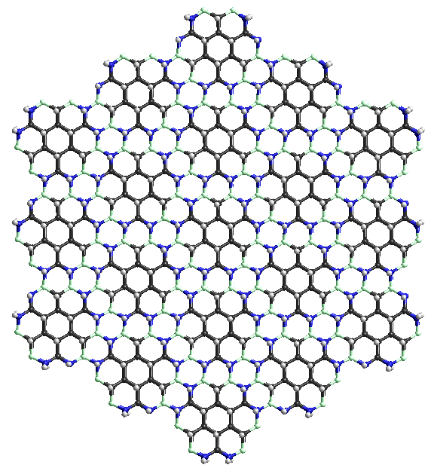}
  \caption{Nineteen hexagonal blocks assembled into a wall segment. Drawing
    repeated from Figure~\ref{fig:nineteen-hexagonal-blocks-tiling-a-segment-of-a-wall}.}
  \label{fig:nineteen-hexagonal-blocks-assembled-into-a-wall-segment}
\end{figure}

Hexagonal blocks incorporating B and N should be able to tile the plane,
as illustrated by the 19 identical hexagonal AP Blocks shown assembled in Figure~\ref{fig:nineteen-hexagonal-blocks-assembled-into-a-wall-segment}. See
\hyperref[decomposition-of-hexagonal-diamond-into-hexagonal-blocks]{Decomposition
of hexagonal diamond into hexagonal blocks (Section~\ref*{decomposition-of-hexagonal-diamond-into-hexagonal-blocks})}. A single block is linked by
24 dipolar bonds to its neighboring blocks. Assuming each dipolar bond
is 260 zJ (1.6 eV), 24 such bonds would result in each block being bound
into the wall by 6,240 zJ (39 eV).

See \hyperref[leakage-of-h2-through-a-sliding-seal]{Leakage of H\(_{2}\)
through a sliding seal (Section~\ref*{leakage-of-h2-through-a-sliding-seal})} for the analysis of sliding seal leakage when
using shells composed of such blocks. The conclusion is that the
estimated failure rate per SRU per replication cycle from this cause
should be less than \(3.2 \times 10^{-11}\). This more than meets
our failure rate requirement of \textless0.1\% per replication cycle
(see \hyperref[sru-failure-handling]{SRU Failure Handling (Section~\ref*{sru-failure-handling})}). This cause
of SRU failures should not be a significant risk.

Larger contaminant molecules should have a significantly lower
probability of entering through the sliding seals.

\subsubsection{Other candidate blocks}\label{other-candidate-blocks}

Analysis of sliding seal leakage for other candidate blocks proposed for
the shell is a topic for future research.

One such block would use dipolar bonds on four sides of a rectangular
block. A view of four such blocks, assembled into a four block unit by
dipolar bonds, is shown in Figure~\ref{fig:top-view-of-four-joined-bno-molecular-lego-blocks}. See
\hyperref[bno-molecular-lego-that-bond-on-four-sides]{BNO Molecular LEGO
that bond on four sides (Section~\ref*{bno-molecular-lego-that-bond-on-four-sides})} for further details.

\begin{figure}[htbp]
  \centering
  \hypertarget{fig:225-picture-1}{}%
  \includegraphics[width=3.125in,height=0.72\textheight,keepaspectratio]{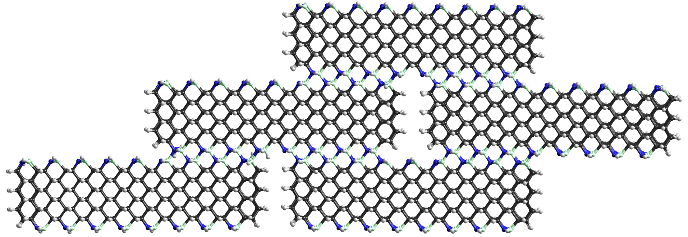}
  \caption{Five molecular LEGO blocks assembled into a wall. Drawing repeated
    from Figure~\ref{fig:rectangular-molecular-lego-blocks-assembled-into-a-wall}.}
  \label{fig:five-molecular-lego-blocks-assembled-into-a-wall}
\end{figure}

Five LEGO like AP Blocks (see \hyperref[molecular-lego]{Molecular LEGO (Section~\ref*{molecular-lego})})
are shown in Figure~\ref{fig:five-molecular-lego-blocks-assembled-into-a-wall} and could also be used for the shell.

\begin{figure}[htbp]
  \centering
  \hypertarget{fig:226-picture-1}{}%
  \includegraphics[width=2.6in,height=0.72\textheight,keepaspectratio]{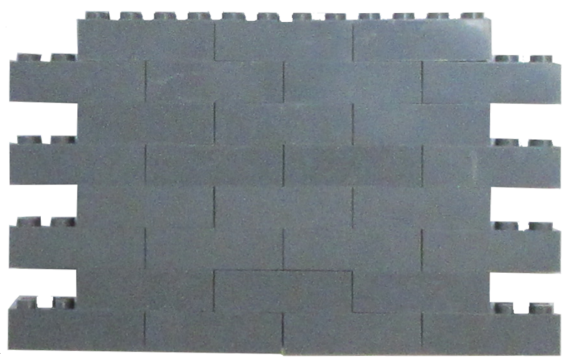}
  \caption{LEGO bricks illustrating wall assembly. Image repeated from
    Figure~\ref{fig:lego-wall-made-from-stacked-struts}.}
  \label{fig:lego-bricks-illustrating-wall-assembly}
\end{figure}

LEGO like AP Blocks can be assembled much like LEGO bricks. The example in Figure~\ref{fig:lego-bricks-illustrating-wall-assembly} shows LEGO bricks assembled into a wall, while the LEGO like AP
Blocks in Figure~\ref{fig:five-molecular-lego-blocks-assembled-into-a-wall} have likewise been assembled into a wall.

LEGO bricks can be used to illustrate a design for a shell and extrusion
port (the extrusion sleeve is not shown in this design exercise), and
to show the daughter being extruded from the extrusion
port (Figure~\ref{fig:lego-model-of-a-shell-assembled-from-interlocking-blocks}).

The following risk mitigation strategies were developed prior to the
sliding seal analysis shown above, which suggests these mitigation
strategies might not be required. They are presented here because (1)
they deal with this risk should it be realized, (2) they show design
alternatives that could prove useful for dealing with other risks, and
(3) they will be useful in providing higher performance alternatives in
future designs.

The following strategies are presented in no particular order.

\subsubsection{First strategy}\label{first-strategy}

The replication cycle of an SRU, 10\(^{5}\)
seconds, gives sufficient time to cycle the die
between feedstock solution when the SRUs are
absorbing feedstock, and vacuum when the daughters are being extruded.
This immerses each SRU in feedstock part of the time, and puts
it in vacuum part of the time.

We keep the existing SRU architecture but add an internal tank to the
SRU that can hold enough feedstock to enable the construction of a
daughter SRU. This is possible because the internal volume of an SRU can
be made as large as might be desired by sufficiently extending its
longest dimension.

The outside cross-section of an SRU is 100 nm \(\times\) 60 nm. Assuming walls
approximately 1 nm thick, the corresponding internal cross-section is
approximately 98 nm \(\times\) 58 nm = 5,684 nm\(^{2}\). Extending the SRU by one
nanometer therefore adds approximately 5,684 nm\(^{3}\) of tank volume.
Tetraethylgermane has a density of approximately 3.16 molecules/nm\(^{3}\) and
contains eight carbon atoms per molecule, giving approximately 25.28
carbon atoms/nm\(^{3}\). Each nanometer of extension therefore adds
approximately 5,684 \(\times\) 25.28 \(\approx\) 143,692 carbon atoms to the stored
feedstock. Extending the two 100 nm walls and two 60 nm walls requires
approximately 320 nm\(^{3}\) of diamond, or 320 \(\times\) 176 = 56,320 carbon atoms.
The net carbon inventory added per nanometer of extension is therefore
approximately 87,372 atoms. On this simplified carbon-equivalent
calculation, storing enough feedstock to construct a 100-million-atom
SRU requires approximately 100,000,000/87,372 \(\approx\) 1,145 nm of additional
length, giving a total SRU length of approximately 1,645 nm.

Note that this 1,645 nm length already takes into account the additional
carbon atoms needed to build the tank itself.

The resulting system operates in two phases, which keep alternating
until all sites on the die are occupied by SRUs.

\begin{enumerate}
\def\labelenumi{\arabic{enumi}.}
\item
  \textbf{Feedstock ingestion phase:} We first flood the dies with
  feedstock. During this phase, each SRU pumps feedstock into its
  internal tank. The tank is big enough to hold all the feedstock
  required to build an SRU.
\item
  \textbf{SRU construction and extrusion phase:} We pump down the
  chamber that holds the dies, producing a vacuum. Each SRU then
  manufactures and extrudes a daughter SRU, using the feedstock from its
  internal tank. These daughter SRUs are then attached to the die
  surface.
\end{enumerate}

This architecture reduces the difficulty of the task of the sliding
seal. During extrusion, the sliding seal must prevent anything from
entering the SRU from the external environment. If the external
environment is a good quality vacuum, the rate at which contaminants
enter the system should be reducible to a tolerable rate.

If the rate at which contaminants can enter the SRU is sufficiently
reduced, we can operate in a regime where the probability of
contaminants entering the internal SRU environment during a replication
cycle falls below the threshold that allows operation for the duration
of multiple replication cycles without the entry of any contaminants.

This approach requires a chamber over the dies that can both hold
feedstock solution and be pumped down to a good quality vacuum,
alternating between the two states as required.

If sliding seals leak, this approach should effectively mitigate the leakage.
However, it requires a larger SRU (1,645 nm in length, as compared with
500 nm), takes more time for a replication cycle, reduces the number of
SRUs that can fit on the die surface, and requires more support
equipment (a chamber that can alternate between vacuum and liquid
feedstock).

\subsubsection{Second strategy}\label{second-strategy}

\begin{figure}[htbp]
  \centering
  \hypertarget{fig:228-commercial-multi-stage-rotary-seal}{}%
  \includegraphics[width=4.875in,height=0.72\textheight,keepaspectratio]{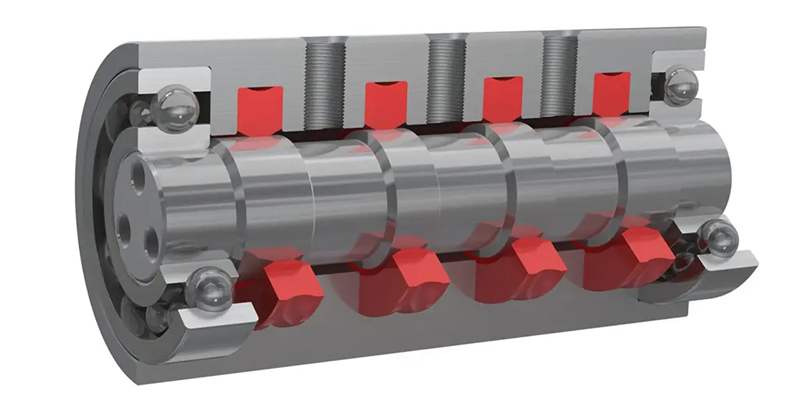}
  \caption{Commercial multistage rotary seal. Image source: AHP Seals, ``Swivel Seals'' \cite{AHPSealsSwivel}.}
  \label{fig:commercial-multistage-rotary-seal}
\end{figure}

This strategy uses multistage sliding seals combined with pumps between stages. Each stage
would pump into the preceding stage, thereby maintaining a higher
quality vacuum than the preceding stage. Additional stages would be
added until the desired quality of vacuum was achieved. This strategy is
employed successfully on the macroscale and should be adaptable to our
case at the molecular scale. The major disadvantage is the requirement
for active pumping (Figure~\ref{fig:commercial-multistage-rotary-seal}).

\begin{figure}[htbp]
  \centering
  \hypertarget{fig:229-picture-1}{}%
  \includegraphics[width=4.875in,height=0.72\textheight,keepaspectratio]{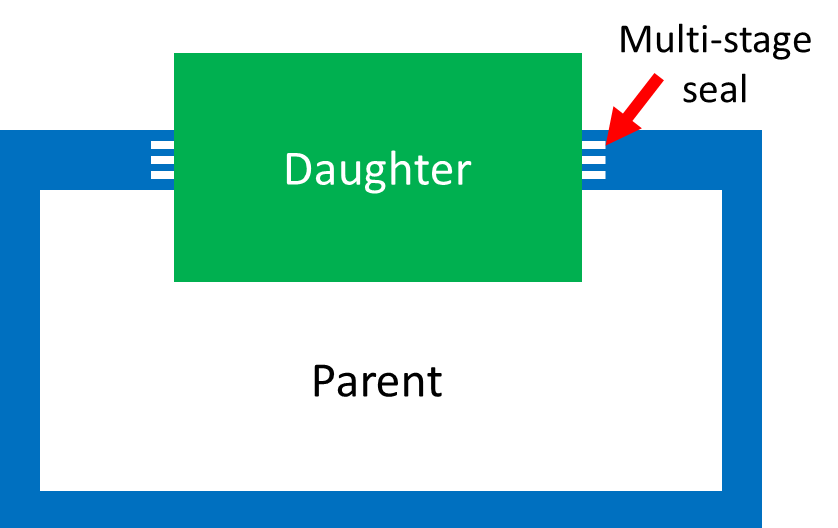}
  \caption{Multistage seal concept for daughter extrusion.}
  \label{fig:additional-view-of-a-multistage-seal}
\end{figure}

Figure~\ref{fig:additional-view-of-a-multistage-seal} shows a multistage seal concept for daughter extrusion.

\subsubsection{Third Strategy}\label{third-strategy}

The interior of the SRU would be filled with a pressurized inert gas,
such as helium. During extrusion of the daughter, any tendency to leak
into the interior would be countered by the flow of the inert gas in the
opposite direction. This strategy requires a pump in the SRU to pump the
inert gas into the SRU, and a filter to pass the inert gas and reject
everything else.

\subsubsection{Fourth Strategy}\label{fourth-strategy}

In this strategy, we keep the interior of the fabricator in vacuum and
isolate it by an airlock. Blocks are exported from the fabricator
through the airlock. The rest of the SRU is flooded. Only the parts of the shell required for structural support are retained; the rest are eliminated.

As the build volume, and therefore the size of the airlock(s), will be
limited (the build volume might be 15 \(\times\) 15 \(\times\) 15 nm), this strategy
should not significantly increase the volume of the SRU, even if we need
a series of airlocks, each with better quality vacuum, to export blocks
from the interior of the fabricator and make them accessible to the
interior assembly arm. Exposing blocks to feedstock might exclude the
design option of using AP Blocks that had surfaces that reacted with
feedstock, which would be a drawback of this approach.

An optimization that this strategy might enable would be the elimination
of either the internal or the external assembly arm (but not both), as
the barrier between the two could be removed, allowing one of them to
carry out the functions of both.

A potential advantage of this strategy would be to open a wider range of
possible architectures for a nanofactory. Only enough of the shell would
need to be retained to seal off the fabricator and for mechanical
support of the major components in the interior of the SRU, such as the
base of the internal and external assembly arms, the feet, the
demultiplexer, the daughter extrusion port, and the like. As most of
this mechanical support function has already been taken over by the
space frame, most of the shell and a significant part of the mass of the
SRU could be eliminated.

The fabricator itself, if manufactured from AP Blocks in solution, would
have to be pumped down once it had been made vacuum tight.

However, a flooded SRU might rule out fusion of blocks as an assembly
option. The reactive block surfaces required for block-block fusion
would be directly exposed to the feedstock. Unless the feedstock was
designed so that it did not react with the reactive surfaces of the
blocks, this feedstock-block reaction might cause problems. If dipolar
bonds between nitrogen and boron were sufficiently unreactive with the
feedstock solution, one could imagine bonding blocks together with dipolar
bonds when they were immersed in feedstock solution. However, the use of
radical coupling reactions, using, for example, carbon, silicon or
germanium radicals, would be more problematic. Of concern would be the
ability to make wires and graphene sheets. Wires, by definition, must be
conductive. Long, thin conductive structures are often continuously
bonded, implying the use of non-bonded assembly methods might be
inconvenient for electrically conductive structures such as wires. It
would be convenient to make wires from segments of (4,4) carbon SWNT.
Several options are available, including synthesis of short segments
\(\sim\)1 nm in length (64 C atoms, see \hyperref[wires]{Wires (Section~\ref*{wires})})
or even 0.5 nm (32 C atoms). Such short segments might be exported from
the fabricator as usual if the unterminated ends do not react with the
feedstock solution. Alternatively, the C atoms at the ends of the short
segments could be replaced with B and N. Complementary B and N atoms at
the ends of the short segments would allow them to be assembled if they
do not react with the feedstock.

The flooded SRU proposal differs significantly from the Freitas biphase
assembler \cite{REF037}. In that proposal, the fabricator floats freely
in solution, manufactures parts (corresponding to AP Blocks in the SRU)
and extrudes them into solution. The parts are then assembled in
solution by an assembler, also floating in solution, into product. The
parts must be soluble, imposing a constraint on the space of allowable
parts, and must be designed so they cannot self-assemble while floating
in solution, imposing a second constraint on the parts. Finally, it must
be possible to identify and bind to each part uniquely in solution,
distinguishing it from all other parts regardless of orientation when it
encounters the binding site, imposing a third constraint on their design
space. None of these constraints are present in the flooded SRU
approach, as AP Blocks are made by mechanosynthesis in vacuum (as in the
Freitas biphase assembler) but are then not released freely into
solution but remain positionally controlled when transferred from the
fabricator through the airlock to the interior assembly arm of the SRU.
They are bound by a gripper, but the same gripper might be used on
multiple AP Blocks, as the blocks are distinguished from each other by
their position and orientation -- which is controlled, rather than
random. AP Blocks are then positionally controlled during assembly and
never have an opportunity to clump together at random in an uncontrolled
fashion.

Although the flooded SRU is a possible alternative, we do not pursue it
in the present paper. We simply point out that this possibility exists
and might significantly reduce the atom count of the SRU. However, an
``airlock'' mechanism to allow blocks to be moved out of the vacuum
inside the fabricator and into the feedstock now internal to the SRU
would need to be added, and strategies for dealing with block assembly
in the presence of feedstock would be required. The design of certain
mechanical components, such as the differential comb drives, would also
have to be reviewed either to ensure correct operation in liquid or to
provide localized vacuum.

\subsubsection{Fifth Strategy}\label{fifth-strategy}

In this strategy, we maintain the surface of the die in vacuum at all
times, and pipe feedstock to the SRUs through nanofluidic channels
etched into the surface of the die. We outline the general issues
involved in this approach in the following section.

\paragraph{E-beam lithography}\label{e-beam-lithography}

E-beam lithography (EBL) is a high-resolution and precise lithographic
technique used to create nanoscale patterns, such as nanofluidic
channels, on various substrates, including silicon dies. Etching and
bonding, and sacrificial-layer methods, offer candidate fabrication
approaches \cite{Wang2017Nanofluidic}. The following is an example
of an etched-channel process; the materials and sealing steps must be
chosen for the intended substrate and feedstock:

\begin{enumerate}
\def\labelenumi{\arabic{enumi}.}
\item
  Substrate preparation: The substrate, typically a silicon die, is
  cleaned to remove contaminants, and a thin layer of an
  electron-sensitive resist material (either positive or negative
  resist) is spin-coated onto the surface.
\item
  Exposure: The coated substrate is placed in an e-beam lithography
  system, where a focused beam of electrons is scanned across the resist
  layer, following a predetermined pattern corresponding to the desired
  nanofluidic channel design. The electron beam causes chemical changes
  in the resist material, either breaking down the polymer chains
  (positive resist) or crosslinking them (negative resist).
\item
  Development: After exposure, the substrate is immersed in a developer
  solution. Development removes exposed regions for positive resist or unexposed regions for negative resist, revealing the patterned mask. Openings in the mask expose the substrate where nanofluidic channels are to be etched.
\item
  Etching: The patterned resist layer serves as a mask for etching the
  nanofluidic channels into the substrate. This can be done using either
  wet or dry etching techniques, such as reactive ion etching (RIE) or
  deep reactive ion etching (DRIE), which selectively remove material
  from the exposed areas of the substrate, creating the nanofluidic
  channels.
\item
  Resist removal: Once the etching process is complete, the remaining
  resist material is removed, leaving behind the nanofluidic channels
  etched into the substrate.
\item
  Sealing the channel: To cover and seal the nanofluidic channels, a
  bonding process is employed. This typically involves attaching a
  transparent material, such as glass or a polymer, onto the etched
  substrate using techniques like anodic bonding, fusion bonding, or
  adhesive bonding. This step encloses the nanofluidic channels and
  creates a sealed micro- or nanofluidic device.
\end{enumerate}

The length of the nanofluidic channels can vary depending on the
application requirements, ranging from a few \textmu{}m to several mm or even
cm. However, as the channel length increases, the potential for issues
like increased fluidic resistance and fabrication complexity may also
rise.

E-beam lithography enables the fabrication of nanofluidic channels with
widths and heights down to tens of nanometers, offering high resolution
and precision for various applications in fields such as molecular
biology, nanotechnology, and analytical chemistry.

Compatibility with the actual feedstock and suitability of a penetrable
covering film remain to be established.

\paragraph{Covering material}\label{covering-material}

The choice of covering material for sealing micro- or nanofluidic
channels depends on factors such as transparency, chemical
compatibility, biocompatibility, bonding technique compatibility, and
mechanical properties. Of the common materials, we require a thin film
that can be penetrated by an atomically precise system made by the SRU.
This suggests the use of thin films:

\begin{itemize}
\item
  Candidate membrane materials include silicon nitride, silicon dioxide (SiO\(_{2}\)),
  and various metal thin films
\item
  Thickness range: Tens of nanometers to several \textmu{}m
\item
  Advantages: Can be deposited directly onto the substrate using
  techniques like chemical vapor deposition (CVD) or physical vapor
  deposition (PVD), and can be used as a barrier layer or as part of a
  multilayered covering
\end{itemize}

\paragraph{Sacrificial layer}\label{sacrificial-layer}

When using a thin film to cover and seal nanofluidic channels, a
sacrificial material is typically employed to fill the channels
temporarily during the deposition process. This prevents the thin film
from closing off or clogging the channels during deposition.

The process typically involves the following steps:

\begin{enumerate}
\def\labelenumi{\arabic{enumi}.}
\item
  Filling the channels: After the nanofluidic channels are etched into
  the substrate, they are filled with a sacrificial material, such as a
  polymer, photoresist, or even a metal that can be later removed
  selectively without damaging the substrate or the deposited thin film.
\item
  Thin film deposition: With the channels filled, the thin film can be
  deposited on the substrate using techniques like chemical vapor
  deposition (CVD) or physical vapor deposition (PVD), depending on the
  chosen material. The thin film covers the entire substrate, including
  the filled channels.
\item
  Sacrificial material removal: Once the thin film deposition is
  complete, the sacrificial material is removed from the channels using
  a selective removal process, such as wet etching, dry etching, or
  thermal decomposition. This process uncovers the nanofluidic channels,
  which are now sealed by the thin film layer.
\end{enumerate}

The use of sacrificial materials is a common practice in micro- and
nanofabrication processes where sealing of delicate features is
required. It is important to choose a sacrificial material that is
compatible with the substrate, thin film material, and the intended
application to ensure successful fabrication and functionality of the
final device.

\paragraph{Filling channels with sacrificial
materials}\label{filling-channels-with-sacrificial-materials}

Filling nanofluidic channels with sacrificial material without spilling
excess material onto the surface of the die can be challenging. However,
there are several methods to achieve this with minimal residue or excess
material on the die surface:

\begin{enumerate}
\def\labelenumi{\arabic{enumi}.}
\item
  Controlled deposition: By using techniques such as spin coating, spray
  coating, or inkjet printing, it is possible to control the amount of
  sacrificial material deposited on the die surface. By optimizing the
  deposition parameters, such as spin speed, deposition time, or
  printing pattern, the material can be selectively applied to fill the
  channels without excessive spillover.
\item
  Surface treatment: Applying a surface treatment or modifying the
  surface properties of the die, such as by using a hydrophobic or
  hydrophilic coating, can help confine the sacrificial material to the
  channels, minimizing its spread on the surface.
\item
  Viscosity control: Adjusting the viscosity of the sacrificial material
  can help control its flow and spread on the die surface. A higher
  viscosity material is less likely to spread or spill over onto the
  surface, making it easier to fill the channels with minimal residue.
\item
  Removal of excess material: After filling the channels, any excess
  sacrificial material on the die surface can be removed through a
  cleaning process, such as a rinse with a solvent, or by using a
  mechanical removal technique like a doctor blade or a soft squeegee.
  It is crucial to ensure that the cleaning process does not damage the
  substrate or dislodge the sacrificial material from the channels.
\item
  Sequential processing: In some cases, the sacrificial material can be
  deposited in a two-step process. First, the material is deposited to
  fill the channels, followed by a selective removal or planarization
  step to remove excess material from the die surface. This can be done
  using techniques like chemical-mechanical polishing (CMP) or selective
  etching.
\end{enumerate}

The choice of method depends on the specific requirements of the
fabrication process, the properties of the sacrificial material, and the
dimensions of the nanofluidic channels. Careful process optimization and
control are critical to successfully filling the channels without
leaving excessive residue on the die surface.

\paragraph{Open questions}\label{unanswered-at-this-time}

\begin{enumerate}
\def\labelenumi{\arabic{enumi}.}
\item
  How to develop a die fabrication process that creates leakproof
  nanofluidic channels of the correct dimensions to carry feedstock to all
  SRUs on a die.
\item
  How the die fab process simultaneously allows for the creation of
  appropriate contact pillars on the surface in parallel with the
  nanofluidic channels.
\item
  How to flow bulk feedstock into the nanofluidic channels in the die
  (presumably from the edge of the die).
\item
  How each SRU can "drill" through to tap into the feedstock in a
  nanofluidic channel while maintaining a seal during and after the
  drilling process.
\item
  How product is removed from the vacuum chamber.
\end{enumerate}

These problems are likely solvable, but it's unclear whether the cost
and delays are justified as compared with the alternatives. This awaits
further analysis.

\subsubsection{Conclusion}\label{conclusion}

A preliminary review of possible strategies for mitigating the risk of
leakage during extrusion of the daughter from the parent shows that
there are several options available should this become an issue.

\clearpage
\section{Opportunities}\label{opportunities}

\subsection{Future research in electromechanosynthetic (EMS)
reactions}\label{future-research-in-electromechanosynthetic-ems-reactions}

Recall that \hyperref[glossary:glo-056]{electromechanosynthesis} (EMS) denotes mechanosynthesis involving controlled electron transfer or the use of charged molecular groups in the reaction. EMS
reactions are a fertile area for future research. While we have so far considered EMS primarily for generating H\(_2\), several reactions involving AzAdam come to
mind:

\begin{equation}
\text{HAbst-H(GeRad)} + \text{AzAdam}^{+} \rightarrow \text{HAbst-GeRad} + [\text{AzAdam-H}]^{+}
\end{equation}

This repeats Eq.~\eqref{eq:habst-azadam-h-transfer}, already mentioned as appropriate for future research. Another might be:

\begin{equation}
\text{GeRad-CH}_{2}  + \text{AzAdam}^{+} \rightarrow \text{GeRad} + \bigl[\text{AzAdam-CH}_{2}\bigr]^{+}
\end{equation}

This could potentially provide a CH\(_{2}\) deposition tool that would not
apply force to the workpiece to release the CH\(_{2}\). The donation of the CH\(_{2}\)
would proceed when an electron, provided either from a nearby wire with
an appropriate voltage or from a nearby positionally controlled electron
donor group, was donated to the AzAdam-CH2+.

An alternative reaction that might be energetically more favorable for
making AzAdam-CH2+ is:

\begin{equation}
\text{HAbst-CH}_{2} \text{(GeRad)} + \text{AzAdam}^{+} \rightarrow \text{HAbst-GeRad} + \bigl[\text{AzAdam-CH}_{2}\bigr]^{+}
\end{equation}

Similar reactions to make AzAdam-CC+ might be:

\begin{equation}
\text{GeRad-CC} + \text{AzAdam}^{+} \rightarrow \text{GeRad} + [\text{AzAdam-CC}]^{+}
\end{equation}

\begin{equation}
\text{HAbst-CC(GeRad)} + \text{AzAdam}^{+} \rightarrow \text{HAbst-GeRad} + [\text{AzAdam-CC}]^{+}
\end{equation}

\subsubsection{``Donating'' and ``abstracting''
electrons}\label{donating-and-abstracting-electrons}

Further research is needed on the more general process of ``donating''
and ``abstracting'' electrons within the framework of positionally
controlled molecular tools, much as we might donate or abstract H, to
facilitate desired EMS reactions.

Related precedents exist in STM-induced single-molecule synthesis, where
tunneling electrons and voltage pulses have been used to break bonds,
form bonds, and change redox states after positional manipulation of
adsorbates; however, the systematic design of reusable molecular tools
whose charge state is deliberately set and then used for positionally
controlled electron donation or abstraction appears to remain largely
unexplored in the mechanosynthesis literature \cite{REF009,REF059,REF086,REF090,REF109,REF110,REF111,REF112,REF113,REF114}.

Two specific reactions for generating charged groups which might fruitfully be investigated are the following electron-attachment reaction and the AzAdam ionization recalled from Eq.~\eqref{eq:azadam-ionization}:

\begin{equation}
\text{GeRad-CC} + \text{e}^{-} \rightarrow \text{GeRad-CC}^{-}
\end{equation}

\begin{equation}
\text{AzAdam} \rightarrow \text{AzAdam}^{+} + \text{e}^{-}
\end{equation}

The resulting charged group could then be positioned, much like any
other molecular tool, either to participate directly in a reaction or to
donate or abstract an electron from a reaction. Groups with high
electron affinity would be useful as electron acceptors. Positionally
controlled electron carriers require a balance: the electron must be
bound strongly enough to remain attached during transport but weakly
enough to transfer to the intended acceptor. Electron affinities in the
approximate range of 160--480 zJ (1--3 eV) might be useful, depending on
the acceptor, temperature, applied electric field, and required
retention time.

Additional EMS reactions that come to mind which might fruitfully be
investigated are:

\begin{equation}
\text{AdamRad-CC}^{-} + \text{AdamRad} \rightarrow \text{AdamRad-CC-AdamRad} + \text{e}^{-}
\end{equation}

\begin{equation}
\bigl[\text{AzAdam-CH}_{2}\bigr]^{+} + \bigl[\text{AzAdam-CH}_{2}\bigr]^{+} + 2\,\text{e}^{-} \rightarrow 2\,\text{AzAdam} + \text{C}_{2} \text{H}_{4}
\end{equation}

\begin{equation}
[\text{AzAdam-H}]^{+} + \bigl[\text{AzAdam-CH}_{3}\bigr]^{+} + 2\,\text{e}^{-} \rightarrow 2\,\text{AzAdam} + \text{CH}_{4}
\end{equation}

Generation of C\(_{2}\)H\(_{2}\) (acetylene) might proceed by

\begin{subequations}\label{eq:acetylene-pathway}
\begin{align}
\bigl[\text{AzAdam-CH}_{2}\bigr]^{+}  + \bigl[\text{AzAdam-CH}_{2}\bigr]^{+}  &\rightarrow \bigl[\text{AzAdam-C}_{2}\text{H}_{4}\text{-AzAdam}\bigr]^{2+} \label{eq:acetylene-coupling} \\
\bigl[\text{AzAdam-C}_{2}\text{H}_{4}\text{-AzAdam}\bigr]^{2+} + 2\,\text{HAbst} &\rightarrow \bigl[\text{AzAdam-C}_{2}\text{H}_{2}\text{-AzAdam}\bigr]^{2+} + 2\,\text{HAbst-H} \label{eq:acetylene-h-abstraction} \\
\bigl[\text{AzAdam-C}_{2}\text{H}_{2}\text{-AzAdam}\bigr]^{2+} + 2\,\text{e}^{-} &\rightarrow 2\,\text{AzAdam} + \text{C}_{2} \text{H}_{2}. \label{eq:acetylene-release}
\end{align}
\end{subequations}

Brackets enclose each complete charged tool-bound species; the superscript outside the brackets denotes its total charge, without specifying precise charge localization. In the pathway in Eq.~\eqref{eq:acetylene-pathway}, \([\mathrm{AzAdam-C_2H_4-AzAdam}]^{2+}\) is the complex formed by two
AzAdam\(^{+}\) tools bonded to the two carbons in C\(_{2}\)H\(_{4}\). Once this complex is
formed, it might be possible to abstract two hydrogens from it, leaving
the complex of two AzAdam\(^{+}\) tools each bonded to one of the carbons in
C\(_{2}\)H\(_{2}\). Further examination of these proposed electromechanosynthetic
pathways to generate C\(_{2}\)H\(_{4}\) and C\(_{2}\)H\(_{2}\) is called for.

Future research into a much broader range of possibilities should be of
interest.

\subsection{The positional control of
electrons}\label{the-positional-control-of-electrons}

Mechanosynthetic reactions that use charged reactants require some
method of charging those reactants. This might be done by transferring
an electron to or from the tool from a charged probe. It might also be
done by transferring charge from one tool to another.

The concept of positionally controlling a single electron in the context
of electromechanosynthesis has not previously been fully explored. We
consider one tool that might both accept and donate an electron: HAbst.
We then consider a few of the possibilities.

HAbst has an electron affinity of \(\sim\)476 zJ (2.9689 eV)
\cite{REF106}. The transition from HAbst to HAbst\(^{-}\) might be
mediated by proximity to a negatively charged probe. Once HAbst\(^{-}\) is
available, it might transfer its electron to a reaction, such as
\([\text{AzAdam-H}]^{+} + \text{H-GeRad} + \text{e}^{-}
\rightarrow \text{AzAdam} + \text{H}_2 + \text{GeRad}\). This transfer might be
spontaneous, or it might be assisted. An assist might be to bond HAbst\(^{-}\)
to a second radical, as in

\begin{equation}
\text{HAbst}^{-} + \text{GeRad} \rightarrow \text{HAbst-GeRad} + \text{e}^{-}
\end{equation}

On this simplified energy balance, electron detachment from HAbst\(^{-}\)
requires approximately 476 zJ (2.97 eV), while formation of the
HAbst--GeRad bond releases approximately 769 zJ (4.8 eV) \cite{REF094}.
The net reaction is therefore exothermic by approximately 293 zJ (1.83
eV), before accounting for local electrostatic potentials and structural
relaxation.

\begin{figure}[htbp]
  \centering
  \hypertarget{fig:230-picture-1}{}%
  \includegraphics[width=5.8047in,height=0.72\textheight,keepaspectratio]{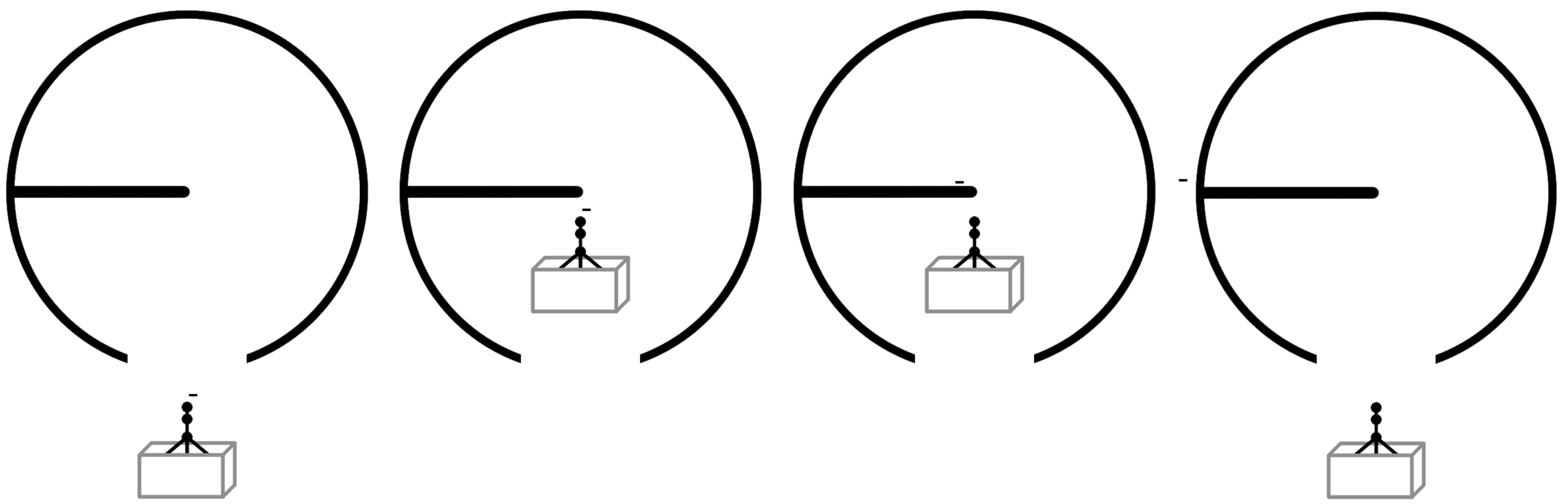}
  \caption{Conversion between mechanical and electrical energy using a charged tool and
    a conducting sphere.
    Left: a negatively charged HAbst\(^{-}\) outside a conductive fullerene sphere.
Center left: the negatively charged HAbst\(^{-}\) has been moved by mechanical
means (not shown) into the center of the conductive fullerene sphere.
Center right: the electron on the HAbst\(^{-}\) tunnels to the nanotube
extending from the left side of the conductive fullerene sphere. HAbst\(^{-}\)
must be within tunneling range (\(\sim\)1 nm) but outside of
bonding range (\(\sim\)0.5 nm) of the SWNT. Right: the electron
has moved from the center of the sphere to its surface, and the HAbst
has moved back outside the sphere.}
  \label{fig:conversion-between-mechanical-and-electrical-energy-using-a-charged-tool-and-a-conducting-sphere}
\end{figure}

Positionally controlled charged tools such as HAbst\(^{-}\) would also enable charge transfer across an electric field for various purposes. The Van de Graaff generator transfers charge from
outside a charged conductive (typically metallic) sphere to inside
through a hole in the sphere. This transfer is often mediated
mechanically by charge on a moving belt going through the hole. We might
build a molecular Van de Graaff generator in which charge transfer into
the conductive sphere (possibly a spherical fullerene) is mediated by
moving HAbst\(^{-}\) tools into the sphere, discharging them by bringing them
to within tunneling range (\textless{} \(\sim\)1 nm) of a
nanotube protrusion from the inside of the spherical fullerene (but not
within bonding range of \(\sim\)0.5 nm), and moving them back out
of the fullerene. This would enable build-up of high voltages
(\textgreater10 V) at the molecular scale by moving charged tools into
and discharged tools out of (or vice versa) an appropriately designed
molecular-scale conductive sphere. The energy required to add an electron to the negatively charged sphere is supplied as mechanical work done against electrostatic repulsion while moving the HAbst\(^{-}\) anion through the hole from just outside to just inside the sphere. This
converts mechanical energy into electrical energy. Conversion of
electrical to mechanical energy occurs when charged particles are moved
mechanically through electric fields (Figure~\ref{fig:conversion-between-mechanical-and-electrical-energy-using-a-charged-tool-and-a-conducting-sphere}).

The electron affinity of HAbst is \(\sim\)476 zJ (2.9689 eV)
\cite{REF106}, while the work function of a carbon SWNT is
\(\sim\)801 zJ (5 eV) \cite{REF109}. Repeated transfers of an
electron to the nanotube will increase the voltage on the conductive
fullerene sphere. In the ideal closed-conductor approximation, charge accumulated on
the outer surface produces no electric field in the cavity. This shielding
could allow transfer from an internal HAbst\(^{-}\) even when accumulated
charge inhibits transfer from outside. The charged tool itself produces
a field and induces charge on the inner surface; the aperture and
molecular scale of the proposed shell also limit this approximation.
Mechanical work would be required to move the charged tool into the
charged sphere, potentially converting mechanical energy into electrical
energy.

Summary: energy can be converted between electrical and mechanical forms
by using molecular scale apparatus that uses charged tools to move
charge with or against local electric fields. High voltages can be
generated by the mechanical motion of ionized molecular tools. These
high voltages can be used to ionize molecular tools. Alternatively, such
voltages can be used to apply force to charged molecular tools, or to
any charged molecular structure.

\subsection{Additional concepts for building 2 \textmu{}m
products}\label{additional-concepts-for-building-2-uxb5m-products}

\subsubsection{Abstract}\label{abstract-2}

There are many concepts for building 2 \textmu{}m product objects, given that we
start with SRUs on a surface. Two of these concepts were included in the
baseline and described in Section~\ref{how-to-build-2-uxb5m-products}. The remaining concepts are described
here as either risk mitigations or possible opportunities. Some of these
concepts were developed from conversations of the form "Why
couldn't we do something like \textless fill in the
blank\textgreater?" Sometimes the development process took unexpected
turns when specific implementation issues were considered in greater
detail.

\subsubsection{Introduction}\label{introduction-4}

Once enough SRUs have been built on a 1 cm\(^{2}\) die, it
will be necessary to manufacture products of some size. We here assume
that we want to build products up to 2 \textmu{}m in linear size, a canonical
product being a cube with dimensions 2 \textmu{}m \(\times\) 2 \textmu{}m \(\times\) 2 \textmu{}m, although any
product that fits within such a cube is assumed to be manufacturable if
the cube is manufacturable.

The manufacturing rate of the following concepts is not tracked, meaning
some concepts will manufacture product more slowly and others will
manufacture more rapidly if the die surface area devoted to
manufacturing is held constant. Alternatively, if we wish to manufacture
products at the same rate, the die's surface area devoted to
manufacturing will have to be increased or decreased appropriately.

We assume small products (smaller than the size of an SRU) are manufactured inside SRUs. They are exported into the surrounding liquid feedstock by means similar to SRU export and assembled there. The
assembly of these small products primarily uses such non-bonding methods
as dovetail joints, screw joints, bolts, pegs in holes, lap joints, van der Waals forces, and the like. Some bonded interactions
(dipolar bonds, some limited forms of bonded interactions) might also be
used. Products of an irregular shape could, if necessary, be exported in
a disposable shell that conformed to the cross-sectionally extruded
dimensions of an SRU.

In non-vacuum (or fluid) assembly, if vacuum regions within the final
product are necessary, then the vacuum will have to be created by some
post-manufacture method, such as pumping down the regions using vacuum
pumps, also manufactured for the purpose. Elevating the temperature
while pumping down the interior region to be evacuated (``baking out'')
is a proven method for improving the quality of the vacuum, as more
species become gases and therefore easier for the vacuum pumps to
remove. If this process is used, any temperature labile fragments would
need to be stabilized or disposed of until temperatures had been
reduced.

We also assume that finished products can be released into the
surrounding fluid. Fluid flow carries them out of the product
manufacturing area and to some suitable product collection and
processing area. It would also be possible to take advantage of the
propensity of product objects to sink or float: products that sink could
be collected from the bottom of the tank, while products that float
could be skimmed from the top.

If assembly in vacuum is needed, see Section~\ref{vacuum-assembly-in-a-product-assembly-chamber-pac}.

\begin{figure}[htbp]
  \centering
  \hypertarget{fig:232-picture-1839160990}{}%
  \includegraphics[width=3.6667in,height=0.72\textheight,keepaspectratio]{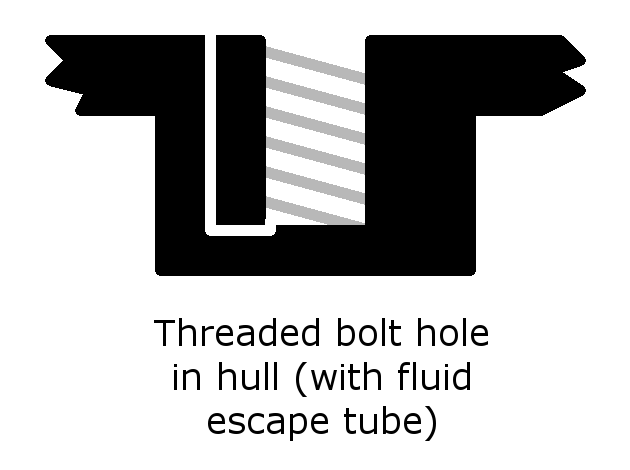}
  \caption{Attachment of an object to the exterior of an SRU shell.}
  \label{fig:attachment-of-an-object-to-the-exterior-of-an-sru-shell}
\end{figure}

In some concepts it might be useful to bolt objects to the exterior of
the shell (Figure~\ref{fig:attachment-of-an-object-to-the-exterior-of-an-sru-shell}).

A potential problem with atomically precise bolts in atomically precise
bolt holes is that, when sufficient upward force is applied to the bolt,
it might rotate and tend to unscrew, eventually falling out. This might
be prevented by using a locking pin that is inserted into the head of the bolt
and slides into a slot in the surface and prevents rotation of the
bolt after it has been screwed in place. If designed appropriately, the
locking pin would be held in place by van der Waals and other
intermolecular forces, much like a molecule held in a binding site.

A locking pin may not be needed. VDW (van der Waals) will make the bolt
want to screw in to maximize surface contact area. It will also want to
pull the flange of the bolt head down against the surface. Van der Waals forces should tend to keep the bolt tightened, although
a sufficiently large applied force could loosen it. If we can use VDW to facilitate
self-assembly and adhesion, it could simplify the design.

Another possibility would be an atomically precise self-locking bolt with two
facing surfaces that allow rotation of the bolt in one direction with
low torque as it is screwed in place, but which prevent it from
unscrewing due to the ratchet effect. Each time the bolt is turned past
one of the ratchet surfaces, there would be a dissipative ``snap'' that
might dissipate as much as a few hundred \(k_B T\),
effectively preventing back rotation of the bolt from thermal noise.
Unscrewing the bolt would require the application of a large torque.

\begin{figure}[htbp]
  \centering
  \hypertarget{fig:234-picture-485960125}{}%
  \includegraphics[width=3.3814in,height=0.72\textheight,keepaspectratio]{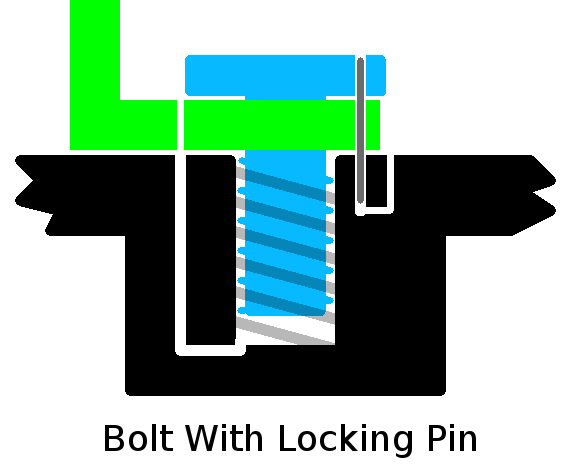}
  \caption{Bolt secured with a removable locking pin.}
  \label{fig:bolt-secured-with-a-removable-locking-pin}
\end{figure}

Self-locking bolts have the disadvantage that they are fundamentally
dissipative. The use of a locking pin, illustrated in Figure~\ref{fig:bolt-secured-with-a-removable-locking-pin}, is one
alternative which could avoid the dissipative ``snap'' as a bolt is
screwed in and locked in place. To unscrew the bolt, remove the locking
pin and apply a small torque to unscrew it. The locking pin would be
held in place by van der Waals forces, and if the energy required to
remove it is tens to a few hundred \(k_B T\), it will be stable
in the face of thermal noise.

In all concepts for building 2 \textmu{}m products, we assume individual SRUs
are addressable, so that each SRU can be instructed to build specific
SRU-sized components and can also be instructed to coordinate assembly
of SRU-sized components with other SRUs to build larger products. SRUs
within a 2.4 \textmu{}m \(\times\) 2.0 \textmu{}m surface region can coordinate their activities to
manufacture a product.

Recall that all active SRUs must execute exactly the same instructions.
We might think about two common modes of operation. In the first mode,
all SRUs are manufacturing an AP Block that will be used many times in
the manufacture of the product. This mode of operation efficiently
utilizes the productive capacity of the SRUs. In the second mode, a
single SRU in a 2.4 \textmu{}m \(\times\) 2.0 \textmu{}m region is carrying out a unique operation
by executing the broadcast instructions while the other SRUs in that
region are OFF.
This mode of operation should be limited in the frequency with which it
happens, particularly as the number of SRUs in a region increases, as it
does not efficiently utilize the capacity of the SRUs. Unique assembly
steps used in the manufacture of a product should be limited in number.

The good news is that the manufacture of repeatedly used blocks can
fully utilize the productive capacity of the SRUs, while unique assembly
operations used to assemble SRU-sized components will necessarily be few
relative to mechanosynthetic operations required to fabricate blocks
because there are many more total mechanosynthetic operations in
fabrication of blocks than there are assembly operations in the assembly
of SRU-sized components. Therefore, it should be feasible to manufacture
products in a way that keeps most of the SRUs doing something useful
most of the time (that is, that limits the average idle time across all
SRUs to an acceptable percentage). This assumes that most blocks are
repeated many times.

In the following we identify for each concept whether we anticipate
assembly of SRU-sized components in vacuum or liquid, and the initial
density of SRUs on the 1 cm\(^{2}\) die before we begin
product manufacturing operations, typically specified as the number of
SRUs per 2.4 \textmu{}m \(\times\) 2.0 \textmu{}m region on the 1 cm\(^{2}\) die. The
replicative process whereby we achieved the necessary initial density of
SRUs will be left unspecified here.

Table~\ref{tab:product-assembly-concepts} summarizes
a comparison of product assembly Concepts 2 and 6.

\hypertarget{tab:015-concept-2concept-6number-of-distinct-sru-designs14sru-sized-components-a}{}
\begin{longtable}[]{@{}
  >{\raggedright\arraybackslash}p{(\linewidth - 4\tabcolsep - 2\arrayrulewidth) * \real{0.45310}}|
  >{\centering\arraybackslash}p{(\linewidth - 4\tabcolsep - 2\arrayrulewidth) * \real{0.27345}}|
  >{\raggedright\arraybackslash}p{(\linewidth - 4\tabcolsep - 2\arrayrulewidth) * \real{0.27345}}@{}}
\caption{Comparison of product assembly Concepts 2 and 6.}
\label{tab:product-assembly-concepts}\\\hline
 & \begin{minipage}[b]{\linewidth}\centering
\textbf{Concept 2}
\end{minipage} & \begin{minipage}[b]{\linewidth}\centering
\textbf{Concept 6}
\end{minipage} \\\hline
\endfirsthead
\multicolumn{3}{c}{Table \thetable\ (continued)}\\\hline
 & \begin{minipage}[b]{\linewidth}\centering
\textbf{Concept 2}
\end{minipage} & \begin{minipage}[b]{\linewidth}\centering
\textbf{Concept 6}
\end{minipage} \\\hline
\endhead
\endlastfoot
\textbf{Number of distinct SRU designs} & 1 & 3 \\\hline
\textbf{SRU-sized component assembly environment} &
\begin{minipage}[t]{\linewidth}\centering
Liquid or\\
Vacuum\strut
\end{minipage} & Vacuum \\\hline
\textbf{Internal assembly from multiple fabricators} & No & Yes \\\hline
\textbf{Required seed size} & SRU & SRU \\\hline
\end{longtable}

\subsubsection{Vacuum Assembly in a Product Assembly Chamber
(PAC)}\label{vacuum-assembly-in-a-product-assembly-chamber-pac}

If assembly in vacuum is needed, and if we wish to bond SRU-sized
components together in vacuum, and if the assembly method is initially
in liquid, then we first create a vacuum environment in which to make
the final product. That is, we first create a non-vacuum (liquid)
assembly environment which enables the assembly of SRU-sized components
in liquid and then build a \hyperref[glossary:pac]{Product Assembly Chamber} (PAC) out of
SRU-sized components in liquid. We then pump down this PAC, creating an
internal vacuum in the PAC, thus enabling further assembly of SRU-sized
components in vacuum. Bakeout of the PAC prior to pump down might be
used, requiring cycling of the die chamber between liquid and vacuum, as
well as temperature control and the ability to ``safe'' the SRU against
elevated temperatures. The SRUs involved are directly connected to the
PAC, which allows said SRUs to export SRU-sized components directly from
the internal vacuum inside each SRU into the vacuum of the PAC, thus
eliminating the need for an airlock or extrusion sleeve between each SRU
and the PAC.

There are several design choices for the PAC. First, the PAC can either
(a) expand in size as the product gets larger or (b) be of fixed size, and
the product must fit inside the fixed dimensions. Second, to get the
product out of the PAC we can i) break the seal on the PAC and flood it,
after which we can remove the product but must now somehow create a new
vacuum for the next product, or ii) use an airlock, while maintaining
the internal vacuum within the PAC at all times.

\begin{figure}[p]
  \centering
\begin{minipage}[b]{0.23\linewidth}
    \centering
    \hypertarget{fig:235-picture-282380502}{}%
    \includegraphics[width=\linewidth,height=0.19\textheight,keepaspectratio]{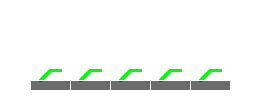}

    \smallskip (a)
  \end{minipage}\hfill
\begin{minipage}[b]{0.23\linewidth}
    \centering
    \hypertarget{fig:236-picture-704966847}{}%
    \includegraphics[width=\linewidth,height=0.19\textheight,keepaspectratio]{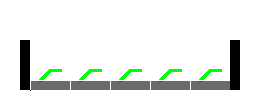}

    \smallskip (b)
  \end{minipage}\hfill
\begin{minipage}[b]{0.23\linewidth}
    \centering
    \hypertarget{fig:237-picture-1191299447}{}%
    \includegraphics[width=\linewidth,height=0.19\textheight,keepaspectratio]{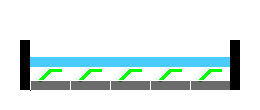}

    \smallskip (c)
  \end{minipage}\hfill
\begin{minipage}[b]{0.23\linewidth}
    \centering
    \hypertarget{fig:238-picture-701570318}{}%
    \includegraphics[width=\linewidth,height=0.19\textheight,keepaspectratio]{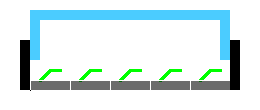}

    \smallskip (d)
  \end{minipage}\par\medskip
\begin{minipage}[b]{0.23\linewidth}
    \centering
    \hypertarget{fig:239-picture-1652255325}{}%
    \includegraphics[width=\linewidth,height=0.19\textheight,keepaspectratio]{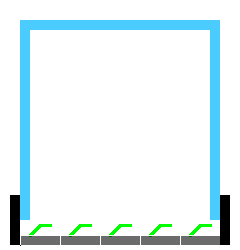}

    \smallskip (e)
  \end{minipage}\hfill
\begin{minipage}[b]{0.23\linewidth}
    \centering
    \hypertarget{fig:240-picture-785438706}{}%
    \includegraphics[width=\linewidth,height=0.19\textheight,keepaspectratio]{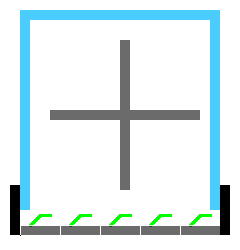}

    \smallskip (f)
  \end{minipage}\hfill
\begin{minipage}[b]{0.23\linewidth}
    \centering
    \hypertarget{fig:241-picture-416523225}{}%
    \includegraphics[width=\linewidth,height=0.19\textheight,keepaspectratio]{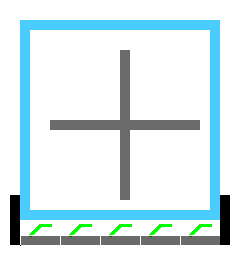}

    \smallskip (g)
  \end{minipage}\hfill
\begin{minipage}[b]{0.23\linewidth}
    \centering
    \hypertarget{fig:242-picture-641645258}{}%
    \includegraphics[width=\linewidth,height=0.19\textheight,keepaspectratio]{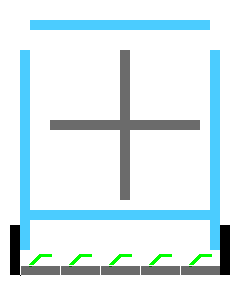}

    \smallskip (h)
  \end{minipage}\par\medskip
\begin{minipage}[b]{0.23\linewidth}
    \centering
    \hypertarget{fig:243-picture-1979073185}{}%
    \includegraphics[width=\linewidth,height=0.19\textheight,keepaspectratio]{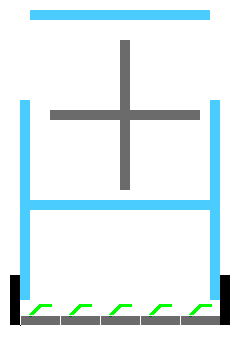}

    \smallskip (i)
  \end{minipage}\hfill
\begin{minipage}[b]{0.23\linewidth}
    \centering
    \hypertarget{fig:244-picture-19}{}%
    \includegraphics[width=\linewidth,height=0.19\textheight,keepaspectratio]{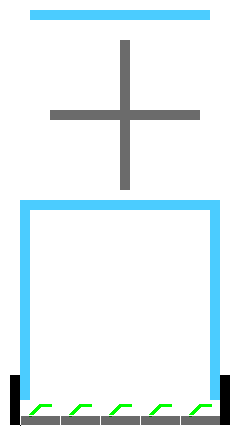}

    \smallskip (j)
  \end{minipage}\hfill
\begin{minipage}[b]{0.23\linewidth}
    \centering
    \hypertarget{fig:245-picture-20}{}%
    \includegraphics[width=\linewidth,height=0.19\textheight,keepaspectratio]{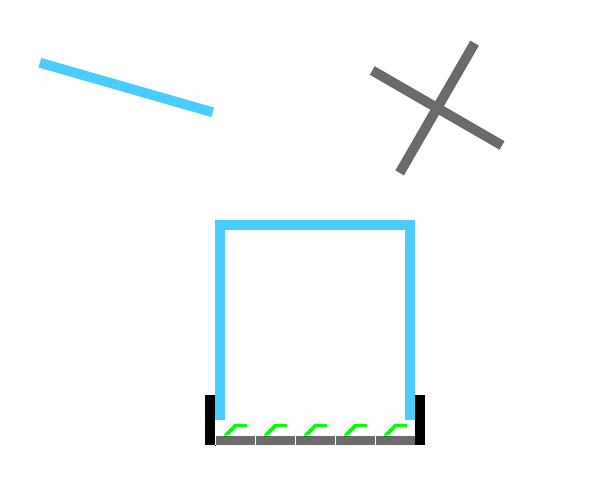}

    \smallskip (k)
  \end{minipage}
  \caption{Vacuum assembly and product export in a Product Assembly Chamber. Panels
    (a)--(k), in reading order, show construction of the chamber, product
    assembly, opening, and export. The gray cross represents the product; the
    vacuum pump is not depicted.}
  \label{fig:vacuum-assembly-and-product-export-sequence-in-a-product-assembly-chamber}
\end{figure}

We illustrate the general concept by a series of cartoons illustrating
one method of creating a vacuum assembly environment and exporting
products. We start by manufacturing our PAC in the liquid environment
and then pumping down a vacuum. A cartoon of a possible vacuum assembly
environment, and the process of manufacturing and exporting a product,
might look like the sequence in Figure~\ref{fig:vacuum-assembly-and-product-export-sequence-in-a-product-assembly-chamber}.
The vacuum pump is not depicted in these cartoons. The gray cross is the
product to be exported.

In this particular approach, the sidewalls are built once, then a new
"floor" is built for each product. The "floor" slides up the sidewalls
using a sliding seal to maintain the vacuum, and the "floor" becomes the
"ceiling" providing a build volume for the new product. Once the new
product has been manufactured, a new "floor" is manufactured, the
"ceiling" is jettisoned,~and the product is expelled into the
surrounding liquid. The process is then repeated as the new "floor"
slides up the sidewalls and takes its place as the new "ceiling".

This concept discards the "ceiling" after each cycle. It would also be
possible to integrate the ``floor'' into the product, reducing waste.
Concepts that reuse the "ceiling" and turn it, once again, into a
"floor" are also possible.

We assume the original SRUs are arrayed in a liquid environment. In Figure~\ref{fig:vacuum-assembly-and-product-export-sequence-in-a-product-assembly-chamber}(a), their external assembly arms are shown in green. These arms use exported SRU-sized components to assemble the black external seal around the SRU bases in panel (b), then the blue vacuum-tight enclosure in panel (c). The enclosed volume must be pumped down to a vacuum suitable for assembly; the pump is not depicted. Panels (d) and (e) show expansion by raising the roof and extending the sides.

Panel (f) shows a product assembled in vacuum inside the PAC. A new floor seals the chamber below the product in panel (g), and the ceiling is opened in panel (h). Raising the floor exports the product while maintaining vacuum beneath it, as shown in panels (i) and (j). Panel (k) shows the product and discarded ceiling clear of the chamber, with the former floor now serving as the new ceiling. If the product can itself maintain a vacuum-tight sliding seal during extrusion, the ceiling need not be discarded. Alternatively, the ceiling could be reclaimed and recycled.

Other design concepts for a PAC are possible.

\subsubsection{Concept 2}\label{concept-2}

This concept has already been briefly described as part of the baseline.
In this concept, there are 40 SRUs per 2.4 \textmu{}m \(\times\) 2.0 \textmu{}m region on the 1
cm\(^{2}\) die, and assembly of SRU-sized product objects
into the final product takes place in the liquid feedstock.

We assume the 40 SRUs form a 4 \(\times\) 10 array, more or less evenly laid out
in the 2.4 \textmu{}m \(\times\) 2.0 \textmu{}m region. Each SRU occupies a site that is 200 nm \(\times\)
600 nm (Figure~\ref{fig:four-by-ten-sru-array-for-assembly-of-larger-products}).

Assigning each SRU a pitch of 600 nm along its 500 nm dimension and 200
nm along its 100 nm dimension gives a 4 \(\times\) 10 array occupying a periodic
region 2.4 \textmu{}m \(\times\) 2.0 \textmu{}m in size.

Each SRU exports SRU-sized components which are then assembled, in the
liquid environment, by the external assembly arms into products.

To facilitate cooperation among the external assembly arms, the SRUs to
which they are attached could first be aligned by using alignment
struts. The alignment struts can be adjusted in length (see the
discussion of \hyperref[glossary:turnbuckle]{turnbuckles} and
Figure~\ref{fig:turnbuckles-for-adjustment-of-alignment-struts}). By using six alignment struts between
adjacent pairs of SRUs, the adjacent pairs can be brought into alignment
much as the platform of a Stewart platform can be brought into alignment
with its base. First, the six struts are adjusted in length so that they
match the existing lengths between their attachment points. This allows
the struts to be attached without the need to move the SRUs to which
they are attached. Finally, the six struts are adjusted in length until
the adjacent SRUs are brought into their proper (aligned) positions.
This sequence should be able to align the SRUs to within a few tens of
picometers, more than sufficient so that the external assembly arms can
assemble SRU-sized components produced by the SRUs into products in
fluid using blind "pick and place" assembly operations.

\begin{figure}[htbp]
  \centering
  \hypertarget{fig:247-picture-27}{}%
  \includegraphics[width=4.0583in,height=0.72\textheight,keepaspectratio]{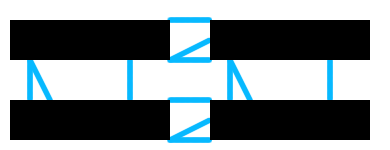}
  \caption{Two-dimensional analog of SRUs connected by alignment struts.}
  \label{fig:two-dimensional-analog-of-srus-connected-by-alignment-struts}
\end{figure}

Figure~\ref{fig:two-dimensional-analog-of-srus-connected-by-alignment-struts}
shows a two-dimensional analog in which
adjacent SRUs are connected by three alignment struts, rather than the
six that would actually be used in three dimensions.

It's also worth noting that in this arrangement, the
alignment struts overdetermine the position of the four SRUs in the two-
dimensional plane, so we should either adjust the struts in small
increments to minimize excess tension on the struts during alignment or
eliminate struts that result in an overdetermined system.

One possible implementation strategy for alignment struts would be to
use turnbuckles (with thanks to David Lister, see
\url{https://en.wikipedia.org/wiki/Turnbuckle}) (Figure~\ref{fig:turnbuckles-for-adjustment-of-alignment-struts}):

\begin{figure}[htbp]
  \centering
  \hypertarget{fig:248-picture-28}{}%
  \includegraphics[width=4.875in,height=0.72\textheight,keepaspectratio]{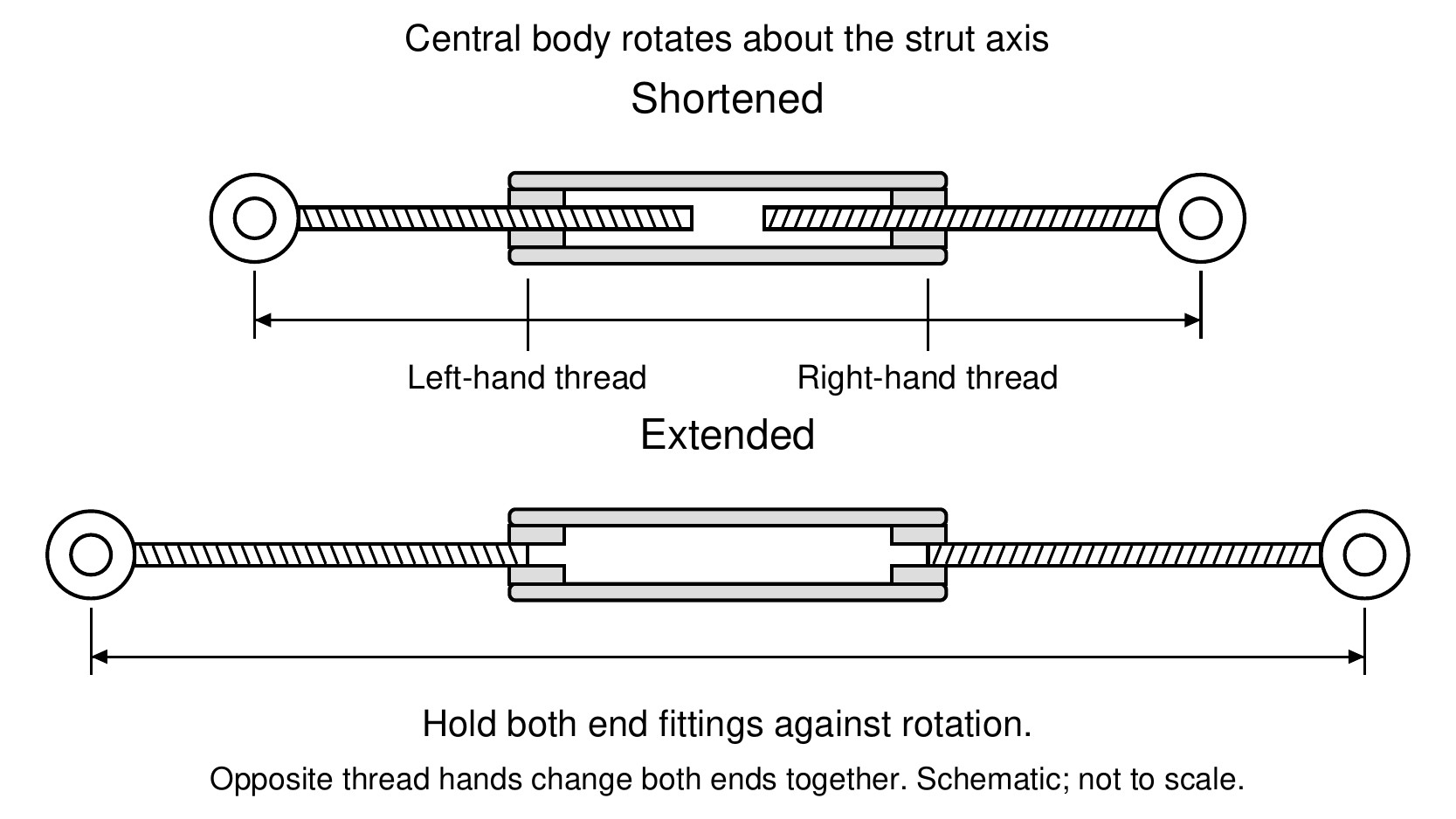}
  \caption{Turnbuckle principle for adjusting alignment struts: shortened
    (top) and extended (bottom). With the end fittings held against rotation,
    rotating the central body draws the oppositely threaded ends together
    or apart. Schematic, not to scale.}
  \label{fig:turnbuckles-for-adjustment-of-alignment-struts}
\end{figure}

The alignment process could be facilitated if SRUs were attached to the
surface through some sort of flexible mounting system that allowed the
SRUs to be easily moved some distance with respect to the surface. As
long as all 40 SRUs were mounted within some allowable distance from
their correct position, aligning them should be feasible.

An atomically precise turnbuckle might spontaneously lengthen or shorten
unless designed so that the rotating element would either ``snap'' to a
series of stable positions or have a locking mechanism
that prevented it from rotating once the turnbuckle had been set to the
correct length. We assume one of these approaches is incorporated into
the turnbuckle design.

The baseline nanofactory should produce \(\mathord{\sim}1.5 \times 10^{12}\) (1.5 trillion) medical nanorobots every 80 days,
each medical nanorobot being manufactured during the full 80 day period
on its own 2.4 \textmu{}m \(\times\) 2.0 \textmu{}m manufacturing site by the coordinated efforts
of 40 SRUs. See
\hyperref[how-to-build-2-uxb5m-products]{How to build 2 \textmu{}m
products (Section~\ref*{how-to-build-2-uxb5m-products})} for further discussion.

If assembly in vacuum is required, a PAC would first be manufactured and
pumped down in the liquid feedstock environment.

\subsubsection{Concept 6: Unitary product fabrication with kiloSRUs}\label{concept-6}

Proposal by Robert Freitas, Feb 2021.

\paragraph{Highlights}\label{highlights}

\begin{enumerate}
\def\labelenumi{\arabic{enumi}.}
\item
  Builds products entirely in vacuum.
\item
  All products are unitary builds with no assembly from smaller parts
  required, up to 2 \(\mu\)m product sizes.
\item
  Starts from a seed that is similar in size to the baseline SRU.
\end{enumerate}

\paragraph{Operating Summary}\label{operating-summary}

Define ``SRU1'' as a 500 nm \(\times\) 200 nm \(\times\) 100 nm SRU.

Start with a populated die of SRU1s.

\begin{enumerate}
\def\labelenumi{\arabic{enumi}.}
\item
  Select those SRU1s on a 2D sparse grid spaced 4,400 nm \(\times\) 8,800 nm
  apart. Ignore the other SRU1s on the silicon die. Have the selected
  SRU1s extrude an 8000 nm \(\times\) 200 nm \(\times\) 100 nm ``SRU2'' onto an opposing
  die in \(\sim\)20 days, filling \(\sim\)4\% of the 1
  cm\(^{2}\) die surface. Conceptually, each SRU2 is made
  from a linear sequence of SRU1s, with a linear sequence of fabricators
  internally, and with a single 4,000 nm \(\times\) 100 nm extrusion port.
\item
  Each SRU2 extrudes a 4000 nm \(\times\) 4000 nm \(\times\) 100 nm ``SRU3'' (a.k.a. a
  ``kiloSRU'') onto an opposing die in \(\sim\)10 days, filling
  50\% of the sites on the die surface.~This procedure is repeated
  during the next 10 days, completely filling 100\% of the sites on the
  1 cm\(^{2}\) die surface in a total of 20 days.
  Conceptually, each SRU3 has a rectangular grid of \(\sim\)320
  densely packed fabricators mounted internally on its ``floor''. The
  densely packed fabricators share an internal assembly arm. As each
  SRU3 occupies a region that is 4.4 \textmu{}m \(\times\) 4.4 \textmu{}m and also has
  \(\sim\)320 fabricators internally, this produces
  \(\sim\)twice the density of 40 fabricators per 2.4 \textmu{}m \(\times\) 2.0
  \textmu{}m region, which gives this proposal a raw manufacturing rate
  \(\sim\)twice that of the baseline per unit area.
\item
  Each SRU3 can extrude one 0.2-trillion-atom, 2 \(\mu\)m \(\times\) 2 \(\mu\)m \(\times\) 2 \(\mu\)m
  medical nanorobot particle along with its shipping container every
  \(\sim\)10 days, a total-product manufacturing rate of
  \(\sim\)twice that of the baseline (assuming the same number
  of boards).
\end{enumerate}

\subsection{Coordinates for each
daughter}\label{coordinates-for-each-daughter}

Another class of algorithms for populating a die (not included in the
baseline but left as an opportunity) starts by giving each daughter SRU
the target coordinates of its assigned destination. At each time step,
the parent SRU compares its own coordinates with the target coordinates
of the daughter SRU that it is holding in that time step. It then moves
the daughter SRU in whatever direction gets it closer to its target. One
possible implementation might be to encode the coordinates of the
target, in binary, on the shell of the daughter. The parent holding the
daughter in any given timestep would then read the coordinates using a
Test Unit on the end of the EAA.

Permanently blocking progress only occurs when all possible movements
along a path to the target are blocked by fail-stopped SRUs, which is
unlikely for ``reasonable'' failure rates if the EAA can reach even a
relatively modest number of sites.

If a daughter SRU has eight candidate direct next steps, and each is
independently occupied by a fail-stopped SRU with probability 0.1, the
probability that all eight candidate next steps are blocked is
\(0.1^{8} = 10^{-8}\), or one in 100,000,000.

\subsection{Faster methods of populating
dies}\label{faster-methods-of-populating-dies}

Our baseline method for populating a die is to (1) attach a single SRU
to a single site on the die, and then (2) allow that single SRU to
replicate, covering the die (see \hyperref[_Daughter_placement]{Daughter
placement (Section~\ref*{_Daughter_placement})} and \hyperref[a-local-replication-and-routing-algorithm]{A
Local Replication and Routing Algorithm (Section~\ref*{a-local-replication-and-routing-algorithm})}). If there are
\(2^N\) sites on the die, it would take \(N\) replication
cycles to populate the die, along with whatever additional time was
required to pass daughter SRUs, hand-over-hand, from parent to parent
before they could be placed on an open site on the die.

A somewhat faster method would be to place two SRUs on two sites on the
die. Instead of taking \(N\) replication cycles, this would take \(N-1\)
replication cycles to generate enough SRUs to populate all the sites on
the die. If we placed the two SRUs side-by-side on the die surface,
delays caused by hand-over-hand passage of daughter SRUs would be
unchanged. If the two SRUs were separated from each other on the die by
an appropriate distance, delays caused by hand-over-hand passage of
daughter SRUs could also be reduced.

If both SRUs could be placed on the die at the same time, in parallel,
there would be no loss of time from placing two SRUs on the surface
instead of one.

If two is good, would four be better? That is, if we could place four
SRUs on the surface in one parallel operation, we could generate enough
SRUs to populate the \(2^N\) sites on the die in \(N-2\)
replication cycles, saving us two replication cycles instead of just
one.

This suggests three strategies:

\begin{quote}
\textbf{Strategy 1:} \(2^M\) SRUs (with \(1 < M \leq N\)) are placed on the destination die in a single densely packed block.
The die is then fully populated by the replication of the newly placed
SRUs and their descendants on the surface.

\textbf{Strategy 2:} Batches of \(2^M\) SRUs (with \(1 < M \leq N\)) are repeatedly transferred from a fully populated
source die to a destination die until the source die is depleted of
daughter SRUs and all sites on the destination die are occupied.

\textbf{Strategy 3:} A source die with \(2^N\) SRUs on it
builds a flat sheet with appropriate wiring to support
\(2^N\) SRUs. The source die then transfers
\(2^N\) SRUs to the newly constructed flat sheet, which is
then detached. The flat sheet then replaces a silicon die in future
operations.
\end{quote}

\subsubsection{Strategy 1}\label{strategy-1}

Strategy 1 might transfer a square array of SRUs. We adopt the method of
allocating SRUs to squares discussed elsewhere in this paper (see
\hyperref[rc-delays-in-an-h-tree]{RC delays in an H tree (Section~\ref*{rc-delays-in-an-h-tree})}). The
parameter \(k\) takes on values between 0 and 14, inclusive. A square at
level \(k\) has size \(2^{14-k}\) \(\times\) 0.6 \textmu{}m. The square at Level
0 has sides that are \(2^{14-0} \times 0.6\,\text{\textmu{}m} = 9{,}830.4\,\text{\textmu{}m}\)
long. The square at Level 14 has sides that are
\(2^{14-14} \times 0.6\,\text{\textmu{}m} = 0.6\,\text{\textmu{}m}\) long. For the sake of a
concrete illustration, assume we have a Level 0 source die that is
9.8304 mm \(\times\) 9.8304 mm and a Level 0 destination die that is also 9.8304
mm \(\times\) 9.8304 mm. Assume we have a Level 3 ``transfer die'' that is 1.2288
mm \(\times\) 1.2288 mm in size. That is, there are three dies: a source die and
a destination die that are both at Level 0, and a transfer die that is
at Level 3. The transfer die holds \(2^{14-3} \times 2^{14-3} \times 3 = 12{,}582{,}912\) SRUs. (See
\hyperref[rc-delays-in-an-h-tree]{RC delays in an H tree (Section~\ref*{rc-delays-in-an-h-tree})}). The source
die and the destination die each hold an 8 \(\times\) 8 grid of transferable
squares, where each cell in the grid is a Level 3 square that is 1.2288
mm \(\times\) 1.2288 mm in size.

At the start of the process

(1) the source die is fully populated,

(2) the transfer die is fully populated and

(3) the destination die is unpopulated.

The reason the transfer die is fully populated is to facilitate the
transfers to and from the transfer die. These transfers involve the
active participation of the parent SRUs permanently mounted to the
transfer die. The parent SRUs on the transfer die receive active control
signals during the transfer process to attach to and release from the
daughter SRUs being transferred.

The source die carries out one replication cycle, so that each parent
SRU on the source die has manufactured one daughter SRU.

All sites on the transfer die are permanently occupied by one parent
SRU. This ``transfer SRU'' starts with no daughter SRUs.

The transfer die is positioned over a Level 3 square on the source die.
All daughter SRUs on the source die that are positioned under an SRU on
the transfer die are transferred to the transfer die. This process
involves the active participation of the transfer SRUs. In this step, a
Level 3, 1.2288 mm \(\times\) 1.2288 mm patch of daughter SRUs on the source die is
transferred to the transfer die. As the source die is a Level 0 square
which is 9.8304 mm \(\times\) 9.8304 mm in size, most of the daughter SRUs on the
source die remain on the source die.

Then the transfer die is positioned over the (unpopulated) destination
die. A 1.2288 mm \(\times\) 1.2288 mm Level 3 patch of daughter SRUs on the
transfer die is then transferred to the destination die by the transfer
SRUs on the transfer die. As the destination die is a Level 0 square measuring
9.8304 mm \(\times\) 9.8304 mm, this means most of the destination die remains
unpopulated. Only a small Level 3 patch that is 1.2288 mm \(\times\) 1.2288 mm in
size on the destination die becomes populated.

At the end of this process, 12,582,912 SRUs, the number of SRUs needed
to saturate the Level 3 array of sites on the transfer die, have been
moved from the initially fully populated source die to the initially
completely unpopulated destination die.

After completing this first transfer, the transfer die now has no
daughter SRUs and is free to position itself over a fully populated
Level 3 patch on the source die and repeat the entire process with a new
Level 3 patch transferred to a new destination die.

At the same time that the new transfer to a new die from the original
die is taking place, the original destination die is allowed to
manufacture further generations of SRUs until it is fully populated.

This is strategy 1.

\subsubsection{Strategy 2}\label{strategy-2}

Strategy 2 is the same as strategy 1, except that, instead of replacing
the destination die after completing one transfer, we keep transferring
Level 3 batches of daughter SRUs from the source die to the destination
die until the source die is depleted of daughter SRUs and all sites on
the destination die have been occupied. In our example, each transfer
handles a Level 3 area. As there are 64 Level 3 squares on the source
and destination dies, it will take 64 transfers to fully deplete the
population of daughter SRUs on the source die and fully populate all
sites on the destination die.

We note that alignment becomes less difficult the larger the value of \(k\),
and more difficult the smaller the value of \(k\). In the extreme, \(k\) = 0, we
would be pressing a populated 9.8304 mm \(\times\) 9.8304 mm source die against
a populated transfer die whose SRUs hold no daughters, and a fully populated transfer die against
an unpopulated destination die. This would pose significant alignment
issues. Given the remarkable alignment achieved for EUV lithography
systems, it is difficult to conclude that such a system would prove to
be either impossible or uneconomic. However, as \(k\) becomes larger, the
difficulties are reduced. In our baseline, only a single SRU is transferred,
the least difficult option. Larger transfers could be explored using decreasing values of \(k\), starting from
\(k\) = 14 (three SRUs on a 0.6 \(\times\) 0.6 \textmu{}m patch) and working our way up to \(k\)
= 0 (transferring the entire nominally 1 cm\(^{2}\) die).

Transferring a Level 3 patch of SRUs 64 times from the source die to the
destination die would allow us to mitigate the risk that replication
times might be significantly longer than 10\(^{5}\) seconds.
If the replication time was one week, we could adopt this strategy. As
long as the time required to transfer a Level 3 patch was reasonable, the
total time to populate a single die would remain largely unchanged. If
we assume the transfer of one patch takes ten minutes, then the transfer
of 64 patches would take only 640 minutes, or less than half a day. This
could be further reduced by transferring multiple patches in parallel.

If our replication time were to slow down to one generation per week,
fully populating the first die would take 30 weeks,
\(\sim\)seven months. Once we have one die, and assuming we can
populate a new die using an existing populated die in less than one day,
enough SRUs to populate the full \(5.8 \times 10^{13}\) SRUs in a
nanofactory would take only an additional \(\sim\)17 weeks. This
would give a total population time of approximately 47 weeks, less than a year.

Thus, even with one-week replication times, the stated population time would remain less than a year, provided we developed the ability to transfer SRUs from a populated die to an unpopulated die in Level 3 or Level 4 batches.

\subsubsection{Strategy 3}\label{strategy-3}

In strategy 3 we replace the functionality of the silicon die with an
atomically precise alternative. The silicon die is a flat sheet that
provides electrical connections and physical support. A fully populated
die could manufacture an APM sheet that provided both the electrical
connections and the physical support. As the just-manufactured APM sheet
would be perfectly aligned with the parent SRU sites on the source die,
the source die would then manufacture a new generation of daughter SRUs
and, after a single SRU replication time delay, attach all of them to
the APM sheet. The APM sheet would then be detached as a unit. It would
then be attached to a suitable support system, taking the place of the
silicon dies in future manufacturing operations.

\subsubsection{Summary}\label{summary-5}

In summary, there are opportunities for significantly shortening the
time required to populate a full 1 cm\(^{2}\) die compared
with the baseline strategy of placing a single SRU on the die and
allowing it to replicate. Strategies 2 and 3 try to take advantage of
the fact that a single 1 cm\(^{2}\) die can produce enough
SRUs to populate a second 1 cm\(^{2}\) die in one replication
cycle.

\subsection{Nested nanotubes}\label{nested-nanotubes}

Another approach to an atomically precise electrostatic actuator would use nested nanotubes. A cross-section through one possible design for a nested
nanotube electrostatic actuator is illustrated as follows (Figure~\ref{fig:nested-nanotube-electrostatic-actuator-cross-sections}):

\begin{figure}[htbp]
  \centering
  \begin{minipage}[b]{1.0750in}
    \centering
    \hypertarget{fig:249-picture-26}{}%
    \includegraphics[width=\linewidth,height=0.62\textheight,keepaspectratio]{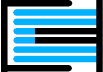}

    \smallskip (a)
  \end{minipage}%
  \hspace{0.015in}%
  \begin{minipage}[b]{1.3917in}
    \centering
    \hypertarget{fig:250-picture-25}{}%
    \includegraphics[width=\linewidth,height=0.62\textheight,keepaspectratio]{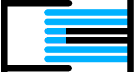}

    \smallskip (b)
  \end{minipage}%
  \caption{Nested-nanotube electrostatic actuator: (a) contracted; (b) extended. Black
    denotes conducting material and blue denotes insulation.}
  \label{fig:nested-nanotube-electrostatic-actuator-cross-sections}
\end{figure}

In this illustration, black is conductive and blue is insulating (Figure~\ref{fig:nested-nanotube-electrostatic-actuator-cross-sections}). A
possible implementation would be to use carbon SWNTs for the conductive
black nanotubes, hexagonal boron nitride (h-BN) SWNTs for the blue
insulating nanotubes, and boron-doped hexagonal diamond for the
conductive end-caps. A stack of five layers of h-BN is \(\sim\)1.65 nm thick
and should reduce leakage current to about 1 nA/\textmu{}m\(^{2}\) or
1 fA/nm\(^{2}\) for an applied voltage of 0.19 V, as
extrapolated from the measurements in
Figure~\ref{fig:measured-leakage-current-through-one-to-four-layers-of-h-bn-from} \cite{REF049,REF134}.

Many such actuators could be connected in parallel. If all the inner
SWNTs are connected at one end to a conducting plate, and all of the
outer SWNTs are connected at the other end to a second conducting plate,
the result would be a voltage activated linear actuator that could be
made to have as large a force as might be required by adding more
actuators in parallel between the two conducting plates.

\begin{figure}[htbp]
  \centering
  \begin{minipage}[b]{1.3417in}
    \centering
    \hypertarget{fig:252-picture-1}{}%
    \includegraphics[width=\linewidth,height=0.62\textheight,keepaspectratio]{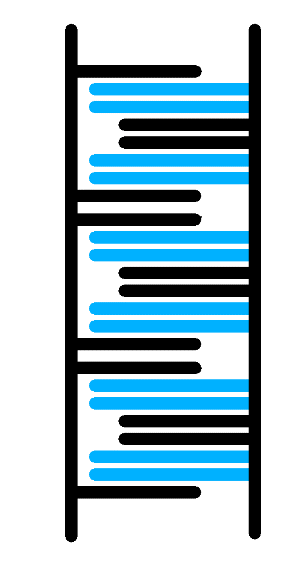}

    \smallskip (a)
  \end{minipage}%
  \hspace{0.015in}%
  \begin{minipage}[b]{1.3417in}
    \centering
    \hypertarget{fig:253-picture-1}{}%
    \includegraphics[width=\linewidth,height=0.62\textheight,keepaspectratio]{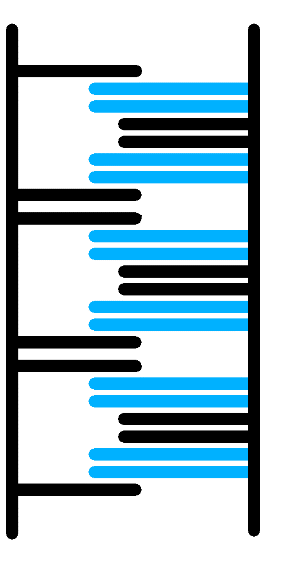}

    \smallskip (b)
  \end{minipage}%
  \caption{Parallel nanotube actuator array: (a) contracted; (b) extended.}
  \label{fig:parallel-nanotube-actuator-array}
\end{figure}

Figure~\ref{fig:parallel-nanotube-actuator-array} shows how many such SWNT
actuators might look in a schematic longitudinal cutaway, both contracted (a) and
extended (b).

Having once connected enough individual actuators in parallel to achieve
the required force, we can then repeat this compound structure in series
to give as long an actuation length as might be desired. The contracted and extended compound actuators are shown in
Figure~\ref{fig:compound-nanotube-actuator}(a) and (b), respectively:

\begin{figure}[htbp]
  \centering
  \begin{minipage}[b]{2.6016in}
    \centering
    \hypertarget{fig:254-picture-30}{}%
    \includegraphics[width=\linewidth,height=0.62\textheight,keepaspectratio]{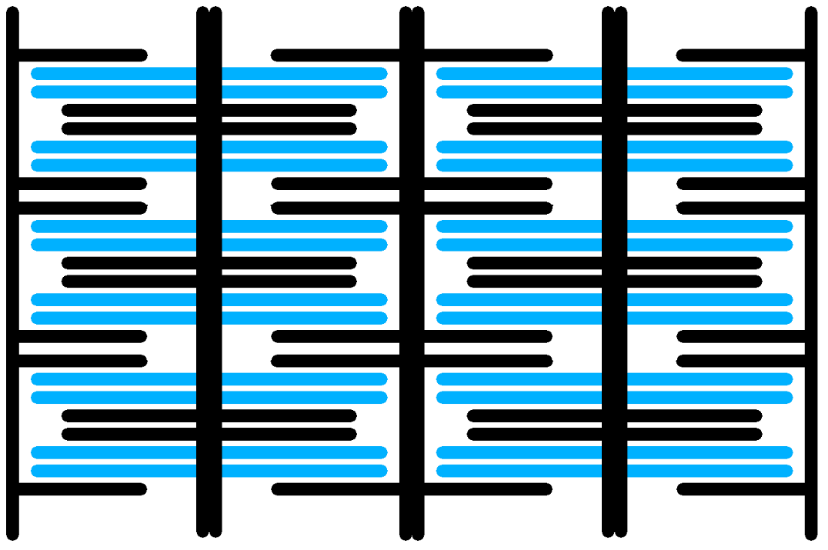}

    \smallskip (a)
  \end{minipage}%
  \hspace{0.015in}%
  \begin{minipage}[b]{3.3834in}
    \centering
    \hypertarget{fig:255-picture-29}{}%
    \includegraphics[width=\linewidth,height=0.62\textheight,keepaspectratio]{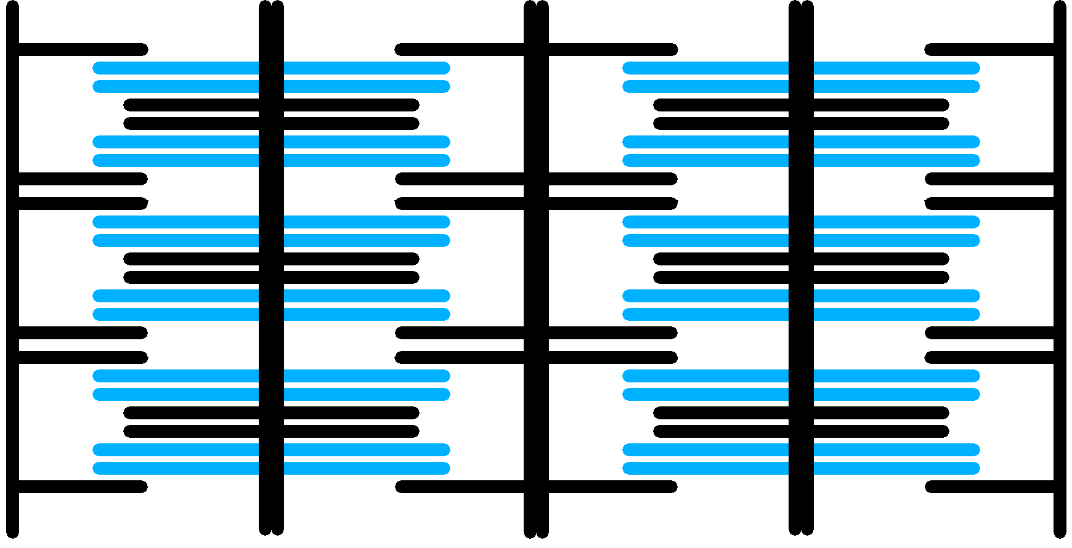}

    \smallskip (b)
  \end{minipage}%
  \caption{Compound nanotube actuator: (a) contracted; (b) extended.}
  \label{fig:compound-nanotube-actuator}
\end{figure}

This structure suggests a method of creating a linear actuator which can
be built from relatively small fixed-size modular units, perhaps on the
order of five nm in length. This fits well with the concept of using a
fabricator with a small build volume.

In the design shown, a possible failure mode would be for some of the
inner or insulating nanotubes to fall out of the larger nanotube. This
can be mitigated by appropriate limitations on the range of motion of
either the actuator itself or the actuated device.

\subsection{Use of diamond as a dielectric in the comb
drive}\label{use-of-diamond-as-a-dielectric-in-the-comb-drive}

If we assume diamond between the tines instead of h-BN, we cannot exceed
the breakdown field of diamond. The calculated intrinsic breakdown field
of bulk diamond is approximately 2.4 V/nm \cite{REF074}. For this
preliminary analysis, we assume an operating field of 1 V/nm, less than
half the calculated intrinsic breakdown field. A design-specific
analysis would still be required to determine leakage from direct
tunneling and electrode injection at the selected diamond thickness.

For atomically precise, defect-free diamond, leakage paths associated
with traps, grain boundaries, and extended defects are absent. The
relevant residual conduction mechanisms are intrinsic field-induced
processes: Zener/Keldysh band-to-band tunneling, Fowler--Nordheim
injection at interfaces, and direct tunneling for ultrathin barriers.

A graphene/diamond design would have graphene sliding over diamond. For the same output force and operating voltage, the assumed dielectric constant of diamond (5.7) could allow a smaller comb-drive actuator than the h-BN design, subject to the required dielectric thickness and other design constraints.
Properly designed atomically precise surfaces can slide over each other
with remarkably little friction (see
\hyperref[friction-and-wear]{Friction and wear (Section~\ref*{friction-and-wear})}) \cite{REF002,REF005,REF018}, allowing this design to meet the friction requirements.

This option remains an attractive opportunity, requiring some additional
analysis to properly derisk.

\clearpage
\section{Task list for SRU
development}\label{task-list-for-sru-development}

If we are to build the baseline nanofactory, we must break down that
process into a series of identifiable tasks and sub-tasks that, when
completed, will lead to the desired result. What follows is a
preliminary attempt to identify the major tasks that must be completed.
This list is more heavily focused on design tasks than experimental
tasks, as experimental tasks depend heavily on the availability and
capabilities of the workstation. In this paper, we simply assume that
workstation capabilities are available and that we need to proceed to
the next step in the process: the design, construction and testing of
molecular machines using the capabilities of the workstation.

Tasks marked ``**'' have highest priority; tasks marked ``*'' have
high priority. Unmarked tasks have no assigned priority. Tasks are not
listed in priority order.

\subsection{Comb drives}\label{comb-drives}

\begin{enumerate}
\def\labelenumi{\arabic{enumi}.}
\item
  ** Design one or more differential comb drives coupled, directly or
  through a transmission, to a binary Bowden cable or similar output
  system. The output must provide a 2 nm throw and 1 nN of available
  force. The design should seek to minimize the build volume
  required. The actuator design should be decomposed into AP Blocks that the SRU fabricator can manufacture.
\item
  * Analyze the performance of the electrostatic actuators in terms of maximum force, maximum throw, leakage current/voltage, breakdown voltage,
  simplicity of use, maximum force/volume, force/voltage, and any other
  relevant parameters.
\item
  * Evaluate the ability of the modules to produce output directly into
  binary Bowden cables and the ability to combine the output of binary
  Bowden cables in series and parallel to achieve the desired
  performance.
\end{enumerate}

\subsection{Wires to drive comb
drives}\label{wires-to-drive-comb-drives}

\begin{enumerate}
\def\labelenumi{\arabic{enumi}.}
\item
  ** Carry out a high level theoretical study of the stability of short
  lengths of (4,4) nanotubes.
\item
  ** Carry out a high level theoretical study of the ability to fuse
  those short lengths into longer lengths of (4,4) nanotubes.
\item
  * Design an atomically precise gripper for a (4,4) nanotube (possibly
  using GeRads).
\item
  * Model the ability of the atomically precise gripper to bind to a
  (4,4) nanotube.
\item
  * Design electrically conductive sharp angle turns (e.g., 90\textdegree{}) for
  (4,4) nanotubes. Propose at least one purely graphene design. (See
  \hyperref[molecular-tinkertoys]{Molecular Tinkertoys (Section~\ref*{molecular-tinkertoys})}).
\item
  Propose other candidate molecular wires as seems appropriate.
\item
  * Analyze the candidate wires proposed above. Analysis should include
  electrical and mechanical properties. Radius of curvature is of
  particular interest, both in terms of mechanical and electrical
  properties. Evaluate contact resistance, maximum current carrying
  capacity, and requirements for either standoff insulators that hold
  the wires or external insulating jackets (possibly multiwall h-BN
  nanotubes as external insulating jackets).
\end{enumerate}

\subsection{Build volume of SRU
fabricator}\label{build-volume-of-sru-fabricator}

Carry out a trade-off study of different fixed build volumes for the SRU
fabricator, ranging in size from 4 nm to 20 nm (and possibly smaller or
larger, as might seem appropriate). Estimate the size of the AP Blocks
required to build various SRU subsystems to provide guidance for the
trade-off study.

\begin{enumerate}
\def\labelenumi{\arabic{enumi}.}
\item
  Assess the block size for differential comb drives.
\item
  Assess the block size for threaded rods/sleeves needed for Stewart
  platforms.
\item
  Assess the block size for threaded rods/sleeves needed for positional
  accuracy.
\item
  Assess the block size for the shortest segment of linear rod, rotating
  shaft, or hydraulic tube needed to carry power or signal.
\item
  Assess the block sizes for the components of a binary Bowden cable.
\item
  Assess the block size for the minimal segment of electrical wire.
\item
  Assess the block size for components of a demux.
\item
  Assess the block size for components for rotary motion.
\item
  Assess the block size for a minimal component of a load-bearing
  element.
\item
  Assess the block size for a shell block.
\item
  Assess the block size of grippers for all the above.
\end{enumerate}

\subsection{A demux driven by binary Bowden cables (or
equivalent)}\label{a-demux-driven-by-binary-bowden-cables-or-equivalent}

\begin{enumerate}
\def\labelenumi{\arabic{enumi}.}
\item
  ** Design a demux which has one pair of binary Bowden cables (S1 and
  S2) as inputs to \textbf{S}elect one pair of binary Bowden cables as
  outputs, and another pair of binary Bowden cables (D1 and D2) as
  inputs to \textbf{D}rive the selected pair of output binary Bowden
  cables. This makes a total of four binary Bowden cables as inputs to
  the demux (S1, S2, D1 and D2). The design should have at least eight
  pairs of binary Bowden cables as outputs. The design will eventually
  have to scale to \(\sim\)60 or more pairs of binary Bowden
  cables as outputs.
\item
  Consider the "control chain" concept as a possible demux for use in
  the SRU. What are the speed and energy disadvantages of this approach?
  Are these disadvantages significant in the context of the SRU? From
  \cite[p.~40]{REF011}:
  \begin{quote}
  ``Control Chain. The control chain consists of a
  single flexible molecular ribbon with a number of graphitic knobs
  integrally affixed to known positions along its length. A latchlike
  mechanism at the end of the piston rod engages the chain, converting
  piston-driven axial rod motion to transverse chain motion and forcing
  the chain to move. All normal operations use two pressure bands -- an
  upper band from 2-3 atm and a lower band from 1-2 atm. The chain
  engages latching mechanisms at the control capstans of all elevator
  worm screws and Stewart platform struts. Cycling across the upper band
  steps the control chain forward, applying power to successive control
  capstans. Cycling across the bottom band steps the control chain
  backwards, but without applying power to any control capstans. Cycling
  across both bands (from 1-3 atm) causes the control chain to step back
  and forth over the same control capstan, repeatedly applying power
  only to that one control capstan.''
  \end{quote}
\item
  * Design other demuxes as deemed desirable. Evaluate the number of
  pairs of drive inputs that might be desirable. More drive inputs allow
  a higher data rate.
\end{enumerate}

\subsection{Mechanical means of distributing power and control driven
by a
demux}\label{mechanical-means-of-distributing-power-and-control-driven-by-a-demux}

\begin{enumerate}
\def\labelenumi{\arabic{enumi}.}
\item
  ** Design at least one binary Bowden cable.
\item
  ** Design a coupling so that two binary Bowden cables can be easily
  connected or disconnected. Provide at least the ability to couple (a)
  straight through and (b) at 90\textdegree{}. Consider bell cranks.
\item
  Consider how to fabricate and assemble pre-built straight binary
  Bowden cable segments with couplers at both ends that can be rapidly
  snapped together into longer runs of binary Bowden cables with
  couplers at both ends. Analyze whether this would simplify the
  manufacture of the many runs of binary Bowden cables used in the SRU.
\item
  Design other mechanical means of distributing power and control as
  seems appropriate. Possible means might include linearly driven rods,
  rotationally driven shafts, cables in tension, pairs of cables moving
  in opposition, hydraulic systems, and many other possibilities. Note
  that different inner and outer cables for binary Bowden cables,
  including differing chiralities of nanotubes, or the use of inner
  cables made of solid diamond rods, and many other possibilities for
  both inner and outer cables, provide a wide range of design options
  within the general space of ``binary Bowden cables'', all of which can
  be adapted to multi-valued or analog Bowden cables, which have utility
  in a variety of system contexts.
\item
  * Model and analyze selected systems designed here.
\end{enumerate}

\subsection{Conversion of linear to rotary
motion}\label{conversion-of-linear-to-rotary-motion}

\begin{enumerate}
\def\labelenumi{\arabic{enumi}.}
\item
  ** Design systems that convert the input from two binary Bowden cables
  to stepped rotary motion with steps of roughly 15\textdegree{} or less. See
  \hyperref[driving-a-screw-drive-with-four-phase-logic]{Driving a screw
  drive with four-phase logic (Section~\ref*{driving-a-screw-drive-with-four-phase-logic})}.
\item
  Design other approaches as might seem appropriate.
\end{enumerate}

\subsection{Positional mechanosynthetic
systems}\label{positional-mechanosynthetic-systems}

\begin{enumerate}
\def\labelenumi{\arabic{enumi}.}
\item
  ** \label{task:positional-mechanosynthetic-systems}Design a number of different mechanosynthetic systems assembled from
  blocks. The minimum requirement is a single probe XYZ system (3DOF). A
  Stewart platform, although it provides 6DOF, can be simple to design
  with few parts.
\item
  ** \label{task:four-probe-system}Design a four probe system (a programmable fabricator) with each
  probe having 6DOF. Probes should be able to grasp tools from a tool
  rack. Workspace should be between~4 nm \(\times\) 4 nm \(\times\) 4 nm and 20 nm \(\times\) 20 nm
  \(\times\) 20 nm. Larger or smaller can be pursued with appropriate
  justification. See the programmable fabricator in the
  \hyperref[sru-layout]{SRU layout (Section~\ref*{sru-layout})} for a possible layout.
\item
  * Analyze the behavior of items~\ref{task:positional-mechanosynthetic-systems}
  and~\ref{task:four-probe-system}.
\item
  Design a set of tools assembled from blocks.
\item
  Design a tool rack assembled from blocks.
\end{enumerate}

\subsection{Assembly tools}\label{assembly-tools}

\begin{enumerate}
\def\labelenumi{\arabic{enumi}.}
\item
  ** Design a set of interchangeable assembly tools able to grip all
  blocks used in the SRU fabricator. One end of each assembly tool
  should have a common handle. The other end should have a gripper, able
  to grip one or more blocks. A single type of tool holder can hold the
  handle of any tool. A tool holder affixed to the internal assembly arm
  allows it to ``pick up'' and ``put down'' any selected tool from a
  tool rack.
\item
  Note that there is a requirement that the SRU fabricator be able to
  pass an AP Block from the SRU fabricator to the internal assembly arm
  for assembly. One approach would be to pass a tool along with its
  gripped block from the SRU fabricator to the internal assembly arm.
  One method of doing this would be for the tool to have two handles,
  with the tool holder on the SRU fabricator able to hold the first
  handle and pass the tool to the internal assembly arm, which would
  attach its tool holder to the second handle before the tool holder on
  the SRU fabricator released the first handle. Alternatively, the AP
  Block might be gripped by two tools, one tool held by the SRU
  fabricator and the other tool held by the internal assembly arm. In
  this scenario, the gripper of the first tool (held by the SRU
  fabricator) would have to release the block so that the second tool,
  held by the internal assembly arm, could take possession of the block.
\item
  Review concepts that allow the tool holder to engage and disengage the
  handle. Concepts that rely only on the motion of the tool holder would
  be advantageous.
\item
  Review concepts that allow the gripper to grip/release a block.
\item
  What are the precision requirements for assembly operations?
\end{enumerate}

\subsection{Enumerate a subset of assembly operations sufficient for
assembling the
SRU}\label{enumerate-a-subset-of-assembly-operations-sufficient-for-assembling-the-sru}

\begin{enumerate}
\def\labelenumi{\arabic{enumi}.}
\item
  ** Enumerate possible assembly operations.
\item
  ** Propose one or more operational subsets of assembly operations such
  that each subset would be sufficient, by itself, to fully assemble the
  SRU.
\item
  * Develop ranking criteria by which to evaluate the subsets.
\item
  The subsets should be as small as possible.
\item
  Simple and reliable assembly operations should be given preference for
  inclusion in the subsets.
\item
  Irreversible assembly operations should be evaluated carefully before
  inclusion.
\item
  Dovetail joints, fusion of reactive surfaces, dipolar bonds,
  radical-radical coupling, and simple van der Waals forces are among
  the possibilities to be considered.
\item
  ** Design and model blocks that allow evaluation of all proposed
  assembly operations and then evaluate all assembly operations.
\end{enumerate}

\subsection{Describe feedback mechanisms to control SRU
operations}\label{describe-feedback-mechanisms-to-control-sru-operations}

\begin{enumerate}
\def\labelenumi{\arabic{enumi}.}
\item
  ** Are simple binary test units sufficient to provide all needed
  feedback to control SRU operations?
\item
  * A molecular-scale analog of the qPlus force sensor should be feasible. The conventional qPlus is a quartz cantilever sensor derived from a tuning fork with one prong fixed \cite{Giessibl1998qPlus}. The SRU proposal as
  currently envisioned does not include this capability. Is it
  necessary? How might it be implemented? Will it require additional
  infrastructure in the SRU to implement? What benefits does it provide?
\end{enumerate}

\subsection{Determine the error rate of the SRU
fabricator}\label{determine-the-error-rate-of-the-sru-fabricator}

\begin{enumerate}
\def\labelenumi{\arabic{enumi}.}
\item
  ** Evaluate the positional uncertainty of the positional devices.
\item
  ** Evaluate the positional uncertainty of the molecular tools.
\item
  ** Evaluate the positional uncertainty of the workpiece.
\item
  ** What is the total positional uncertainty?
\item
  * For a given reaction sequence, evaluate the barrier heights to
  undesired side reactions. Evaluate the probability of those side
  reactions occurring.
\item
  * The SRU should be, with high probability, a eutactic environment,
  free of contaminants. Quantify the probability that the SRU internal
  environment might cease to be eutactic. What are the dominant failure
  mechanisms?
\item
  * Determine for a given reaction sequence if the Low Overhead Closed
  Loop Error Handling approach (Section~\ref{simple-closed-loop-mechanosynthesis})
  can successfully reduce the error rate to
  an acceptable level.
\item
  * Evaluate similar results for a selected set of representative
  reaction sequences.
\item
  ** Will small (100 to 1,000 atoms) rigid blocks be sufficient for all
  subsystems of the SRU?
\end{enumerate}

\subsection{A shell}\label{a-shell}

\begin{enumerate}
\def\labelenumi{\arabic{enumi}.}
\item
  \label{task:shell-tiling-sets}Design as many tiling sets for the shell as seems appropriate. Tile
  size cannot exceed the build volume.
\item
  \label{task:shell-internal-bracing}Design internal bracing (if needed) for
  the tiling sets of item~\ref{task:shell-tiling-sets}. Would
  a \hyperref[introduction-to-space-frames]{space frame (Section~\ref*{introduction-to-space-frames})} be useful as
  internal bracing?
\item
  Analyze the tiling sets and bracing designed in
  items~\ref{task:shell-tiling-sets} and~\ref{task:shell-internal-bracing}. What is
  the stiffness of the bracing? Is it sufficient to provide an adequate
  metrological frame for the internal assembly arm? For the fabricator?
\item
  The \hyperref[molecular-lego]{Molecular LEGO (Section~\ref*{molecular-lego})} approach can be used to
  generate tiling sets. There are also other approaches; see
  \hyperref[decomposing-large-structures-into-small-blocks]{Decomposing 
  large structures into
  small blocks (Section~\ref*{decomposing-large-structures-into-small-blocks})}. 
  Alternatives should be defined and analyzed.
\end{enumerate}

\subsection{Binding sites}\label{binding-sites-1}

\begin{enumerate}
\def\labelenumi{\arabic{enumi}.}
\item
  * Design ``tray'' (or ``drawer'') style binding sites for
  tetraethylgermane.
\item
  Design tray-style binding sites for all baseline feedstock molecules.
  See \hyperref[molecular-composition-of-the-feedstock]{Molecular
  composition of the feedstock (Section~\ref*{molecular-composition-of-the-feedstock})}.
\item
  How effective are these designs at rejecting waste molecules and
  plausible contaminants? Is this ``good enough''? (Analyze with respect
  to the baseline failure rate of 0.1\% per generation.)
\item
  Design mechanisms to bind to baseline feedstock molecules while in the
  binding site trays using tools designed for this purpose.
\end{enumerate}

\subsection{A programmable SRU
fabricator/metabolizer}\label{a-programmable-sru-fabricatormetabolizer}

\begin{enumerate}
\def\labelenumi{\arabic{enumi}.}
\item
  ** Design a general-purpose programmable fabricator/metabolizer.
\item
  Design tools that bond to all the baseline feedstock molecules.
\item
  Design metabolic pathways that recharge GeRads and produce GeRad-H,
  GeRad-C2, GeRad-CH2, and other tools as needed from the baseline
  feedstock.
\item
  Propose alternative metabolic sequences for other non-baseline
  feedstocks, such as ethylene or acetylene.
\item
  Design and validate the baseline platinum-catalyzed H\(_2\)-generation
  subsystem, including hydrogen transfer from the molecular tool to the
  platinum collector and subsequent H\(_2\) release. See
  \hyperref[using-platinum-to-generate-h2-gas]{Using platinum to generate H\(_{2}\) gas (Section~\ref*{using-platinum-to-generate-h2-gas})}.
\item
  Evaluate the proposed AzAdam\(^{+}\) reaction pathway as an alternative
  H\(_2\)-generation subsystem, including the complete tool-recharge
  cycle. See
  \hyperref[generating-h2-using-azadam]{Generating H\(_{2}\) using AzAdam (Section~\ref*{generating-h2-using-azadam})}.
\item
  Carry out a trade-off study between different methods of disposing of
  excess H\(_{2}\), including by the production of 1) H\(_{2}\) gas, 2) H\(_{2}\) gas in a
  container (such as a fullerene), 3) methane, 4) ethane, 5)
  polyethylene, or 6) some other hydrogen-rich structure.
\end{enumerate}

\subsection{Assembly arms}\label{assembly-arms}

\begin{enumerate}
\def\labelenumi{\arabic{enumi}.}
\item
  ** Design a Stewart platform (a.k.a. hexapod) made of blocks. This
  should be useable in both internal and external assembly arms, as well
  as in the programmable fabricator/metabolizer.
\item
  * Design internal assembly arm(s) made of blocks.
\item
  * Analyze the performance of the internal assembly arm(s).
\item
  * Design external assembly arm(s) made of blocks.
\item
  * Analyze the performance of the external assembly arm(s).
\item
  * Does a two-level Stewart platform provide adequate range of motion
  for the external assembly arm? How does the second stage attach to the
  first stage? Would this be helpful for the internal assembly arm?
\end{enumerate}

\subsection{Design electrical contacts between the SRU and the
contact
pillars}\label{design-electrical-contacts-between-the-sru-and-the-contact-pillars}

\begin{enumerate}
\def\labelenumi{\arabic{enumi}.}
\item
  * Two spikes or screws could be driven into two adjacent contact
  pillars from a foot lowered from the SRU between two contact pillars.
  As a minimum of six contacts is required, three feet making two
  connections each would suffice.
\item
  Carry out a trade-off study of as many methods of electrically
  connecting an SRU to the contact pillars on a die surface as seems
  appropriate.
\end{enumerate}

\subsection{Extrusion and placement of the daughter SRU by its
parent}\label{extrusion-and-placement-of-the-daughter-sru-by-its-parent}

\begin{enumerate}
\def\labelenumi{\arabic{enumi}.}
\item
  * Design an extrusion mechanism.
\item
  Analyze the performance of the extrusion mechanism.
\item
  * How accurately must SRUs be positioned with respect to the die? With respect
  to each other?
\item
  * Design alignment features for the surface of the die.
\item
  * Design the process by which an extruded SRU is positioned on the die
  surface in proper alignment next to its parent by the external
  assembly arm(s).
\item
  * Review \hyperref[sliding-seal-extrusion-risk-mitigation]{Sliding Seal
  Extrusion Risk Mitigation (Section~\ref*{sliding-seal-extrusion-risk-mitigation})} strategies and determine which extrusion
  strategies to pursue.
\end{enumerate}

\subsection{Internal layout of SRU}\label{internal-layout-of-sru}

\begin{enumerate}
\def\labelenumi{\arabic{enumi}.}
\item
  Review the \hyperref[sru-layout]{SRU layout (Section~\ref*{sru-layout})}.
\item
  Design a layout assuming only the SRU fabricator is in vacuum (the
  ``flooded SRU''). How do you assemble a differential comb drive from
  blocks? How well does the differential comb drive function when not in
  vacuum? Can it be a sealed unit?
\item
  Design a layout that operates in vacuum and has feedstock input and
  waste discharge pipes. Develop scalable system concepts that provide
  input and discharge pipes.
\item
  Design a layout assuming positional devices other than Stewart
  platforms.
\item
  Design other layouts as seems appropriate.
\item
  Which layout is most easily built in a workstation?
\end{enumerate}

\subsection{Removal of test items from workstation into liquid
environment}\label{removal-of-test-items-from-workstation-into-liquid-environment}

\begin{enumerate}
\def\labelenumi{\arabic{enumi}.}
\item
  Design an external temperature controlled test environment. Our
  baseline temperature is 210 K. Review this assumption. Determine what
  range of temperatures might be appropriate for this system. Is 77 K to
  210 K appropriate? "It's interesting to note that 63\%
  propane, 37\% ethane (molar concentration) remains liquid at 77 K"
  \cite{REF021}.
\item
  Design binding site/tray mechanism. Design test strategy.
\item
  Design sliding seal mechanism. Design test strategy.
\item
  Design electrical contact mechanism (hook and slot, grapplers, spikes,
  screws, other). Design test strategy.
\item
  Design extrusion mechanism. Design test strategy.
\end{enumerate}

\subsection{Removal of First SRU from
workstation}\label{removal-of-first-sru-from-workstation}

\begin{enumerate}
\def\labelenumi{\arabic{enumi}.}
\item
  Design a system to transfer the first SRU on a workstation die
  (\(\sim\)1 mm \(\times\) 1 mm) from the workstation to the Early Growth
  Environment.
\item
  Design the Early Growth Environment and the process for growth from
  First SRU to a million or so SRUs (an array of 1,000 \(\times\) 1,000, less
  than one mm\(^{2}\) in area) in the Early Growth
  Environment.
\item
  The Early Growth Environment might be one mm\(^{3}\) of
  liquid feedstock maintained at 210 K with the workstation die immersed
  in it (after removal from the workstation) with the First SRU on the
  workstation die. Wiring would connect the workstation die to a control
  computer.
\item
  Design the transfer of early SRU(s) (possibly taken from an initial 1,000 \(\times\) 1,000
  array of SRUs) from Early Growth Environment onto production die(s).
\end{enumerate}

\subsection{Design and Manufacture of
Dies}\label{design-and-manufacture-of-dies}

\begin{enumerate}
\def\labelenumi{\arabic{enumi}.}
\item
  Instead of 1 cm\(^{2}\) dies, explore the possibility of
  using dies of other sizes made from wafers patterned by electron-beam
  lithography, as these
  can be made relatively inexpensively at many facilities doing research
  and development.
\item
  Explore the design of nanofluidic channels on the die surface as part
  of evaluating the \hyperref[fifth-strategy]{Fifth Strategy (Section~\ref*{fifth-strategy})}.
\item
  Describe how alignment features are made on the surface of the die.
\item
  Analyze the impact of placing a die into the baseline feedstock
  solution at the proposed baseline operating temperature (or other
  proposed operating temperatures). Could we operate at a lower
  temperature, such as 77 K (consider the mix of
  \href{https://www.ncbi.nlm.nih.gov/pmc/articles/PMC3058946/}{propane
  and ethane at 77 K that remains liquid})?
\item
  * \label{task:feedstock-conductivity}What is the conductivity of tetraethylgermane? How might it be
  changed by dissolved ionic solutes (as dissolved salt changes the
  conductivity of water)? Of other proposed feedstock solutions? Can the
  risk of a conductive solution be mitigated by adding an insulating
  surface barrier to the die during manufacture?
\item
  * What is the dielectric constant of tetraethylgermane? Address the same
  questions as in item~\ref{task:feedstock-conductivity}.
\item
  See also~\hyperref[die-issues]{Die issues (Section~\ref*{die-issues})}.
\end{enumerate}

\subsection{Design feedback systems from multiple SRUs on die to
central
computer}\label{design-feedback-systems-from-multiple-srus-on-die-to-central-computer}

\begin{enumerate}
\def\labelenumi{\arabic{enumi}.}
\item
  * Design electronic feedback system(s).
\item
  Design optical feedback system(s) from individual SRUs on a die.
\item
  Design optical output device(s) from individual SRUs (possibly using
  modulated nitrogen-vacancy (NV) centers, LEDs, or other devices).
\item
  Determine power requirements of LEDs and NV centers.
\item
  Evaluate bandwidth of optical and electronic feedback devices.
\item
  Design optical sensing system to select and demodulate optical signals
  from individual SRUs on a die.
\item
  Do a trade-off study of various feedback concepts.
\item
  * Can a dead SRU be removed from a die? Can it be replaced?
\item
  Can we use a scanning electron microscope (SEM) to image a functioning SRU? Will it interfere with
  SRU function?
\end{enumerate}

\subsection{Design of external support
subsystems}\label{design-of-external-support-subsystems}

\begin{enumerate}
\def\labelenumi{\arabic{enumi}.}
\item
  Die tank and pumps.
\item
  Die interface (mechanical and electrical).
\item
  Cooling subsystem.
\item
  Feedstock filtration and product extraction.
\item
  Power subsystem.
\item
  Hardware computational subsystem.
\item
  Software.
\end{enumerate}

\subsection{Various other things}\label{various-other-things}

\begin{enumerate}
\def\labelenumi{\arabic{enumi}.}
\item
  * \label{task:other-sru-requirements}Enumerate all other things needed for the SRU concept.
\item
  Develop layout plans for the subsystems described in
  item~\ref{task:other-sru-requirements}.
\end{enumerate}

\subsection{SRU replication and systems integration}\label{end-to-end-sru-replication-sequence}

\begin{enumerate}
\def\labelenumi{\arabic{enumi}.}
\item
  Develop and analyze an end-to-end SRU replication sequence, building on
  the subsystem descriptions above. Identify the mechanical, electrical,
  and control conditions required at each transition, including daughter
  handoff, placement, and activation. Distinguish completion of daughter
  assembly from readiness to begin replication.
\item
  Verify that the parent can carry out each step with the available tools,
  workspace, and access paths. Check support and alignment of partially
  assembled structures, and preservation of the seal as the daughter's
  exterior features pass through it.
\item
  Reconcile the subsystem budgets for time, force, positional uncertainty,
  volume, power, and error recovery across the complete replication
  sequence. Identify shared constraints and quantify margins where
  possible. Distinguish actuation power from total heat dissipation,
  including electrical switching losses.
\item
  Develop and verify a collision-free schedule for daughter EAA attachment,
  handoff, and placement in a densely populated array. Include any required
  grouping of SRUs and account for its effect on replication and
  die-population time.
\item
  Evaluate whether the proposed error-detection and shutdown mechanisms
  adequately support the fail-stop model. Consider undetected errors,
  incorrect continued operation, and failures that obstruct daughter
  handoff or placement. Analyze common-cause failures separately, including
  those arising from shared instructions, design defects, or feedstock
  contamination.
\item
  Test components and progressively integrated mechanisms under their
  intended loads and operating environments. Distinguish successful
  assembly, functional performance, and demonstrated reliability, and
  identify which conclusions rest on simulation rather than experiment.
  Distinguish measurements available during laboratory testing from checks
  an operating SRU can perform.
\end{enumerate}

\clearpage
\bibliographystyle{alphaurl}
\bibliography{references}
\clearpage
\section{Glossary}\label{glossary}

\phantomsection\label{glossary:6dof}
\textbf{6DOF:} Six Degrees Of Freedom. The ability to move in three
translational (X, Y, Z) and three rotational (roll, pitch, yaw) axes.

% GLO-033
\phantomsection\label{glossary:glo-033}
\textbf{Activation barrier; transition state:} An activation barrier is the energy rise along a reaction pathway from the reactant configuration to the intervening transition state. The transition state is the unstable configuration at the barrier separating reactants from products. Barrier height affects reaction rates and thermal reliability; it is distinct from the energy difference between the reaction endpoints.

\phantomsection\label{glossary:adamantane}
\textbf{Adamantane:} A diamondoid hydrocarbon molecule, used as a
structural motif in molecular design.

% GLO-041
\phantomsection\label{glossary:glo-041}
\textbf{Adsorption; desorption:} Adsorption is the binding or accumulation of atoms or molecules at a surface; desorption is their release from it. These processes occur in the proposed platinum-mediated hydrogen chemistry. Adsorption differs from absorption into the bulk of a material.

% GLO-027
\phantomsection\label{glossary:glo-027}
\textbf{Airlock:} A transfer chamber or mechanism that moves material between environments while limiting their mixing. Proposed SRU alternatives use airlocks to move blocks or waste across the vacuum/solution boundary. An airlock is distinct from the baseline sliding seal around an extruding product.

% GLO-048
\phantomsection\label{glossary:glo-048}
\textbf{AM1 (Austin Model 1):} A semiempirical quantum-chemical method that uses fitted parameters to approximate molecular electronic structure. It is used for several molecular models in this paper. Its relatively low computational cost is useful for exploratory modeling, but its accuracy depends on the system and property being calculated.

\phantomsection\label{glossary:ap-block}
\textbf{AP Block:} Atomically Precise Block. A small, rigid, atomically
precise diamondoid building block made by mechanosynthesis. AP Blocks
can be assembled by either the fabricator or the internal assembly arm.
Assemblies made within the fabricator are limited in size. Used as the
fundamental construction unit for SRUs, fabricators, and other products.
The SRU is an assembly of AP Blocks. See also \hyperref[glossary:bootstrap-ap-blocks]{Bootstrap AP Blocks}.

% GLO-003
\phantomsection\label{glossary:glo-003}
\textbf{Assembly; assembly operation:} An assembly is a structure made by joining two or more blocks or assemblies. An assembly operation joins or positions these parts rather than synthesizing a block through a single reaction sequence. In this paper, fusing blocks into one covalently bonded network still produces an assembly; the term depends on manufacturing history, not just final structure.

% GLO-001
\phantomsection\label{glossary:glo-001}
\textbf{Atomic precision; atomically precise manufacturing (APM):} Atomic precision specifies the identities and arrangement of individual atoms in a product. APM is manufacturing with this control. Mechanosynthesis is the particular synthesis method proposed here; atomic precision does not by itself specify a manufacturing method.

\phantomsection\label{glossary:attohectare}
\textbf{Attohectare (aha):} A unit of area equal to that of a square
100 nm on a side, used for expressing nanoscale surface areas.

% GLO-020
\phantomsection\label{glossary:glo-020}
\textbf{AzAdam:} A molecular-tool family whose active tip is based on 1-azaadamantane, with nitrogen at an adamantane bridgehead. AzAdam denotes the neutral tip, AzAdam+ its positively charged form, and AzAdam-H+ a hydrogen-bearing positively charged form. Electron addition produces AzAdam-H, which can release hydrogen in the proposed reaction sequences. AzAdam chemistry is discussed as a hydrogen-generation risk mitigation.

% GLO-049
\phantomsection\label{glossary:glo-049}
\textbf{B3LYP; basis set:} B3LYP is a hybrid density functional combining Becke's three-parameter formulation with Lee--Yang--Parr correlation. A basis set is the set of mathematical functions used to represent the electronic orbitals in a calculation. Notation such as B3LYP/6-311+G(2d,p) specifies both a functional and a basis set; neither is an experimental measurement.

\phantomsection\label{glossary:baseline}
\textbf{Baseline:} The set of design assumptions and choices for the 2026 nanofactory proposed in this paper. This is an informal design description; see Section~\ref{baseline-implementation-2026-baseline}.

\phantomsection\label{glossary:baseline-palette}
\textbf{Baseline palette:} the elements H, B, C, N, O, Si, Ge, Pt.

\phantomsection\label{glossary:binary-bowden-cable}
\textbf{Binary Bowden cable:} A Bowden cable that transmits a binary
(two-position) mechanical signal.

% GLO-009
\phantomsection\label{glossary:glo-009}
\textbf{Binding site:} A molecular structure that selectively binds an intended molecule or part. Feedstock binding sites capture molecules from the surrounding solution for transfer into the SRU. Their selectivity, release behavior, and resistance to leakage are design requirements. See also \hyperref[glossary:half-site-closure-test]{Half-site closure test}
and \hyperref[glossary:half-site-opening-test]{Half-site opening test}.

\phantomsection\label{glossary:blockify}
\textbf{Blockify:} Decompose a design into AP Blocks: convert a continuum
design or an atomically precise design that is not divided into AP
Blocks into a similar design which maintains core functionality, but
which is composed entirely of AP Blocks. This splits the conceptual
design space into designs which entirely ignore manufacturing
limitations and designs which can be made by assembling blocks from a
fabricator. The hope is that such a two-phase design process, which
first creates APM designs without the AP Block restriction and then blockifies
those designs, will be easier than creating blockified designs de novo.

% GLO-044
\phantomsection\label{glossary:glo-044}
\textbf{Bond dissociation energy (BDE):} The energy required to break a specified bond by homolytic cleavage, giving each fragment one of the bonding electrons. Bond strengths help compare hydrogen abstraction and donation reactions. The quoted source determines the temperature and whether the tabulated quantity includes thermal enthalpy corrections.

\phantomsection\label{glossary:bootstrap-ap-blocks}
\textbf{Bootstrap AP Blocks:} Blocks from which the workstation
fabricator is assembled. Manufacturable directly by the workstation
without using the workstation fabricator. Necessary to bootstrap the
workstation fabricator. Elements in bootstrap AP Blocks are expected to
be a proper subset of the baseline palette. The exact set of elements in
bootstrap AP Blocks is not specified by this paper.

% GLO-005
\phantomsection\label{glossary:glo-005}
\textbf{Bootstrapping:} Building the first working system without relying on an already-existing copy. Here, a workstation first makes and assembles bootstrap AP Blocks into a workstation fabricator; that fabricator makes the AP Blocks for the first SRU, which the workstation assembles. Subsequent SRUs are made by replication.

\phantomsection\label{glossary:bowden-cable}
\textbf{Bowden cable:} A mechanical cable system consisting of an inner cable
that slides within an outer housing, used to transmit force or motion; in the SRU, used for
transmitting binary mechanical signals.

% GLO-031
\phantomsection\label{glossary:glo-031}
\textbf{Bridgehead:} An atom shared by rings at a junction in a bridged ring structure. Adamantane has bridgehead sites used in the tool designs discussed here. Replacing a carbon at such a site with germanium or nitrogen helps define the active-tip structures of GeRad or AzAdam tools.

\phantomsection\label{glossary:broadcast}
\textbf{Broadcast:} Instructions transmitted to all SRUs by the central
computer, typically through Select (S1 and S2) and Drive (D1 and D2).
All connected SRUs receive the transmission; execution depends on their
ON/OFF state and the instruction.

% GLO-036
\phantomsection\label{glossary:glo-036}
\textbf{Buckling; Euler buckling:} Buckling is a loss of structural stability under compression, often causing a slender member to bend laterally. Euler buckling is the ideal elastic model used here to estimate a strut's critical compressive load from its stiffness, cross-section, length, and end constraints. Buckling is distinct from fracture or tensile failure.

\phantomsection\label{glossary:buckyball}
\textbf{Buckyball:} A spherical molecule composed entirely of carbon
atoms (fullerene), used for hydrogen storage or as a structural motif.
The most common buckyball is C\(_{60}\), which resembles a soccer ball.

\phantomsection\label{glossary:charge-pump}
\textbf{Charge pump:} An electronic circuit that uses capacitors to
increase (boost) or invert voltage.

% GLO-018
\phantomsection\label{glossary:glo-018}
\textbf{Closed-loop mechanosynthesis; feedback:} Mechanosynthesis in which measurements or tests affect subsequent tool motion or execution. Feedback is the use of an observed result to adjust an action or control decision. This contrasts with carrying out prescribed motions without checking their outcome; the paper proposes simple binary feedback rather than requiring elaborate local computation.

% GLO-052
\phantomsection\label{glossary:glo-052}
\textbf{Coefficient of performance (COP):} For a refrigerator, the heat removed from the cold region divided by the work supplied to the cooling system. COP can exceed one because the system moves heat rather than converting all of it from work. The Carnot COP is an ideal upper limit for operation between specified temperatures.

% GLO-035
\phantomsection\label{glossary:glo-035}
\textbf{Commensurate; incommensurate surfaces:} Commensurate contacting lattices have matching periodicities with a common repeat pattern. Incommensurate lattices lack such a common repeat. Finite contacts can also behave as effectively incommensurate when no common repeat fits within the contact region. Mismatched periodicities or orientations can reduce coherent resistance to sliding, but finite size, deformation, and defects also affect friction.

% GLO-007
\phantomsection\label{glossary:glo-007}
\textbf{Contact pillar:} A raised feature on the die that provides an electrical connection to an SRU. In the baseline, spikes extended from three SRU feet contact six pillars carrying Ground, V+, S1, S2, D1, and D2. Pillar geometry is also relevant to locating and attaching the SRU.

\phantomsection\label{glossary:convergent-assembly}
\textbf{Convergent assembly:} A hierarchical manufacturing strategy
where small parts are assembled into larger parts, which are then
assembled into even larger structures, with testing at each stage to
ensure reliability.

\phantomsection\label{glossary:coronene}
\textbf{Coronene:} C\(_{24}\)H\(_{12}\), a flat molecule that looks like seven fused
benzene rings, one ring in the center surrounded by six others.

% GLO-030
\phantomsection\label{glossary:glo-030}
\textbf{Covalent bond:} A chemical bond involving shared electron density between atoms. 
Covalent networks provide the structure of diamondoid blocks. 
Covalently fusing blocks creates chemical bonds across their interface, 
unlike attaching them through noncovalent interactions such as van der Waals forces.

\phantomsection\label{glossary:cvd}
\textbf{CVD (Chemical Vapor Deposition):} A process for depositing thin
films of material from a vapor phase, used in diamond and nanomaterial
synthesis.

\phantomsection\label{glossary:daughter}
\textbf{Daughter (SRU):} An SRU that is manufactured and extruded by a
parent SRU during replication.

\phantomsection\label{glossary:demux}
\textbf{Demux (Demultiplexer):} A device that takes a small number of
inputs and generates many outputs. In the SRU, the demux might have four
inputs and generate over 100 outputs.

% GLO-047
\phantomsection\label{glossary:glo-047}
\textbf{Density functional theory (DFT):} An electronic-structure method based on electron density, used to calculate molecular energies, structures, and related properties. Practical calculations use approximate functionals. Their predictions depend on the chosen approximation and numerical representation, and are computational results rather than experimental verification.

\phantomsection\label{glossary:diamondoid}
\textbf{Diamondoid:} As used in this paper: strong, stiff, atomically
precise structures containing dense networks of covalent bonds,
including graphene structures and carbon nanotubes. Baseline AP Blocks
are diamondoid and are made from the baseline palette, with Pt included
by the terminology convention described in
Section~\ref{diamondoid-is-more-than-diamond}. Additional elements
are included in other contexts.

\phantomsection\label{glossary:die}
\textbf{Die:} A flat, typically silicon, substrate that provides sites,
power, and control signals for SRUs.

% GLO-040
\phantomsection\label{glossary:glo-040}
\textbf{Dielectric; dielectric constant; dielectric strength:} A dielectric is an electrically insulating medium that can be polarized by an electric field; vacuum is the reference medium in the alternative comb-drive design. Dielectric constant is relative permittivity, which affects capacitance. Dielectric strength is the electric field a material can withstand before electrical breakdown. A large dielectric constant does not itself imply a large dielectric strength.

\phantomsection\label{glossary:differential-comb-drive}
\textbf{Differential comb drive:} An electrostatic actuator consisting of two opposing comb actuators acting on one shared shuttle. It converts binary electrical signals into binary mechanical motion and is used to drive binary Bowden cables. Four differential comb drives are installed in the baseline SRU; an active pair consists of two complete differential comb drives selected for clocking, with one drive changing state during each clock phase.

\phantomsection\label{glossary:dof}
\textbf{DOF:} Degrees Of Freedom. A term often used to describe
positional devices. A 3DOF device might provide X, Y, and Z positioning.
Alternatively, a 3DOF device might provide roll, pitch and yaw positioning. A 6DOF device, such as a Stewart platform, positions a physical object in all six
spatial degrees of freedom. A 1DOF device might position a slider along a
straight line.

\phantomsection\label{glossary:eaa}
\textbf{EAA:} External Assembly Arm. An external assembly arm is a compound Stewart platform mounted on an SRU. It removes a daughter SRU, a newly manufactured daughter EAA, or another product from the ES after manufacture. It transfers SRUs or other products across the die
surface using ciliary transport. It positions the daughter SRU when it
is to be attached to the die surface.

\phantomsection\label{glossary:ebl}
\textbf{EBL (E-beam lithography):} Electron beam lithography, a
high-resolution technique for patterning nanoscale features on wafers.

% GLO-056
\phantomsection\label{glossary:glo-056}
\textbf{Electromechanosynthesis:} Mechanosynthesis involving controlled electron transfer or the use of charged molecular groups in the reaction. See \hyperref[glossary:ems]{EMS}, the corresponding abbreviation used in this paper.

\phantomsection\label{glossary:ems}
\textbf{EMS:} Electromechanosynthesis; mechanosynthesis involving controlled electron transfer or the use of charged molecular groups in the reaction.

% GLO-046
\phantomsection\label{glossary:glo-046}
\textbf{Energy-delay product (EDP):} The energy dissipated by an operation multiplied by the time required for it. It combines energy use and speed in one performance metric. Comparisons require compatible definitions of the operation, energy, and delay; EDP is not the total power consumption of a computer.

% GLO-043
\phantomsection\label{glossary:glo-043}
\textbf{Equipartition:} The classical thermal-equilibrium principle that each independent quadratic contribution to energy has a mean energy of \(k_B T/2\). Applied to a harmonic spring, it gives \(k_s\langle x^2\rangle/2 = k_B T/2\), which underlies the thermal-displacement estimates here. Quantum effects can limit this classical approximation.

\phantomsection\label{glossary:es}
\textbf{ES:} Extrusion sleeve. After an SRU has been manufactured and extruded by
its parent, it manufactures and extends its extrusion sleeve. The sleeve
has a 60 nm \(\times\) 100 nm cross section
which seals against the daughter SRU as it is being extruded and
prevents flooding of the parent SRU even if long irregularities or gaps
are present in the shell of the daughter SRU. The External Assembly Arm
(EAA) has a 20 nm long base with a 60 nm \(\times\) 100 nm cross section that
prevents flooding of the parent SRU during its manufacture.

% GLO-026
\phantomsection\label{glossary:glo-026}
\textbf{EtCpPtMe\(_3\):} (Trimethyl)ethylcyclopentadienylplatinum(IV), the proposed platinum-containing baseline feedstock molecule. EtCp denotes an ethylcyclopentadienyl group and Me denotes a methyl group. Platinum recovered from this feedstock is intended for the hydrogen-generation catalyst.

\phantomsection\label{glossary:eutactic}
\textbf{Eutactic:} "well arranged," from the Greek eus, "good," and
taktikos, "of order or arrangement". ``Characterized by precise
molecular order, like that of a perfect crystal, the interior of a
protein molecule, or a machine-phase system; contrasted to the disorder
of bulk materials, solution environments, or biological structures on a
cellular scale. Borderline cases can be identified, but perfection is
not necessary. As a crystal with sparse defects is best described as a
crystal (rather than as amorphous), so a eutactic structure with sparse
defects is best described as (imperfectly) eutactic, rather than as
disordered.'' \cite{REF005}

% GLO-032
\phantomsection\label{glossary:glo-032}
\textbf{Exoergic; endoergic; exoergicity:} As used in the reaction-energy discussions here, an exoergic reaction has products lower in energy than the reactants; an endoergic reaction has products higher in energy. Exoergicity describes the energy decrease. The quoted calculation determines whether the quantity is an electronic energy, enthalpy, or free-energy difference; these are not interchangeable. An energetically favorable reaction can still have an activation barrier.

\phantomsection\label{glossary:fabricator}
\textbf{Fabricator:} A subsystem within either the SRU or workstation
that carries out mechanosynthesis to build AP Blocks. See \hyperref[glossary:workstation-fabricator]{Workstation fabricator}
and \hyperref[glossary:sru-fabricator]{SRU Fabricator}. This term can be used generically to
refer to either, or, depending on context, can refer specifically to one
or the other.

\phantomsection\label{glossary:fail-stop}
\textbf{Fail-stop:} An error-handling strategy where a device ceases
operation upon detecting an unrecoverable error, preventing propagation
of faults \cite{REF015}.

\phantomsection\label{glossary:feedstock}
\textbf{Feedstock:} The supply of molecules (often in solution) that
provides the raw elements required for mechanosynthesis.

% GLO-016
\phantomsection\label{glossary:glo-016}
\textbf{Four-phase clocking:} A repeating sequence of four drive phases that coordinates movement, engagement, and release in a mechanical mechanism. Properly phased motions of its elements produce successive steps of translation or rotation. The specific phase sequence depends on the mechanism; four phases do not imply four independently addressed control wires. Two Bowden cables can carry the four phases used in four-phase clocking.

% GLO-055
\phantomsection\label{glossary:glo-055}
\textbf{Fullerene:} A closed-cage carbon molecule, including roughly spherical cages such as C\(_{60}\) and elongated cages. Buckyballs are the roughly spherical members of this family. Fullerene-derived hemispherical structures are also used as nanotube caps in the proposed designs.

\phantomsection\label{glossary:gerad}
\textbf{GeRad:} A molecular tool based on adamantane with a bridgehead
germanium radical, used in mechanosynthesis for specific chemical
reactions.

\phantomsection\label{glossary:gerad-ch2}
\textbf{GeRad-CH2:} A molecular tool used in specific mechanosynthetic
reaction sequences, often to deposit a CH\(_{2}\) group onto a radical site on the
workpiece.

\phantomsection\label{glossary:gerad-h}
\textbf{GeRad-H:} A molecular tool used to donate hydrogen atoms during
mechanosynthesis. It is the GeRad tool with a hydrogen bonded to its germanium atom at an adamantane bridgehead.

\phantomsection\label{glossary:gm-tool}
\textbf{GM tool:} older name for \hyperref[glossary:gerad-ch2]{GeRad-CH2}

% GLO-021
\phantomsection\label{glossary:glo-021}
\textbf{Graphene:} A single layer of carbon atoms arranged in a hexagonal network. Graphene is used here in proposed structural blocks, conductive surfaces, and sliding interfaces. A carbon nanotube can be described geometrically as a rolled graphene sheet. Graphene and h-BN have similar planar lattice structures but different electronic properties.

% GLO-045
\phantomsection\label{glossary:glo-045}
\textbf{Gripper; assembly tool:} A gripper is the part of an assembly tool that holds an intended block or assembly. An assembly tool has a handle for attachment to the general tool holder and a working end suited to the part being manipulated. The gripper, tool holder, and handle perform different roles.

\phantomsection\label{glossary:grip-point}
\textbf{Grip point:} There are two grip points on the exterior of the
SRU. Each grip point can be grasped by an EAA tool holder. The grip
point has the same general design as a handle, in that an EAA tool
holder grasps the grip point by using 6DOF motions. As with a tool handle, the EAA tool holder can release the grip point by using 6DOF
motions.

\phantomsection\label{glossary:ground}
\textbf{Ground (0 volts):} The reference voltage in the SRU electrical
system.

\phantomsection\label{glossary:habst}
\textbf{HAbst (Hydrogen Abstraction Tool):} A highly reactive molecular
tool used to remove hydrogen atoms from surfaces during
mechanosynthesis. The AdamRad-CC hydrogen-abstraction tool described under molecular-tool terminology is also called AdamRad-C2.

\phantomsection\label{glossary:half-site-closure-test}
\textbf{Half-site closure test:} A method of testing an individual
molecule or atomically precise structure by sandwiching it between two
``half-sites'', where each half-site is half of a binding site. If the
two half-sites fail to close, the molecule fails the test.

\phantomsection\label{glossary:half-site-opening-test}
\textbf{Half-site opening test:} A method of testing an individual
molecule or atomically precise structure by sandwiching it between two
``half-sites'', where each half-site is half of a binding site. If the
two half-sites close, the force required to open the two half-sites can
be measured. If the opening force is outside the acceptable range, the half-site
fails the opening test.

\phantomsection\label{glossary:handle}
\textbf{Handle:} The handle is the tool's attachment feature, through
which the tool holder positions, orients, and retains the tool. All molecular tools
share a common handle design, allowing any molecular tool to be
picked up or put down by any tool holder. In the baseline proposal, all
positional devices are 6DOF and position a tool holder that can both
attach to and release a handle purely by using motions of the positional
device.

% GLO-013
\phantomsection\label{glossary:glo-013}
\textbf{Hand-over-hand transfer; ciliary transport:} Cooperative transport in which successive external assembly arms grasp, move, and release a daughter SRU or other product across the die. ``Ciliary transport'' is used here for this coordinated arm-based transport. It allows a daughter to reach an available site beyond its parent's immediate reach.

\phantomsection\label{glossary:harmonic-drive}
\textbf{Harmonic drive:} A gear mechanism that uses a flexible spline to
achieve high reduction ratios.

\phantomsection\label{glossary:h-bn}
\textbf{h-BN (hexagonal boron nitride):} A two-dimensional material
similar to graphene, used as a structural element and as the dielectric
in the baseline differential electrostatic comb drives.

\phantomsection\label{glossary:hdon}
\textbf{HDon:} older name for \hyperref[glossary:gerad-h]{GeRad-H}.

% GLO-017
\phantomsection\label{glossary:glo-017}
\textbf{H-tree:} A recursively branching wiring layout that distributes signals to many destinations along geometrically balanced paths. H-trees distribute the baseline SRU control signals across a die. Wiring resistance, capacitance, propagation delay, and the connected loads determine their electrical performance.

% GLO-039
\phantomsection\label{glossary:glo-039}
\textbf{Hysteresis; backlash:} Hysteresis is dependence of a system's response on its previous history. Backlash is lost motion due to clearance or slack, especially when reversing a transmission. Both can make actual position differ from the position inferred from commands; they are distinct from random thermal fluctuations.

% GLO-006
\phantomsection\label{glossary:glo-006}
\textbf{Internal assembly arm:} A Stewart-platform subsystem inside the SRU that uses assembly tools to manipulate and join AP Blocks supplied by the fabricator. It can reach the fabricator output and the base of the daughter or other product under construction. Unlike the external assembly arm, it works within the SRU's vacuum environment.

\phantomsection\label{glossary:lego-bricks}
\textbf{LEGO bricks:} a standard LEGO brick is an interlocking plastic
construction element featuring top studs and hollow bottom tubes
(anti-studs) that lock securely together. The most common is the 2\(\times\)4
LEGO brick. LEGO blocks are not LEGO bricks. LEGO blocks are atomically precise with sizes measured in nanometers.

\phantomsection\label{glossary:lm2-2}
\textbf{LM2-2:} A specific diamond surface structure on a \((110)\) surface requiring high
positional accuracy during mechanosynthesis. See
Section~\ref{the-20-picometer-requirement}.

\phantomsection\label{glossary:lonsdaleite}
\textbf{Lonsdaleite:} Hexagonal diamond, a crystalline form of carbon.

\phantomsection\label{glossary:mechanosynthesis}
\textbf{Mechanosynthesis:} The synthesis of complex atomically precise
products using positionally controlled molecular tools, particularly
tools with radical tips, in an inert environment such as vacuum.
This paper focuses primarily on diamondoid products.

% GLO-051
\phantomsection\label{glossary:glo-051}
\textbf{MEMS (Microelectromechanical systems):} Small manufactured devices combining mechanical structures with electrical sensing or actuation, commonly made using semiconductor fabrication methods. Conventional MEMS comb drives provide a geometric and operating comparison for the atomically precise comb-drive proposals here.

% GLO-012
\phantomsection\label{glossary:glo-012}
\textbf{Metabolism (manufacturing):} The network of reactions by which the manufacturing system obtains useful atoms from feedstock, builds products, reloads molecular tools, and disposes of waste. This use borrows the biological term but refers to engineered manufacturing chemistry, not biological metabolism.

\phantomsection\label{glossary:mfet}
\textbf{mFET (molecular Field Effect Transistor):} An atomically precise
transistor \cite{REF016}.

\phantomsection\label{glossary:molecular-lego-block}
\textbf{Molecular LEGO block; LEGO block:} An AP Block inspired by LEGO bricks. For
example, AP Blocks that, like standard 2 \(\times\) 4 LEGO bricks, attach to the
top and bottom of other similar AP Blocks, enabling the formation of
walls and other common LEGO structures. LEGO bricks are different from LEGO blocks. LEGO bricks are macroscopic and made from plastic. LEGO blocks are atomically precise with sizes measured in nanometers.

\phantomsection\label{glossary:molecular-tinkertoy}
\textbf{Molecular Tinkertoy:} AP Blocks inspired by Tinkertoys, in which
``rods'' and ``spools'' are used to assemble (rather porous) frameworks.
The rods insert into holes in the spools. In the constructions used
here, molecular Tinkertoys use rods made from nanotubes and spools made
from fullerenes.

% GLO-010
\phantomsection\label{glossary:glo-010}
\textbf{Molecular tool; tooltip:} A molecular tool is a structure positioned by a tool holder to perform a reaction or manipulation. Its tooltip is the local molecular structure at the working end, particularly the reactive tip of a mechanosynthetic tool. Tool names in this paper specify the tooltip structure; more distant support and handle structures can vary.

% GLO-002
\phantomsection\label{glossary:glo-002}
\textbf{Nanofactory:} A programmable manufacturing system that makes atomically precise products. The baseline nanofactory combines many SRUs with a conventional support environment that supplies feedstock, power, control, and cooling. The SRUs manufacture parts and assemble products, including further SRUs.

% GLO-024
\phantomsection\label{glossary:glo-024}
\textbf{Nanotube chirality; armchair and zigzag:} The way a hexagonal sheet is wrapped to form a nanotube, specified by two integers \((n,m)\) describing its wrapping vector. Armchair nanotubes have \(n=m\); zigzag nanotubes have one index zero in the usual convention. The indices affect tube diameter and electronic properties. Armchair and zigzag also describe edge orientations in planar graphene or h-BN sheets.

\phantomsection\label{glossary:narrowcast}
\textbf{Narrowcast:} In contrast to the more usual broadcast, in which
instructions are intended for most, if not all, SRUs, narrowcast
instructions are instructions transmitted by the central computer which
are intended for a small number of SRUs, possibly even a single SRU.
Only the intended recipient SRUs are turned ON; all other SRUs are
turned OFF. The small number of SRUs turned ON might all be localized to
a small region on the surface of the die, or might otherwise be a small
number of SRUs that share some common and unusual property. Narrowcast
is expected to be essential for debugging, system setup, and handling of
edge cases.

\phantomsection\label{glossary:nn-aha}
\textbf{nN/aha (nanonewton per attohectare):} A unit of pressure equal
to \(10^5\) Pa. It is approximately equal to one atmosphere.

\phantomsection\label{glossary:pac}
\textbf{PAC (Product Assembly Chamber):} A vacuum-tight chamber used for
assembling products larger than an SRU.

\phantomsection\label{glossary:parent}
\textbf{Parent (SRU):} An SRU that manufactures and extrudes a daughter
SRU.

% GLO-004
\phantomsection\label{glossary:glo-004}
\textbf{Parts closure:} The ability of a manufacturing system to make all the parts needed to construct another instance of itself. For the proposed SRU, this requires manufacturing its AP Blocks and assembling them into another SRU. It does not imply that the SRU also manufactures the conventional die, power supply, or other external support equipment.

% GLO-029
\phantomsection\label{glossary:glo-029}
\textbf{Passivation; depassivation:} Passivation stabilizes a reactive surface site, for example by terminating a dangling bond with hydrogen. Depassivation removes that termination to expose a site for a subsequent reaction. Hydrogen abstraction and donation can therefore create and then stabilize reaction sites during mechanosynthesis.

\phantomsection\label{glossary:pdb}
\textbf{PDB (Protein Data Bank format):} A standard file format for
representing three-dimensional structures of molecules.

\phantomsection\label{glossary:pentanenitrile}
\textbf{Pentanenitrile:} C\(_5\)H\(_9\)N.
\noindent \hypertarget{fig:257-pentanenitrile}{}\includegraphics[width=1.3699in]{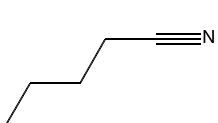}\par

One component of the feedstock.

% GLO-034
\phantomsection\label{glossary:glo-034}
\textbf{Potential energy surface (PES):} The potential energy of a molecular system as a function of its atomic configuration. Minima correspond to locally stable configurations, while barriers separate them. Reaction paths, screw rotation, and sliding interfaces can be analyzed by considering their paths across a PES.

\phantomsection\label{glossary:programmable-fabricator}
\textbf{Programmable Fabricator:} see \hyperref[glossary:sru-fabricator]{SRU Fabricator}.

% GLO-042
\phantomsection\label{glossary:glo-042}
\textbf{Quantum capacitance:} The capacitance associated with the change in a conductor's electronic chemical potential as charge is added or removed. It depends on the available electronic states and can alter how an applied voltage divides across graphene electrodes and a vacuum gap, in addition to the ordinary geometric capacitance.

% GLO-022
\phantomsection\label{glossary:glo-022}
\textbf{Radical; dangling bond:} A radical is an atom, molecule, or ion with an unpaired electron. A dangling bond is an unsatisfied bonding site, often represented as a reactive radical site in the molecular structures discussed here. Radicals can be neutral or charged: radical character and electrical charge are different properties.

\phantomsection\label{glossary:ratchet-and-pawl}
\textbf{Ratchet and pawl:} A mechanical device that allows motion in one
direction only. In a possible SRU application, a reciprocating pawl
advances a ratchet wheel to rotate a shaft.

% GLO-011
\phantomsection\label{glossary:glo-011}
\textbf{Reaction sequence:} An ordered set of chemical operations, including positioning, donation, abstraction, and tool reloading, used to synthesize a structure. The paper calls a structure made through a single reaction sequence a block; joining previously made blocks produces an assembly.

\phantomsection\label{glossary:ret}
\textbf{RET:} Resonant Energy Transfer. A method of charging and
discharging wires repeatedly without dissipating the usual
CV\(^{2}\) energy per cycle.

% GLO-038
\phantomsection\label{glossary:glo-038}
\textbf{RMS positional uncertainty; thermal noise:} RMS (root-mean-square) positional uncertainty measures the typical displacement from a mean or intended position through the square root of the mean squared displacement. Thermal noise is fluctuation caused by thermal motion. For a classical harmonic positional mode with stiffness \(k_s\) at temperature \(T\), the thermal RMS displacement is \(\sqrt{k_B T/k_s}\). It is not a worst-case bound on positioning error.

\phantomsection\label{glossary:s1-s2-d1-d2}
\textbf{S1, S2, D1, D2 (Control/data lines):} Electrical or mechanical
signals used to
drive the demux. These signals are used to select (S) and drive (D)
every degree of freedom in the SRU. A single selected degree of freedom might
be stepping a rotary stepper backwards and forwards to control the
extension or contraction of one strut of a Stewart platform.

% GLO-014
\phantomsection\label{glossary:glo-014}
\textbf{Screw drive:} A mechanism that converts relative rotation of a threaded rod and sleeve or nut into axial displacement. Its thread pitch relates rotation to linear travel. The baseline uses screw drives to adjust Stewart-platform strut lengths with fine positional control.

% GLO-028
\phantomsection\label{glossary:glo-028}
\textbf{Self-assembly:} Formation of an organized structure through interactions among its components, without separately positioning each component through the assembly steps. This differs from the positionally controlled assembly performed by the proposed SRU assembly arms.

\phantomsection\label{glossary:shell}
\textbf{Shell:} The barrier that separates the internal (eutactic)
environment of the SRU from the external (non-eutactic, conventionally
manufactured) environment. The shell itself is considered eutactic.

\phantomsection\label{glossary:simd}
\textbf{SIMD (Single Instruction stream Multiple Data stream):} A
parallel computing architecture where multiple processing elements
execute the same instruction on different data. The general
architectural approach used for the broadcast architecture used in the
baseline.

% GLO-008
\phantomsection\label{glossary:glo-008}
\textbf{Sliding seal:} A seal between surfaces that move relative to one another while restricting fluid leakage. During product extrusion, the seal between the extrusion sleeve and the emerging product prevents the external feedstock solution from flooding the parent SRU. Its required leakage performance follows from the SRU reliability target.

\phantomsection\label{glossary:snot}
\textbf{SNOT (Studs Not On Top):} A LEGO term for bricks that add studs
on the sides rather than just the top. Used to describe molecular LEGO
blocks that can be assembled in a manner similar to SNOT bricks.

\phantomsection\label{glossary:space-frame}
\textbf{Space frame:} A lightweight, rigid, three-dimensional structure
composed of struts and nodes, used for internal support in SRUs or
larger assemblies.

\phantomsection\label{glossary:split-ring-compound-planetary-gear}
\textbf{Split ring compound planetary gear:} A gear mechanism for
achieving high reduction ratios in a compact, rigid structure.

\phantomsection\label{glossary:spm}
\textbf{SPM (Scanning Probe Microscope):} A device capable of imaging
surfaces at the atomic scale and manipulating individual atoms or
molecules.

\phantomsection\label{glossary:sru}
\textbf{SRU:} Simple Replicating Unit. An SRU might be 500 nm \(\times\) 100 nm \(\times\)
60 nm, mounted on a die surface. It manufactures and extrudes product
objects through a fluid-tight Extrusion sleeve (ES). It receives
instructions electronically from the contact pillars on the die surface.
The die is immersed in the feedstock solution, which supplies the SRU
with the raw materials for manufacturing product objects. Product objects include SRUs,
EAAs, and other atomically precise structures that measure 500 nm \(\times\) 100
nm \(\times\) 60 nm. Because SRUs extrude product objects, the 500 nm dimension
could be longer, limited primarily by the reliability of the
mechanosynthetic manufacturing and extrusion process.

\phantomsection\label{glossary:sru-fabricator}
\textbf{SRU Fabricator:} The fabricator internal to the SRU. It has four
Stewart platforms in a volume of 100 nm \(\times\) 100 nm \(\times\) 60 nm.

\phantomsection\label{glossary:stewart-platform}
\textbf{Stewart platform:} A six-degree-of-freedom (6DOF) positional
device consisting of a base, a platform, and six adjustable struts, used
for precise positioning in SRU fabricators and assembly arms.

% GLO-037
\phantomsection\label{glossary:glo-037}
\textbf{Stiffness; compliance; Young's modulus:} Stiffness relates force to displacement; axial stiffness \(k_s\) is \(F\) divided by displacement in a linear spring model. Compliance is displacement per unit force, the reciprocal of stiffness for that degree of freedom. Young's modulus \(E\) is the material's tensile stress divided by tensile strain in the linear elastic regime. A structure's stiffness depends on geometry and interfaces as well as material modulus.

\phantomsection\label{glossary:stm}
\textbf{STM (Scanning Tunneling Microscope):} A specific type of SPM
which measures the tunneling current between the atom at the end of a
sharp probe and a surface being scanned. The object being imaged and the
probe must both be conductive. An STM is capable of atomic resolution
and of manipulating individual atoms or molecules.

% GLO-025
\phantomsection\label{glossary:glo-025}
\textbf{Superlubricity:} A regime of exceptionally low sliding friction, often associated with a mismatch between the periodic structures of contacting surfaces. The paper considers rotationally misaligned graphene and h-BN interfaces as candidates for reducing sliding losses. The term does not imply exactly zero friction or guarantee negligible wear.

\phantomsection\label{glossary:swnt}
\textbf{SWNT (single-walled nanotube):} A cylindrical nanostructure made
of a single layer of carbon atoms, used for electrical conduction.

% GLO-054
\phantomsection\label{glossary:glo-054}
\textbf{TEOS:} Tetraethyl orthosilicate, one of the baseline feedstock molecules. See \hyperref[glossary:tetraethyl-orthosilicate]{Tetraethyl orthosilicate}.

\phantomsection\label{glossary:test-unit}
\textbf{Test Unit:} A binary device with two stable states (TRUE/FALSE),
used for conditional logic and error checking in SRUs. The test unit is
positioned next to the condition to be tested in such a manner that it
switches an internal mechanical bit in response to the condition. The
test unit is then loaded into the test station
(see Section~\ref{if-test-unit-turn-sru-off}), where the result of the
test is used to conditionally turn the SRU OFF.

\phantomsection\label{glossary:tetraethylgermane}
\textbf{Tetraethylgermane:} Ge(C\(_2\)H\(_5\))\(_4\).
\noindent \hypertarget{fig:258-tetraethylgermane}{}\includegraphics[width=0.9658in]{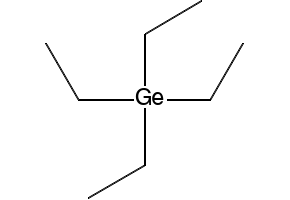}\par

One component of the feedstock.

\phantomsection\label{glossary:tetraethyl-orthosilicate}
\textbf{Tetraethyl orthosilicate:} Si(OC\(_2\)H\(_5\))\(_4\).
\noindent \hypertarget{fig:259-tetraethyl-orthosilicate-reagent-grade-98}{}\includegraphics[width=1.0685in]{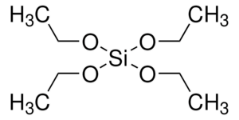}\par
One component of the feedstock solution.

% GLO-019
\phantomsection\label{glossary:glo-019}
\textbf{Throw:} The specified travel of an actuator between its operating positions. In the comb-drive calculations, \(d_t\) denotes shuttle throw. The baseline differential comb drive has a 24 nm shuttle throw. A 12:1 transmission reduces this to a 2 nm output throw at the binary Bowden cable. Throw is a displacement, distinct from the actuator's overall length, generated force, or number of operations in a clock cycle.

\phantomsection\label{glossary:tinkertoy}
\textbf{Tinkertoy:} a commercially available construction set made of
``rods'' and ``spools''. The rods insert into holes in the spools. This
construction style encompasses a space frame, which is made from struts
and nodes.

\phantomsection\label{glossary:tool-holder}
\textbf{Tool holder:} The tool holder can pick up or put down any
molecular tool by grasping its handle, which it can do purely by 6DOF
motions. The tool holder in the baseline proposal is passive, not
active. It does not require a separate control line to operate it. The
handle snaps into place by overcoming a barrier that prevents it from
being released by thermal noise or small mechanical perturbations.
Deliberate application of sufficient force along a particular degree of
freedom is used to unsnap (release, put down) the handle and the
molecular tool to which it is attached. Many variations are possible.

\phantomsection\label{glossary:triethyl-borate}
\textbf{Triethyl borate:} B(OC\(_2\)H\(_5\))\(_3\).
\noindent \hypertarget{fig:260-picture-12}{}\includegraphics[width=1.2039in]{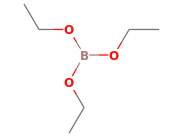}\par
One
component of the feedstock.

\phantomsection\label{glossary:tsv}
\textbf{TSV:} TSV stands for Through-Silicon Via. A TSV is essentially a
vertical electrical connection drilled (or etched) through a silicon die
and then filled with a conductor, usually copper. Instead of signals
traveling horizontally across a chip, a TSV allows them to travel
vertically from one die to another.

\phantomsection\label{glossary:turnbuckle}
\textbf{Turnbuckle:} A mechanical device used to adjust the length or
tension of cables or rods.

% GLO-050
\phantomsection\label{glossary:glo-050}
\textbf{Ultra-high vacuum (UHV):} A vacuum regime with extremely low residual gas pressure, used in surface science and atomic-scale manipulation. Low pressure reduces collisions and contamination from unwanted molecules. UHV describes an environmental pressure regime; ``vacuum tight'' in this paper instead describes acceptable leakage performance.

\phantomsection\label{glossary:umbilical}
\textbf{Umbilical:} A multi-conductor cable (possibly made from
nanotubes) that provides power and control signals to an SRU before it
is attached to the die.

\phantomsection\label{glossary:vacuum-tight}
\textbf{Vacuum tight:} The leakage rate is low enough that leakage-related
failures consume only part of the total 0.1\% failure budget per SRU
per replication cycle.

% GLO-023
\phantomsection\label{glossary:glo-023}
\textbf{Van der Waals forces (VDW):} Noncovalent interactions between atoms or molecules arising from permanent or induced electric multipoles, including dispersion. They provide adhesion between many of the proposed surfaces and parts without forming a continuous covalent network. At short separations, repulsion also limits how closely surfaces can approach.

\phantomsection\label{glossary:v}
\textbf{V+ (Positive voltage):} The positive DC voltage supplied to the
SRU.

\phantomsection\label{glossary:waste}
\textbf{Waste:} Waste molecules are vented from the SRU into the
surrounding feedstock. Waste molecules are H\(_{2}\), N\(_{2}\), C\(_{2}\)H\(_{2}\), CO\(_{2}\), and
tetramethylsilane.

\phantomsection\label{glossary:wire}
\textbf{Wire:} a lithographically patterned metal interconnect in an
integrated circuit, or an atomically precise interconnect such as a
metallic nanotube.

% GLO-053
\phantomsection\label{glossary:glo-053}
\textbf{WKB approximation:} The Wentzel--Kramers--Brillouin semiclassical approximation for a quantum wavefunction in a varying potential. It is used here to estimate transmission through an electrical tunneling barrier and the strong dependence of leakage on barrier height and width \cite{REF068}.

\phantomsection\label{glossary:workstation}
\textbf{Workstation:} An advanced scanning probe microscope (SPM) with
enhancements to facilitate mechanosynthesis and assembly of AP Blocks.

\phantomsection\label{glossary:workstation-fabricator}
\textbf{Workstation fabricator:} A fabricator subsystem within the
workstation, assembled from bootstrap AP Blocks, and used to manufacture
the blocks needed by the first SRU.

% GLO-015
\phantomsection\label{glossary:glo-015}
\textbf{Worm gear:} A transmission in which a screw-like shaft, the worm, meshes with a toothed wheel. It provides speed reduction and torque amplification, and can resist back-driving depending on its geometry and friction. In the baseline it supplies rotation to a screw drive; the screw drive then produces linear motion.

\phantomsection\label{glossary:wurtzite-boron-nitride}
\textbf{Wurtzite boron nitride (w-BN):} A crystalline form of boron
nitride with a hexagonal, tetrahedrally bonded wurtzite structure,
distinct from layered hexagonal boron nitride (h-BN).

\clearpage
\section{Symbols, Abbreviations, and Units}\label{abbreviations}

Abbreviations are defined in the Glossary (Section~\ref{glossary}).

\subsection{Principal symbols}\label{principal-symbols}

Table~\ref{tab:principal-symbols} collects the principal symbols used in the
calculations. Symbols are grouped by application; a symbol used in more
than one context has separate entries where its meaning or units differ.
Units are given in SI form. Calculations often use prefixed units such as
nm, pm, nN, zJ, aJ, and aF; these prefixes are listed in
Section~\ref{one-letter-prefixes-used-before-units}. A unit of 1 denotes a
dimensionless quantity, including a count or probability.

The table defines quantities rather than prescribing numerical values.
Baseline h-BN and vacuum comb-drive parameter values are given in
Tables~\ref{tab:hbn-drive-parameters} and~\ref{tab:vacuum-drive-parameters};
physical and material constants are listed in
Sections~\ref{physical-constants} and~\ref{useful-constants}.
Local definitions in the accompanying calculation specify the applicable
geometry, model, and parameter choices.

\begingroup
\small
\begin{longtable}{@{}
  >{\raggedright\arraybackslash}p{(\linewidth - 6\tabcolsep - 3\arrayrulewidth) * \real{0.22}}|
  >{\raggedright\arraybackslash}p{(\linewidth - 6\tabcolsep - 3\arrayrulewidth) * \real{0.26}}|
  >{\raggedright\arraybackslash}p{(\linewidth - 6\tabcolsep - 3\arrayrulewidth) * \real{0.14}}|
  >{\raggedright\arraybackslash}p{(\linewidth - 6\tabcolsep - 3\arrayrulewidth) * \real{0.38}}@{}}
\caption{Principal symbols, units, and context.}\label{tab:principal-symbols}\\\hline
\textbf{Symbol} & \textbf{Meaning} & \textbf{Units} & \textbf{Scope or qualification} \\\hline
\endfirsthead
\multicolumn{4}{c}{Table \thetable\ (continued)}\\\hline
\textbf{Symbol} & \textbf{Meaning} & \textbf{Units} & \textbf{Scope or qualification} \\\hline
\endhead
\multicolumn{4}{r}{Continued on next page}\\
\endfoot
\endlastfoot
\multicolumn{4}{l}{\textbf{Mechanical geometry, stiffness, and motion}}\\\hline
\(D_o,D_i\) & Outer and inner tube diameters & m & Tube cross-section geometry. \\\hline
\(D_m,r_m\) & Mean tube diameter and radius & m & \(D_m=(D_o+D_i)/2\); \(r_m=D_m/2\). \\\hline
\(D_1,D_2\) & Sleeve and rod outer diameters & m & Two-piece threaded strut; neither is a mean diameter. \\\hline
\(w_t\) & Tube wall thickness & m & Sleeve and rod model. \\\hline
\(L,L_1,L_2\) & Strut lengths & m & \(L_1\): length of each sleeve and rod; \(L_2\): exposed rod length; \(L=L_1+L_2\). \\\hline
\(A\) & Load-bearing cross-sectional area & \(\mathrm{m}^2\) & Axial stiffness and tensile strength; distinct from comb electrode area. \\\hline
\(I\) & Second moment of area & \(\mathrm{m}^4\) & Bending and Euler buckling, Eq.~\eqref{eq:euler-buckling}. \\\hline
\(E,G\) & Young's and shear moduli & Pa & Axial/bending and torsional elasticity, respectively. \\\hline
\(k_s\) & Spring stiffness & N/m & Axial strut: \(k_s=EA/L\), Eq.~\eqref{eq:axial-stiffness}; also used for molecular springs. \\\hline
\(\sigma_x,\sigma_z\) & RMS positional uncertainty & m & Thermal axial uncertainty; screw-induced axial uncertainty, respectively. \\\hline
\(\sigma_{\mathrm{tensile}}\) & Allowable tensile stress & Pa & Material strength; not positional uncertainty. \\\hline
\(P_{cr}\) & Critical buckling force & N & Euler column model; not power or pressure. \\\hline
\(K\) & Effective-length factor & 1 & Euler buckling; \(K=1\) for pinned ends. \\\hline
\(F\) & Force & N & Subscripts identify applied, drag, or bond forces. \\\hline
\(m\) & Moving mass & kg & Shuttle motion; distinct from electron mass in tunneling. \\\hline
\(d,t\) & Travel distance and elapsed time & m; s & Constant-force shuttle motion; tunneling uses a different meaning of \(d\). \\\hline
\(v,\omega\) & Sliding and angular speeds & m/s; rad/s & Linear sliding and rotary drag, respectively. \\\hline
\(J\) & Polar second moment of area & \(\mathrm{m}^4\) & Screw/rod torsional elasticity; distinct from current density. \\\hline
\(p\) & Screw lead & m & Axial advance per revolution; distinct from probability. \\\hline
\multicolumn{4}{l}{\textbf{Comb drives and electrical quantities}}\\\hline
\(N\) & Inside-comb tine count & 1 & Outside comb has \(N+1\) tines; one comb actuator has \(2N\) side gaps. \\\hline
\(h_c,d_t\) & Comb height and actuator throw & m & Lengths in the comb geometry. \\\hline
\(S_S,\mathrm{SS}\) & Side spacing between tines & m & h-BN and vacuum design notation, respectively. \\\hline
\(\mathrm{TW}\) & Tine width & m & Vacuum design; includes the nanotube sheath. \\\hline
\(A_{\mathrm{contracted}}\), \(A_{\mathrm{extended}}\) & Electrode overlap areas & \(\mathrm{m}^2\) & Area of one comb actuator in each end position. \\\hline
\(\Delta A_{\mathrm{comb}}\) & Change in overlap area & \(\mathrm{m}^2\) & One comb actuator; \(\Delta A_{\mathrm{comb}}=2Nh_cd_t\). \\\hline
\(A_{\mathrm{drive}}\) & Electrode area per differential drive & \(\mathrm{m}^2\) & Sum of contracted and extended areas of its two opposing actuators. \\\hline
\(A_{\mathrm{active}}\), \(A_{\mathrm{installed}}\) & Areas of selected pair and installed set & \(\mathrm{m}^2\) & \(2A_{\mathrm{drive}}\) and \(4A_{\mathrm{drive}}\); active does not mean simultaneous switching. \\\hline
\(V\) & Applied voltage & V & Electrical calculations; not physical volume. \\\hline
\(V_{\mathrm{comb}}\), \(V_{\mathrm{drive}}\) & Physical volumes & \(\mathrm{m}^3\) & One comb actuator and one differential drive, respectively. \\\hline
\(C,R,\tau\) & Capacitance, resistance, RC time constant & F; \(\Omega\); s & \(\tau=RC\). \\\hline
\(R_K\) & von Klitzing resistance & \(\Omega\) & \(R_K=h/e^2\); molecular-wire resistance estimate. \\\hline
\(\epsilon_r\) & Relative permittivity & 1 & Material dielectric constant; vacuum has \(\epsilon_r=1\). \\\hline
\(P,P_{\mathrm{drag}}\) & Power and drag power & W & Electrical losses and mechanical dissipation; not pressure. \\\hline
\(W\) & Work or energy & J & Energy delivered per actuation; not the unit symbol W for watt. \\\hline
\(E_{\max}\) & Maximum energy per driver actuation & J & Energy budget for one of the four mechanical drivers. \\\hline
\(S\) & Sliding contact area & \(\mathrm{m}^2\) & Sliding drag, Eq.~\eqref{eq:notation-07-072}. \\\hline
\(K_{\mathrm{drag}}\) & Sliding drag coefficient & \(\mathrm{kg}/(\mathrm{m}^2\,\mathrm{s})\) & \(P_{\mathrm{drag}}=K_{\mathrm{drag}}Sv^2\). \\\hline
\(K\) & Rotary drag coefficient & \(\mathrm{kg}\,\mathrm{m}^2/\mathrm{s}\) & \(P=K\omega^2\), Eq.~\eqref{eq:notation-10-004}; radians are dimensionless in SI. \\\hline
\(S(k),S_k\) & H-tree square side length & m & \(k\) is the H-tree level; not sliding area. \\\hline
\(L_{\mathrm{wire},0:13}\) & Total H-tree wire length & m & Sum over levels 0 through 13. \\\hline
\multicolumn{4}{l}{\textbf{Tunneling and thermal reliability}}\\\hline
\(J,j_{\mathrm{leak}}\) & Current density & \(\mathrm{A}/\mathrm{m}^2\) & Vacuum tunneling and h-BN leakage estimates, respectively. \\\hline
\(I,I_{\mathrm{leak}}\) & Current and leakage current & A & Electrical use of \(I\); not second moment of area. \\\hline
\(d\) & Electrode separation & m & Simmons vacuum tunneling model; not shuttle travel. \\\hline
\(m\) & Free-electron mass & kg & Simmons model; not shuttle mass. \\\hline
\(\Phi,W_G\) & Barrier energy and graphene work function & J & Vacuum leakage estimate; eV values are also supplied. \\\hline
\(\kappa\) & Evanescent decay coefficient & \(\mathrm{m}^{-1}\) & \(\kappa=\sqrt{2m\Phi}/\hbar\). \\\hline
\(T\) & Tunneling transmission probability & 1 & \(T\sim\exp(-2\kappa d)\); not temperature. \\\hline
\(T\) & Absolute temperature & K & Thermal fluctuations, activated events, and cooling. \\\hline
\(E_a\) & Activation energy barrier & J & Wear estimate; distinct from Young's modulus \(E\). \\\hline
\(\nu_0\) & Attempt frequency & \(\mathrm{s}^{-1}\) & Thermally activated wear events; not angular speed. \\\hline
\(N_s,p\) & Susceptible site count and failure probability & 1 & Wear model: \(p\approx N_s\nu_0t\exp[-E_a/(k_BT)]\). \\\hline
\multicolumn{4}{l}{\textbf{Replication and filtering}}\\\hline
\(p_{\mathrm{BL}},M\) & Block attempt failure probability and block count & 1 & Retry model; \(M\) counts blocks required per replication. \\\hline
\(P_{\mathrm{success}}\) & Replication success probability & 1 & Block retry model, Eq.~\eqref{eq:block-replication-success}. \\\hline
\(q,g\) & Branching success probability and generation index & 1 & All-or-none model: expected population \((2q)^g\). \\\hline
\(N,S_N\) & Generation count and total step count & 1 & Die-filling model; not tine count or sliding area. \\\hline
\(N,n,p\) & Contaminant count, filter-stage count, per-stage false acceptance probability & 1 & Independent-stage filter model; failure bound approximately \(Np^n\). \\\hline
\multicolumn{4}{l}{\textbf{Fluid flow, cooling, and fullerene storage}}\\\hline
\(Q,A_{\mathrm{channel}}\) & Volumetric flow and channel area & \(\mathrm{m}^3/\mathrm{s}\); \(\mathrm{m}^2\) & \(U_{\mathrm{mean}}=Q/A_{\mathrm{channel}}\). \\\hline
\(h,y\) & Channel height and height above the die & m & Plane Poiseuille flow; this \(h\) is not Planck's constant. \\\hline
\(U_{\mathrm{mean}},u(y)\) & Mean and local fluid velocities & m/s & Channel flow, Eq.~\eqref{eq:channel-velocity-profile}. \\\hline
\(\mu\) & Dynamic viscosity & \(\mathrm{Pa}\,\mathrm{s}\) & Fluid drag; distinct from the prefix micro. \\\hline
\(T_c,T_h\) & Cold and hot reservoir temperatures & K & Carnot cooling coefficient of performance. \\\hline
\(\mathrm{COP}_{\mathrm{Carnot}}\) & Ideal cooling coefficient of performance & 1 & \(T_c/(T_h-T_c)\). \\\hline
\(P\) & Pressure & Pa & Fullerene hydrogen storage and atmospheric loads; not power. \\\hline
\(r_{\mathrm{full}},r_{\mathrm{in}}\) & Outer and interior fullerene radii & m & \(r_{\mathrm{in}}=r_{\mathrm{full}}-0.17\,\mathrm{nm}\). \\\hline
\(V\) & Interior fullerene volume & \(\mathrm{m}^3\) & \(V=(4/3)\pi r_{\mathrm{in}}^3\); not voltage. \\\hline
\(N_C\) & Carbon atom count & 1 & Fullerene cage inventory. \\\hline
\(n_{\mathrm{H}_2},N_{\mathrm{H}_2}\) & Hydrogen number density and molecule count & \(\mathrm{m}^{-3}\); 1 & \(N_{\mathrm{H}_2}\approx n_{\mathrm{H}_2}V\). \\\hline
\multicolumn{4}{l}{\textbf{Physical constants and atomic densities}}\\\hline
\(h,\hbar\) & Planck and reduced Planck constants & \(\mathrm{J}\,\mathrm{s}\) & \(\hbar=h/(2\pi)\); not channel or comb height. \\\hline
\(k_B\) & Boltzmann constant & J/K & Thermal energy scale \(k_BT\). \\\hline
\(e\) & Elementary charge magnitude & C & Electrical and tunneling calculations. \\\hline
\(\epsilon_0\) & Vacuum permittivity & F/m & Electrostatic force and capacitance. \\\hline
\(N_A\) & Avogadro constant & \(\mathrm{mol}^{-1}\) & Conversion between particle and molar quantities. \\\hline
\(n_C,n_{\mathrm{2D}}\) & Diamond volume and graphene area atom densities & \(\mathrm{m}^{-3}\); \(\mathrm{m}^{-2}\) & Material inventories; distinct from atom counts. \\\hline
\(b\) & Graphitic C--C bond length & m & Graphene areal-density calculation. \\\hline
\end{longtable}
\endgroup

\subsection{One-letter prefixes used before
units}\label{one-letter-prefixes-used-before-units}

\begin{quote}
m milli 10\textsuperscript{-3}

\textmu{} micro 10\textsuperscript{-6}

n nano 10\textsuperscript{-9}

p pico 10\textsuperscript{-12}

f femto 10\textsuperscript{-15}

a atto 10\textsuperscript{-18}

z zepto 10\textsuperscript{-21}

y yocto 10\textsuperscript{-24}
\end{quote}

\subsection{Units}\label{units}

\begin{quote}
Distance m meter

Time s second

Force N newton

Mass kg kilogram

Mass g gram 10\textsuperscript{-3} kg

Energy J joule

Capacitance F farad

Inductance H henry

Pressure Pa pascal

Power W watt

Voltage V volt

Current A ampere

Charge C coulomb

Temperature K kelvin

Resistance \(\Omega\) ohm

Amount of substance mol mole

Frequency Hz hertz
\end{quote}

\noindent The area-unit abbreviation aha denotes an attohectare (\(10^{-14}\,\mathrm{m}^2\)).

\subsection{Physical Constants}\label{physical-constants}

\begin{quote}
\(N_A\) Avogadro's constant \(6.02214076 \times 10^{23}\,\mathrm{mol}^{-1}\) (exact)
\cite{REF105}

u, Da AMU, dalton 1.660 539 068 92(52) \(\times\) 10\textsuperscript{-27} kg
\cite{REF105}.

\(h\) Planck's constant \(6.62607015 \times 10^{-34}\,\mathrm{J\,s}\) (exact)
\cite{REF105}

\(k_B\) Boltzmann's constant
\(1.380649 \times 10^{-23}\) J/K \cite{REF105}

\(e\) Elementary-charge magnitude \(1.602176634\times10^{-19}\,\mathrm{C}\) \cite{REF105}

\(\epsilon_0\) vacuum permittivity 8.854 187 8188(14) \(\times\)
10\(^{-12}\) F/m \cite{REF105}
\end{quote}

\subsection{Useful Constants}\label{useful-constants}

Density of diamond 3515 kg/m\(^{3}\). Its carbon atom density, \(n_C\), is approximately 8 atoms per lattice-spacing cubed:

\begin{equation}
n_C \approx 1.76\times10^{23}\,\mathrm{cm}^{-3} = 1.76\times10^{29}\,\mathrm{m}^{-3} = 176\,\mathrm{nm}^{-3}.
\label{eq:notation-17-001}
\end{equation}

lattice spacing of diamond (300 K): 0.356 683 nm \cite{REF070}

lattice spacing of silicon (300 K): 0.543 095 nm \cite{REF070}

lattice spacing of germanium (300 K): 0.564 613 nm \cite{REF070}

lattice spacing of grey tin (300 K): 0.648 920 nm \cite{REF070}

C-C bond length in diamond: 0.154 448 nm (lattice spacing \(\times \frac{1}{4}\sqrt{3}\))

C-C bond length in graphite: 0.142 nm \cite{REF071}

1-3 distance in graphite: 0.246 nm; C-C bond length \(\times \sqrt{3}\)

The areal carbon atom density of a monoatomic sheet of graphite is \(n_{\mathrm{2D}}\), with \(b=0.142\,\mathrm{nm}\) the C-C bond length:

\begin{equation}
n_{\mathrm{2D}} = \frac{4}{3\sqrt{3}\,b^2} \approx 38.2\,\mathrm{nm}^{-2}.
\label{eq:notation-17-002}
\end{equation}

Number of carbon atoms/nm\(^{3}\)~of graphite: 114

Distance between adjacent sheets in graphite: 0.335 nm \cite{REF071}

Basal surface energy of graphite: 0.234 J/m\(^{2}\)
\cite{REF071}

bandgap of diamond: 876 zJ (5.47 eV) \cite{REF070}

assumed dielectric constant of diamond: 5.7 \cite{REF073}

bandgap of silicon: 179 zJ (1.12 eV) \cite{REF070}

mobility of electron in diamond: 1800 cm\(^{2}\)/(V \(\times\) s)
\cite{REF070}

mobility of electron in silicon: 1500 cm\(^{2}\)/(V \(\times\) s)
\cite{REF070}

Stiffness of carbon-carbon single bond: 440 N/m \cite{REF005}

Energy required to break carbon-carbon single bond: 0.556 aJ
\cite{REF005}

Young's modulus of diamond: \(1.05 \times 10^{12}\)~Pa

Tensile strength of diamond: \(5 \times 10^{10}\)~Pa \cite{REF005}

\subsection{Conversion factors}\label{conversion-factors}

one calorie (cal) is 4.184 J \cite{REF107}

one joule (J) is 0.0002390057361 kcal (derived from above)

one joule (J) per molecule is \(1.439326185 \times 10^{20}\)~kcal/mol (derived from above)

An energy of 1 eV per particle corresponds to approximately
96.485 kJ/mol (derived from the constants above).

one kcal/mol corresponds to \(6.947695457 \times 10^{-21}\)~J per molecule (derived from
above)

one Hartree is 4.359 744 722 2060(48) \(\times\) 10\textsuperscript{-18} J
\cite{REF105}

one electron volt (eV) is \(1.602\,176\,634 \times 10^{-19}\)~J
(exact) \cite{REF105}

\clearpage
\section{Appendices}\label{appendices}

\subsection{Feedstock discussion}\label{feedstock-discussion}

The baseline elements are H, B, C, N, O, Si, Ge, and Pt. It's easy to
design feedstock that includes C and H. There is more of an issue with
Ge combined with our desire for low temperature. We need a germanium
containing feedstock with a low melting point. The obvious choice is
GeH\(_{4}\), germane, with a melting point of 108 K. Germane raises serious health concerns: NOAA's CAMEO Chemicals database lists an NFPA 704 health rating of 4 (``Can be lethal'') \cite{CAMEOGermane}. Safer germanium compounds include tetraethylgermane
and tetraethoxygermanium. As tetraethylgermane is somewhat safer from a health
perspective (NFPA 704 health rating of 2 rather than 3) and has a lower
melting point (180.5 K versus 201 K) than tetraethoxygermanium, we
baseline tetraethylgermane.

Other Ge sources considered raised greater safety concerns. Safer Ge
compounds with a lower melting point are of interest.

\textbf{Baseline feedstock:}

Tetraethylgermane, pentanenitrile, tetraethyl orthosilicate (TEOS),
triethyl borate, EtCpPtMe\(_{3}\).

Tetraethylgermane has a melting point of 180.5 K. Pentanenitrile has a
melting point of 176.9~K. It is expected to be miscible with
tetraethylgermane. Enough tetraethylgermane is ingested to provide
exactly the amount of Ge that is required by the products being
manufactured. Likewise, enough triethyl borate is ingested to provide
exactly the amount of B that is required by the products being
manufactured. Enough pentanenitrile is ingested to provide the C, H, and
N required by the products being manufactured. Enough TEOS is ingested to provide the required Si and O, along with
its accompanying C and H. Enough EtCpPtMe\(_{3}\) is ingested to supply
the Pt required by the products being manufactured.
Excess H, C, N, O, and Si are vented as H\(_{2}\), C\(_{2}\)H\(_{2}\), N\(_{2}\), CO\(_{2}\), and
C\(_{4}\)H\(_{12}\)\hspace{0pt}Si (tetramethylsilane).

Toluene was originally included as an inert solvent/diluent. In the
present feedstock formulation, however, all five feedstock compounds are
liquids near 210 K (see the pure-compound melting points in
Table~\ref{tab:feedstock-phase-points}), and toluene supplies only carbon and hydrogen while
diluting the heteroatom sources. It will be omitted but can be used for
risk mitigation if needed to suppress crystallization, phase separation,
or excessive viscosity at the operating temperature.

\textbf{Baseline: the SRU will generate and vent H\(_{2}\), C\(_{2}\)H\(_{2}\), N\(_{2}\), CO\(_{2}\), and
C\(_{4}\)H\(_{12}\)Si (tetramethylsilane)} as needed to address any excess of H, C, N,
O, or Si provided by the feedstock.

\textbf{Baseline operating temperature:} 210 K

The feedstock dictates the SRU temperature of operation. We pick a
temperature of operation higher than the nominal melting point of any
component by a comfortable margin.

\textbf{Risk:} There is a risk that the chosen baseline operating
temperature will be too high, either because the positional uncertainty
caused by the increased operating temperature causes an unacceptable
increase in error rates, or because the reliability of marginal
reactions becomes unacceptable due to thermal errors, which scale as
\(e^{-E_a/(k_B T)}\) with temperature, where \(E_a\) is the
relevant activation barrier, \(T\) is temperature in kelvin and
\(k_{B}\) is Boltzmann's constant.

\textbf{Mitigation:} Should this risk be realized, one mitigation is to
adopt thermal cycling. The size of the SRU is increased to allow it to
store all of the feedstock required to manufacture an SRU. The SRU then
ingests the required feedstock at 210 K. The temperature of the system
is then lowered to the temperature required for reliable
mechanosynthesis. Manufacture and extrusion of the daughter SRU then take place at the lower temperature, using the stored feedstock. The
temperature is then increased to allow ingestion and storage of the
feedstock required to manufacture the next daughter, and the cycle
repeats.

\subsection{Units used in this paper}\label{units-used-in-this-paper}

We favor SI units. There are several reasons for this. First, we cross
disciplines. Each discipline has its own favorite units. Agreement on
a common set of units across disciplines is therefore useful. For
example, joules are already widely used. Hartrees, kcal/mol, eV, and
other units can all be converted to joules (or aJ, where \(1\,\mathrm{aJ}=10^{-18}\,\mathrm{J}\), or zJ, where \(1\,\mathrm{zJ}=10^{-21}\,\mathrm{J}\), when
considering chemical energies among atoms), creating a common language.

Second, we often have recourse to Newtonian mechanics, involving such
equations as \(W = Fd\), where \(d\) is distance. If \(F\) is in newtons and \(d\) is in meters, it's most
convenient if \(W\) is in joules. Other equations are also simplified if all
units are standard SI. Where research in a relevant area uses non-SI
units, we use SI first and non-SI in parentheses afterwards, e.g., 801 zJ
(5 eV).

Third, many important fields already use SI units.

\subsection{The force exerted by atmospheric pressure at the
nanoscale}\label{the-force-exerted-by-atmospheric-pressure-at-the-nanoscale.}

One standard atmosphere is exactly 101,325~Pa. A useful exact unit conversion is

\[10^5\,\mathrm{Pa}=1\,\mathrm{nN}/\mathrm{aha},\]

where nN is a nanonewton and aha is an attohectare.
One aha is a square 100 nm on a side.
One atmosphere is 101,325 N/m\(^{2}\),
or 1.01325 \hyperref[glossary:nn-aha]{nN per attohectare} (aha).

\subsection{Force on daughter from fluid
flow}\label{force-on-daughter-from-fluid-flow}

As a new daughter is extruded by its parent, and as the new daughter is
moved by a parent both to complete attachment of the external assembly
arm and to pass the daughter hand-over-hand to a vacant SRU site, the
daughter will experience hydrodynamic forces caused by the relative
motion of the feedstock with respect to the daughter. In this section we
estimate the magnitude of these forces.

For purposes of this analysis, we treat the SRU as a cylinder 500 nm
long with a radius of 50 nm. Our first question is what lateral forces
might be exerted on the daughter by the flow of feedstock over the
surface of the die.

The flow rate of tetraethylgermane coolant over a board is approximately
96 cm\(^{3}\)/s (see \hyperref[cooling-the-nanofactory]{Cooling the
nanofactory (Section~\ref*{cooling-the-nanofactory})}). Dividing this among 576 dies and assuming 2 mm of clearance across the 10 mm die width gives:

\[
\begin{aligned}
Q &= \frac{96\,\mathrm{cm}^3/\mathrm{s}}{576} \approx0.167\,\mathrm{cm}^3/\mathrm{s}
 =1.67\times10^{-7}\,\mathrm{m}^3/\mathrm{s}, \\
A_{\mathrm{channel}} &= (2\,\mathrm{mm})(10\,\mathrm{mm})=2.0\times10^{-5}\,\mathrm{m}^2, \\
U_{\mathrm{mean}} &= \frac{Q}{A_{\mathrm{channel}}}\approx8.33\times10^{-3}\,\mathrm{m}/\mathrm{s}.
\end{aligned}
\]

Thus, the average fluid velocity through the channel is about 8.3 mm/s.
The daughter, however, remains very close to the stationary die surface,
where the no-slip condition makes the local fluid velocity much smaller
than the channel average.

\subsubsection{Near-surface fluid
velocity}\label{near-surface-fluid-velocity}

We approximate the flow as fully developed laminar flow between two
parallel plates separated by a distance \(h\) = 2 mm. For plane Poiseuille
flow, the velocity at height \(y\) above the die is:

\begin{equation}
u(y) = 6 U_{\mathrm{mean}}\frac{y}{h}\left(1-\frac{y}{h}\right). \label{eq:channel-velocity-profile}
\end{equation}

Because the daughter remains within 1 \textmu{}m of the die, \(y/h\) is at most
0.0005. Near the wall, the term \((1-y/h)\) is therefore essentially one,
giving:

\begin{equation}
u(y) \approx 6 U_{\mathrm{mean}}\frac{y}{h}.
\end{equation}

At \(y\) = 1 \textmu{}m, this gives:

\[
\begin{aligned}
u(1\,\mu\mathrm{m}) &\approx 6 \times 8.33 \times 10^{-3}\,\mathrm{m}/\mathrm{s} \times \frac{1 \times 10^{-6}\,\mathrm{m}}{2 \times 10^{-3}\,\mathrm{m}} \\
u(1\,\mu\mathrm{m}) &\approx 2.5 \times 10^{-5}\,\mathrm{m}/\mathrm{s} = 25\,\mu\mathrm{m}/\mathrm{s}
\end{aligned}
\]

This is a conservative velocity for estimating the force on the
daughter, because it assigns the velocity at the highest allowed
position to the entire daughter. If a 500 nm-long daughter extends
vertically from the die surface, its midpoint is only 250 nm above the
surface and its height-averaged ambient flow velocity is approximately
6.3 \textmu{}m/s.

\subsubsection{Viscous drag on the
daughter}\label{viscous-drag-on-the-daughter}

The Reynolds number on the 100 nm daughter diameter is far below one, so
inertial drag is negligible and the force is dominated by viscous Stokes
flow. For transverse flow past a slender cylinder, a suitable
back-of-the-envelope expression is:

\begin{equation}
F_{\mathrm{drag}} \approx \frac{4\pi\mu L u}{\ln(L/r)}, \label{eq:cylinder-viscous-drag}
\end{equation}

where \(\mu\) is the dynamic viscosity, \(L\) is the cylinder length, \(r\) is its
radius, and \(u\) is the relative fluid velocity. Mogul et al. report
viscosity measurements for pure tetraethylgermane over approximately
278--337 K \cite{Mogul1974Alkylgermanes}. An Arrhenius fit to their tabulated data,
\(\ln[\mu/(\mathrm{mPa}\cdot\mathrm{s})]\approx-3.167+(842.4\,\mathrm{K})/T\),
extrapolates to approximately 2.3 mPa\(\cdot\)s at 210 K. This is an
extrapolated pure-fluid estimate, not a measurement at 210 K; the
viscosity of the operating feedstock mixture remains to be established.
For this preliminary drag calculation, we use
\(\mu\approx2.3\times10^{-3}\,\mathrm{Pa}\cdot\mathrm{s}\),
\(L\) = 500 nm, \(r\) = 50 nm, and the
conservative velocity \(u\) = 25 \textmu{}m/s. Since \(\ln(L/r) = \ln(10)\) \(\approx\) 2.30:

\[
\begin{aligned}
F_{\mathrm{drag}} &\approx \frac{4\pi \times (2.3 \times 10^{-3}\,\mathrm{Pa}\cdot\mathrm{s}) \times (500 \times 10^{-9}\,\mathrm{m}) \times (25 \times 10^{-6}\,\mathrm{m}/\mathrm{s})}{2.30} \\
F_{\mathrm{drag}} &\approx 1.6 \times 10^{-13}\,\mathrm{N} = 0.16\,\mathrm{pN}
\end{aligned}
\]

Using the height-averaged flow velocity of approximately 6.3 \textmu{}m/s for a
daughter extending from the die surface instead gives approximately 0.040
pN. The cylinder has only a 10:1 aspect ratio, its orientation can vary,
and the nearby wall can increase viscous resistance. These effects make
the numerical coefficient uncertain by a factor of order unity. It is
therefore reasonable to summarize the lateral force caused by the
specified bulk coolant flow as being of order 1 pN or less.

Even a 1 pN load would be only one-thousandth of the approximately 1 nN available output force after the baseline comb drive's 12:1 transmission. The background flow of
feedstock over the die should therefore not interfere significantly with
extrusion, attachment of the external assembly arm, or hand-over-hand
transfer of a daughter SRU.

\subsubsection{Drag caused by deliberate movement of the
daughter}\label{drag-caused-by-deliberate-movement-of-the-daughter}

The same approximation can be used to estimate drag when a parent moves
a daughter through otherwise nearly stationary feedstock. For the
assumed cylinder and viscosity, the drag is approximately proportional
to the daughter's speed relative to the fluid:

\begin{equation}
F_{\mathrm{move}} \approx \left(6.3 \times 10^{-9}\,\frac{\mathrm{N}\,\mathrm{s}}{\mathrm{m}}\right)\,v_{\mathrm{relative}},
\label{eq:units-18-010}
\end{equation}

where \(v_{\mathrm{relative}}\) is the speed relative to the fluid, measured in meters per second. Representative values are:

\begin{table}[htbp]
\centering\small
\caption{Daughter-motion drag estimates from Eq.~\eqref{eq:units-18-010}. Near-wall and geometry corrections are not included.}
\label{tab:daughter-motion-drag}
\begin{tabular}{@{}l|r@{}}
\hline
\textbf{Relative speed} & \textbf{Estimated drag} \\\hline
\(1\,\mathrm{mm}/\mathrm{s}\) & \(6.3\,\mathrm{pN}\) \\\hline
\(1\,\mathrm{cm}/\mathrm{s}\) & \(0.063\,\mathrm{nN}\) \\\hline
\(5\,\mathrm{cm}/\mathrm{s}\) & \(0.31\,\mathrm{nN}\) \\\hline
\end{tabular}
\end{table}

Consequently, background coolant flow is not a significant load, but the
speed chosen for deliberate daughter motion can be. Keeping sustained
daughter speeds well below approximately 16 cm/s should keep the
uncorrected viscous drag below 1 nN. Because proximity to the die and
other SRUs can increase drag, a more conservative operating speed may be
appropriate. All these drag estimates scale directly with the assumed
viscosity. Actual transfer trajectories and speeds should be included
in the eventual mechanical load budget.

\subsubsection{Conclusion}\label{conclusion-1}

The no-slip condition reduces the background fluid velocity within 1 \textmu{}m
of the die to no more than approximately 25 \textmu{}m/s. The resulting lateral
force on the daughter is approximately 0.04--0.16 pN for the extrapolated
viscosity used here and, allowing for
geometrical and near-wall corrections, is reasonably characterized as
being of order 1 pN or less. This is negligible compared with the
approximately 1 nN actuation-force scale of the SRU. Drag caused by
deliberate daughter motion scales with speed and can become comparable
to 1 nN at relative speeds of order 16 cm/s in this uncorrected model.

\subsection{Buckyballs as a storage method for hydrogen
gas}\label{buckyballs-as-a-storage-method-for-hydrogen-gas}

\subsubsection{Summary}\label{summary-6}

Table~\ref{tab:fullerene-cage-estimates} summarizes geometric and mechanical estimates for a fullerene cage.

\hypertarget{tab:016-quantityestimatenumber-of-carbon-atoms-in-a-buckyballnc-4-pi-rfull2-38-2}{}
\begin{longtable}[]{@{}
  >{\raggedright\arraybackslash}p{(\linewidth - 2\tabcolsep - 1\arrayrulewidth) * \real{0.3846}}|
  >{\raggedright\arraybackslash}p{(\linewidth - 2\tabcolsep - 1\arrayrulewidth) * \real{0.6154}}@{}}
\caption{Geometric and mechanical estimates for a fullerene cage.}
\label{tab:fullerene-cage-estimates}\\\hline
\begin{minipage}[b]{\linewidth}\raggedright
\shadecell{PaleGray}{\raggedright{}\textbf{Quantity}}
\end{minipage} & \begin{minipage}[b]{\linewidth}\raggedright
\shadecell{PaleGray}{\raggedright{}\textbf{Estimate}}
\end{minipage} \\\hline
\endfirsthead
\multicolumn{2}{c}{Table \thetable\ (continued)}\\\hline
\begin{minipage}[b]{\linewidth}\raggedright
\shadecell{PaleGray}{\raggedright{}\textbf{Quantity}}
\end{minipage} & \begin{minipage}[b]{\linewidth}\raggedright
\shadecell{PaleGray}{\raggedright{}\textbf{Estimate}}
\end{minipage} \\\hline
\endhead
\endlastfoot
Number of carbon atoms in a buckyball & \(N_C \approx 4\pi r_{\mathrm{full}}^2\,(38.2\,\mathrm{nm}^{-2})\) \\\hline
Interior volume & \(V_{\mathrm{interior}} = (4/3)\pi(r_{\mathrm{full}}-0.17\,\mathrm{nm})^3\) \\\hline
H\(_{2}\) number density at 210 K and 1,000 atm \cite{REF142} & approximately
18.2 molecules/nm\(^{3}\) \\\hline
H\(_{2}\) molecules in a buckyball & \(N_{\mathrm{H}_2} \approx V_{\mathrm{interior}}\,(18.2\,\mathrm{nm}^{-3})\) \\\hline
Idealized bond tension at 1,000 atm & \(F_{\mathrm{bond}}=(\sqrt{3}/2)P b\,r_{\mathrm{in}}^2/r_{\mathrm{full}}\) \\\hline
Force per bond for \(r_{\mathrm{full}}\) = 7.5 nm & approximately 0.089
nN \\\hline
Rupture force of a C-C bond & approximately 6 nN \cite{REF116} \\\hline
Idealized bond-force extrapolation radius & approximately 480 nm \\\hline
H\(_{2}\) capacity at the extrapolated radius & approximately 8.5 \(\times\)
\(10^{9}\) H\(_{2}\) molecules \\\hline
\end{longtable}

\subsubsection{Analysis}\label{analysis}

Fullerenes (C\(_{n}\), "buckyballs") offer a
sealed, all-carbon nanocontainer whose size can, in principle, be tuned
from a few hundred picometers to many nanometers. We combine simple shell
geometry with real-gas thermodynamics to estimate the number of H\(_{2}\)
molecules that can be confined in a theoretical 15 nm-diameter
megabuckyball and the mechanical load that the internal gas exerts on
the carbon-carbon bonds of the cage.

At the baseline SRU operating temperature of 210 K and an internal
pressure of 1,000 atm, a 15 nm-diameter cage stores approximately 30,000
H\(_{2}\) molecules. In the idealized isotropic bond-network model below, the pressure-induced tension per C-C bond is approximately 0.089 nN, about 1.5\% of the assumed 6 nN single-bond rupture criterion. This model therefore suggests a substantial bond-force margin at this size; it does not establish atomistic cage stability.

For nearly icosahedral fullerenes, the fullerene radius is
approximately:

\begin{equation}
r_{\mathrm{full}} \approx (0.046\,\mathrm{nm})\,\sqrt{N_C},
\end{equation}

where \(N_C\) is the number of carbon atoms. The wall
thickness is taken as one van der Waals radius of carbon, 0.17 nm.
Therefore:

\begin{equation}
\begin{aligned}
r_{\mathrm{in}} &= r_{\mathrm{full}} - 0.17\,\mathrm{nm} \\
V &= \frac{4}{3}\pi r_{\mathrm{in}}^3.
\end{aligned}
\end{equation}

\subsubsection{Number of carbon atoms in the 15 nm
cage}\label{number-of-carbon-atoms-in-the-15-nm-cage}

For an outside radius of 7.50 nm, \(A=4\pi r_{\mathrm{full}}^2\approx707\,\mathrm{nm}^2\). Graphene contains approximately 38.2 carbon atoms/nm\(^{2}\), so \(N_C\approx707\,\mathrm{nm}^2\times38.2\,\mathrm{nm}^{-2}\approx2.7\times10^4\). These and the hydrogen-capacity results are collected in Table~\ref{tab:fullerene-15nm-example}.

An illustrative icosahedral magic-number fullerene is
C\textsubscript{26,460}, corresponding to \((h,k)=(21,21)\).

\subsubsection{Hydrogen capacity at 210 K}\label{hydrogen-capacity-at-210-k}

The 0.17 nm wall allowance gives \(r_{\mathrm{in}}=7.33\,\mathrm{nm}\) and \(V\approx1.65\times10^3\,\mathrm{nm}^3\) for the 15 nm cage.

NIST normal-hydrogen equation-of-state data \cite{REF142} give a hydrogen density of
approximately 60.5 kg/m\(^{3}\) at 210 K and 100 MPa. Because
1,000 atm is 101.325 MPa, we use approximately 61
kg/m\(^{3}\), corresponding to approximately 18.2 H\(_{2}\)
molecules per cubic nanometer. Equivalently, the compressibility factor
is approximately 1.92. Here \(n_{\mathrm{H}_2}\) denotes the hydrogen number density.

\begin{equation}
N_{\mathrm{H}_2}\approx n_{\mathrm{H}_2}V \approx (18.2\,\mathrm{nm}^{-3})(1.65\times10^3\,\mathrm{nm}^3) \approx3.0\times10^4.
\label{eq:fullerene-hydrogen-inventory}
\end{equation}

Thus, a 15 nm-diameter buckyball should hold approximately 30,000 H\(_{2}\)
molecules at 210 K and 1,000 atm.

\subsubsection{Mechanical integrity}\label{mechanical-integrity}

If the sphere is divided along a great circle, the total force tending to
separate the two hemispheres is:

\begin{equation}
F=P\pi r_{\mathrm{in}}^2\approx1.7\times10^{-8}\,\mathrm{N}.
\label{eq:fullerene-separating-force}
\end{equation}

To estimate bond tension, model the shell as a locally regular honeycomb under uniform isotropic membrane tension \(\mathcal T\) (force per length). Let the C-C bond length be \(b=0.142\,\mathrm{nm}\) and the common axial bond tension be \(F_{\mathrm{bond}}\). A two-atom cell has area \(3\sqrt{3}b^2/2\) and three distinct bonds, giving bond areal density \(n_b=2/(\sqrt{3}b^2)\). Under a small equal strain increment \(d\epsilon\) in both in-plane directions, virtual work per area gives \(2\mathcal T\,d\epsilon=n_b F_{\mathrm{bond}}b\,d\epsilon\), hence \(\mathcal T=F_{\mathrm{bond}}/(\sqrt{3}b)\). This includes the projections of all three bond orientations.

Hemisphere force balance gives \(2\pi r_{\mathrm{full}}\mathcal T=P\pi r_{\mathrm{in}}^2\), where \(P\) is the pressure difference across the shell. Therefore:

\begin{equation}
F_{\mathrm{bond}}=\frac{\sqrt{3}}{2}P b\frac{r_{\mathrm{in}}^2}{r_{\mathrm{full}}}
\approx0.089\,\mathrm{nN}
\end{equation}

for the 15 nm cage at \(P=101.325\,\mathrm{MPa}\). The corresponding membrane tension is approximately \(0.363\,\mathrm{N/m}\). The bond load is about 1.5\% of the assumed 6 nN rupture force \cite{REF116}.

\begin{table}[htbp]
\centering\small
\caption{Calculated 15 nm fullerene example at 210 K and 1,000 atm. The idealized bond-force extrapolation to about 480 nm radius is a separate calculation.}
\label{tab:fullerene-15nm-example}
\begin{tabular}{@{}l|r@{}}
\hline
\textbf{Quantity} & \textbf{Value} \\\hline
Outside radius & \(7.50\,\mathrm{nm}\) \\\hline
Interior radius & \(7.33\,\mathrm{nm}\) \\\hline
Surface area & \(707\,\mathrm{nm}^2\) \\\hline
Carbon atoms & \(\sim2.7\times10^4\) \\\hline
Interior volume & \(1.65\times10^3\,\mathrm{nm}^3\) \\\hline
Hydrogen molecules & \(\sim30{,}000\) \\\hline
Hemisphere separating force & \(1.7\times10^{-8}\,\mathrm{N}\) \\\hline
Membrane tension & \(0.363\,\mathrm{N/m}\) \\\hline
Idealized bond tension & \(0.089\,\mathrm{nN}\) \\\hline
\end{tabular}
\end{table}

\subsubsection{Idealized size limit}\label{idealized-size-limit}

For fixed pressure and shell structure, the idealized bond tension approaches linear scaling with radius. With radii entered in nanometers, the derived relation is:

\begin{equation}
F_{\mathrm{bond}}[\mathrm{nN}]\approx0.0124605\,\frac{(r_{\mathrm{full}}[\mathrm{nm}]-0.17)^2}{r_{\mathrm{full}}[\mathrm{nm}]}.
\end{equation}

Setting this force to the assumed 6 nN criterion gives:

\begin{equation}
r_{\mathrm{full}}\approx481.86\,\mathrm{nm}\approx480\,\mathrm{nm}.
\end{equation}

The corresponding diameter is approximately 960 nm. This is an idealized bond-force extrapolation, not an established practical rupture size or a rigorous upper bound. It assumes uniform isotropic tension in a locally regular network and neglects pressure-driven changes in shape, bond length, and gas volume. It does not resolve pentagon-induced stresses, curvature-specific forces, thermal rupture, defects, or nonlinear deformation near rupture.

At 210 K and 1,000 atm, using the unrounded extrapolated radius, the corresponding hydrogen inventory is:

\begin{equation}
\begin{aligned}
N_{\mathrm{H}_2} &\approx \frac{4}{3}\pi(481.86\,\mathrm{nm}-0.17\,\mathrm{nm})^3(18.2\,\mathrm{nm}^{-3}) \\
&\approx8.5\times10^9.
\end{aligned}
\end{equation}

\end{document}